\RequirePackage{fix-cm}
\documentclass[11pt,a4paper]{article}
\usepackage{fontspec}
\defaultfontfeatures{Ligatures=TeX}
\usepackage[numbers,sort&compress]{natbib}
\usepackage[margin=24mm]{geometry}
\usepackage{graphicx,array,booktabs,multirow,float,caption,xcolor,amsmath}
\definecolor{CitationBlue}{RGB}{0,0,0}
\usepackage{xurl}
\usepackage[colorlinks=true,linkcolor=CitationBlue,citecolor=CitationBlue,urlcolor=CitationBlue]{hyperref}
\makeatletter
\DeclareRobustCommand{\chemSub}[1]{\raisebox{-0.30ex}{\begingroup\fontsize{\dimexpr\f@size pt*7/10\relax}{0pt}\selectfont #1\endgroup}}
\DeclareRobustCommand{\chemSup}[1]{\raisebox{0.70ex}{\begingroup\fontsize{\dimexpr\f@size pt*7/10\relax}{0pt}\selectfont #1\endgroup}}
\makeatother
\newlength{\PreprintTableContentWidth}
\newsavebox{\PreprintImageNaturalBox}
\newlength{\PreprintCropLeft}
\newlength{\PreprintCropBottom}
\newlength{\PreprintCropRight}
\newlength{\PreprintCropTop}

\newcommand{\panel}[7]{%
  \begingroup
  \sbox{\PreprintImageNaturalBox}{\includegraphics{#1}}%
  \setlength{\PreprintCropLeft}{#4\wd\PreprintImageNaturalBox}%
  \setlength{\PreprintCropBottom}{#5\ht\PreprintImageNaturalBox}%
  \setlength{\PreprintCropRight}{#6\wd\PreprintImageNaturalBox}%
  \setlength{\PreprintCropTop}{#7\ht\PreprintImageNaturalBox}%
  \edef\PreprintImageCommand{\noexpand\includegraphics[trim={\the\PreprintCropLeft\space\the\PreprintCropBottom\space\the\PreprintCropRight\space\the\PreprintCropTop},clip,width=#2,height=#3,keepaspectratio]{#1}}%
  \PreprintImageCommand
  \endgroup}
\newcommand{\smsection}[1]{%
  \clearpage\phantomsection
  \addcontentsline{toc}{section}{#1}\section*{#1}}
\newcommand{\XYZ}[3]{\noindent\makebox[.295\linewidth][r]{#1}\hspace{.025\linewidth}%
  \makebox[.295\linewidth][r]{#2}\hspace{.025\linewidth}\makebox[.295\linewidth][r]{#3}\par}
\newenvironment{Structure}[1]{%
  \par\noindent\begin{minipage}{\linewidth}%
  \setlength{\parskip}{0pt}\setlength{\parindent}{0pt}%
  \fontsize{10.5pt}{13.5pt}\selectfont\textbf{#1}\par
}{\end{minipage}\par\medskip}

\hypersetup{pdftitle={Stacking-dependent vibrations and strain-driven band-gap crossovers in Janus carbon pnictide monolayers},pdfauthor={Hanchen Deng and Wanxing Lin}}
\begin{document}
\pdfbookmark[1]{Manuscript}{main}
\begin{center}
{\Large\bfseries Stacking-dependent vibrations and strain-driven band-gap crossovers\\in Janus carbon pnictide monolayers\par}
\vspace{7pt}
{\large Hanchen Deng\chemSup{*}, Wanxing Lin\chemSup{†}\par}
\vspace{5pt}
School of Materials Science and Engineering, Guangdong Ocean University,\\Yangjiang 529500, P. R. China\par
\vspace{4pt}
{\small * Present address: Guangdong Provincial Key Laboratory of Nanophotonic Functional Materials and Devices, School of Optoelectronic Science and Engineering, South China Normal University, Guangzhou 510006, China.\par
† Corresponding author (linwx@gdou.edu.cn)\par}
\end{center}
\section*{Abstract}

Two-dimensional IV–V compounds have attracted considerable interest because their electronic properties are sensitive to both composition and atomic stacking. In Janus carbon pnictides, the two ends of each C–C bond face different pnictogens. Herein, we use first-principles calculations to compare two stackings of ten Janus carbon pnictides and their Si, Ge, Sn and Pb analogues. We also examine C\chemSub{2}NP and Pb\chemSub{2}SbBi by machine learning molecular dynamics (MLMD). In the highest optical mode of C\chemSub{2}NP at Γ, the two carbon atoms move in opposite directions, and the P-facing carbon carries more than twice the vibrational weight of the N-facing carbon. In the next lower mode, the atoms move in phase and the N-facing carbon dominates. The harmonic mode separation increases from 19.348~meV in α to 25.223~meV in β. Self-consistent phonon calculations predict a 0.813~meV softening of the upper mode in β-C\chemSub{2}NP from 0 to 1000~K. In 300~K MLMD simulations, seven of eight α-C\chemSub{2}NP trajectories retain their initial neighbours within 2.30~Å over 20~ps. For P/As, P/Sb and As/Sb outer layers, the unstrained gap is larger in α for carbon and in β for silicon. Biaxial tension reverses the gap ordering at 4–5\% strain in C\chemSub{2}PSb and 5–6\% in Si\chemSub{2}PSb, with both stackings still gapped. This work not only links stacking to site-selective carbon vibrations and electronic gaps but also suggests how vibrational and tunnelling spectroscopy could distinguish the two stackings.

Keywords: Carbon pnictides, Janus monolayers, phonons, biaxial strain

\section*{1. Introduction}

A carbon atom in a graphene sheet has three equivalent nearest neighbours. The resulting electronic states and their response to external fields have been studied extensively \cite{r1,r2,r3,r4}. In layered carbon pnictides, a carbon atom can bond to a second carbon atom across the middle of the sheet as well as to three pnictogen neighbours on one face. The two ends of the C–C bond can therefore be modified independently. Our earlier calculations for symmetric sheets illustrate how strongly the surface chemistry affects the gap. The Perdew–Burke–Ernzerhof (PBE) gaps of α-~and β-C\chemSub{2}N\chemSub{2} are 3.760 and 4.230~eV \cite{r5}. In C\chemSub{2}P\chemSub{2} the corresponding values are 1.790 and 1.770~eV \cite{r6}. Related silicon nitride bilayers have been predicted to exhibit indirect gaps ranging from 0.25 to 2.92~eV \cite{r7}. The elastic and thermal properties of diamond-like carbon nitrides \cite{r8} and the vibrational spectra of hexagonal IV–V sheets \cite{r9} also depend on the bonding geometry. Across symmetric carbon pnictides, the calculated room-temperature lattice thermal conductivity falls from 65.6~W m\chemSup{−1} K\chemSup{−1} in P\chemSub{2}C\chemSub{2} to 0.37~W m\chemSup{−1} K\chemSup{−1} in Bi\chemSub{2}C\chemSub{2} as changes in the spectrum open additional phonon scattering channels \cite{r10}.

Replacing the atoms on one face breaks the equivalence of the two surfaces. The vibrational consequences of this substitution can be resolved experimentally. In Janus MoSSe, for example, polarized Raman measurements with 633~nm excitation identified two out-of-plane modes near 291 and 422~cm\chemSup{−1} \cite{r11}. In Janus IV–V sheets, calculations have predicted changes in band alignment and piezoelectric response \cite{r12,r13}, as well as competition between conduction valleys \cite{r14,r15,r16,r17}. For α-Ge\chemSub{2}PSb the PBE gap vanishes, whereas the Heyd–Scuseria–Ernzerhof screened hybrid functional (HSE06) gives a gap of 0.240~eV, reduced to 0.130~eV by spin–orbit coupling (SOC) \cite{r17}. Biaxial strain changes the relative energies of band extrema \cite{r18,r19}, and carrier doping can induce a Lifshitz transition \cite{r20}. Broken inversion symmetry allows an out-of-plane piezoelectric response \cite{r21} and, in the presence of SOC, a Rashba spin splitting. The predicted strain dependence of the splitting in Janus silicon pnictides suggests a route to controlling spin precession by deformation \cite{r15}. Work on these sheets has also addressed phonon transport \cite{r22}, thermoelectric response \cite{r23,r24} and second-harmonic generation \cite{r25}.

Janus C\chemSub{2}NP provides a comparison at fixed carbon mass. Its two carbon atoms have identical masses, yet one is coordinated to N and the other to P. Their relative amplitudes and phase therefore probe how the C–C pair couples to the outer layers. A change of stacking alters the registry of those layers at fixed composition. A complementary electronic test is to keep both outer layers fixed and replace the central carbon pair with silicon. Does the same stacking still have the larger gap? This comparison requires separate attention to the location of the band edges and to the size of the gap.

Here we compare α and β monolayers of C\chemSub{2}XY, where X and Y are distinct members of the set N, P, As, Sb and Bi, with their Si, Ge, Sn and Pb analogues. The 20 carbon structures and 80 reference structures form a series of matched pairs. We resolve the two highest optical modes in C\chemSub{2}NP and examine their visibility in neutron scattering. For the lightest and heaviest compositions, C\chemSub{2}NP and Pb\chemSub{2}SbBi, self-consistent phonon (SCPH) calculations \cite{r26,r27} probe temperature-dependent frequency shifts at fixed geometry, while machine learning molecular dynamics (MLMD) samples atomic motion at 300~K. Mode-dependent shifts have previously been studied in ScF\chemSub{3} and BaZrO\chemSub{3} \cite{r28,r29}. Finally, we compare the response of the carbon and silicon sheets to biaxial tension.

\section*{2. Calculation methods}

Density functional theory (DFT) calculations used the Vienna Ab initio Simulation Package (VASP) \cite{r30} and the PBE functional \cite{r31}. Primitive cells were relaxed on a 12~×~12~×~1 Monkhorst–Pack mesh, with a plane-wave cutoff of 520~eV for the carbon compounds (Table~S1). The electronic convergence thresholds were 10\chemSup{−6} eV for structural relaxation and 10\chemSup{−8} eV for static calculations. Band structures were calculated with and without SOC. At each biaxial strain ε = (a − a\chemSub{0})/a\chemSub{0}, the internal coordinates were relaxed at fixed a, where a\chemSub{0} is the equilibrium lattice constant of the corresponding stacking.

ALAMODE \cite{r26} yielded harmonic interatomic force constants (IFCs) from DFT forces, and Euphonic \cite{r32} was used to calculate coherent one-phonon spectra. For each stacking of C\chemSub{2}NP and Pb\chemSub{2}SbBi, static DFT calculations provided forces on 80 displaced supercells derived from 300~K MLMD. We fitted cubic and quartic IFCs by LASSO regression with fixed harmonic IFCs. Fourfold cross-validation with 20 configurations per fold set the regularization parameter. Configurations from one trajectory could appear in different folds.

SCPH calculations \cite{r27,r33} used the relaxed 0~K geometries from 0 to 1000~K. In the diagonal approximation, for wave vector q and branch j, mode s = (q, j) obeys

\begin{equation}\Omega_s^2=\omega_s^2+2\Omega_s I_s\end{equation}

where ω\chemSub{s} and Ω\chemSub{s} are the harmonic and renormalized angular frequencies. The quartic loop term I\chemSub{s} is

\begin{equation}I_s=\frac{1}{2N}\sum_{s^\prime}\frac{\hbar\Phi_4(s,-s,s^\prime,-s^\prime)}{4\Omega_s\Omega_{s^\prime}}\left[1+2n(\Omega_{s^\prime})\right]\end{equation}

Here $s^\prime$ runs over all branches on a mesh of N wave vectors, −s = (−q, j), $\hbar$ is the reduced Planck constant and Φ\chemSub{4} denotes the mass-weighted quartic IFC projected onto harmonic eigenvectors. The occupation of a mode of angular frequency Ω is

\begin{equation}n(\Omega)=\frac{1}{\exp\!\left[\hbar\Omega/(k_{\mathrm B}T)\right]-1}\end{equation}

where k\chemSub{B} is the Boltzmann constant and T is temperature. The loop term includes zero-point motion. The cubic bubble correction was omitted.

For MLMD, VASP 6.5.1 \cite{r34,r35} trained force fields on the fly using 6~×~6~×~1 supercells (144 atoms), a 2~×~2~×~1 k-point mesh and an electronic convergence threshold of 10\chemSup{−5} eV. Each canonical trajectory ran for 20~ps with a 1~fs time step and a Nosé thermostat set to 300~K (Supplementary Material, SM, Figs. S52 and S53).

\section*{3. Results and discussion}

\subsection*{A. Lattice structure}

The carbon atoms in each X–C–C–Y unit lie on the same line normal to the sheet (Fig.~1). The projected X and Y sites coincide in α and differ by the fractional translation (1/3, 1/3) in β (SM, Section~VII). Across the ten compositions, the lattice constant ranges from 2.63 to 3.51~Å (Table~1). The change from α to β shortens the central C–C bond in every pair by 0.02–0.05~Å at the tabulated precision. In C\chemSub{2}NP the C–C distance decreases from 1.54 to 1.51~Å, while the C–N and C–P distances remain at 1.61 and 1.78~Å. This difference in structural response makes the vibration along the central bond a sensitive probe of stacking. Tables~S2–S5 give the corresponding geometries for the other group-IV elements.

\begin{figure}[H]
\centering
\includegraphics[width=120mm,height=0.70\textheight,keepaspectratio]{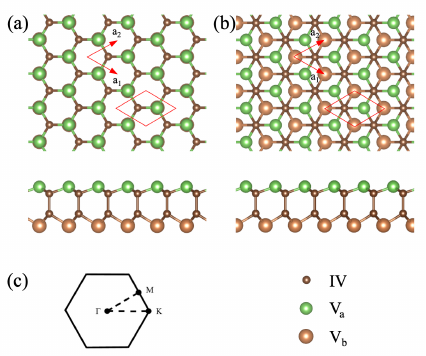}
\caption*{Figure 1. Janus IV\chemSub{2}V\chemSub{a}V\chemSub{b} monolayers. Top and side views of the (a) α and (b) β stackings. Brown spheres denote the group-IV atoms (C, Si, Ge, Sn or Pb). Green and orange spheres denote the two distinct pnictogens V\chemSub{a} and V\chemSub{b}, respectively. (c) Brillouin zone and K–Γ–M–K path.}
\end{figure}

\begin{table}[H]
\centering
\small
\setlength{\tabcolsep}{3pt}
\renewcommand{\arraystretch}{1.22}
\caption*{\textbf{Table~1.} In-plane lattice constant, shortest C–C, C–X and C–Y distances, and layer thickness of Janus C\chemSub{2}XY monolayers (Å).}
\setlength{\PreprintTableContentWidth}{\dimexpr\linewidth-12\tabcolsep-7\arrayrulewidth\relax}
\begin{tabular}{|>{\centering\arraybackslash}p{0.170925747\PreprintTableContentWidth}|>{\centering\arraybackslash}p{0.167430087\PreprintTableContentWidth}|>{\centering\arraybackslash}p{0.167430087\PreprintTableContentWidth}|>{\centering\arraybackslash}p{0.167430087\PreprintTableContentWidth}|>{\centering\arraybackslash}p{0.159233365\PreprintTableContentWidth}|>{\centering\arraybackslash}p{0.167550627\PreprintTableContentWidth}|}
\hline
Phase & \textit{a} & \textit{l}\chemSub{\textit{C-C}} & \textit{l}\chemSub{\textit{C-X}} & \textit{l}\chemSub{\textit{C-Y}} & \textit{δ} \\
\hline
\textit{α-}C\chemSub{2}NP & 2.63 & 1.54 & 1.61 & 1.78 & 2.99 \\
\hline
\textit{β-}C\chemSub{2}NP & 2.64 & 1.51 & 1.61 & 1.78 & 2.95 \\
\hline
\textit{α-}C\chemSub{2}NAs & 2.76 & 1.50 & 1.69 & 1.91 & 3.11 \\
\hline
\textit{β-}C\chemSub{2}NAs & 2.77 & 1.48 & 1.69 & 1.91 & 3.06 \\
\hline
\textit{α-}C\chemSub{2}NSb & 2.99 & 1.46 & 1.83 & 2.12 & 3.29 \\
\hline
\textit{β-}C\chemSub{2}NSb & 3.00 & 1.43 & 1.83 & 2.12 & 3.24 \\
\hline
\textit{α-}C\chemSub{2}NBi & 3.12 & 1.43 & 1.91 & 2.24 & 3.39 \\
\hline
\textit{β-}C\chemSub{2}NBi & 3.14 & 1.40 & 1.91 & 2.24 & 3.33 \\
\hline
\textit{α-}C\chemSub{2}PAs & 3.00 & 1.54 & 1.94 & 1.99 & 3.38 \\
\hline
\textit{β-}C\chemSub{2}PAs & 3.01 & 1.51 & 1.94 & 2.00 & 3.34 \\
\hline
\textit{α-}C\chemSub{2}PSb & 3.18 & 1.52 & 2.02 & 2.16 & 3.52 \\
\hline
\textit{β-}C\chemSub{2}PSb & 3.19 & 1.49 & 2.03 & 2.16 & 3.48 \\
\hline
\textit{α-}C\chemSub{2}PBi & 3.27 & 1.50 & 2.08 & 2.26 & 3.60 \\
\hline
\textit{β-}C\chemSub{2}PBi & 3.29 & 1.47 & 2.08 & 2.26 & 3.55 \\
\hline
\textit{α-}C\chemSub{2}AsSb & 3.27 & 1.52 & 2.11 & 2.19 & 3.59 \\
\hline
\textit{β-}C\chemSub{2}AsSb & 3.28 & 1.49 & 2.12 & 2.20 & 3.54 \\
\hline
\textit{α-}C\chemSub{2}AsBi & 3.37 & 1.50 & 2.16 & 2.29 & 3.66 \\
\hline
\textit{β-}C\chemSub{2}AsBi & 3.39 & 1.46 & 2.17 & 2.30 & 3.61 \\
\hline
\textit{α-}C\chemSub{2}SbBi & 3.49 & 1.51 & 2.29 & 2.34 & 3.77 \\
\hline
\textit{β-}C\chemSub{2}SbBi & 3.51 & 1.46 & 2.30 & 2.35 & 3.73 \\
\hline
\end{tabular}
\end{table}

\subsection*{B. Harmonic phonon dispersions}

The harmonic dispersions distinguish a shallow imaginary branch close to Γ in both C\chemSub{2}NP stackings from imaginary modes extending well into the Brillouin zone in C\chemSub{2}NAs and C\chemSub{2}NSb (Figs.~S2–S4). In α-C\chemSub{2}NBi an imaginary branch occurs near K (Fig.~S5). The extended soft branches in C\chemSub{2}NSb are particularly relevant to its direct gap. They indicate that distortions at several wavelengths can lower the energy of the structure used in the band calculation.

The bright features of the neutron maps follow only part of the phonon spectrum (Fig.~2). In C\chemSub{2}NP, appreciable intensity occurs near 70–80~meV on approaching K and along M–K. The corresponding bright bands lie near 70–85~meV in C\chemSub{2}PAs and 55–65~meV in C\chemSub{2}AsBi and C\chemSub{2}SbBi. The upper branches contain substantial carbon motion (Fig.~S1), yet are faint near Γ. For example, the highest phonon energies in C\chemSub{2}PAs are roughly twice those of Si\chemSub{2}PAs (Figs.~S6 and S16), but the branch at the top of the C\chemSub{2}PAs spectrum is barely visible in the intensity map. The one-phonon amplitude contains the projection of each displacement onto the momentum transfer \cite{r32}. An in-plane momentum transfer thus suppresses the signal from motion normal to the sheet.

\begin{figure}[H]
\centering
\includegraphics[width=\linewidth,height=0.70\textheight,keepaspectratio]{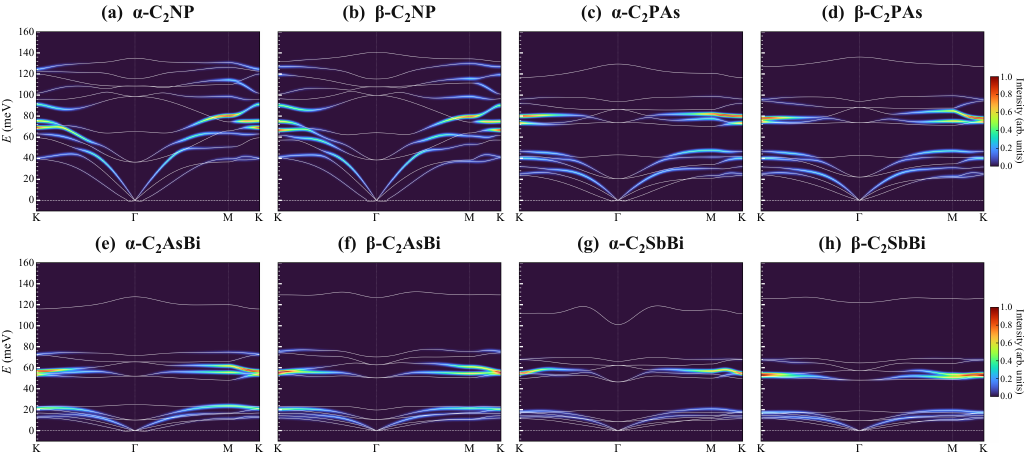}
\caption*{Figure 2. Harmonic dispersions (white curves) and calculated coherent one-phonon neutron intensities (colour) for (a,b) C\chemSub{2}NP, (c,d) C\chemSub{2}PAs, (e,f) C\chemSub{2}AsBi and (g,h) C\chemSub{2}SbBi. Each pair shows α followed by β. The intensity is normalized within each panel after Gaussian broadening with a standard deviation of 1~meV. Negative values denote imaginary frequencies.}
\end{figure}

The two highest harmonic modes at Γ in C\chemSub{2}NP are both polarized along the layer normal (Fig.~3). For each mode, let w\chemSub{P} and w\chemSub{N} denote the squared mass-weighted eigenvector components on the P-facing and N-facing carbon sites, respectively. Their normalized difference (w\chemSub{P} − w\chemSub{N})/(w\chemSub{P} + w\chemSub{N}) distinguishes the modes without reference to the arbitrary sign of the eigenvector. In the upper mode the two atoms move in opposite directions, stretching the C–C bond. The contrast is +0.434 in α and +0.353 in β. In the lower mode they move together and the contrast changes sign to −0.473 and −0.386. The shorter C–C distance in β accompanies a 5.431~meV increase in the stretching energy, whereas the lower mode softens by 0.444~meV. Their separation thus increases from 19.348 to 25.223~meV. This separation may affect the phase space for phonon scattering \cite{r36,r37}. Its experimental signature would be a change in peak spacing of about 47~cm\chemSup{−1} if both modes are Raman active and resolved.

\begin{figure}[H]
\centering
\includegraphics[width=\linewidth,height=0.70\textheight,keepaspectratio]{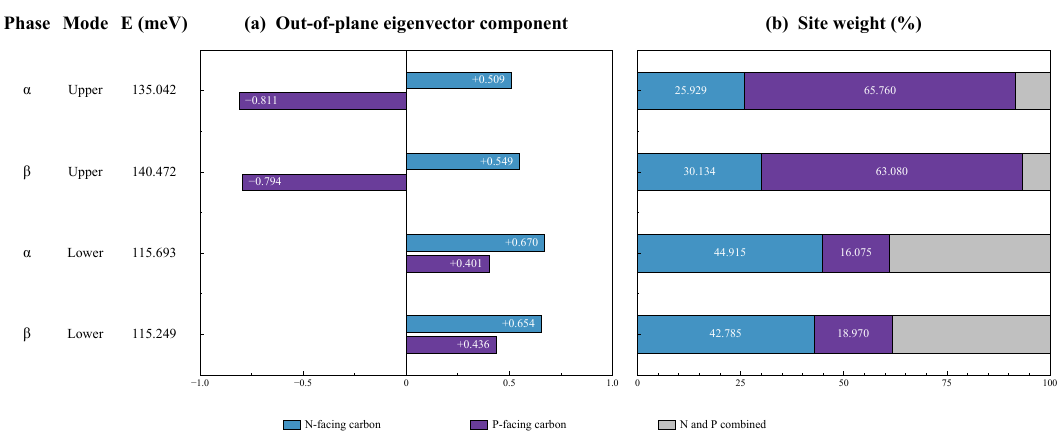}
\caption*{Figure 3. The two highest harmonic optical modes at Γ in α-~and β-C\chemSub{2}NP. (a) Out-of-plane components of the normalized mass-weighted eigenvectors, with the N-facing carbon component chosen positive. (b) Site contributions to the squared norm. C1 faces N and C2 faces P (Fig.~S1). Grey denotes the combined weight of N and P.}
\end{figure}

\subsection*{C. Temperature-dependent phonons and MLMD}

The upper optical branch of C\chemSub{2}NP retains its maximum at Γ along the calculated path at all eleven temperatures (Fig. 4a,b). In β-C\chemSub{2}NP the peak moves from 140.865~meV at 0~K to 140.052~meV at 1000~K. In the α model it shifts from 134.892 to 134.701~meV. The separation between stackings consequently narrows from 5.974 to 5.351~meV. The 0~K values in Fig.~4 include zero-point renormalization, whereas Fig.~3 gives harmonic values. Holding the geometry fixed separates the quartic contribution from changes due to thermal expansion and relaxation of internal coordinates \cite{r28,r38,r39}.

The lowest branches show a different response. Near Γ the imaginary branch becomes slightly shallower in α-C\chemSub{2}NP and deeper in β-C\chemSub{2}NP. In the two Pb\chemSub{2}SbBi models, the lowest modes at K and M shift upwards while the upper edge stays near 18~meV (Fig. 4c,d). Imaginary frequencies persist near Γ in all four calculations.

\begin{figure}[H]
\centering
\includegraphics[width=\linewidth,height=0.70\textheight,keepaspectratio]{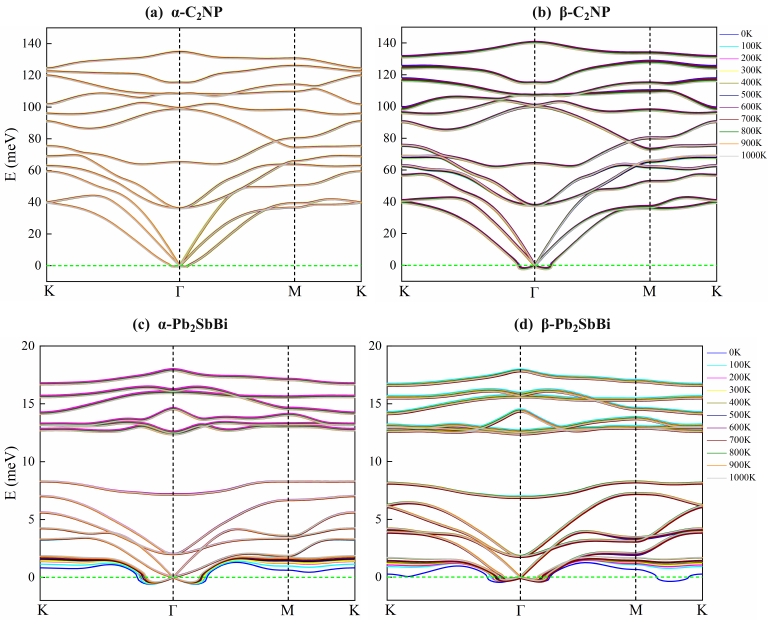}
\caption*{Figure 4. SCPH dispersions of (a) α-C\chemSub{2}NP, (b) β-C\chemSub{2}NP, (c) α-Pb\chemSub{2}SbBi and (d) β-Pb\chemSub{2}SbBi at fixed geometry. Colours indicate temperatures from 0 to 1000~K in steps of 100~K. Negative values denote imaginary frequencies. The two rows use different energy scales.}
\end{figure}

At 300~K the two C\chemSub{2}NP trajectories shown in Fig. S52a,b retain their initial neighbours after 20~ps, with final root-mean-square displacements of 0.082 and 0.085~Å for α and β, respectively. A persistent local rearrangement occurs in one of the eight α-C\chemSub{2}NP runs. The two Pb\chemSub{2}SbBi trajectories in Fig. S52c,d undergo much larger displacements of approximately 2.62 and 2.72~Å. Their predicted energies decrease over the first few picoseconds, while those of the two C\chemSub{2}NP trajectories fluctuate around nearly constant levels (Fig. S53).

\subsection*{D. Electronic bands and biaxial strain}

Substitution on just one face reverses the order of the PBE gaps in the carbon sheets. In symmetric C\chemSub{2}P\chemSub{2} the gap is 1.790~eV for α and 1.770~eV for β \cite{r6}. Replacing one P layer with N lowers the α gap to 1.710~eV and raises the β gap to 1.948~eV. As in the silicon nitride bilayers \cite{r7}, both gaps are indirect. With SOC, the valence-band maximum is at Γ for both C\chemSub{2}NP stackings, while the conduction minimum lies on K–Γ in α and at M in β (Fig. 5a,b). With N on one face, replacing P successively by As and Sb on the other reduces the PBE+SOC gap from 1.711 to 1.174 and then to 0.057~eV in α. The corresponding values in β are 1.898, 1.258 and 0.107~eV. Of the 14 carbon structures with a positive PBE+SOC gap, only the two C\chemSub{2}NSb structures have direct gaps (Fig. 5c,d and Table~2). These gaps refer to the undistorted structures with the soft branches in Fig.~S4.

\begin{figure}[H]
\centering
\includegraphics[width=\linewidth,height=0.70\textheight,keepaspectratio]{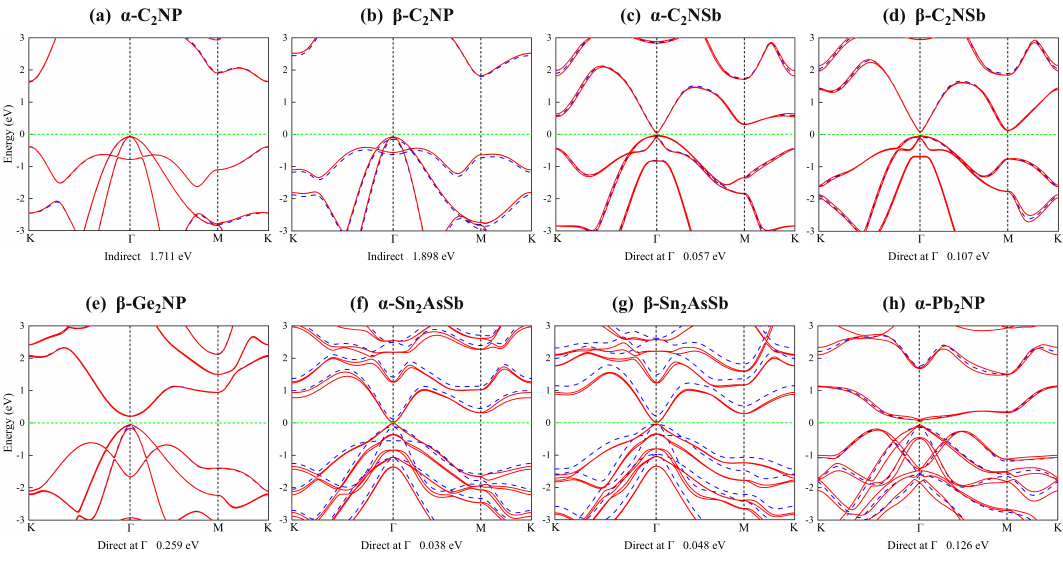}
\caption*{Figure 5. Band structures of (a,b) C\chemSub{2}NP, (c,d) C\chemSub{2}NSb, (e) β-Ge\chemSub{2}NP, (f,g) Sn\chemSub{2}AsSb and (h) α-Pb\chemSub{2}NP. Dashed blue and solid red lines denote PBE and PBE+SOC results. The labels below the panels give the PBE+SOC gaps. The Fermi energy is set to zero.}
\end{figure}

Changing the central pair can also move the conduction minimum to Γ. The resulting PBE+SOC gaps are 0.259~eV in β-Ge\chemSub{2}NP and 0.126~eV in α-Pb\chemSub{2}NP (Fig. 5e,h). With As and Sb on the two faces, both carbon sheets have indirect gaps, whereas both Sn\chemSub{2}AsSb sheets have direct gaps at Γ (Fig. 5f,g). In Sn\chemSub{2}AsSb, SOC reduces the α and β gaps from 0.243 and 0.260~eV to 0.038 and 0.048~eV, respectively. Of the 50 structures with a positive PBE+SOC gap, 16 have a direct gap along the sampled path, 15 of them at Γ (Tables~S6–S10 and Figs. S54–S103).

\begin{table}[H]
\centering
\small
\setlength{\tabcolsep}{3pt}
\renewcommand{\arraystretch}{1.22}
\caption*{\textbf{Table~2.} Electronic band parameters of C\chemSub{2}XY calculated using PBE and PBE+SOC. Energies are in eV.}
\setlength{\PreprintTableContentWidth}{\dimexpr\linewidth-16\tabcolsep-9\arrayrulewidth\relax}
\begin{tabular}{|>{\centering\arraybackslash}p{0.201181292\PreprintTableContentWidth}|>{\centering\arraybackslash}p{0.107401157\PreprintTableContentWidth}|>{\centering\arraybackslash}p{0.119334619\PreprintTableContentWidth}|>{\centering\arraybackslash}p{0.119334619\PreprintTableContentWidth}|>{\centering\arraybackslash}p{0.107401157\PreprintTableContentWidth}|>{\centering\arraybackslash}p{0.120901639\PreprintTableContentWidth}|>{\centering\arraybackslash}p{0.119334619\PreprintTableContentWidth}|>{\centering\arraybackslash}p{0.105110897\PreprintTableContentWidth}|}
\hline
\multirow{2}{=}{Phase} & \multicolumn{3}{>{\centering\arraybackslash}p{\dimexpr0.346070395\PreprintTableContentWidth+4\tabcolsep+2\arrayrulewidth\relax}|}{PBE} & \multicolumn{3}{>{\centering\arraybackslash}p{\dimexpr0.347637416\PreprintTableContentWidth+4\tabcolsep+2\arrayrulewidth\relax}|}{PBE+SOC} & Δ \\
\cline{2-8}
 & Gap1\newline{}(eV) & CBM\newline{}position & VBM\newline{}position & Gap2\newline{}(eV) & CBM\newline{}Position & VBM\newline{}position &  \\
\hline
\textit{α-}C\chemSub{2}NP & 1.710\chemSup{i} & K & Γ & 1.711\chemSup{i} & K-Γ & Γ & 0.001 \\
\hline
\textit{β-}C\chemSub{2}NP & 1.948\chemSup{i} & M & Γ & 1.898\chemSup{i} & M & Γ & -0.051 \\
\hline
\textit{α-}C\chemSub{2}NAs & 1.220\chemSup{i} & K & Γ & 1.174\chemSup{i} & K & Γ & -0.046 \\
\hline
\textit{β-}C\chemSub{2}NAs & 1.294\chemSup{i} & M & Γ & 1.258\chemSup{i} & M & Γ & -0.036 \\
\hline
\textit{α-}C\chemSub{2}NSb & 0.105\chemSup{d} & Γ & Γ & 0.057\chemSup{d} & Γ & Γ & -0.048 \\
\hline
\textit{β-}C\chemSub{2}NSb & 0.157\chemSup{d} & Γ & Γ & 0.107\chemSup{d} & Γ & Γ & -0.050 \\
\hline
\textit{α-}C\chemSub{2}NBi & 0.000 & Γ & Γ & 0.000 & / & / & 0.000 \\
\hline
\textit{β-}C\chemSub{2}NBi & 0.000 & Γ & Γ & 0.000 & / & / & 0.000 \\
\hline
\textit{α-}C\chemSub{2}PAs & 1.394\chemSup{i} & K & Γ & 1.339\chemSup{i} & K & Γ & -0.055 \\
\hline
\textit{β-}C\chemSub{2}PAs & 1.366\chemSup{i} & M & Γ & 1.315\chemSup{i} & M & Γ & -0.052 \\
\hline
\textit{α-}C\chemSub{2}PSb & 0.612\chemSup{i} & M & Γ & 0.549\chemSup{i} & K & Γ & -0.063 \\
\hline
\textit{β-}C\chemSub{2}PSb & 0.312\chemSup{i} & M & Γ & 0.254\chemSup{i} & M & Γ & -0.059 \\
\hline
\textit{α-}C\chemSub{2}PBi & 0.250\chemSup{i} & M & Γ & 0.135\chemSup{i} & M & Γ & -0.116 \\
\hline
\textit{β-}C\chemSub{2}PBi & 0.000 & / & / & 0.000 & / & / & 0.000 \\
\hline
\textit{α-}C\chemSub{2}AsSb & 0.557\chemSup{i} & M & Γ & 0.438\chemSup{i} & K & Γ & -0.120 \\
\hline
\textit{β-}C\chemSub{2}AsSb & 0.240\chemSup{i} & M & Γ & 0.153\chemSup{i} & M & Γ & -0.087 \\
\hline
\textit{α-}C\chemSub{2}AsBi & 0.221\chemSup{i} & M & Γ & 0.067\chemSup{i} & M & Γ & -0.154 \\
\hline
\textit{β-}C\chemSub{2}AsBi & 0.000 & / & / & 0.000 & / & / & 0.000 \\
\hline
\textit{α-}C\chemSub{2}SbBi & 0.000 & / & / & 0.000 & / & / & 0.000 \\
\hline
\textit{β-}C\chemSub{2}SbBi & 0.000 & / & / & 0.000 & / & / & 0.000 \\
\hline
\multicolumn{8}{|>{\raggedright\arraybackslash}p{\dimexpr1.000000000\PreprintTableContentWidth+14\tabcolsep+7\arrayrulewidth\relax}|}{The superscript d represents the direct gap, and i represents the indirect gap. Gap 1 and Gap 2 represent the band gaps calculated by PBE and PBE+SOC, respectively, Δ = Gap 2 – Gap1. Values are rounded to three decimal places. Δ is evaluated before rounding.} \\
\hline
\end{tabular}
\end{table}

To compare the two stackings at a given strain ε, we define the signed gap difference ΔE\chemSub{g}(ε) = E\chemSub{g}(α, ε) − E\chemSub{g}(β, ε). Only three of the ten surface pairs give positive unstrained PBE+SOC gaps for both stackings of both the carbon and silicon sheets. For all three, the sign of ΔE\chemSub{g} reverses when Si replaces C. For P/As, P/Sb and As/Sb, respectively, ΔE\chemSub{g}(0) is +0.024, +0.295 and +0.285~eV for carbon and −0.363, −0.308 and −0.095~eV for silicon (Tables~S6 and S7). The valence maximum remains at Γ in all twelve calculations. In the carbon sheets the conduction minimum moves from K in α to M in β. In the silicon sheets it remains at M for P/As and P/Sb and moves from M to Γ for As/Sb.

The P/Sb pair helps distinguish the role of SOC from that of the central atoms. Without SOC the conduction minimum is at M in all four structures, yet ΔE\chemSub{g}(0) is already +0.300~eV in C\chemSub{2}PSb and −0.306~eV in Si\chemSub{2}PSb. SOC changes the location of the minimum in α-C\chemSub{2}PSb and alters the two gap differences by only 0.005 and 0.002~eV in magnitude. The reversal therefore does not require a change of valley. The precise values of small gaps may depend on the functional \cite{r14,r16,r17}. For the Bi-containing carbon sheets, SOC also separates branches away from high-symmetry points (Figs. S60, S62 and S63). This is consistent with the lack of inversion symmetry. The spin texture would distinguish Rashba splitting from other contributions \cite{r15,r17}.

Biaxial tension reverses the stacking order of the gaps in opposite directions (Fig. 6d,g). From 4\% to 5\% strain in C\chemSub{2}PSb, the α gap narrows by 0.145~eV while the β gap widens by 0.066~eV. Consequently, ΔE\chemSub{g} changes from +0.089 to −0.122~eV. In Si\chemSub{2}PSb the corresponding change occurs between 5\% and 6\% strain. The α gap widens by 0.045~eV and the β gap narrows by 0.111~eV, bringing ΔE\chemSub{g} from −0.125 to +0.032~eV. All four gaps exceed 0.400~eV at the sampled strains from 4\% to 6\%. The crossovers thus occur well before the first nonpositive gap values, sampled at 13\% and 19\% for α-~and β-C\chemSub{2}PSb and at 23\% and 16\% for α-~and β-Si\chemSub{2}PSb. At zero strain, both C\chemSub{2}PSb stackings and β-Si\chemSub{2}PSb have imaginary harmonic branches near Γ (Figs.~S7 and S17). The crossover intervals describe the electronic response at imposed strain.

Across the six P/As, P/Sb and As/Sb compounds, the stacking with the larger initial gap reaches a nonpositive gap first (Fig. 6c–h). C\chemSub{2}NP follows a different sequence. The two gaps initially increase, peak near 5\% strain in α and 2\% in β, and reach zero between 17\% and 18\% and between 20\% and 21\%, respectively. The gaps close earlier in C\chemSub{2}NAs (Fig. 6a,b). Figures S104–S130 give the strain dependence for all 50 initially gapped structures. A practical challenge in testing these predictions is to determine the strain transferred to the sheet. In graphene the G peak shifts by −62.3 ± 5~cm\chemSup{−1} per percent biaxial strain \cite{r40}. An analogous Raman calibration for each Janus stacking would allow the gaps to be compared at equal local strain.

\begin{figure}[H]
\centering
\includegraphics[width=\linewidth,height=0.70\textheight,keepaspectratio]{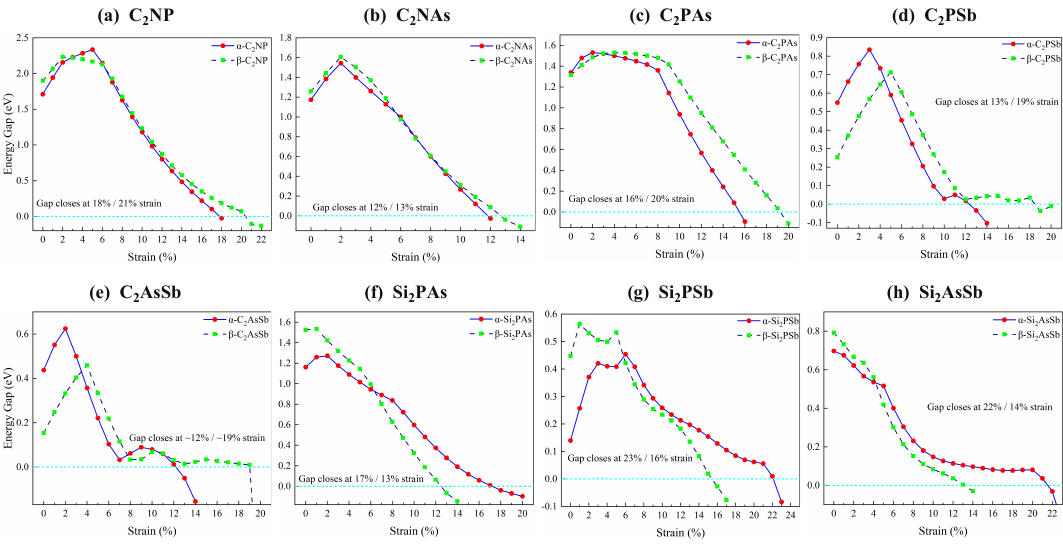}
\caption*{Figure 6. PBE+SOC band gaps under biaxial tension in α (red circles) and β (green squares). Panels (c–e) and (f–h) pair carbon and silicon sheets with identical outer layers. Intersections of the two curves mark equal gaps. The horizontal dashed line marks zero gap. Negative values indicate band overlap. The annotations refer to gap closure in α and β, respectively.}
\end{figure}

\section*{4. Conclusions}

First-principles calculations for 20 Janus carbon pnictide monolayers and 80 group-IV analogues identify two signatures of stacking. In C\chemSub{2}NP the highest optical mode at Γ is dominated by the P-facing carbon and the next by the N-facing carbon. The shorter C–C bond in β is accompanied by a higher stretching frequency. The separation between the two modes increases by 5.875~meV, a larger change than the calculated thermal shift of the upper mode in β-C\chemSub{2}NP.

In 300~K MLMD simulations the selected C\chemSub{2}NP trajectories retain their initial neighbours, whereas Pb\chemSub{2}SbBi shows substantial rearrangement. Imaginary frequencies persist near Γ in all four SCPH dispersions. These results concern the local response of the four model structures on the sampled time and length scales.

The second signature is the sign of the gap difference between α and β. For each of the three surface pairs with finite gaps in all four carbon and silicon structures, replacing carbon by silicon reverses this sign. In C\chemSub{2}PSb and Si\chemSub{2}PSb the reversal survives removal of SOC even when all four conduction minima lie at M. Tension switches the larger gap from α to β in C\chemSub{2}PSb at 4–5\% strain and from β to α in Si\chemSub{2}PSb at 5–6\%.

If the two stackings can be isolated, polarization-resolved vibrational spectra could distinguish the carbon modes, and tunnelling spectroscopy under calibrated biaxial strain could test the predicted gap ordering. Such measurements would help select a stacking for strain-sensitive electronic devices. Spin-resolved band measurements on the Bi compounds and phonon lifetime measurements on C\chemSub{2}NP would probe the implications for spin control and heat transport.

\section*{CRediT authorship contribution statement}

Hanchen Deng: Investigation, Formal analysis, Data curation, Visualization, Writing – original draft. Wanxing Lin: Conceptualization, Methodology, Supervision, Project administration, Funding acquisition, Writing – review \& editing.

\section*{Acknowledgments}

The authors would like to thank Dao-Xin Yao for helpful discussions. This work was supported by the National Natural Science Foundation of China (Grant No. 12304079) and the Scientific Research Start-up Funds of Guangdong Ocean University (Grant No. YJR22028).

\section*{Conflicts of interest}

The authors declare that they have no known competing financial interests or personal relationships that could have appeared to influence the work reported in this paper.

\section*{Data availability}

{\raggedright The Supplementary Material gives the optimized structures, band edges, calculated spectra and strain-dependent gaps.\par}

\begingroup\raggedright\linespread{1.02}\small
\pdfbookmark[1]{References}{refs}

\endgroup
\clearpage
\linespread{1.00}\normalsize
\pdfbookmark[1]{Supplementary Material}{supplementary}
\vspace*{15mm}\begin{center}\Large\bfseries Supplementary Material\end{center}\medskip
\begin{center}
{\Large\bfseries Stacking-dependent vibrations and strain-driven band-gap crossovers\\in Janus carbon pnictide monolayers\par}
\vspace{7pt}
{\large Hanchen Deng\chemSup{*}, Wanxing Lin\chemSup{†}\par}
\vspace{5pt}
School of Materials Science and Engineering, Guangdong Ocean University,\\Yangjiang 529500, P. R. China\par
\vspace{4pt}
{\small * Present address: Guangdong Provincial Key Laboratory of Nanophotonic Functional Materials and Devices, School of Optoelectronic Science and Engineering, South China Normal University, Guangzhou 510006, China.\par
† Corresponding author (linwx@gdou.edu.cn)\par}
\end{center}
\vspace{5mm}\setlength{\parskip}{7pt}\tableofcontents\setlength{\parskip}{3pt}

\smsection{I. Computational details}

Table~S1 lists the plane-wave energy cutoffs and supercell sizes used for the harmonic phonon calculations.

\begin{table}[H]
\centering
\fontsize{9pt}{10.5pt}\selectfont
\setlength{\tabcolsep}{3pt}
\renewcommand{\arraystretch}{1.04}
\caption*{Table~S1. Plane-wave cutoffs and harmonic supercell sizes.}
\setlength{\PreprintTableContentWidth}{\dimexpr\linewidth-12\tabcolsep-7\arrayrulewidth\relax}
\begin{tabular}{|>{\centering\arraybackslash}p{0.166586307\PreprintTableContentWidth}|>{\centering\arraybackslash}p{0.166586307\PreprintTableContentWidth}|>{\centering\arraybackslash}p{0.166706847\PreprintTableContentWidth}|>{\centering\arraybackslash}p{0.166706847\PreprintTableContentWidth}|>{\centering\arraybackslash}p{0.166706847\PreprintTableContentWidth}|>{\centering\arraybackslash}p{0.166706847\PreprintTableContentWidth}|}
\hline
Phase & Cut-off\newline{}Energy\newline{}(eV) & Size of\newline{}The\newline{}supercell & Phase & Cut-off\newline{}Energy\newline{}(eV) & Size of\newline{}The\newline{}supercell \\
\hline
α-C\chemSub{2}NP & 520 & 6×6×1 & β-C\chemSub{2}NP & 520 & 6×6×1 \\
\hline
α-C\chemSub{2}NAs & 520 & 6×6×1 & β-C\chemSub{2}NAs & 520 & 6×6×1 \\
\hline
α-C\chemSub{2}NSb & 520 & 6×6×1 & β-C\chemSub{2}NSb & 520 & 6×6×1 \\
\hline
α-C\chemSub{2}NBi & 520 & 6×6×1 & β-C\chemSub{2}NBi & 520 & 6×6×1 \\
\hline
α-C\chemSub{2}PAs & 520 & 6×6×1 & β-C\chemSub{2}PAs & 520 & 6×6×1 \\
\hline
α-C\chemSub{2}PSb & 520 & 6×6×1 & β-C\chemSub{2}PSb & 520 & 6×6×1 \\
\hline
α-C\chemSub{2}PBi & 520 & 6×6×1 & β-C\chemSub{2}PBi & 520 & 6×6×1 \\
\hline
α-C\chemSub{2}AsSb & 520 & 6×6×1 & β-C\chemSub{2}AsSb & 520 & 6×6×1 \\
\hline
α-C\chemSub{2}AsBi & 520 & 6×6×1 & β-C\chemSub{2}AsBi & 520 & 6×6×1 \\
\hline
α-C\chemSub{2}SbBi & 520 & 6×6×1 & β-C\chemSub{2}SbBi & 520 & 6×6×1 \\
\hline
α-Si\chemSub{2}NP & 520 & 6×6×1 & β-Si\chemSub{2}NP & 520 & 6×6×1 \\
\hline
α-Si\chemSub{2}NAs & 520 & 6×6×1 & β-Si\chemSub{2}NAs & 520 & 6×6×1 \\
\hline
α-Si\chemSub{2}NSb & 520 & 6×6×1 & β-Si\chemSub{2}NSb & 520 & 6×6×1 \\
\hline
α-Si\chemSub{2}NBi & 520 & 6×6×1 & β-Si\chemSub{2}NBi & 520 & 6×6×1 \\
\hline
α-Si\chemSub{2}PAs & 335 & 6×6×1 & β-Si\chemSub{2}PAs & 335 & 6×6×1 \\
\hline
α-Si\chemSub{2}PSb & 335 & 6×6×1 & β-Si\chemSub{2}PSb & 335 & 6×6×1 \\
\hline
α-Si\chemSub{2}PBi & 335 & 6×6×1 & β-Si\chemSub{2}PBi & 335 & 6×6×1 \\
\hline
α-Si\chemSub{2}AsSb & 320 & 6×6×1 & β-Si\chemSub{2}AsSb & 320 & 6×6×1 \\
\hline
α-Si\chemSub{2}AsBi & 320 & 6×6×1 & β-Si\chemSub{2}AsBi & 320 & 6×6×1 \\
\hline
α-Si\chemSub{2}SbBi & 320 & 6×6×1 & β-Si\chemSub{2}SbBi & 320 & 6×6×1 \\
\hline
α-Ge\chemSub{2}NP & 520 & 6×6×1 & β-Ge\chemSub{2}NP & 520 & 6×6×1 \\
\hline
α-Ge\chemSub{2}NAs & 520 & 6×6×1 & β-Ge\chemSub{2}NAs & 520 & 6×6×1 \\
\hline
α-Ge\chemSub{2}NSb & 520 & 6×6×1 & β-Ge\chemSub{2}NSb & 520 & 6×6×1 \\
\hline
α-Ge\chemSub{2}NBi & 520 & 6×6×1 & β-Ge\chemSub{2}NBi & 520 & 6×6×1 \\
\hline
α-Ge\chemSub{2}PAs & 335 & 6×6×1 & β-Ge\chemSub{2}PAs & 335 & 6×6×1 \\
\hline
α-Ge\chemSub{2}PSb & 335 & 6×6×1 & β-Ge\chemSub{2}PSb & 335 & 6×6×1 \\
\hline
α-Ge\chemSub{2}PBi & 335 & 6×6×1 & β-Ge\chemSub{2}PBi & 335 & 6×6×1 \\
\hline
α-Ge\chemSub{2}AsSb & 270 & 6×6×1 & β-Ge\chemSub{2}AsSb & 270 & 6×6×1 \\
\hline
α-Ge\chemSub{2}AsBi & 270 & 6×6×1 & β-Ge\chemSub{2}AsBi & 270 & 6×6×1 \\
\hline
α-Ge\chemSub{2}SbBi & 225 & 6×6×1 & β-Ge\chemSub{2}SbBi & 225 & 6×6×1 \\
\hline
α-Sn\chemSub{2}NP & 520 & 6×6×1 & β-Sn\chemSub{2}NP & 520 & 6×6×1 \\
\hline
α-Sn\chemSub{2}NAs & 520 & 6×6×1 & β-Sn\chemSub{2}NAs & 520 & 6×6×1 \\
\hline
α-Sn\chemSub{2}NSb & 520 & 6×6×1 & β-Sn\chemSub{2}NSb & 520 & 6×6×1 \\
\hline
α-Sn\chemSub{2}NBi & 520 & 6×6×1 & β-Sn\chemSub{2}NBi & 520 & 6×6×1 \\
\hline
α-Sn\chemSub{2}PAs & 335 & 6×6×1 & β-Sn\chemSub{2}PAs & 335 & 6×6×1 \\
\hline
α-Sn\chemSub{2}PSb & 335 & 6×6×1 & β-Sn\chemSub{2}PSb & 335 & 6×6×1 \\
\hline
α-Sn\chemSub{2}PBi & 335 & 6×6×1 & β-Sn\chemSub{2}PBi & 335 & 6×6×1 \\
\hline
α-Sn\chemSub{2}AsSb & 270 & 6×6×1 & β-Sn\chemSub{2}AsSb & 270 & 6×6×1 \\
\hline
α-Sn\chemSub{2}AsBi & 270 & 6×6×1 & β-Sn\chemSub{2}AsBi & 270 & 6×6×1 \\
\hline
α-Sn\chemSub{2}SbBi & 225 & 6×6×1 & β-Sn\chemSub{2}SbBi & 225 & 6×6×1 \\
\hline
α-Pb\chemSub{2}NP & 520 & 6×6×1 & β-Pb\chemSub{2}NP & 520 & 6×6×1 \\
\hline
α-Pb\chemSub{2}NAs & 520 & 6×6×1 & β-Pb\chemSub{2}NAs & 520 & 6×6×1 \\
\hline
α-Pb\chemSub{2}NSb & 520 & 6×6×1 & β-Pb\chemSub{2}NSb & 520 & 6×6×1 \\
\hline
α-Pb\chemSub{2}NBi & 520 & 6×6×1 & β-Pb\chemSub{2}NBi & 520 & 6×6×1 \\
\hline
α-Pb\chemSub{2}PAs & 335 & 6×6×1 & β-Pb\chemSub{2}PAs & 335 & 6×6×1 \\
\hline
α-Pb\chemSub{2}PSb & 335 & 6×6×1 & β-Pb\chemSub{2}PSb & 335 & 6×6×1 \\
\hline
α-Pb\chemSub{2}PBi & 335 & 6×6×1 & β-Pb\chemSub{2}PBi & 335 & 6×6×1 \\
\hline
α-Pb\chemSub{2}AsSb & 275 & 6×6×1 & β-Pb\chemSub{2}AsSb & 275 & 6×6×1 \\
\hline
α-Pb\chemSub{2}AsBi & 275 & 6×6×1 & β-Pb\chemSub{2}AsBi & 275 & 6×6×1 \\
\hline
α-Pb\chemSub{2}SbBi & 225 & 6×6×1 & β-Pb\chemSub{2}SbBi & 225 & 6×6×1 \\
\hline
\end{tabular}
\end{table}

\smsection{II. Optimized structural parameters}

Tables~S2–S5 list the in-plane lattice constant, the shortest bonds between group-IV atoms and between group-IV atoms and pnictogens, and the layer thickness. Table~1 of the main text gives the corresponding values for the carbon compounds. In all 50 pairs of independently relaxed structures (Section~VII), the two outer sites differ in fractional in-plane coordinates by (0, 0) in α and (1/3, 1/3) in β, modulo lattice translations.

\begin{table}[H]
\centering
\fontsize{9.4pt}{11.1pt}\selectfont
\setlength{\tabcolsep}{3pt}
\renewcommand{\arraystretch}{1.09}
\caption*{Table~S2. Structural parameters of Si\chemSub{2}XY monolayers (Å).}
\setlength{\PreprintTableContentWidth}{\dimexpr\linewidth-12\tabcolsep-7\arrayrulewidth\relax}
\begin{tabular}{|>{\centering\arraybackslash}p{0.166827387\PreprintTableContentWidth}|>{\centering\arraybackslash}p{0.166345227\PreprintTableContentWidth}|>{\centering\arraybackslash}p{0.166586307\PreprintTableContentWidth}|>{\centering\arraybackslash}p{0.166586307\PreprintTableContentWidth}|>{\centering\arraybackslash}p{0.166827387\PreprintTableContentWidth}|>{\centering\arraybackslash}p{0.166827387\PreprintTableContentWidth}|}
\hline
Phase & \textit{a} & \textit{l}\chemSub{\textit{Si-Si}} & \textit{l}\chemSub{\textit{Si-X}} & \textit{l}\chemSub{\textit{Si-Y}} & \textit{δ} \\
\hline
\textit{α-}Si\chemSub{2}NP & 3.15 & 2.38 & 1.87 & 2.18 & 4.04 \\
\hline
\textit{β-}Si\chemSub{2}NP & 3.19 & 2.36 & 1.89 & 2.17 & 3.95 \\
\hline
\textit{α-}Si\chemSub{2}NAs & 3.24 & 2.37 & 1.92 & 2.30 & 4.11 \\
\hline
\textit{β-}Si\chemSub{2}NAs & 3.20 & 2.36 & 1.89 & 2.30 & 4.14 \\
\hline
\textit{α-}Si\chemSub{2}NSb & 2.95 & 2.41 & 1.79 & 3.42 & 5.91 \\
\hline
\textit{β-}Si\chemSub{2}NSb & 2.95 & 2.42 & 1.79 & 3.38 & 5.88 \\
\hline
\textit{α-}Si\chemSub{2}NBi & 3.02 & 2.41 & 1.82 & 3.54 & 6.00 \\
\hline
\textit{β-}Si\chemSub{2}NBi & 3.02 & 2.41 & 1.82 & 3.46 & 5.92 \\
\hline
\textit{α-}Si\chemSub{2}PAs & 3.61 & 2.37 & 2.31 & 2.38 & 4.50 \\
\hline
\textit{β-}Si\chemSub{2}PAs & 3.62 & 2.34 & 2.31 & 2.38 & 4.44 \\
\hline
\textit{α-}Si\chemSub{2}PSb & 3.76 & 2.36 & 2.37 & 2.55 & 4.63 \\
\hline
\textit{β-}Si\chemSub{2}PSb & 3.77 & 2.33 & 2.37 & 2.55 & 4.58 \\
\hline
\textit{α-}Si\chemSub{2}PBi & 3.81 & 2.35 & 2.38 & 2.64 & 4.72 \\
\hline
\textit{β-}Si\chemSub{2}PBi & 3.84 & 2.33 & 2.39 & 2.63 & 4.65 \\
\hline
\textit{α-}Si\chemSub{2}AsSb & 3.85 & 2.36 & 2.46 & 2.57 & 4.71 \\
\hline
\textit{β-}Si\chemSub{2}AsSb & 3.86 & 2.33 & 2.46 & 2.57 & 4.66 \\
\hline
\textit{α-}Si\chemSub{2}AsBi & 3.92 & 2.35 & 2.49 & 2.65 & 4.78 \\
\hline
\textit{β-}Si\chemSub{2}AsBi & 3.93 & 2.33 & 2.49 & 2.65 & 4.73 \\
\hline
\textit{α-}Si\chemSub{2}SbBi & 4.09 & 2.35 & 2.65 & 2.70 & 4.87 \\
\hline
\textit{β-}Si\chemSub{2}SbBi & 4.10 & 2.33 & 2.65 & 2.70 & 4.82 \\
\hline
\end{tabular}
\end{table}

\begin{table}[H]
\centering
\fontsize{9.4pt}{11.1pt}\selectfont
\setlength{\tabcolsep}{3pt}
\renewcommand{\arraystretch}{1.09}
\caption*{Table~S3. Structural parameters of Ge\chemSub{2}XY monolayers (Å).}
\setlength{\PreprintTableContentWidth}{\dimexpr\linewidth-12\tabcolsep-7\arrayrulewidth\relax}
\begin{tabular}{|>{\centering\arraybackslash}p{0.166827387\PreprintTableContentWidth}|>{\centering\arraybackslash}p{0.166345227\PreprintTableContentWidth}|>{\centering\arraybackslash}p{0.166586307\PreprintTableContentWidth}|>{\centering\arraybackslash}p{0.166586307\PreprintTableContentWidth}|>{\centering\arraybackslash}p{0.166827387\PreprintTableContentWidth}|>{\centering\arraybackslash}p{0.166827387\PreprintTableContentWidth}|}
\hline
Phase & \textit{a} & \textit{l}\chemSub{\textit{Ge-Ge}} & \textit{l}\chemSub{\textit{Ge-X}} & \textit{l}\chemSub{\textit{Ge-Y}} & \textit{δ} \\
\hline
\textit{α-}Ge\chemSub{2}NP & 3.38 & 2.53 & 2.02 & 2.28 & 4.23 \\
\hline
\textit{β-}Ge\chemSub{2}NP & 3.40 & 2.51 & 2.02 & 2.28 & 4.14 \\
\hline
\textit{α-}Ge\chemSub{2}NAs & 3.40 & 2.56 & 2.02 & 2.41 & 4.44 \\
\hline
\textit{β-}Ge\chemSub{2}NAs & 3.42 & 2.54 & 2.03 & 2.40 & 4.38 \\
\hline
\textit{α-}Ge\chemSub{2}NSb & 3.13 & 2.66 & 1.92 & 3.23 & 5.99 \\
\hline
\textit{β-}Ge\chemSub{2}NSb & 3.13 & 2.66 & 1.92 & 3.21 & 5.97 \\
\hline
\textit{α-}Ge\chemSub{2}NBi & 3.19 & 2.65 & 1.94 & 3.30 & 6.01 \\
\hline
\textit{β-}Ge\chemSub{2}NBi & 3.18 & 2.64 & 1.95 & 3.30 & 6.02 \\
\hline
\textit{α-}Ge\chemSub{2}PAs & 3.74 & 2.50 & 2.40 & 2.46 & 4.74 \\
\hline
\textit{β-}Ge\chemSub{2}PAs & 3.75 & 2.49 & 2.40 & 2.46 & 4.70 \\
\hline
\textit{α-}Ge\chemSub{2}PSb & 3.88 & 2.50 & 2.46 & 2.62 & 4.86 \\
\hline
\textit{β-}Ge\chemSub{2}PSb & 3.89 & 2.48 & 2.46 & 2.62 & 4.83 \\
\hline
\textit{α-}Ge\chemSub{2}PBi & 3.93 & 2.50 & 2.47 & 2.71 & 4.95 \\
\hline
\textit{β-}Ge\chemSub{2}PBi & 3.94 & 2.49 & 2.47 & 2.71 & 4.93 \\
\hline
\textit{α-}Ge\chemSub{2}AsSb & 3.97 & 2.50 & 2.54 & 2.64 & 4.92 \\
\hline
\textit{β-}Ge\chemSub{2}AsSb & 3.98 & 2.48 & 2.55 & 2.65 & 4.89 \\
\hline
\textit{α-}Ge\chemSub{2}AsBi & 4.04 & 2.49 & 2.57 & 2.72 & 4.97 \\
\hline
\textit{β-}Ge\chemSub{2}AsBi & 4.05 & 2.47 & 2.57 & 2.72 & 4.94 \\
\hline
\textit{α-}Ge\chemSub{2}SbBi & 4.19 & 2.49 & 2.72 & 2.76 & 5.06 \\
\hline
\textit{β-}Ge\chemSub{2}SbBi & 4.20 & 2.48 & 2.72 & 2.76 & 5.02 \\
\hline
\end{tabular}
\end{table}

\begin{table}[H]
\centering
\fontsize{9.4pt}{11.1pt}\selectfont
\setlength{\tabcolsep}{3pt}
\renewcommand{\arraystretch}{1.09}
\caption*{Table~S4. Structural parameters of Sn\chemSub{2}XY monolayers (Å).}
\setlength{\PreprintTableContentWidth}{\dimexpr\linewidth-12\tabcolsep-7\arrayrulewidth\relax}
\begin{tabular}{|>{\centering\arraybackslash}p{0.166827387\PreprintTableContentWidth}|>{\centering\arraybackslash}p{0.166345227\PreprintTableContentWidth}|>{\centering\arraybackslash}p{0.166586307\PreprintTableContentWidth}|>{\centering\arraybackslash}p{0.166586307\PreprintTableContentWidth}|>{\centering\arraybackslash}p{0.166827387\PreprintTableContentWidth}|>{\centering\arraybackslash}p{0.166827387\PreprintTableContentWidth}|}
\hline
Phase & \textit{a} & \textit{l}\chemSub{\textit{Sn-Sn}} & \textit{l}\chemSub{\textit{Sn-X}} & \textit{l}\chemSub{\textit{Sn-Y}} & \textit{δ} \\
\hline
\textit{α-}Sn\chemSub{2}NP & 3.67 & 2.93 & 2.18 & 2.49 & 4.76 \\
\hline
\textit{β-}Sn\chemSub{2}NP & 3.70 & 2.92 & 2.19 & 2.49 & 4.66 \\
\hline
\textit{α-}Sn\chemSub{2}NAs & 3.67 & 2.96 & 2.18 & 2.61 & 5.01 \\
\hline
\textit{β-}Sn\chemSub{2}NAs & 3.69 & 2.94 & 2.19 & 2.60 & 4.93 \\
\hline
\textit{α-}Sn\chemSub{2}NSb & 3.43 & 3.09 & 2.10 & 3.21 & 6.33 \\
\hline
\textit{β-}Sn\chemSub{2}NSb & 3.40 & 3.09 & 2.10 & 3.27 & 6.44 \\
\hline
\textit{α-}Sn\chemSub{2}NBi & 3.44 & 3.08 & 2.11 & 3.38 & 6.53 \\
\hline
\textit{β-}Sn\chemSub{2}NBi & 3.43 & 3.07 & 2.11 & 3.39 & 6.54 \\
\hline
\textit{α-}Sn\chemSub{2}PAs & 4.02 & 2.88 & 2.58 & 2.65 & 5.29 \\
\hline
\textit{β-}Sn\chemSub{2}PAs & 4.03 & 2.87 & 2.59 & 2.65 & 5.27 \\
\hline
\textit{α-}Sn\chemSub{2}PSb & 4.16 & 2.88 & 2.63 & 2.81 & 5.42 \\
\hline
\textit{β-}Sn\chemSub{2}PSb & 4.17 & 2.87 & 2.63 & 2.81 & 5.40 \\
\hline
\textit{α-}Sn\chemSub{2}PBi & 4.20 & 2.88 & 2.64 & 2.89 & 5.50 \\
\hline
\textit{β-}Sn\chemSub{2}PBi & 4.21 & 2.86 & 2.65 & 2.89 & 5.46 \\
\hline
\textit{α-}Sn\chemSub{2}AsSb & 4.23 & 2.87 & 2.72 & 2.83 & 5.48 \\
\hline
\textit{β-}Sn\chemSub{2}AsSb & 4.24 & 2.86 & 2.72 & 2.83 & 5.46 \\
\hline
\textit{α-}Sn\chemSub{2}AsBi & 4.23 & 2.87 & 2.72 & 2.83 & 5.48 \\
\hline
\textit{β-}Sn\chemSub{2}AsBi & 4.30 & 2.86 & 2.74 & 2.90 & 5.51 \\
\hline
\textit{α-}Sn\chemSub{2}SbBi & 3.41 & 3.22 & 3.19 & 3.35 & 8.45 \\
\hline
\textit{β-}Sn\chemSub{2}SbBi & 3.41 & 3.28 & 3.20 & 3.36 & 8.53 \\
\hline
\end{tabular}
\end{table}

\begin{table}[H]
\centering
\fontsize{9.4pt}{11.1pt}\selectfont
\setlength{\tabcolsep}{3pt}
\renewcommand{\arraystretch}{1.09}
\caption*{Table~S5. Structural parameters of Pb\chemSub{2}XY monolayers (Å).}
\setlength{\PreprintTableContentWidth}{\dimexpr\linewidth-12\tabcolsep-7\arrayrulewidth\relax}
\begin{tabular}{|>{\centering\arraybackslash}p{0.166827387\PreprintTableContentWidth}|>{\centering\arraybackslash}p{0.166345227\PreprintTableContentWidth}|>{\centering\arraybackslash}p{0.166586307\PreprintTableContentWidth}|>{\centering\arraybackslash}p{0.166586307\PreprintTableContentWidth}|>{\centering\arraybackslash}p{0.166827387\PreprintTableContentWidth}|>{\centering\arraybackslash}p{0.166827387\PreprintTableContentWidth}|}
\hline
Phase & \textit{a} & \textit{l}\chemSub{\textit{Pb-Pb}} & \textit{l}\chemSub{\textit{Pb-X}} & \textit{l}\chemSub{\textit{Pb-Y}} & \textit{δ} \\
\hline
α-Pb\chemSub{2}NP & 3.90 & 3.15 & 2.31 & 2.60 & 4.96 \\
\hline
β-Pb\chemSub{2}NP & 3.94 & 3.14 & 2.31 & 2.61 & 4.80 \\
\hline
α-Pb\chemSub{2}NAs & 3.85 & 3.20 & 2.29 & 2.76 & 5.41 \\
\hline
β-Pb\chemSub{2}NAs & 3.84 & 3.20 & 2.28 & 2.76 & 5.40 \\
\hline
α-Pb\chemSub{2}NSb & 3.61 & 3.38 & 2.24 & 3.20 & 6.65 \\
\hline
β-Pb\chemSub{2}NSb & 3.60 & 3.36 & 2.24 & 3.22 & 6.66 \\
\hline
α-Pb\chemSub{2}NBi & 3.62 & 3.34 & 2.24 & 3.33 & 6.75 \\
\hline
β-Pb\chemSub{2}NBi & 3.61 & 3.32 & 2.24 & 3.35 & 6.78 \\
\hline
α-Pb\chemSub{2}PAs & 4.18 & 3.05 & 2.69 & 2.75 & 5.55 \\
\hline
β-Pb\chemSub{2}PAs & 4.19 & 3.05 & 2.69 & 2.75 & 5.54 \\
\hline
α-Pb\chemSub{2}PSb & 4.28 & 3.07 & 2.72 & 2.92 & 5.76 \\
\hline
β-Pb\chemSub{2}PSb & 4.23 & 3.11 & 2.71 & 2.94 & 5.93 \\
\hline
α-Pb\chemSub{2}PBi & 4.08 & 3.31 & 2.66 & 3.12 & 6.60 \\
\hline
β-Pb\chemSub{2}PBi & 4.04 & 3.34 & 2.65 & 3.16 & 6.72 \\
\hline
α-Pb\chemSub{2}AsSb & 4.37 & 3.04 & 2.81 & 2.92 & 5.75 \\
\hline
β-Pb\chemSub{2}AsSb & 4.37 & 3.04 & 2.81 & 2.93 & 5.76 \\
\hline
α-Pb\chemSub{2}AsBi & 4.33 & 3.09 & 2.80 & 3.02 & 6.04 \\
\hline
β-Pb\chemSub{2}AsBi & 4.21 & 3.22 & 2.76 & 3.09 & 6.44 \\
\hline
α-Pb\chemSub{2}SbBi & 4.57 & 3.03 & 2.97 & 3.02 & 5.86 \\
\hline
β-Pb\chemSub{2}SbBi & 4.57 & 3.03 & 2.97 & 3.02 & 5.87 \\
\hline
\end{tabular}
\end{table}

\smsection{III. Projected phonon densities of states and harmonic dispersions}

\begin{figure}[H]
\centering
\panel{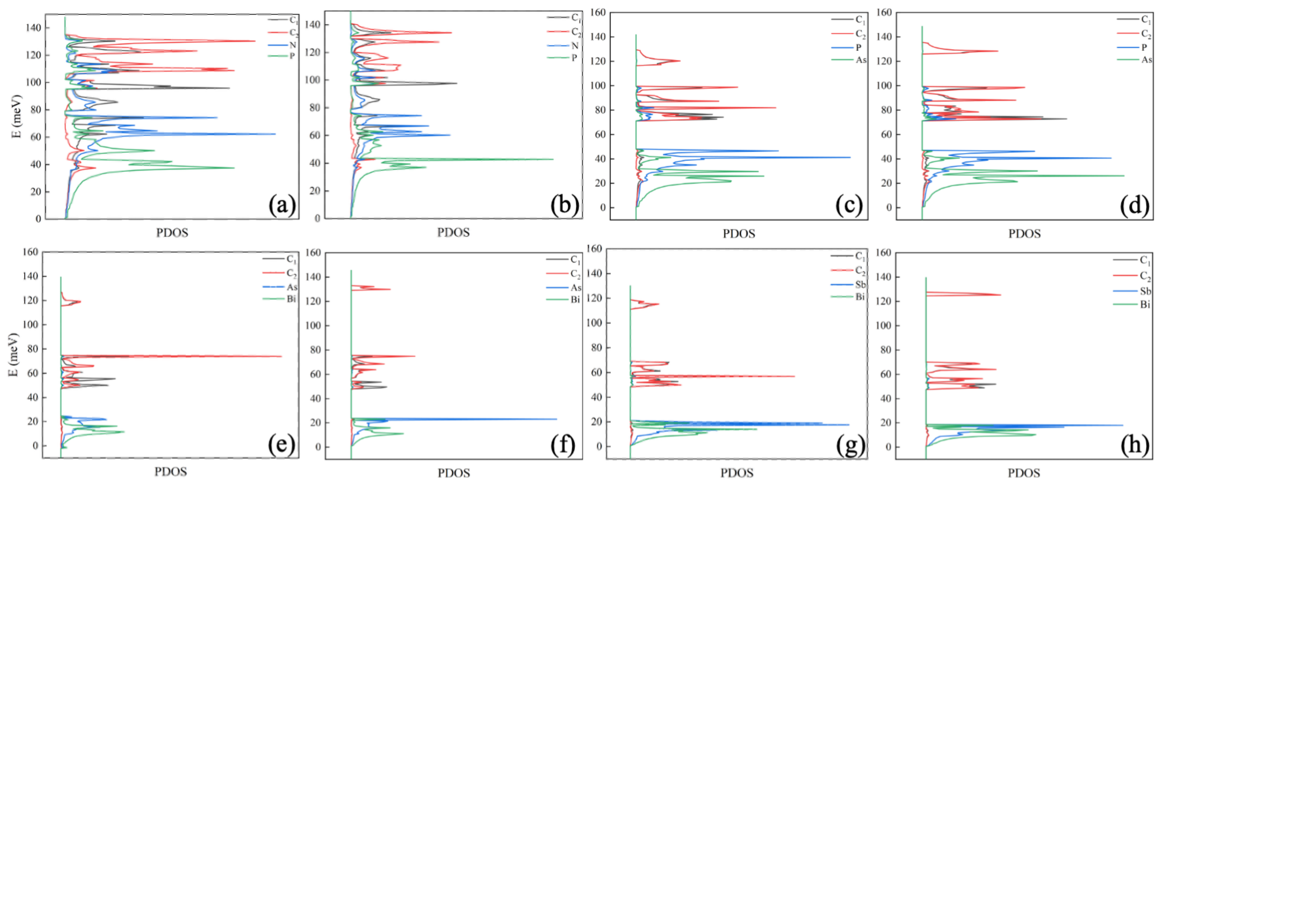}{0.94\linewidth}{60mm}{0.00000000}{0.46608000}{0.09830000}{0.00000000}
\caption*{Figure S1. Atom-projected harmonic phonon densities of states for (a,b) C\chemSub{2}NP, (c,d) C\chemSub{2}PAs, (e,f) C\chemSub{2}AsBi and (g,h) C\chemSub{2}SbBi. Each pair shows α followed by β. In C\chemSub{2}XY, C\chemSub{1} (black) faces X and C\chemSub{2} (red) faces Y. For C\chemSub{2}NP, C\chemSub{1} and C\chemSub{2} correspond to the N-facing and P-facing carbon sites in Fig.~3, respectively.}
\end{figure}

Figure S1 includes contributions from wave vectors throughout the Brillouin zone. At Γ, the two carbon sites in C\chemSub{2}NP account for 91.689\% (α) and 93.213\% (β) of the squared norm of the mass-weighted eigenvector of the highest optical mode. Their combined weights in the next lower mode are 60.990\% (α) and 61.755\% (β). Figure 3 resolves the individual site contributions to these two modes in Fig.~S2.

\begin{figure}[H]
\centering
\includegraphics[width=0.475\linewidth,height=49mm,keepaspectratio]{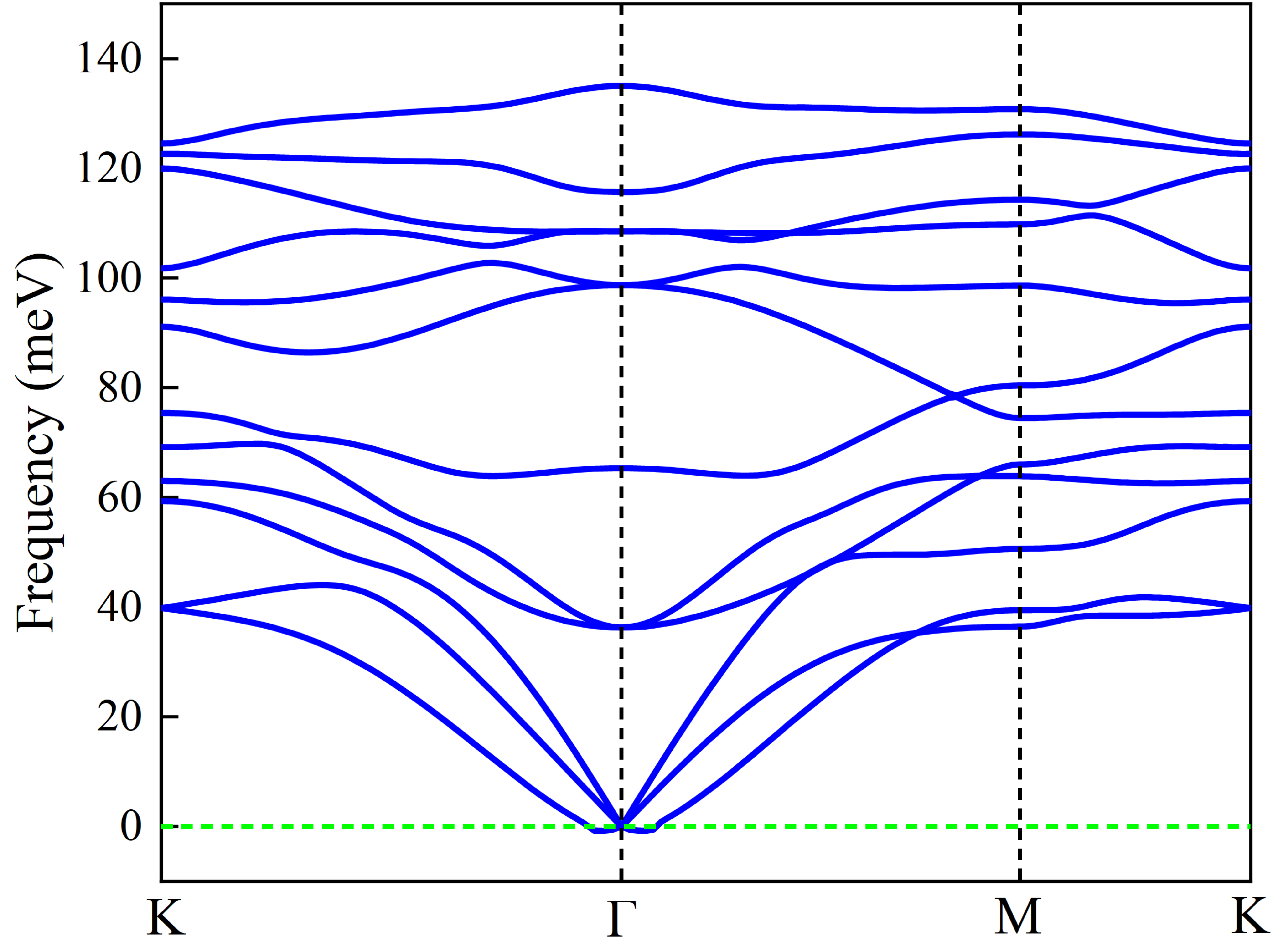}\hspace{0.015\linewidth}\includegraphics[width=0.475\linewidth,height=49mm,keepaspectratio]{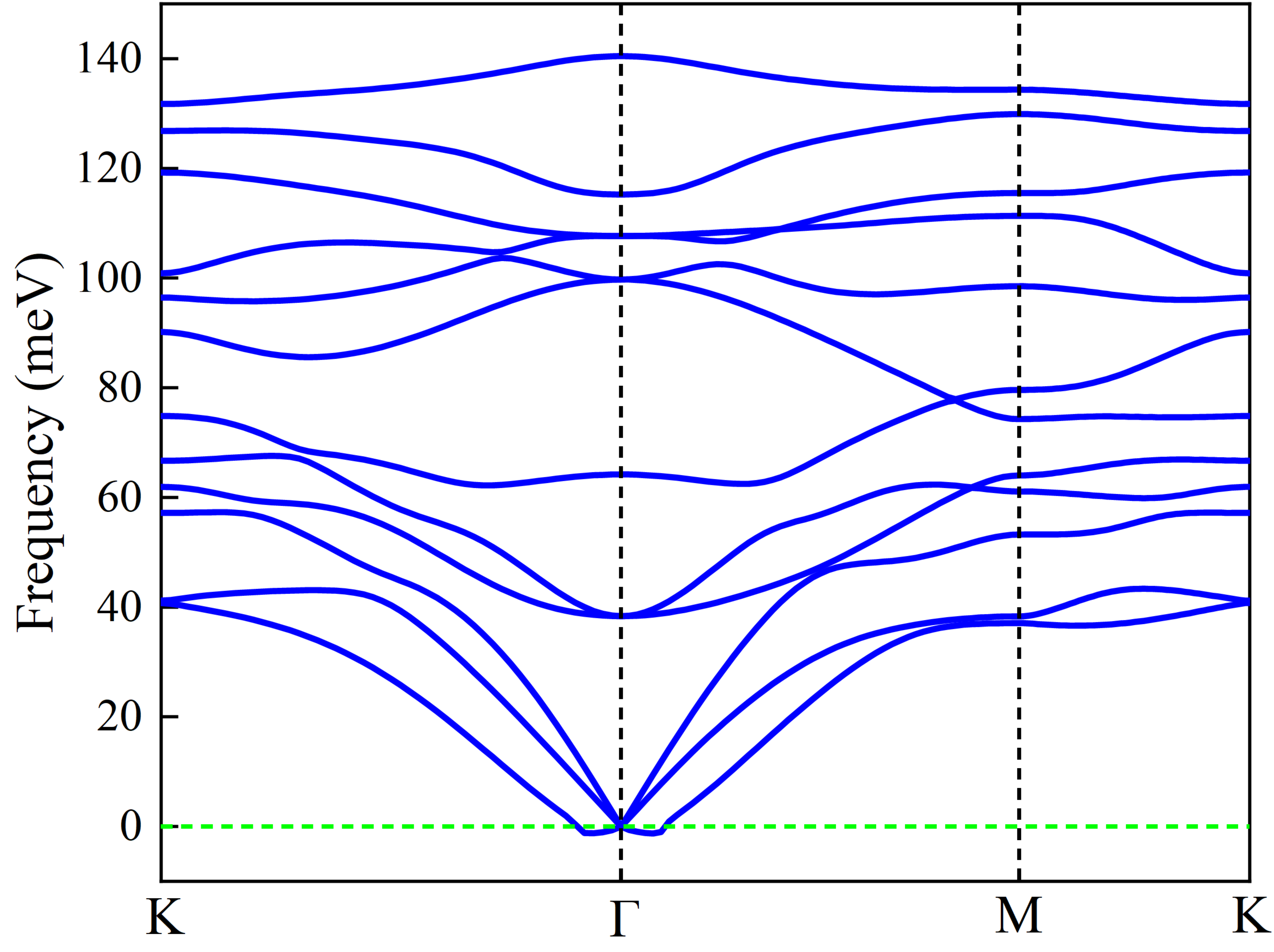}
\caption*{Figure S2. Harmonic phonon dispersions of α-C\chemSub{2}NP (left) and β-C\chemSub{2}NP (right).}
\end{figure}

\begin{figure}[H]
\centering
\includegraphics[width=0.475\linewidth,height=49mm,keepaspectratio]{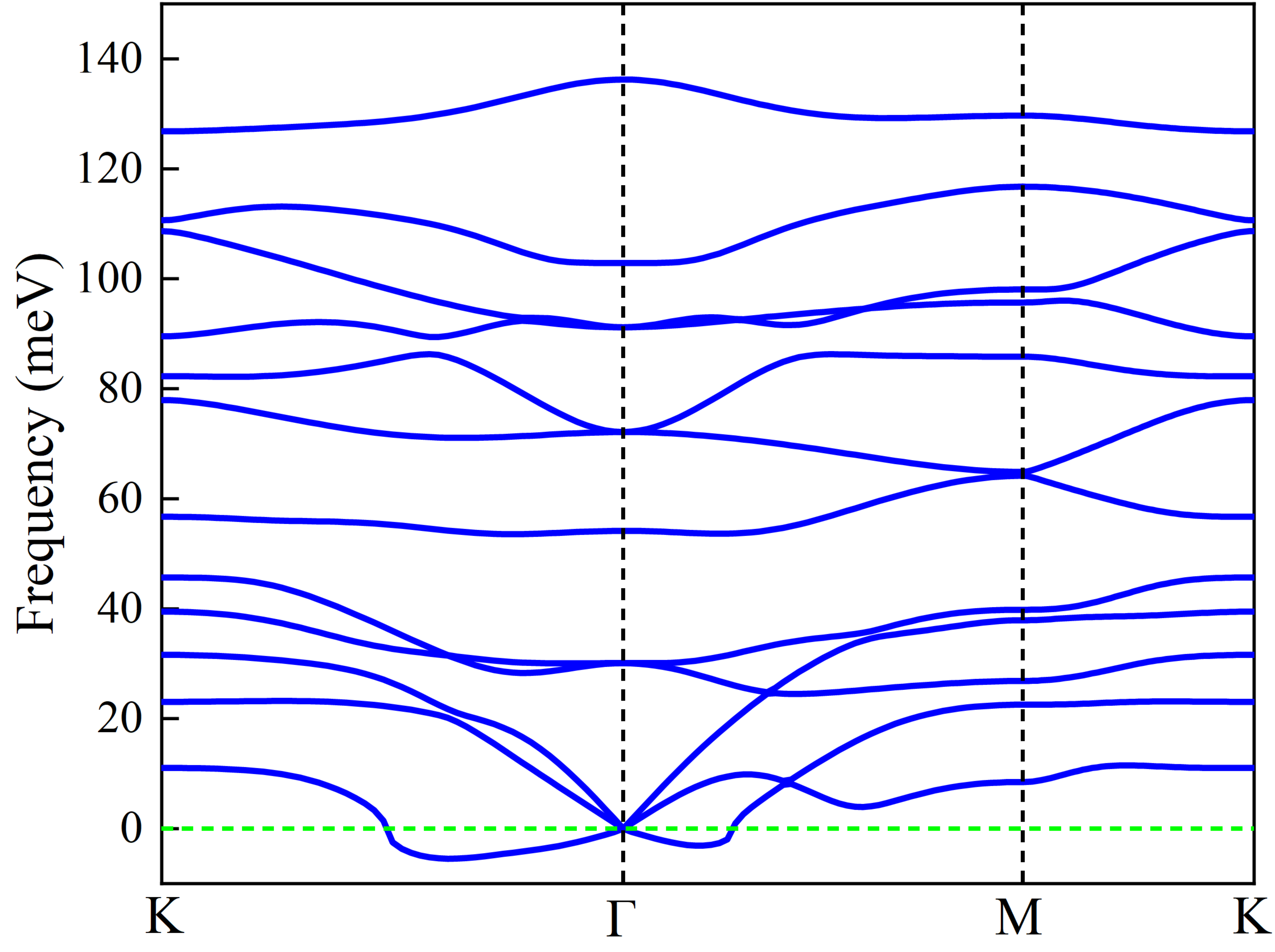}\hspace{0.015\linewidth}\includegraphics[width=0.475\linewidth,height=49mm,keepaspectratio]{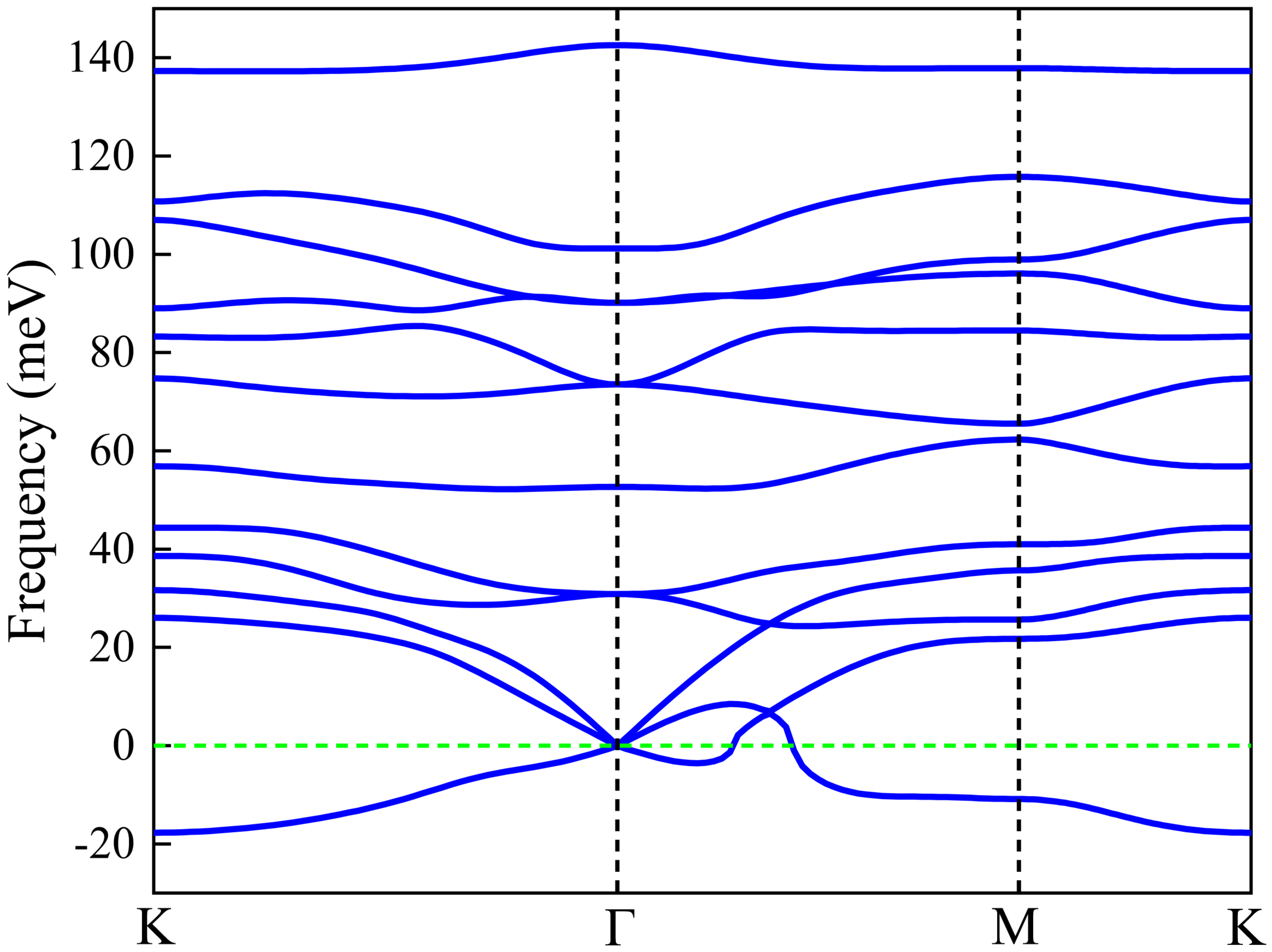}
\caption*{Figure S3. Harmonic phonon dispersions of α-C\chemSub{2}NAs (left) and β-C\chemSub{2}NAs (right).}
\end{figure}

\clearpage
\begin{figure}[H]
\centering
\includegraphics[width=0.475\linewidth,height=54mm,keepaspectratio]{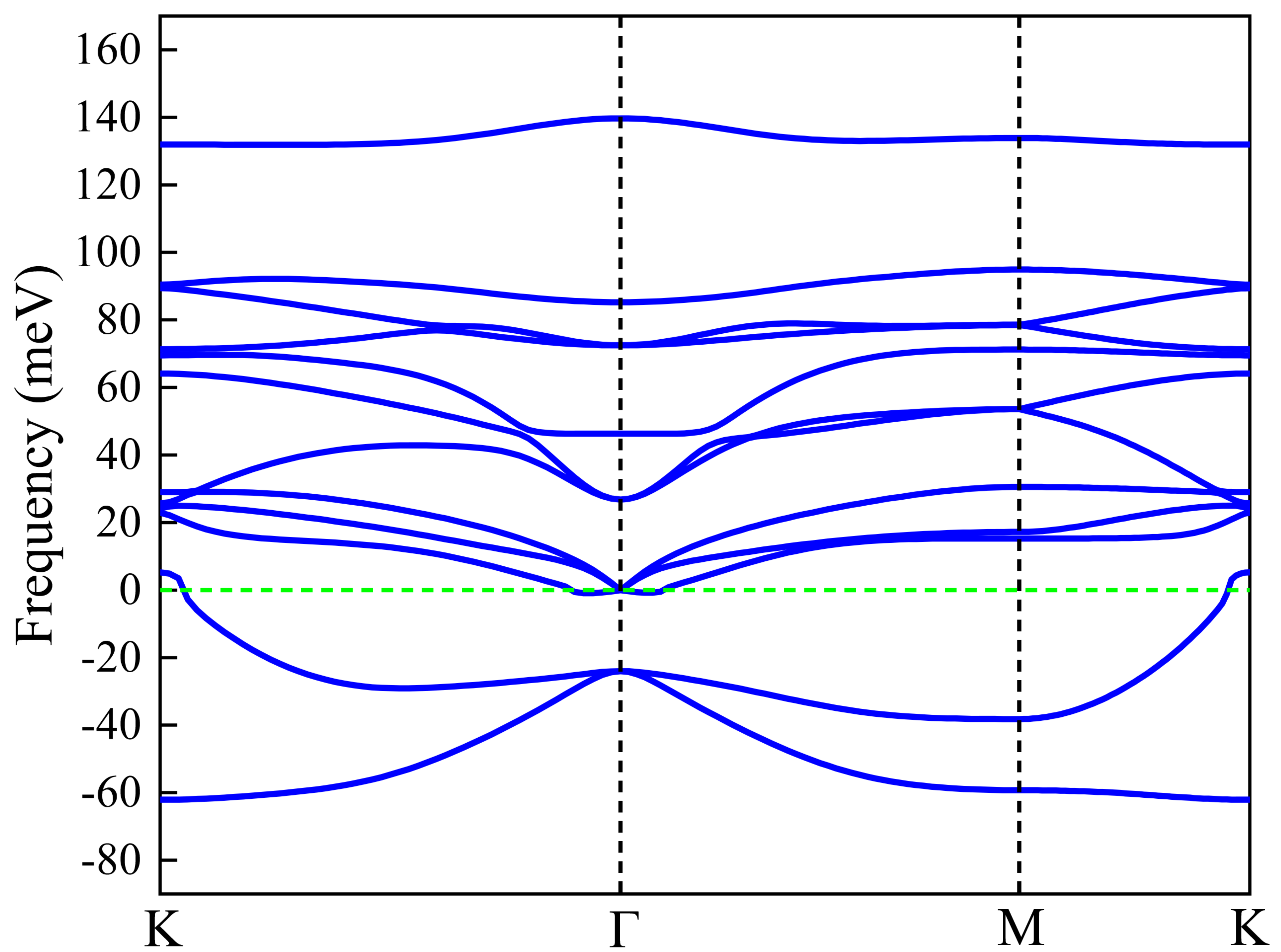}\hspace{0.015\linewidth}\includegraphics[width=0.475\linewidth,height=54mm,keepaspectratio]{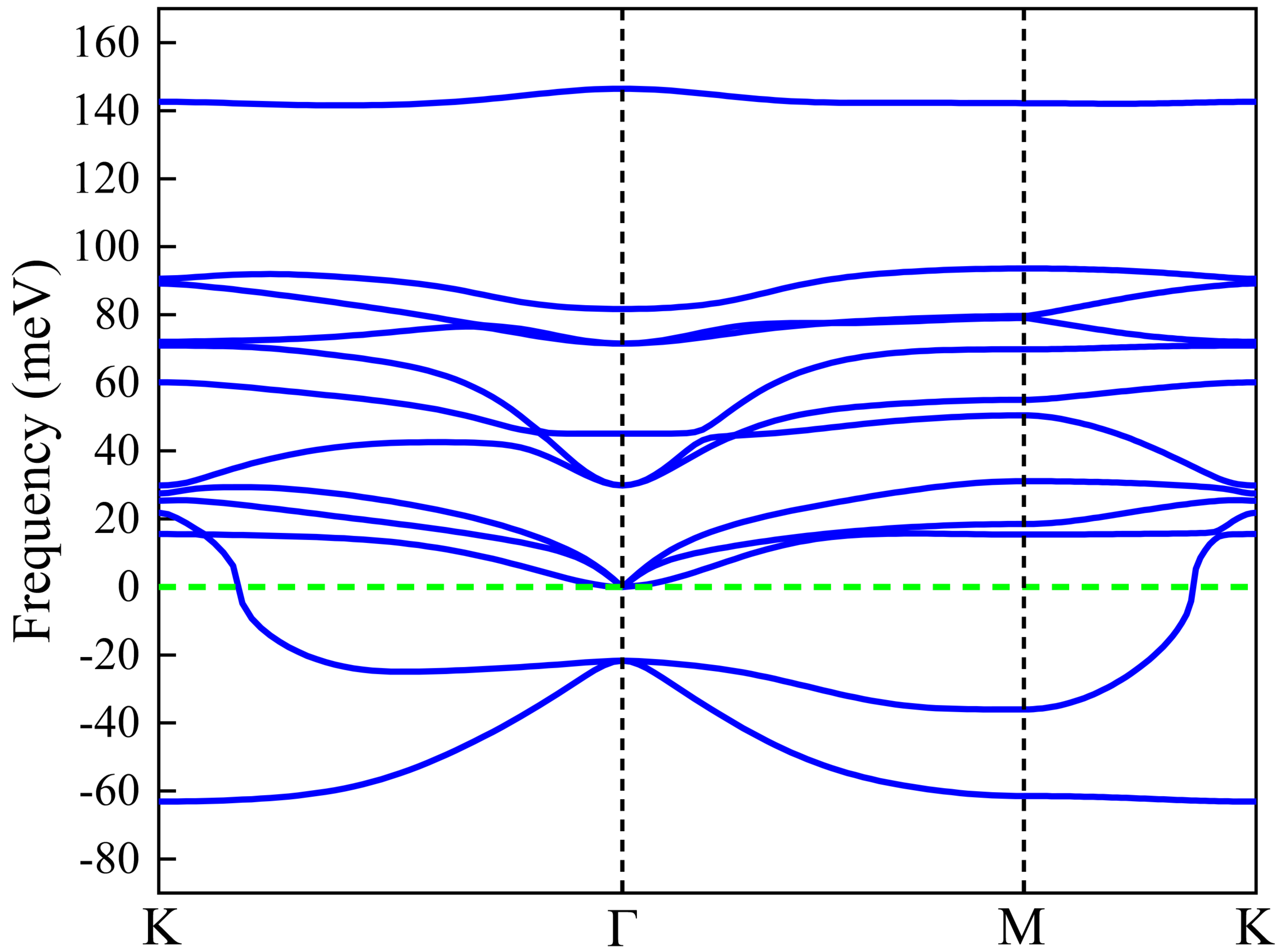}
\caption*{Figure S4. Harmonic phonon dispersions of α-C\chemSub{2}NSb (left) and β-C\chemSub{2}NSb (right).}
\end{figure}

\vfill
\begin{figure}[H]
\centering
\includegraphics[width=0.475\linewidth,height=54mm,keepaspectratio]{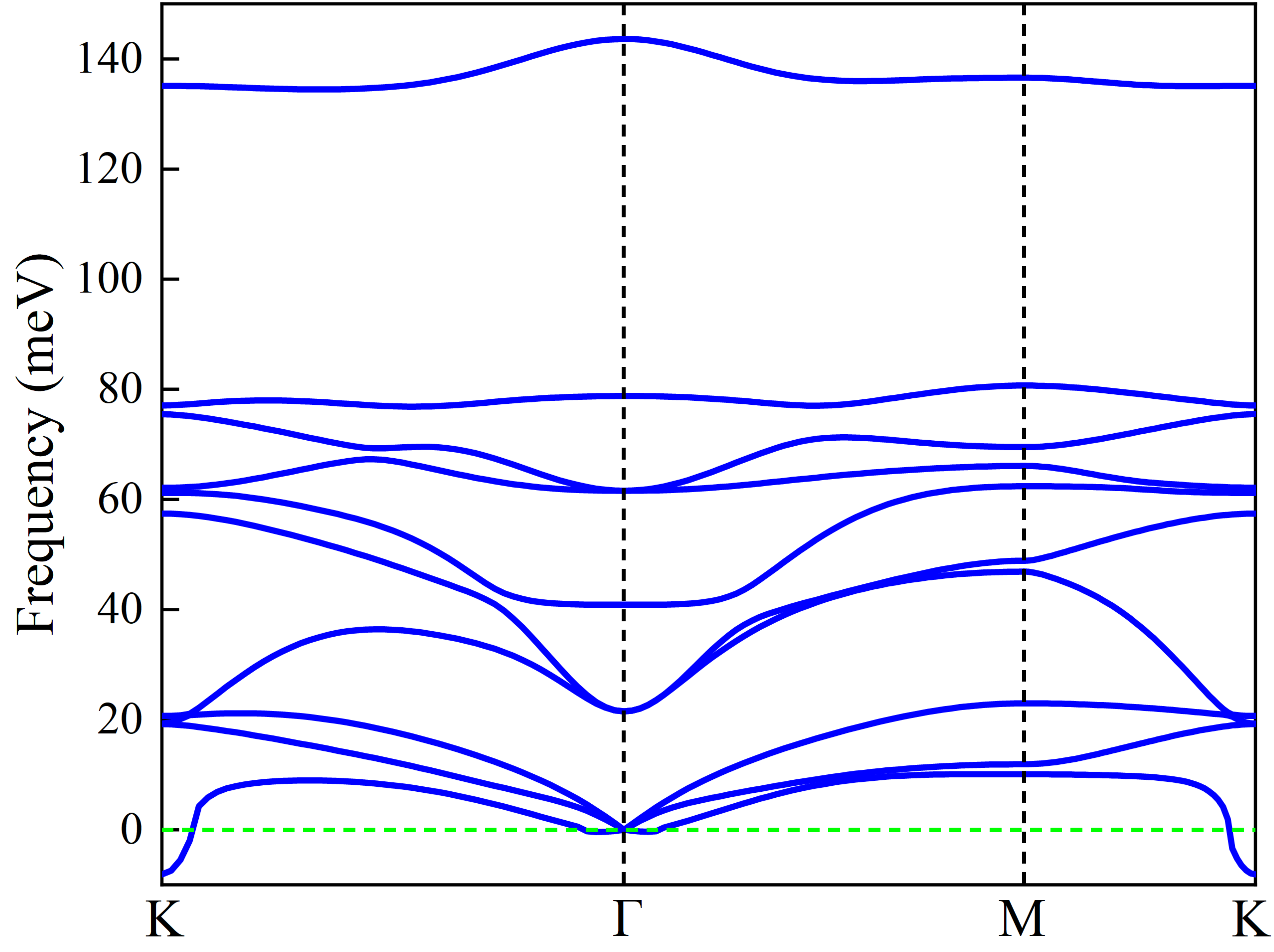}\hspace{0.015\linewidth}\includegraphics[width=0.475\linewidth,height=54mm,keepaspectratio]{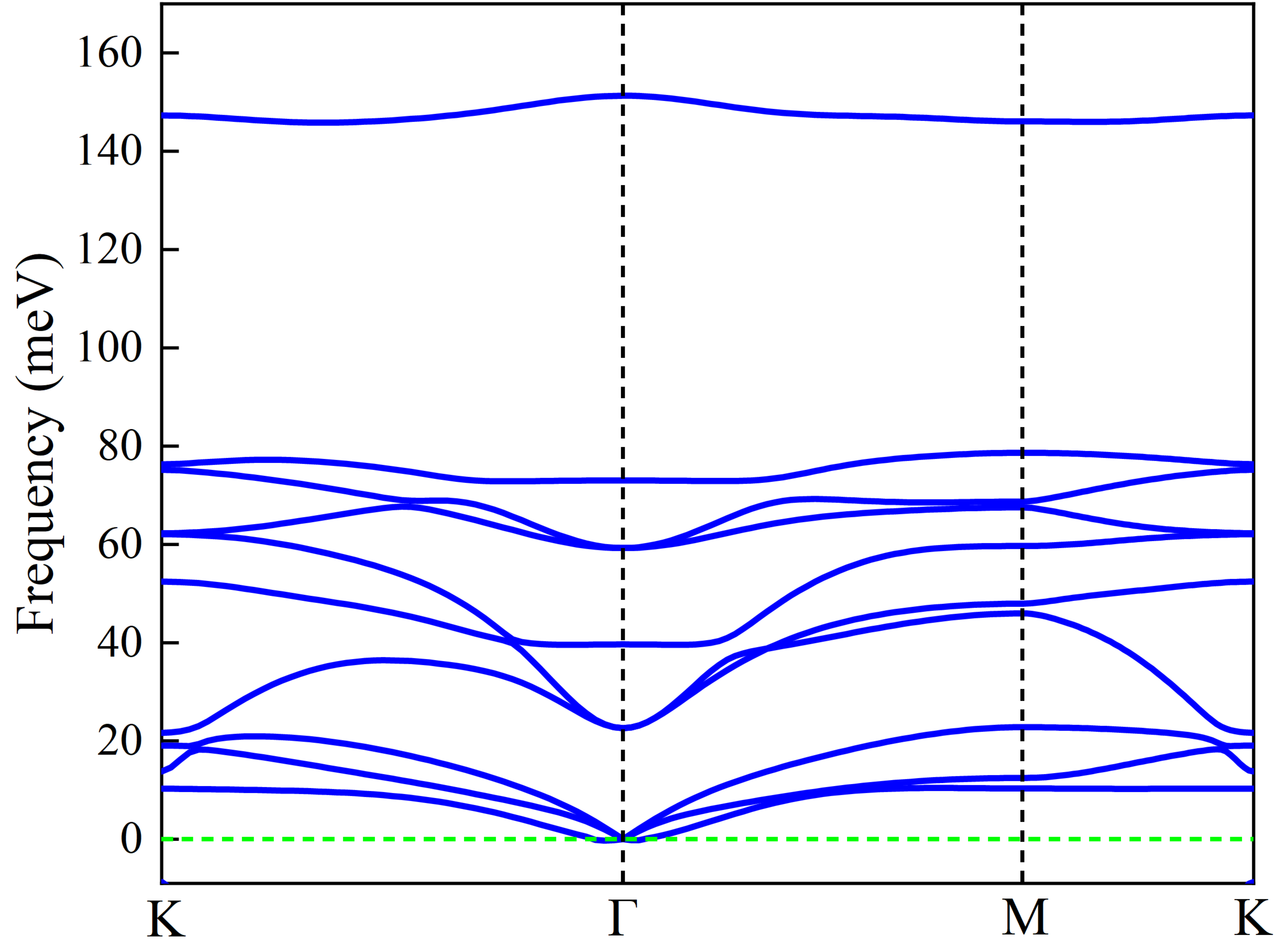}
\caption*{Figure S5. Harmonic phonon dispersions of α-C\chemSub{2}NBi (left) and β-C\chemSub{2}NBi (right).}
\end{figure}

\vfill
\begin{figure}[H]
\centering
\includegraphics[width=0.475\linewidth,height=54mm,keepaspectratio]{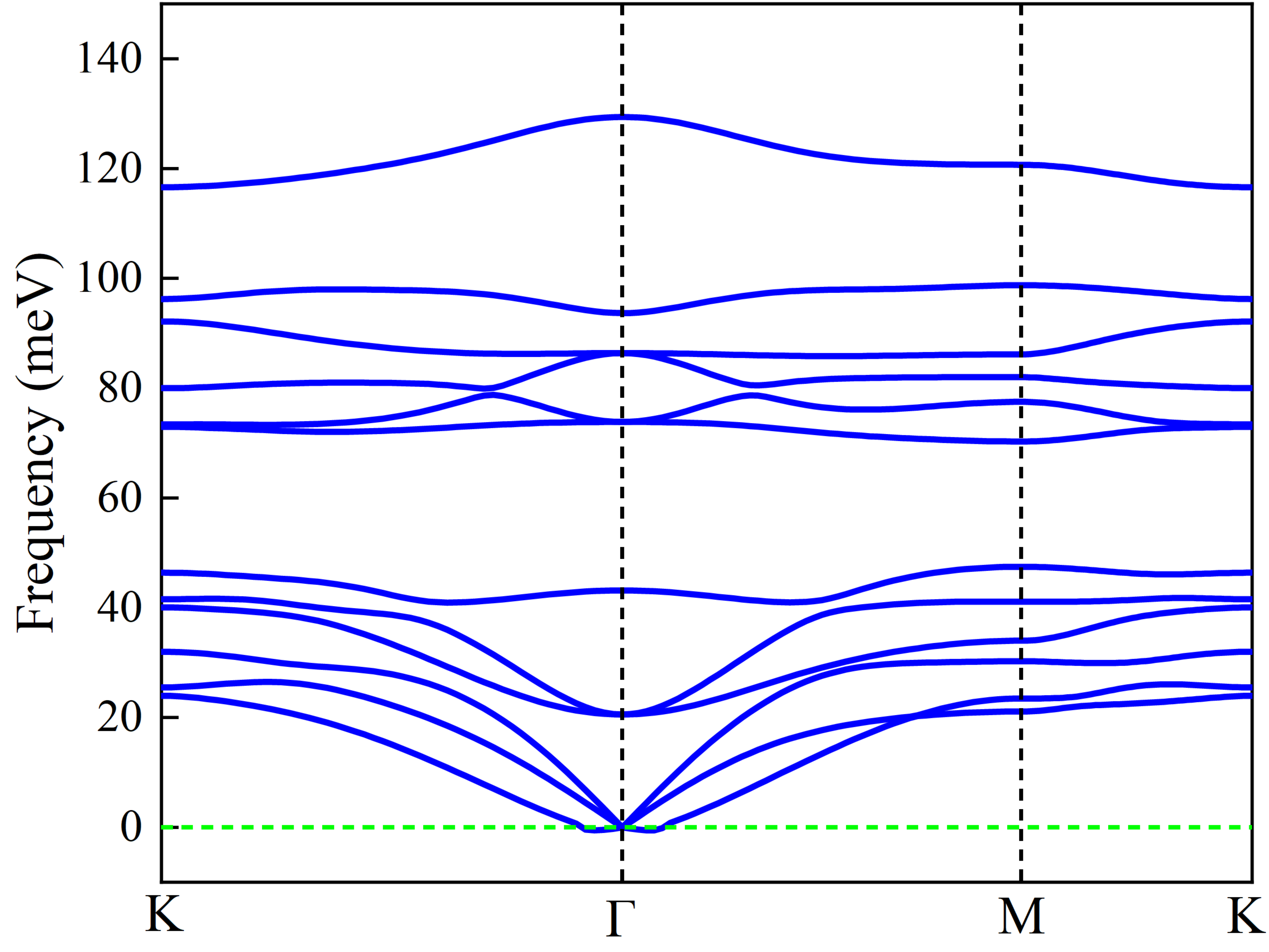}\hspace{0.015\linewidth}\includegraphics[width=0.475\linewidth,height=54mm,keepaspectratio]{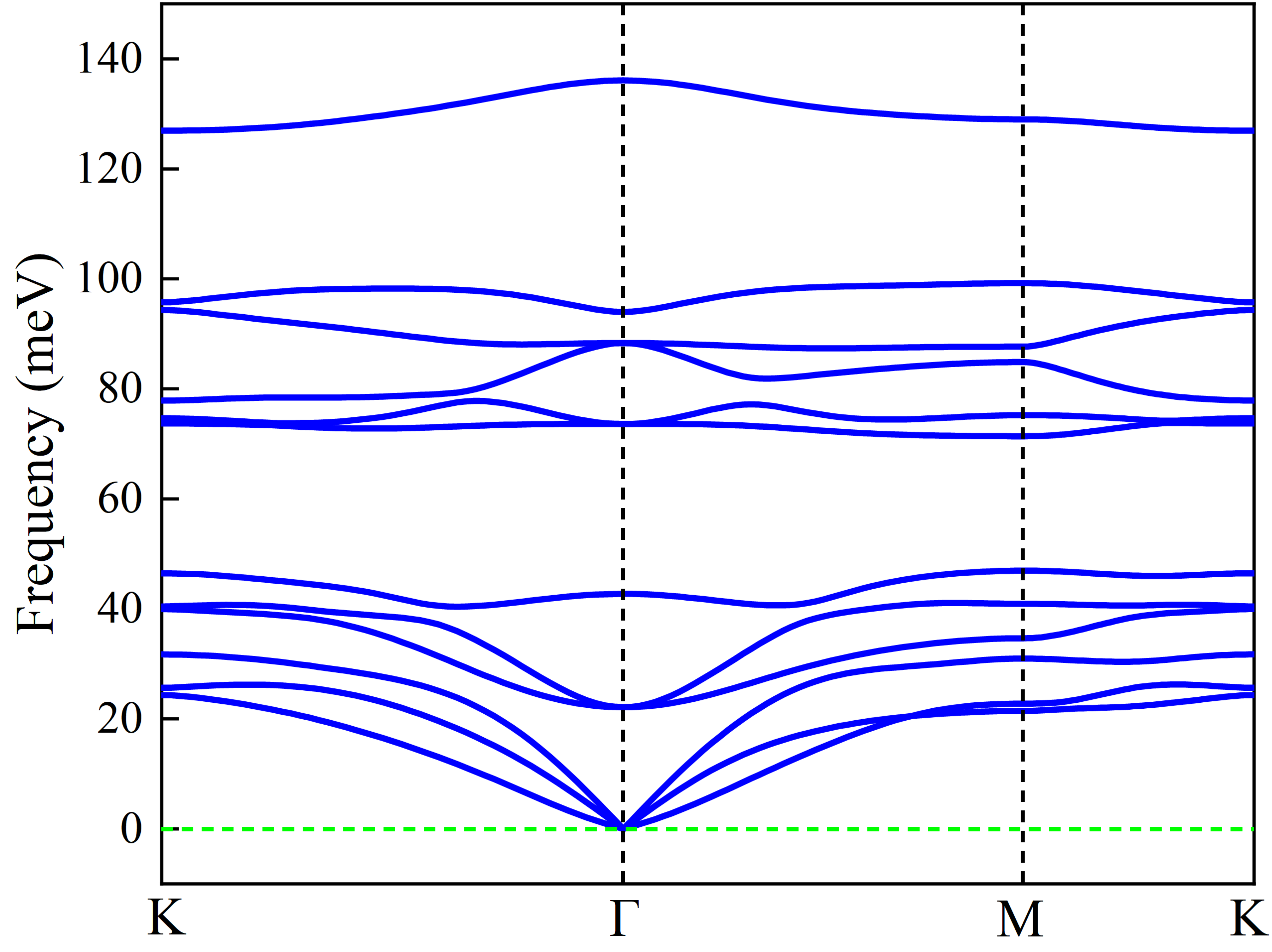}
\caption*{Figure S6. Harmonic phonon dispersions of α-C\chemSub{2}PAs (left) and β-C\chemSub{2}PAs (right).}
\end{figure}

\clearpage
\begin{figure}[H]
\centering
\includegraphics[width=0.475\linewidth,height=54mm,keepaspectratio]{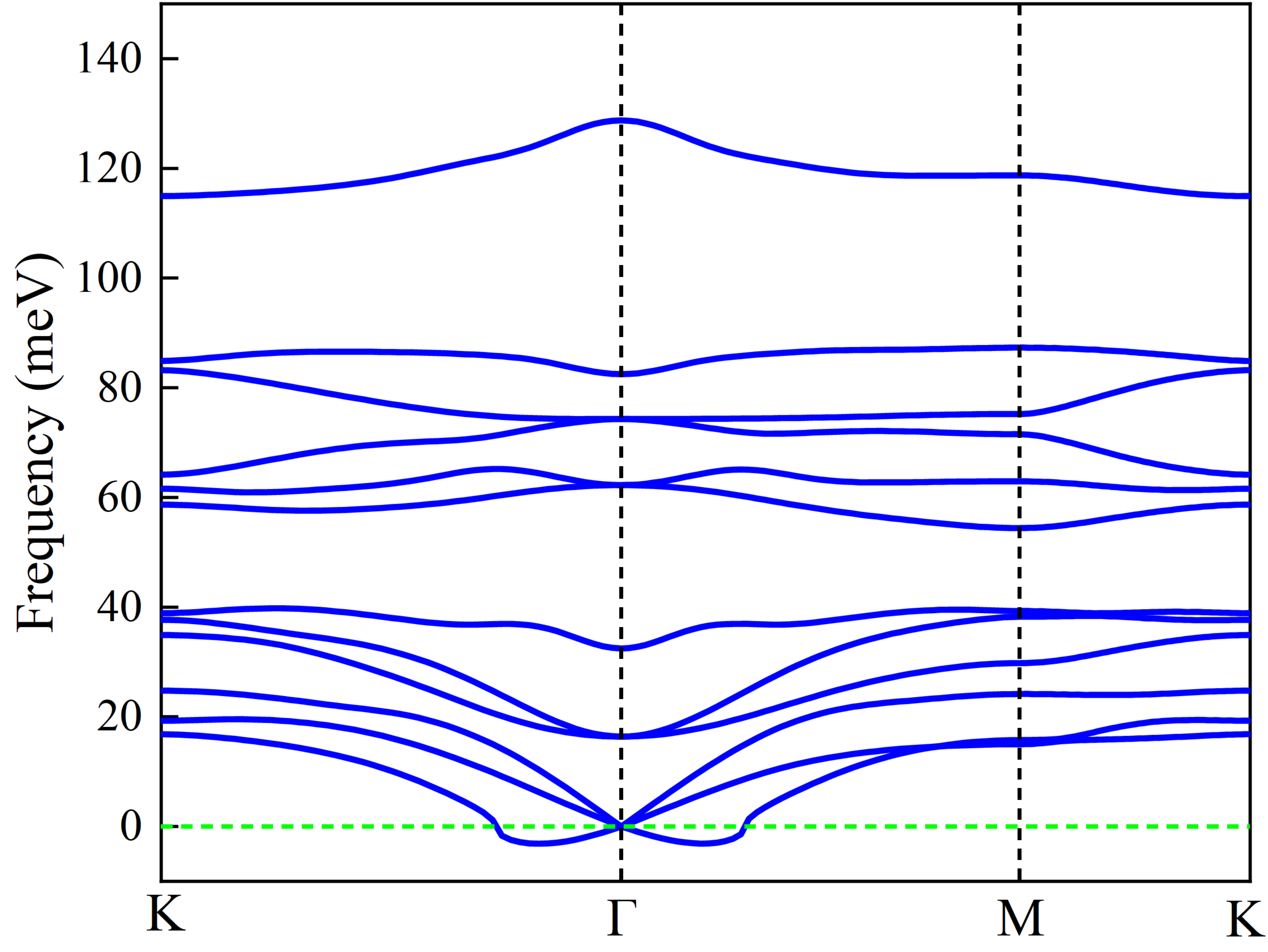}\hspace{0.015\linewidth}\includegraphics[width=0.475\linewidth,height=54mm,keepaspectratio]{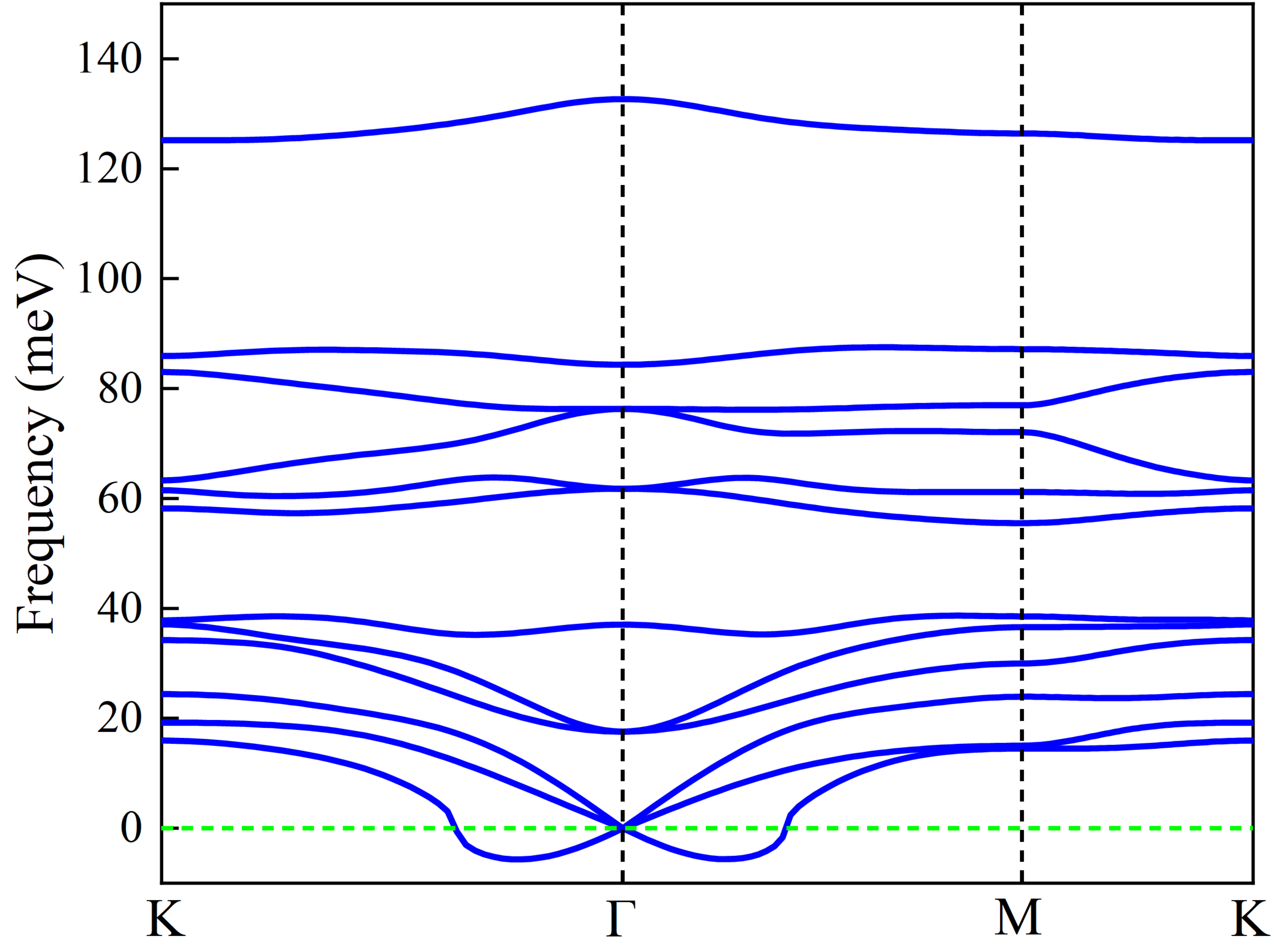}
\caption*{Figure S7. Harmonic phonon dispersions of α-C\chemSub{2}PSb (left) and β-C\chemSub{2}PSb (right).}
\end{figure}

\vfill
\begin{figure}[H]
\centering
\includegraphics[width=0.475\linewidth,height=54mm,keepaspectratio]{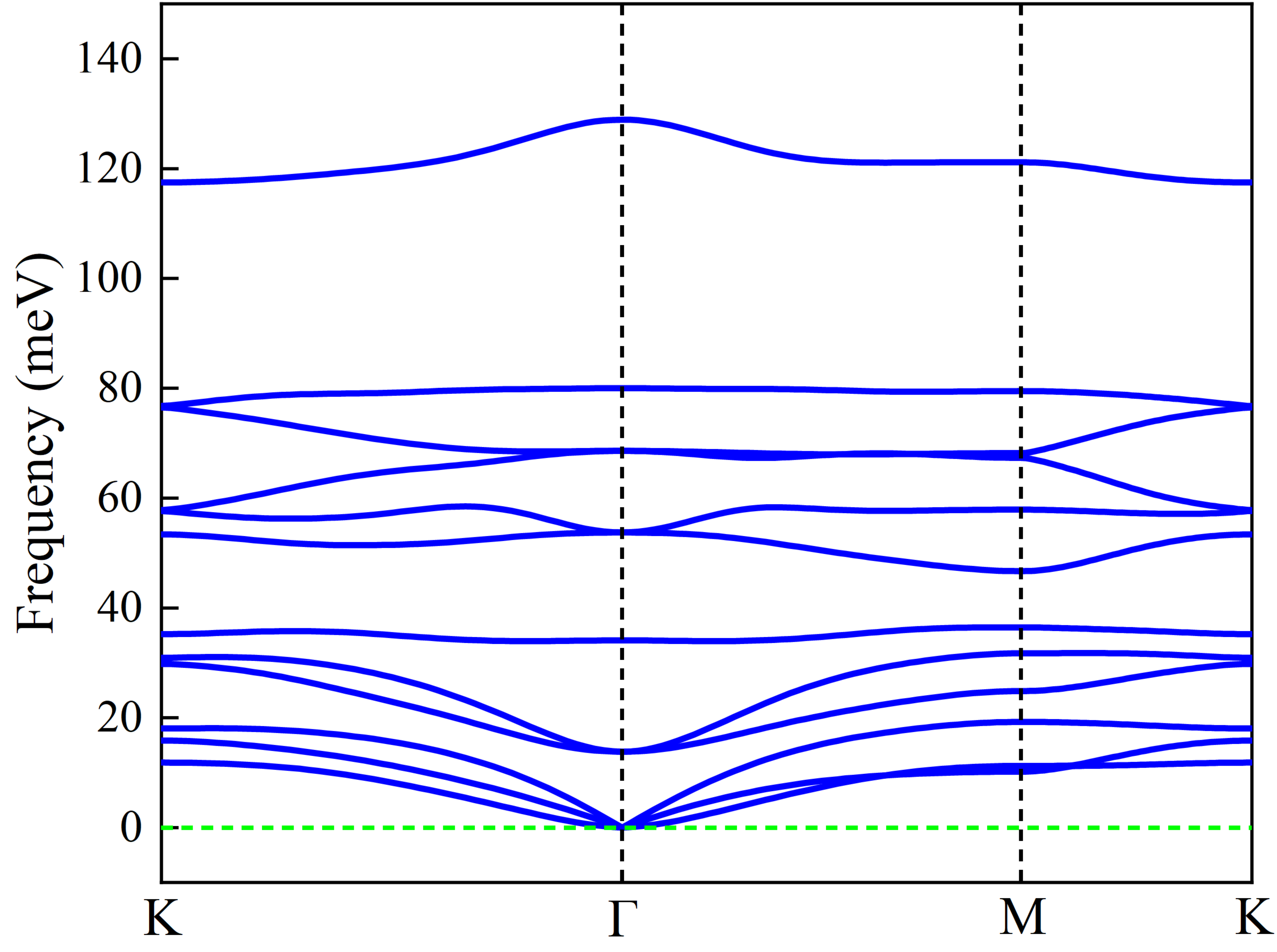}\hspace{0.015\linewidth}\includegraphics[width=0.475\linewidth,height=54mm,keepaspectratio]{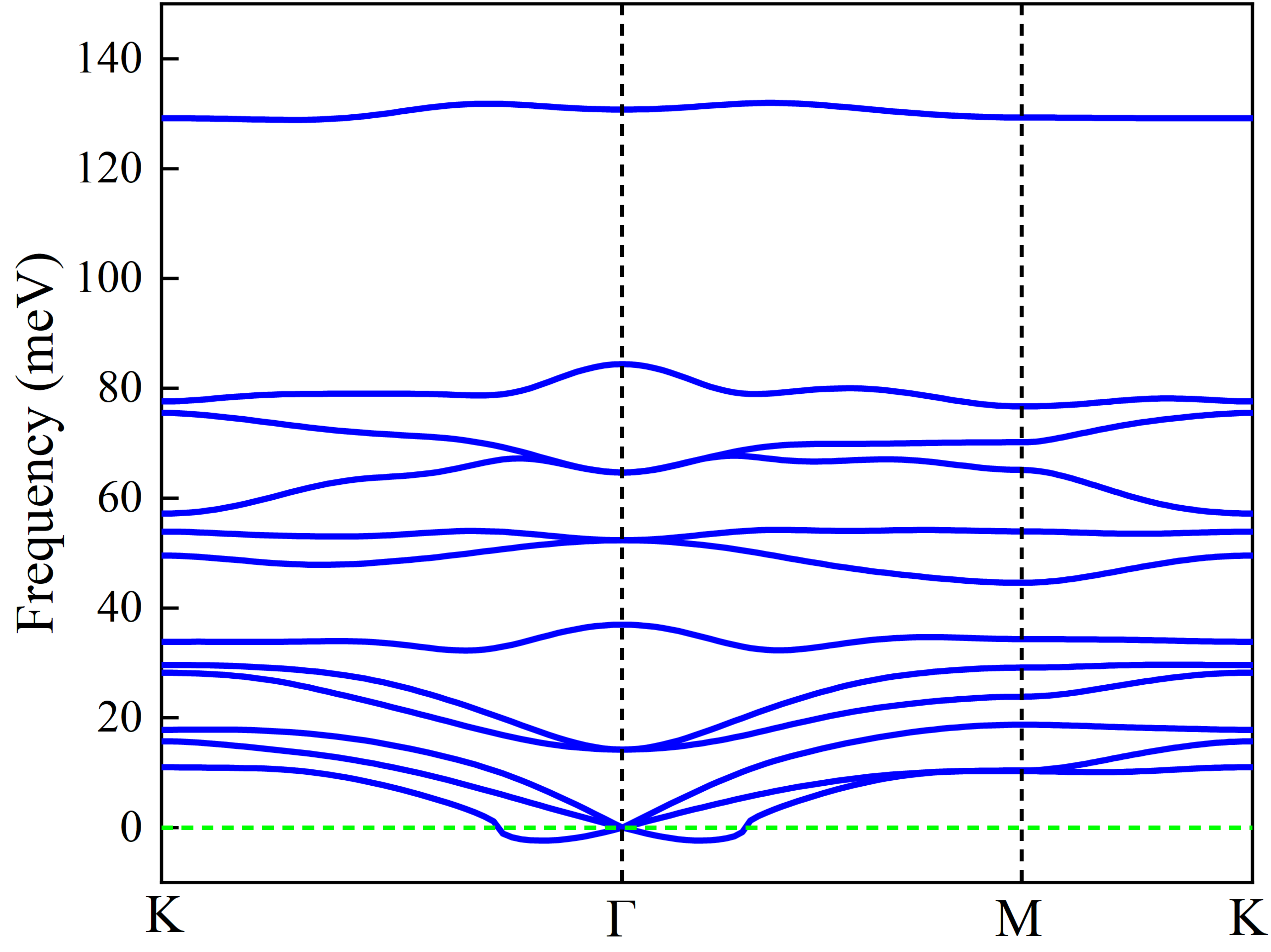}
\caption*{Figure S8. Harmonic phonon dispersions of α-C\chemSub{2}PBi (left) and β-C\chemSub{2}PBi (right).}
\end{figure}

\vfill
\begin{figure}[H]
\centering
\includegraphics[width=0.475\linewidth,height=54mm,keepaspectratio]{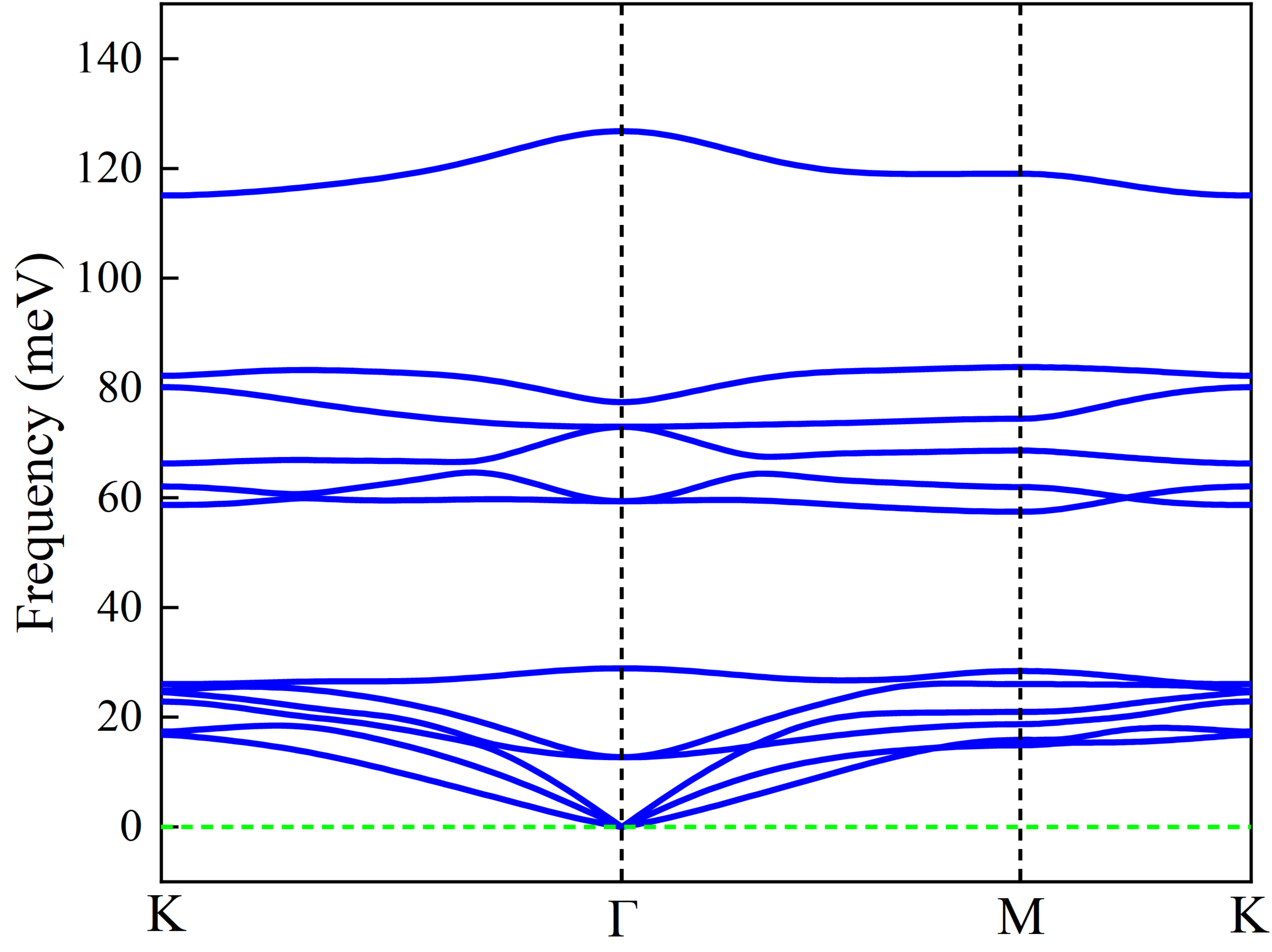}\hspace{0.015\linewidth}\includegraphics[width=0.475\linewidth,height=54mm,keepaspectratio]{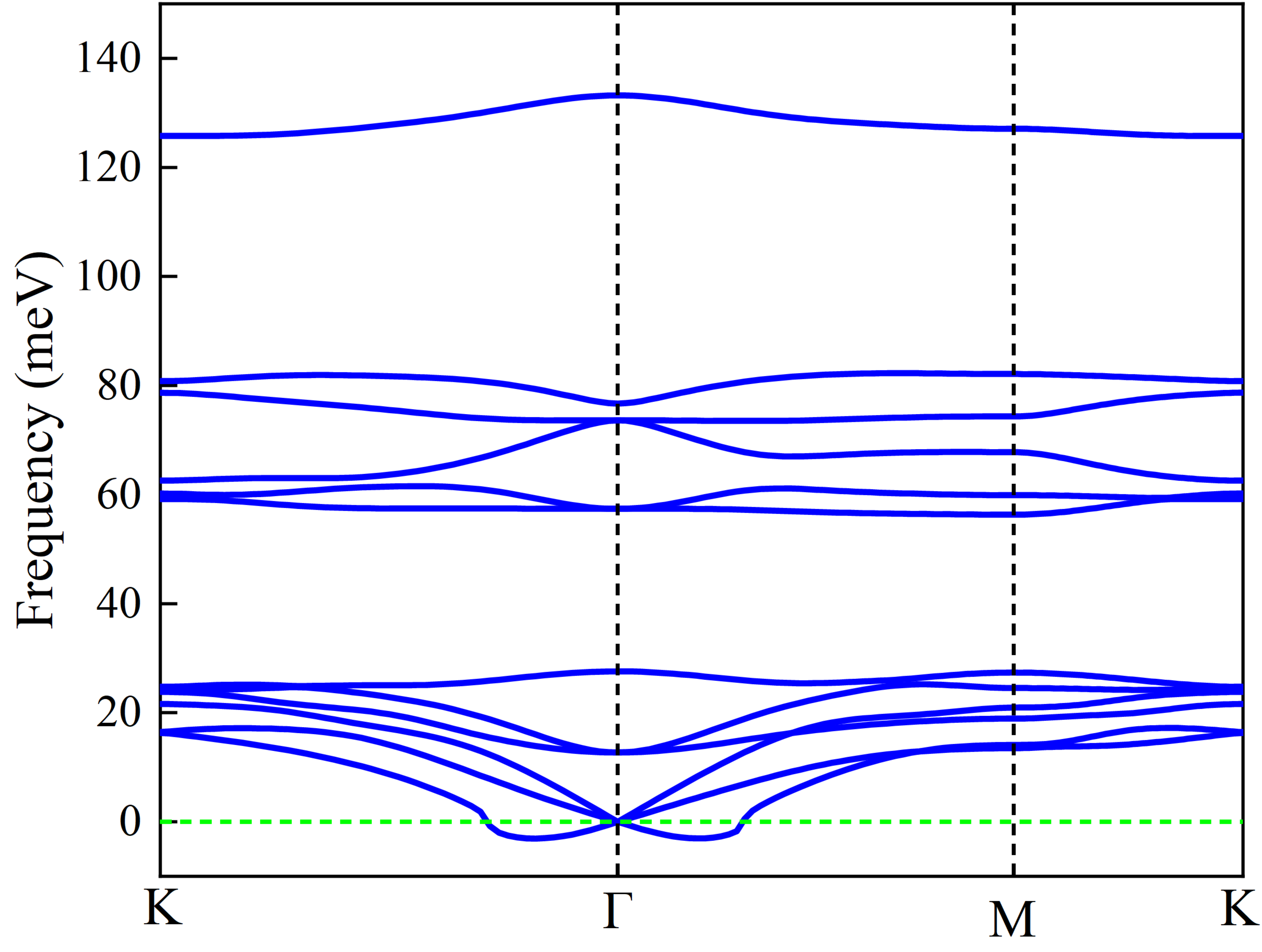}
\caption*{Figure S9. Harmonic phonon dispersions of α-C\chemSub{2}AsSb (left) and β-C\chemSub{2}AsSb (right).}
\end{figure}

\clearpage
\begin{figure}[H]
\centering
\includegraphics[width=0.475\linewidth,height=54mm,keepaspectratio]{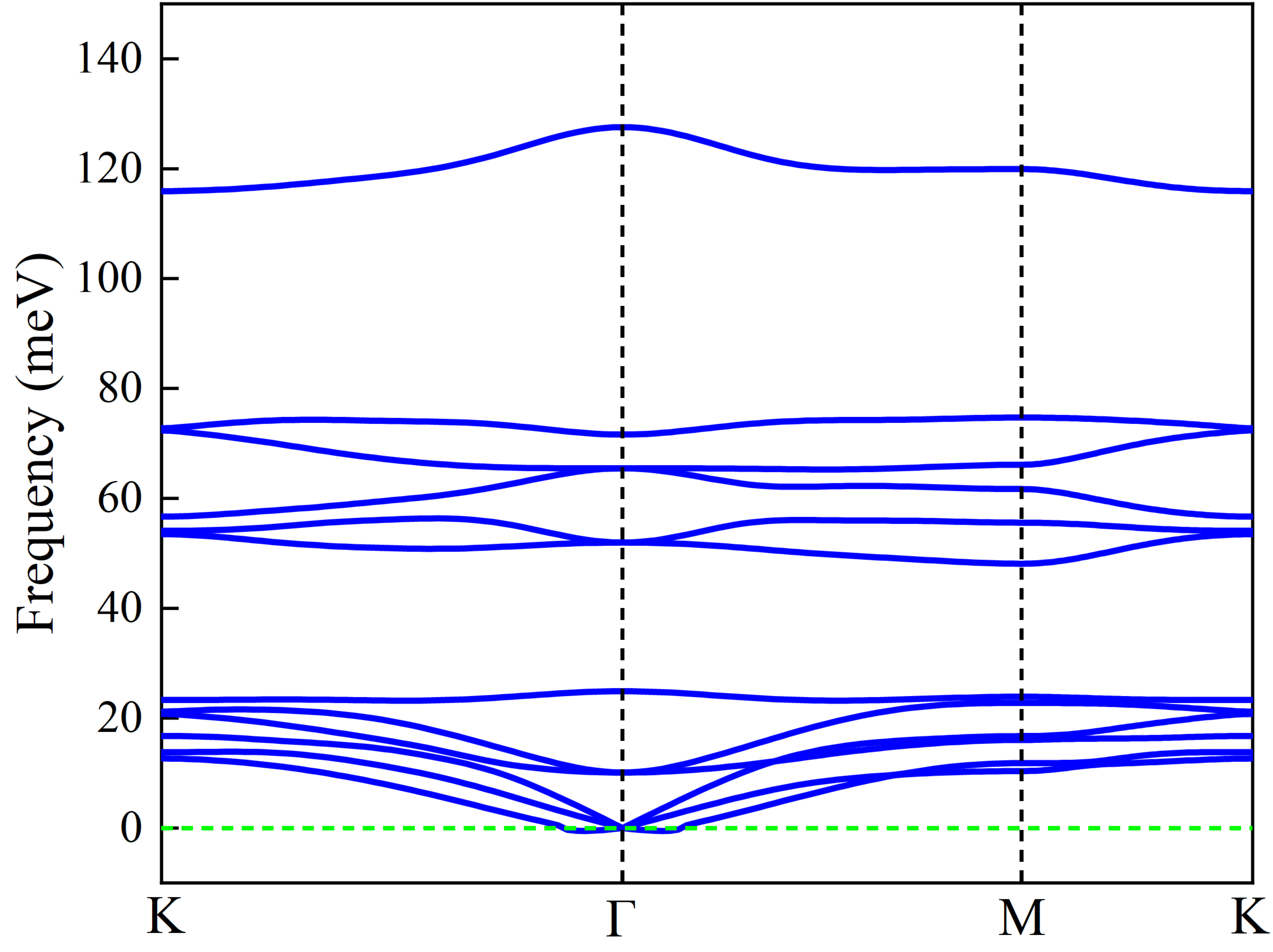}\hspace{0.015\linewidth}\includegraphics[width=0.475\linewidth,height=54mm,keepaspectratio]{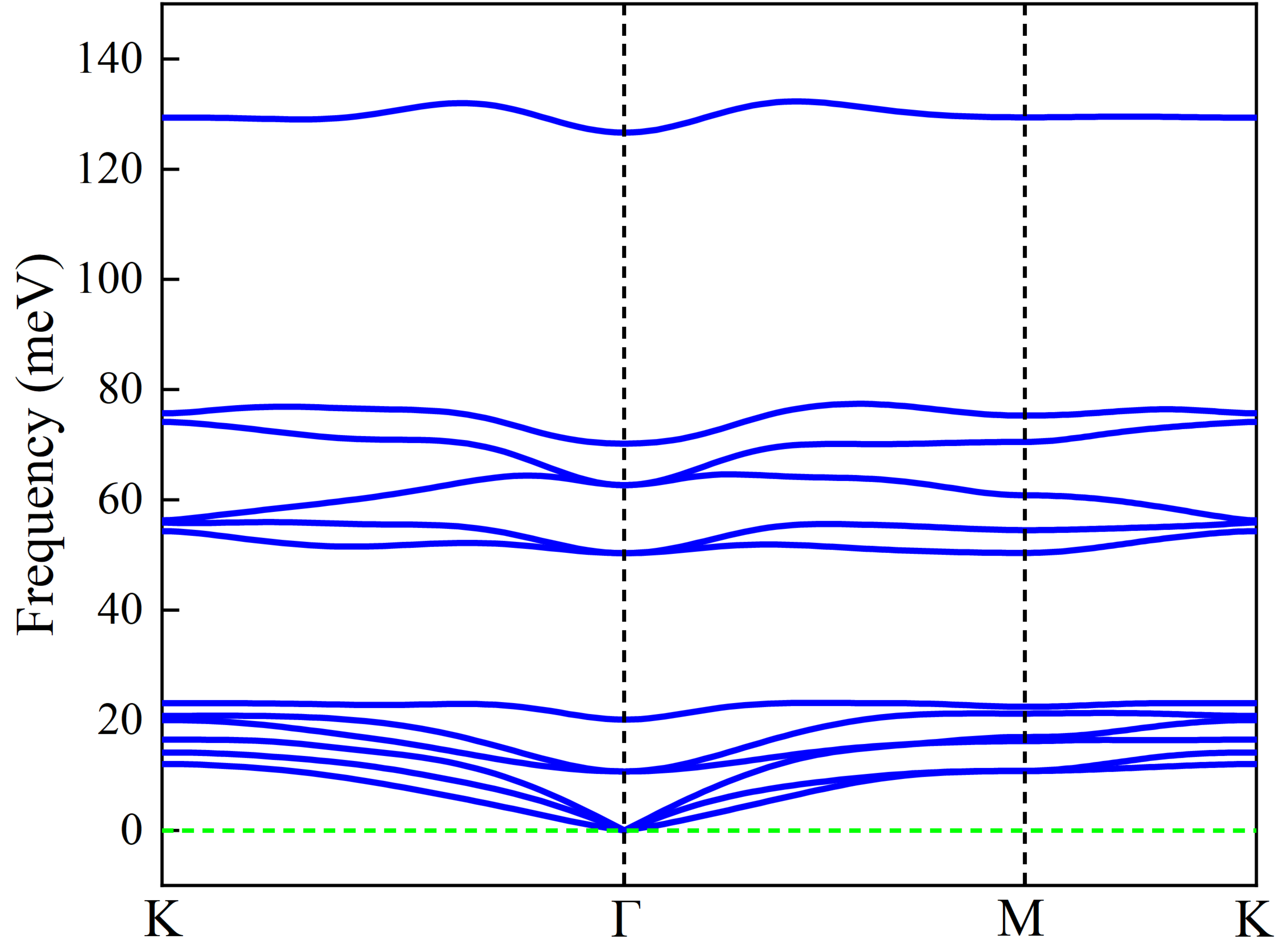}
\caption*{Figure S10. Harmonic phonon dispersions of α-C\chemSub{2}AsBi (left) and β-C\chemSub{2}AsBi (right).}
\end{figure}

\vfill
\begin{figure}[H]
\centering
\includegraphics[width=0.475\linewidth,height=54mm,keepaspectratio]{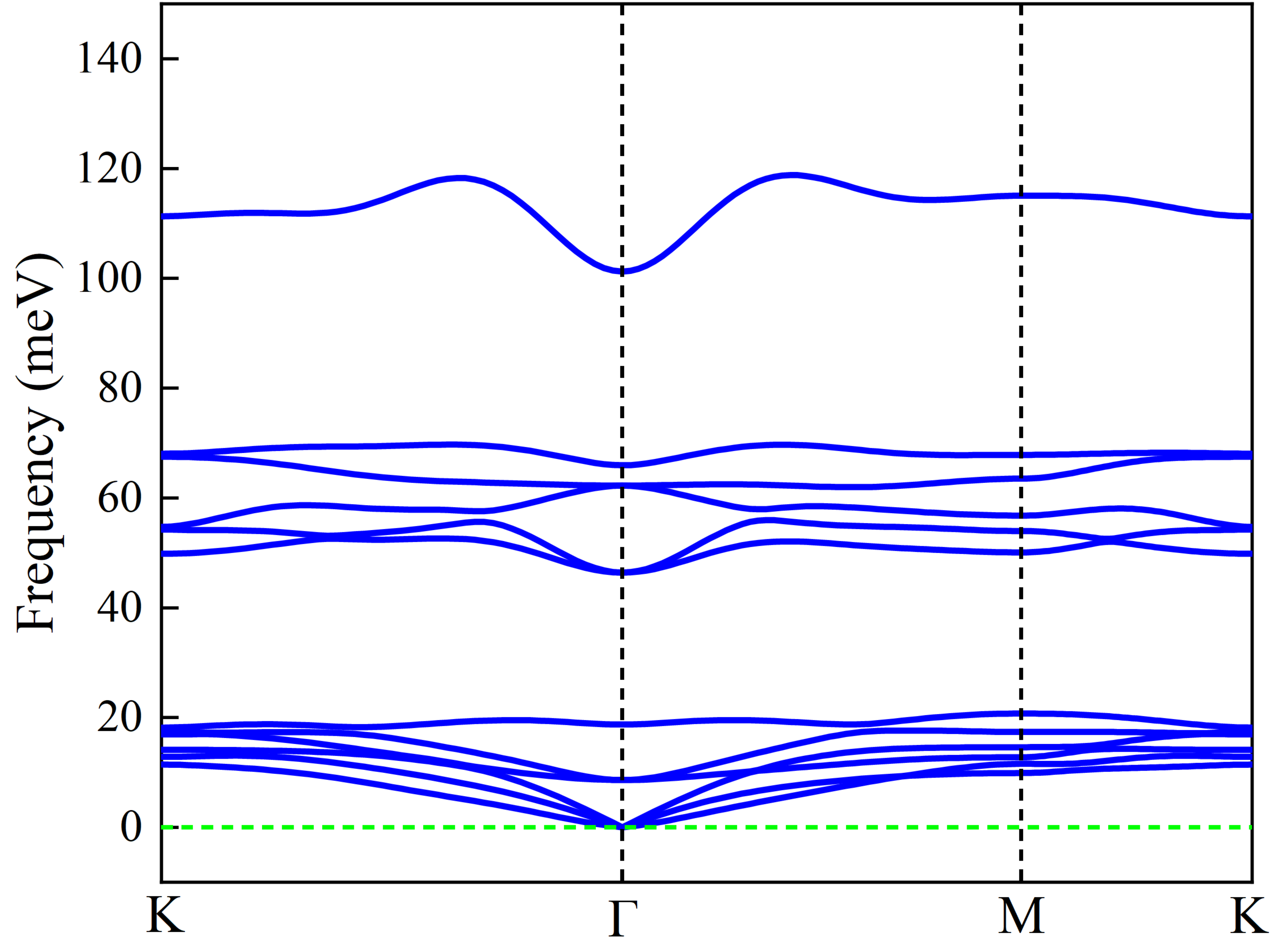}\hspace{0.015\linewidth}\includegraphics[width=0.475\linewidth,height=54mm,keepaspectratio]{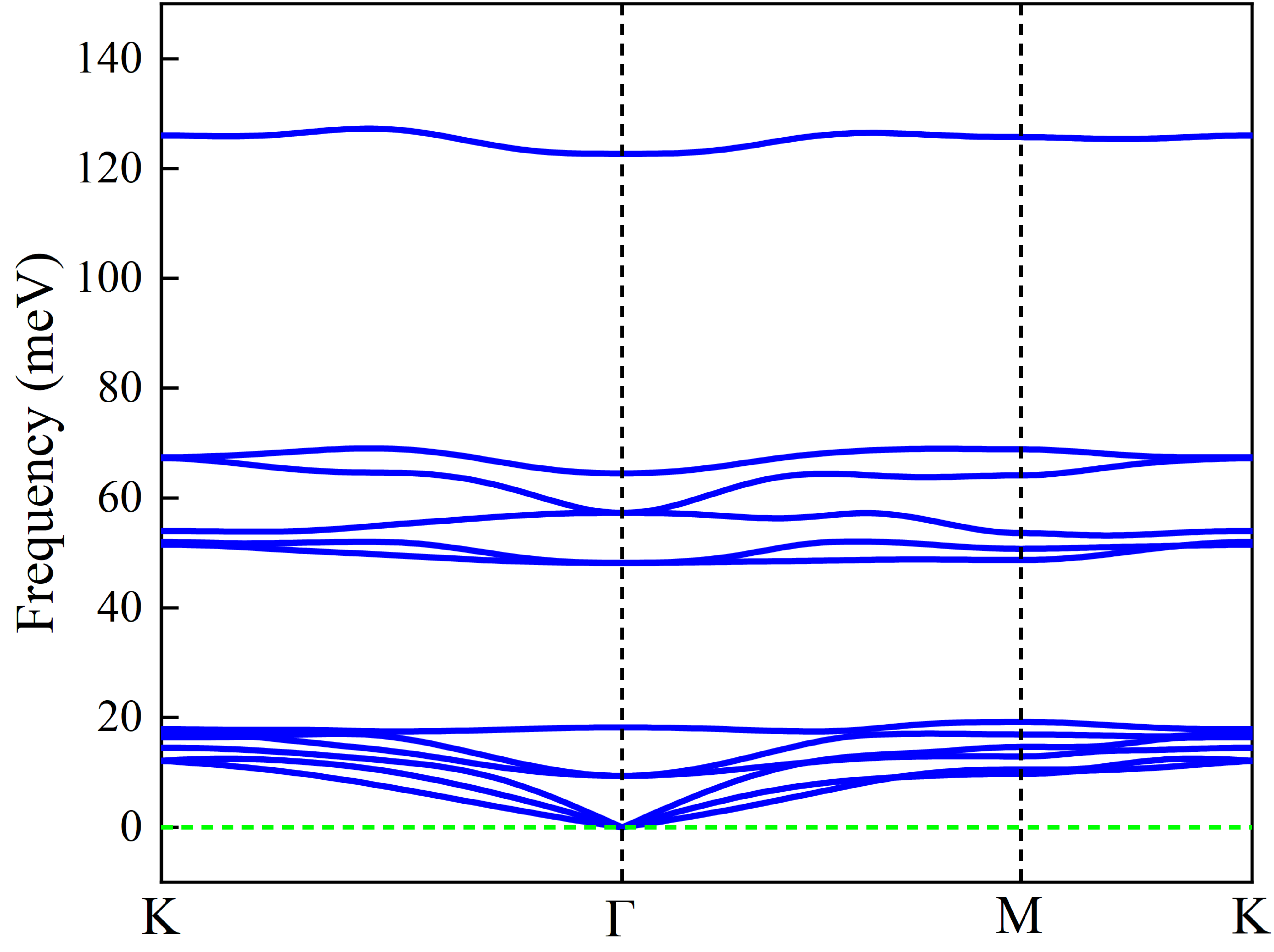}
\caption*{Figure S11. Harmonic phonon dispersions of α-C\chemSub{2}SbBi (left) and β-C\chemSub{2}SbBi (right).}
\end{figure}

\vfill
\begin{figure}[H]
\centering
\includegraphics[width=0.475\linewidth,height=54mm,keepaspectratio]{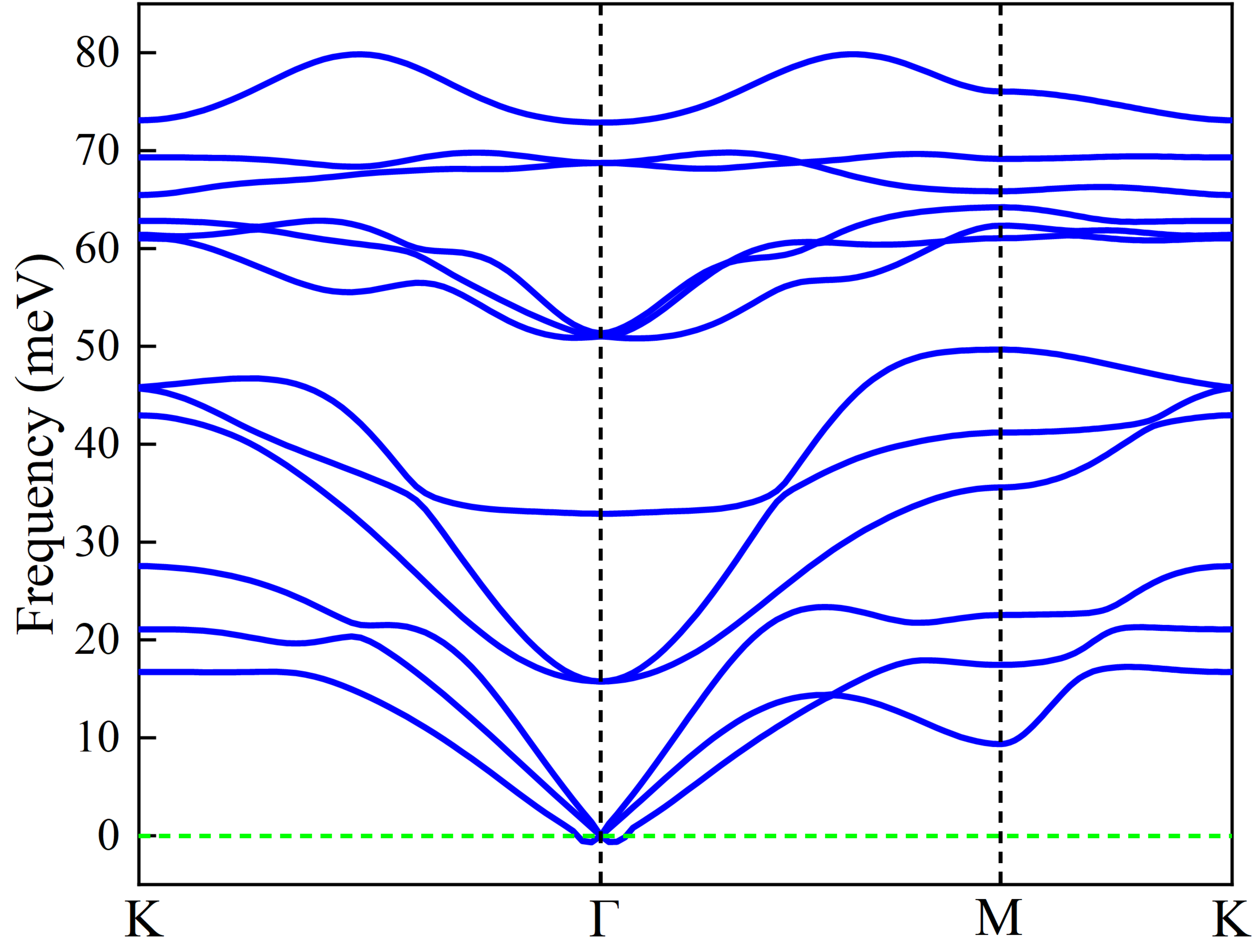}\hspace{0.015\linewidth}\includegraphics[width=0.475\linewidth,height=54mm,keepaspectratio]{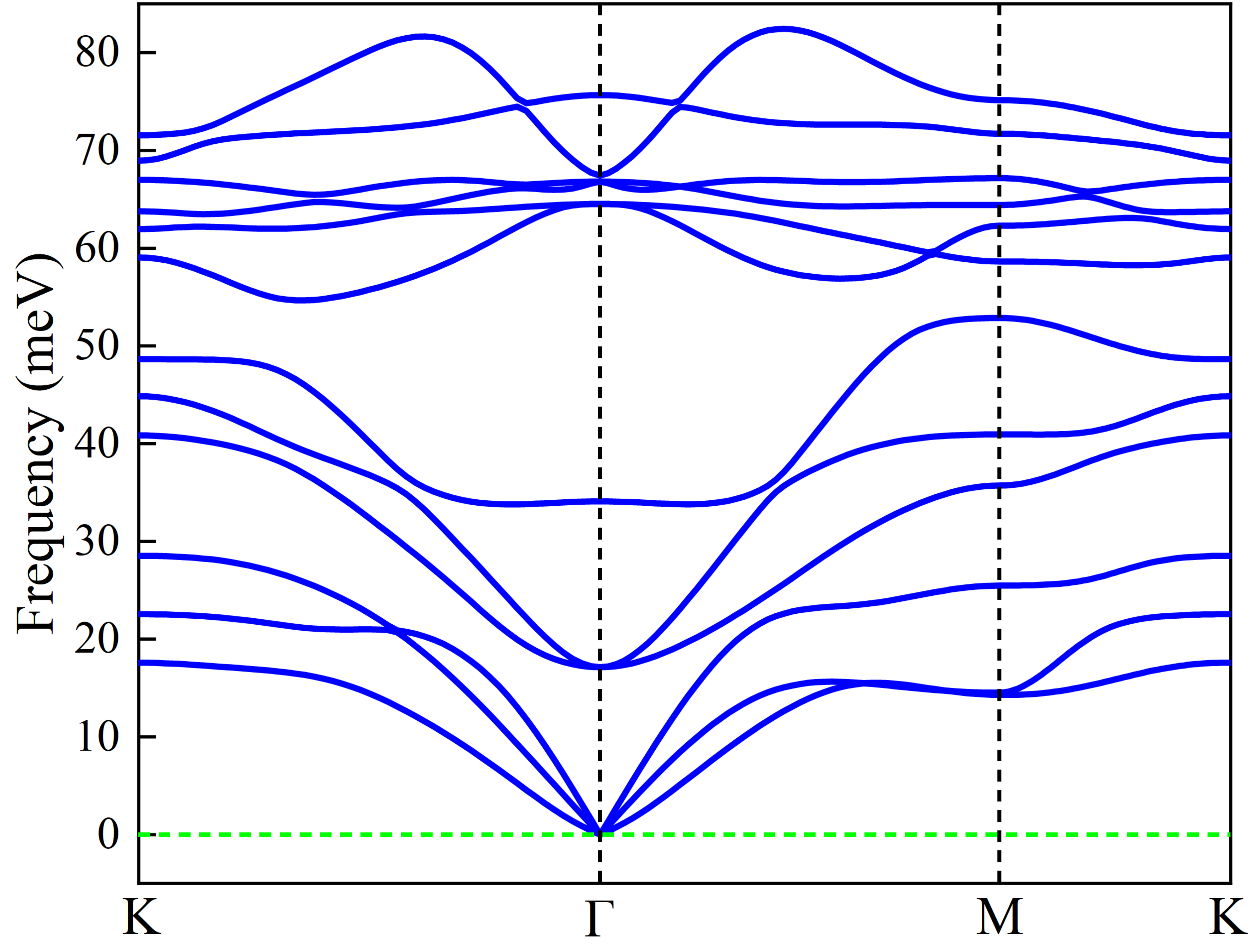}
\caption*{Figure S12. Harmonic phonon dispersions of α-Si\chemSub{2}NP (left) and β-Si\chemSub{2}NP (right).}
\end{figure}

\clearpage
\begin{figure}[H]
\centering
\includegraphics[width=0.475\linewidth,height=54mm,keepaspectratio]{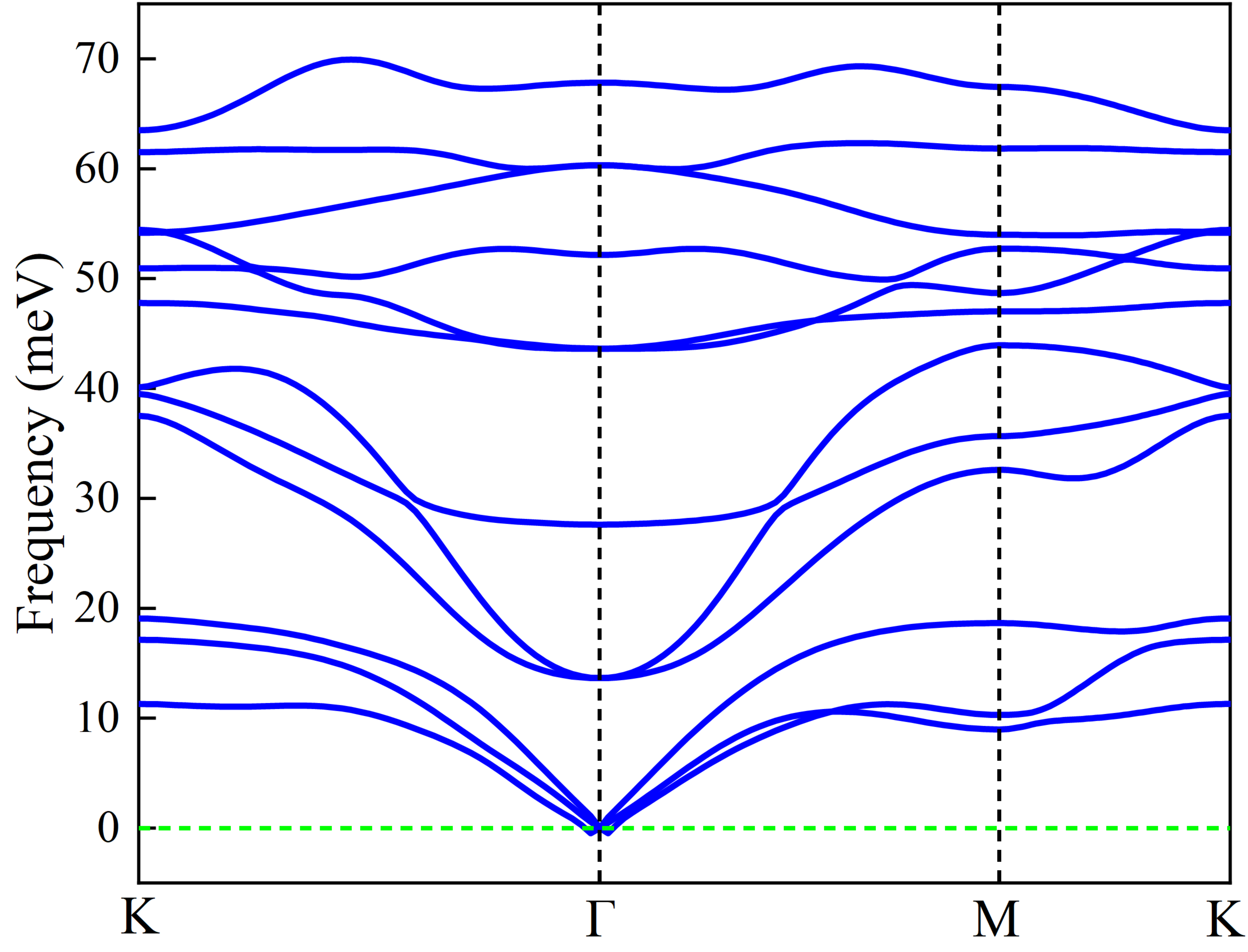}\hspace{0.015\linewidth}\includegraphics[width=0.475\linewidth,height=54mm,keepaspectratio]{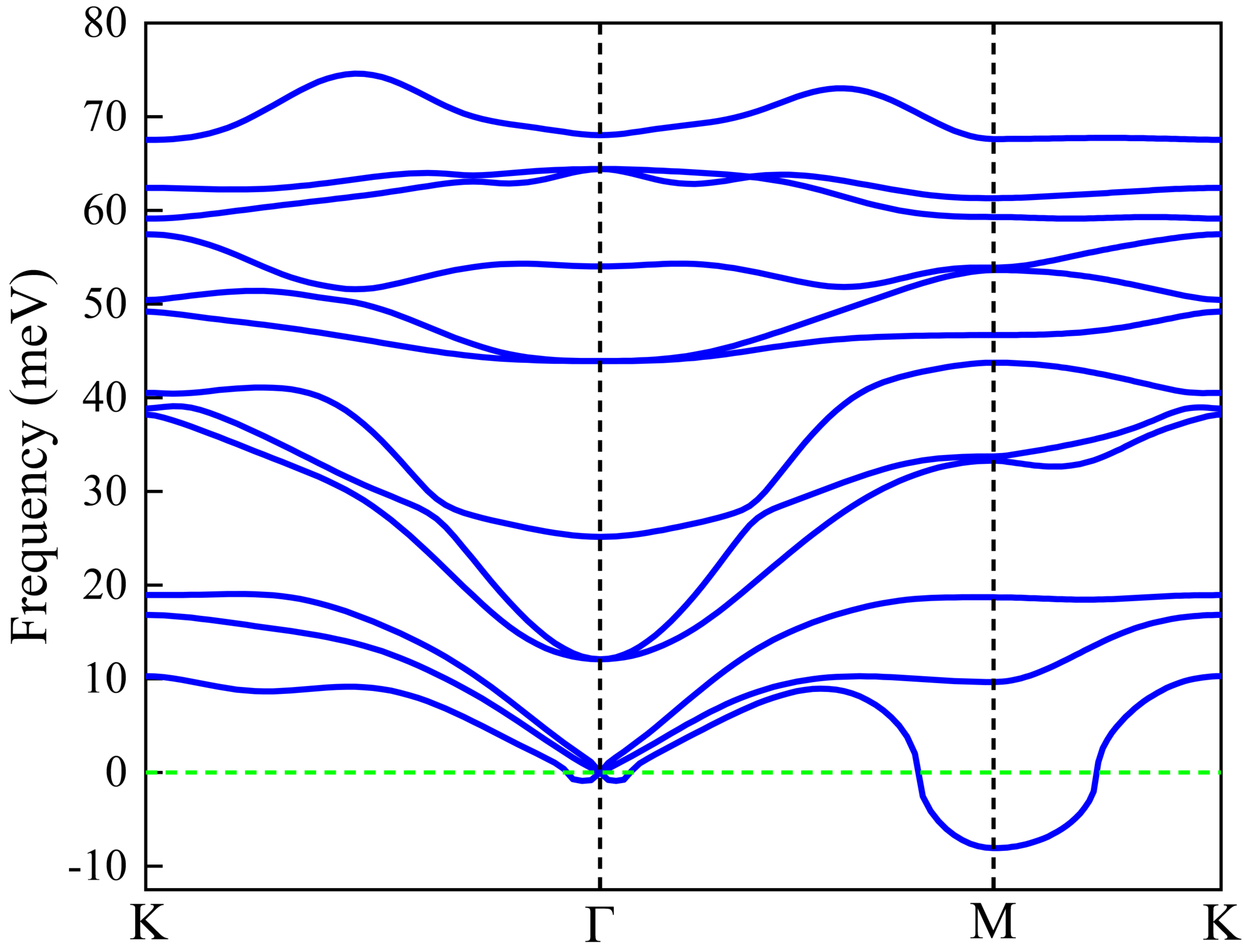}
\caption*{Figure S13. Harmonic phonon dispersions of α-Si\chemSub{2}NAs (left) and β-Si\chemSub{2}NAs (right).}
\end{figure}

\vfill
\begin{figure}[H]
\centering
\includegraphics[width=0.475\linewidth,height=54mm,keepaspectratio]{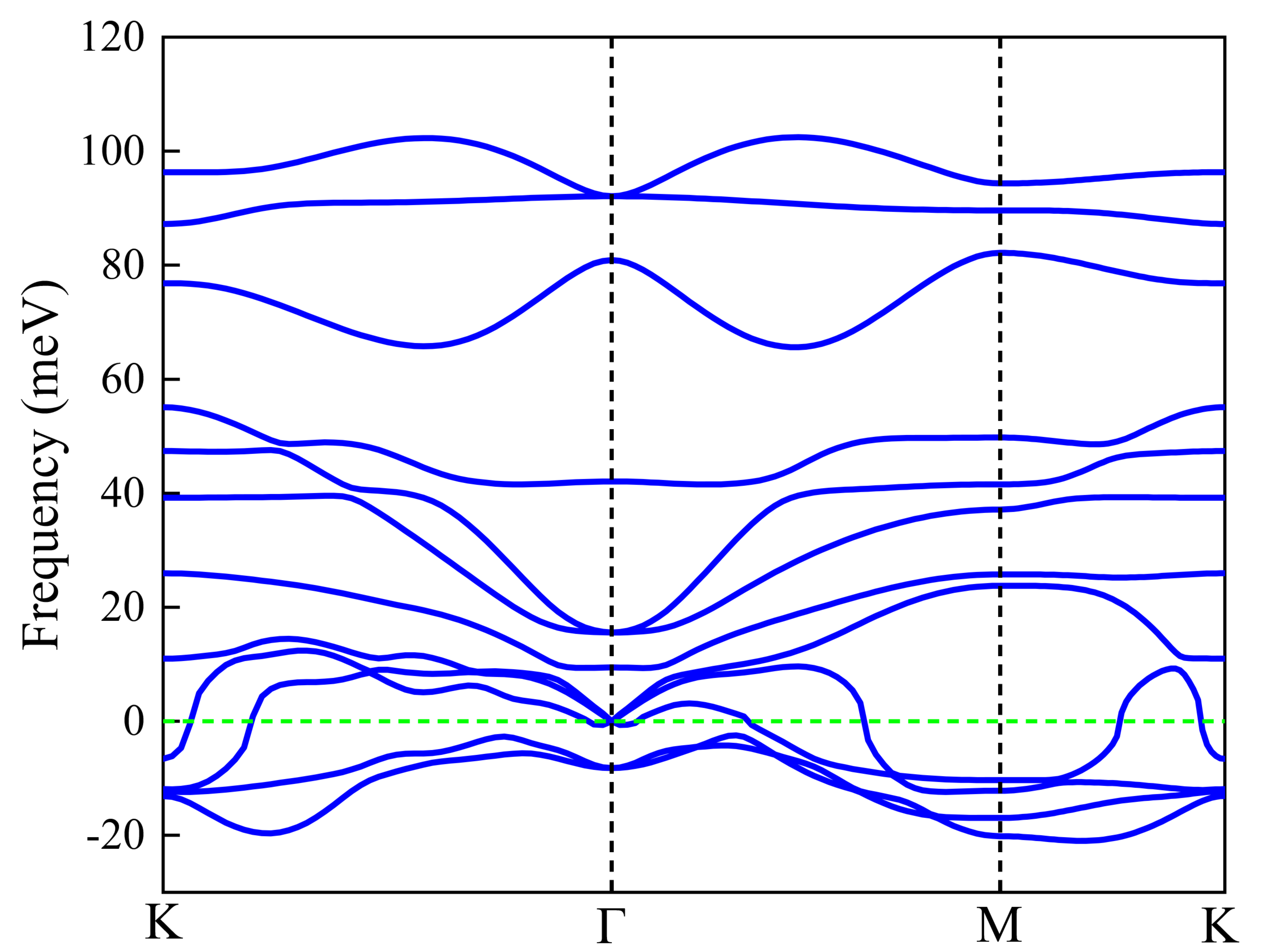}\hspace{0.015\linewidth}\includegraphics[width=0.475\linewidth,height=54mm,keepaspectratio]{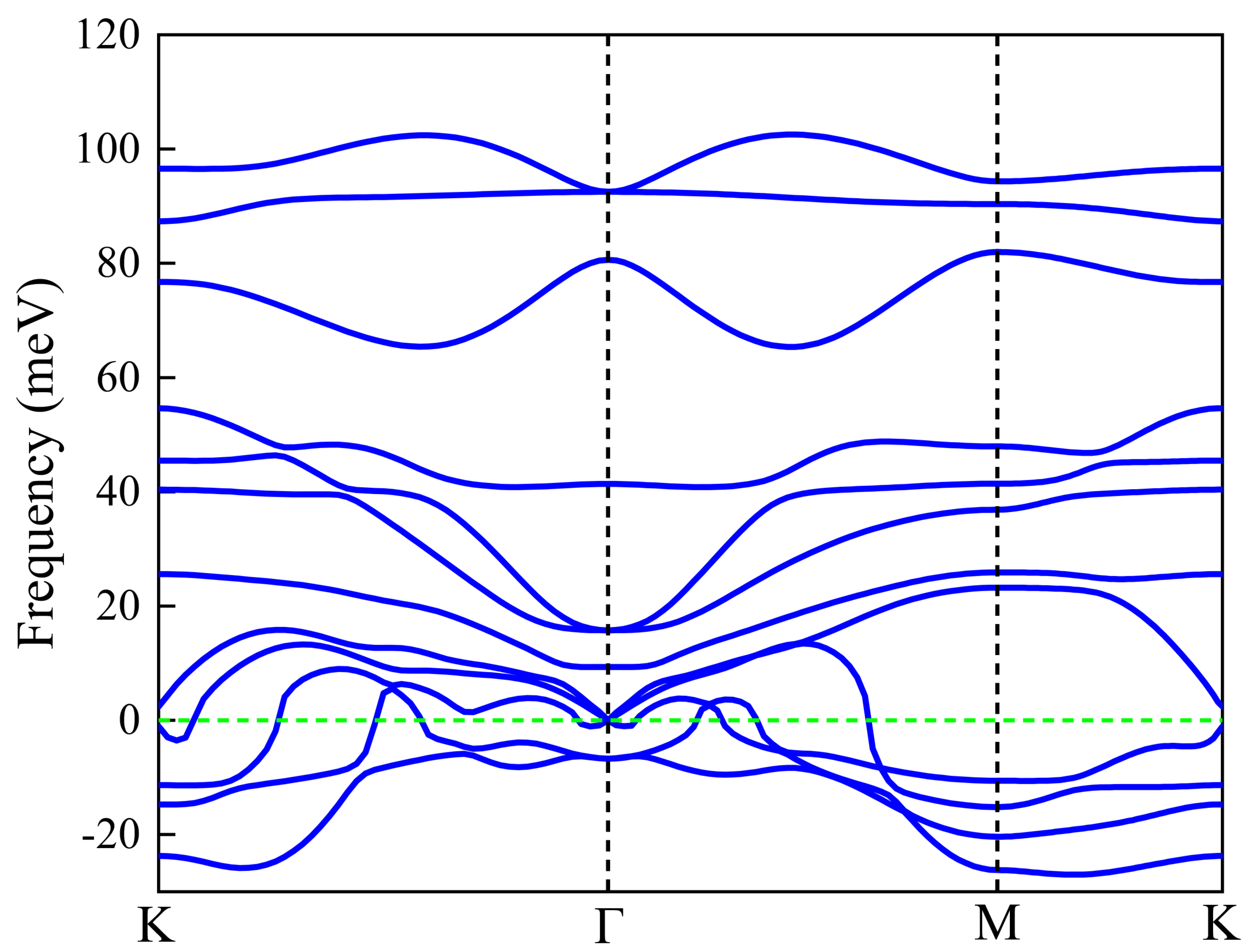}
\caption*{Figure S14. Harmonic phonon dispersions of α-Si\chemSub{2}NSb (left) and β-Si\chemSub{2}NSb (right).}
\end{figure}

\vfill
\begin{figure}[H]
\centering
\includegraphics[width=0.475\linewidth,height=54mm,keepaspectratio]{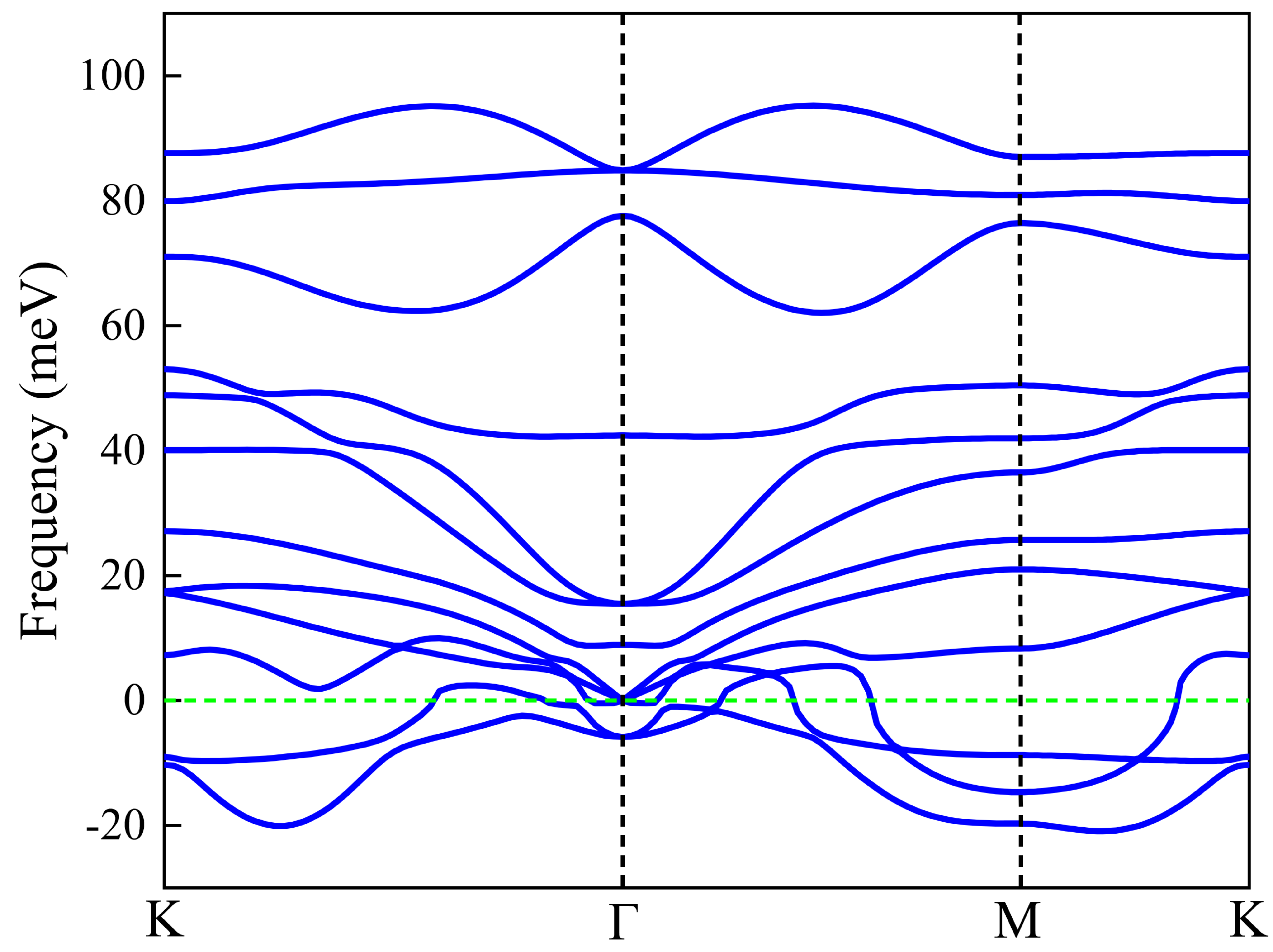}\hspace{0.015\linewidth}\includegraphics[width=0.475\linewidth,height=54mm,keepaspectratio]{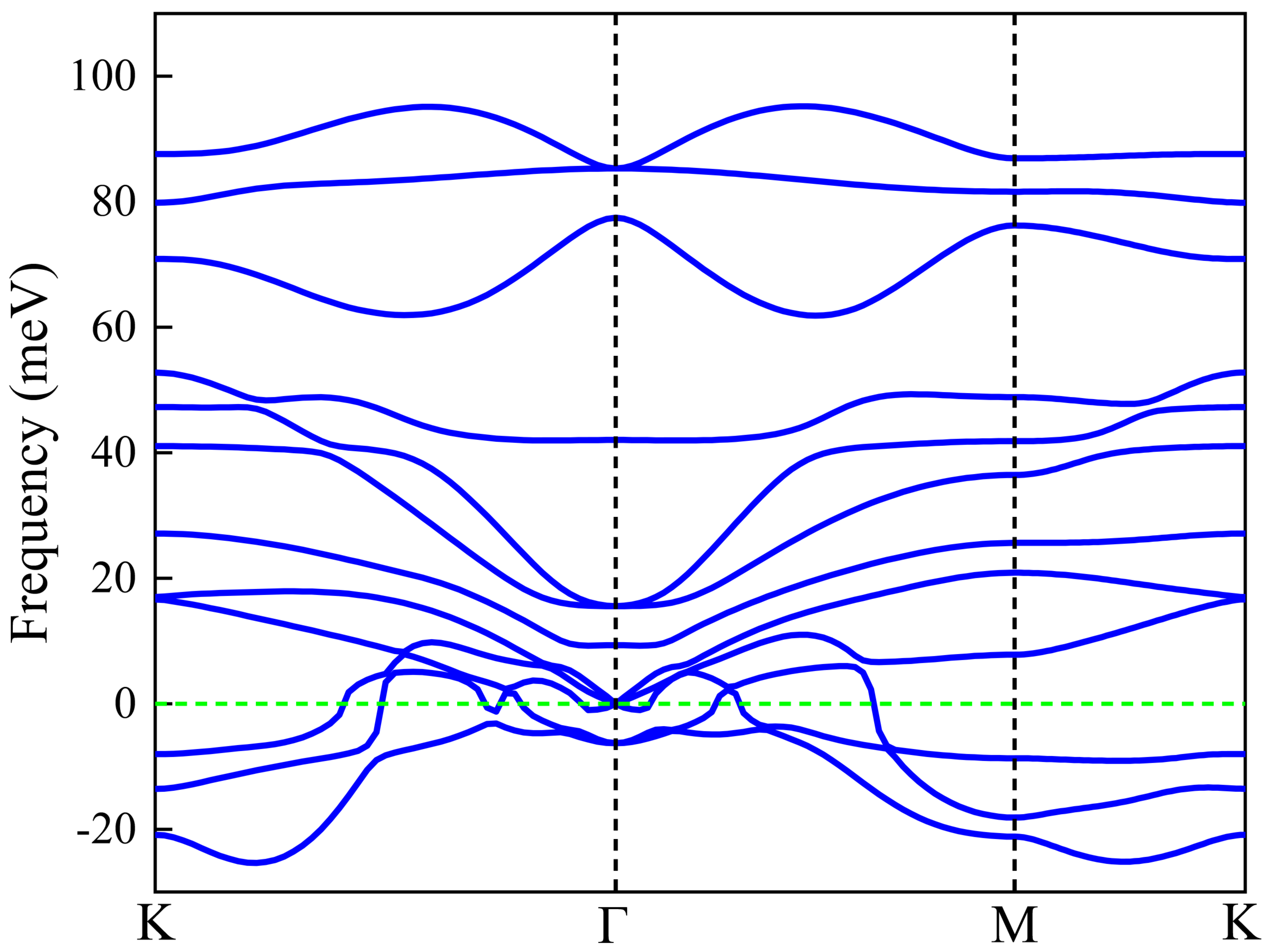}
\caption*{Figure S15. Harmonic phonon dispersions of α-Si\chemSub{2}NBi (left) and β-Si\chemSub{2}NBi (right).}
\end{figure}

\clearpage
\begin{figure}[H]
\centering
\includegraphics[width=0.475\linewidth,height=54mm,keepaspectratio]{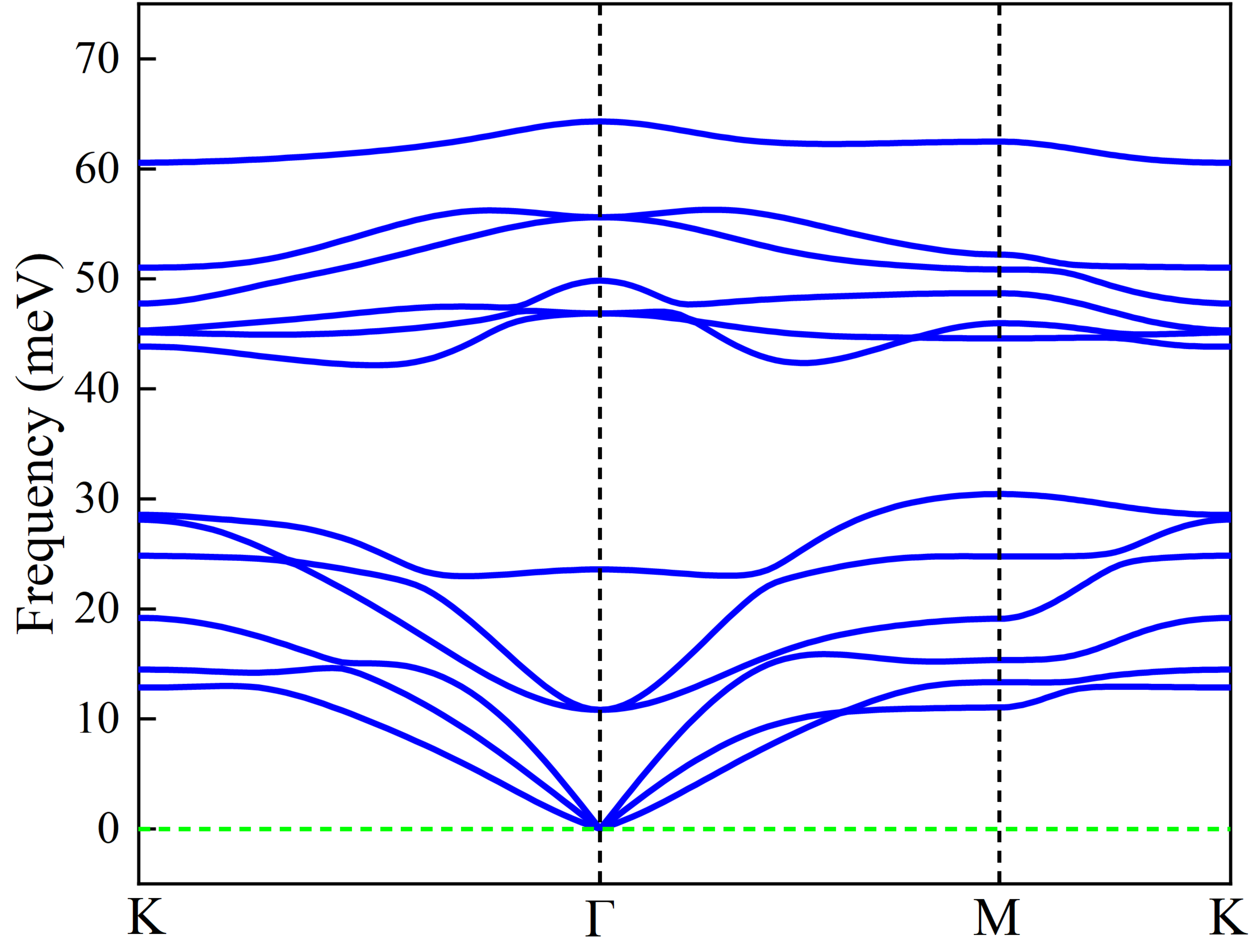}\hspace{0.015\linewidth}\includegraphics[width=0.475\linewidth,height=54mm,keepaspectratio]{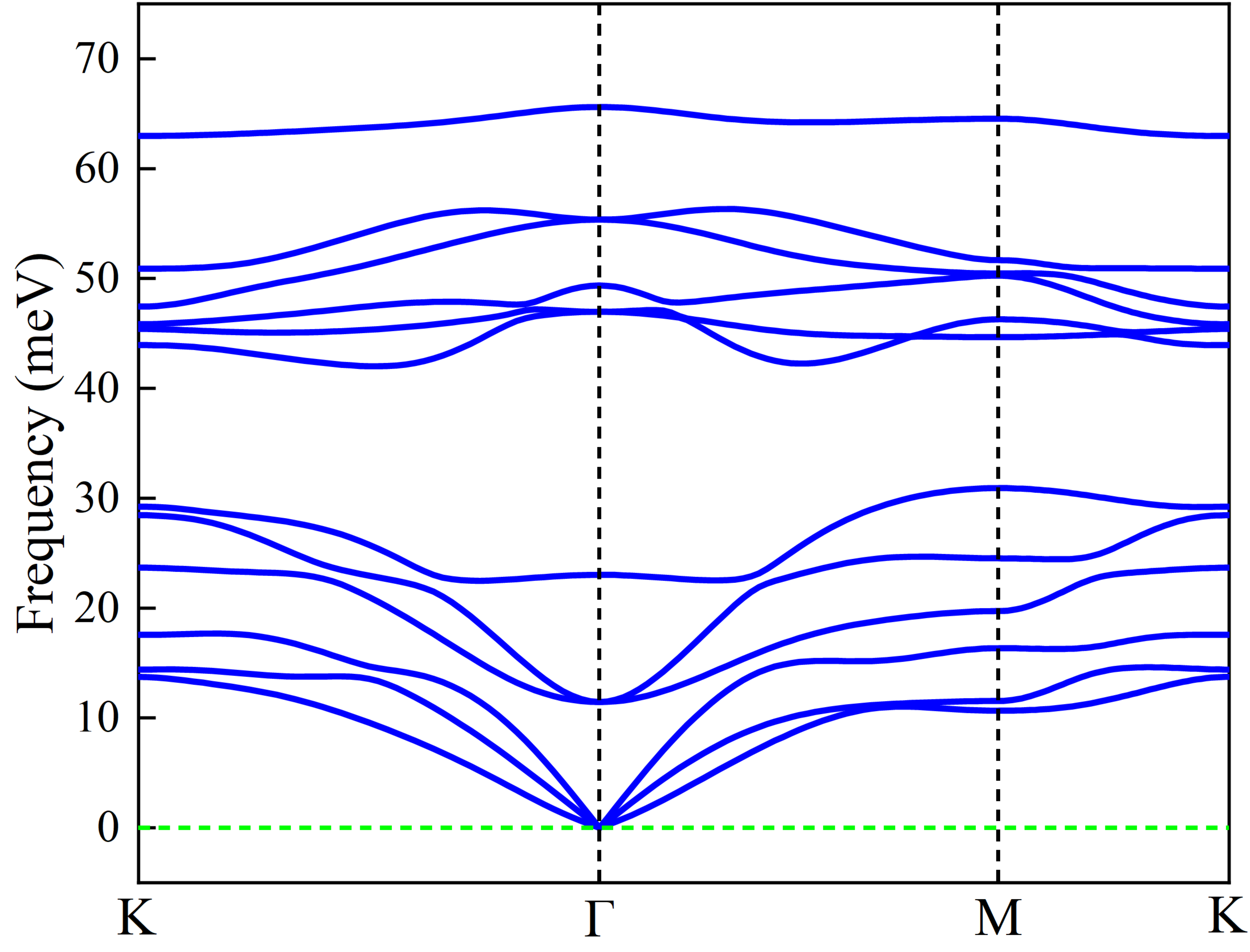}
\caption*{Figure S16. Harmonic phonon dispersions of α-Si\chemSub{2}PAs (left) and β-Si\chemSub{2}PAs (right).}
\end{figure}

\vfill
\begin{figure}[H]
\centering
\includegraphics[width=0.475\linewidth,height=54mm,keepaspectratio]{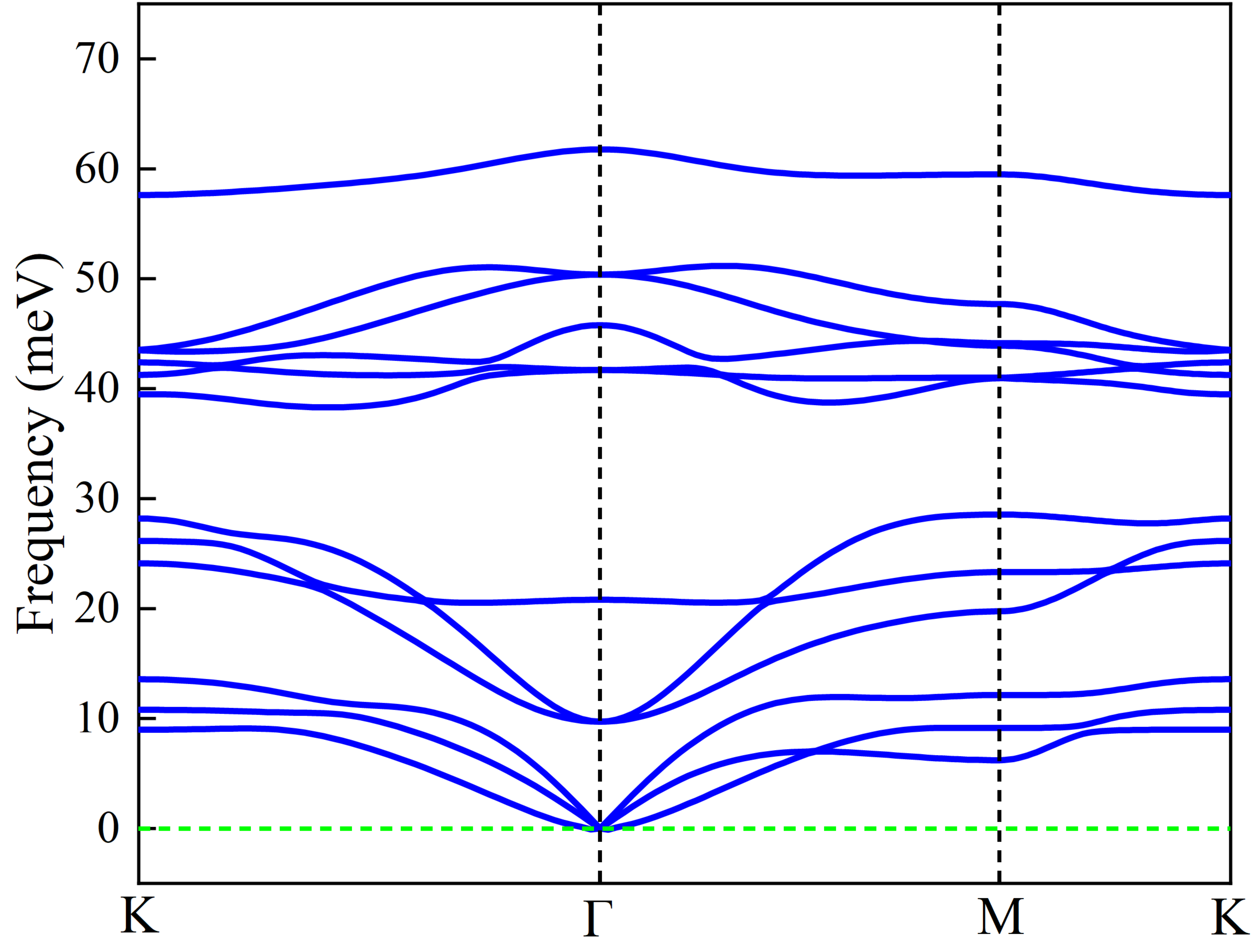}\hspace{0.015\linewidth}\includegraphics[width=0.475\linewidth,height=54mm,keepaspectratio]{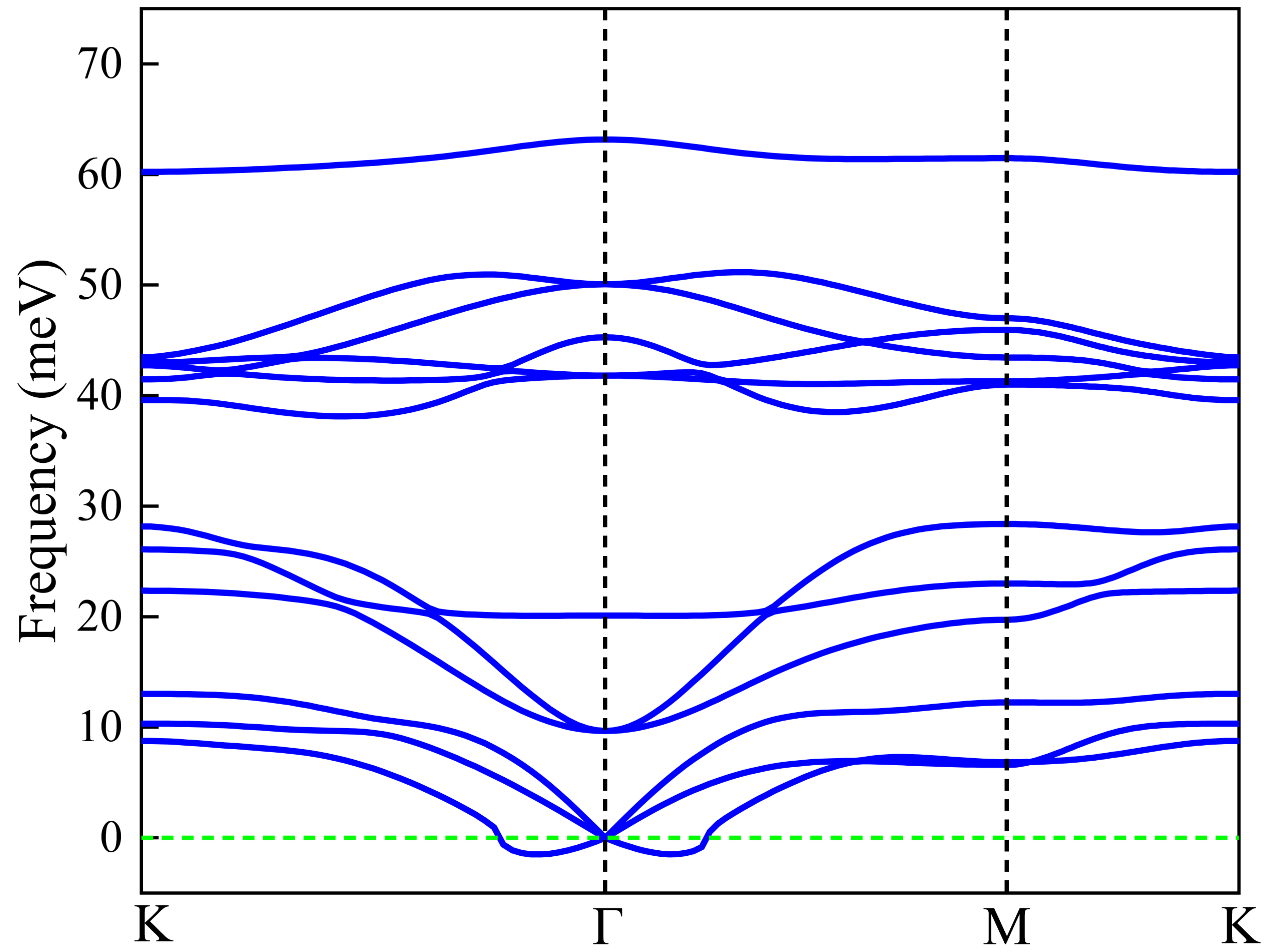}
\caption*{Figure S17. Harmonic phonon dispersions of α-Si\chemSub{2}PSb (left) and β-Si\chemSub{2}PSb (right).}
\end{figure}

\vfill
\begin{figure}[H]
\centering
\includegraphics[width=0.475\linewidth,height=54mm,keepaspectratio]{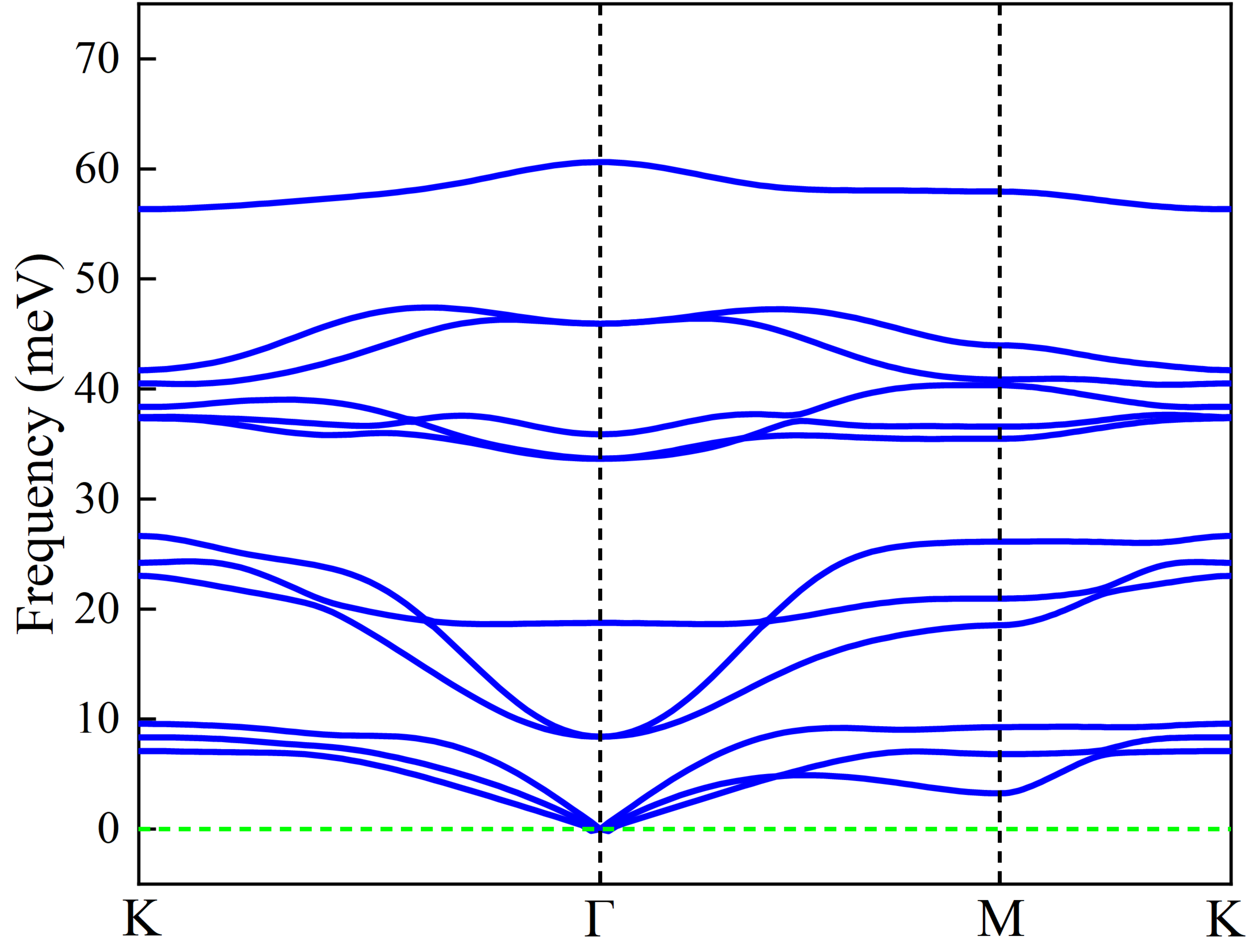}\hspace{0.015\linewidth}\includegraphics[width=0.475\linewidth,height=54mm,keepaspectratio]{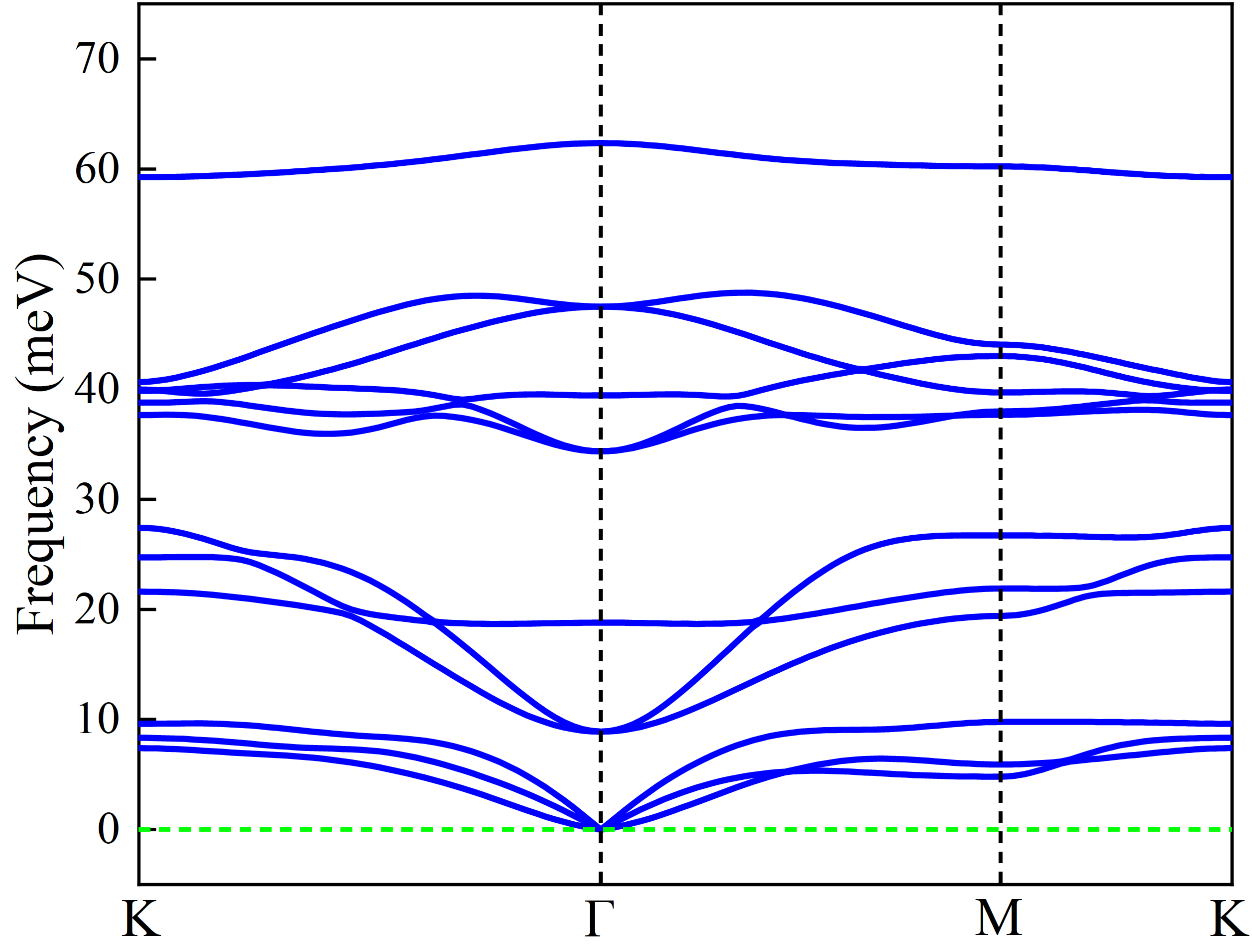}
\caption*{Figure S18. Harmonic phonon dispersions of α-Si\chemSub{2}PBi (left) and β-Si\chemSub{2}PBi (right).}
\end{figure}

\clearpage
\begin{figure}[H]
\centering
\includegraphics[width=0.475\linewidth,height=54mm,keepaspectratio]{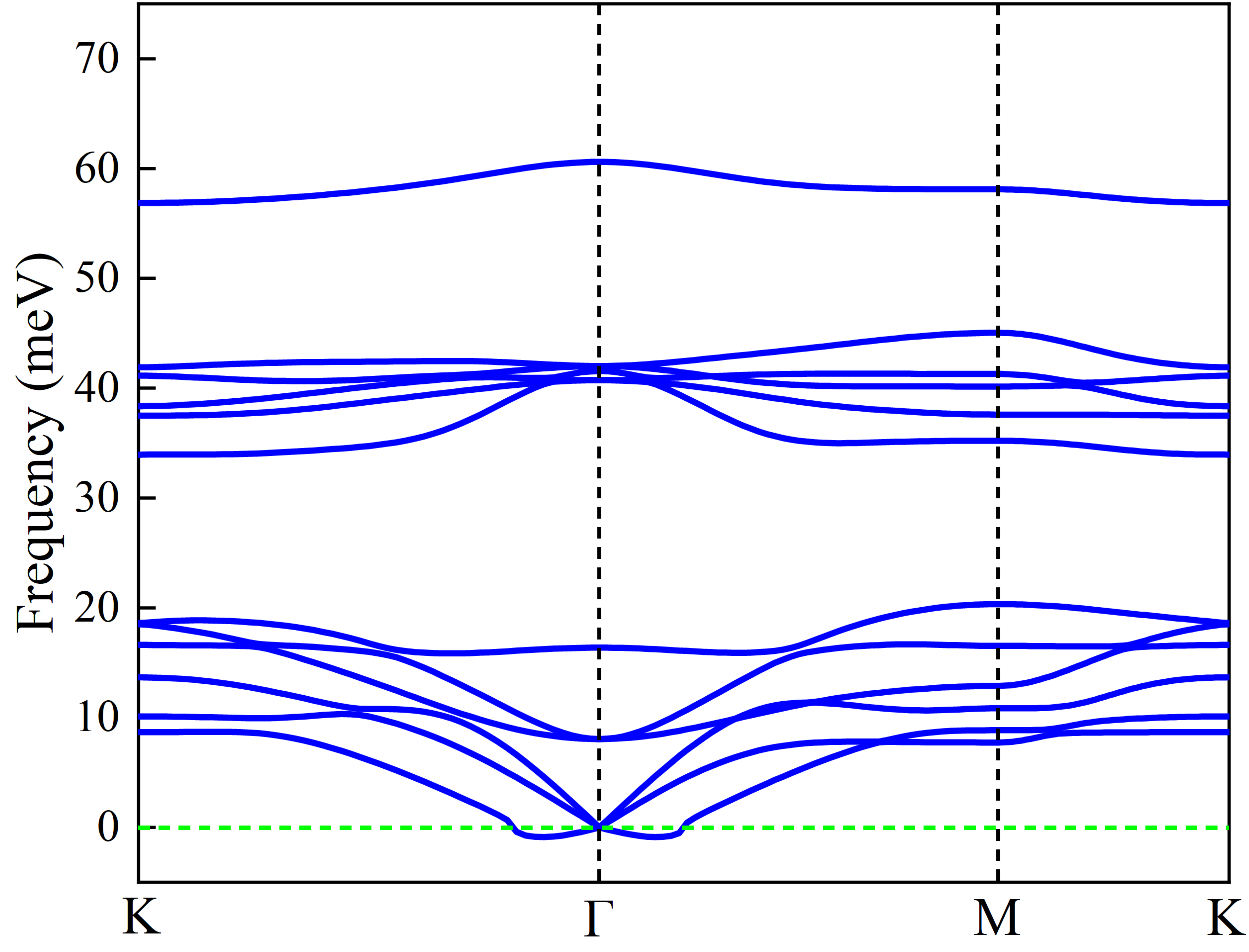}\hspace{0.015\linewidth}\includegraphics[width=0.475\linewidth,height=54mm,keepaspectratio]{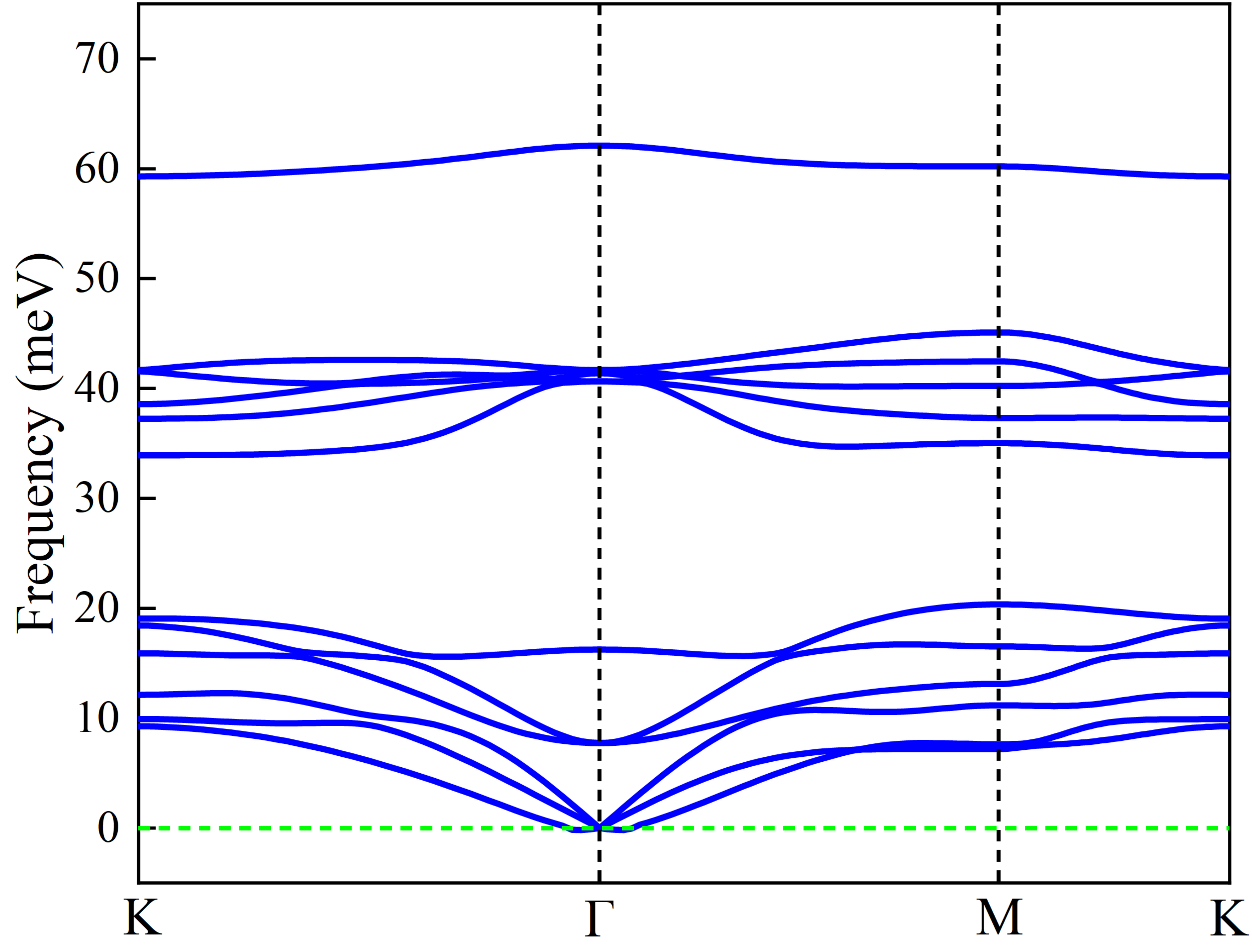}
\caption*{Figure S19. Harmonic phonon dispersions of α-Si\chemSub{2}AsSb (left) and β-Si\chemSub{2}AsSb (right).}
\end{figure}

\vfill
\begin{figure}[H]
\centering
\includegraphics[width=0.475\linewidth,height=54mm,keepaspectratio]{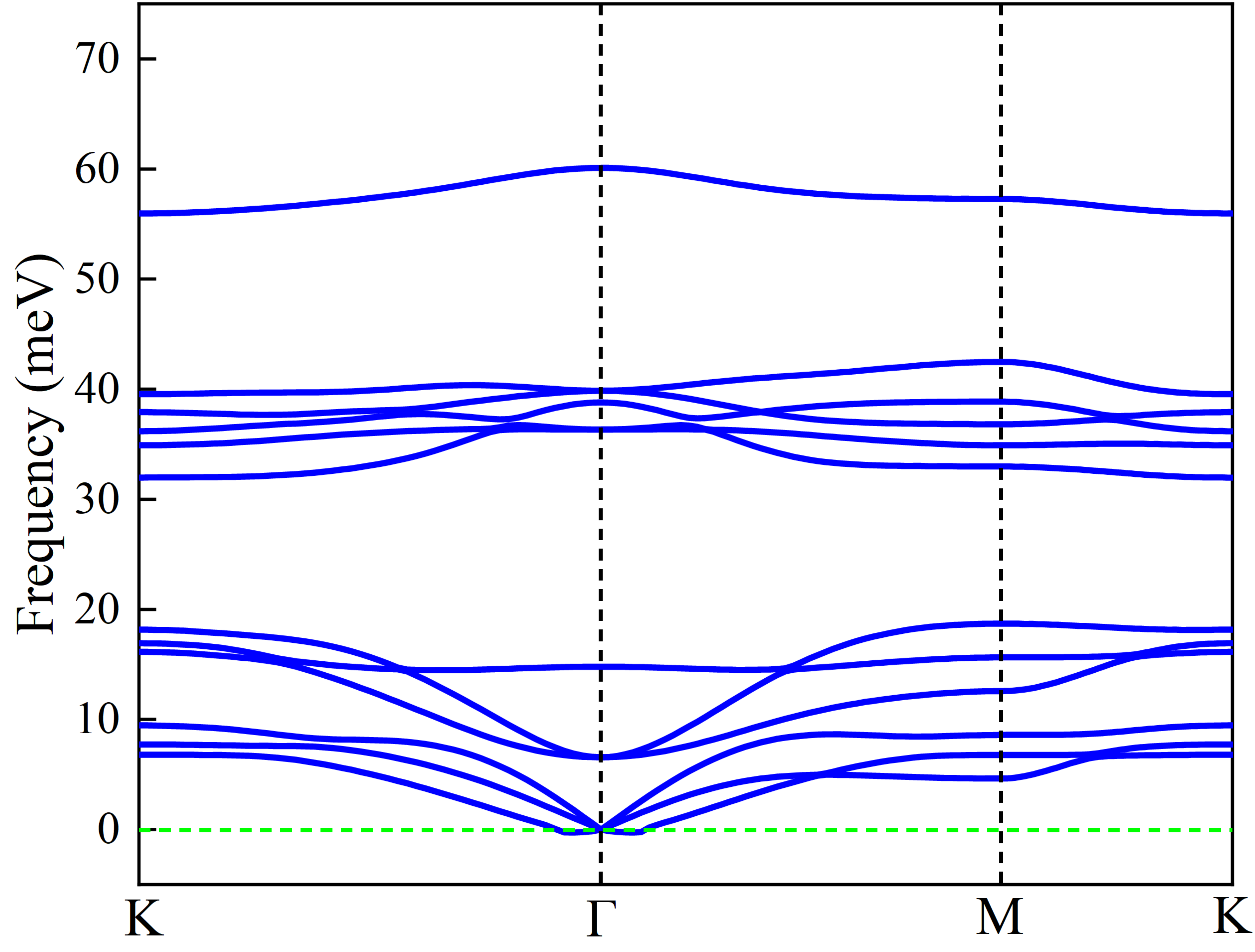}\hspace{0.015\linewidth}\includegraphics[width=0.475\linewidth,height=54mm,keepaspectratio]{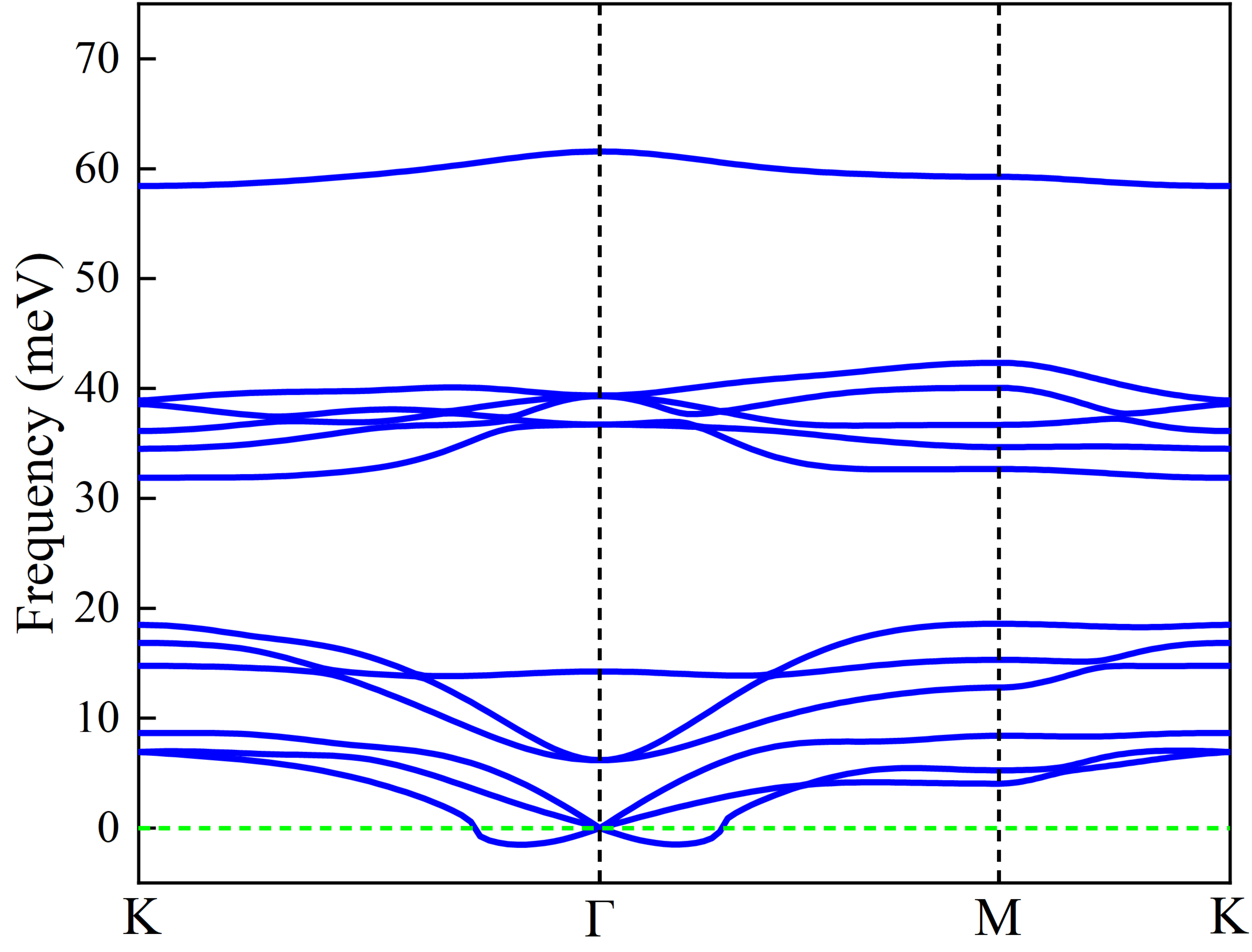}
\caption*{Figure S20. Harmonic phonon dispersions of α-Si\chemSub{2}AsBi (left) and β-Si\chemSub{2}AsBi (right).}
\end{figure}

\vfill
\begin{figure}[H]
\centering
\includegraphics[width=0.475\linewidth,height=54mm,keepaspectratio]{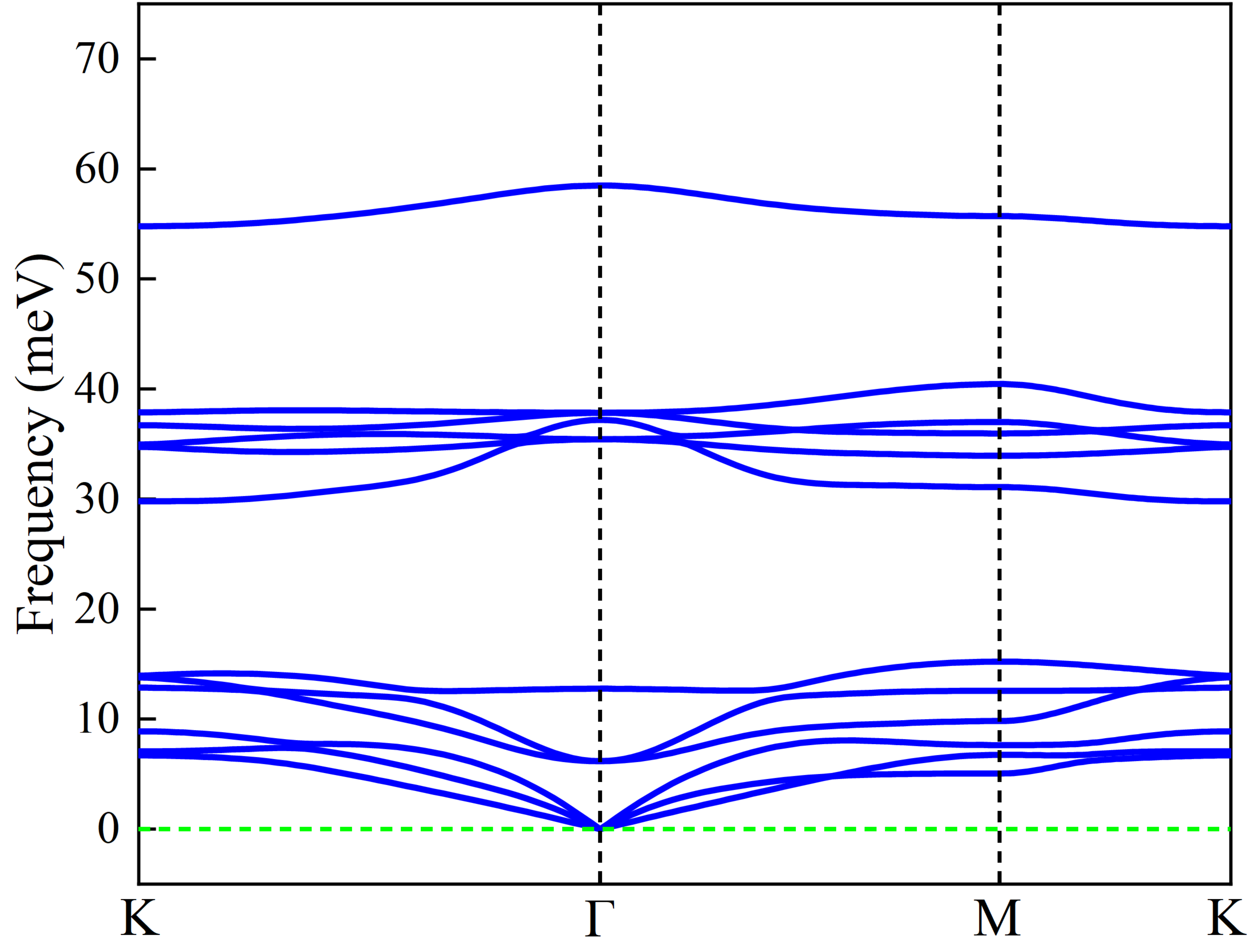}\hspace{0.015\linewidth}\includegraphics[width=0.475\linewidth,height=54mm,keepaspectratio]{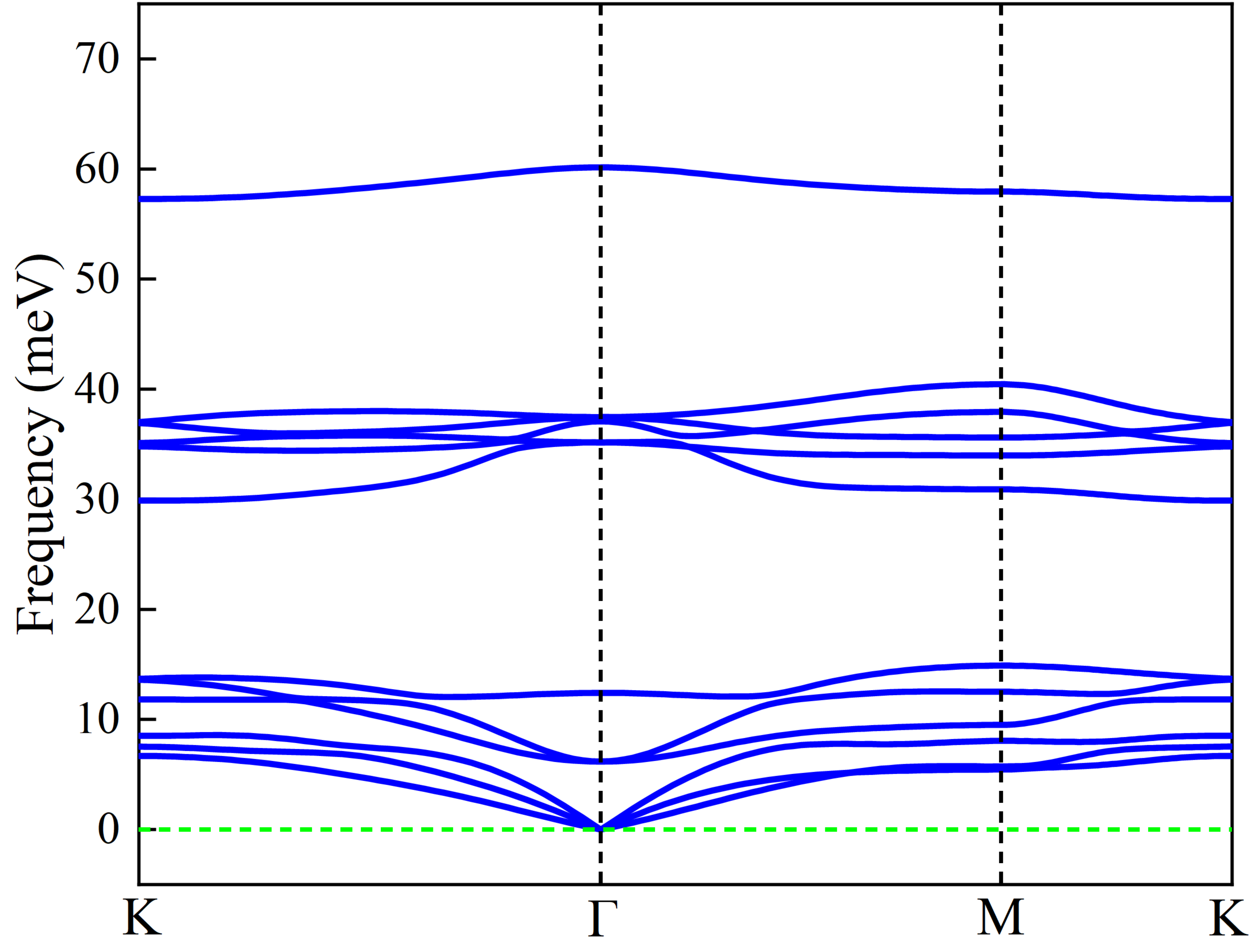}
\caption*{Figure S21. Harmonic phonon dispersions of α-Si\chemSub{2}SbBi (left) and β-Si\chemSub{2}SbBi (right).}
\end{figure}

\clearpage
\begin{figure}[H]
\centering
\includegraphics[width=0.475\linewidth,height=54mm,keepaspectratio]{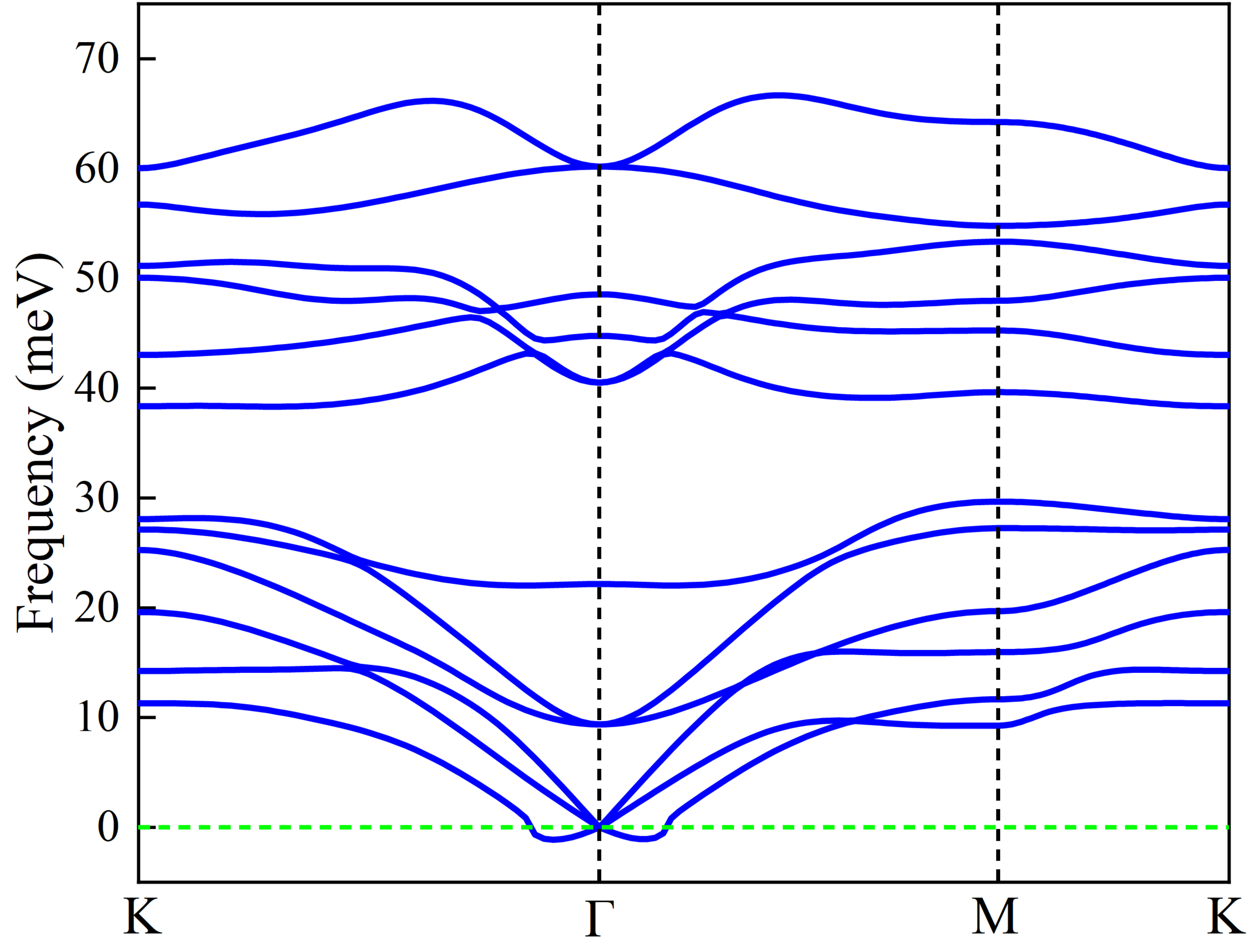}\hspace{0.015\linewidth}\includegraphics[width=0.475\linewidth,height=54mm,keepaspectratio]{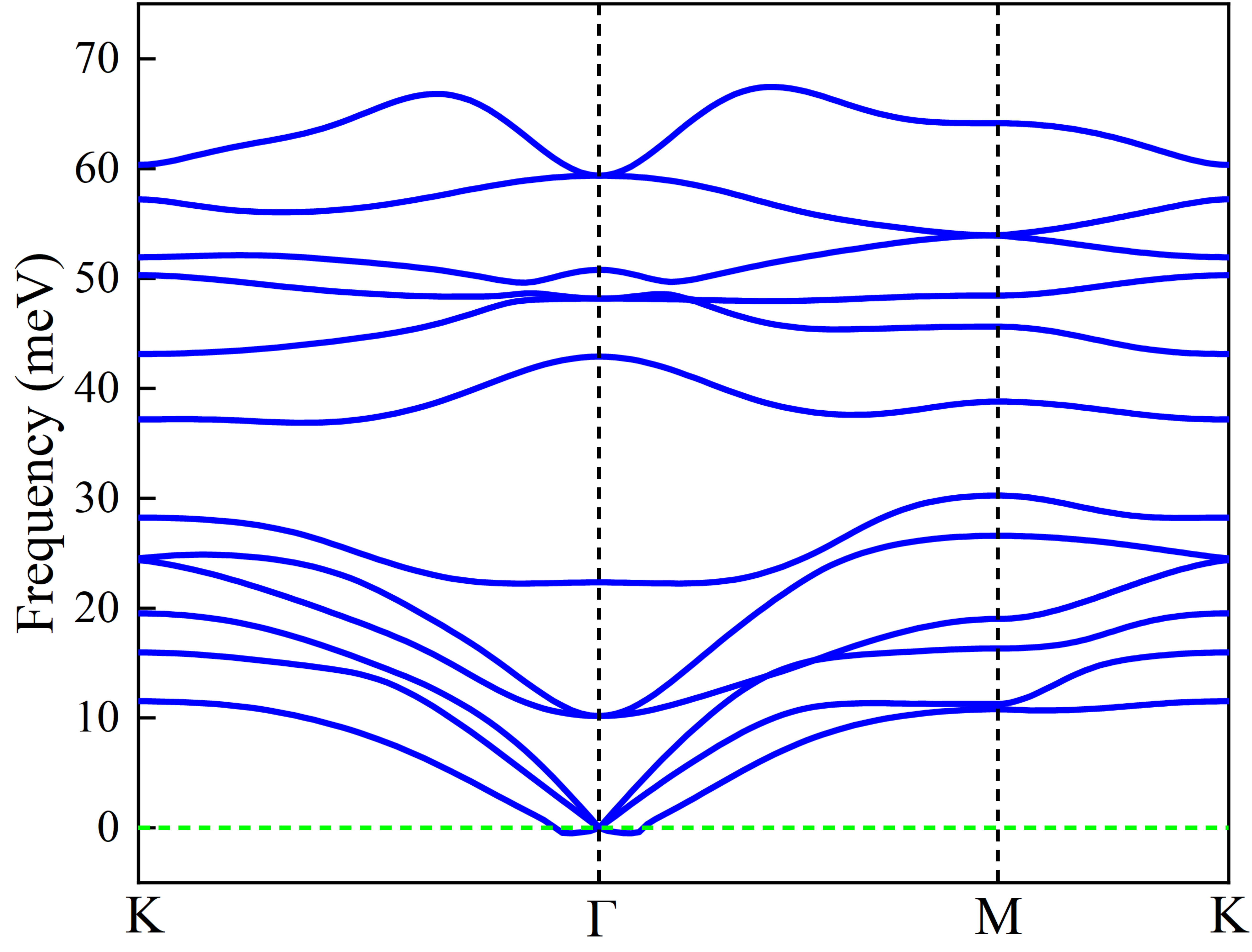}
\caption*{Figure S22. Harmonic phonon dispersions of α-Ge\chemSub{2}NP (left) and β-Ge\chemSub{2}NP (right).}
\end{figure}

\vfill
\begin{figure}[H]
\centering
\includegraphics[width=0.475\linewidth,height=54mm,keepaspectratio]{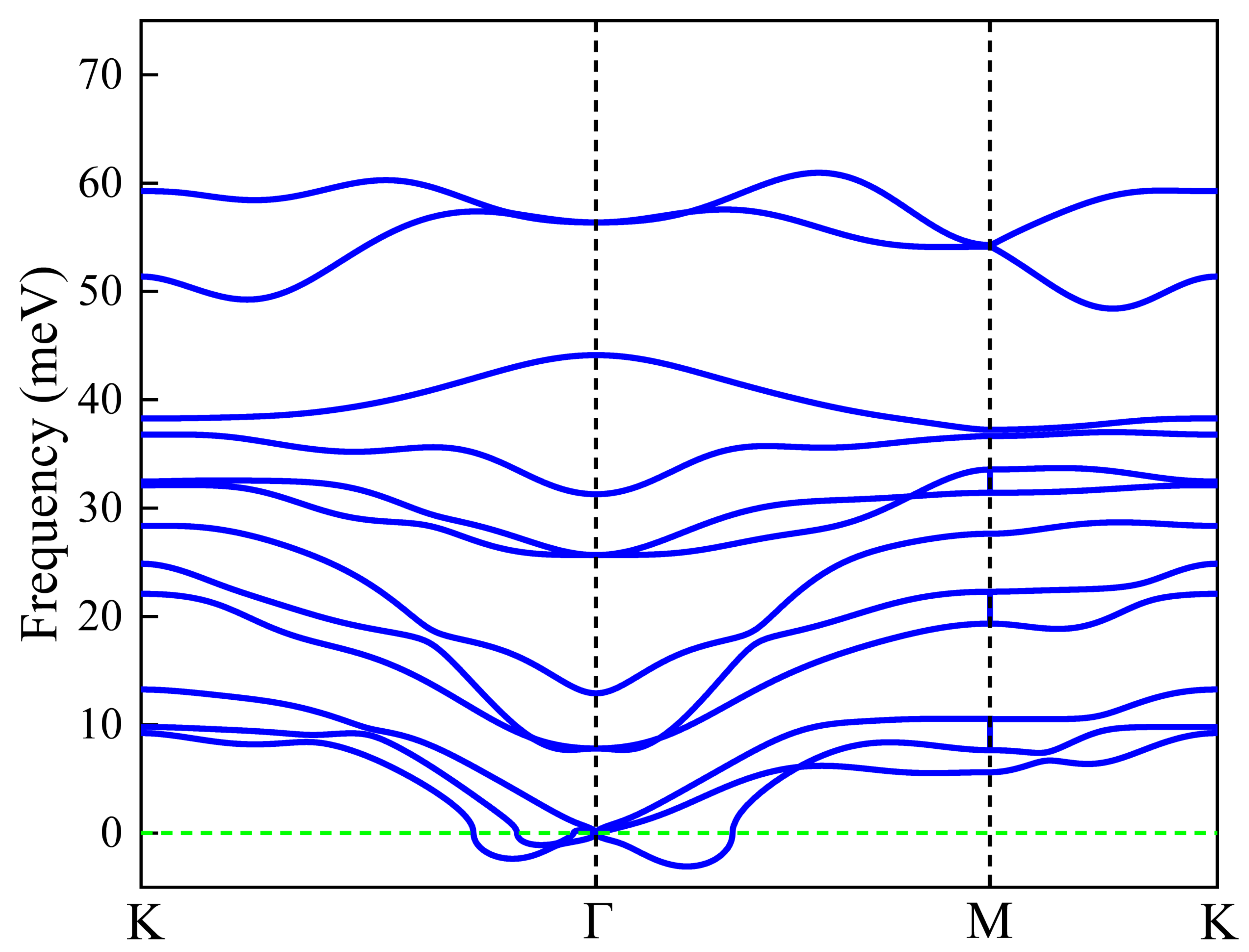}\hspace{0.015\linewidth}\includegraphics[width=0.475\linewidth,height=54mm,keepaspectratio]{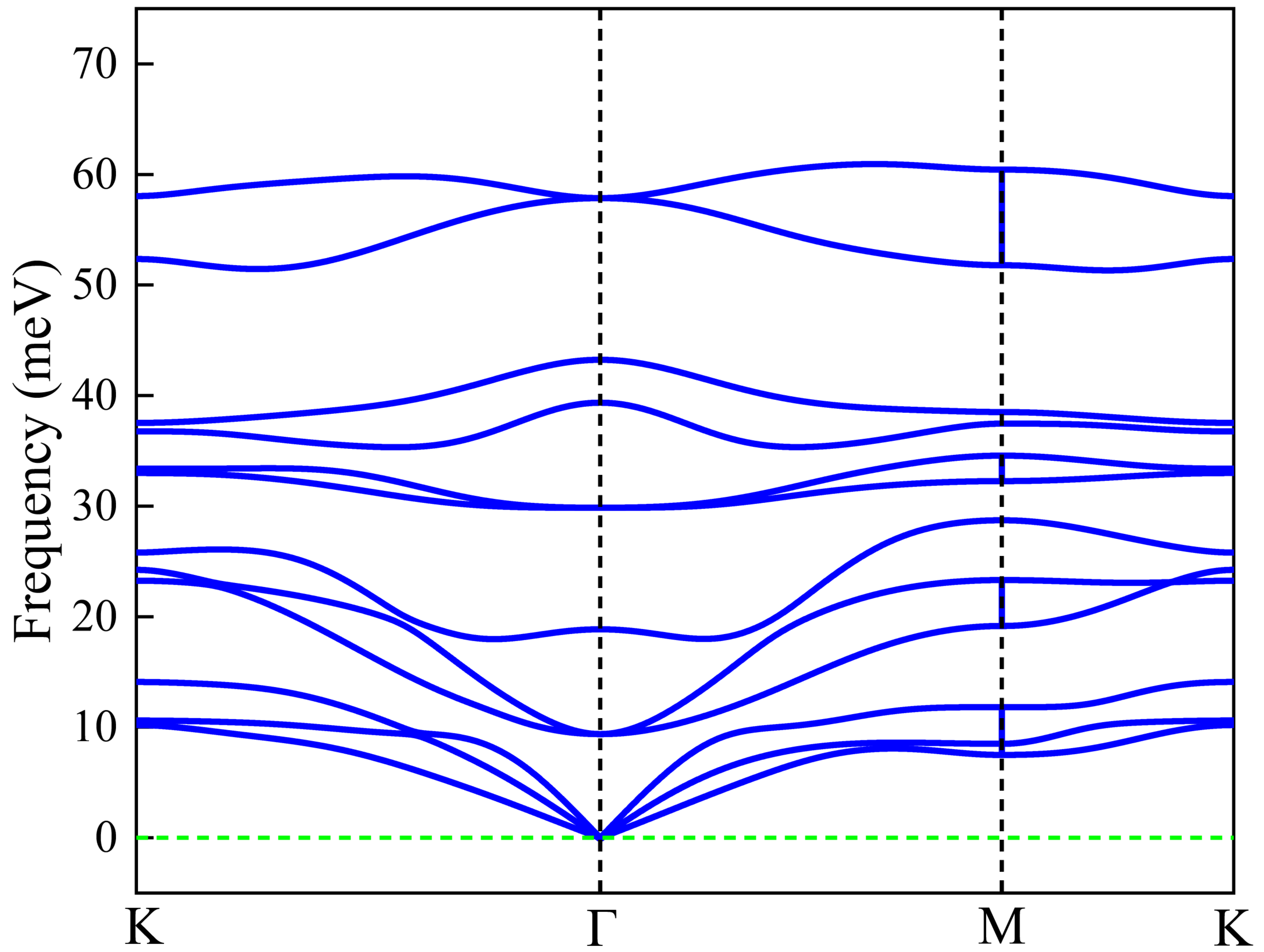}
\caption*{Figure S23. Harmonic phonon dispersions of α-Ge\chemSub{2}NAs (left) and β-Ge\chemSub{2}NAs (right).}
\end{figure}

\vfill
\begin{figure}[H]
\centering
\includegraphics[width=0.475\linewidth,height=54mm,keepaspectratio]{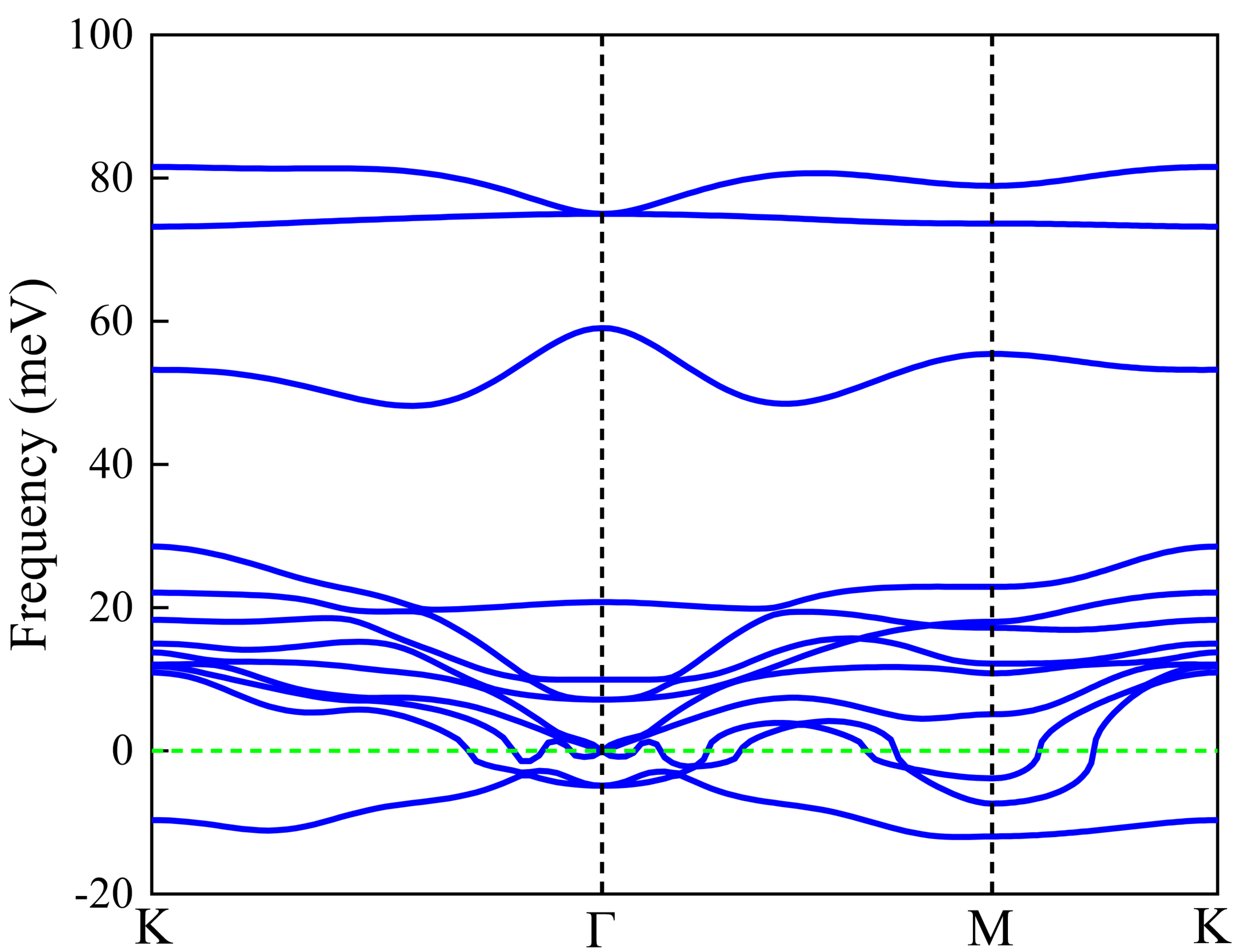}\hspace{0.015\linewidth}\includegraphics[width=0.475\linewidth,height=54mm,keepaspectratio]{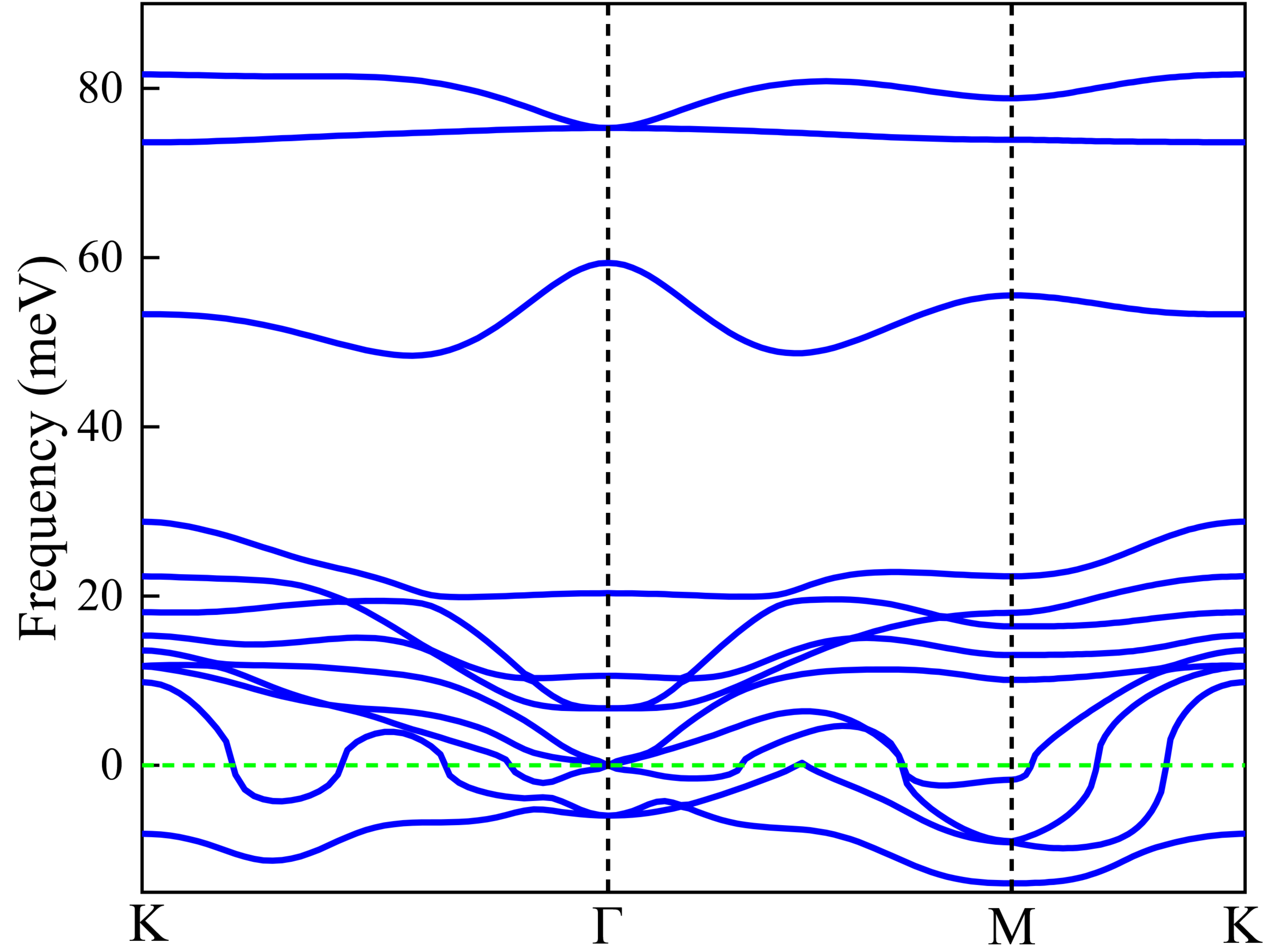}
\caption*{Figure S24. Harmonic phonon dispersions of α-Ge\chemSub{2}NSb (left) and β-Ge\chemSub{2}NSb (right).}
\end{figure}

\clearpage
\begin{figure}[H]
\centering
\includegraphics[width=0.475\linewidth,height=54mm,keepaspectratio]{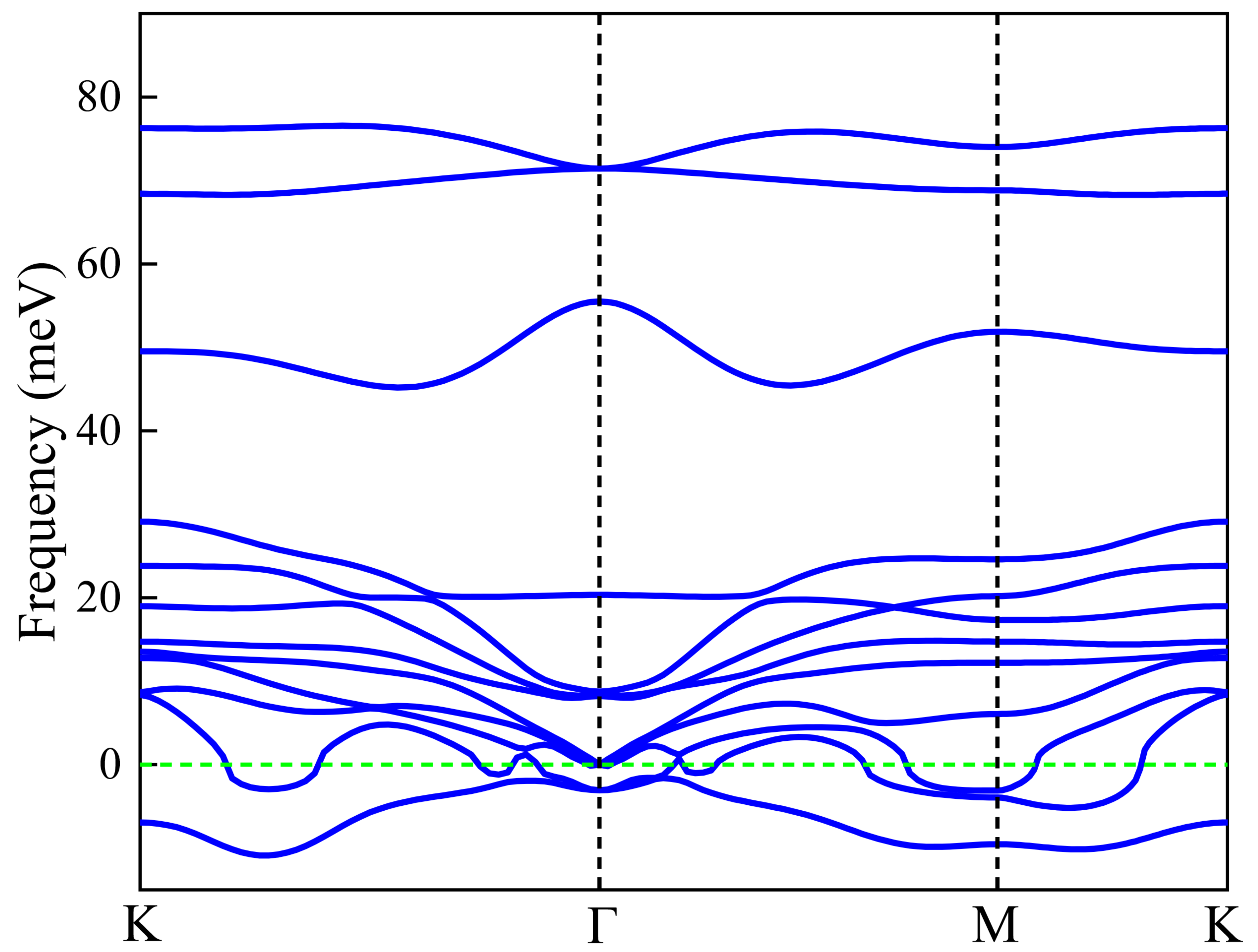}\hspace{0.015\linewidth}\includegraphics[width=0.475\linewidth,height=54mm,keepaspectratio]{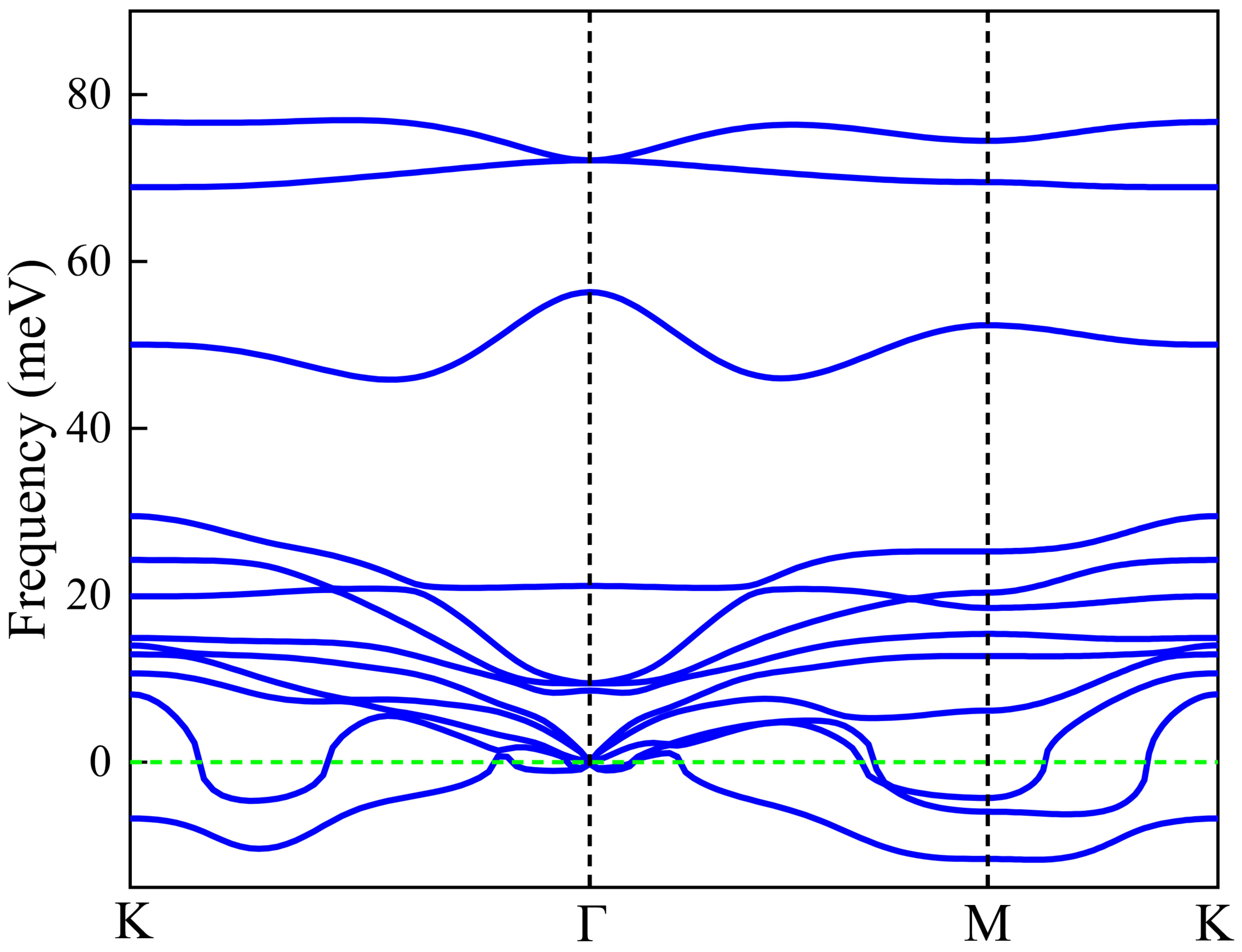}
\caption*{Figure S25. Harmonic phonon dispersions of α-Ge\chemSub{2}NBi (left) and β-Ge\chemSub{2}NBi (right).}
\end{figure}

\vfill
\begin{figure}[H]
\centering
\includegraphics[width=0.475\linewidth,height=54mm,keepaspectratio]{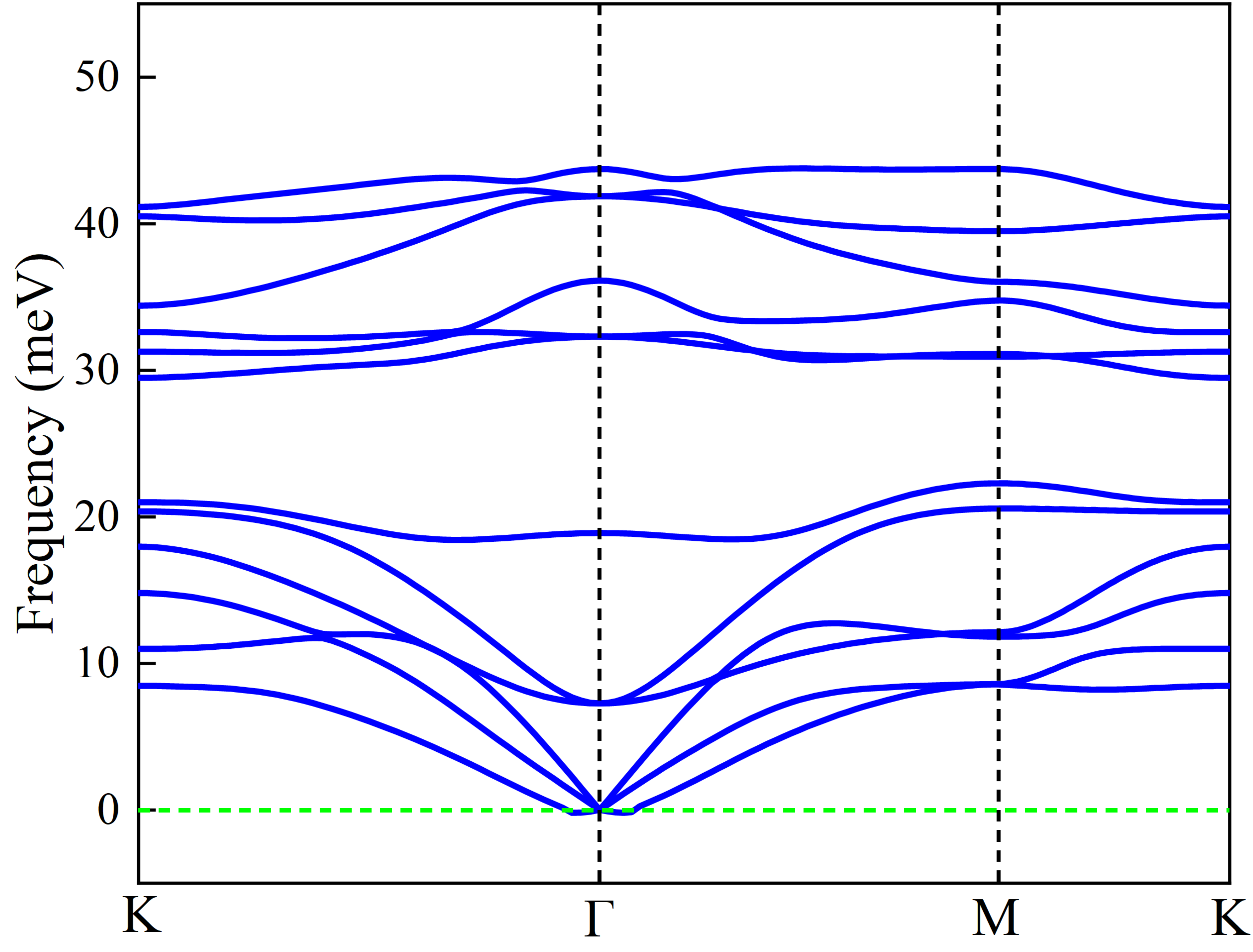}\hspace{0.015\linewidth}\includegraphics[width=0.475\linewidth,height=54mm,keepaspectratio]{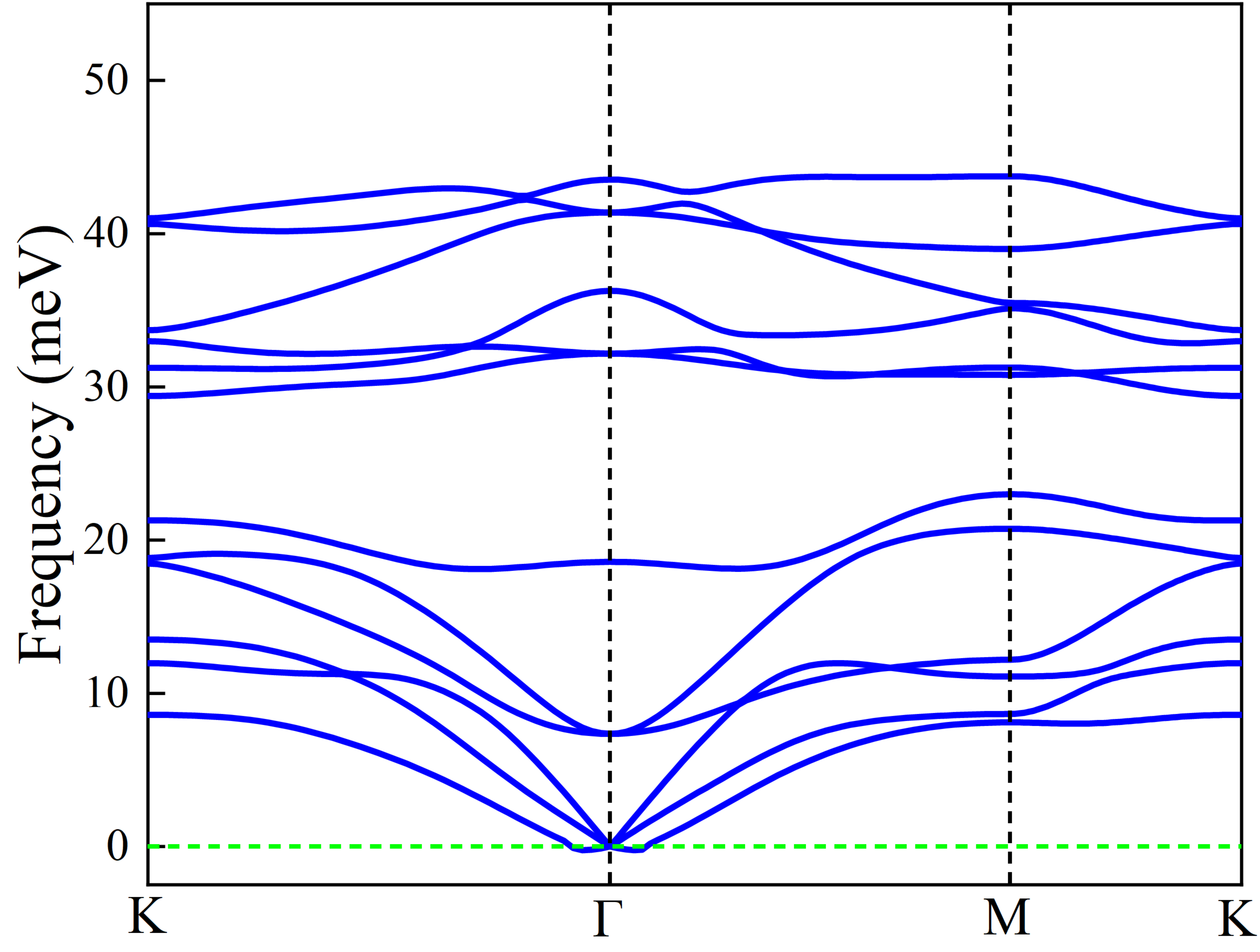}
\caption*{Figure S26. Harmonic phonon dispersions of α-Ge\chemSub{2}PAs (left) and β-Ge\chemSub{2}PAs (right).}
\end{figure}

\vfill
\begin{figure}[H]
\centering
\includegraphics[width=0.475\linewidth,height=54mm,keepaspectratio]{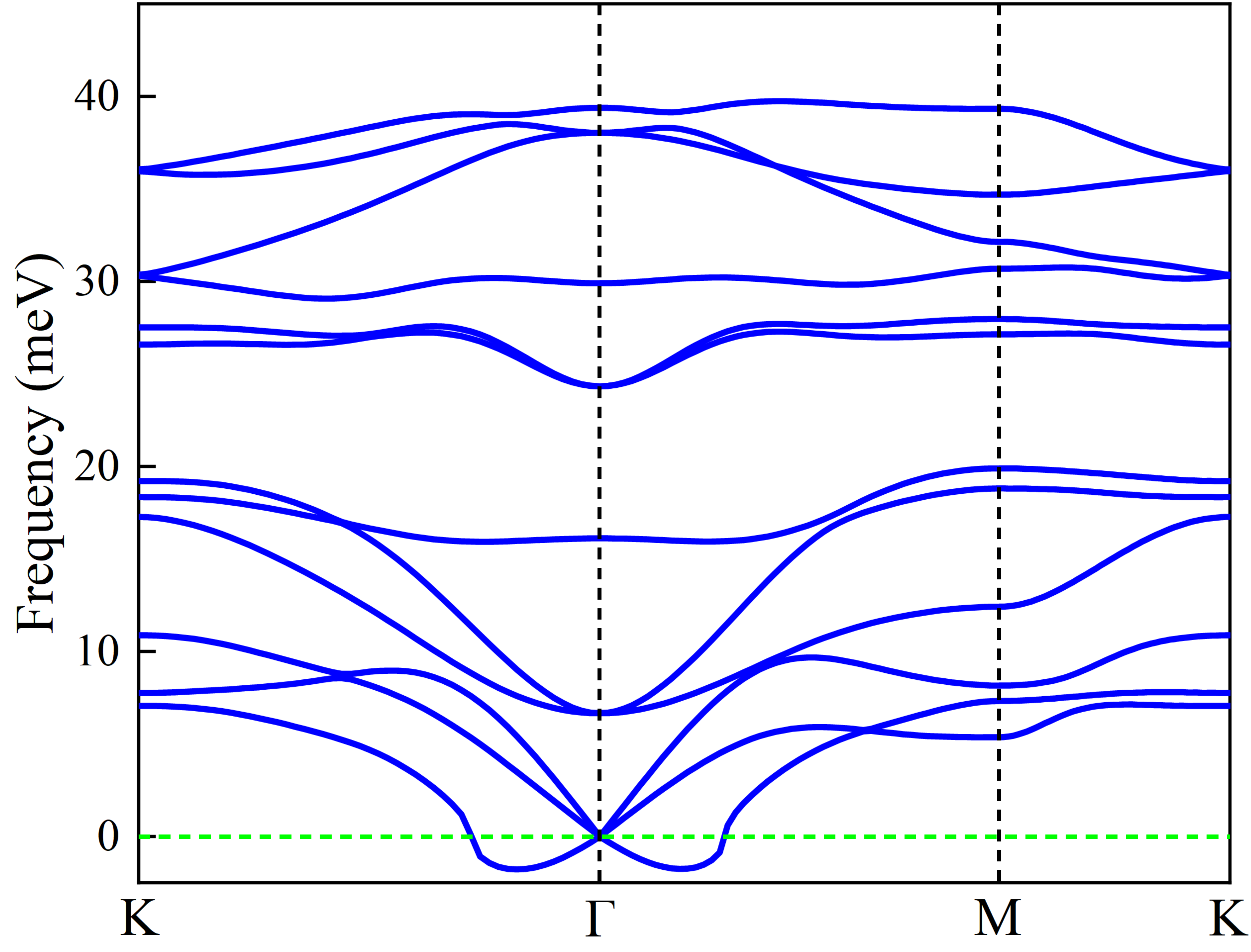}\hspace{0.015\linewidth}\includegraphics[width=0.475\linewidth,height=54mm,keepaspectratio]{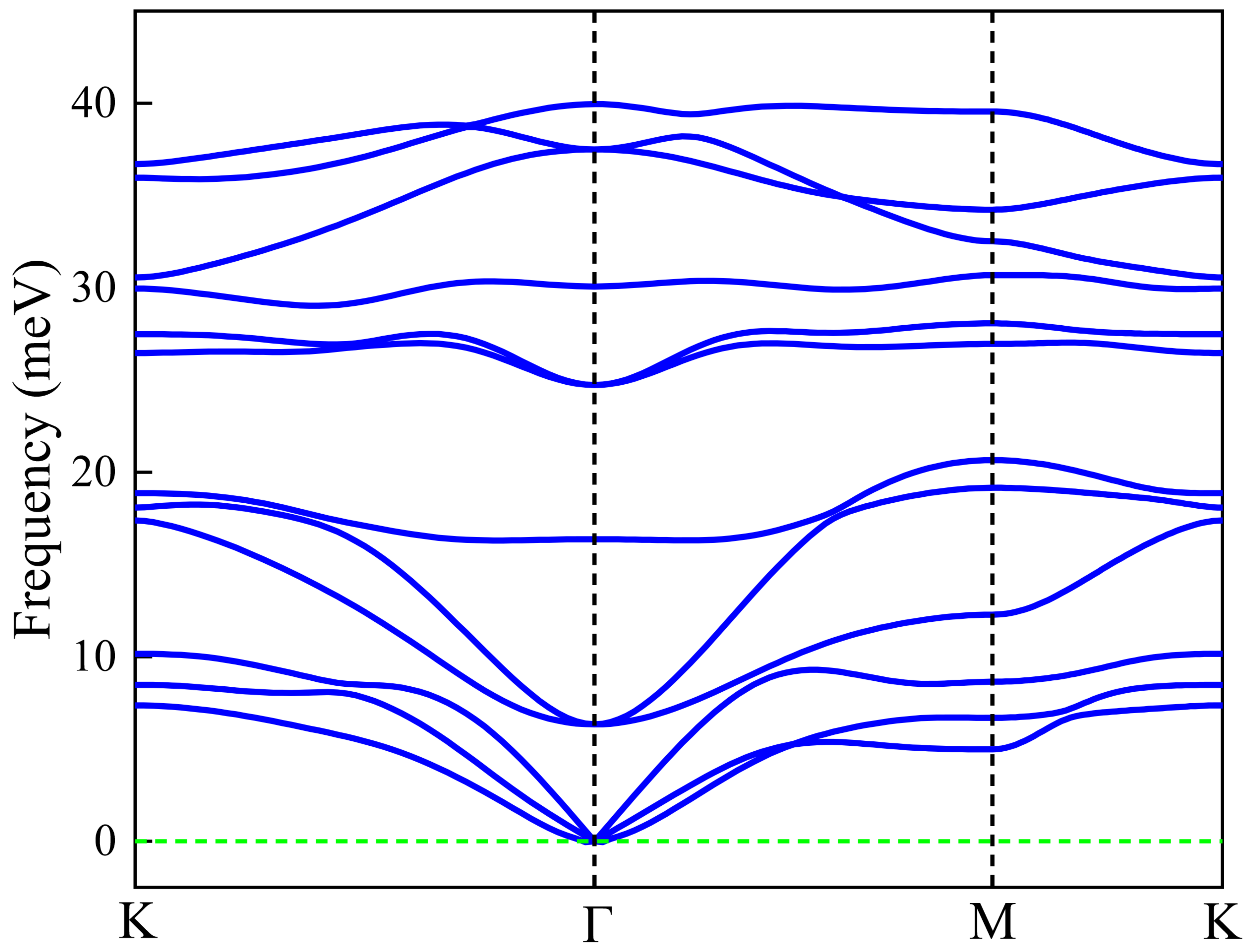}
\caption*{Figure S27. Harmonic phonon dispersions of α-Ge\chemSub{2}PSb (left) and β-Ge\chemSub{2}PSb (right).}
\end{figure}

\clearpage
\begin{figure}[H]
\centering
\includegraphics[width=0.475\linewidth,height=54mm,keepaspectratio]{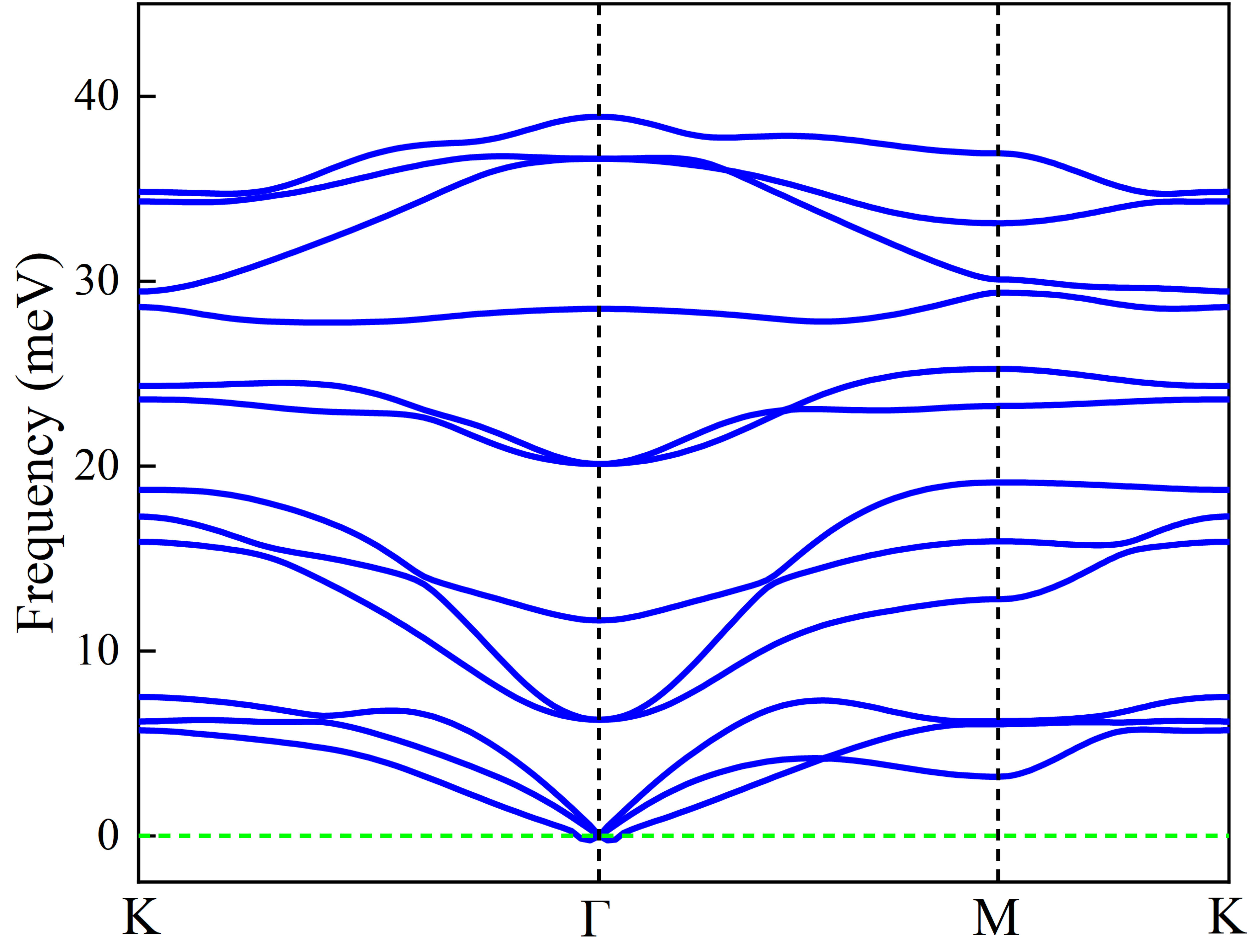}\hspace{0.015\linewidth}\includegraphics[width=0.475\linewidth,height=54mm,keepaspectratio]{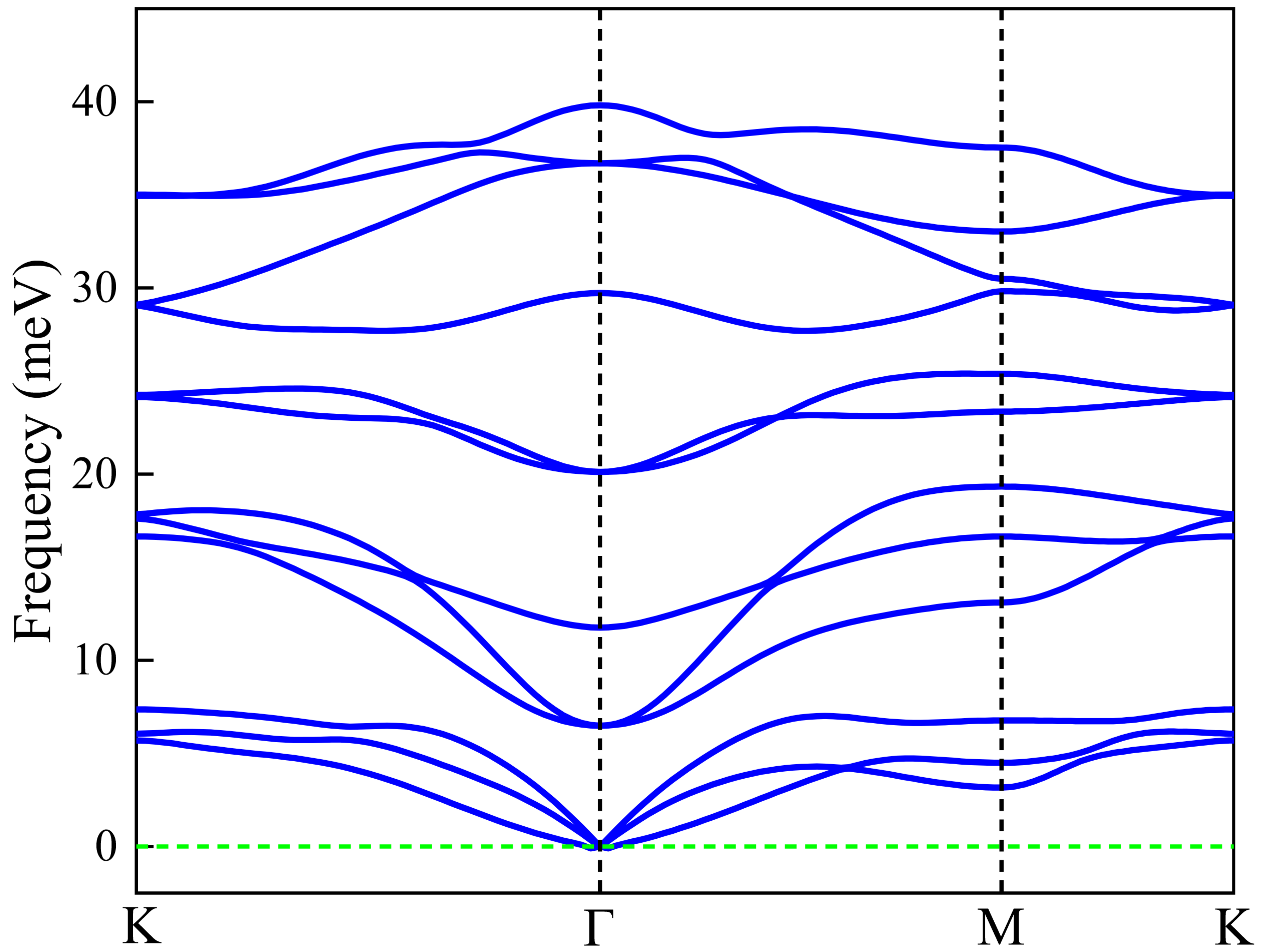}
\caption*{Figure S28. Harmonic phonon dispersions of α-Ge\chemSub{2}PBi (left) and β-Ge\chemSub{2}PBi (right).}
\end{figure}

\vfill
\begin{figure}[H]
\centering
\includegraphics[width=0.475\linewidth,height=54mm,keepaspectratio]{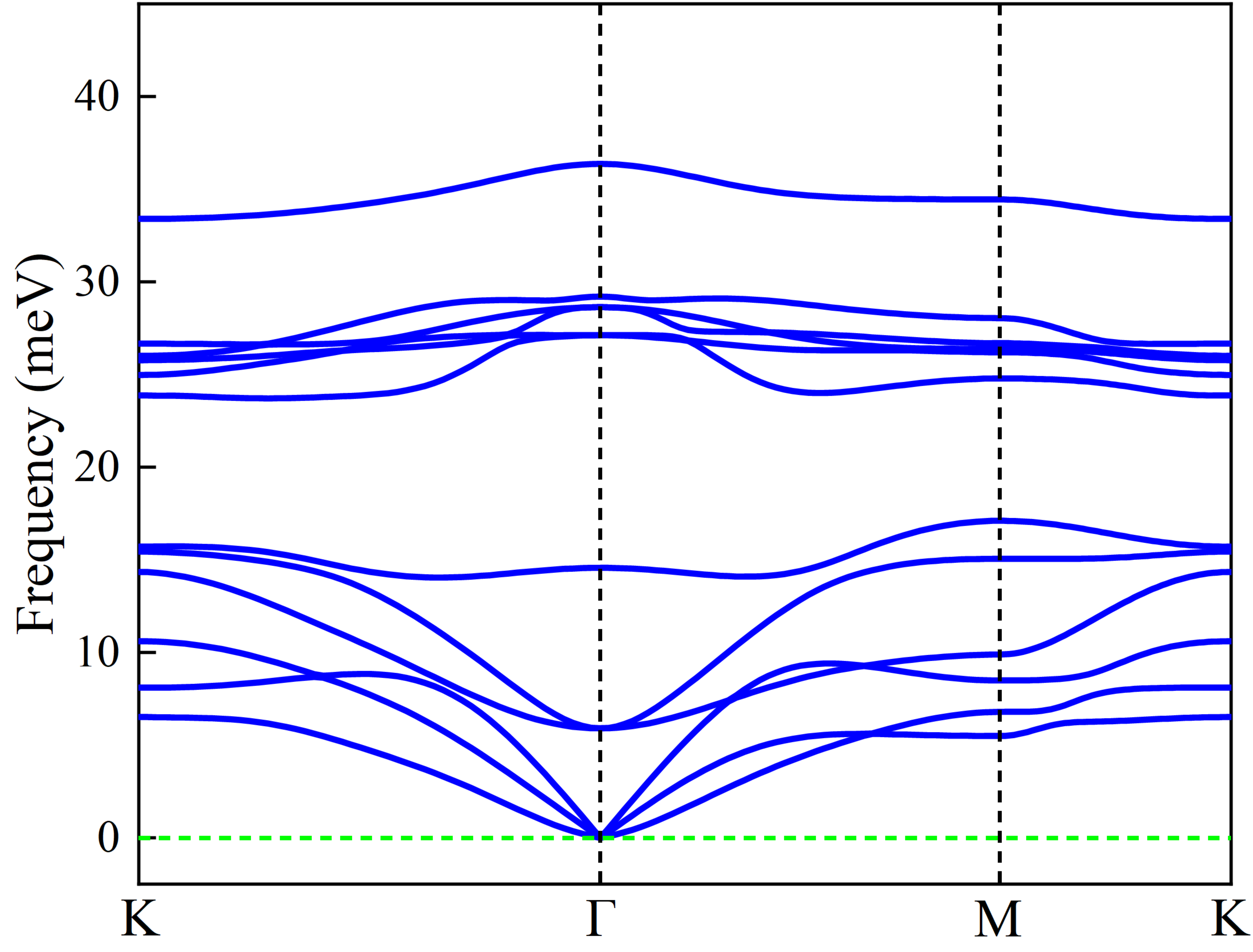}\hspace{0.015\linewidth}\includegraphics[width=0.475\linewidth,height=54mm,keepaspectratio]{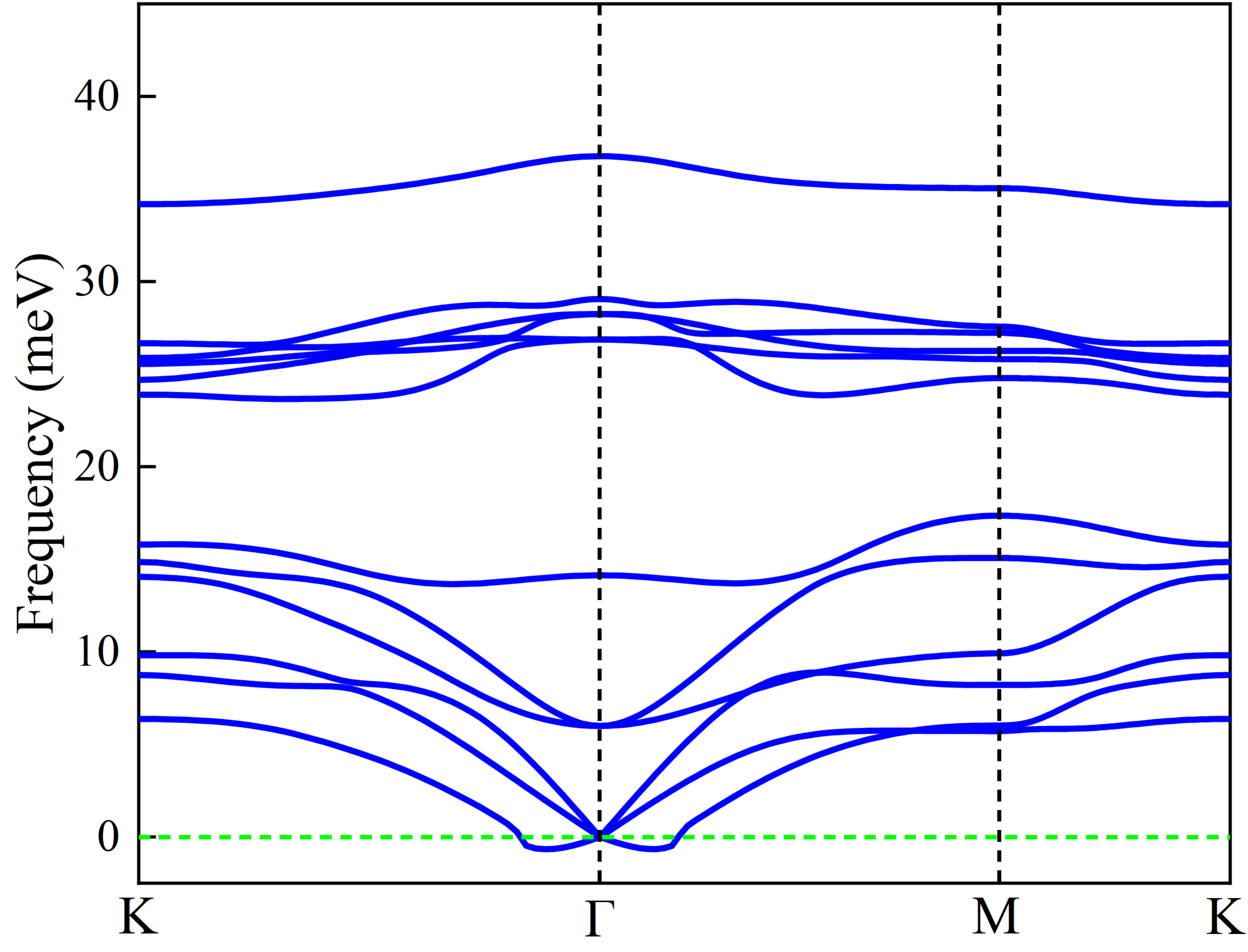}
\caption*{Figure S29. Harmonic phonon dispersions of α-Ge\chemSub{2}AsSb (left) and β-Ge\chemSub{2}AsSb (right).}
\end{figure}

\vfill
\begin{figure}[H]
\centering
\includegraphics[width=0.475\linewidth,height=54mm,keepaspectratio]{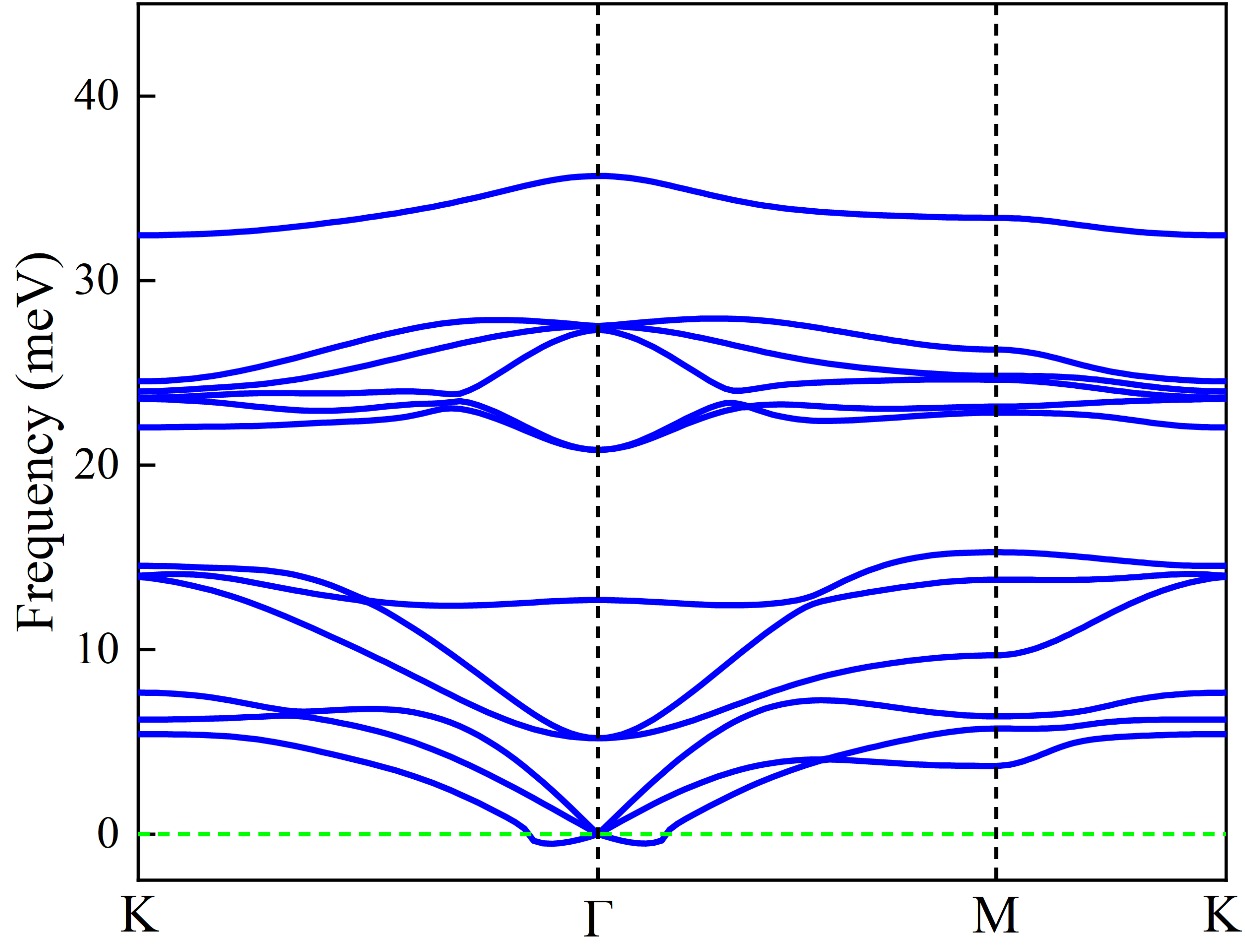}\hspace{0.015\linewidth}\includegraphics[width=0.475\linewidth,height=54mm,keepaspectratio]{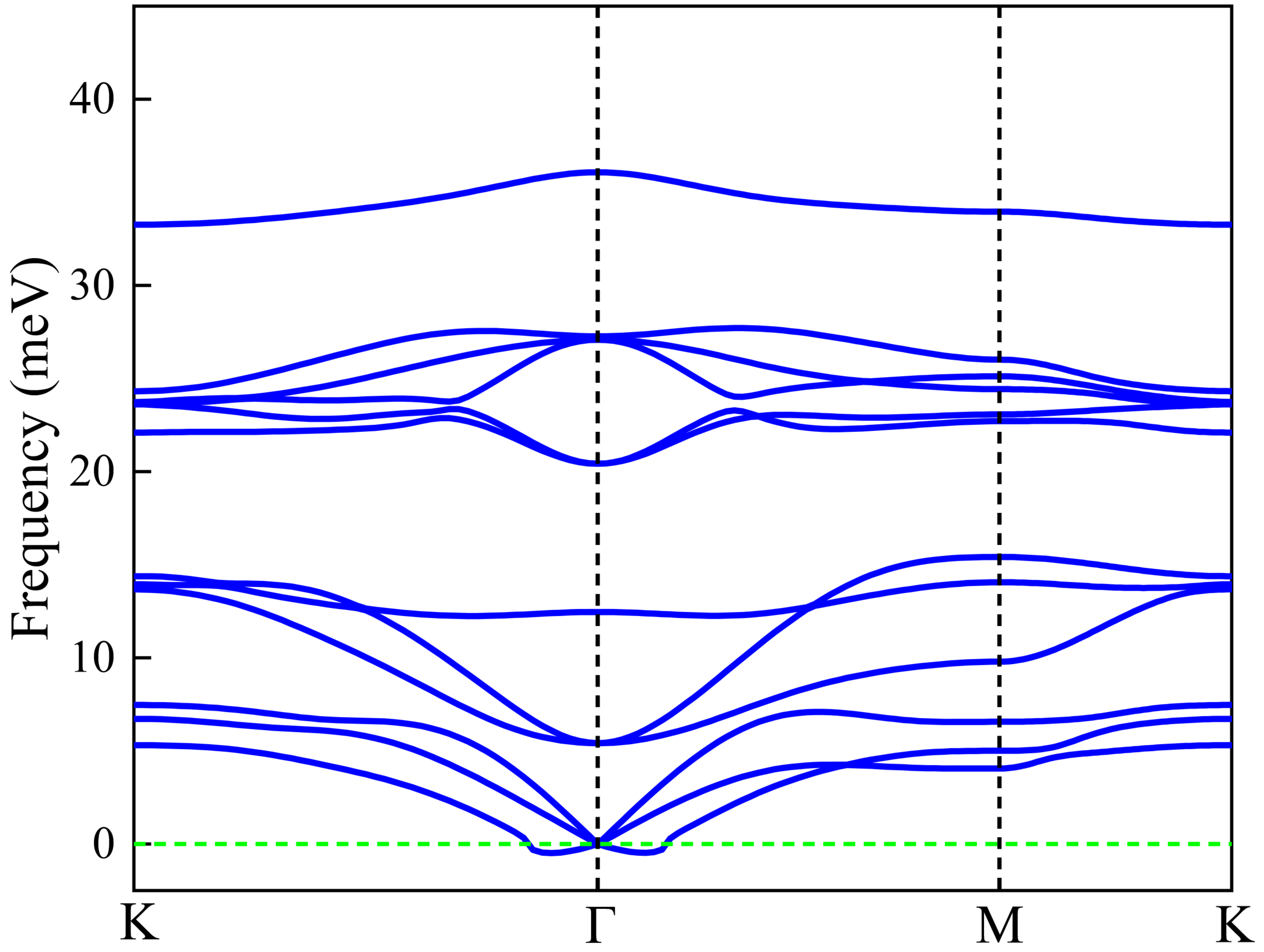}
\caption*{Figure S30. Harmonic phonon dispersions of α-Ge\chemSub{2}AsBi (left) and β-Ge\chemSub{2}AsBi (right).}
\end{figure}

\clearpage
\begin{figure}[H]
\centering
\includegraphics[width=0.475\linewidth,height=54mm,keepaspectratio]{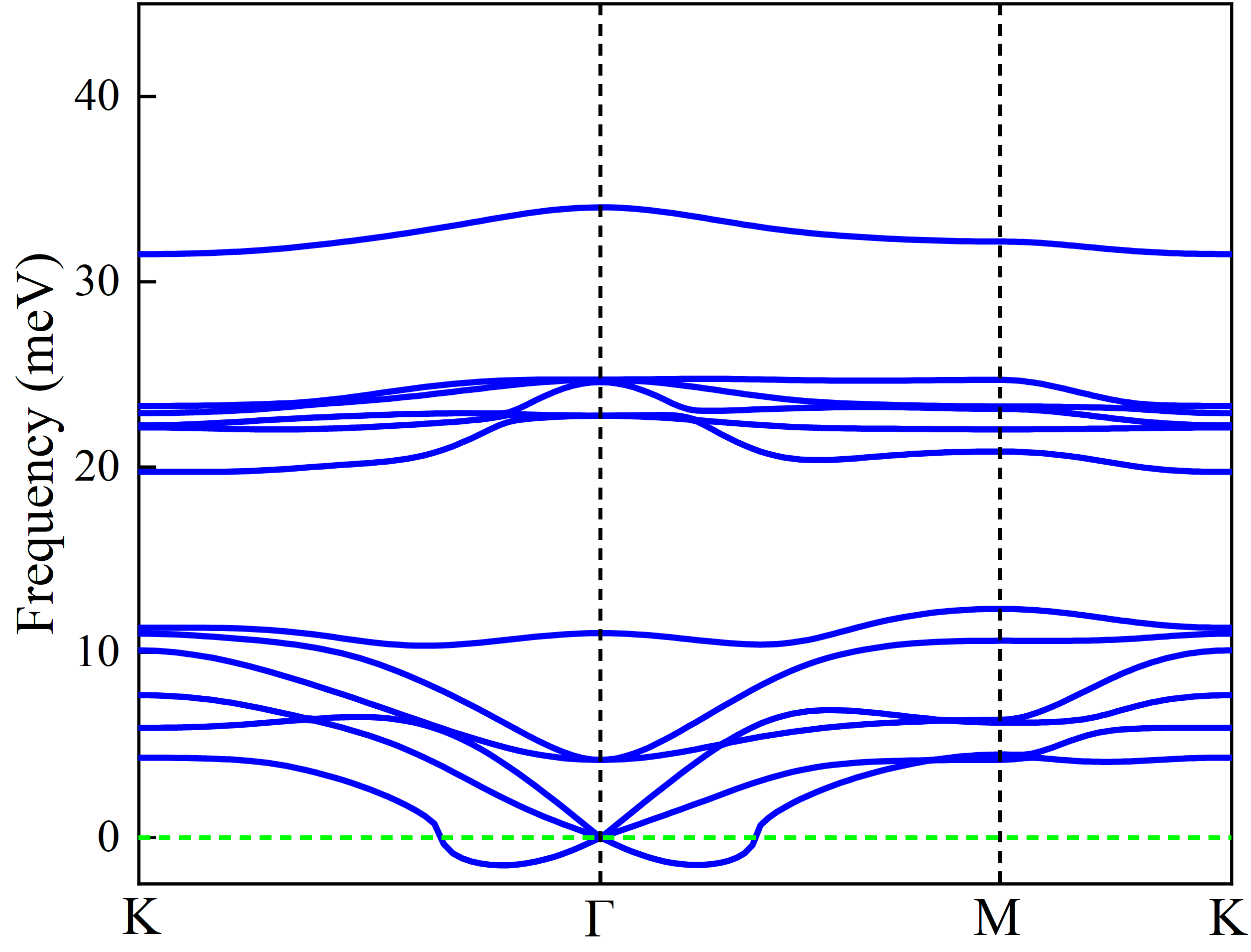}\hspace{0.015\linewidth}\includegraphics[width=0.475\linewidth,height=54mm,keepaspectratio]{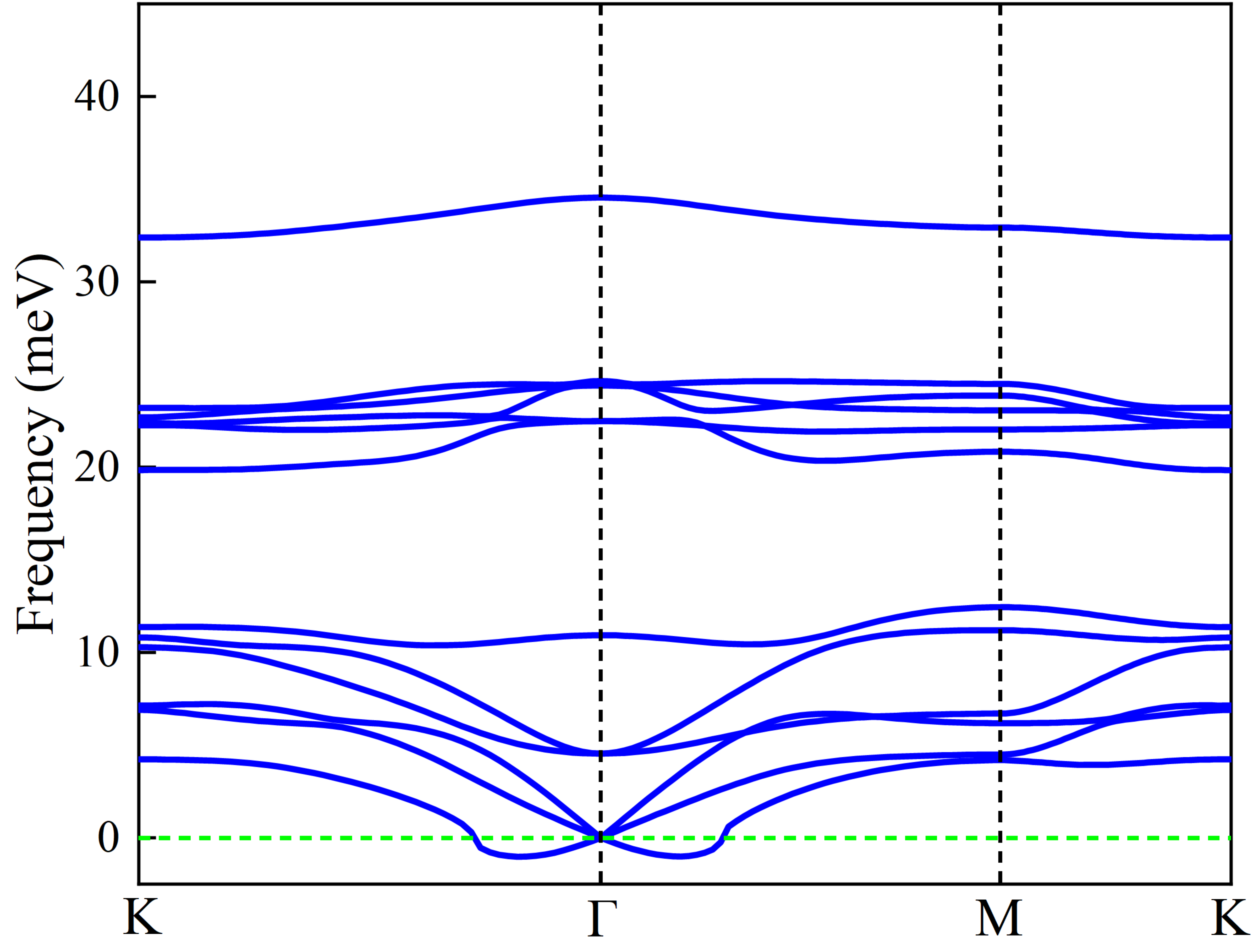}
\caption*{Figure S31. Harmonic phonon dispersions of α-Ge\chemSub{2}SbBi (left) and β-Ge\chemSub{2}SbBi (right).}
\end{figure}

\vfill
\begin{figure}[H]
\centering
\includegraphics[width=0.475\linewidth,height=54mm,keepaspectratio]{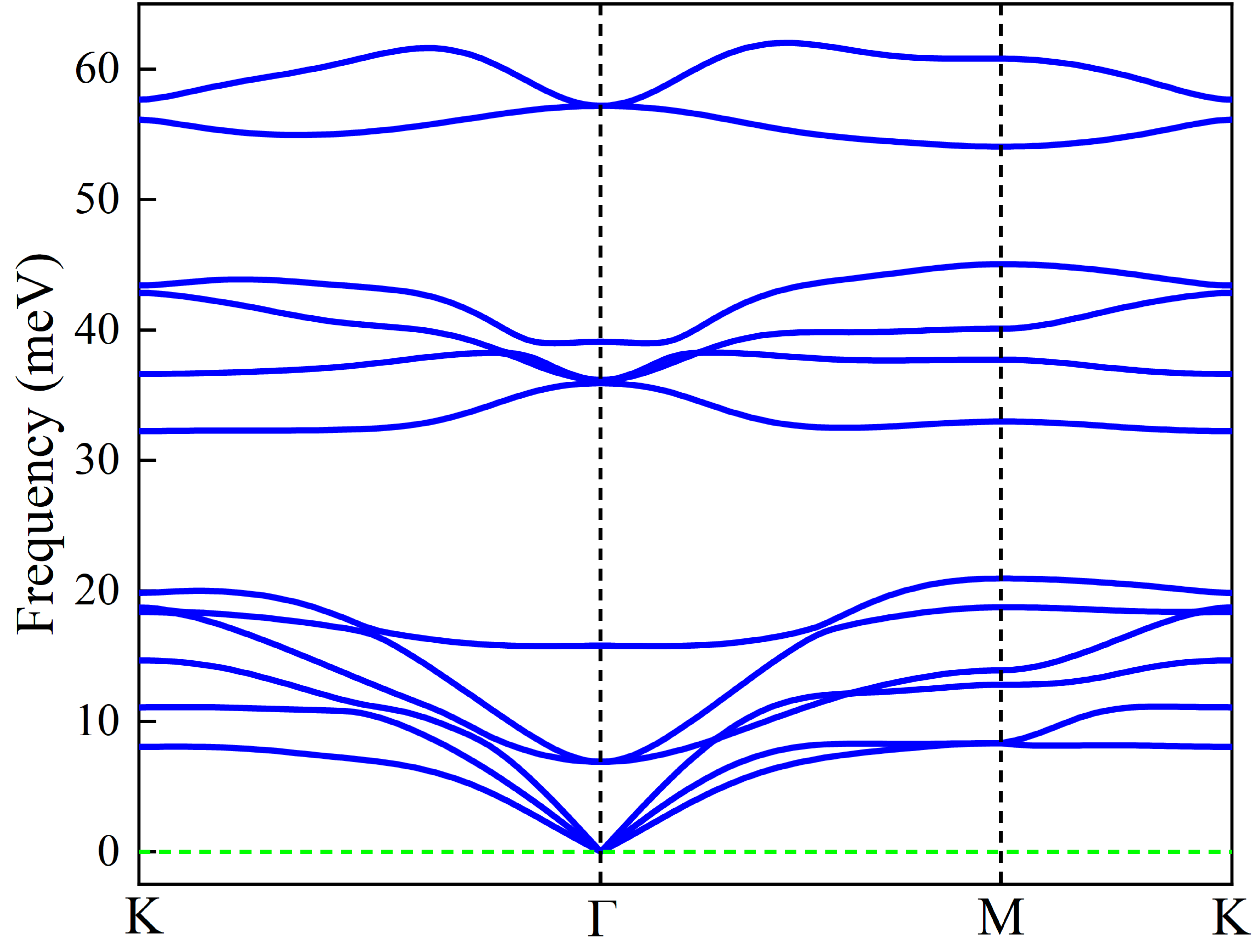}\hspace{0.015\linewidth}\includegraphics[width=0.475\linewidth,height=54mm,keepaspectratio]{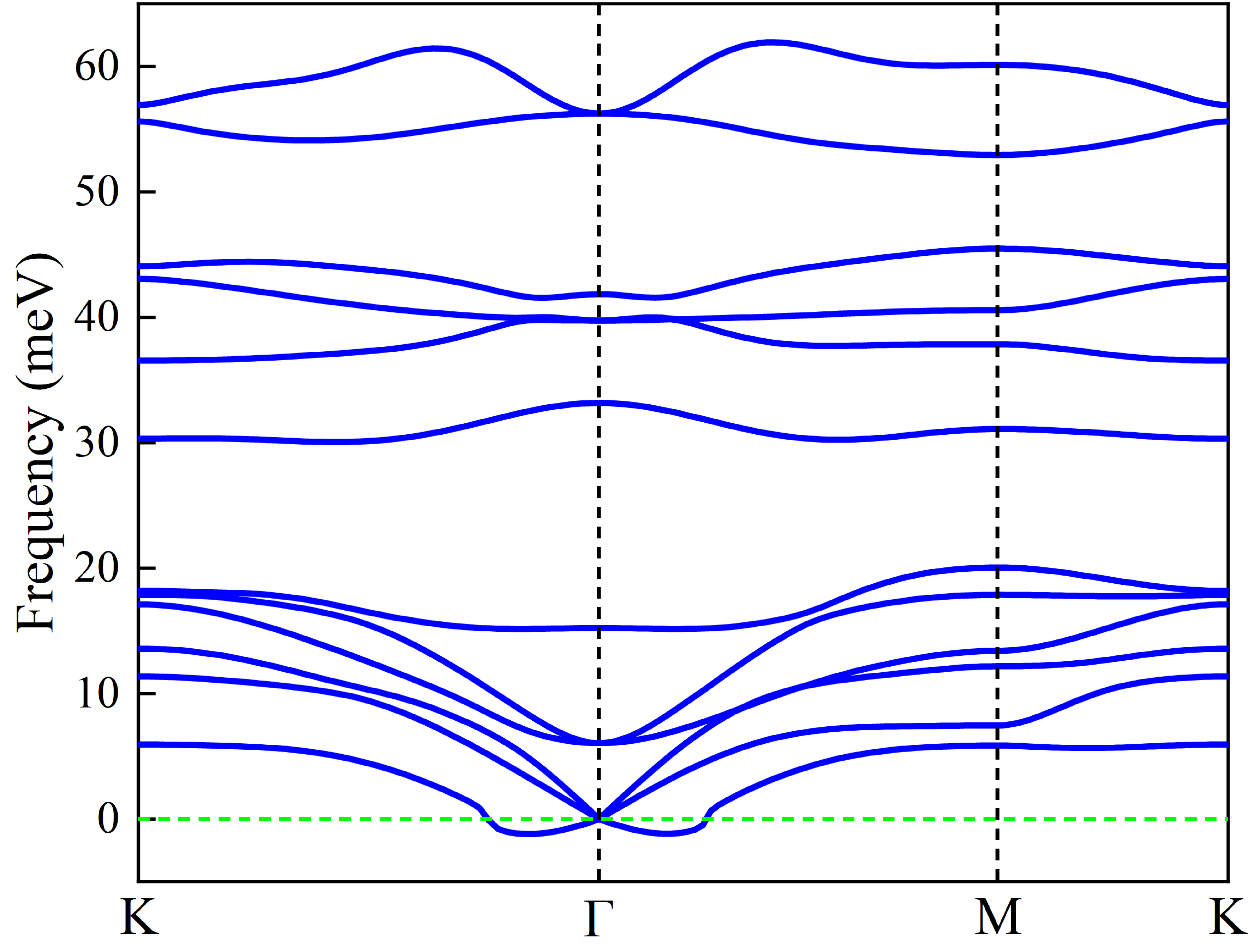}
\caption*{Figure S32. Harmonic phonon dispersions of α-Sn\chemSub{2}NP (left) and β-Sn\chemSub{2}NP (right).}
\end{figure}

\vfill
\begin{figure}[H]
\centering
\includegraphics[width=0.475\linewidth,height=54mm,keepaspectratio]{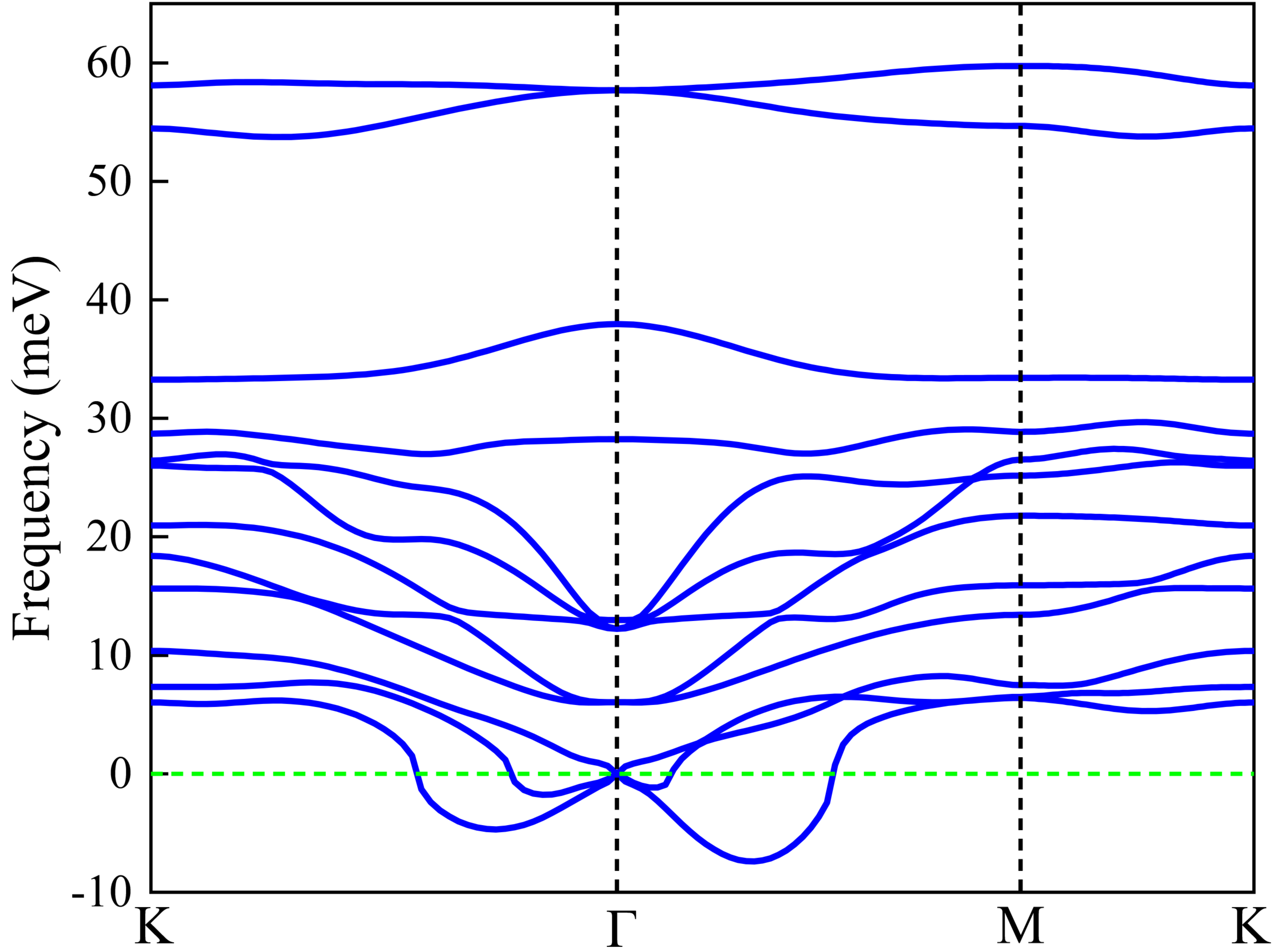}\hspace{0.015\linewidth}\includegraphics[width=0.475\linewidth,height=54mm,keepaspectratio]{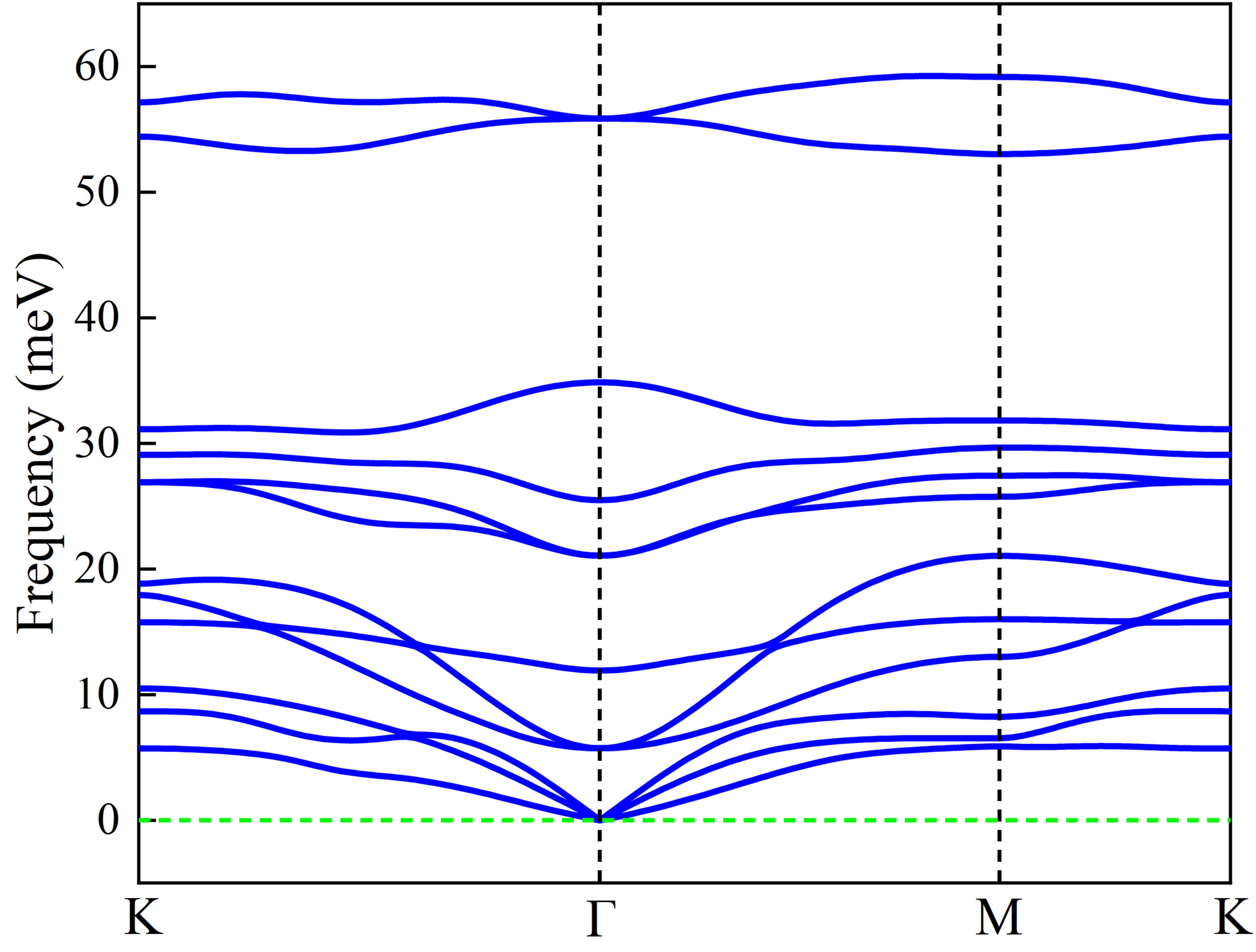}
\caption*{Figure S33. Harmonic phonon dispersions of α-Sn\chemSub{2}NAs (left) and β-Sn\chemSub{2}NAs (right).}
\end{figure}

\clearpage
\begin{figure}[H]
\centering
\includegraphics[width=0.475\linewidth,height=54mm,keepaspectratio]{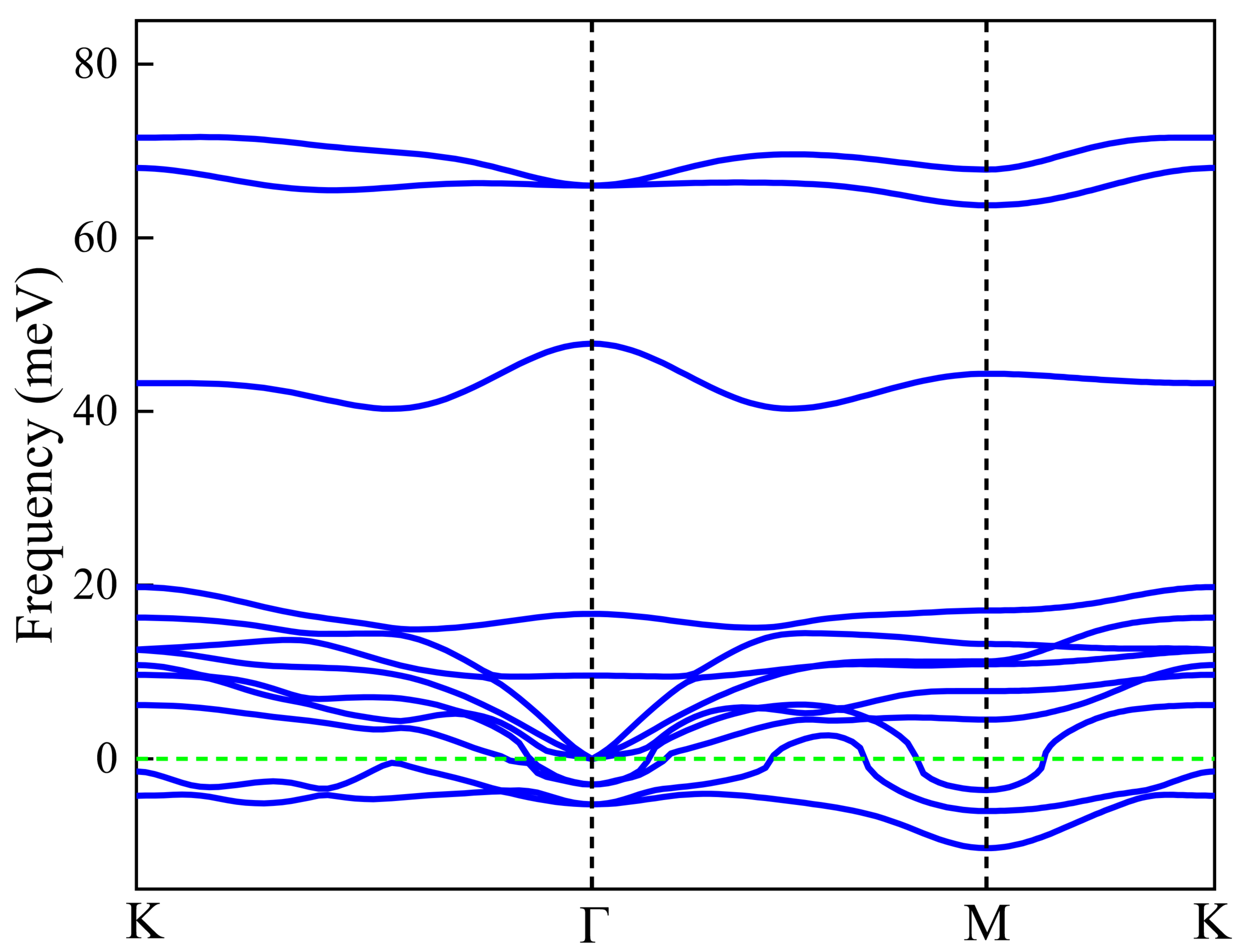}\hspace{0.015\linewidth}\includegraphics[width=0.475\linewidth,height=54mm,keepaspectratio]{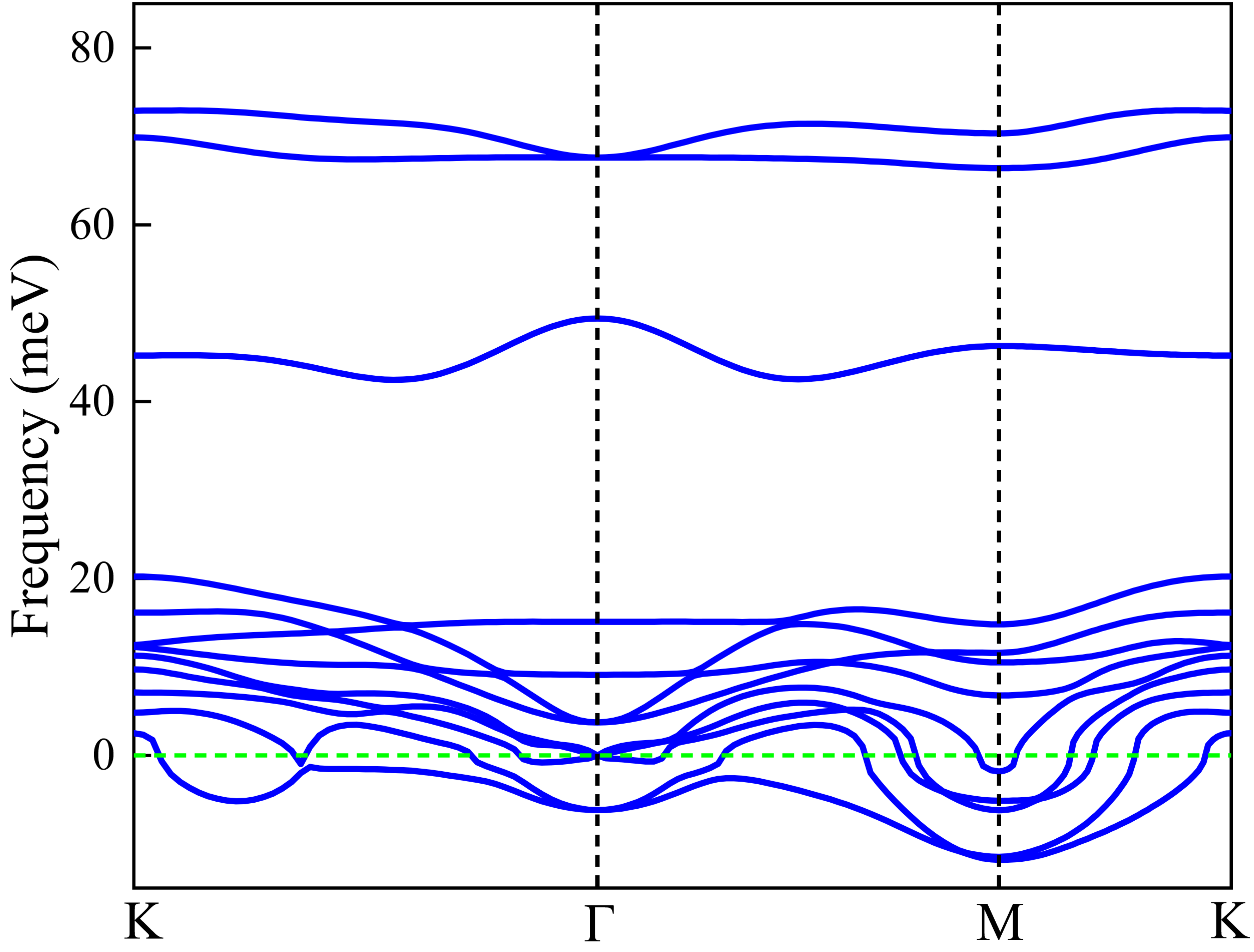}
\caption*{Figure S34. Harmonic phonon dispersions of α-Sn\chemSub{2}NSb (left) and β-Sn\chemSub{2}NSb (right).}
\end{figure}

\vfill
\begin{figure}[H]
\centering
\includegraphics[width=0.475\linewidth,height=54mm,keepaspectratio]{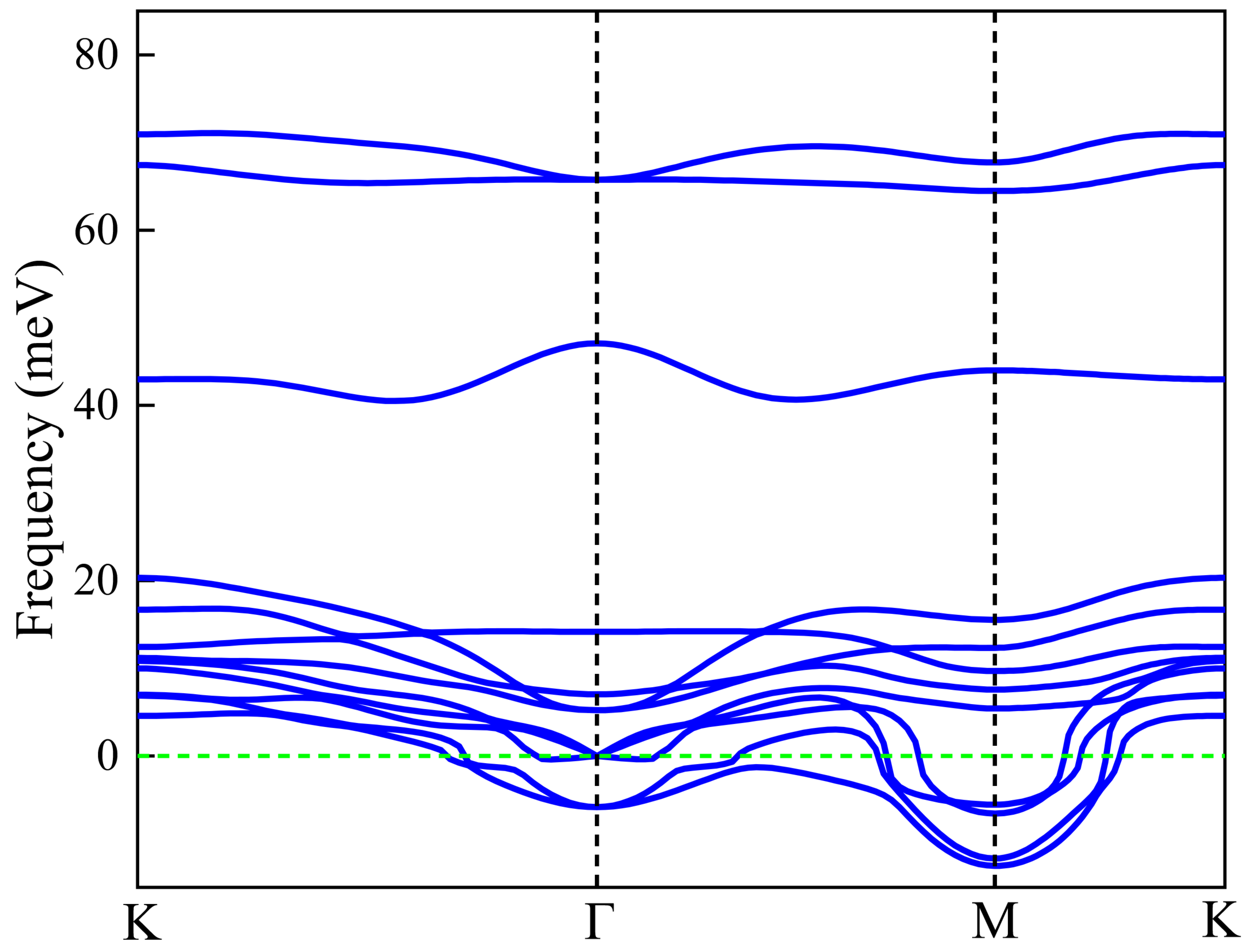}\hspace{0.015\linewidth}\includegraphics[width=0.475\linewidth,height=54mm,keepaspectratio]{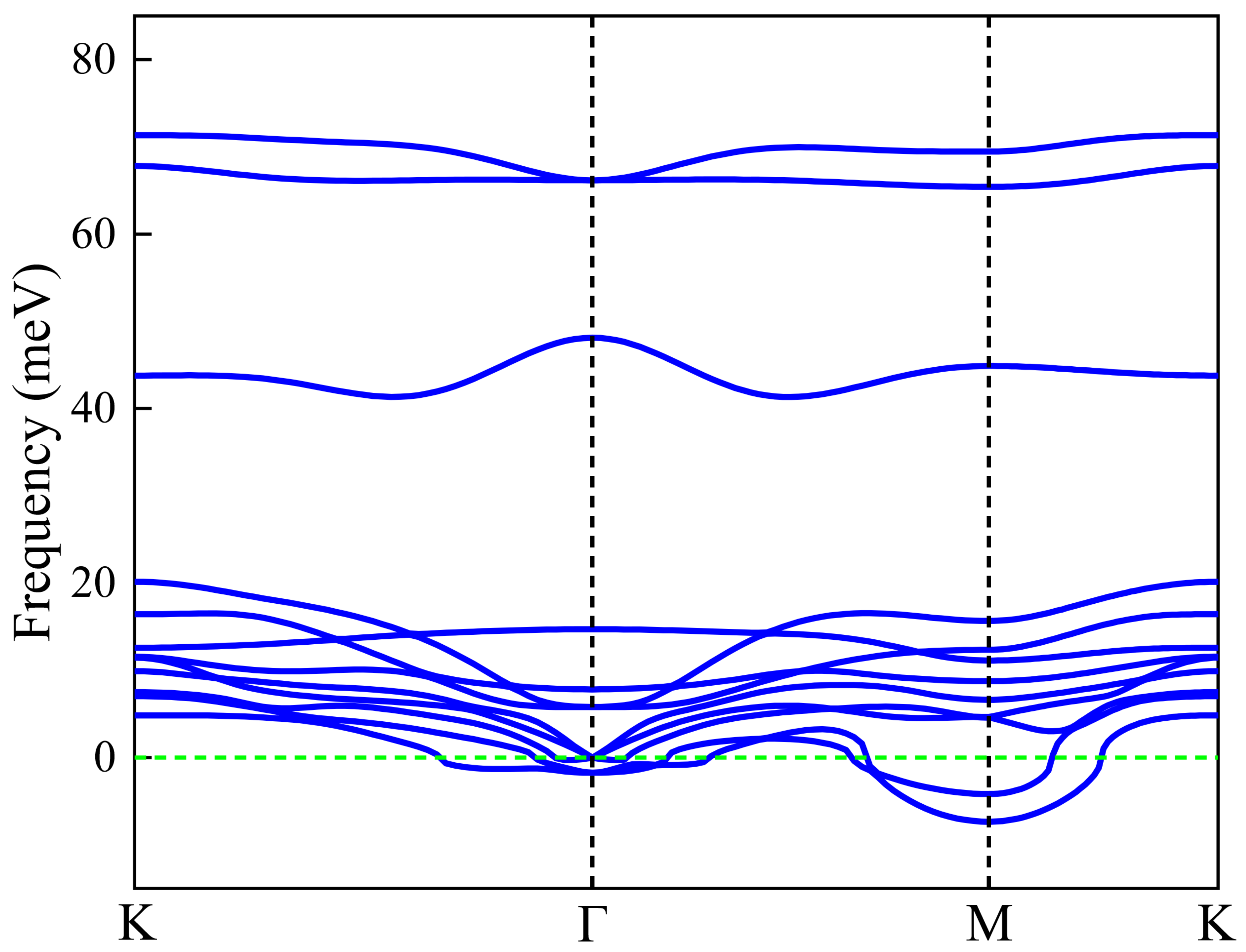}
\caption*{Figure S35. Harmonic phonon dispersions of α-Sn\chemSub{2}NBi (left) and β-Sn\chemSub{2}NBi (right).}
\end{figure}

\vfill
\begin{figure}[H]
\centering
\includegraphics[width=0.475\linewidth,height=54mm,keepaspectratio]{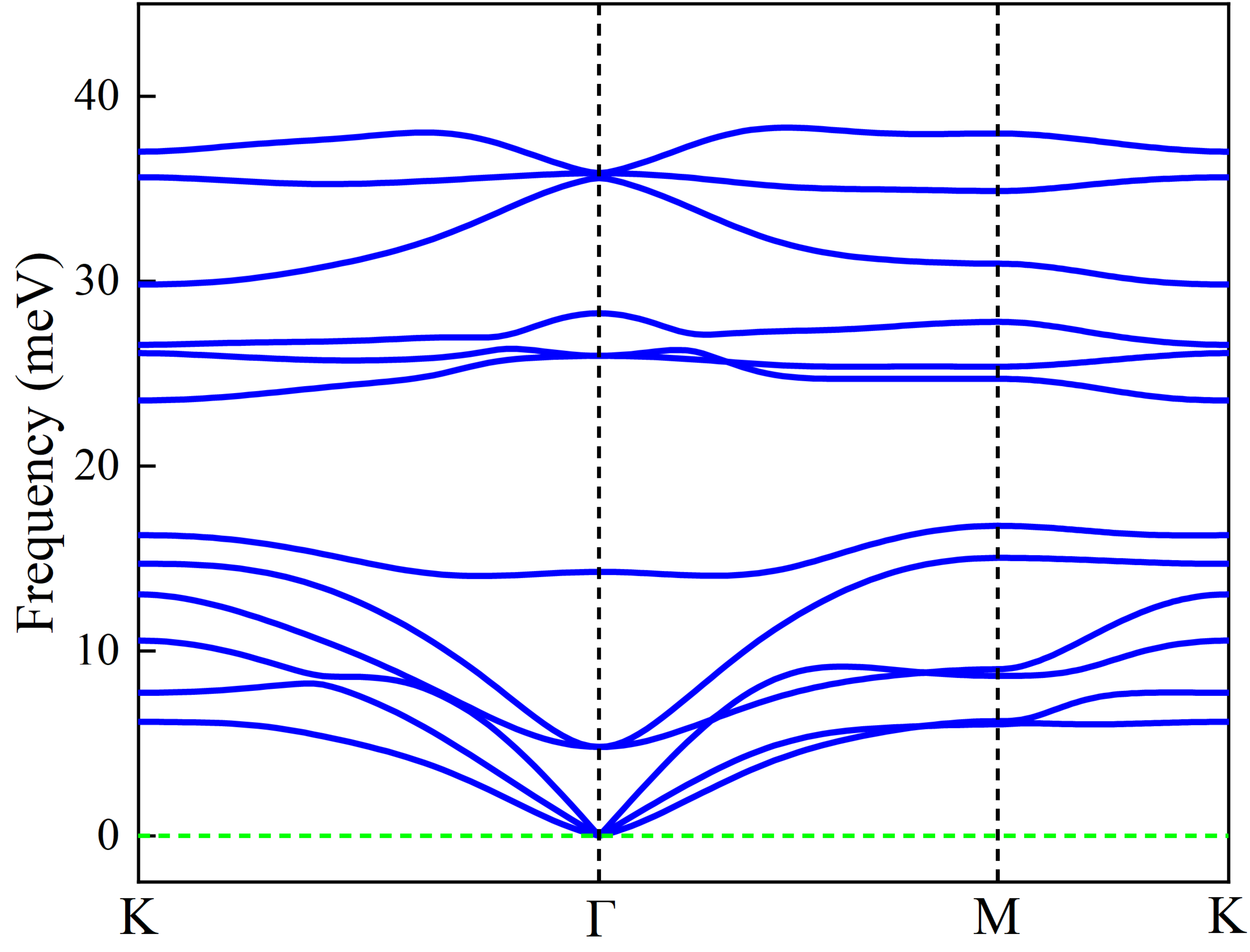}\hspace{0.015\linewidth}\includegraphics[width=0.475\linewidth,height=54mm,keepaspectratio]{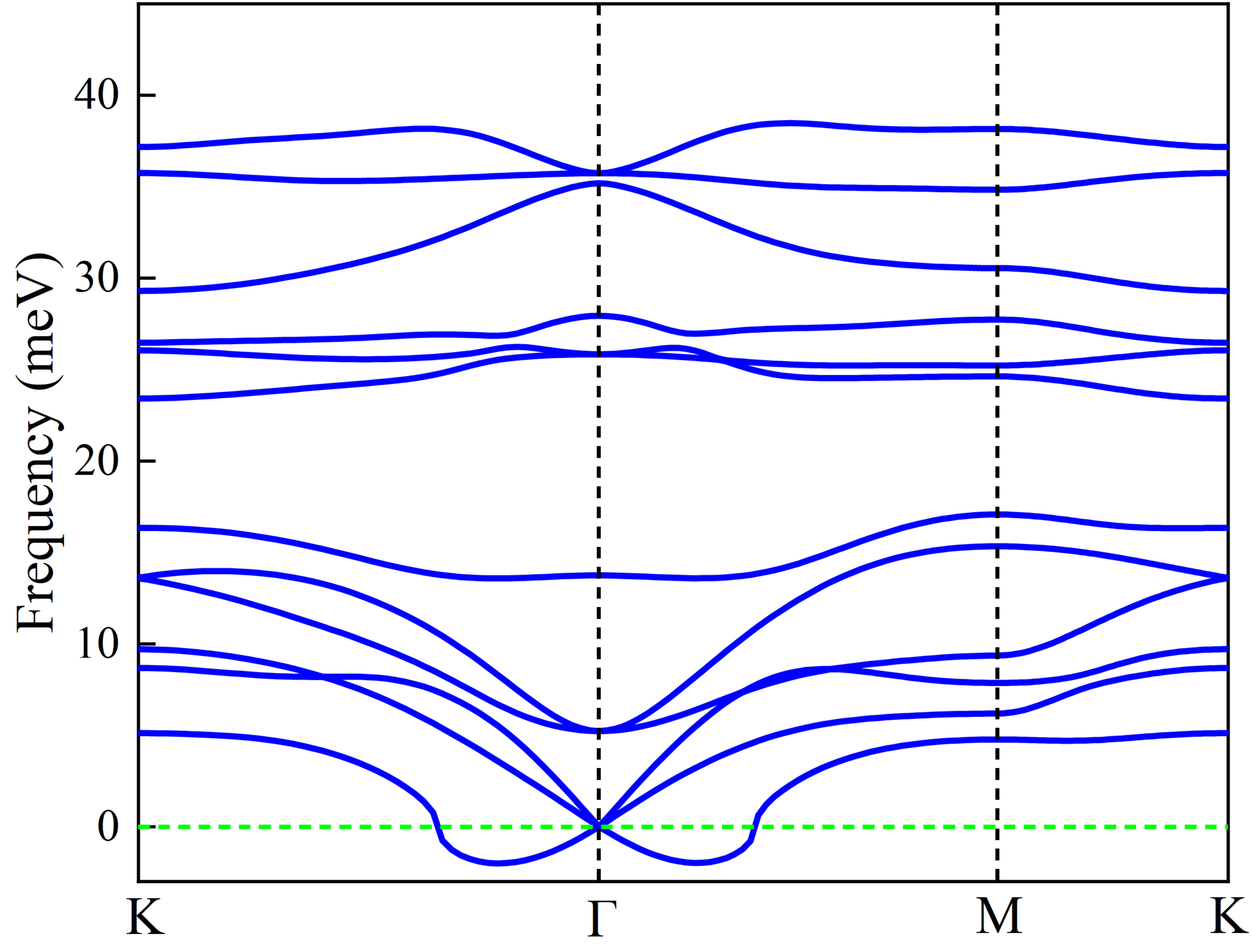}
\caption*{Figure S36. Harmonic phonon dispersions of α-Sn\chemSub{2}PAs (left) and β-Sn\chemSub{2}PAs (right).}
\end{figure}

\clearpage
\begin{figure}[H]
\centering
\includegraphics[width=0.475\linewidth,height=54mm,keepaspectratio]{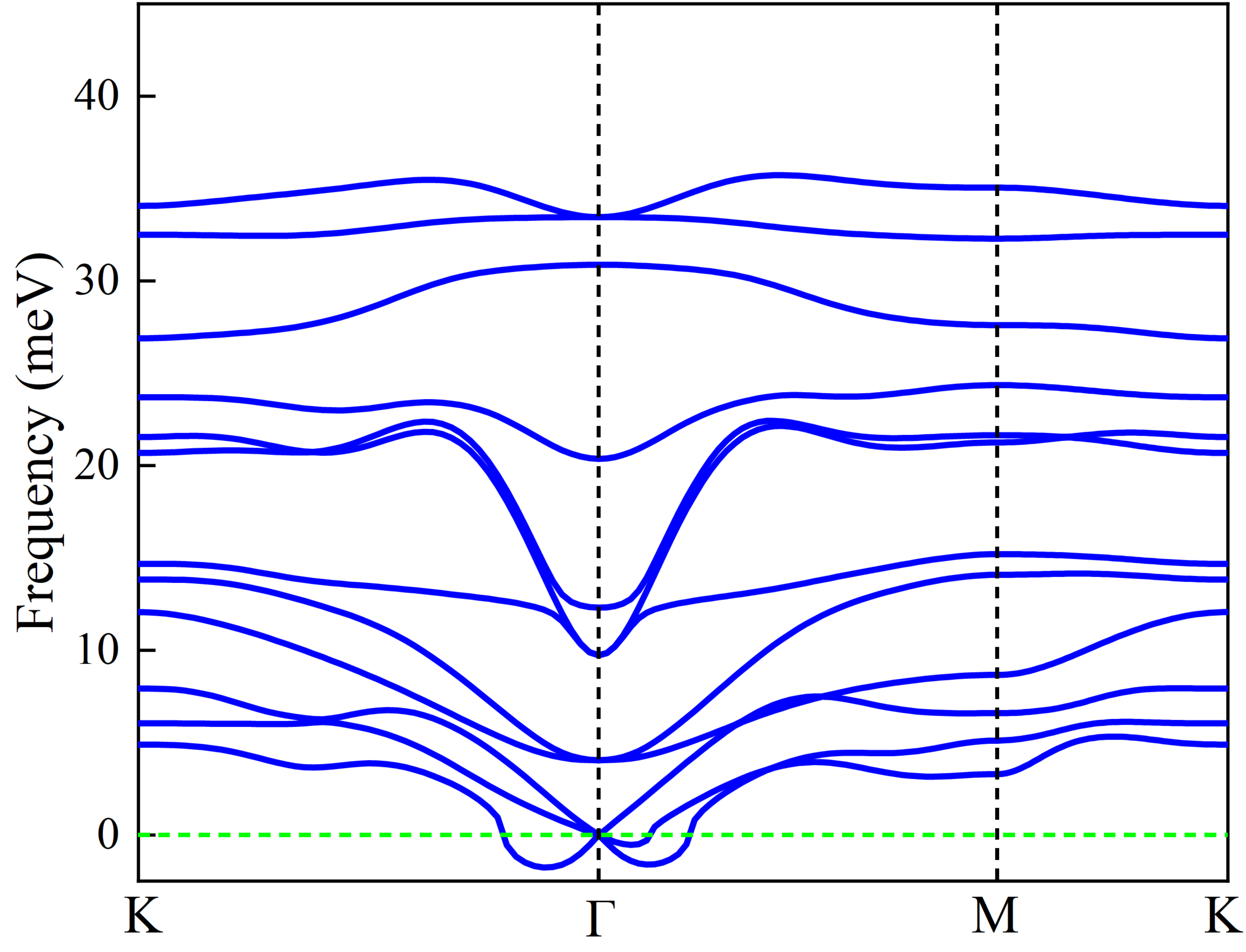}\hspace{0.015\linewidth}\includegraphics[width=0.475\linewidth,height=54mm,keepaspectratio]{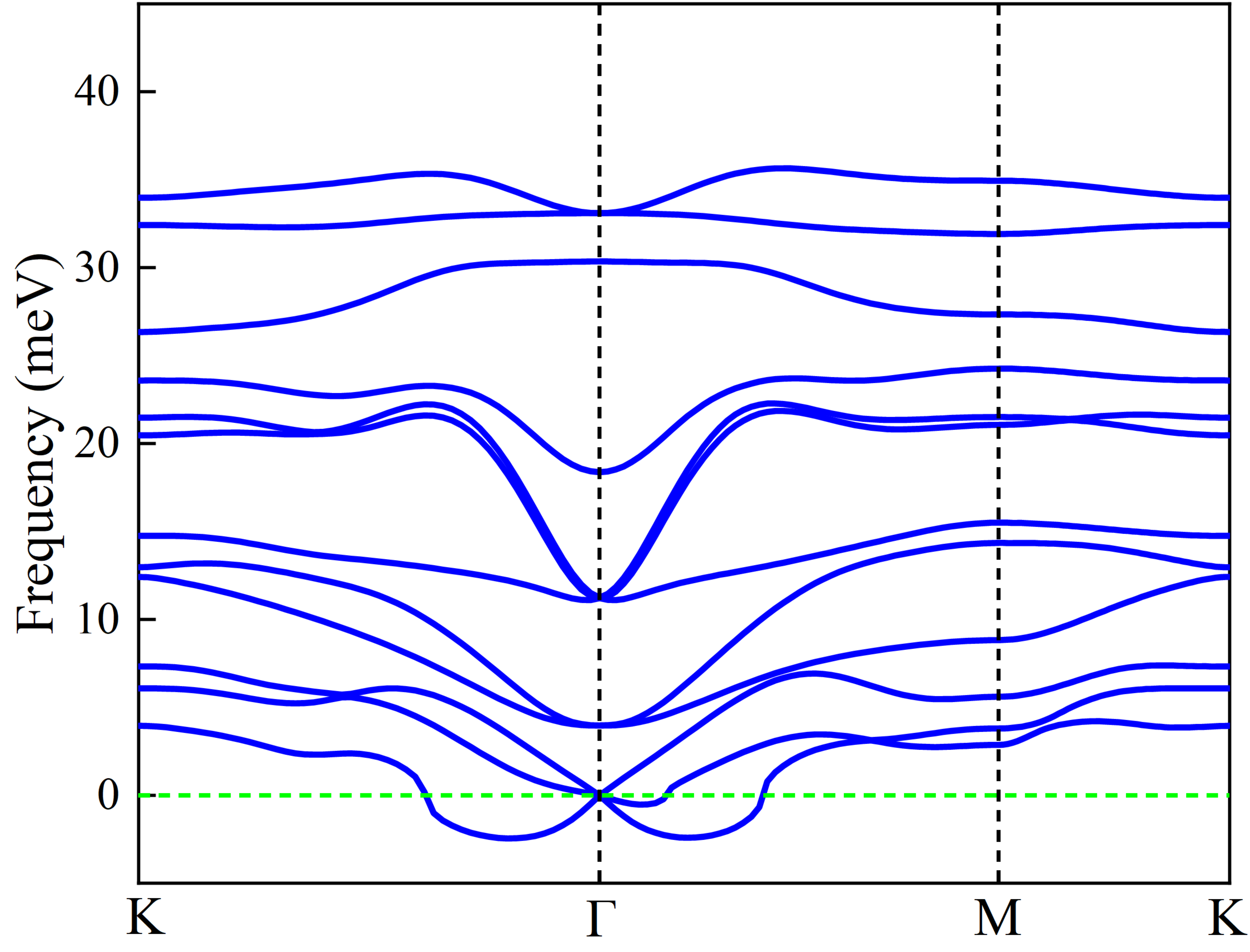}
\caption*{Figure S37. Harmonic phonon dispersions of α-Sn\chemSub{2}PSb (left) and β-Sn\chemSub{2}PSb (right).}
\end{figure}

\vfill
\begin{figure}[H]
\centering
\includegraphics[width=0.475\linewidth,height=54mm,keepaspectratio]{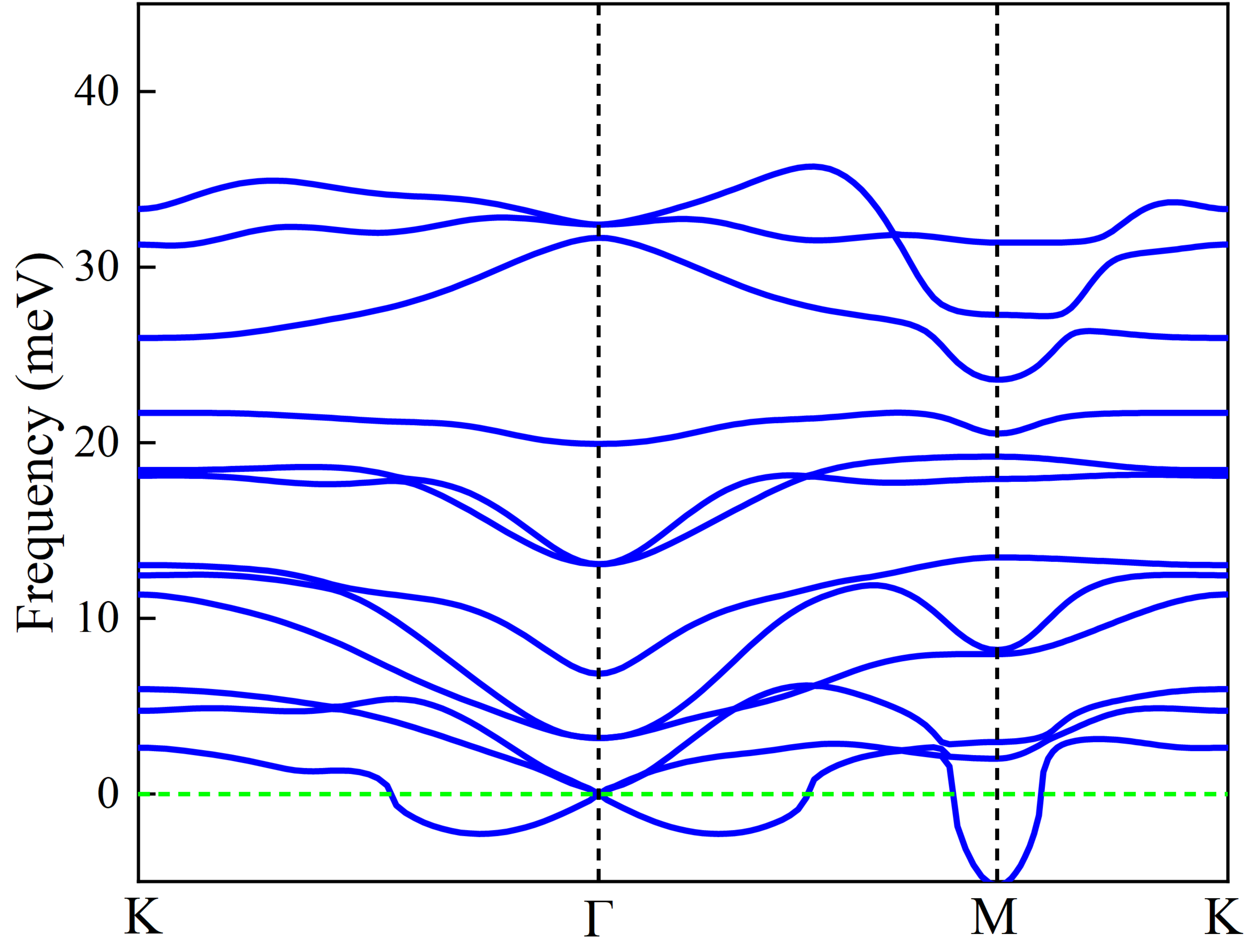}\hspace{0.015\linewidth}\includegraphics[width=0.475\linewidth,height=54mm,keepaspectratio]{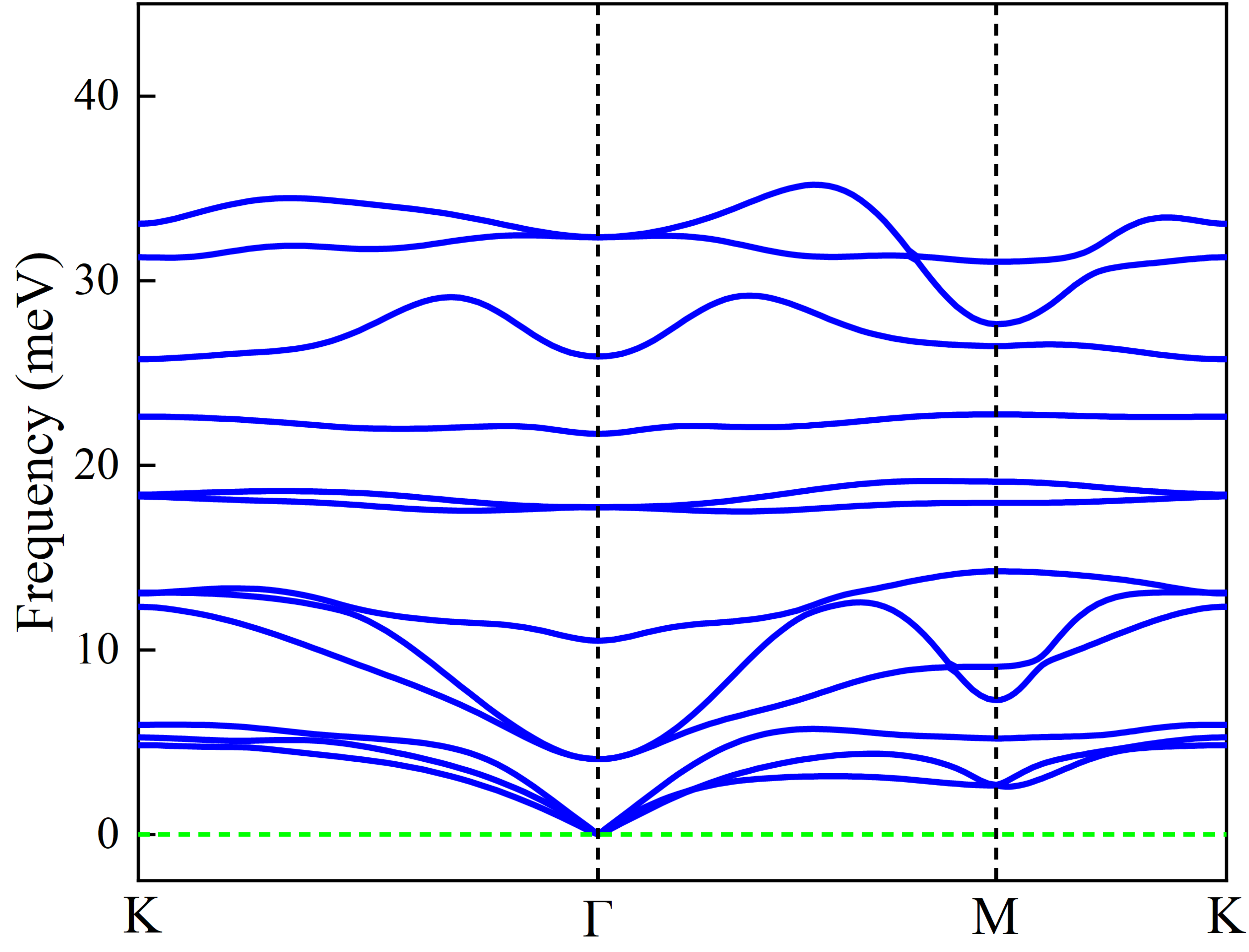}
\caption*{Figure S38. Harmonic phonon dispersions of α-Sn\chemSub{2}PBi (left) and β-Sn\chemSub{2}PBi (right).}
\end{figure}

\vfill
\begin{figure}[H]
\centering
\includegraphics[width=0.475\linewidth,height=54mm,keepaspectratio]{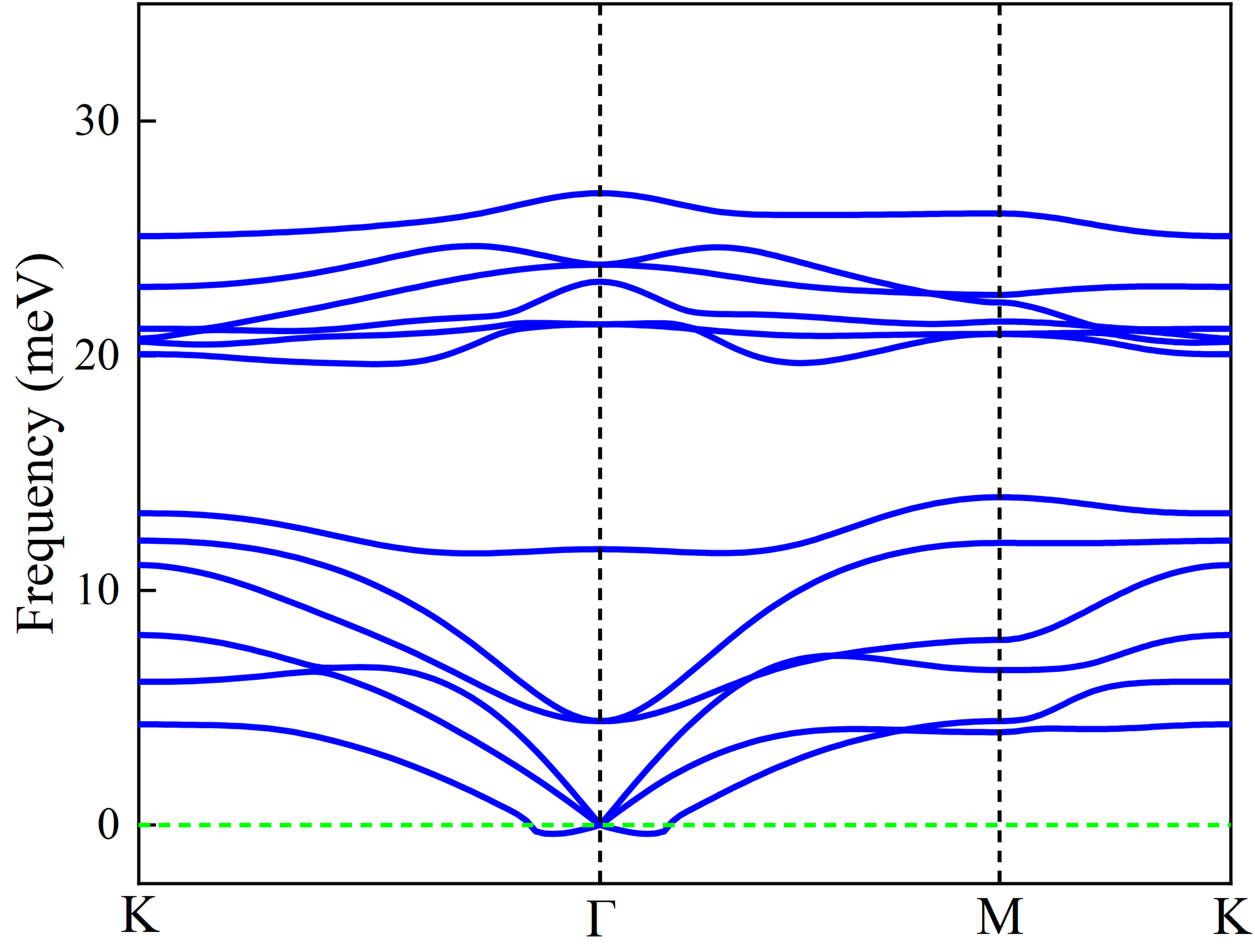}\hspace{0.015\linewidth}\includegraphics[width=0.475\linewidth,height=54mm,keepaspectratio]{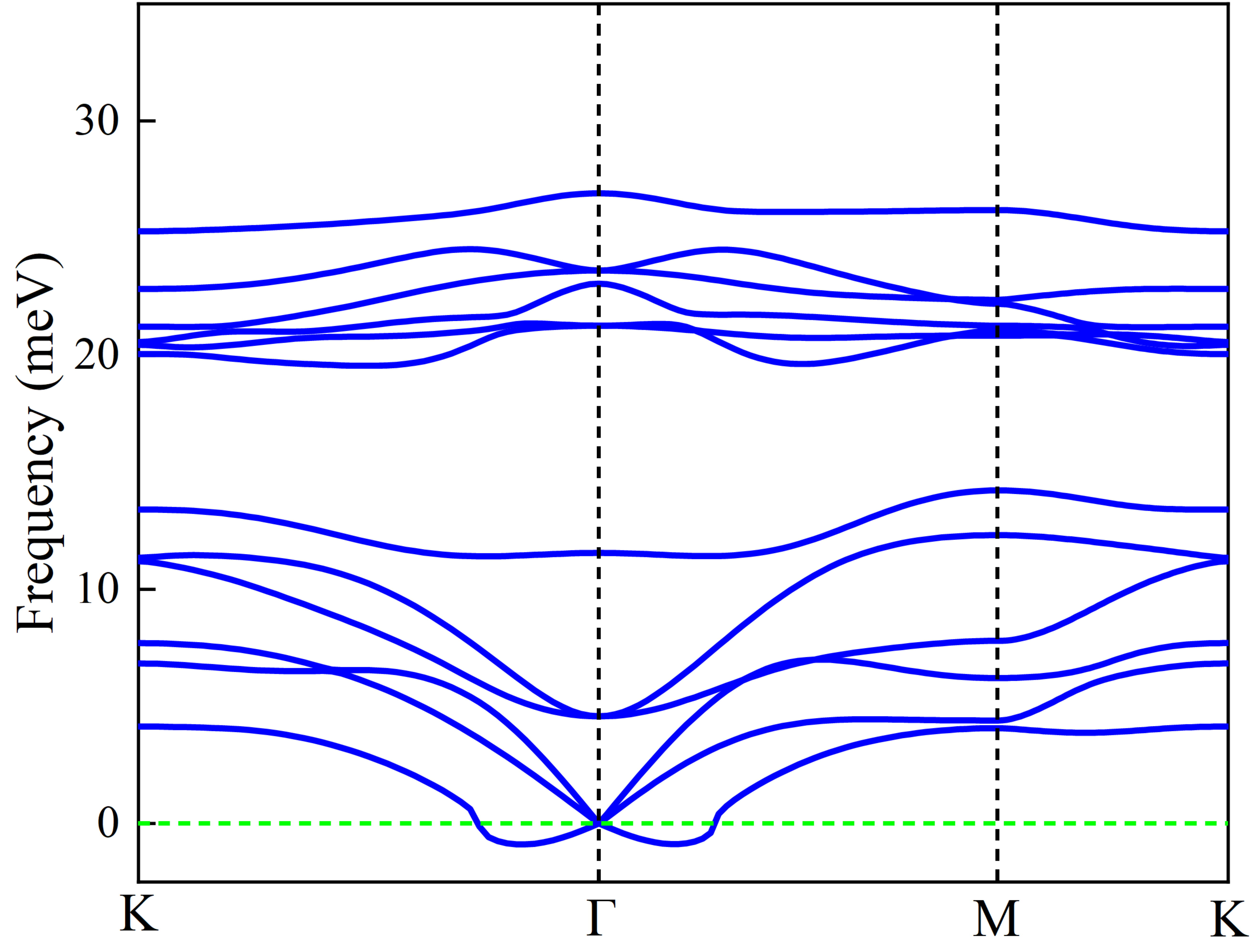}
\caption*{Figure S39. Harmonic phonon dispersions of α-Sn\chemSub{2}AsSb (left) and β-Sn\chemSub{2}AsSb (right).}
\end{figure}

\clearpage
\begin{figure}[H]
\centering
\includegraphics[width=0.475\linewidth,height=54mm,keepaspectratio]{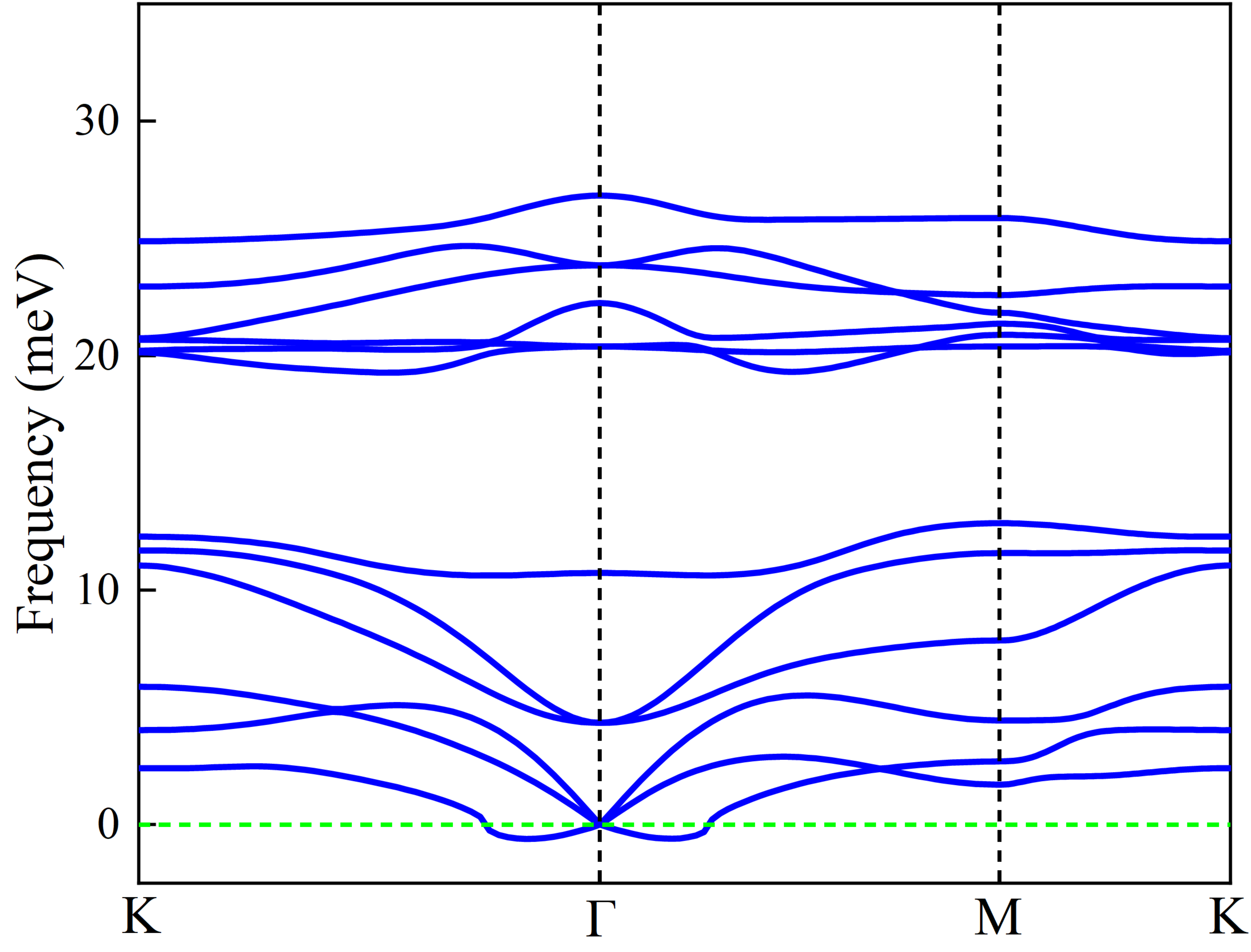}\hspace{0.015\linewidth}\includegraphics[width=0.475\linewidth,height=54mm,keepaspectratio]{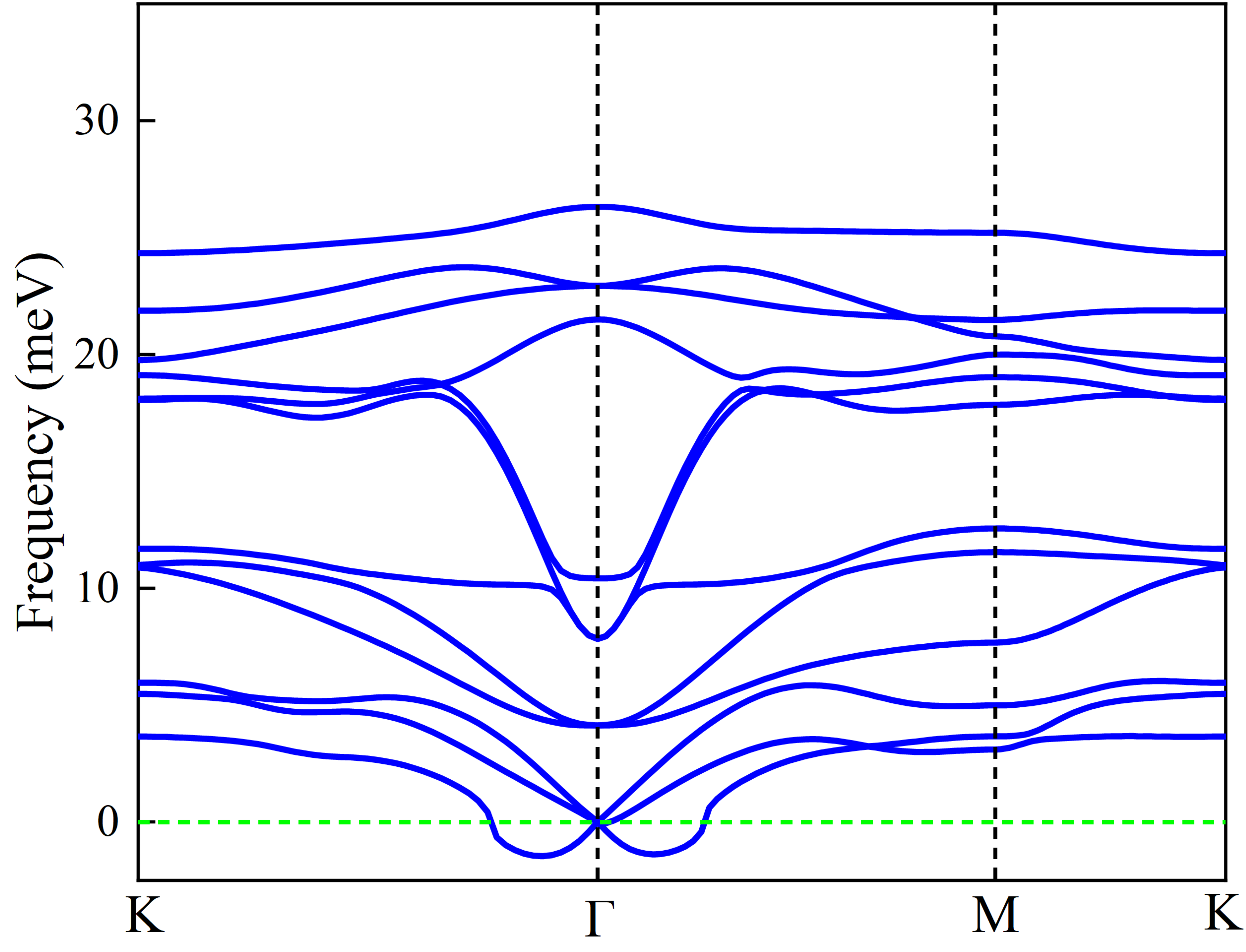}
\caption*{Figure S40. Harmonic phonon dispersions of α-Sn\chemSub{2}AsBi (left) and β-Sn\chemSub{2}AsBi (right).}
\end{figure}

\vfill
\begin{figure}[H]
\centering
\includegraphics[width=0.475\linewidth,height=54mm,keepaspectratio]{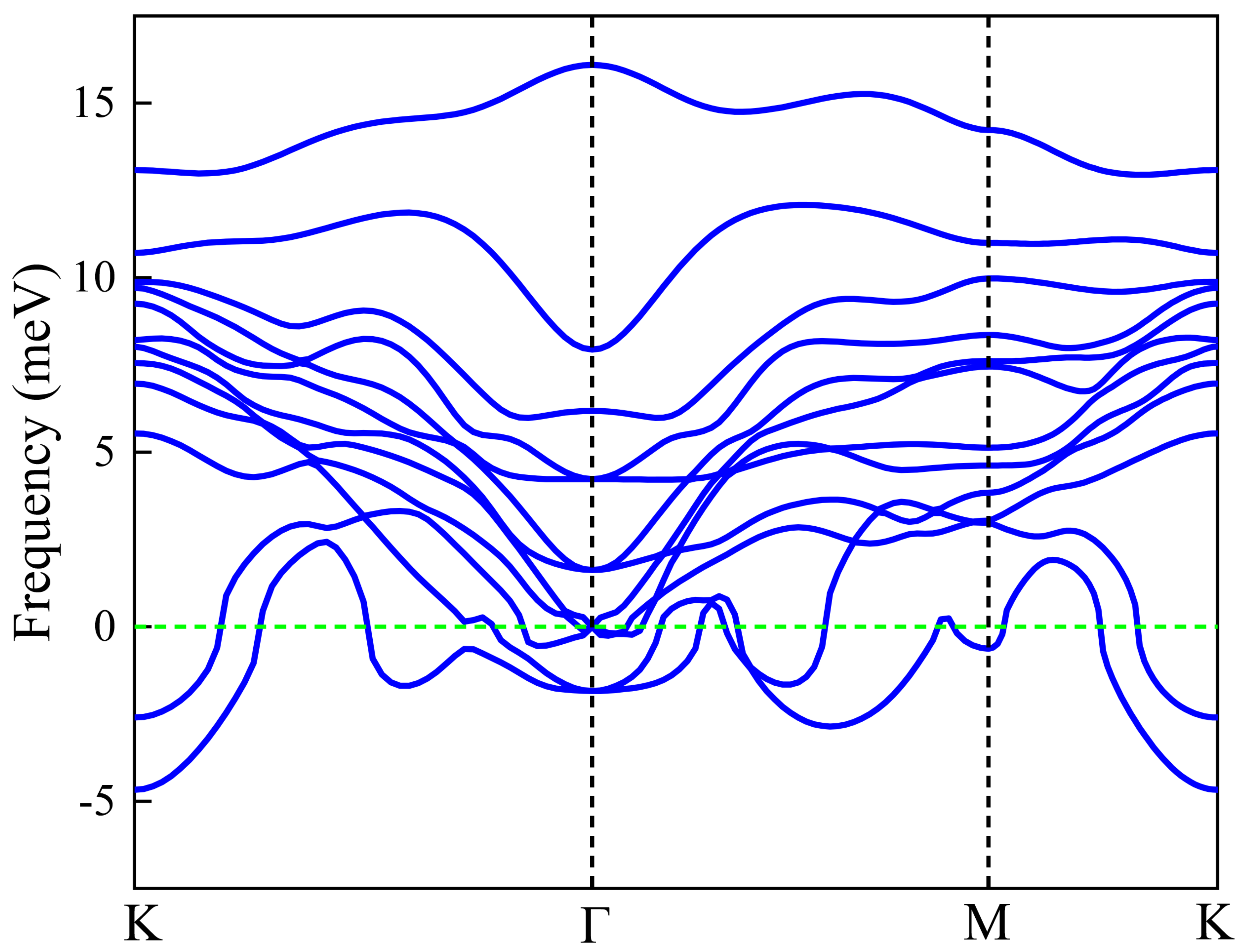}\hspace{0.015\linewidth}\includegraphics[width=0.475\linewidth,height=54mm,keepaspectratio]{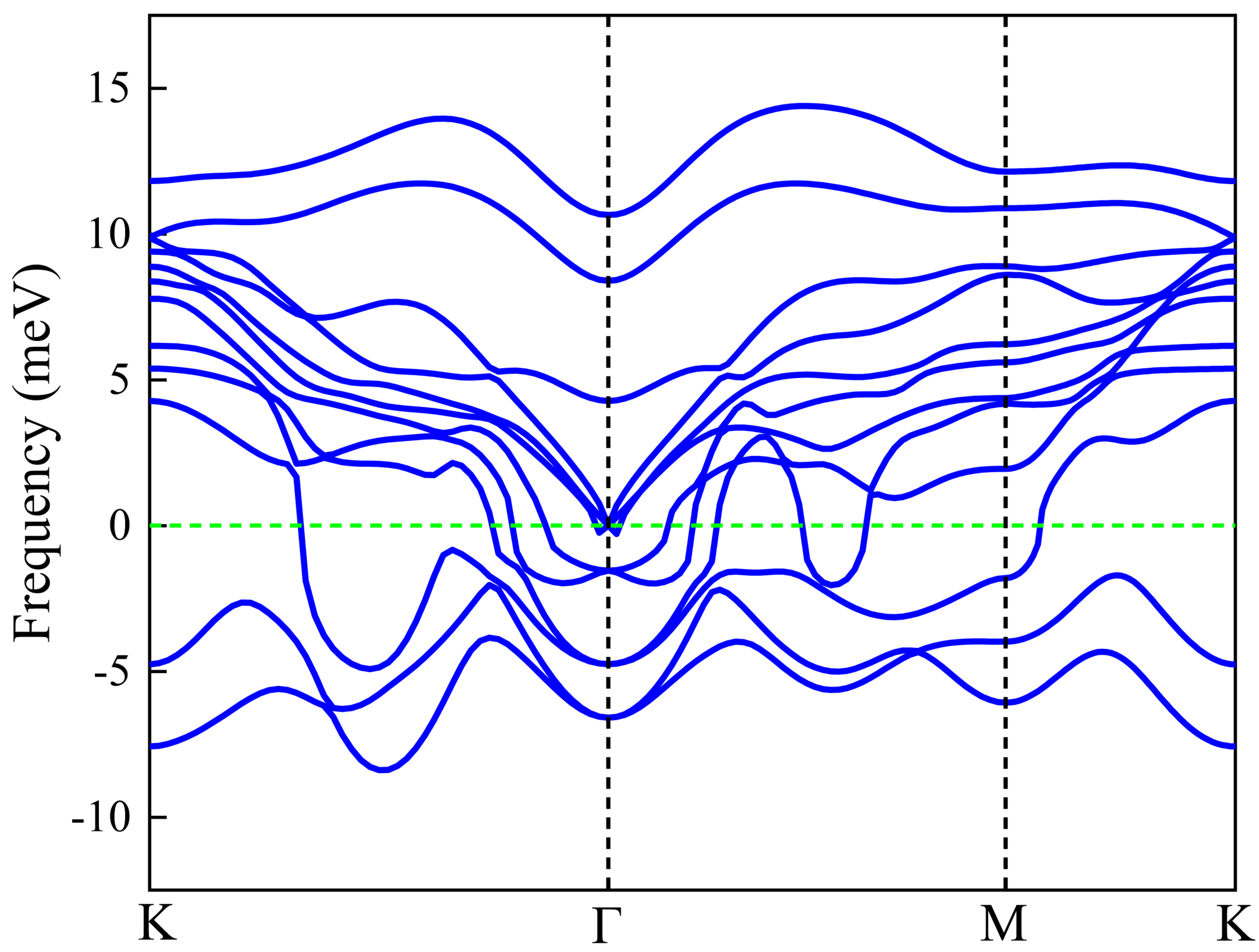}
\caption*{Figure S41. Harmonic phonon dispersions of α-Sn\chemSub{2}SbBi (left) and β-Sn\chemSub{2}SbBi (right).}
\end{figure}

\vfill
\begin{figure}[H]
\centering
\includegraphics[width=0.475\linewidth,height=54mm,keepaspectratio]{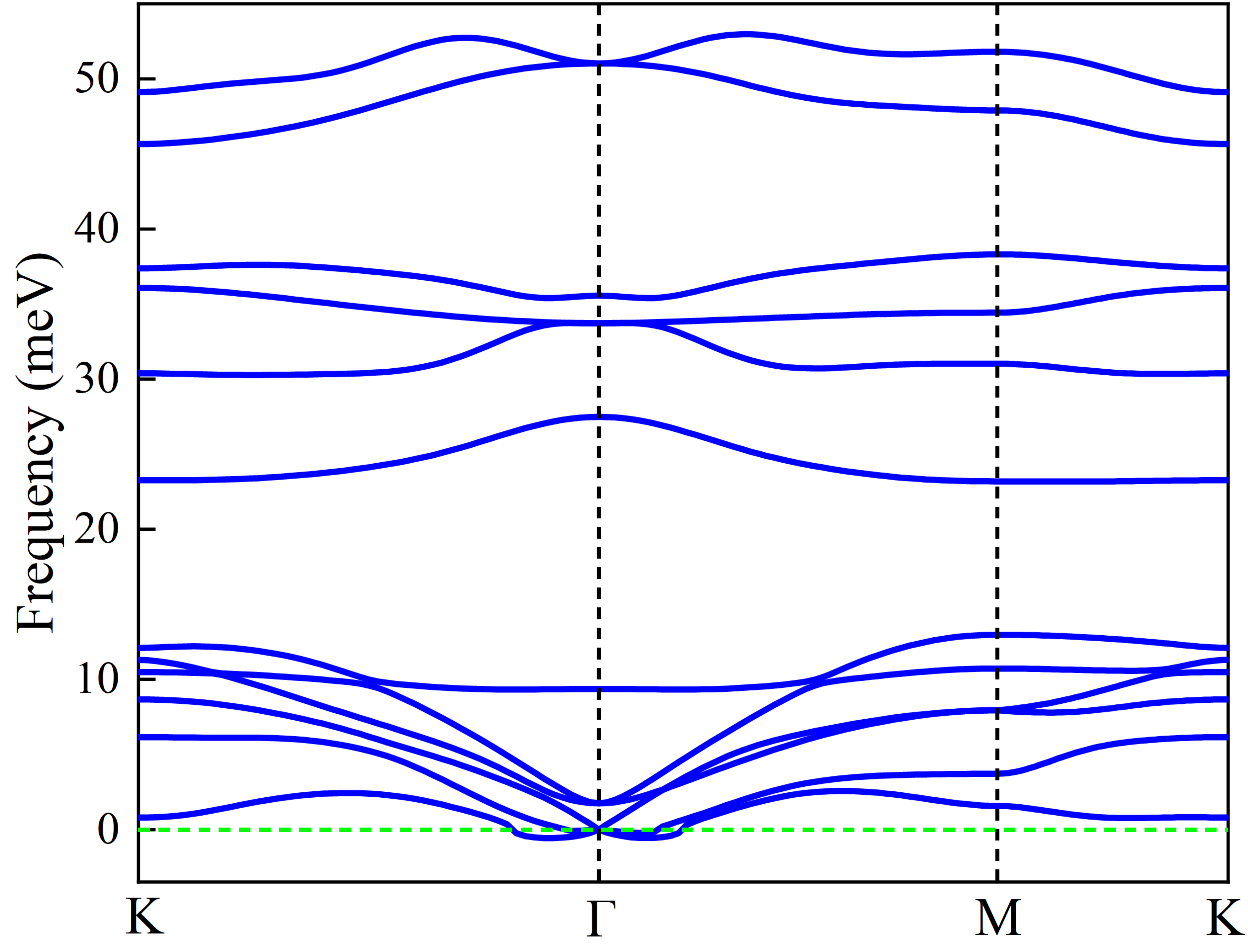}\hspace{0.015\linewidth}\includegraphics[width=0.475\linewidth,height=54mm,keepaspectratio]{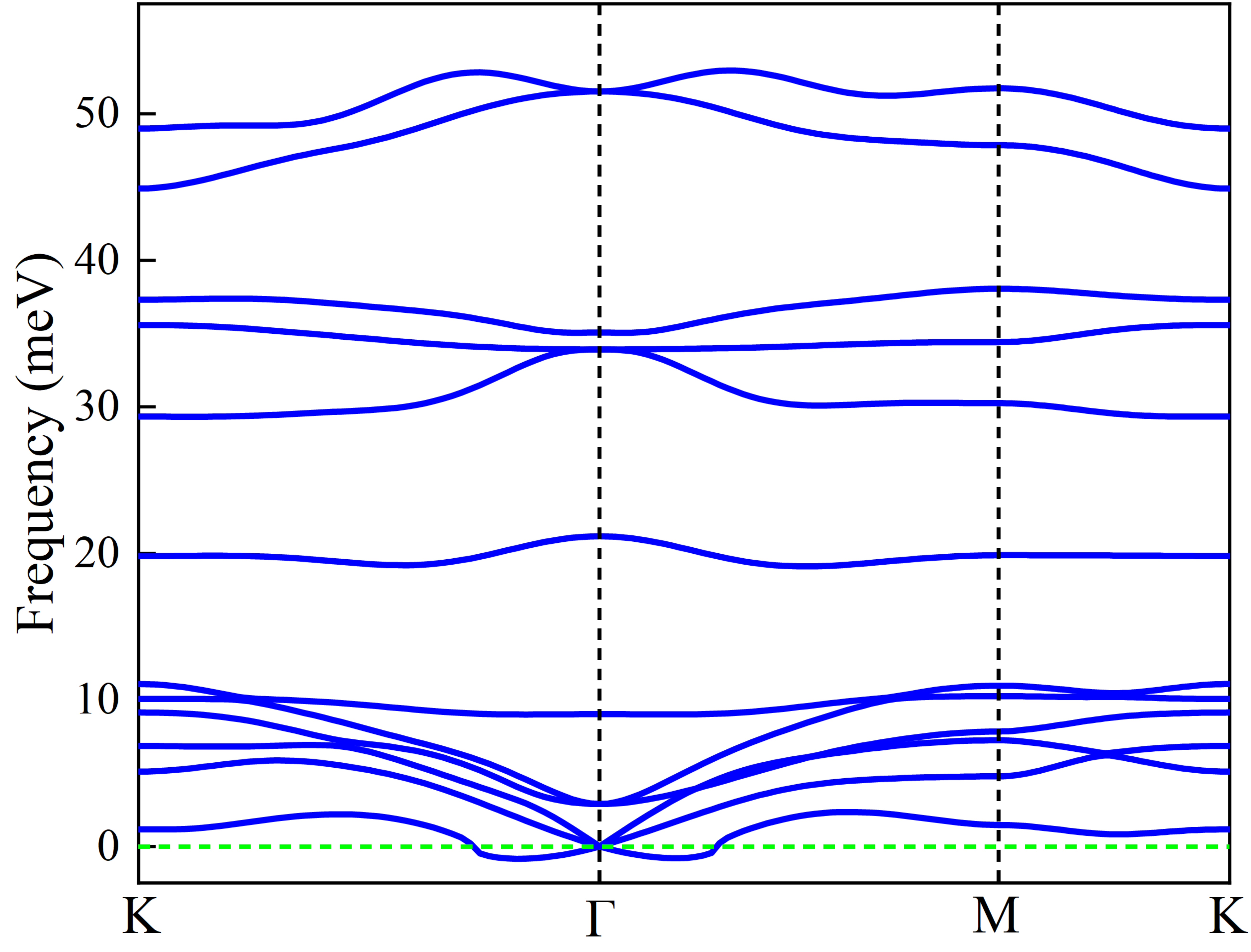}
\caption*{Figure S42. Harmonic phonon dispersions of α-Pb\chemSub{2}NP (left) and β-Pb\chemSub{2}NP (right).}
\end{figure}

\clearpage
\begin{figure}[H]
\centering
\includegraphics[width=0.475\linewidth,height=54mm,keepaspectratio]{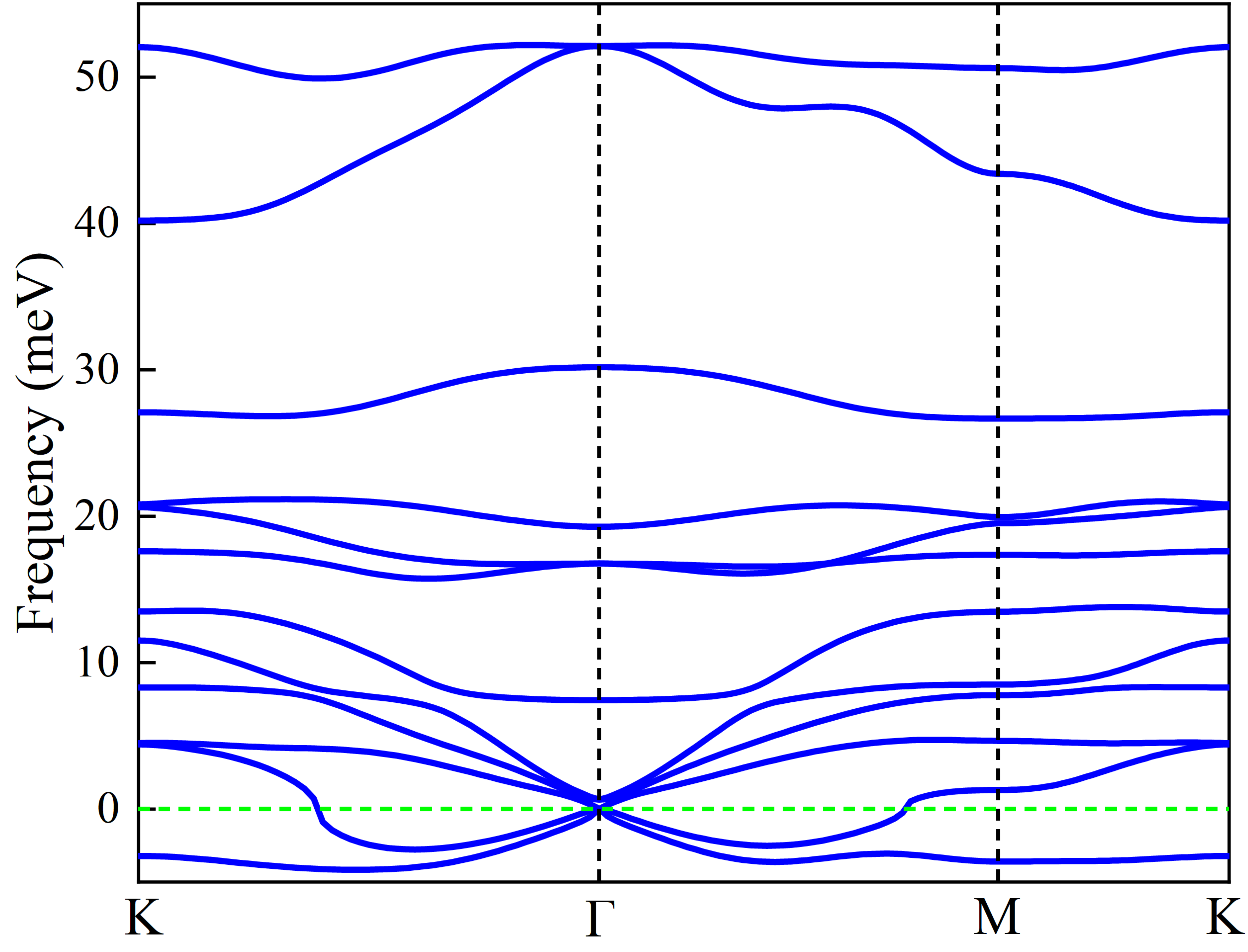}\hspace{0.015\linewidth}\includegraphics[width=0.475\linewidth,height=54mm,keepaspectratio]{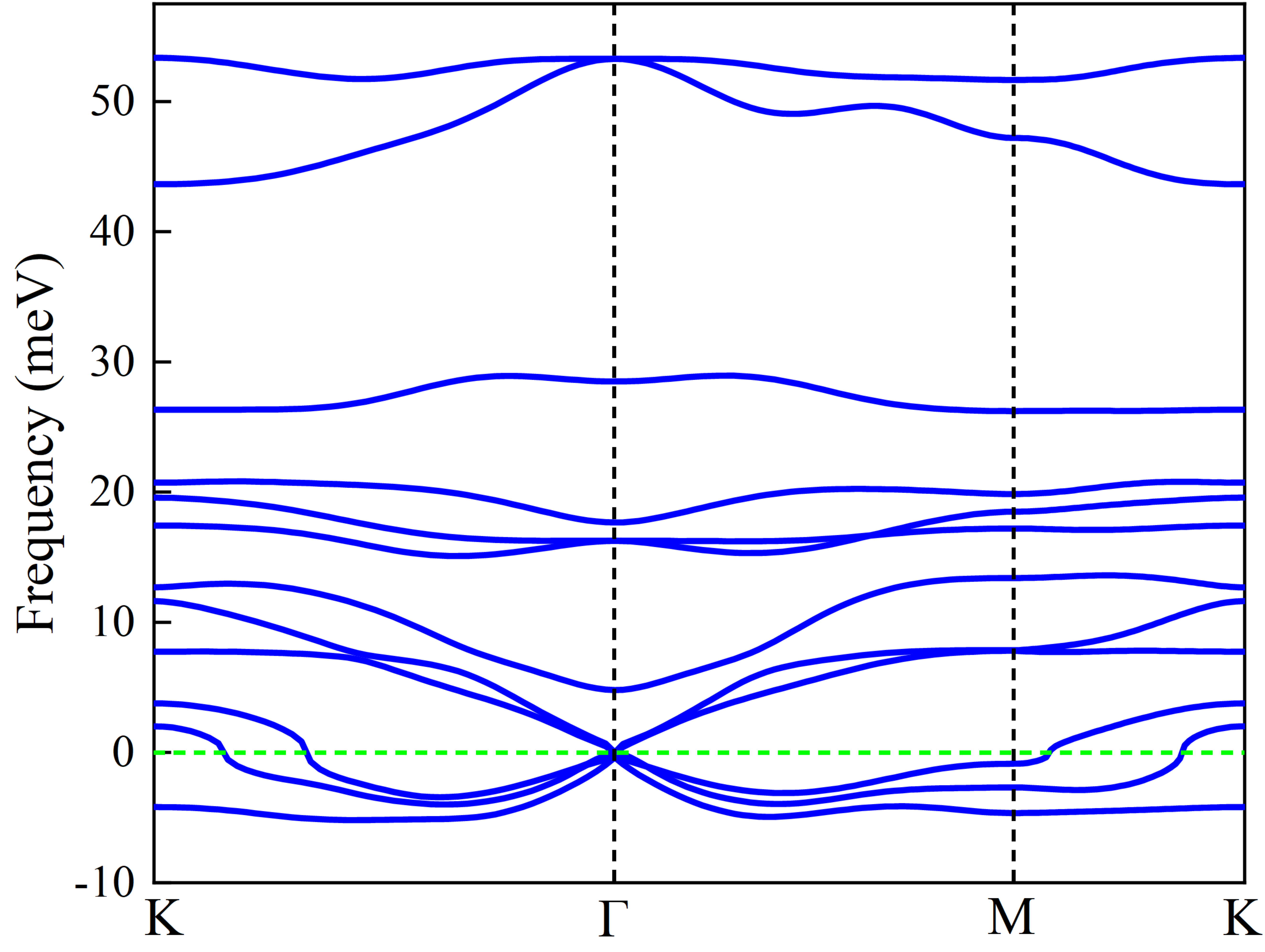}
\caption*{Figure S43. Harmonic phonon dispersions of α-Pb\chemSub{2}NAs (left) and β-Pb\chemSub{2}NAs (right).}
\end{figure}

\vfill
\begin{figure}[H]
\centering
\includegraphics[width=0.475\linewidth,height=54mm,keepaspectratio]{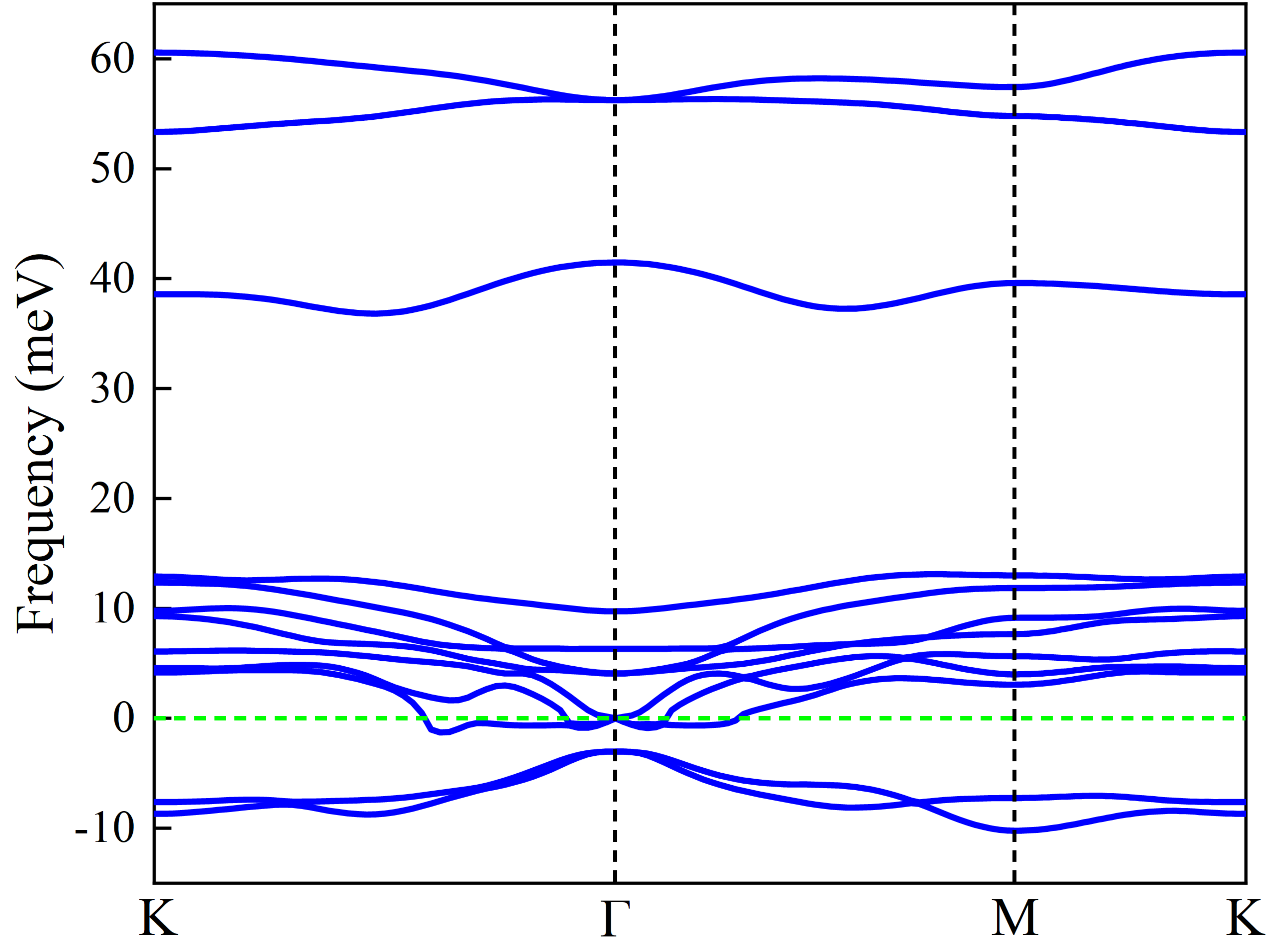}\hspace{0.015\linewidth}\panel{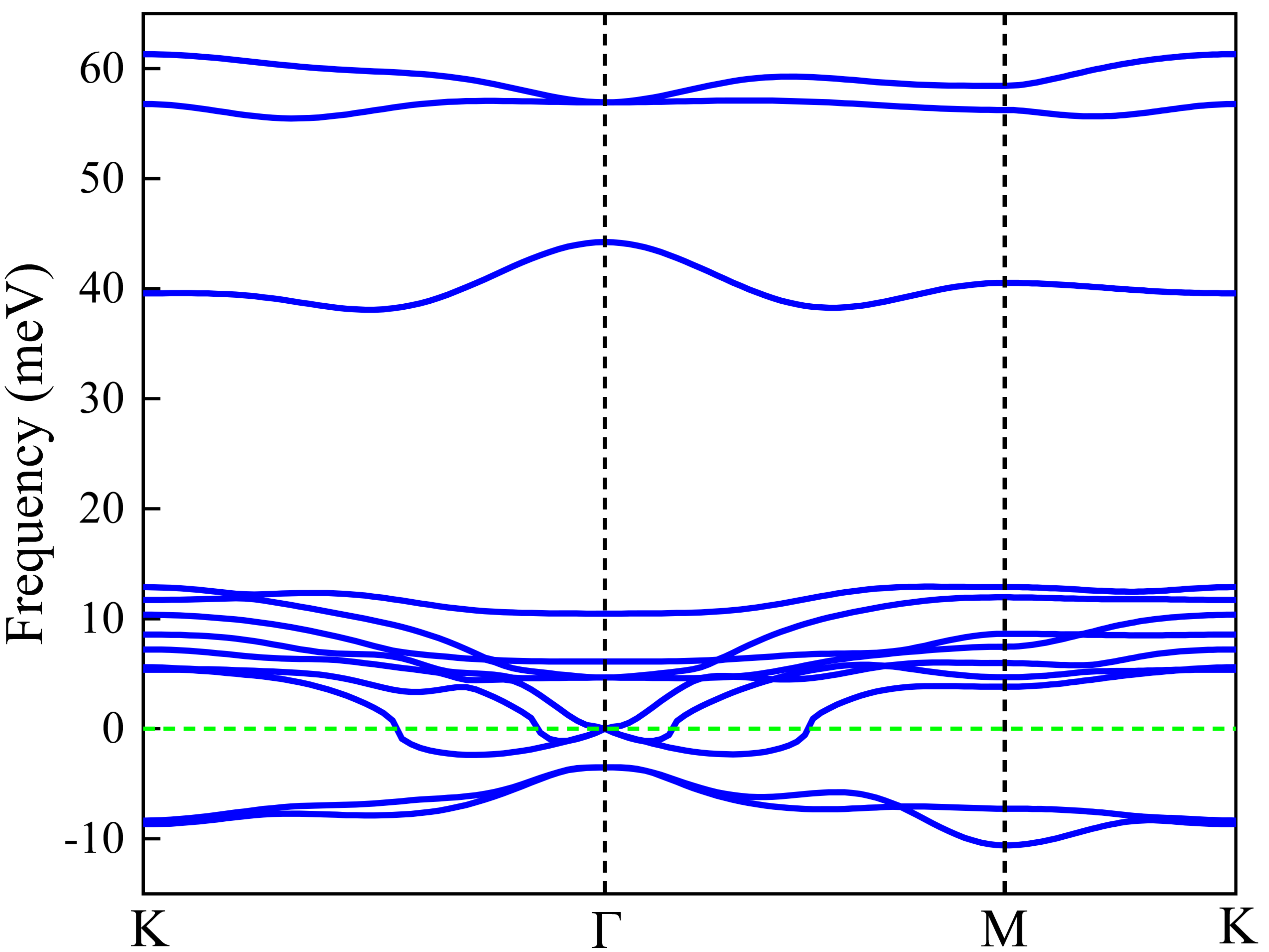}{0.475\linewidth}{54mm}{0.00000000}{0.00000000}{0.00000000}{0.00715000}
\caption*{Figure S44. Harmonic phonon dispersions of α-Pb\chemSub{2}NSb (left) and β-Pb\chemSub{2}NSb (right).}
\end{figure}

\vfill
\begin{figure}[H]
\centering
\includegraphics[width=0.475\linewidth,height=54mm,keepaspectratio]{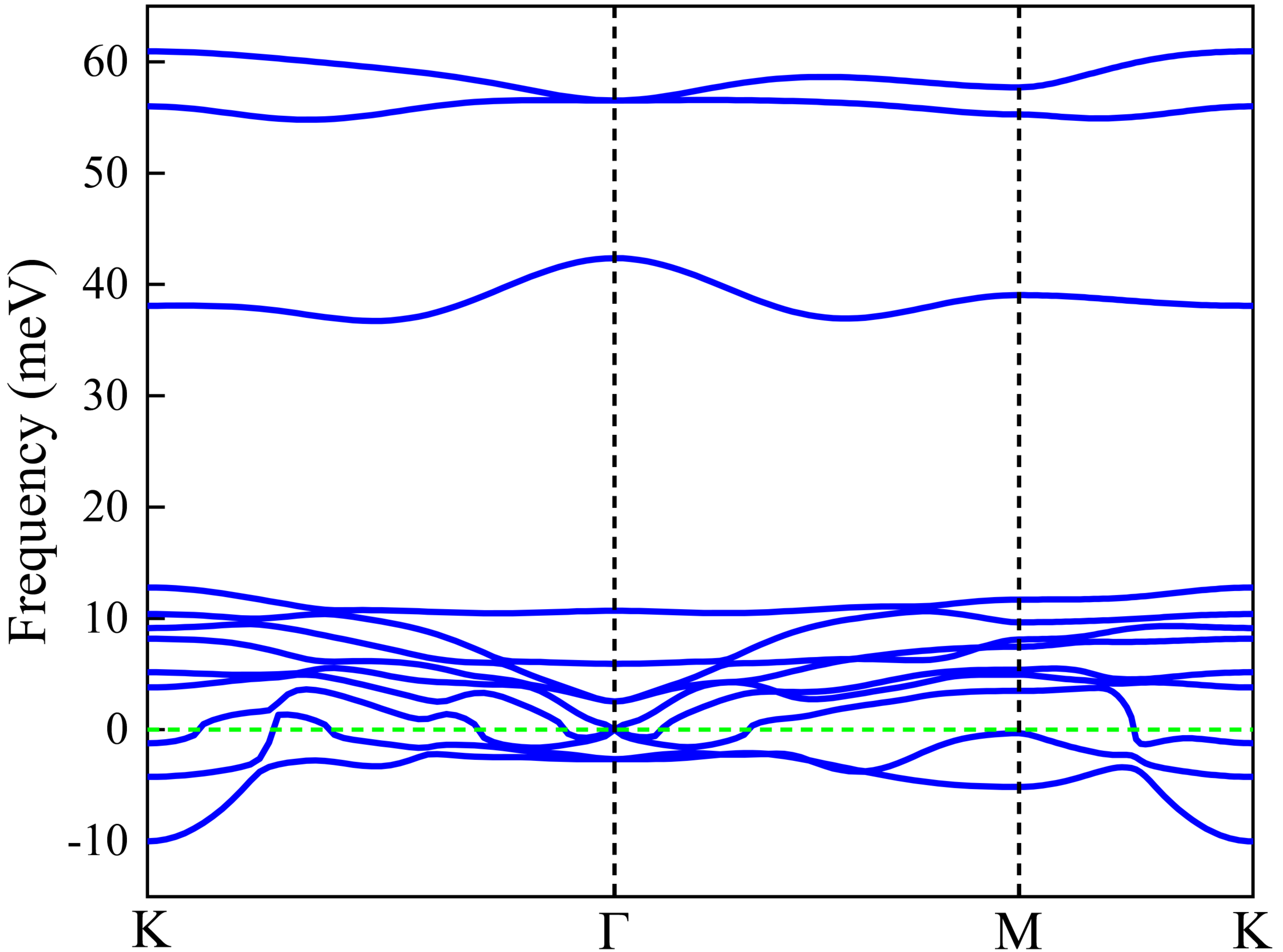}\hspace{0.015\linewidth}\includegraphics[width=0.475\linewidth,height=54mm,keepaspectratio]{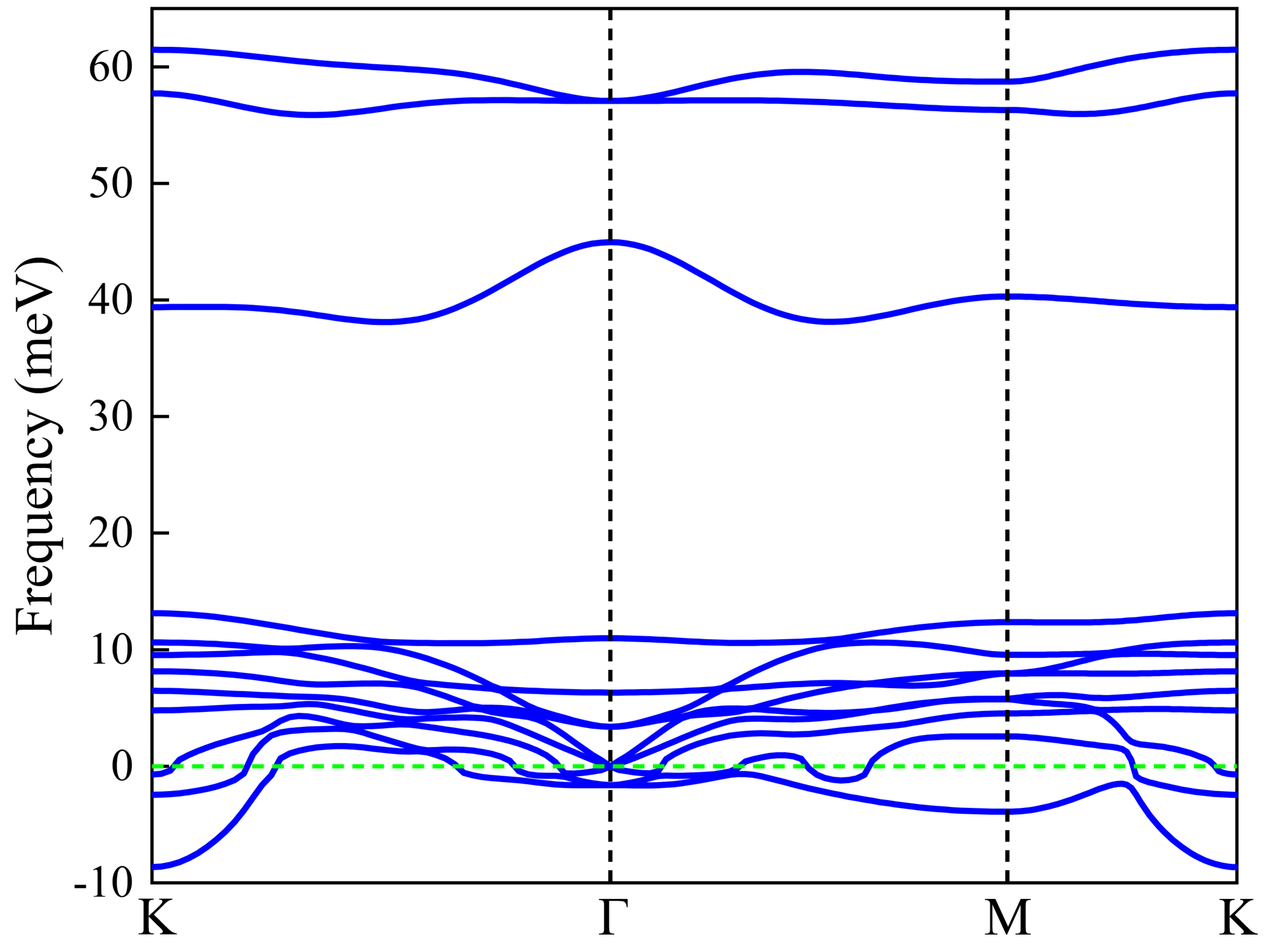}
\caption*{Figure S45. Harmonic phonon dispersions of α-Pb\chemSub{2}NBi (left) and β-Pb\chemSub{2}NBi (right).}
\end{figure}

\clearpage
\begin{figure}[H]
\centering
\includegraphics[width=0.475\linewidth,height=54mm,keepaspectratio]{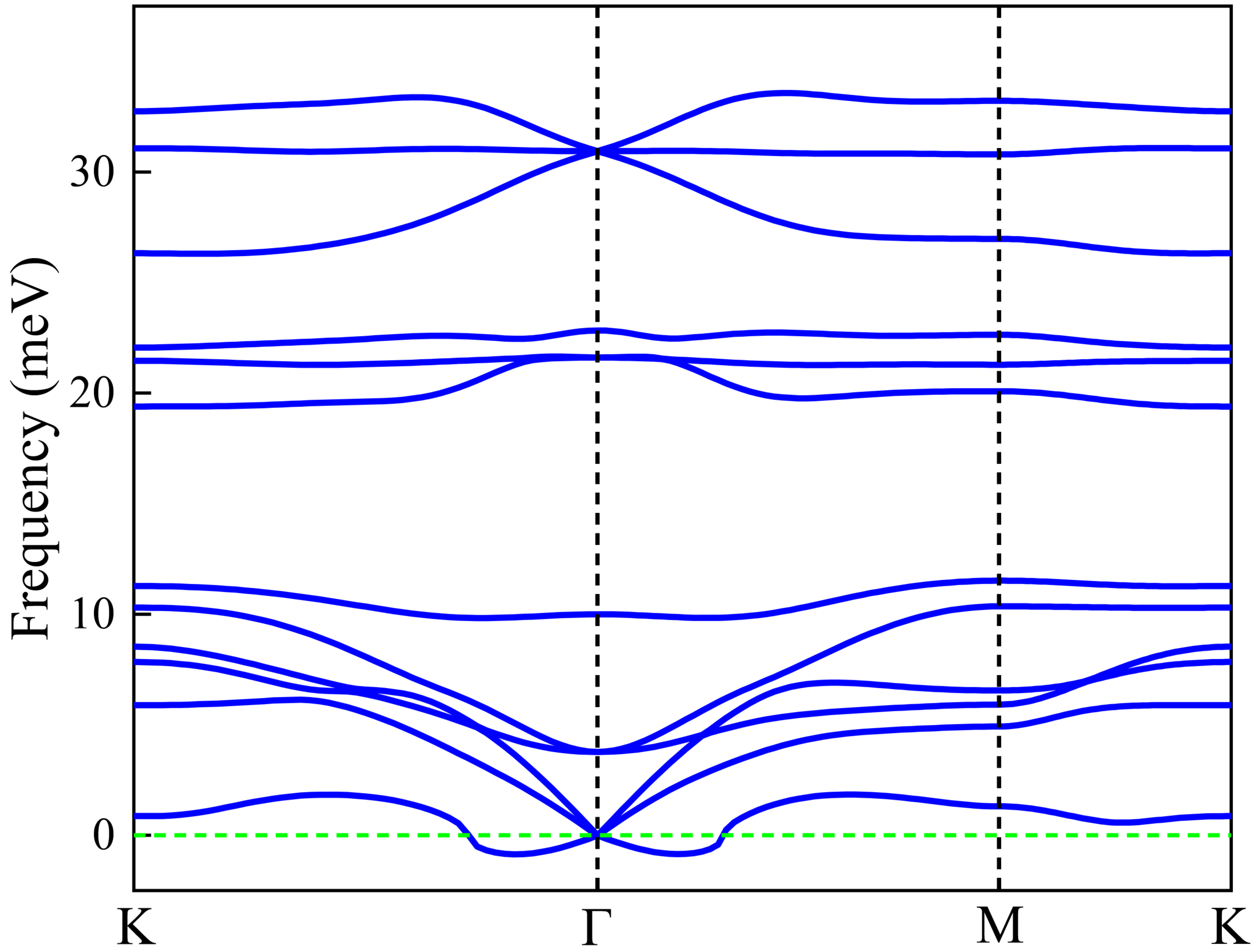}\hspace{0.015\linewidth}\includegraphics[width=0.475\linewidth,height=54mm,keepaspectratio]{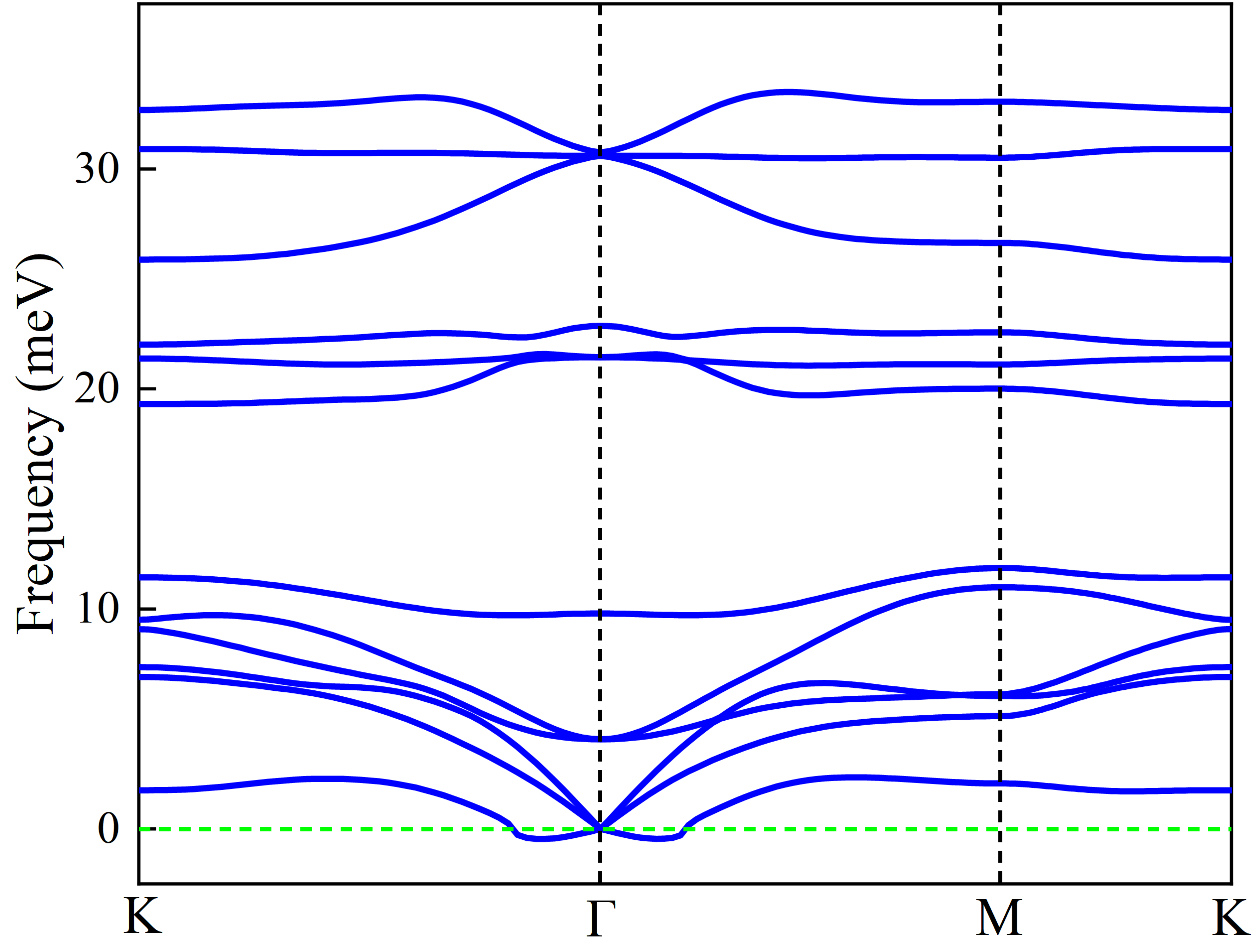}
\caption*{Figure S46. Harmonic phonon dispersions of α-Pb\chemSub{2}PAs (left) and β-Pb\chemSub{2}PAs (right).}
\end{figure}

\vfill
\begin{figure}[H]
\centering
\includegraphics[width=0.475\linewidth,height=54mm,keepaspectratio]{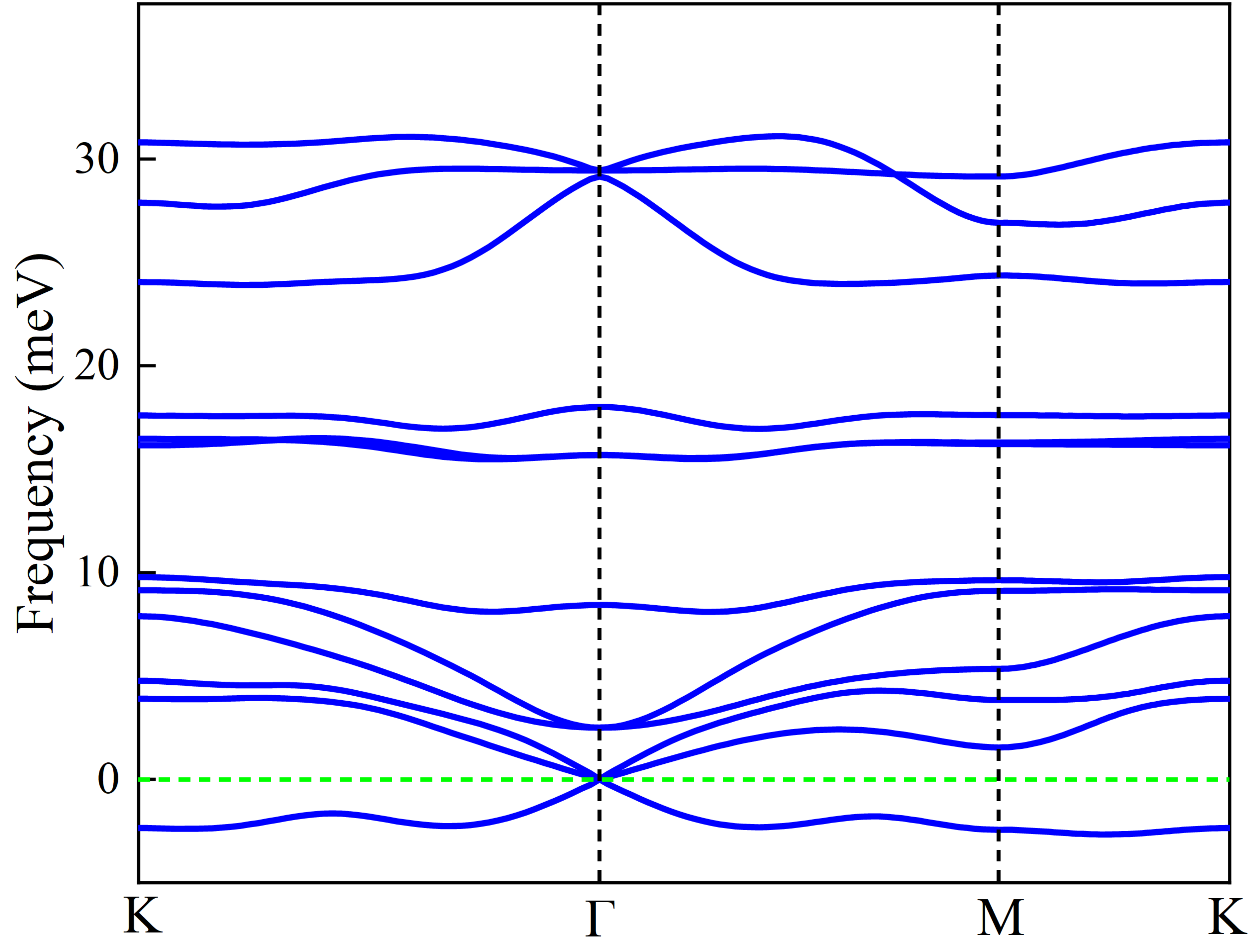}\hspace{0.015\linewidth}\includegraphics[width=0.475\linewidth,height=54mm,keepaspectratio]{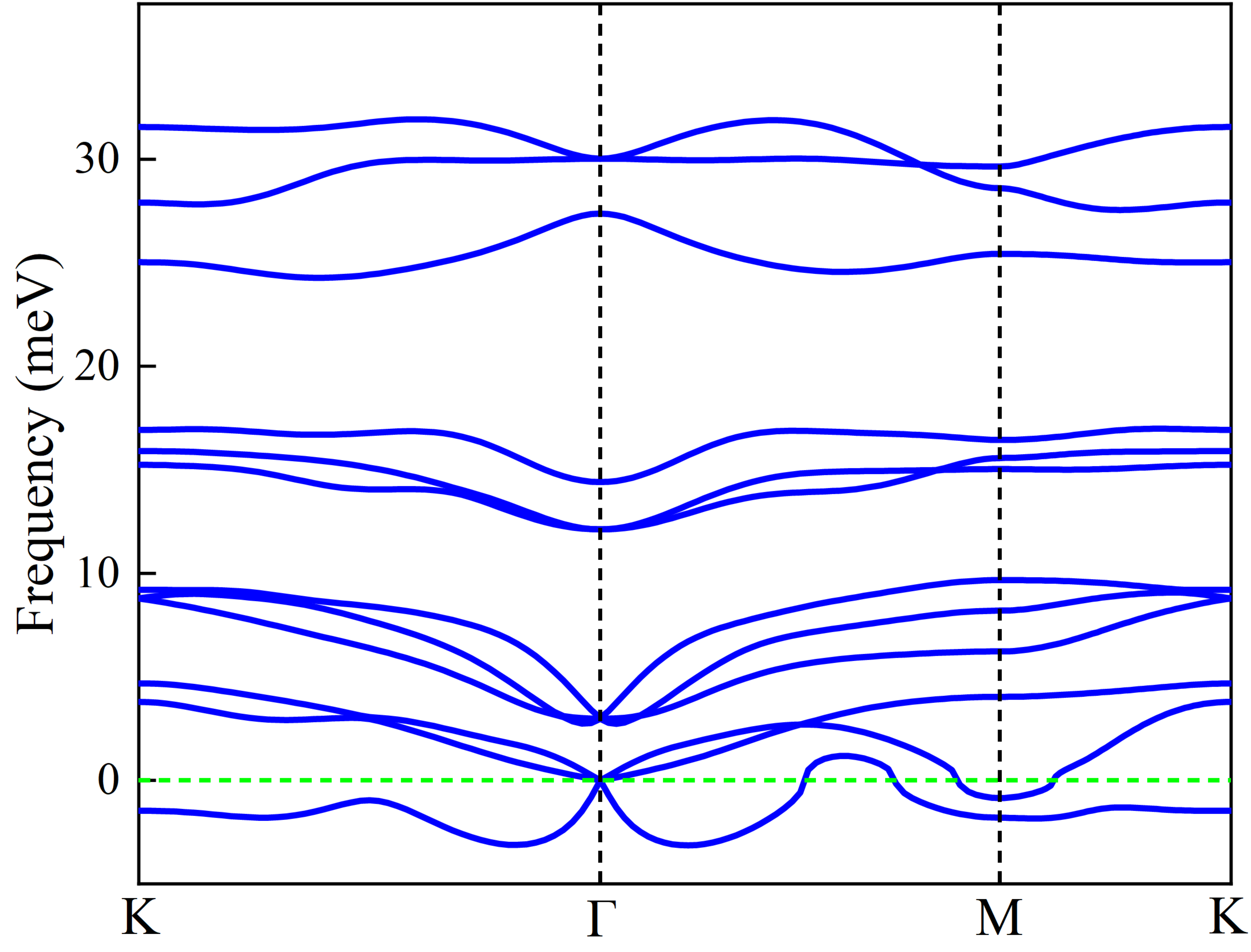}
\caption*{Figure S47. Harmonic phonon dispersions of α-Pb\chemSub{2}PSb (left) and β-Pb\chemSub{2}PSb (right).}
\end{figure}

\vfill
\begin{figure}[H]
\centering
\includegraphics[width=0.475\linewidth,height=54mm,keepaspectratio]{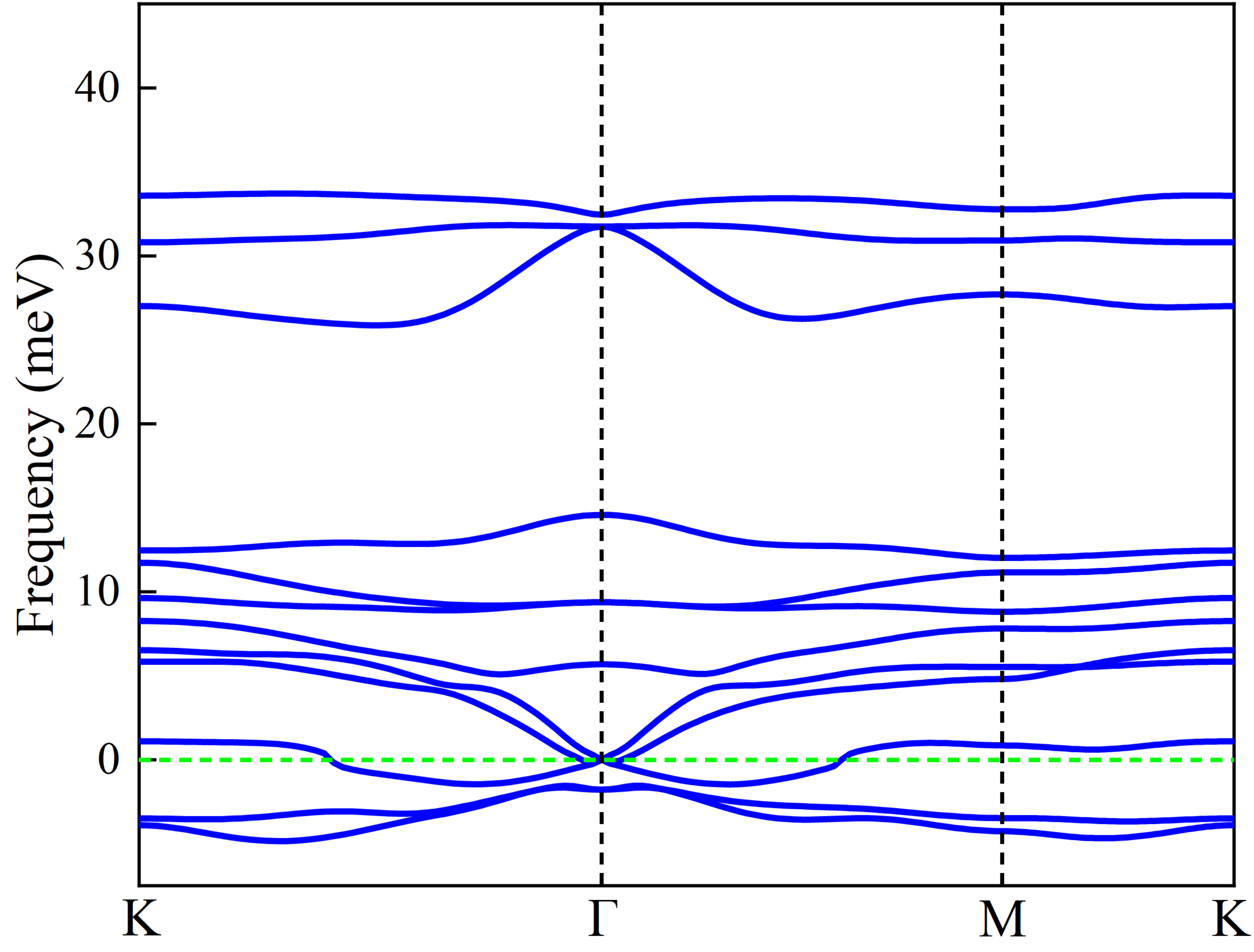}\hspace{0.015\linewidth}\includegraphics[width=0.475\linewidth,height=54mm,keepaspectratio]{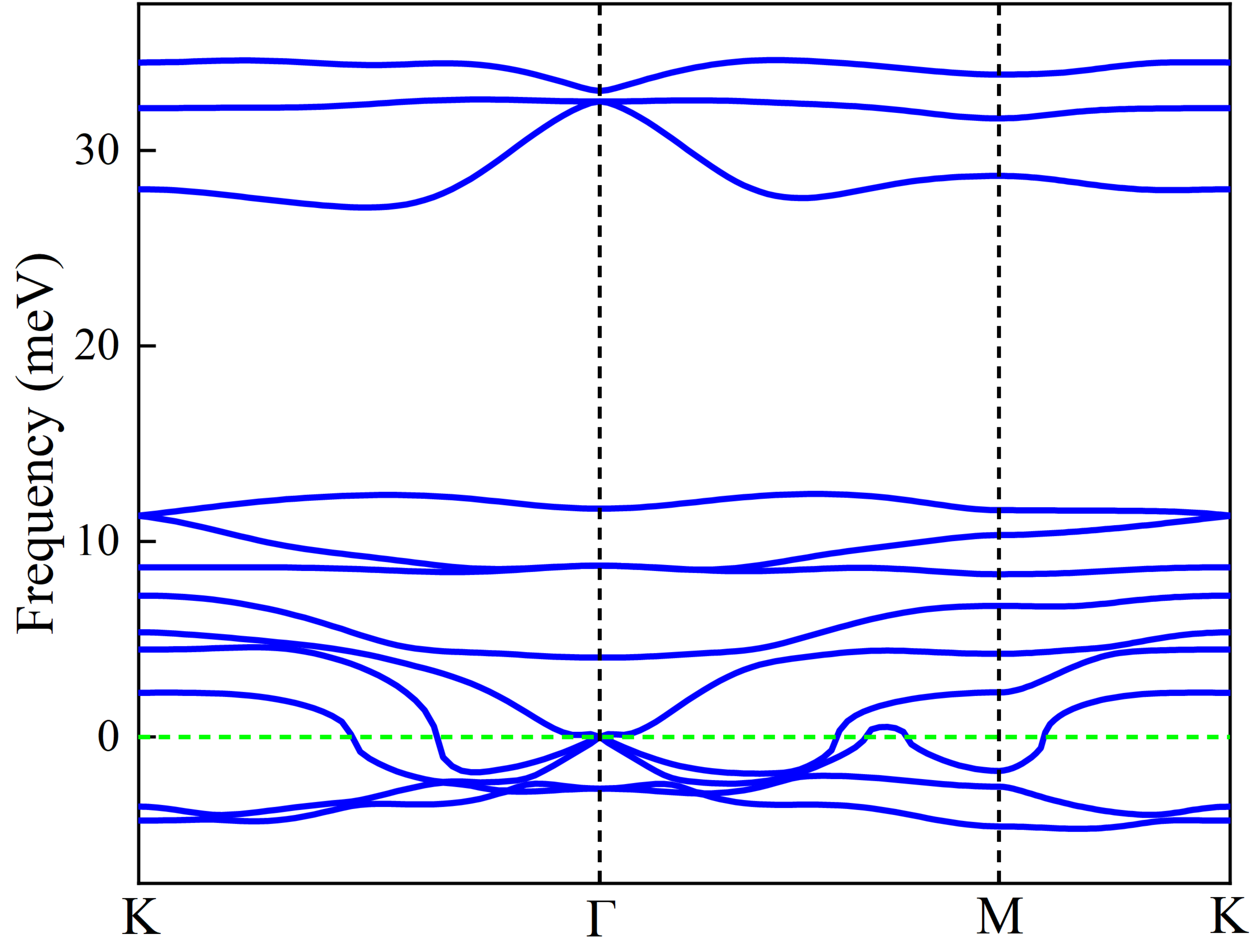}
\caption*{Figure S48. Harmonic phonon dispersions of α-Pb\chemSub{2}PBi (left) and β-Pb\chemSub{2}PBi (right).}
\end{figure}

\clearpage
\begin{figure}[H]
\centering
\includegraphics[width=0.475\linewidth,height=54mm,keepaspectratio]{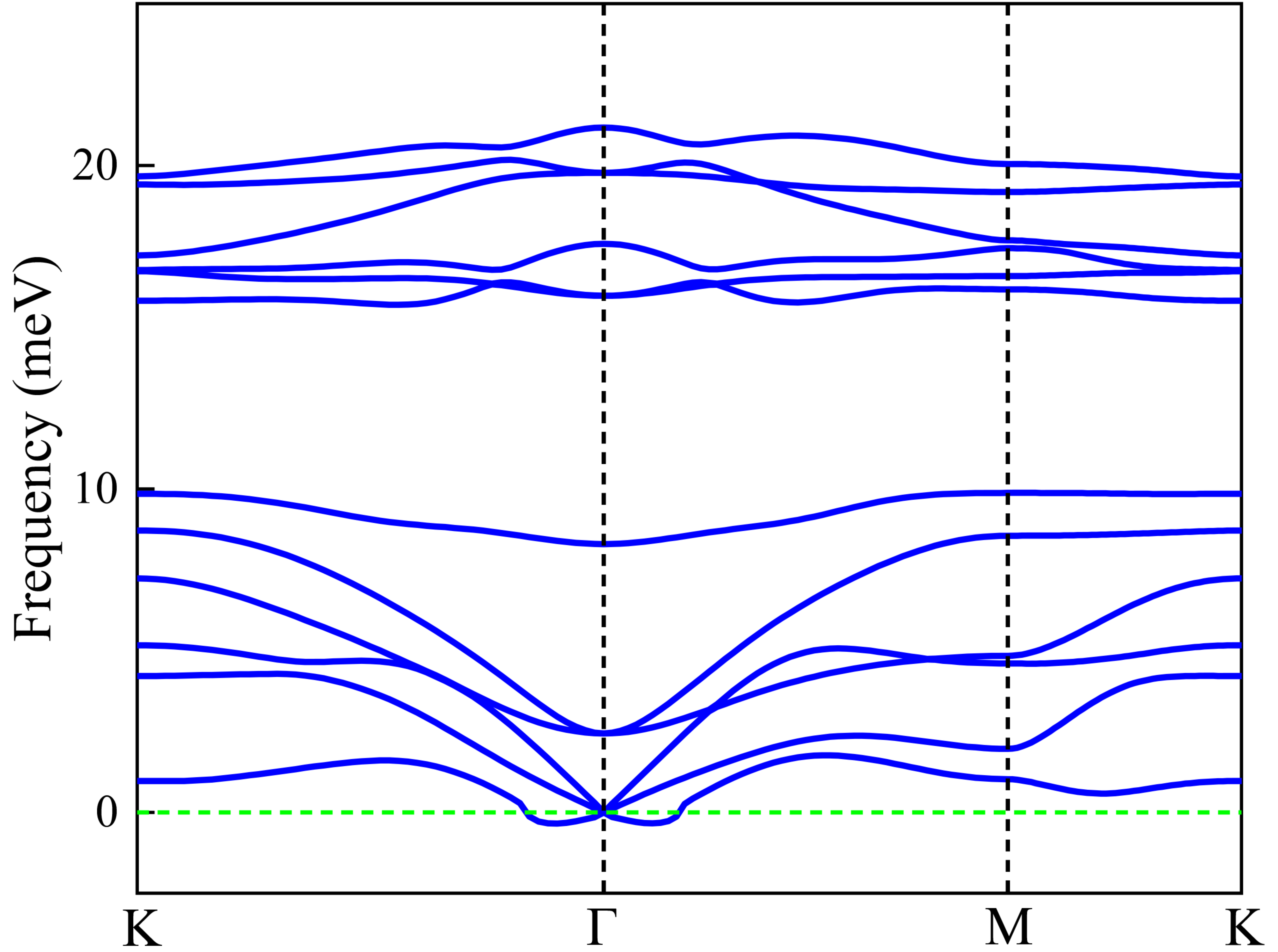}\hspace{0.015\linewidth}\includegraphics[width=0.475\linewidth,height=54mm,keepaspectratio]{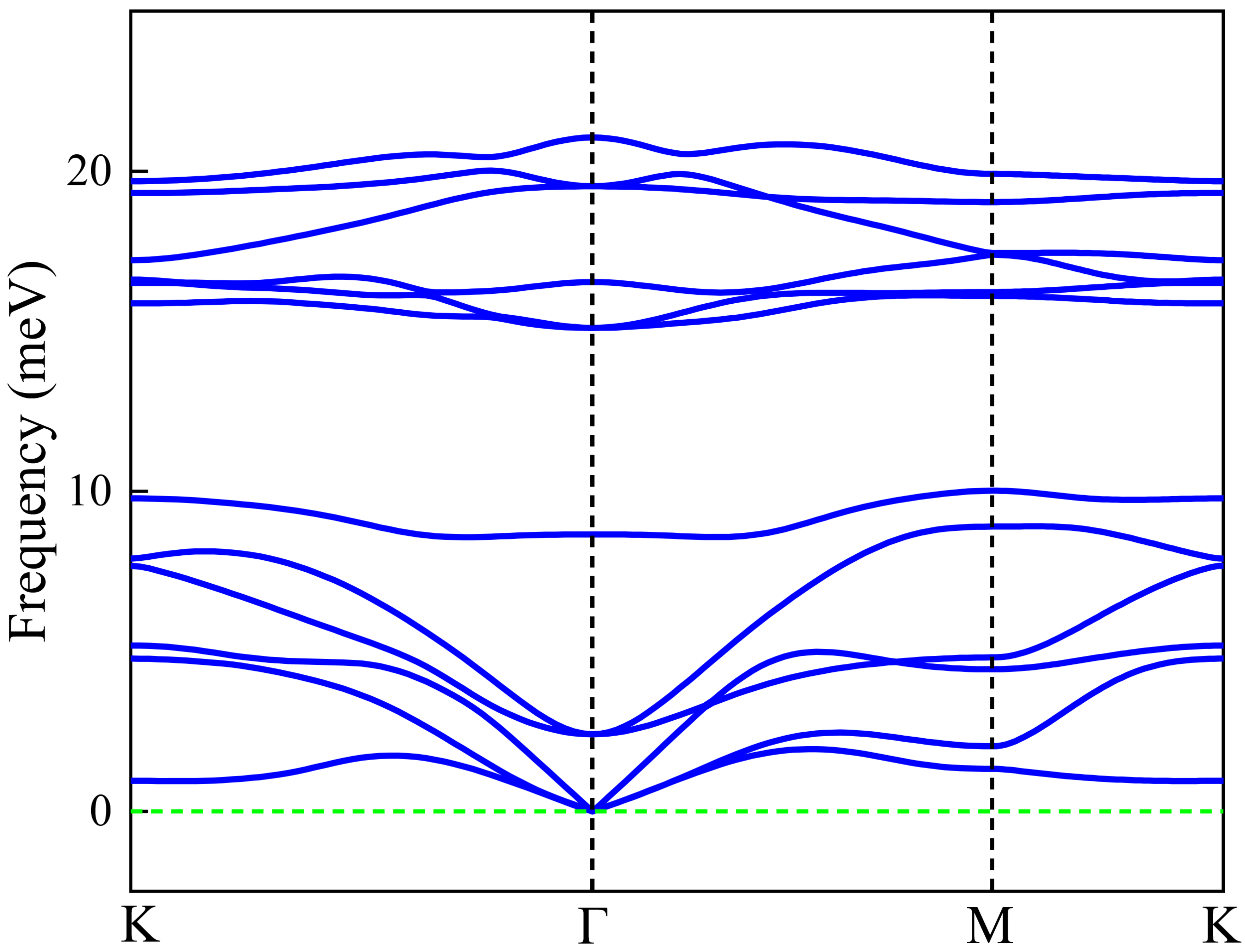}
\caption*{Figure S49. Harmonic phonon dispersions of α-Pb\chemSub{2}AsSb (left) and β-Pb\chemSub{2}AsSb (right).}
\end{figure}

\vfill
\begin{figure}[H]
\centering
\includegraphics[width=0.475\linewidth,height=54mm,keepaspectratio]{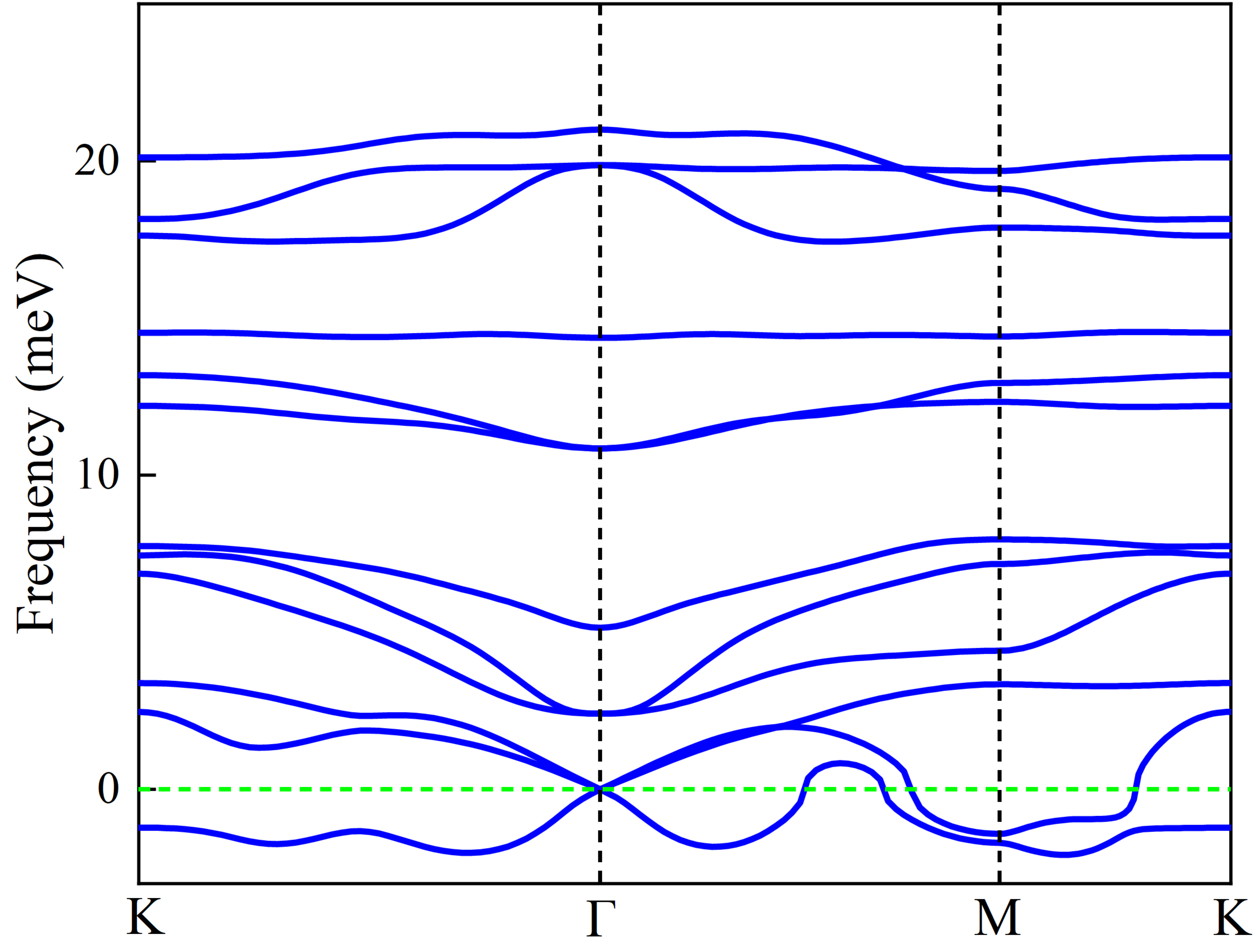}\hspace{0.015\linewidth}\includegraphics[width=0.475\linewidth,height=54mm,keepaspectratio]{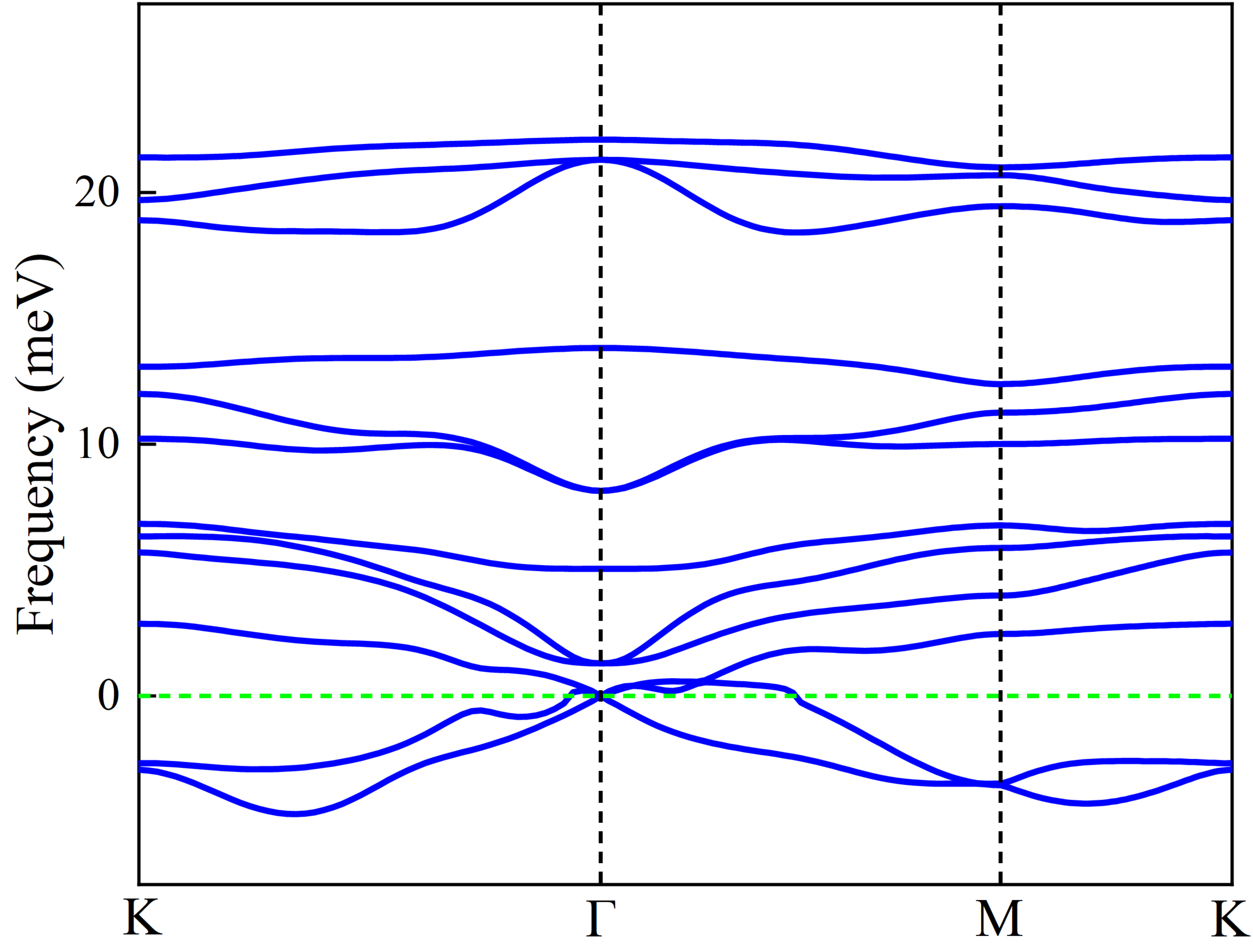}
\caption*{Figure S50. Harmonic phonon dispersions of α-Pb\chemSub{2}AsBi (left) and β-Pb\chemSub{2}AsBi (right).}
\end{figure}

\vfill
\begin{figure}[H]
\centering
\includegraphics[width=0.475\linewidth,height=54mm,keepaspectratio]{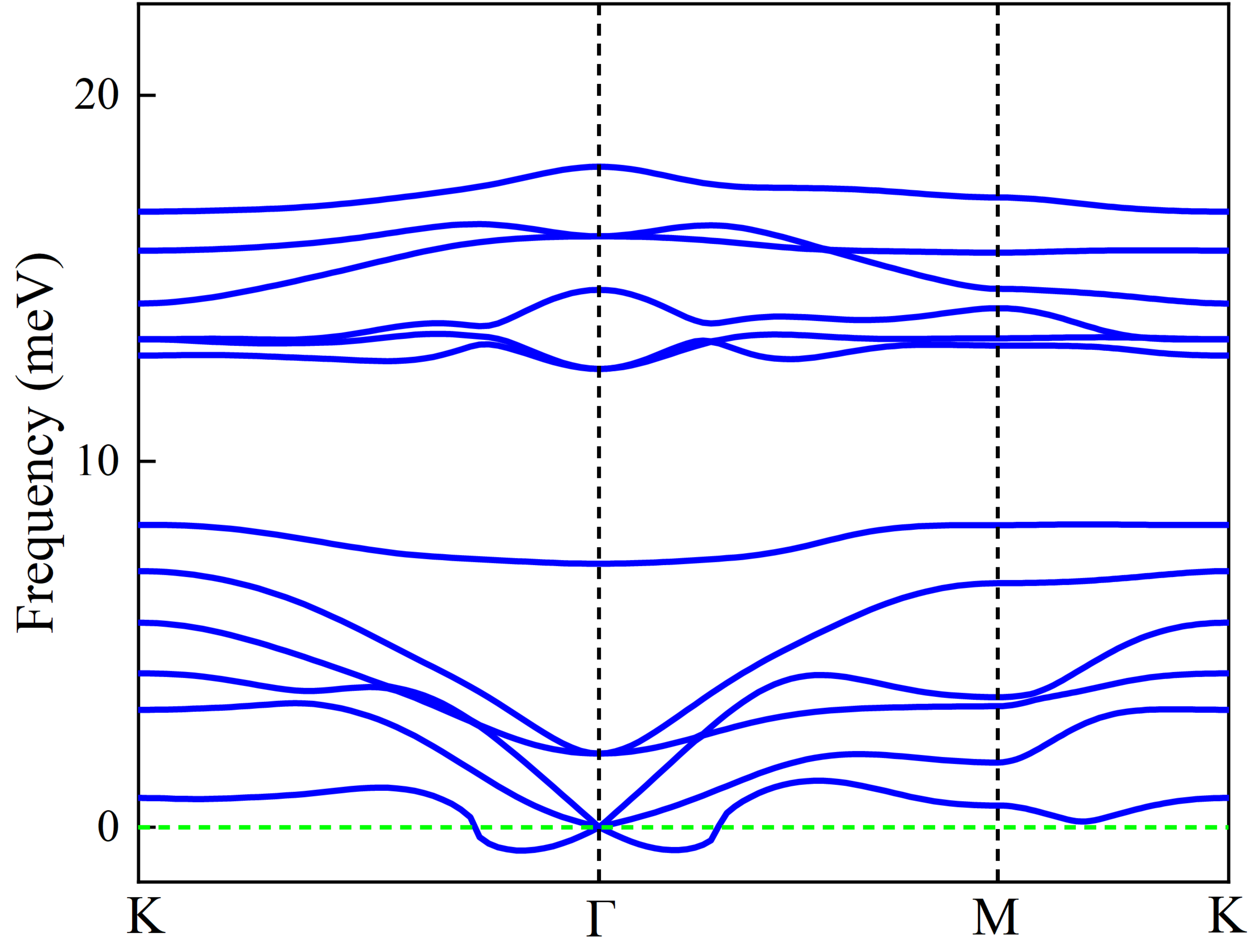}\hspace{0.015\linewidth}\includegraphics[width=0.475\linewidth,height=54mm,keepaspectratio]{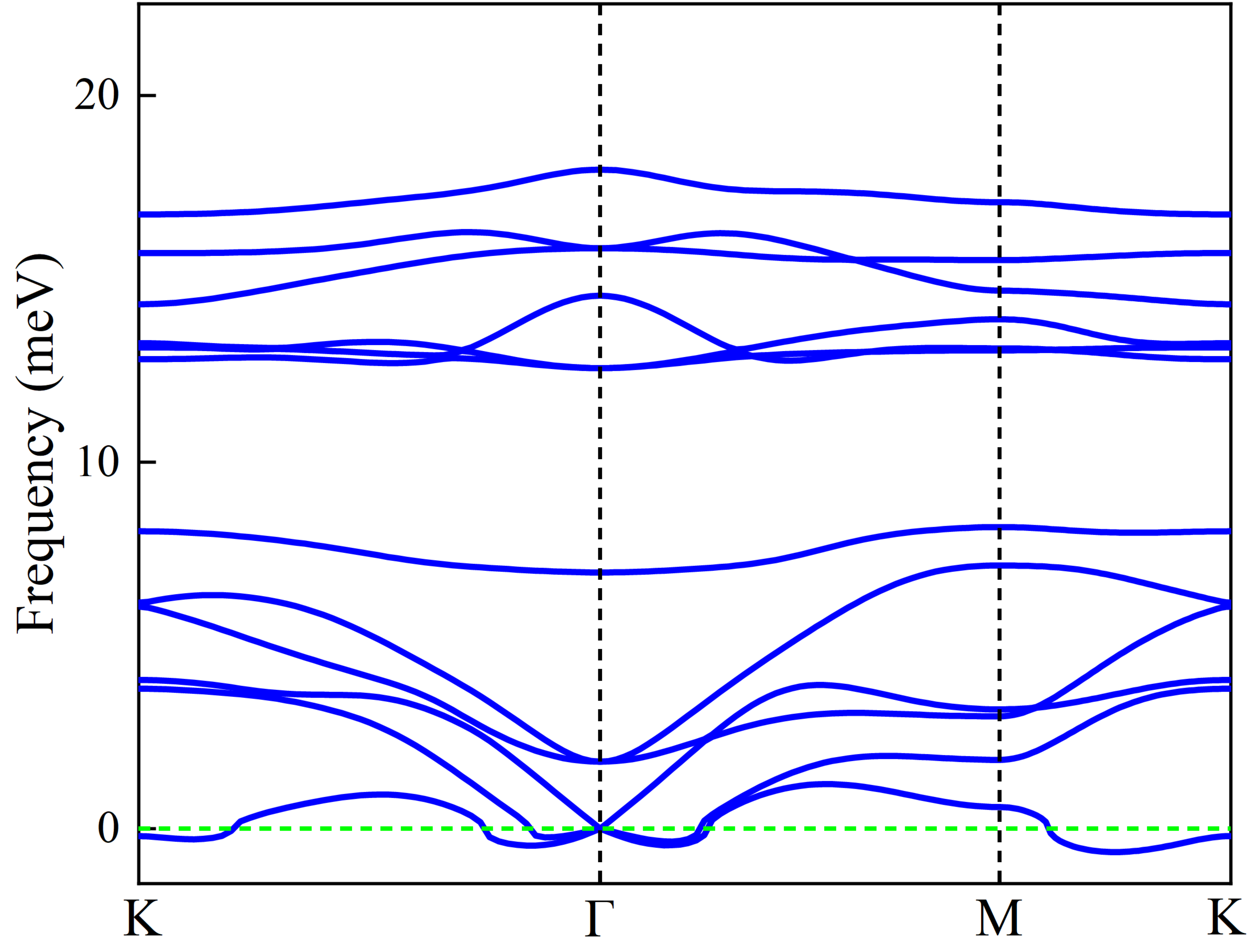}
\caption*{Figure S51. Harmonic phonon dispersions of α-Pb\chemSub{2}SbBi (left) and β-Pb\chemSub{2}SbBi (right).}
\end{figure}

\smsection{IV. Temperature-dependent phonons and MLMD}

\begin{figure}[H]
\centering
\includegraphics[width=0.96\linewidth,height=89mm,keepaspectratio]{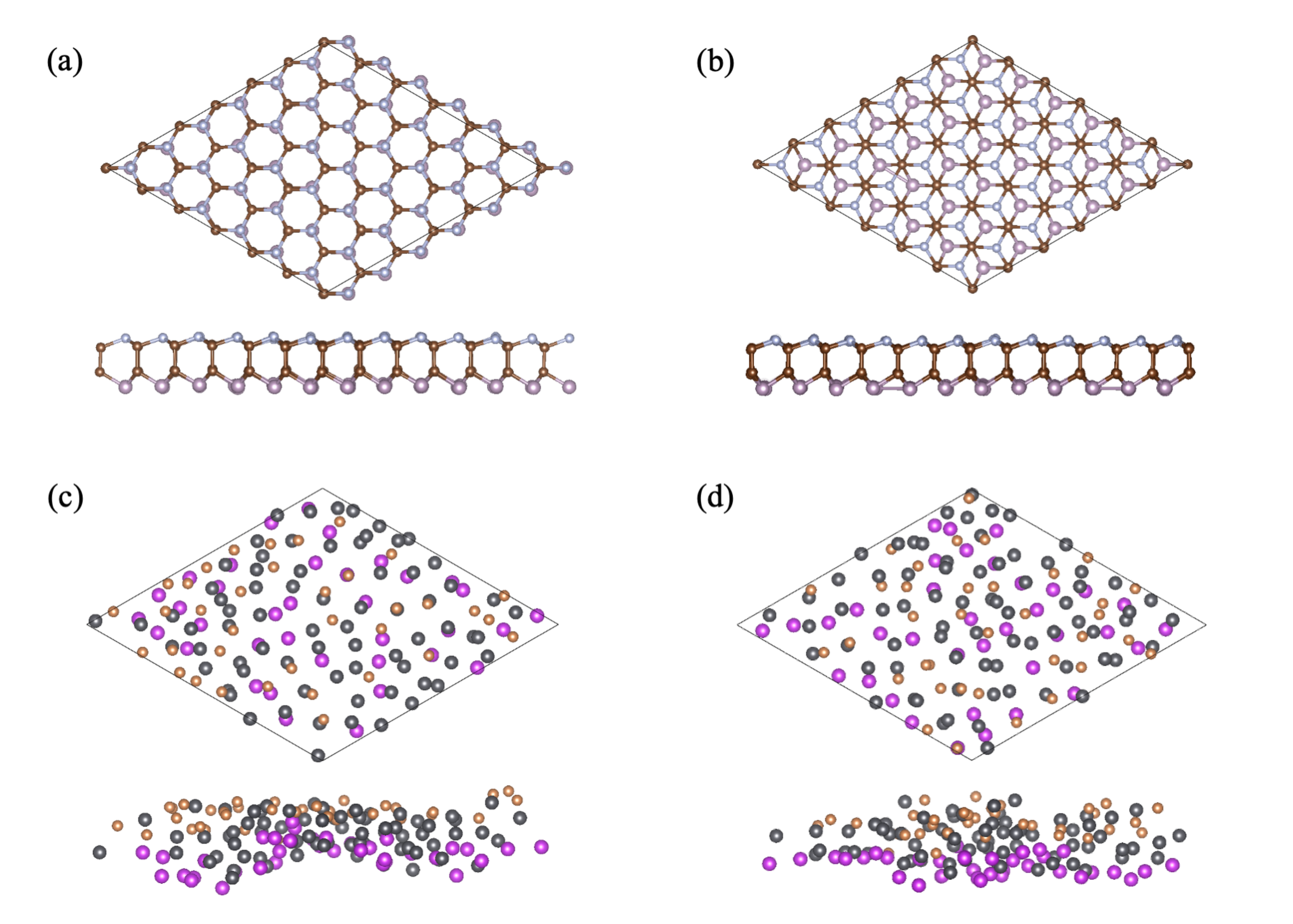}
\caption*{Figure S52. Top and side views of (a) α-C\chemSub{2}NP, (b) β-C\chemSub{2}NP, (c) α-Pb\chemSub{2}SbBi and (d) β-Pb\chemSub{2}SbBi after 20~ps of MLMD at 300~K. In the trajectories shown, both C\chemSub{2}NP sheets retain their original nearest neighbours. Both Pb\chemSub{2}SbBi sheets exhibit larger atomic displacements and changes in local coordination.}
\end{figure}

\begin{figure}[H]
\centering
\includegraphics[width=.94\linewidth,height=81mm,keepaspectratio]{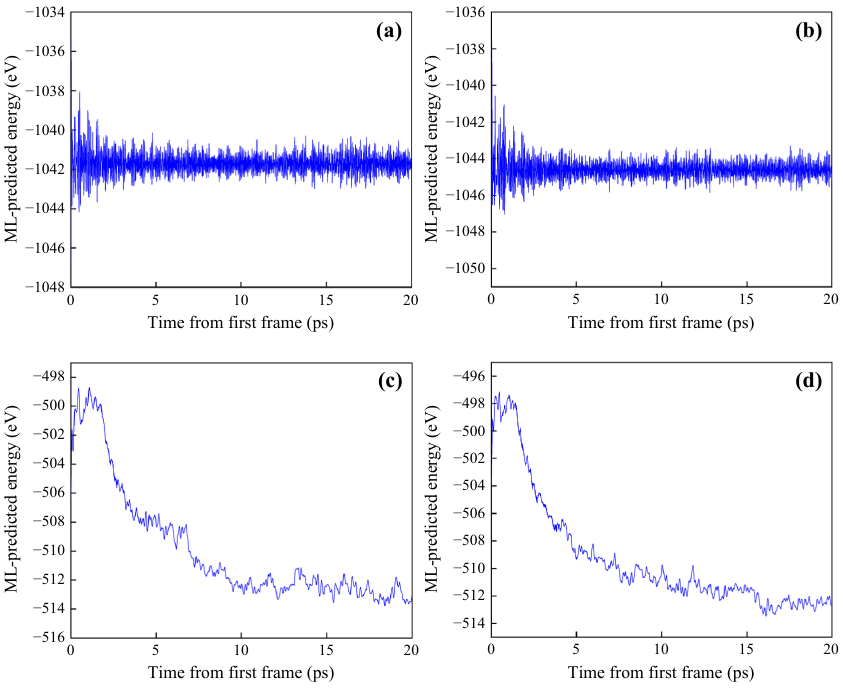}
\caption*{Figure S53. Energy per 144-atom supercell (ML TOTEN) predicted by the force field for each MLMD trajectory in Fig. S52. Time is measured from the first saved frame. The plots cover steps 3–20,000 and omit the first two zero entries.}
\end{figure}

\smsection{V. Electronic band structures and parameters}

\begin{table}[H]
\centering
\normalsize
\setlength{\tabcolsep}{3pt}
\renewcommand{\arraystretch}{1.79}
\caption*{Table~S6. Band gaps and band-edge positions of C\chemSub{2}XY at zero strain.}
\setlength{\PreprintTableContentWidth}{\dimexpr\linewidth-16\tabcolsep-9\arrayrulewidth\relax}
\begin{tabular}{|>{\centering\arraybackslash}p{0.221070395\PreprintTableContentWidth}|>{\centering\arraybackslash}p{0.111017358\PreprintTableContentWidth}|>{\centering\arraybackslash}p{0.111499518\PreprintTableContentWidth}|>{\centering\arraybackslash}p{0.111499518\PreprintTableContentWidth}|>{\centering\arraybackslash}p{0.111017358\PreprintTableContentWidth}|>{\centering\arraybackslash}p{0.111499518\PreprintTableContentWidth}|>{\centering\arraybackslash}p{0.111499518\PreprintTableContentWidth}|>{\centering\arraybackslash}p{0.110896818\PreprintTableContentWidth}|}
\hline
\multirow{2}{=}{Phase} & \multicolumn{3}{>{\centering\arraybackslash}p{\dimexpr0.334016393\PreprintTableContentWidth+4\tabcolsep+2\arrayrulewidth\relax}|}{PBE} & \multicolumn{3}{>{\centering\arraybackslash}p{\dimexpr0.334016393\PreprintTableContentWidth+4\tabcolsep+2\arrayrulewidth\relax}|}{PBE+SOC} & Δ \\
\cline{2-8}
 & Gap1\newline{}(eV) & CBM\newline{}position & VBM\newline{}position & Gap2\newline{}(eV) & CBM\newline{}position & VBM\newline{}position &  \\
\hline
\textit{α-}C\chemSub{2}NP & 1.710\chemSup{i} & K & Γ & 1.711\chemSup{i} & K-Γ & Γ & 0.001 \\
\hline
\textit{β-}C\chemSub{2}NP & 1.948\chemSup{i} & M & Γ & 1.898\chemSup{i} & M & Γ & -0.051 \\
\hline
\textit{α-}C\chemSub{2}NAs & 1.220\chemSup{i} & K & Γ & 1.174\chemSup{i} & K & Γ & -0.046 \\
\hline
\textit{β-}C\chemSub{2}NAs & 1.294\chemSup{i} & M & Γ & 1.258\chemSup{i} & M & Γ & -0.036 \\
\hline
\textit{α-}C\chemSub{2}NSb & 0.105\chemSup{d} & Γ & Γ & 0.057\chemSup{d} & Γ & Γ & -0.048 \\
\hline
\textit{β-}C\chemSub{2}NSb & 0.157\chemSup{d} & Γ & Γ & 0.107\chemSup{d} & Γ & Γ & -0.050 \\
\hline
\textit{α-}C\chemSub{2}NBi & 0.000 & Γ & Γ & 0.000 & / & / & 0.000 \\
\hline
\textit{β-}C\chemSub{2}NBi & 0.000 & Γ & Γ & 0.000 & / & / & 0.000 \\
\hline
\textit{α-}C\chemSub{2}PAs & 1.394\chemSup{i} & K & Γ & 1.339\chemSup{i} & K & Γ & -0.055 \\
\hline
\textit{β-}C\chemSub{2}PAs & 1.366\chemSup{i} & M & Γ & 1.315\chemSup{i} & M & Γ & -0.052 \\
\hline
\textit{α-}C\chemSub{2}PSb & 0.612\chemSup{i} & M & Γ & 0.549\chemSup{i} & K & Γ & -0.063 \\
\hline
\textit{β-}C\chemSub{2}PSb & 0.312\chemSup{i} & M & Γ & 0.254\chemSup{i} & M & Γ & -0.059 \\
\hline
\textit{α-}C\chemSub{2}PBi & 0.250\chemSup{i} & M & Γ & 0.135\chemSup{i} & M & Γ & -0.116 \\
\hline
\textit{β-}C\chemSub{2}PBi & 0.000 & / & / & 0.000 & / & / & 0.000 \\
\hline
\textit{α-}C\chemSub{2}AsSb & 0.557\chemSup{i} & M & Γ & 0.438\chemSup{i} & K & Γ & -0.120 \\
\hline
\textit{β-}C\chemSub{2}AsSb & 0.240\chemSup{i} & M & Γ & 0.153\chemSup{i} & M & Γ & -0.087 \\
\hline
\textit{α-}C\chemSub{2}AsBi & 0.221\chemSup{i} & M & Γ & 0.067\chemSup{i} & M & Γ & -0.154 \\
\hline
\textit{β-}C\chemSub{2}AsBi & 0.000 & / & / & 0.000 & / & / & 0.000 \\
\hline
\textit{α-}C\chemSub{2}SbBi & 0.000 & / & / & 0.000 & / & / & 0.000 \\
\hline
\textit{β-}C\chemSub{2}SbBi & 0.000 & / & / & 0.000 & / & / & 0.000 \\
\hline
\multicolumn{8}{|>{\raggedright\arraybackslash}p{\dimexpr1.000000000\PreprintTableContentWidth+14\tabcolsep+7\arrayrulewidth\relax}|}{The superscript d represents the direct gap, and i represents the indirect gap. Gap 1 and Gap 2 represent the band gaps calculated by PBE and PBE+SOC, respectively, Δ = Gap 2 – Gap1. Values are rounded to three decimal places. Δ is evaluated before rounding.} \\
\hline
\end{tabular}
\end{table}

\begin{table}[H]
\centering
\normalsize
\setlength{\tabcolsep}{3pt}
\renewcommand{\arraystretch}{1.79}
\caption*{Table~S7. Band gaps and band-edge positions of Si\chemSub{2}XY at zero strain.}
\setlength{\PreprintTableContentWidth}{\dimexpr\linewidth-16\tabcolsep-9\arrayrulewidth\relax}
\begin{tabular}{|>{\centering\arraybackslash}p{0.221070395\PreprintTableContentWidth}|>{\centering\arraybackslash}p{0.111017358\PreprintTableContentWidth}|>{\centering\arraybackslash}p{0.111499518\PreprintTableContentWidth}|>{\centering\arraybackslash}p{0.111499518\PreprintTableContentWidth}|>{\centering\arraybackslash}p{0.111017358\PreprintTableContentWidth}|>{\centering\arraybackslash}p{0.111499518\PreprintTableContentWidth}|>{\centering\arraybackslash}p{0.111499518\PreprintTableContentWidth}|>{\centering\arraybackslash}p{0.110896818\PreprintTableContentWidth}|}
\hline
\multirow{2}{=}{Phase} & \multicolumn{3}{>{\centering\arraybackslash}p{\dimexpr0.334016393\PreprintTableContentWidth+4\tabcolsep+2\arrayrulewidth\relax}|}{PBE} & \multicolumn{3}{>{\centering\arraybackslash}p{\dimexpr0.334016393\PreprintTableContentWidth+4\tabcolsep+2\arrayrulewidth\relax}|}{PBE+SOC} & Δ \\
\cline{2-8}
 & Gap1\newline{}(eV) & CBM\newline{}position & VBM\newline{}position & Gap2\newline{}(eV) & CBM\newline{}position & VBM\newline{}position &  \\
\hline
\textit{α-}Si\chemSub{2}NP & 0.000 & / & / & 0.000 & / & / & 0.000 \\
\hline
\textit{β-}Si\chemSub{2}NP & 0.293\chemSup{i} & M & Γ & 0.281\chemSup{i} & Γ-M & Γ & -0.012 \\
\hline
\textit{α-}Si\chemSub{2}NAs & 0.000 & / & / & 0.000 & / & / & 0.000 \\
\hline
\textit{β-}Si\chemSub{2}NAs & 0.000 & / & / & 0.000 & / & / & 0.000 \\
\hline
\textit{α-}Si\chemSub{2}NSb & 0.000 & / & / & 0.000 & / & / & 0.000 \\
\hline
\textit{β-}Si\chemSub{2}NSb & 0.000 & / & / & 0.000 & / & / & 0.000 \\
\hline
\textit{α-}Si\chemSub{2}NBi & 0.000 & / & / & 0.000 & / & / & 0.000 \\
\hline
\textit{β-}Si\chemSub{2}NBi & 0.000 & / & / & 0.000 & / & / & 0.000 \\
\hline
\textit{α-}Si\chemSub{2}PAs & 1.246\chemSup{i} & M & Γ & 1.162\chemSup{i} & M & Γ & -0.084 \\
\hline
\textit{β-}Si\chemSub{2}PAs & 1.605\chemSup{i} & M & Γ & 1.525\chemSup{i} & M & Γ & -0.080 \\
\hline
\textit{α-}Si\chemSub{2}PSb & 0.283\chemSup{i} & M & Γ & 0.140\chemSup{i} & M & Γ & -0.143 \\
\hline
\textit{β-}Si\chemSub{2}PSb & 0.589\chemSup{i} & M & Γ & 0.448\chemSup{i} & M & Γ & -0.141 \\
\hline
\textit{α-}Si\chemSub{2}PBi & 0.000 & / & / & 0.000 & / & / & 0.000 \\
\hline
\textit{β-}Si\chemSub{2}PBi & 0.053\chemSup{d} & Γ & Γ & 0.018\chemSup{d} & Γ & Γ & -0.035 \\
\hline
\textit{α-}Si\chemSub{2}AsSb & 0.844\chemSup{i} & M & Γ & 0.697\chemSup{i} & M & Γ & -0.147 \\
\hline
\textit{β-}Si\chemSub{2}AsSb & 0.938\chemSup{d} & Γ & Γ & 0.792\chemSup{d} & Γ & Γ & -0.147 \\
\hline
\textit{α-}Si\chemSub{2}AsBi & 0.172\chemSup{d} & Γ & Γ & 0.035\chemSup{d} & Γ-M & Γ-M & -0.137 \\
\hline
\textit{β-}Si\chemSub{2}AsBi & 0.246\chemSup{d} & Γ & Γ & 0.018\chemSup{i} & Γ-M & Γ & -0.229 \\
\hline
\textit{α-}Si\chemSub{2}SbBi & 0.901\chemSup{i} & M & Γ & 0.500\chemSup{i} & M-K & Γ & -0.401 \\
\hline
\textit{β-}Si\chemSub{2}SbBi & 0.888\chemSup{i} & M & Γ & 0.490\chemSup{i} & M-K & Γ & -0.398 \\
\hline
\multicolumn{8}{|>{\raggedright\arraybackslash}p{\dimexpr1.000000000\PreprintTableContentWidth+14\tabcolsep+7\arrayrulewidth\relax}|}{The superscript d represents the direct gap, and i represents the indirect gap. Gap 1 and Gap 2 represent the band gaps calculated by PBE and PBE+SOC, respectively, Δ = Gap 2 – Gap1. Values are rounded to three decimal places. Δ is evaluated before rounding.} \\
\hline
\end{tabular}
\end{table}

\begin{table}[H]
\centering
\normalsize
\setlength{\tabcolsep}{3pt}
\renewcommand{\arraystretch}{1.79}
\caption*{Table~S8. Band gaps and band-edge positions of Ge\chemSub{2}XY at zero strain.}
\setlength{\PreprintTableContentWidth}{\dimexpr\linewidth-16\tabcolsep-9\arrayrulewidth\relax}
\begin{tabular}{|>{\centering\arraybackslash}p{0.221070395\PreprintTableContentWidth}|>{\centering\arraybackslash}p{0.111017358\PreprintTableContentWidth}|>{\centering\arraybackslash}p{0.111499518\PreprintTableContentWidth}|>{\centering\arraybackslash}p{0.111499518\PreprintTableContentWidth}|>{\centering\arraybackslash}p{0.111017358\PreprintTableContentWidth}|>{\centering\arraybackslash}p{0.111499518\PreprintTableContentWidth}|>{\centering\arraybackslash}p{0.111499518\PreprintTableContentWidth}|>{\centering\arraybackslash}p{0.110896818\PreprintTableContentWidth}|}
\hline
\multirow{2}{=}{Phase} & \multicolumn{3}{>{\centering\arraybackslash}p{\dimexpr0.334016393\PreprintTableContentWidth+4\tabcolsep+2\arrayrulewidth\relax}|}{PBE} & \multicolumn{3}{>{\centering\arraybackslash}p{\dimexpr0.334016393\PreprintTableContentWidth+4\tabcolsep+2\arrayrulewidth\relax}|}{PBE+SOC} & Δ \\
\cline{2-8}
 & Gap1\newline{}(eV) & CBM\newline{}position & VBM\newline{}position & Gap2\newline{}(eV) & CBM\newline{}position & VBM\newline{}position &  \\
\hline
\textit{α-}Ge\chemSub{2}NP & 0.023\chemSup{d} & Γ & Γ & 0.027\chemSup{d} & Γ & Γ & 0.004 \\
\hline
\textit{β-}Ge\chemSub{2}NP & 0.294\chemSup{d} & Γ & Γ & 0.259\chemSup{d} & Γ & Γ & -0.036 \\
\hline
\textit{α-}Ge\chemSub{2}NAs & 0.000 & / & / & 0.000 & / & / & 0.000 \\
\hline
\textit{β-}Ge\chemSub{2}NAs & 0.000 & / & / & 0.000 & / & / & 0.000 \\
\hline
\textit{α-}Ge\chemSub{2}NSb & 0.000 & / & / & 0.000 & / & / & 0.000 \\
\hline
\textit{β-}Ge\chemSub{2}NSb & 0.000 & / & / & 0.000 & / & / & 0.000 \\
\hline
\textit{α-}Ge\chemSub{2}NBi & 0.000 & / & / & 0.000 & / & / & 0.000 \\
\hline
\textit{β-}Ge\chemSub{2}NBi & 0.000 & / & / & 0.000 & / & / & 0.000 \\
\hline
\textit{α-}Ge\chemSub{2}PAs & 1.060\chemSup{i} & M & Γ & 0.939\chemSup{i} & M & Γ & -0.121 \\
\hline
\textit{β-}Ge\chemSub{2}PAs & 1.089\chemSup{i} & M & Γ & 0.965\chemSup{i} & M & Γ & -0.123 \\
\hline
\textit{α-}Ge\chemSub{2}PSb & 0.007\chemSup{d} & Γ & Γ & 0.014\chemSup{i} & Γ-M & Γ-M & 0.007 \\
\hline
\textit{β-}Ge\chemSub{2}PSb & 0.030\chemSup{d} & Γ & Γ & 0.006\chemSup{d} & Γ & Γ & -0.024 \\
\hline
\textit{α-}Ge\chemSub{2}PBi & 0.000 & / & / & 0.000 & / & / & 0.000 \\
\hline
\textit{β-}Ge\chemSub{2}PBi & 0.000 & / & / & 0.000 & / & / & 0.000 \\
\hline
\textit{α-}Ge\chemSub{2}AsSb & 0.253\chemSup{d} & Γ & Γ & 0.080\chemSup{d} & Γ & Γ & -0.174 \\
\hline
\textit{β-}Ge\chemSub{2}AsSb & 0.297\chemSup{d} & Γ & Γ & 0.119\chemSup{d} & Γ & Γ & -0.178 \\
\hline
\textit{α-}Ge\chemSub{2}AsBi & 0.000 & M & Γ & 0.035\chemSup{i} & Γ-M & Γ-M & 0.035 \\
\hline
\textit{β-}Ge\chemSub{2}AsBi & 0.000 & / & / & 0.015\chemSup{i} & M-K & Γ-M & 0.015 \\
\hline
\textit{α-}Ge\chemSub{2}SbBi & 0.000 & M & Γ & 0.000 & / & / & 0.000 \\
\hline
\textit{β-}Ge\chemSub{2}SbBi & 0.000 & M & Γ & 0.000 & / & / & 0.000 \\
\hline
\multicolumn{8}{|>{\raggedright\arraybackslash}p{\dimexpr1.000000000\PreprintTableContentWidth+14\tabcolsep+7\arrayrulewidth\relax}|}{The superscript d represents the direct gap, and i represents the indirect gap. Gap 1 and Gap 2 represent the band gaps calculated by PBE and PBE+SOC, respectively, Δ = Gap 2 – Gap1. Values are rounded to three decimal places. Δ is evaluated before rounding.} \\
\hline
\end{tabular}
\end{table}

\begin{table}[H]
\centering
\normalsize
\setlength{\tabcolsep}{3pt}
\renewcommand{\arraystretch}{1.79}
\caption*{Table~S9. Band gaps and band-edge positions of Sn\chemSub{2}XY at zero strain.}
\setlength{\PreprintTableContentWidth}{\dimexpr\linewidth-16\tabcolsep-9\arrayrulewidth\relax}
\begin{tabular}{|>{\centering\arraybackslash}p{0.221070395\PreprintTableContentWidth}|>{\centering\arraybackslash}p{0.111017358\PreprintTableContentWidth}|>{\centering\arraybackslash}p{0.111499518\PreprintTableContentWidth}|>{\centering\arraybackslash}p{0.111499518\PreprintTableContentWidth}|>{\centering\arraybackslash}p{0.111017358\PreprintTableContentWidth}|>{\centering\arraybackslash}p{0.111499518\PreprintTableContentWidth}|>{\centering\arraybackslash}p{0.111499518\PreprintTableContentWidth}|>{\centering\arraybackslash}p{0.110896818\PreprintTableContentWidth}|}
\hline
\multirow{2}{=}{Phase} & \multicolumn{3}{>{\centering\arraybackslash}p{\dimexpr0.334016393\PreprintTableContentWidth+4\tabcolsep+2\arrayrulewidth\relax}|}{PBE} & \multicolumn{3}{>{\centering\arraybackslash}p{\dimexpr0.334016393\PreprintTableContentWidth+4\tabcolsep+2\arrayrulewidth\relax}|}{PBE+SOC} & Δ \\
\cline{2-8}
 & Gap1\newline{}(eV) & CBM\newline{}position & VBM\newline{}position & Gap2\newline{}(eV) & CBM\newline{}position & VBM\newline{}position &  \\
\hline
\textit{α-}Sn\chemSub{2}NP & 0.015\chemSup{d} & Γ & Γ & 0.039\chemSup{d} & Γ & Γ & 0.024 \\
\hline
\textit{β-}Sn\chemSub{2}NP & 0.290\chemSup{d} & Γ & Γ & 0.244\chemSup{d} & Γ & Γ & -0.046 \\
\hline
\textit{α-}Sn\chemSub{2}NAs & 0.000 & / & / & 0.000 & / & / & 0.000 \\
\hline
\textit{β-}Sn\chemSub{2}NAs & 0.000 & / & / & 0.000 & / & / & 0.000 \\
\hline
\textit{α-}Sn\chemSub{2}NSb & 0.000 & / & / & 0.000 & / & / & 0.000 \\
\hline
\textit{β-}Sn\chemSub{2}NSb & 0.000 & / & / & 0.000 & / & / & 0.000 \\
\hline
\textit{α-}Sn\chemSub{2}NBi & 0.000 & / & / & 0.000 & / & / & 0.000 \\
\hline
\textit{β-}Sn\chemSub{2}NBi & 0.000 & / & / & 0.000 & / & / & 0.000 \\
\hline
\textit{α-}Sn\chemSub{2}PAs & 1.183\chemSup{d} & Γ & Γ & 1.036\chemSup{i} & M-K & Γ & -0.147 \\
\hline
\textit{β-}Sn\chemSub{2}PAs & 1.087\chemSup{i} & Γ-M & Γ & 1.012\chemSup{d} & Γ & Γ & -0.076 \\
\hline
\textit{α-}Sn\chemSub{2}PSb & 0.004\chemSup{d} & Γ & Γ & 0.020\chemSup{i} & Γ-M & Γ-M & 0.017 \\
\hline
\textit{β-}Sn\chemSub{2}PSb & 0.011\chemSup{d} & Γ & Γ & 0.026\chemSup{i} & Γ-M & Γ-M & 0.015 \\
\hline
\textit{α-}Sn\chemSub{2}PBi & 0.000 & / & Γ & 0.000 & / & / & 0.000 \\
\hline
\textit{β-}Sn\chemSub{2}PBi & 0.000 & / & / & 0.000 & / & / & 0.000 \\
\hline
\textit{α-}Sn\chemSub{2}AsSb & 0.243\chemSup{d} & Γ & Γ & 0.038\chemSup{d} & Γ & Γ & -0.205 \\
\hline
\textit{β-}Sn\chemSub{2}AsSb & 0.260\chemSup{d} & Γ & Γ & 0.048\chemSup{d} & Γ & Γ & -0.212 \\
\hline
\textit{α-}Sn\chemSub{2}AsBi & 0.073\chemSup{d} & Γ & Γ & 0.016\chemSup{i} & Γ-M & Γ-M & -0.058 \\
\hline
\textit{β-}Sn\chemSub{2}AsBi & 0.000 & / & / & 0.006\chemSup{i} & Γ-M & Γ-M & 0.006 \\
\hline
\textit{α-}Sn\chemSub{2}SbBi & 0.000 & / & / & 0.000 & / & / & 0.000 \\
\hline
\textit{β-}Sn\chemSub{2}SbBi & 0.000 & / & / & 0.000 & / & / & 0.000 \\
\hline
\multicolumn{8}{|>{\raggedright\arraybackslash}p{\dimexpr1.000000000\PreprintTableContentWidth+14\tabcolsep+7\arrayrulewidth\relax}|}{The superscript d represents the direct gap, and i represents the indirect gap. Gap 1 and Gap 2 represent the band gaps calculated by PBE and PBE+SOC, respectively, Δ = Gap 2 – Gap1. Values are rounded to three decimal places. Δ is evaluated before rounding.} \\
\hline
\end{tabular}
\end{table}

\begin{table}[H]
\centering
\normalsize
\setlength{\tabcolsep}{3pt}
\renewcommand{\arraystretch}{1.79}
\caption*{Table S10. Band gaps and band-edge positions of Pb\chemSub{2}XY at zero strain.}
\setlength{\PreprintTableContentWidth}{\dimexpr\linewidth-16\tabcolsep-9\arrayrulewidth\relax}
\begin{tabular}{|>{\centering\arraybackslash}p{0.221070395\PreprintTableContentWidth}|>{\centering\arraybackslash}p{0.111017358\PreprintTableContentWidth}|>{\centering\arraybackslash}p{0.111499518\PreprintTableContentWidth}|>{\centering\arraybackslash}p{0.111499518\PreprintTableContentWidth}|>{\centering\arraybackslash}p{0.111017358\PreprintTableContentWidth}|>{\centering\arraybackslash}p{0.111499518\PreprintTableContentWidth}|>{\centering\arraybackslash}p{0.111499518\PreprintTableContentWidth}|>{\centering\arraybackslash}p{0.110896818\PreprintTableContentWidth}|}
\hline
\multirow{2}{=}{Phase} & \multicolumn{3}{>{\centering\arraybackslash}p{\dimexpr0.334016393\PreprintTableContentWidth+4\tabcolsep+2\arrayrulewidth\relax}|}{PBE} & \multicolumn{3}{>{\centering\arraybackslash}p{\dimexpr0.334016393\PreprintTableContentWidth+4\tabcolsep+2\arrayrulewidth\relax}|}{PBE+SOC} & Δ \\
\cline{2-8}
 & Gap1\newline{}(eV) & CBM\newline{}position & VBM\newline{}position & Gap2\newline{}(eV) & CBM\newline{}position & VBM\newline{}position &  \\
\hline
\textit{α-}Pb\chemSub{2}NP & 0.185\chemSup{d} & Γ & Γ & 0.126\chemSup{d} & Γ & Γ & -0.059 \\
\hline
\textit{β-}Pb\chemSub{2}NP & 0.333\chemSup{i} & Γ-M & Γ & 0.291\chemSup{i} & Γ-M & Γ & -0.042 \\
\hline
\textit{α-}Pb\chemSub{2}NAs & 0.000 & / & / & 0.000 & / & / & 0.000 \\
\hline
\textit{β-}Pb\chemSub{2}NAs & 0.000 & / & / & 0.000 & / & / & 0.000 \\
\hline
\textit{α-}Pb\chemSub{2}NSb & 0.000 & / & / & 0.000 & / & / & 0.000 \\
\hline
\textit{β-}Pb\chemSub{2}NSb & 0.000 & / & / & 0.000 & / & / & 0.000 \\
\hline
\textit{α-}Pb\chemSub{2}NBi & 0.000 & / & / & 0.000 & / & / & 0.000 \\
\hline
\textit{β-}Pb\chemSub{2}NBi & 0.000 & / & / & 0.000 & / & / & 0.000 \\
\hline
\textit{α-}Pb\chemSub{2}PAs & 0.376\chemSup{i} & M & Γ-M & 0.214\chemSup{i} & M-K & Γ & -0.161 \\
\hline
\textit{β-}Pb\chemSub{2}PAs & 0.278\chemSup{i} & M & Γ-M & 0.153\chemSup{i} & M & Γ & -0.125 \\
\hline
\textit{α-}Pb\chemSub{2}PSb & 0.000 & / & / & 0.000 & / & Γ-M & 0.000 \\
\hline
\textit{β-}Pb\chemSub{2}PSb & 0.000 & / & / & 0.000 & / & Γ-M & 0.000 \\
\hline
\textit{α-}Pb\chemSub{2}PBi & 0.000 & / & / & 0.000 & / & Γ-M & 0.000 \\
\hline
\textit{β-}Pb\chemSub{2}PBi & 0.000 & / & / & 0.000 & / & Γ-M & 0.000 \\
\hline
\textit{α-}Pb\chemSub{2}AsSb & 0.000 & / & / & 0.000 & / & Γ-M & 0.000 \\
\hline
\textit{β-}Pb\chemSub{2}AsSb & 0.000 & / & / & 0.000 & / & Γ-M & 0.000 \\
\hline
\textit{α-}Pb\chemSub{2}AsBi & 0.000 & / & / & 0.000 & / & Γ-M & 0.000 \\
\hline
\textit{β-}Pb\chemSub{2}AsBi & 0.000 & / & / & 0.000 & / & Γ-M & 0.000 \\
\hline
\textit{α-}Pb\chemSub{2}SbBi & 0.034\chemSup{i} & M & Γ & 0.000 & M-K & Γ-M & -0.034 \\
\hline
\textit{β-}Pb\chemSub{2}SbBi & 0.000 & / & / & 0.000 & / & Γ-M & 0.000 \\
\hline
\multicolumn{8}{|>{\raggedright\arraybackslash}p{\dimexpr1.000000000\PreprintTableContentWidth+14\tabcolsep+7\arrayrulewidth\relax}|}{The superscript d represents the direct gap, and i represents the indirect gap. Gap 1 and Gap 2 represent the band gaps calculated by PBE and PBE+SOC, respectively, Δ = Gap 2 – Gap1. Values are rounded to three decimal places. Δ is evaluated before rounding.} \\
\hline
\end{tabular}
\end{table}

\clearpage
\begin{figure}[H]
\centering
\includegraphics[width=0.475\linewidth,height=54mm,keepaspectratio]{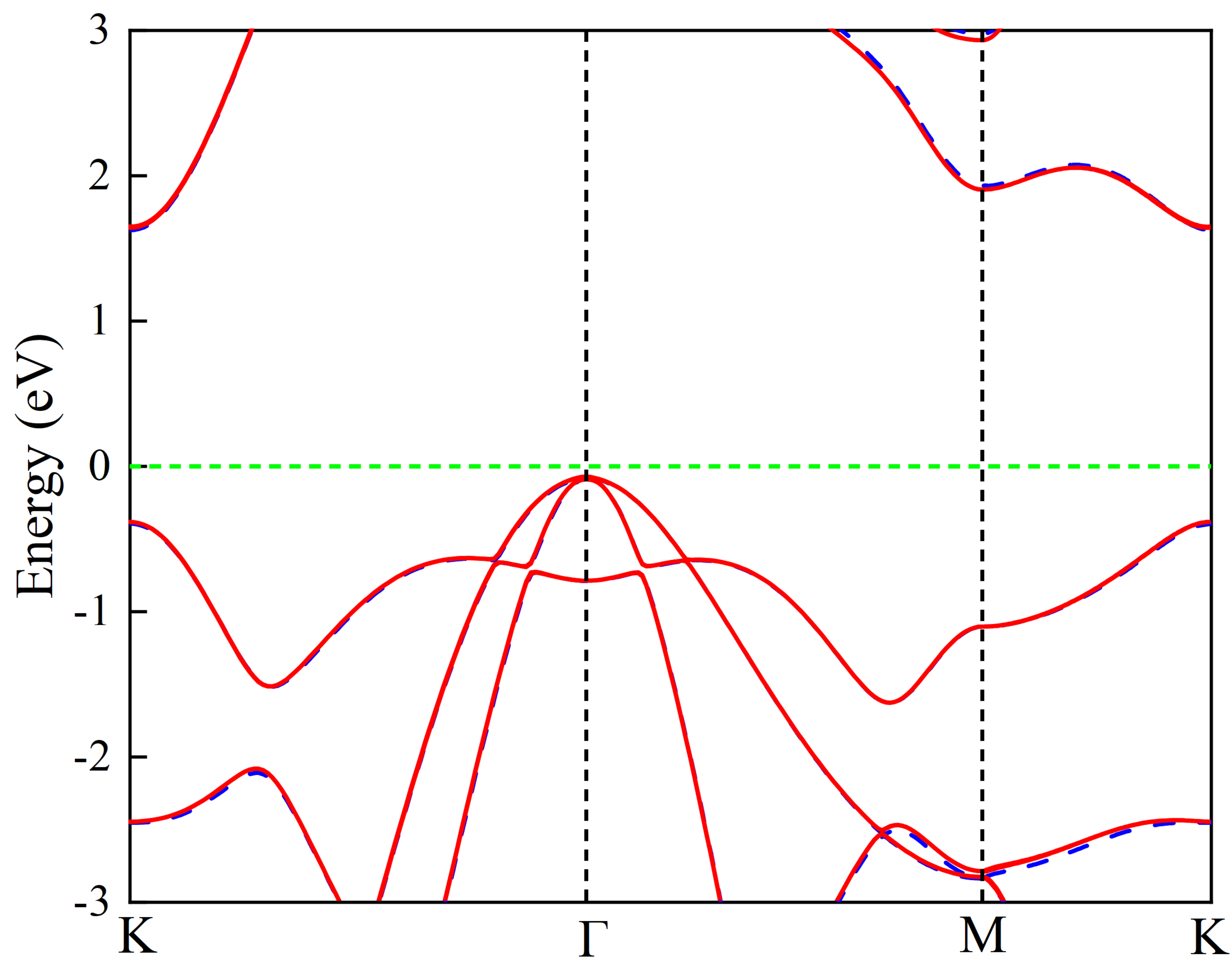}\hspace{0.015\linewidth}\includegraphics[width=0.475\linewidth,height=54mm,keepaspectratio]{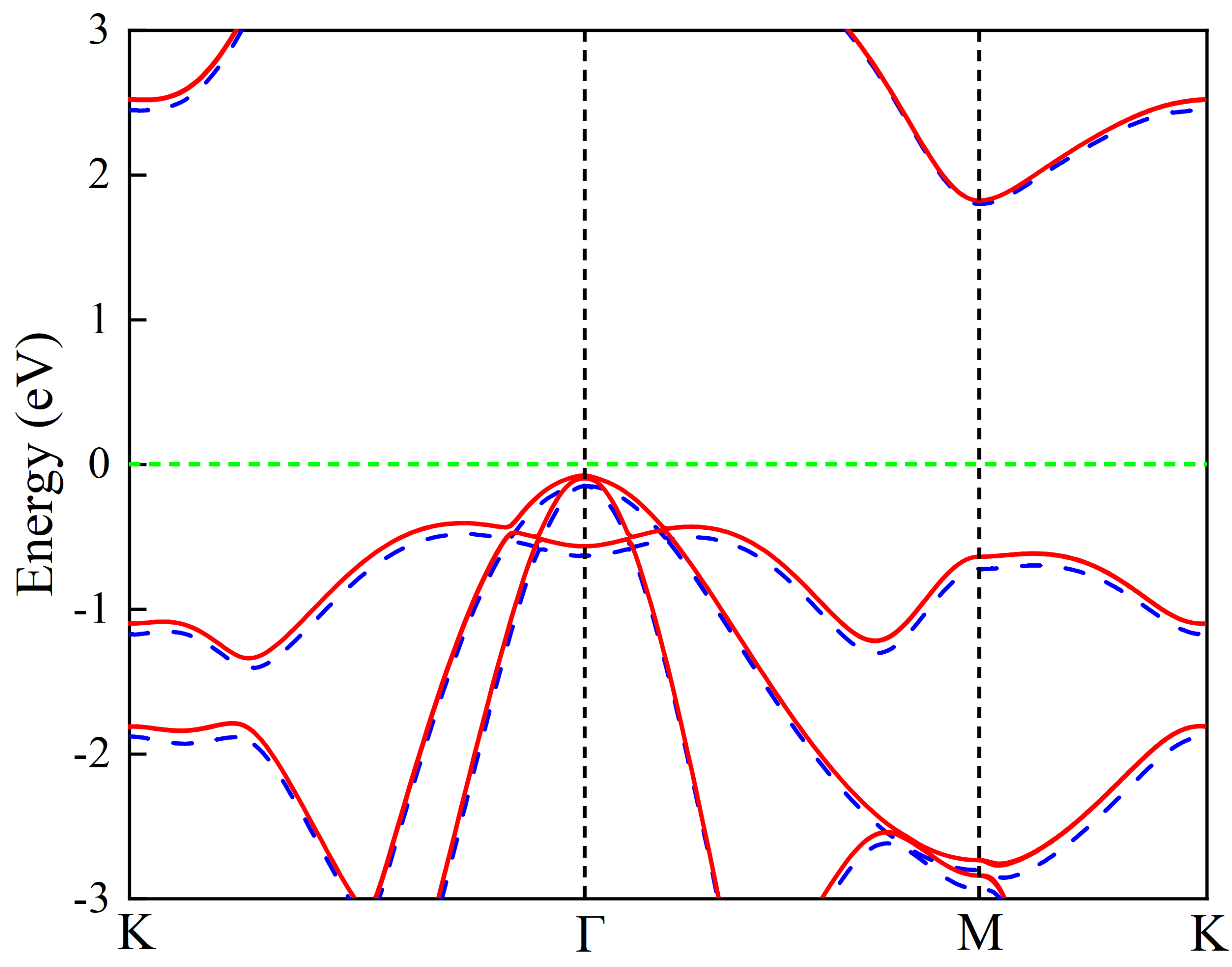}
\caption*{Figure S54. Electronic band structures of α-C\chemSub{2}NP (left) and β-C\chemSub{2}NP (right). Dashed blue and solid red lines denote PBE and PBE+SOC bands, respectively.}
\end{figure}

\vfill
\begin{figure}[H]
\centering
\includegraphics[width=0.475\linewidth,height=54mm,keepaspectratio]{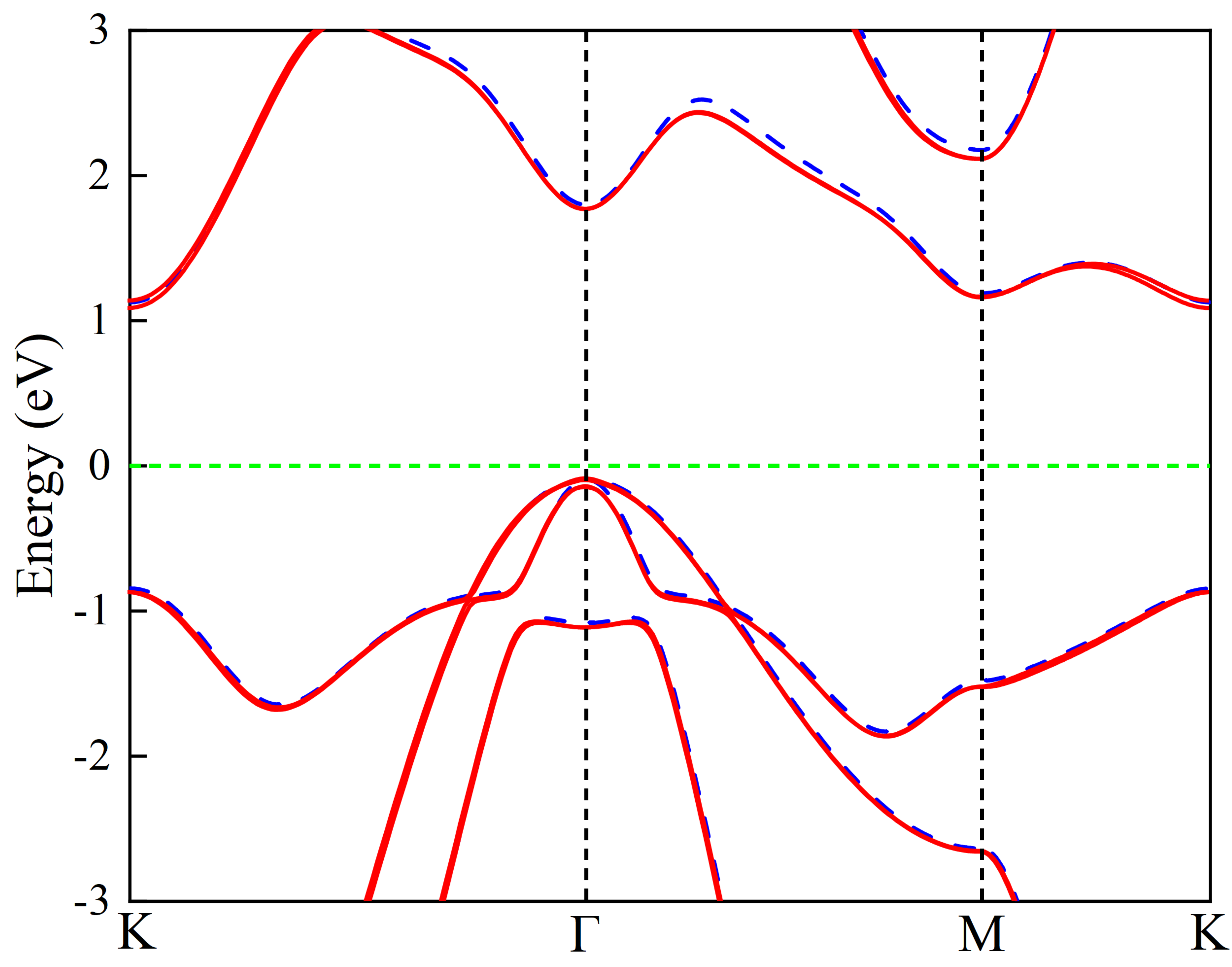}\hspace{0.015\linewidth}\includegraphics[width=0.475\linewidth,height=54mm,keepaspectratio]{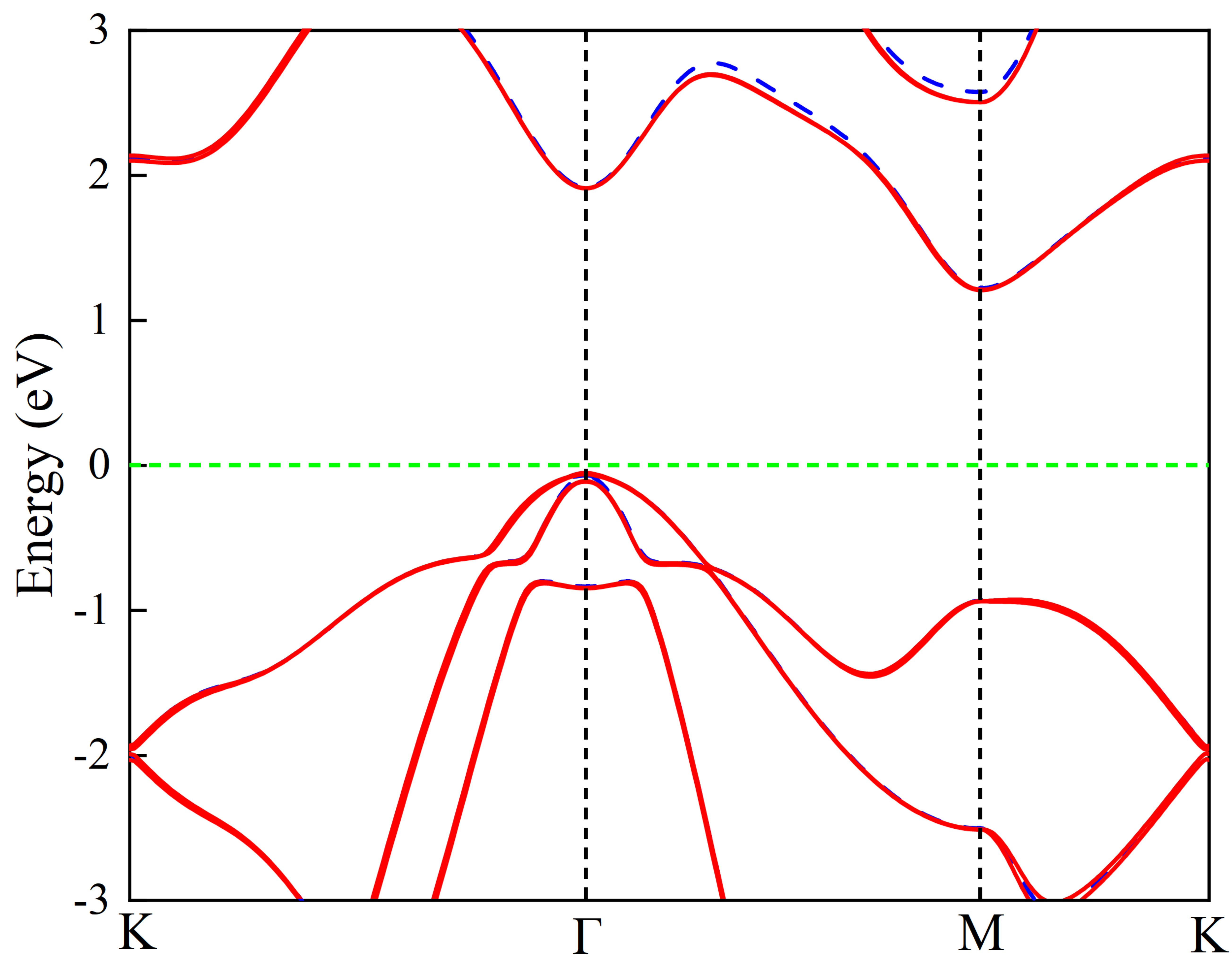}
\caption*{Figure S55. Electronic band structures of α-C\chemSub{2}NAs (left) and β-C\chemSub{2}NAs (right). Dashed blue and solid red lines denote PBE and PBE+SOC bands, respectively.}
\end{figure}

\vfill
\begin{figure}[H]
\centering
\includegraphics[width=0.475\linewidth,height=54mm,keepaspectratio]{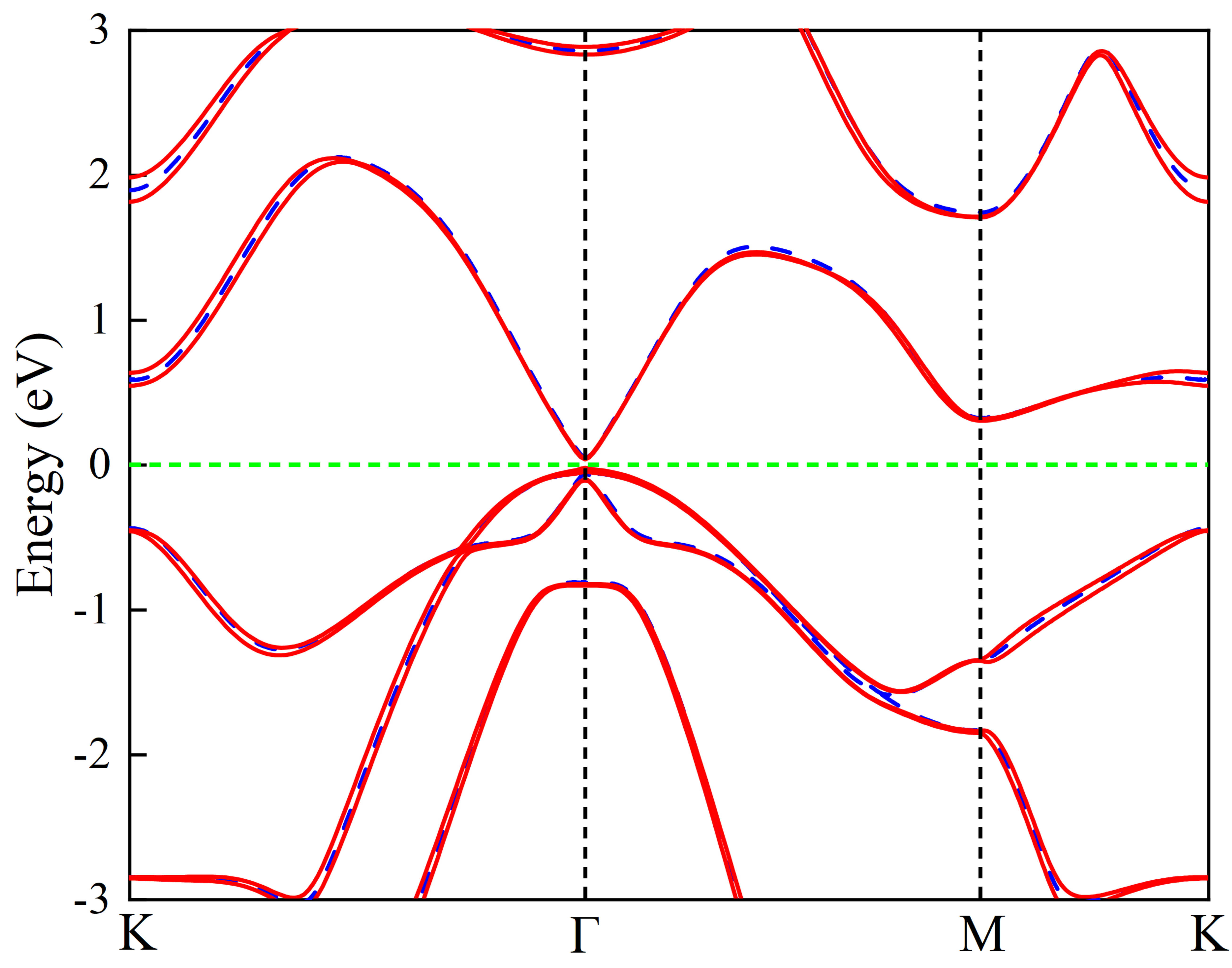}\hspace{0.015\linewidth}\includegraphics[width=0.475\linewidth,height=54mm,keepaspectratio]{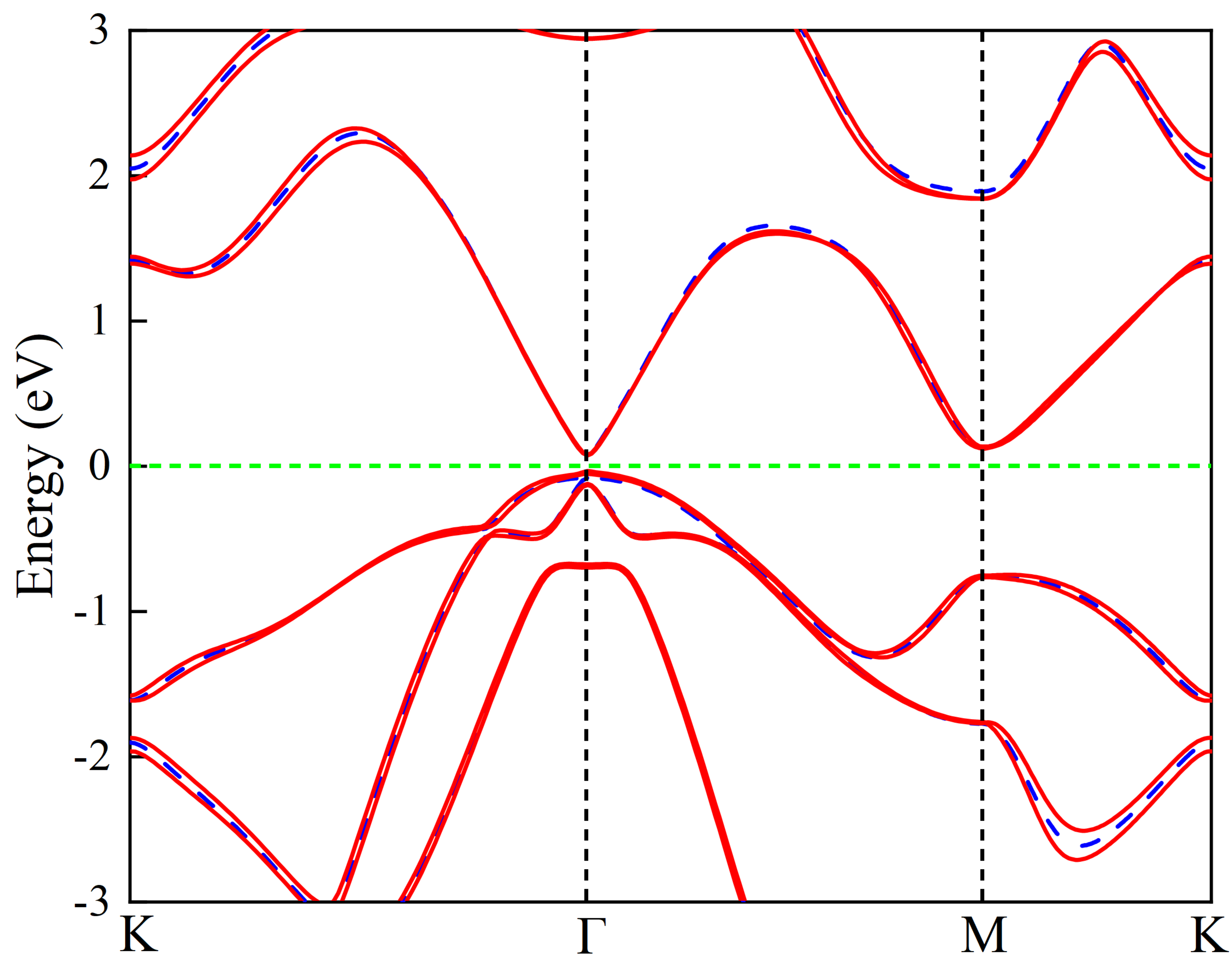}
\caption*{Figure S56. Electronic band structures of α-C\chemSub{2}NSb (left) and β-C\chemSub{2}NSb (right). Dashed blue and solid red lines denote PBE and PBE+SOC bands, respectively.}
\end{figure}

\clearpage
\begin{figure}[H]
\centering
\includegraphics[width=0.475\linewidth,height=54mm,keepaspectratio]{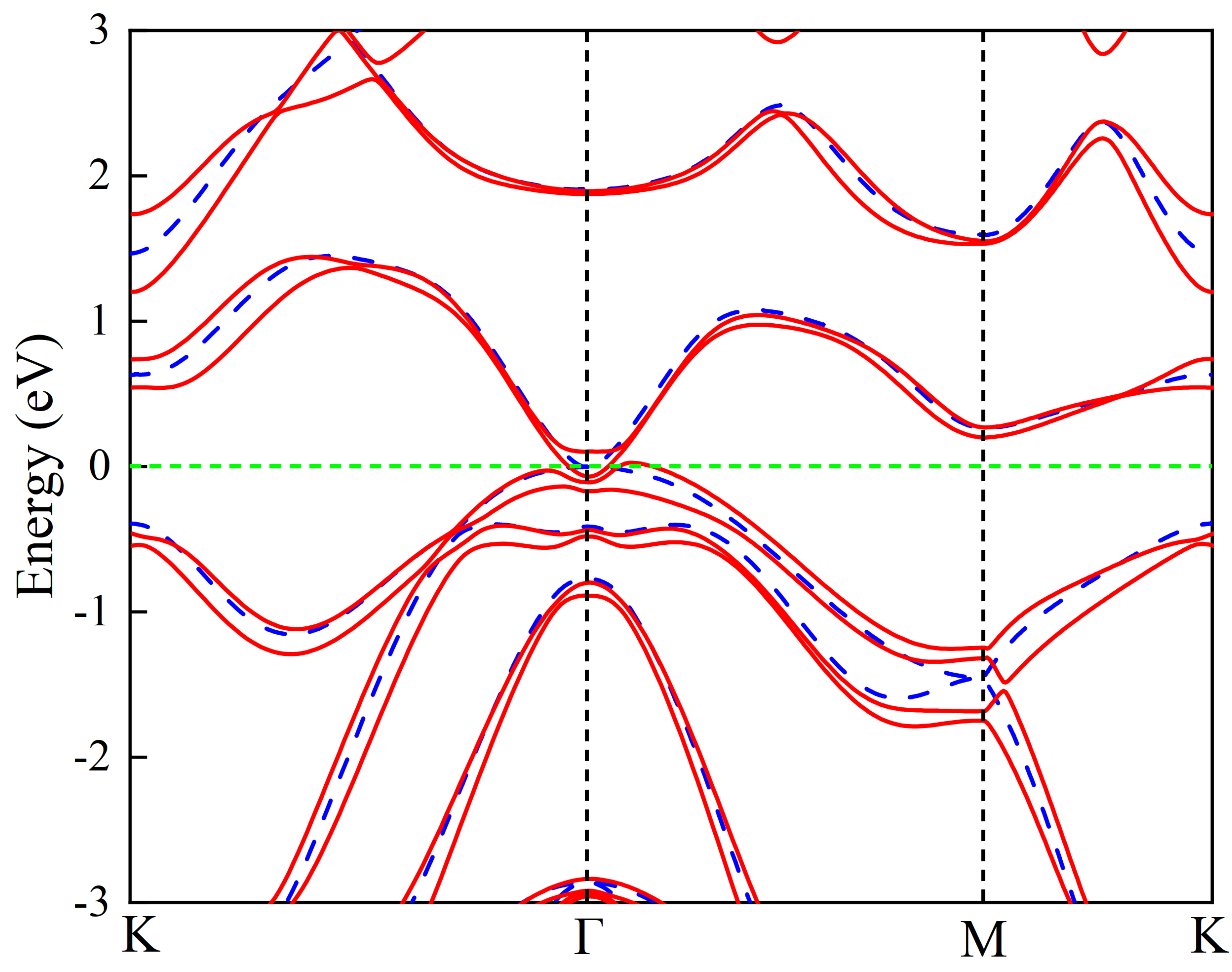}\hspace{0.015\linewidth}\includegraphics[width=0.475\linewidth,height=54mm,keepaspectratio]{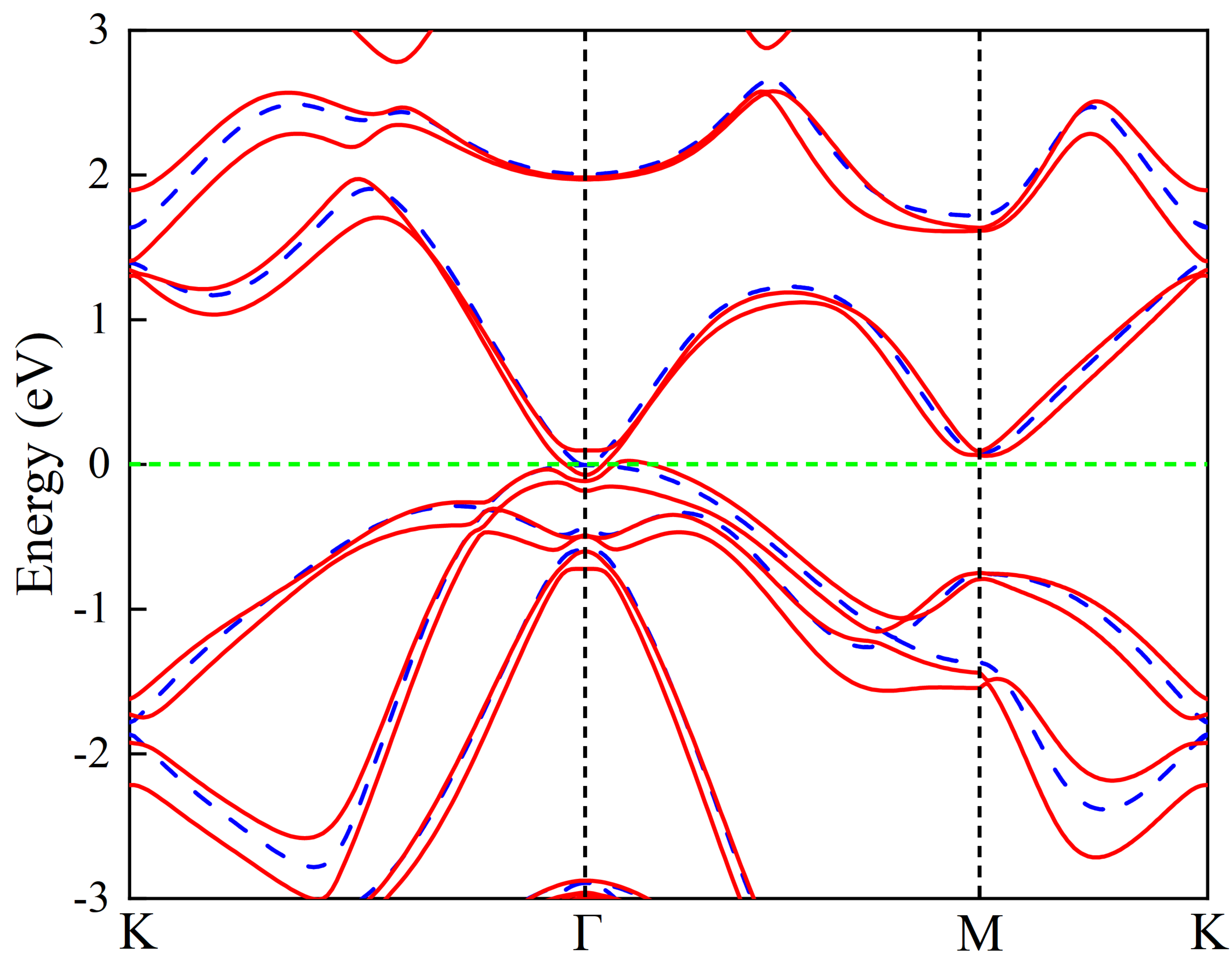}
\caption*{Figure S57. Electronic band structures of α-C\chemSub{2}NBi (left) and β-C\chemSub{2}NBi (right). Dashed blue and solid red lines denote PBE and PBE+SOC bands, respectively.}
\end{figure}

\vfill
\begin{figure}[H]
\centering
\includegraphics[width=0.475\linewidth,height=54mm,keepaspectratio]{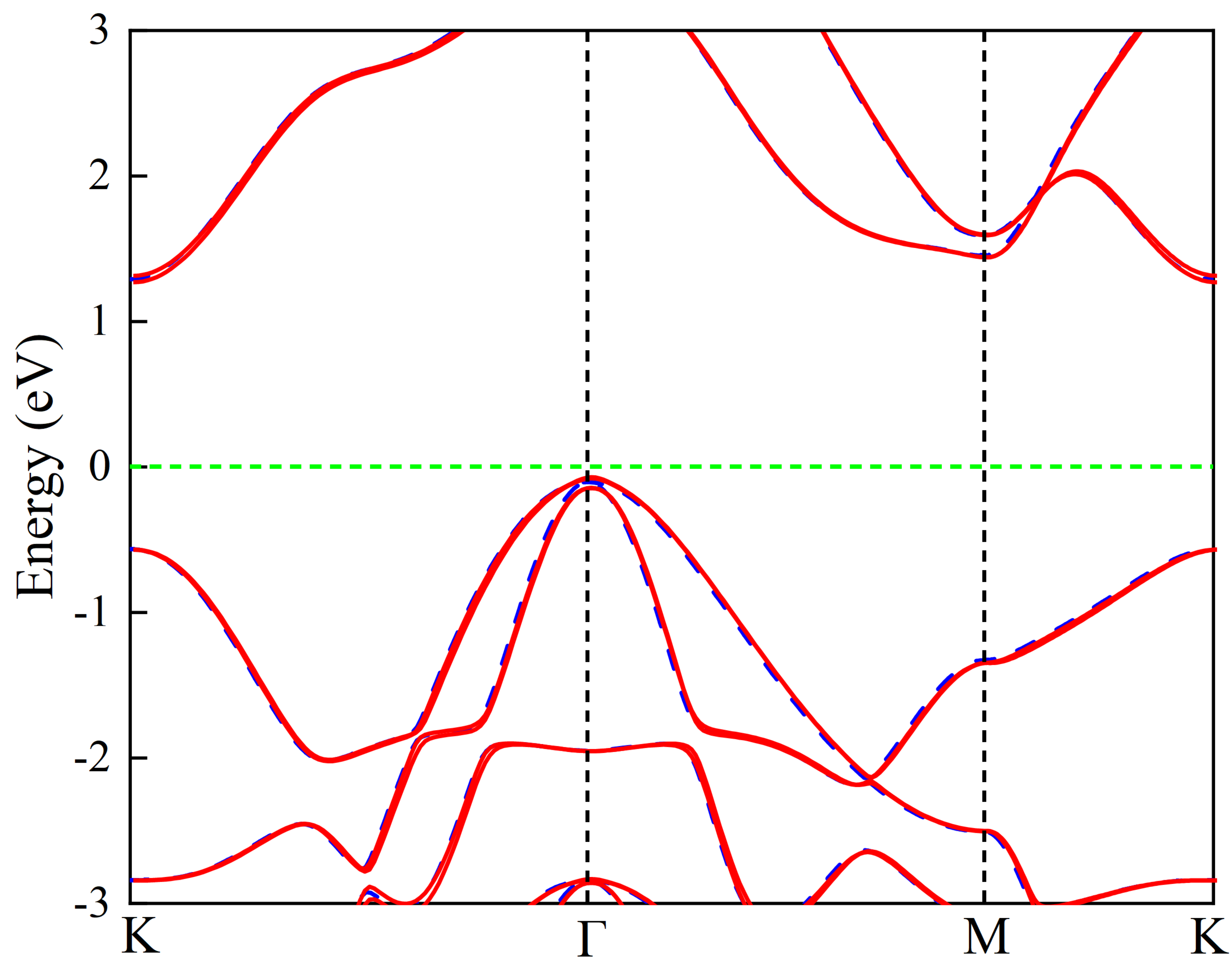}\hspace{0.015\linewidth}\includegraphics[width=0.475\linewidth,height=54mm,keepaspectratio]{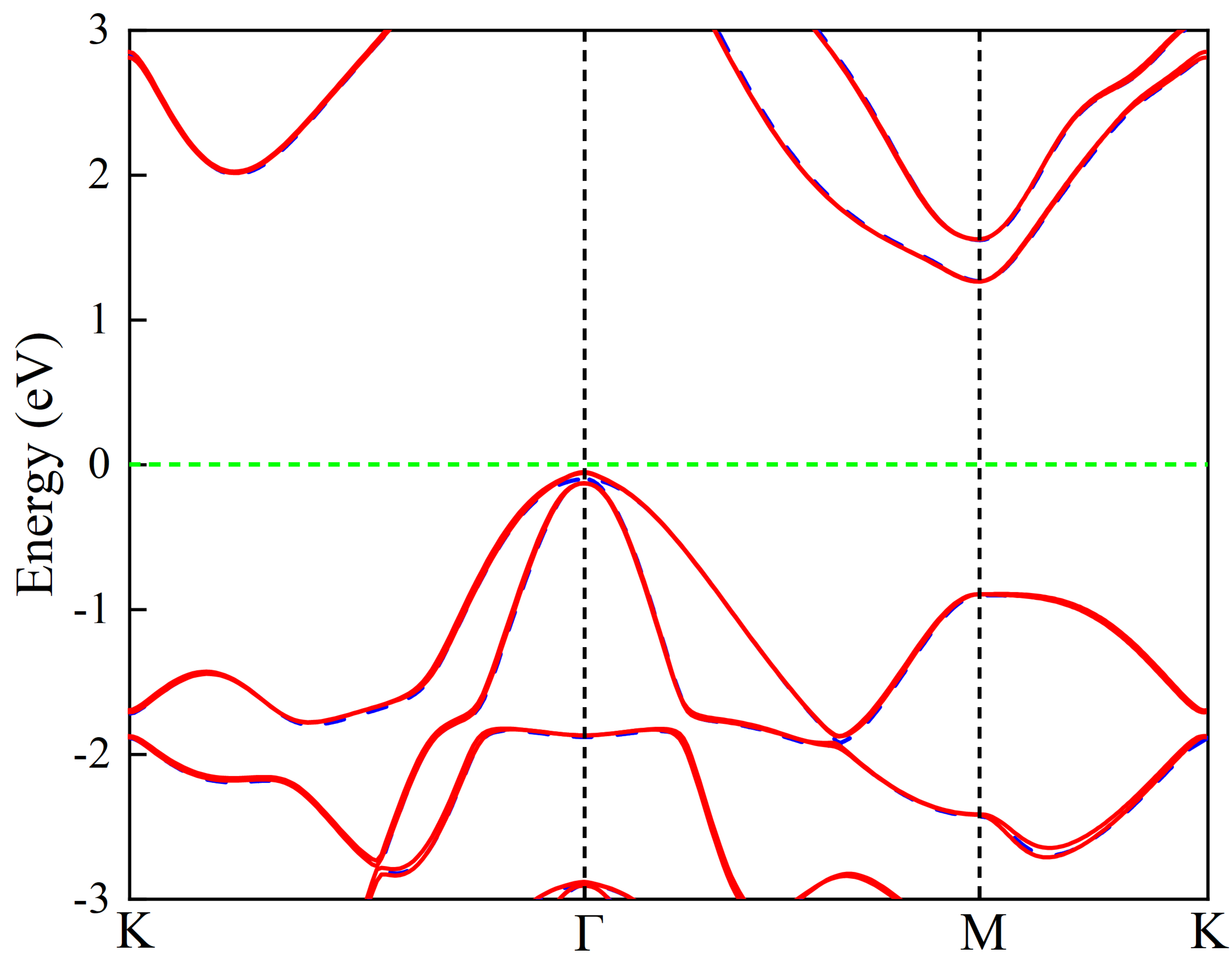}
\caption*{Figure S58. Electronic band structures of α-C\chemSub{2}PAs (left) and β-C\chemSub{2}PAs (right). Dashed blue and solid red lines denote PBE and PBE+SOC bands, respectively.}
\end{figure}

\vfill
\begin{figure}[H]
\centering
\includegraphics[width=0.475\linewidth,height=54mm,keepaspectratio]{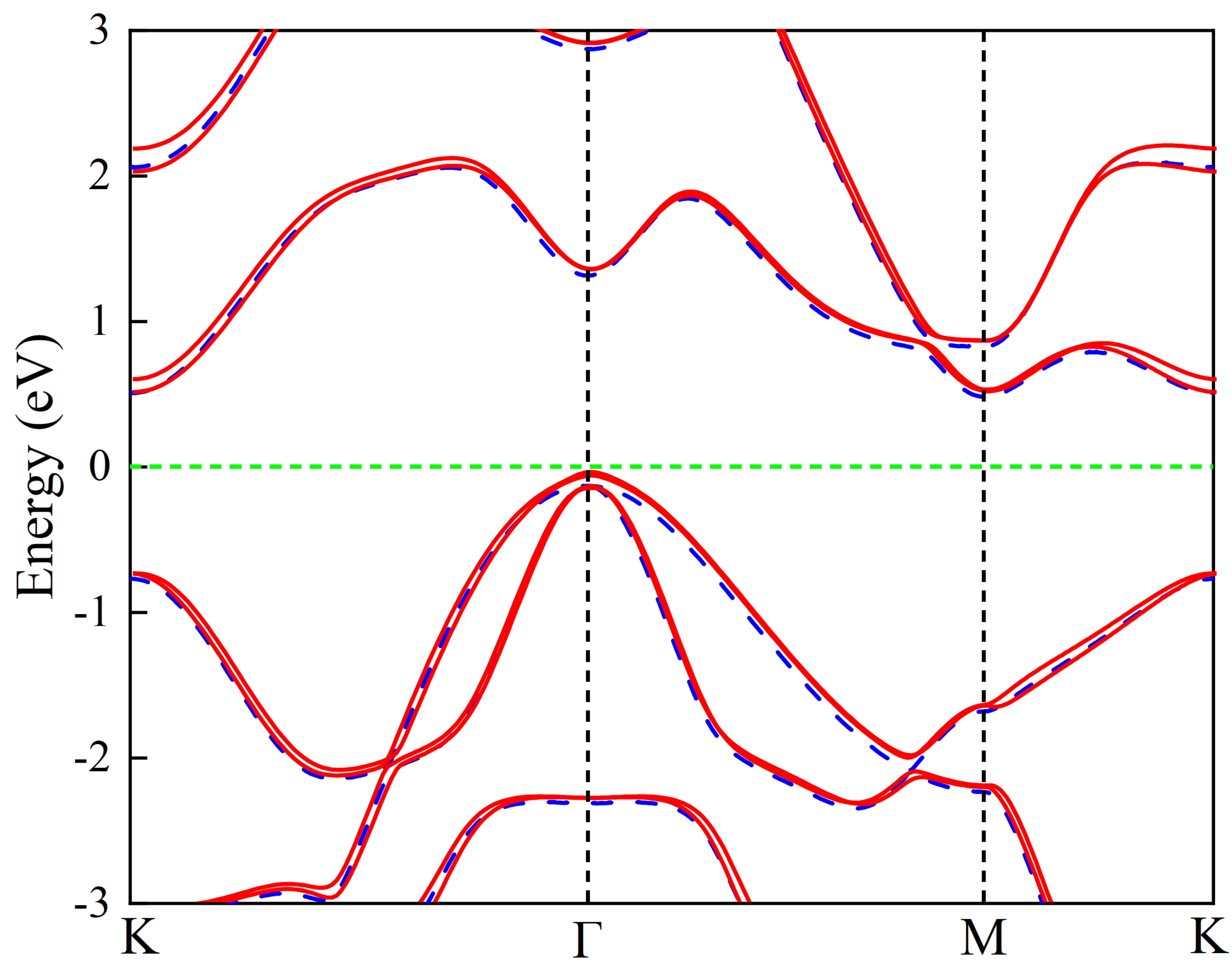}\hspace{0.015\linewidth}\includegraphics[width=0.475\linewidth,height=54mm,keepaspectratio]{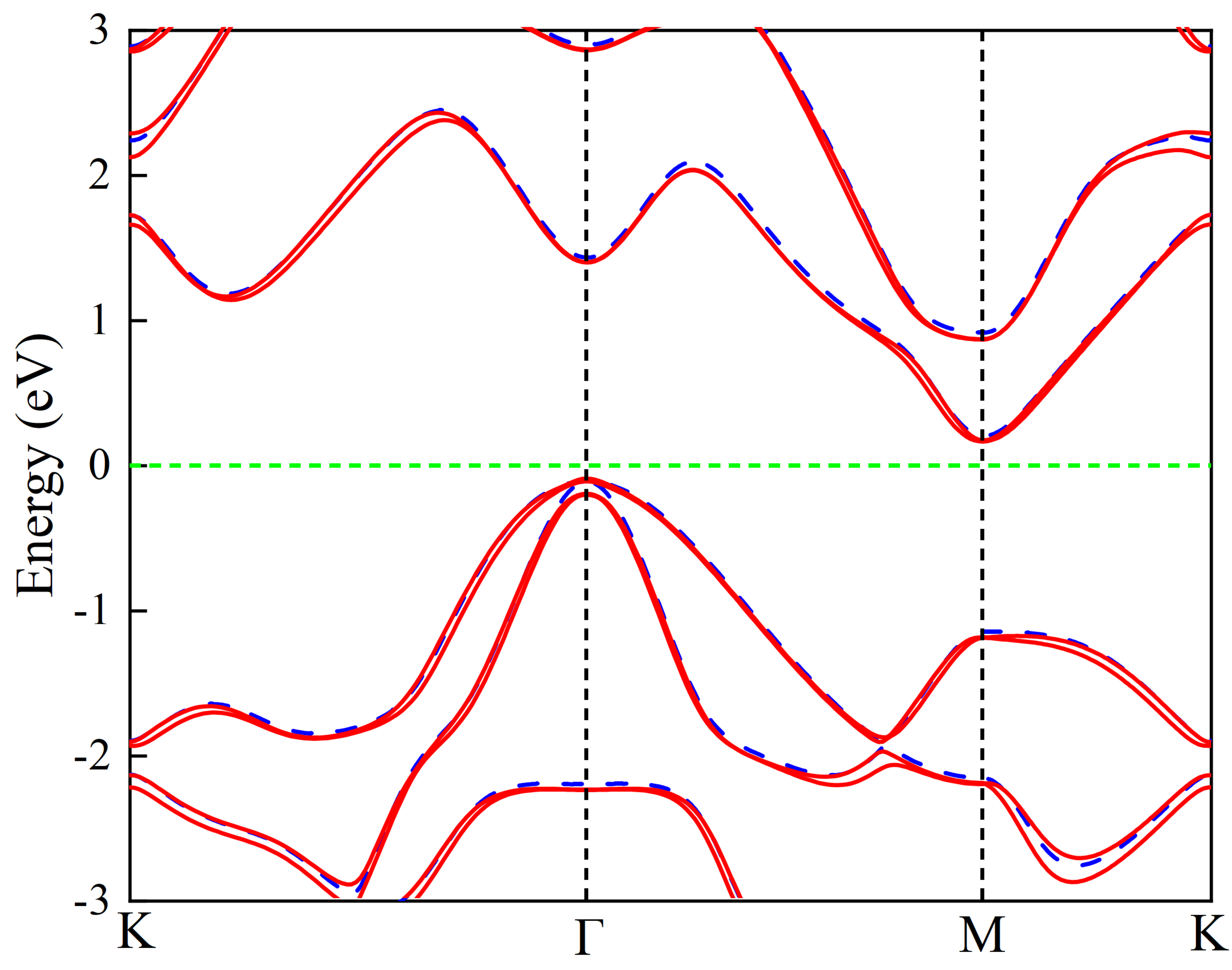}
\caption*{Figure S59. Electronic band structures of α-C\chemSub{2}PSb (left) and β-C\chemSub{2}PSb (right). Dashed blue and solid red lines denote PBE and PBE+SOC bands, respectively.}
\end{figure}

\clearpage
\begin{figure}[H]
\centering
\includegraphics[width=0.475\linewidth,height=54mm,keepaspectratio]{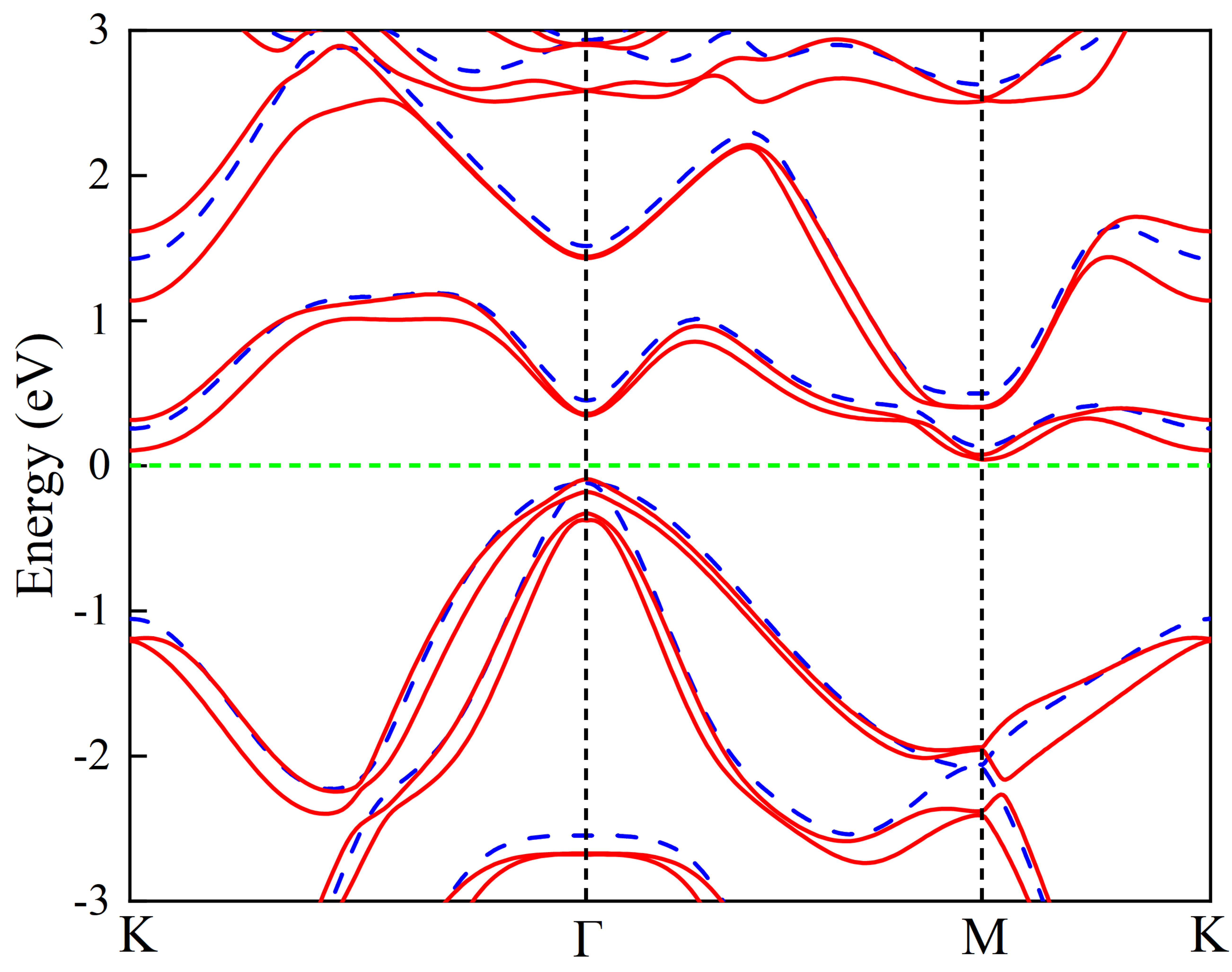}\hspace{0.015\linewidth}\includegraphics[width=0.475\linewidth,height=54mm,keepaspectratio]{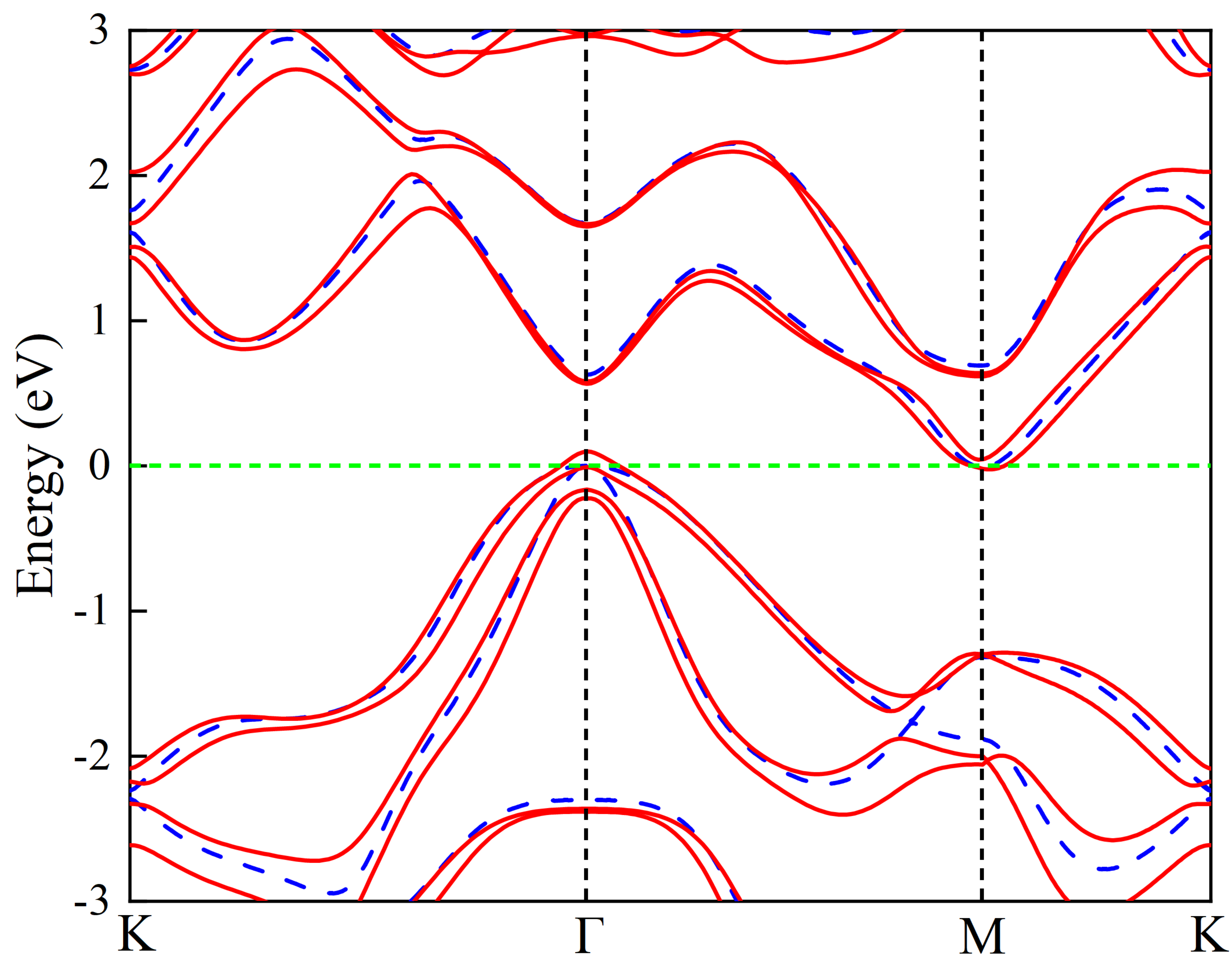}
\caption*{Figure S60. Electronic band structures of α-C\chemSub{2}PBi (left) and β-C\chemSub{2}PBi (right). Dashed blue and solid red lines denote PBE and PBE+SOC bands, respectively.}
\end{figure}

\vfill
\begin{figure}[H]
\centering
\includegraphics[width=0.475\linewidth,height=54mm,keepaspectratio]{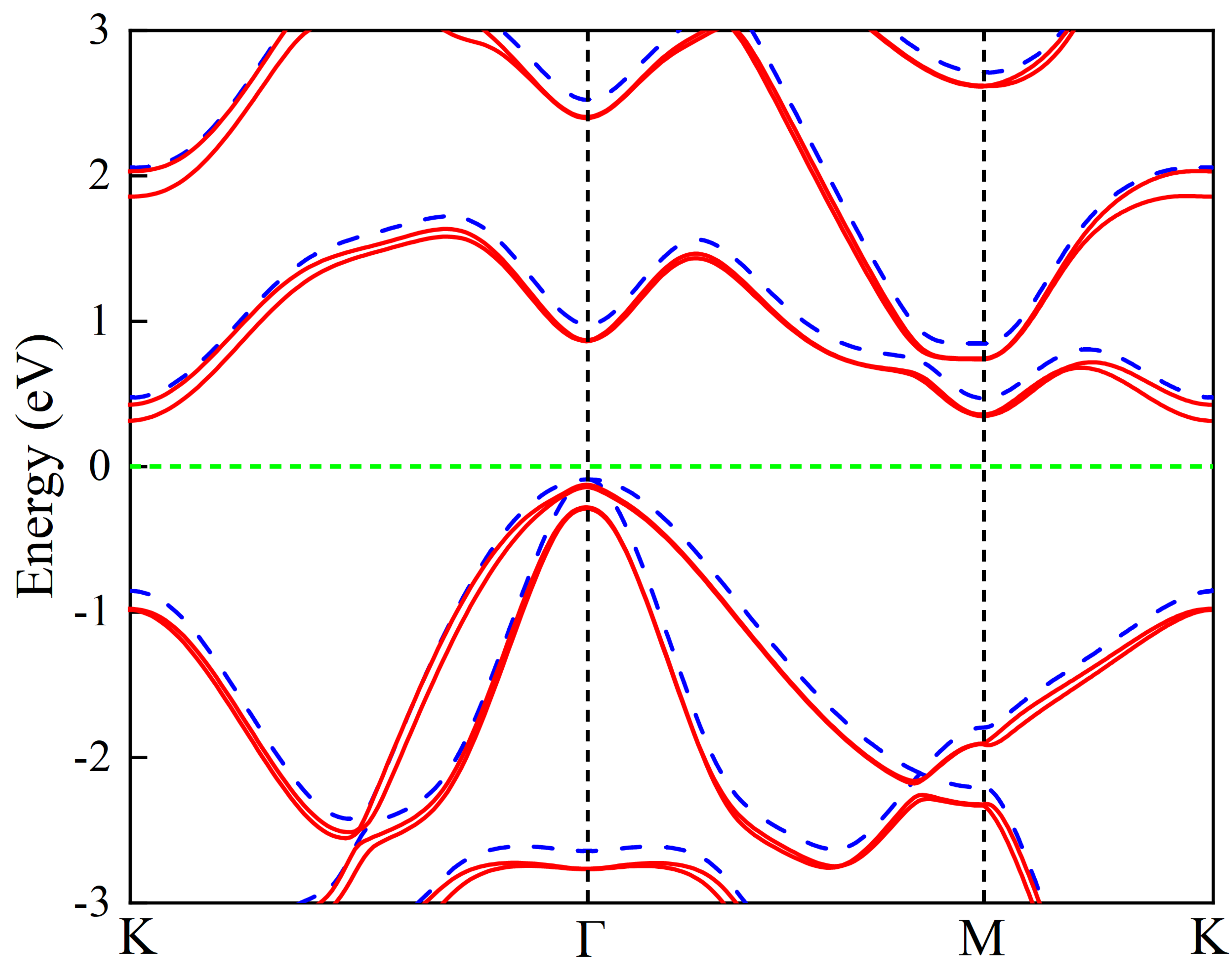}\hspace{0.015\linewidth}\includegraphics[width=0.475\linewidth,height=54mm,keepaspectratio]{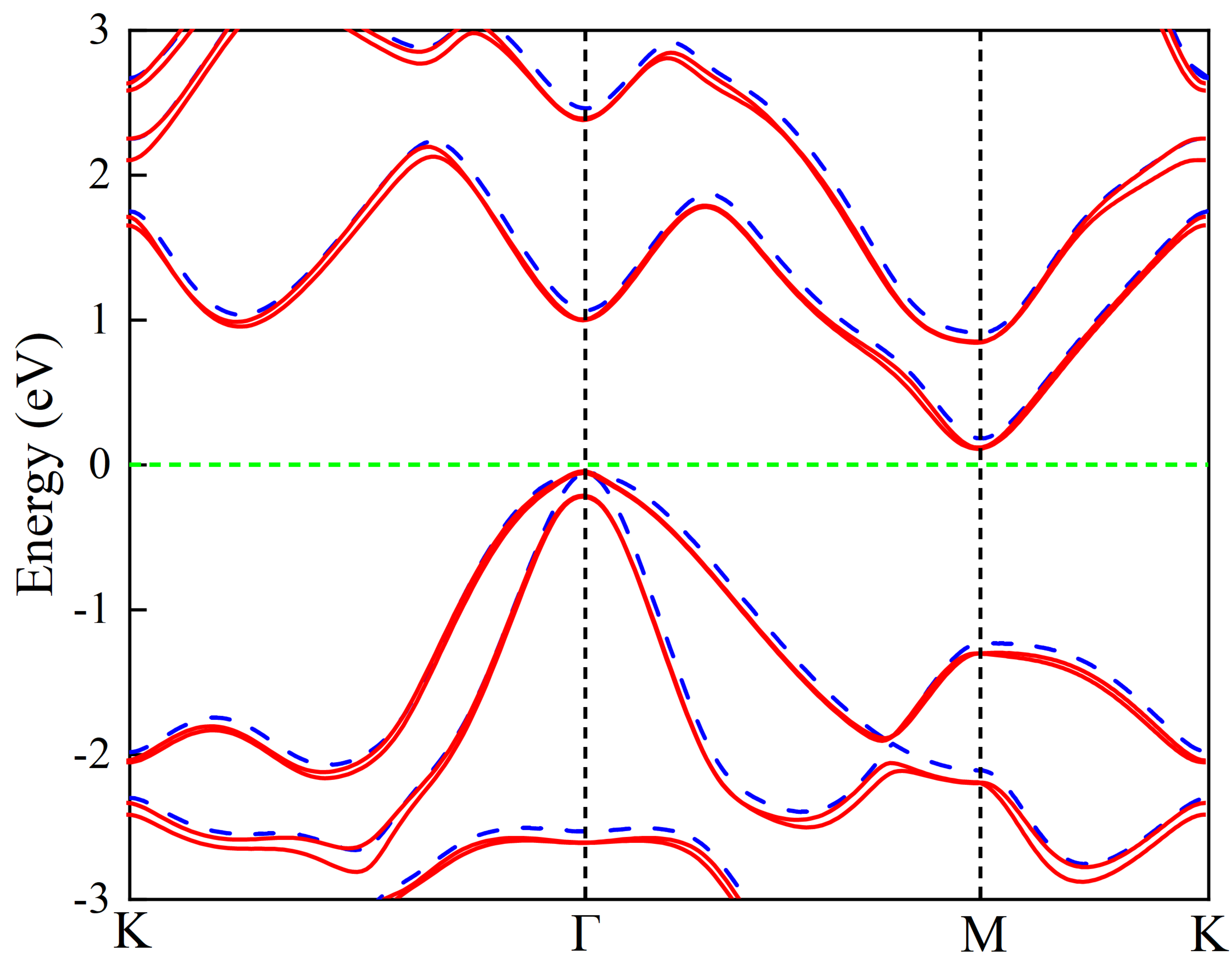}
\caption*{Figure S61. Electronic band structures of α-C\chemSub{2}AsSb (left) and β-C\chemSub{2}AsSb (right). Dashed blue and solid red lines denote PBE and PBE+SOC bands, respectively.}
\end{figure}

\vfill
\begin{figure}[H]
\centering
\includegraphics[width=0.475\linewidth,height=54mm,keepaspectratio]{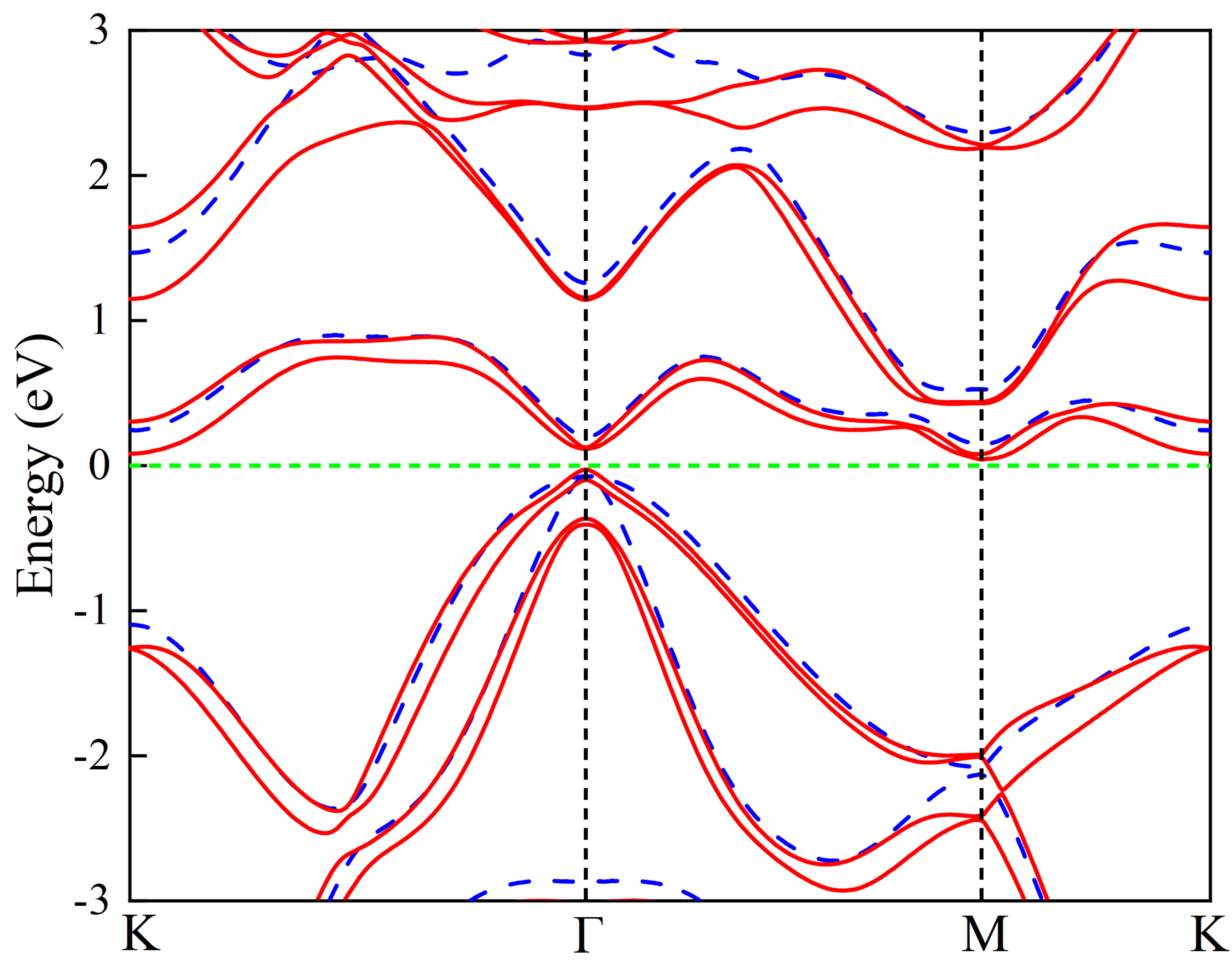}\hspace{0.015\linewidth}\includegraphics[width=0.475\linewidth,height=54mm,keepaspectratio]{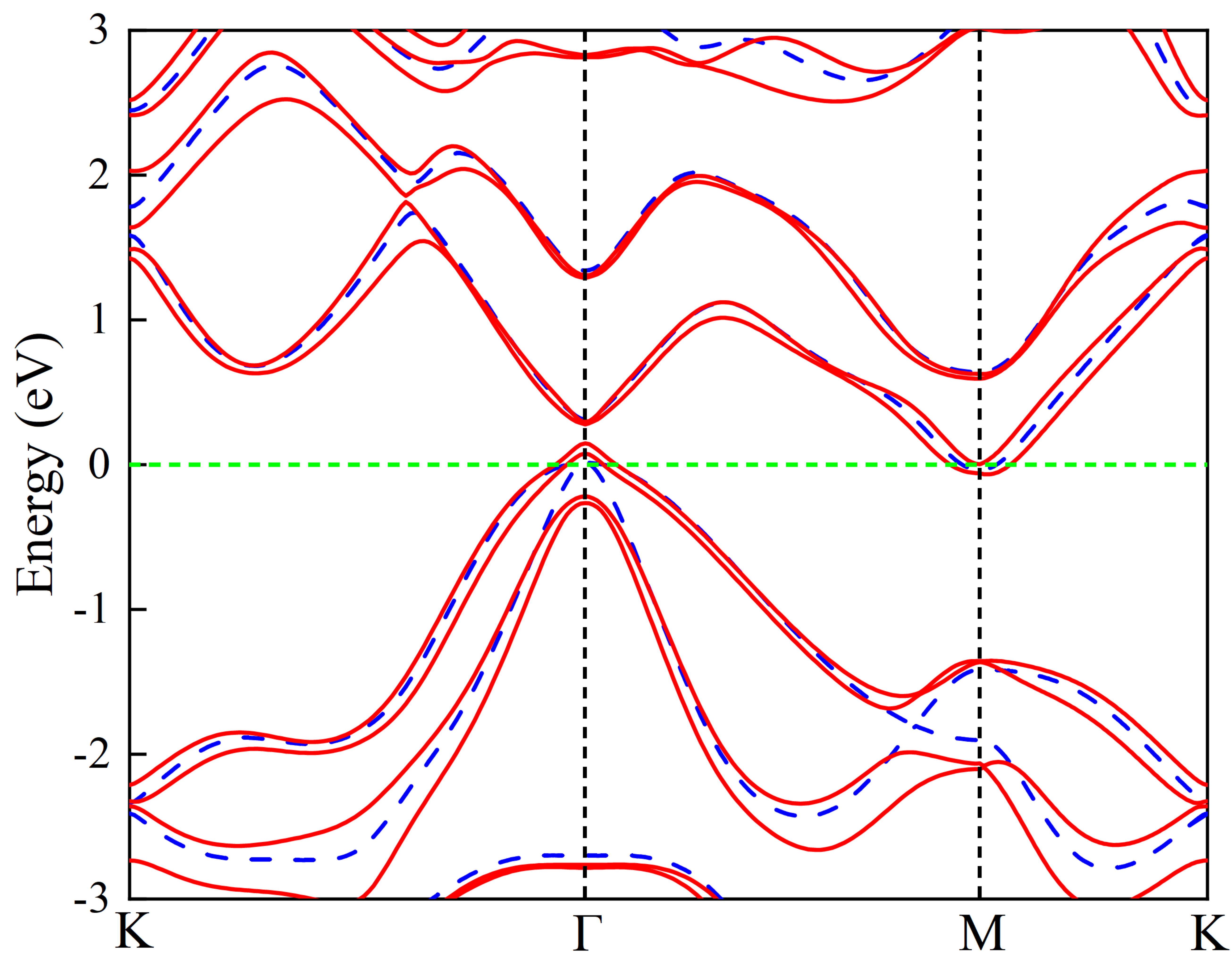}
\caption*{Figure S62. Electronic band structures of α-C\chemSub{2}AsBi (left) and β-C\chemSub{2}AsBi (right). Dashed blue and solid red lines denote PBE and PBE+SOC bands, respectively.}
\end{figure}

\clearpage
\begin{figure}[H]
\centering
\includegraphics[width=0.475\linewidth,height=54mm,keepaspectratio]{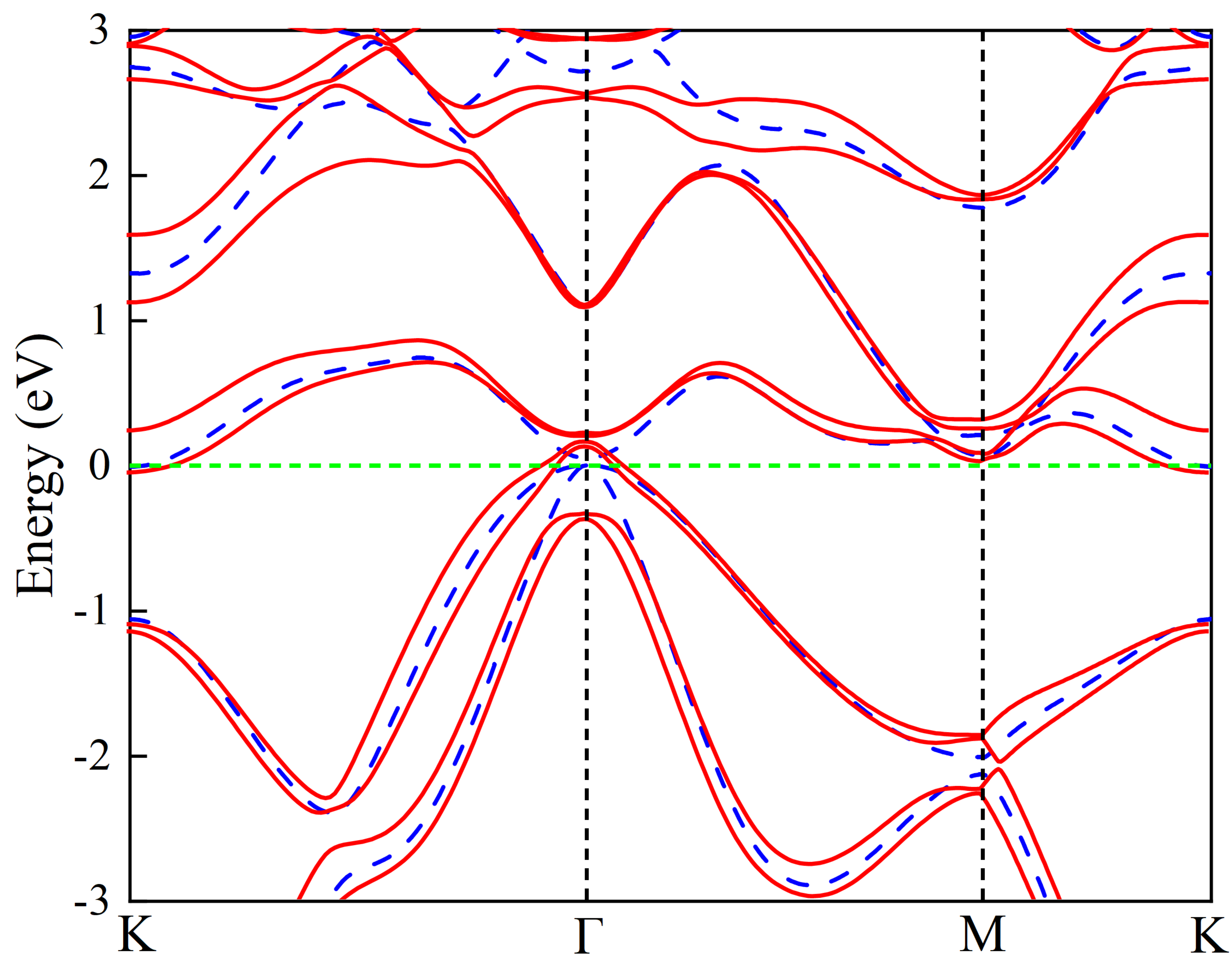}\hspace{0.015\linewidth}\includegraphics[width=0.475\linewidth,height=54mm,keepaspectratio]{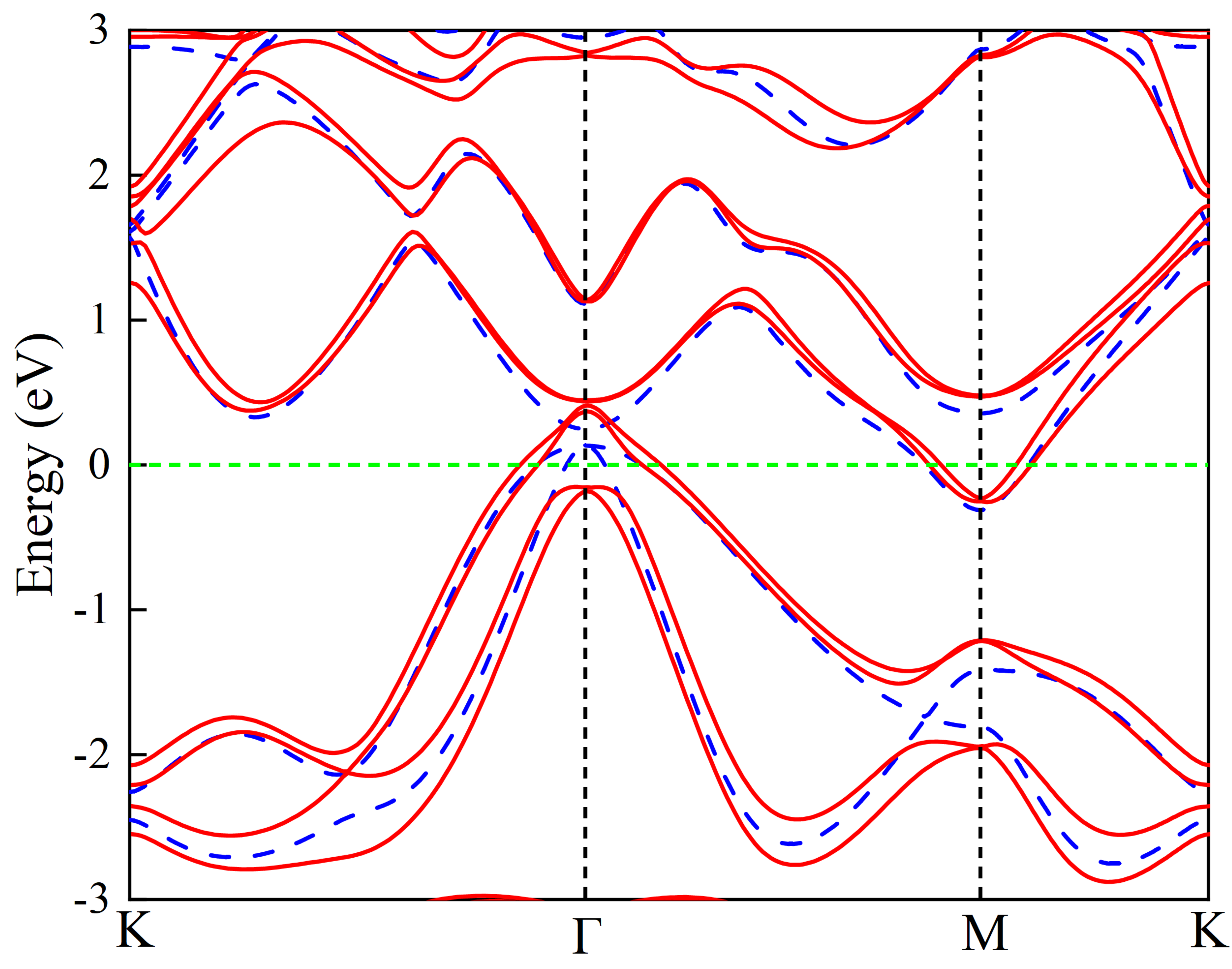}
\caption*{Figure S63. Electronic band structures of α-C\chemSub{2}SbBi (left) and β-C\chemSub{2}SbBi (right). Dashed blue and solid red lines denote PBE and PBE+SOC bands, respectively.}
\end{figure}

\vfill
\begin{figure}[H]
\centering
\includegraphics[width=0.475\linewidth,height=54mm,keepaspectratio]{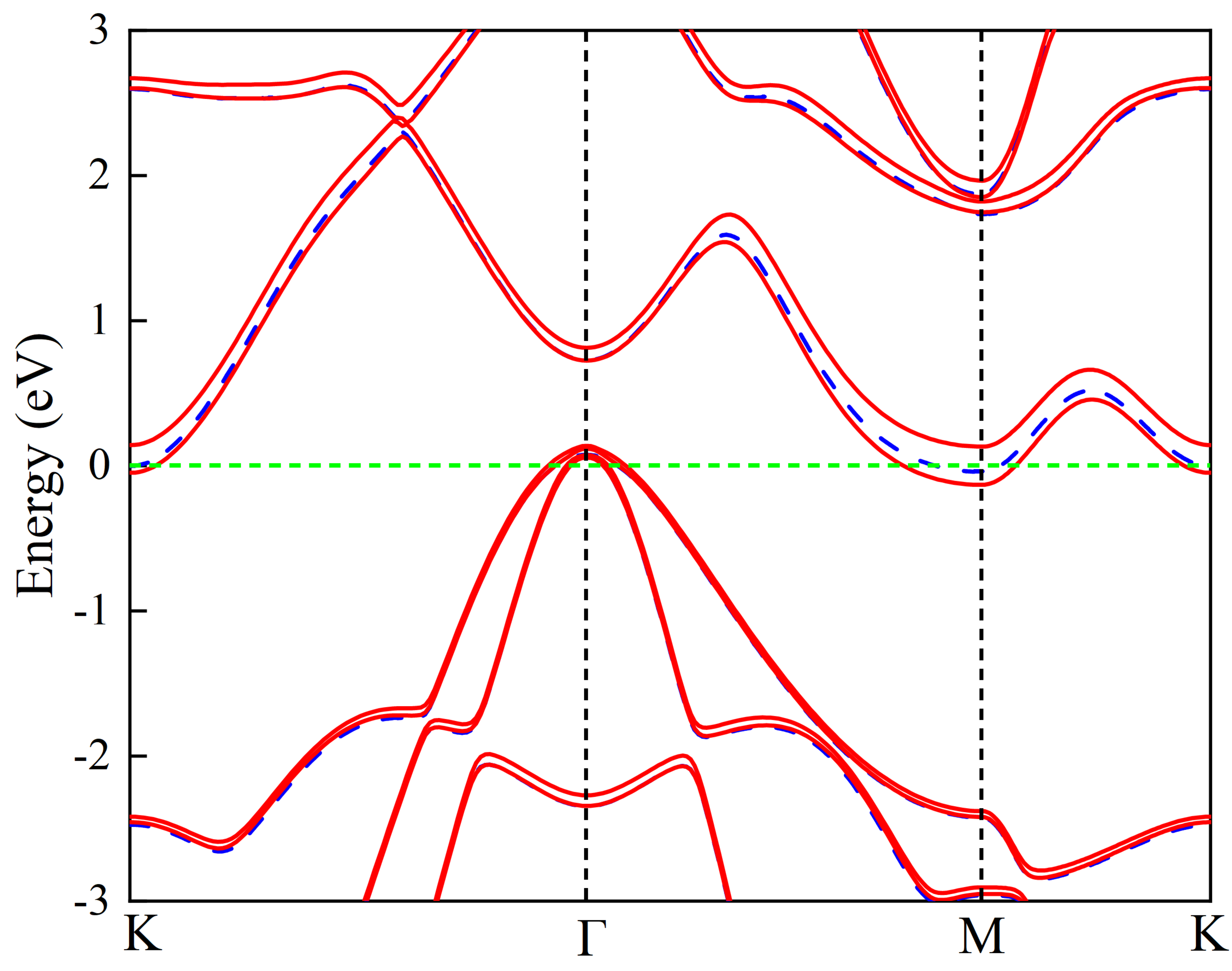}\hspace{0.015\linewidth}\includegraphics[width=0.475\linewidth,height=54mm,keepaspectratio]{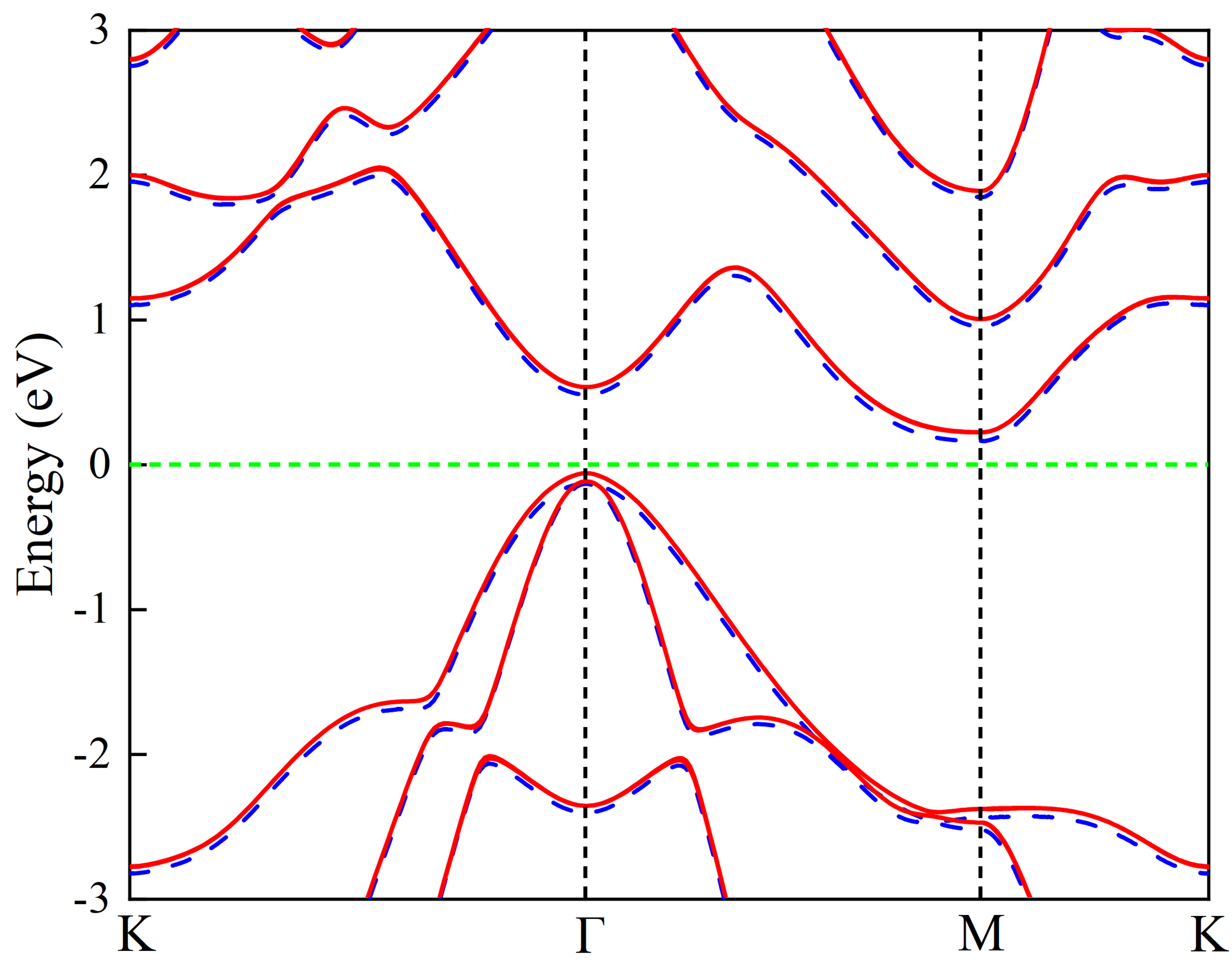}
\caption*{Figure S64. Electronic band structures of α-Si\chemSub{2}NP (left) and β-Si\chemSub{2}NP (right). Dashed blue and solid red lines denote PBE and PBE+SOC bands, respectively.}
\end{figure}

\vfill
\begin{figure}[H]
\centering
\includegraphics[width=0.475\linewidth,height=54mm,keepaspectratio]{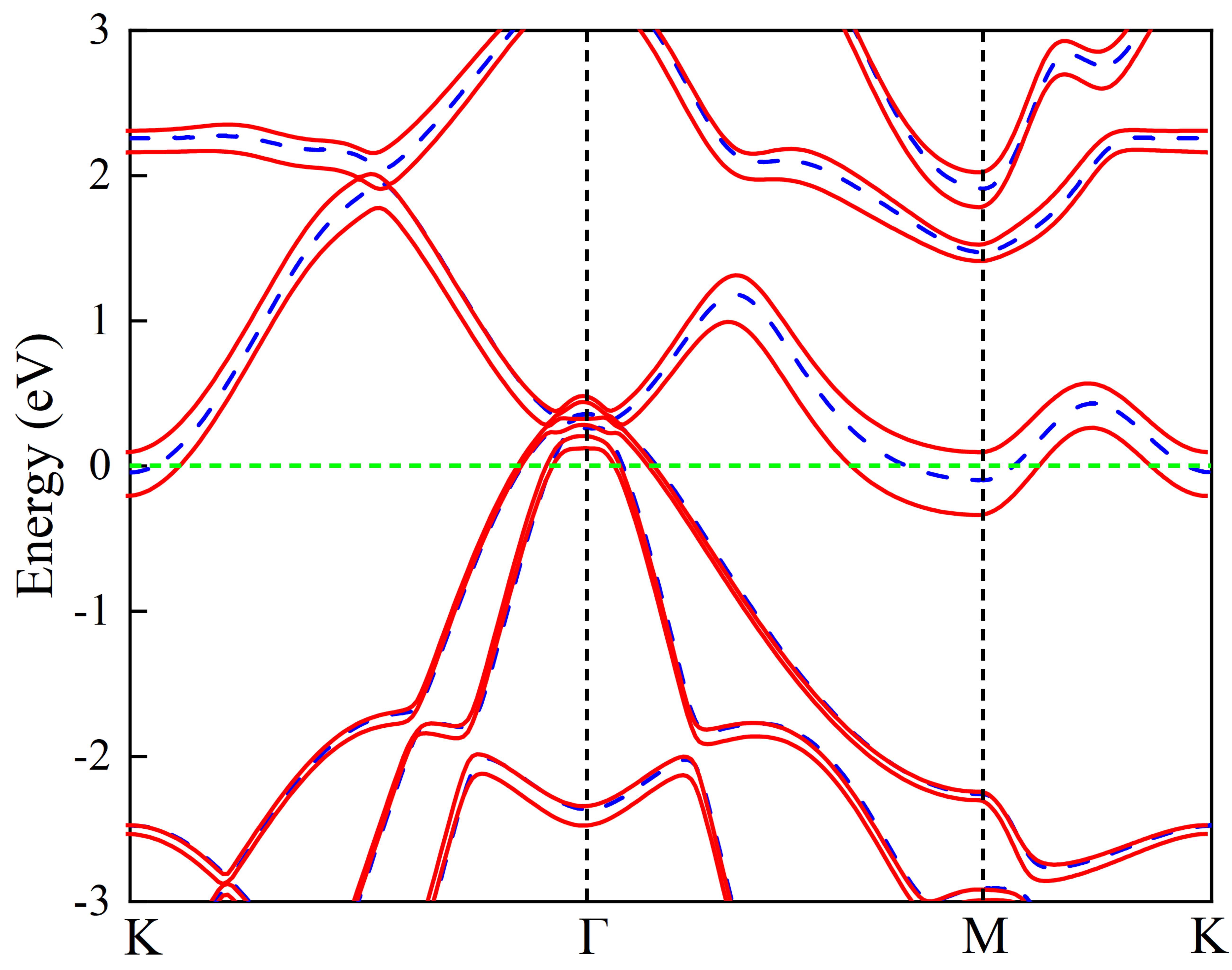}\hspace{0.015\linewidth}\includegraphics[width=0.475\linewidth,height=54mm,keepaspectratio]{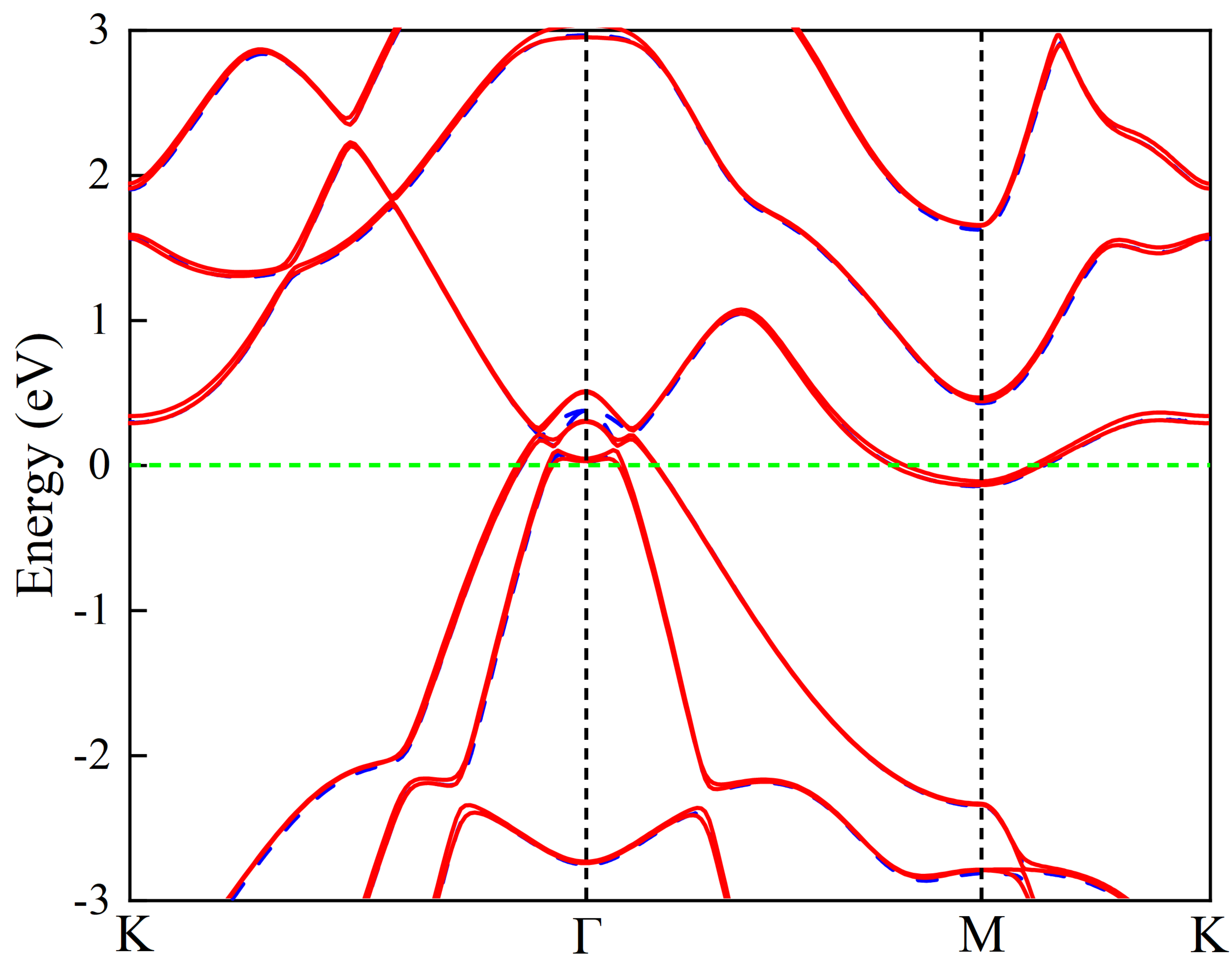}
\caption*{Figure S65. Electronic band structures of α-Si\chemSub{2}NAs (left) and β-Si\chemSub{2}NAs (right). Dashed blue and solid red lines denote PBE and PBE+SOC bands, respectively.}
\end{figure}

\clearpage
\begin{figure}[H]
\centering
\includegraphics[width=0.475\linewidth,height=54mm,keepaspectratio]{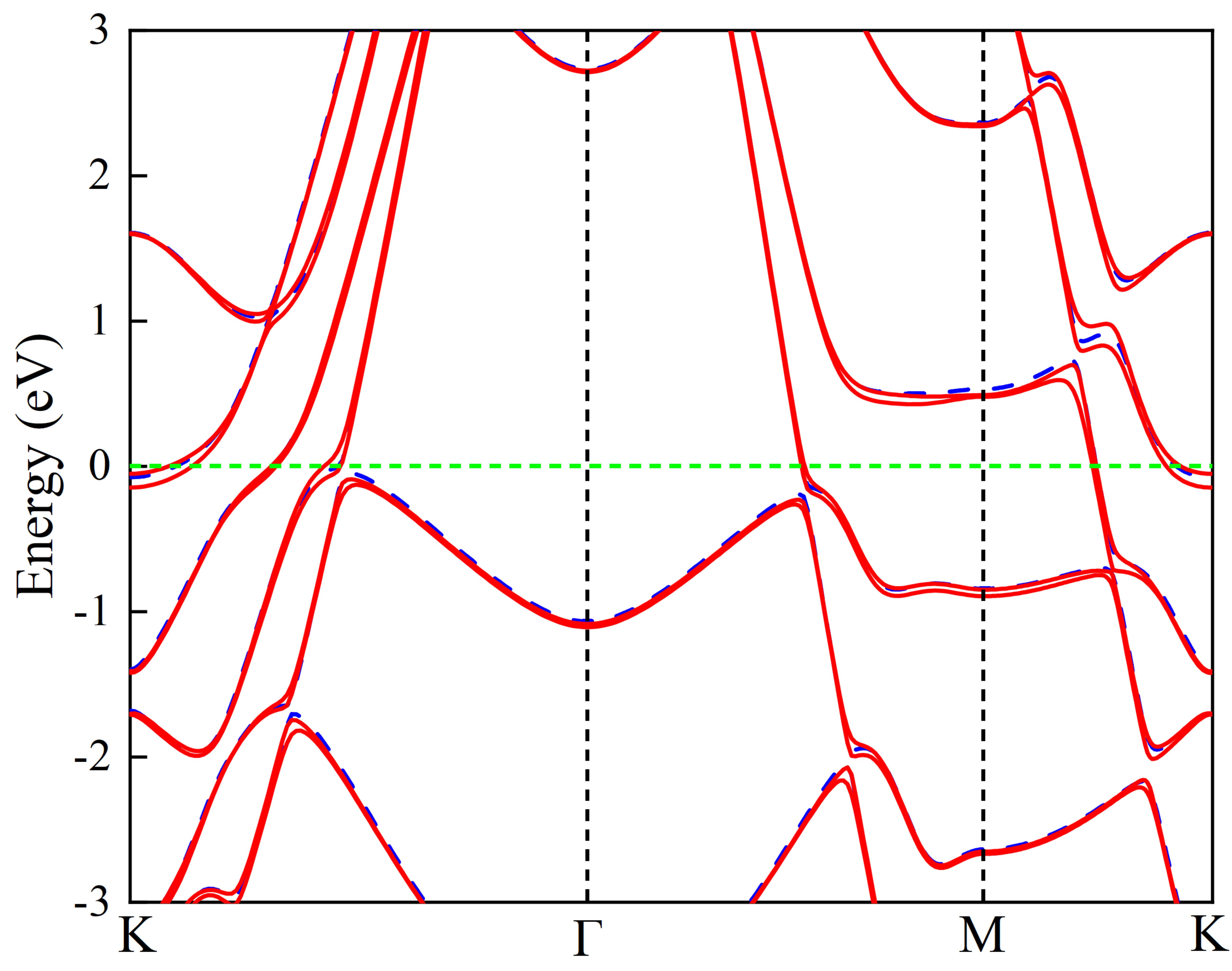}\hspace{0.015\linewidth}\includegraphics[width=0.475\linewidth,height=54mm,keepaspectratio]{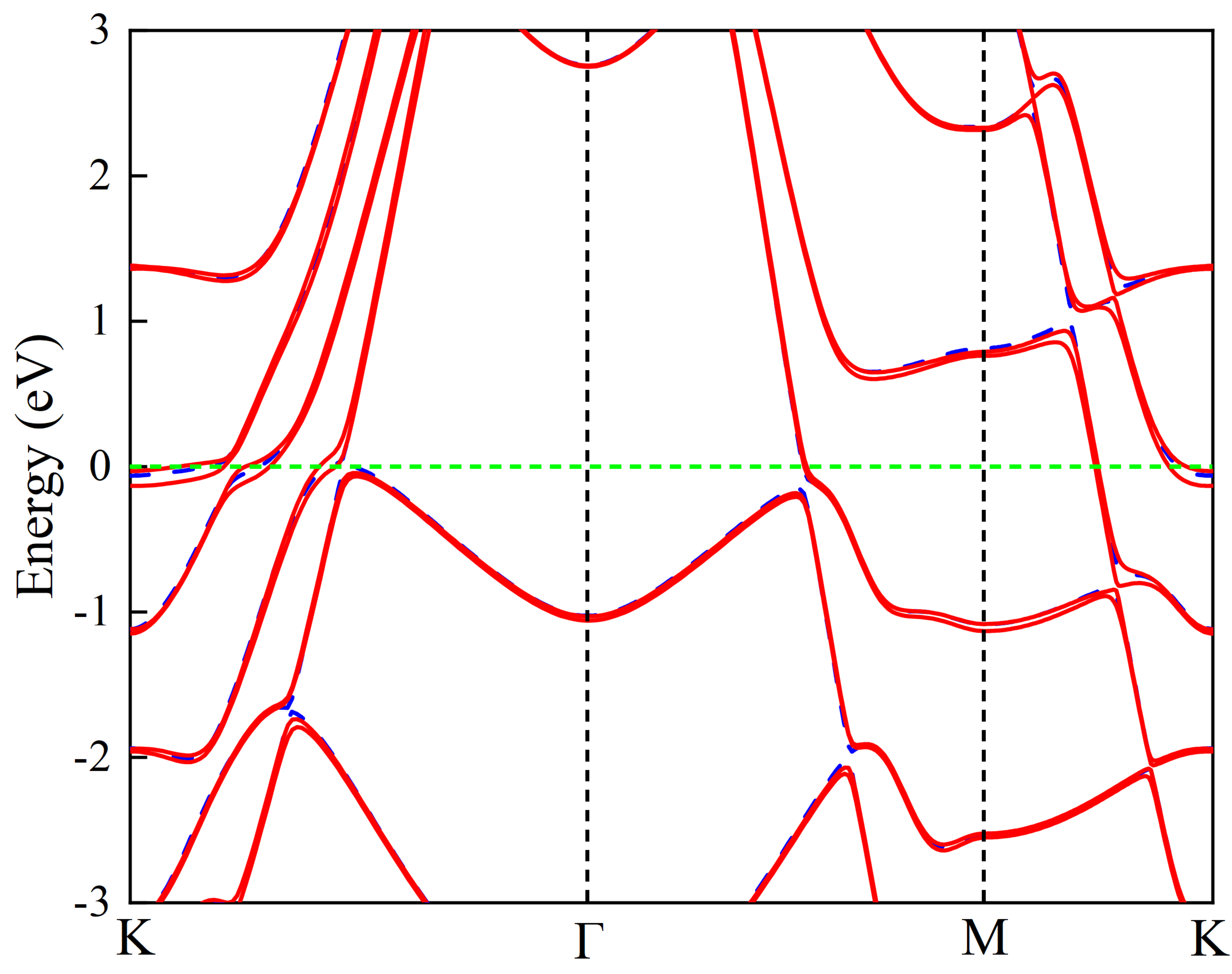}
\caption*{Figure S66. Electronic band structures of α-Si\chemSub{2}NSb (left) and β-Si\chemSub{2}NSb (right). Dashed blue and solid red lines denote PBE and PBE+SOC bands, respectively.}
\end{figure}

\vfill
\begin{figure}[H]
\centering
\includegraphics[width=0.475\linewidth,height=54mm,keepaspectratio]{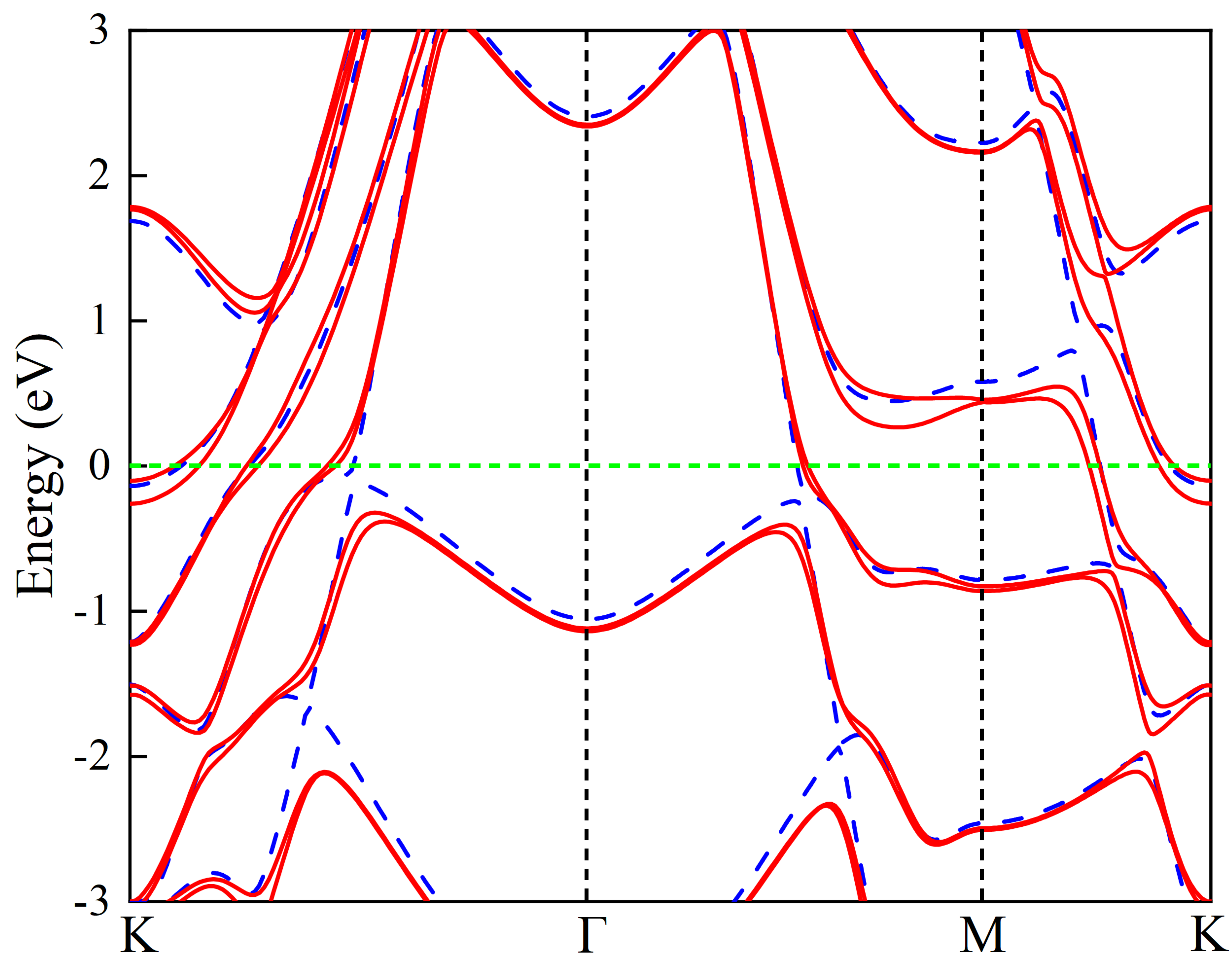}\hspace{0.015\linewidth}\includegraphics[width=0.475\linewidth,height=54mm,keepaspectratio]{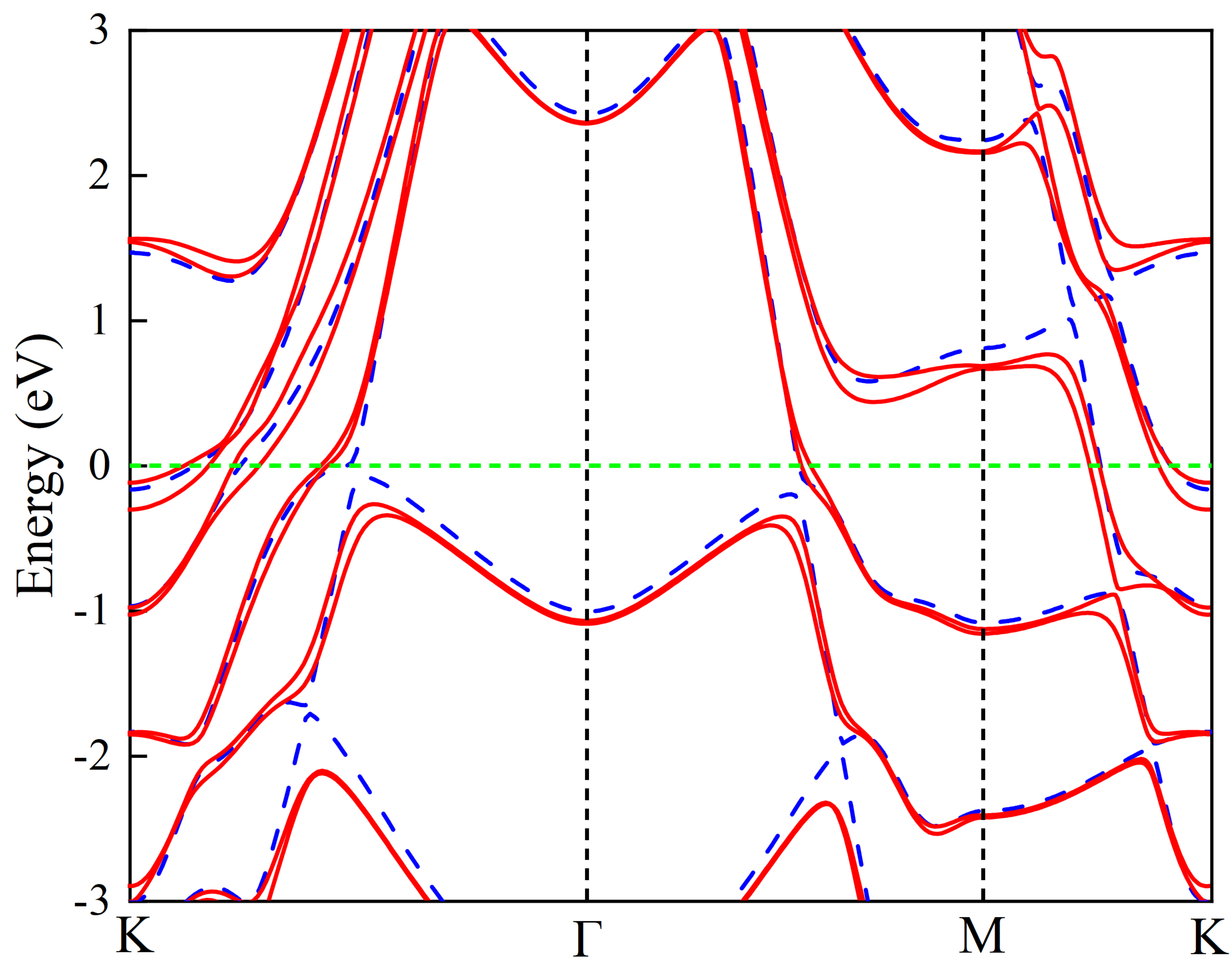}
\caption*{Figure S67. Electronic band structures of α-Si\chemSub{2}NBi (left) and β-Si\chemSub{2}NBi (right). Dashed blue and solid red lines denote PBE and PBE+SOC bands, respectively.}
\end{figure}

\vfill
\begin{figure}[H]
\centering
\includegraphics[width=0.475\linewidth,height=54mm,keepaspectratio]{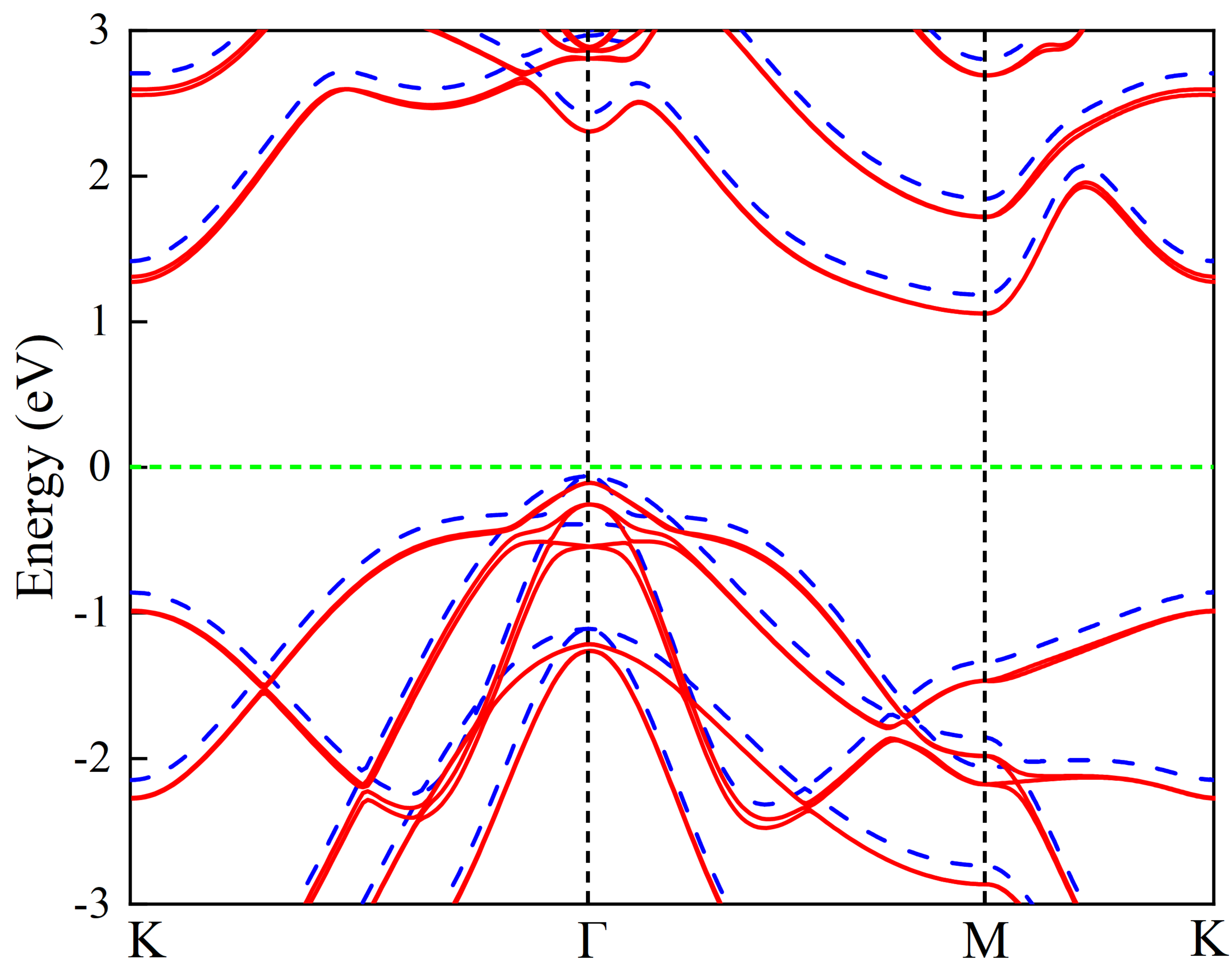}\hspace{0.015\linewidth}\includegraphics[width=0.475\linewidth,height=54mm,keepaspectratio]{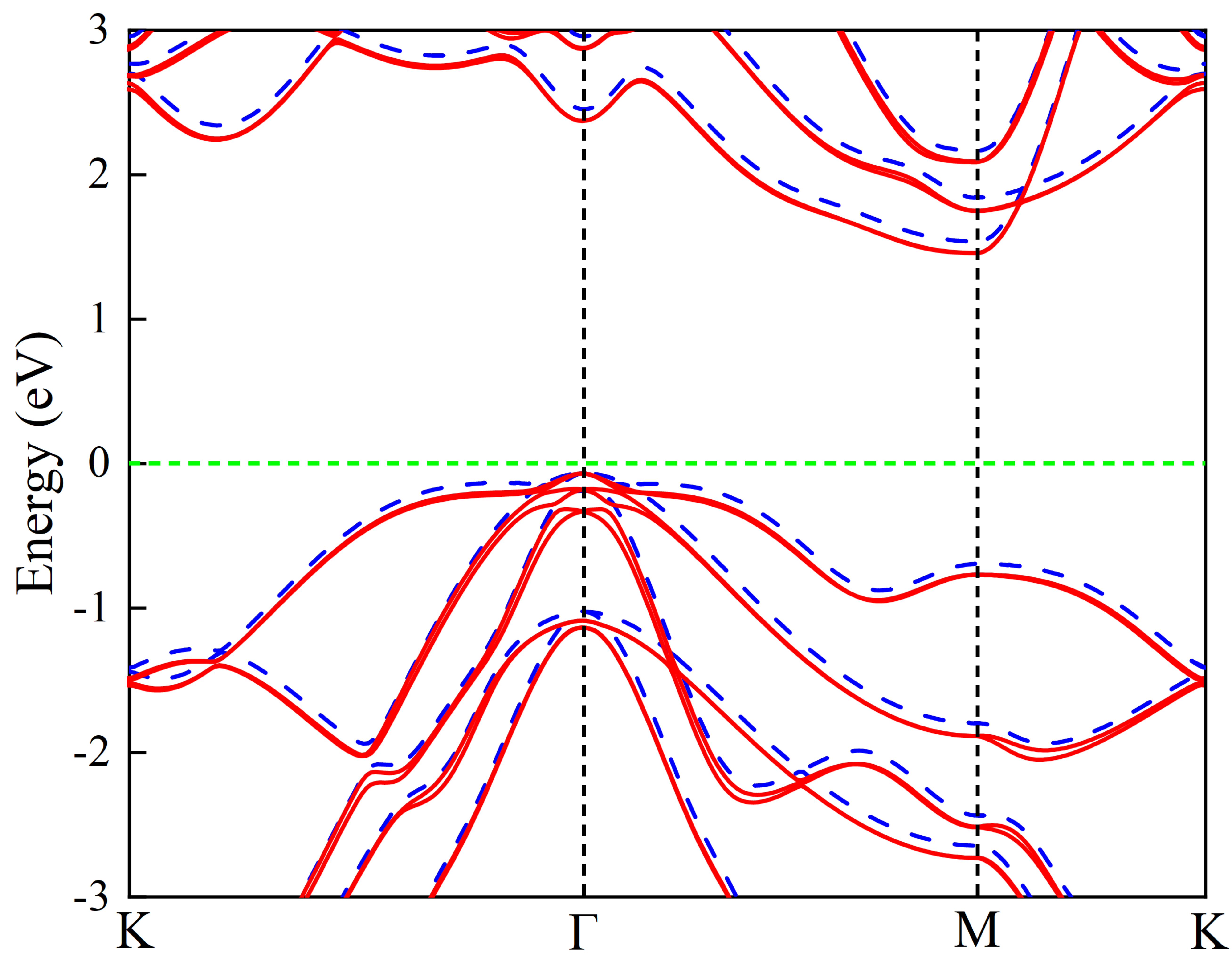}
\caption*{Figure S68. Electronic band structures of α-Si\chemSub{2}PAs (left) and β-Si\chemSub{2}PAs (right). Dashed blue and solid red lines denote PBE and PBE+SOC bands, respectively.}
\end{figure}

\clearpage
\begin{figure}[H]
\centering
\includegraphics[width=0.475\linewidth,height=54mm,keepaspectratio]{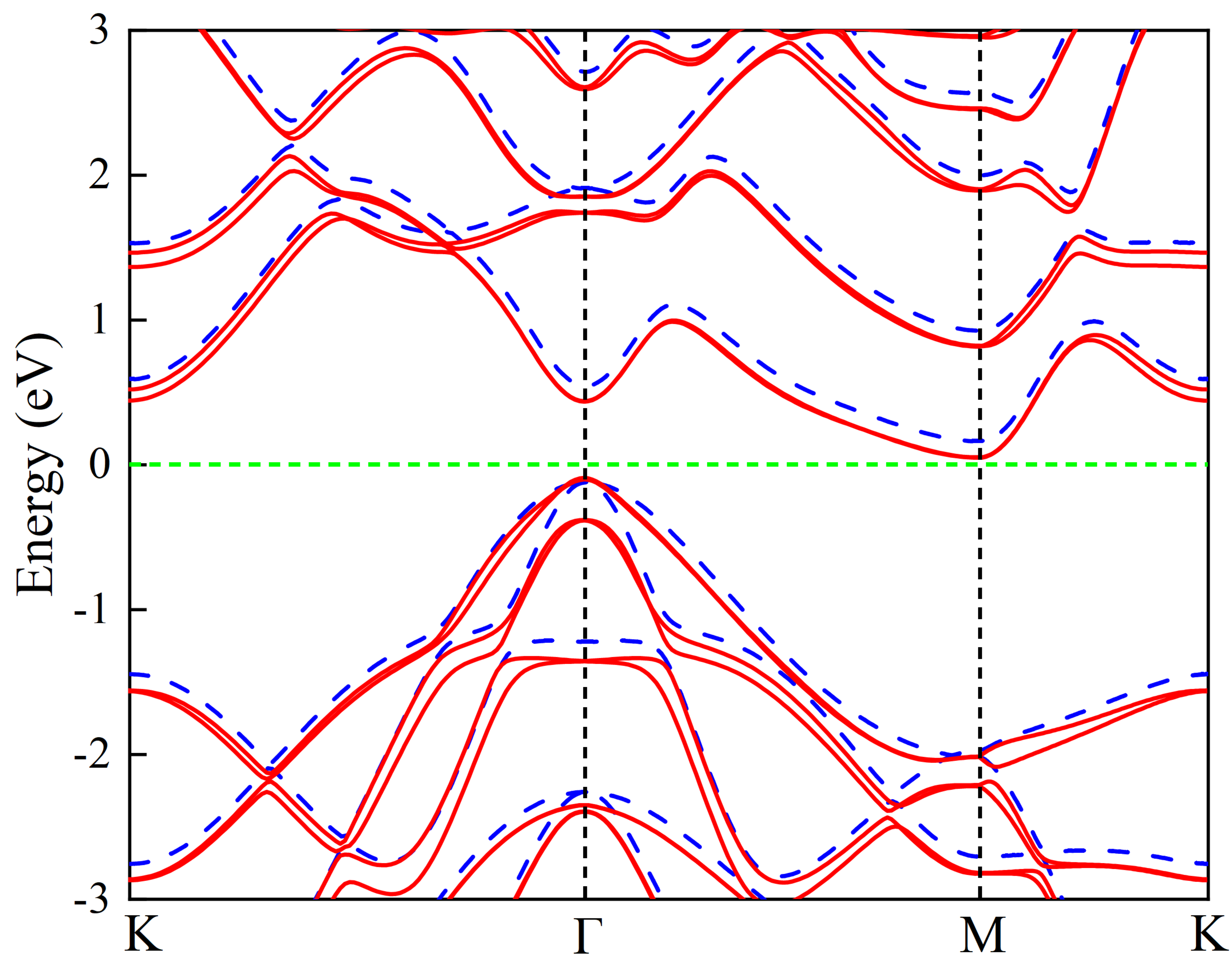}\hspace{0.015\linewidth}\includegraphics[width=0.475\linewidth,height=54mm,keepaspectratio]{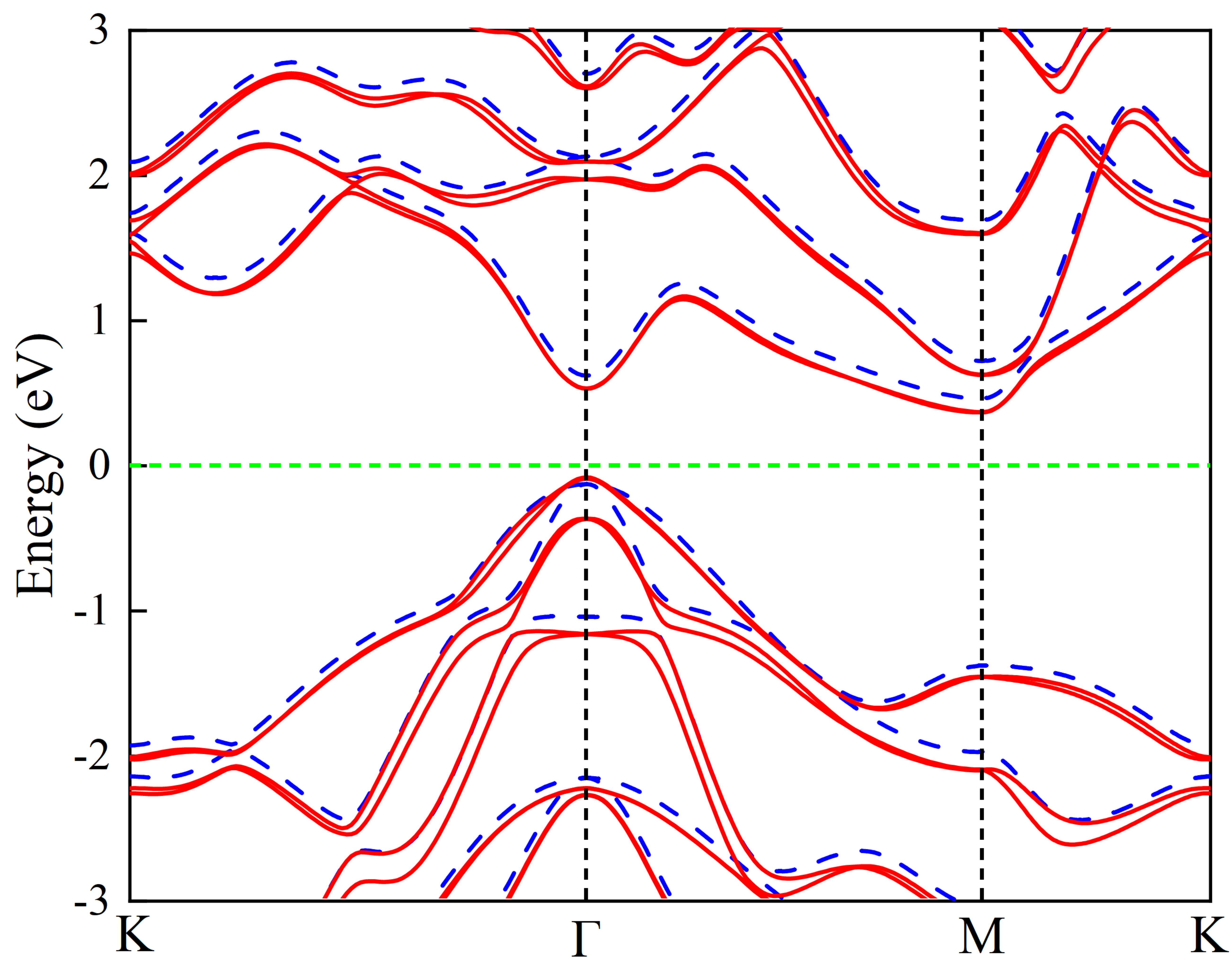}
\caption*{Figure S69. Electronic band structures of α-Si\chemSub{2}PSb (left) and β-Si\chemSub{2}PSb (right). Dashed blue and solid red lines denote PBE and PBE+SOC bands, respectively.}
\end{figure}

\vfill
\begin{figure}[H]
\centering
\includegraphics[width=0.475\linewidth,height=54mm,keepaspectratio]{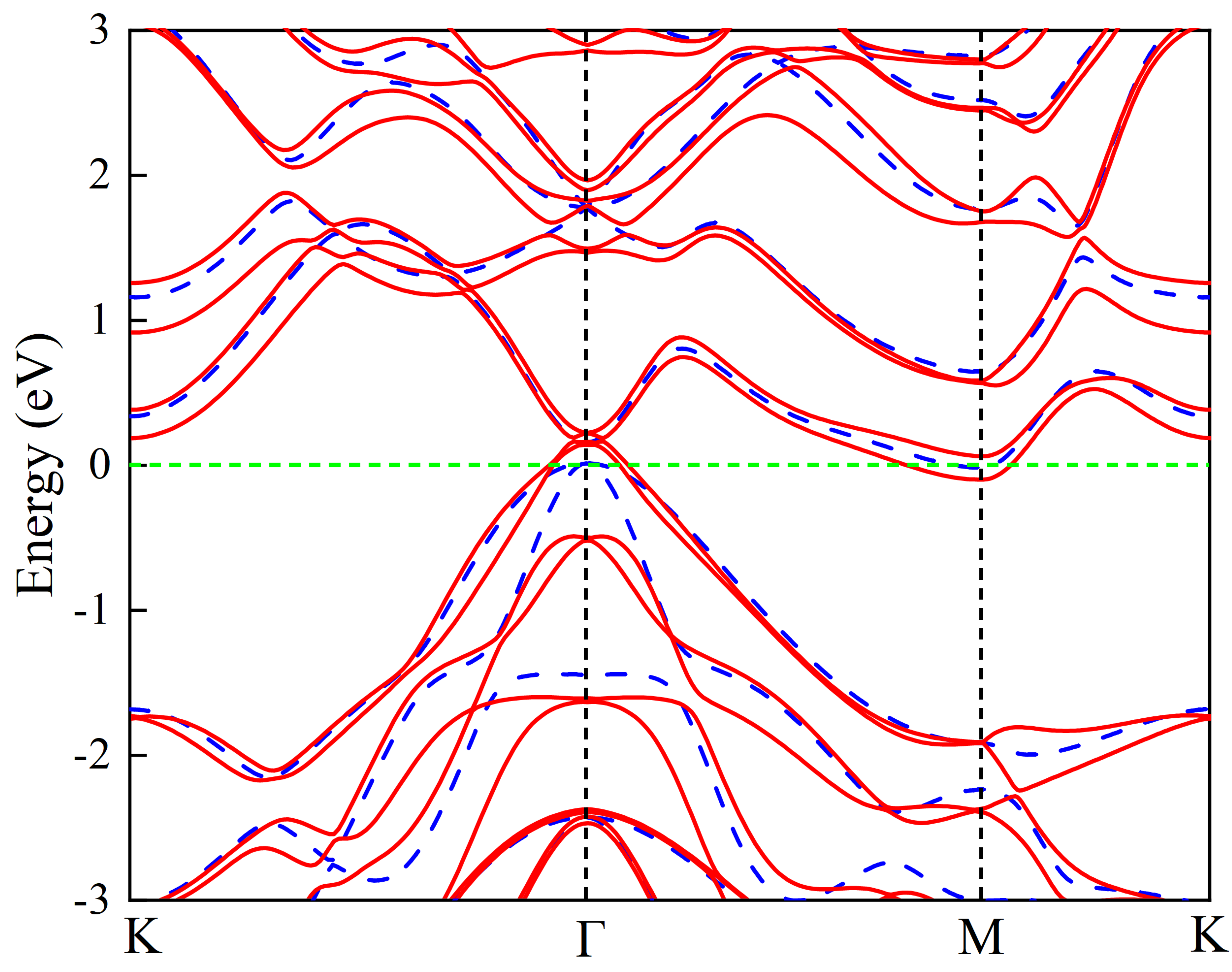}\hspace{0.015\linewidth}\includegraphics[width=0.475\linewidth,height=54mm,keepaspectratio]{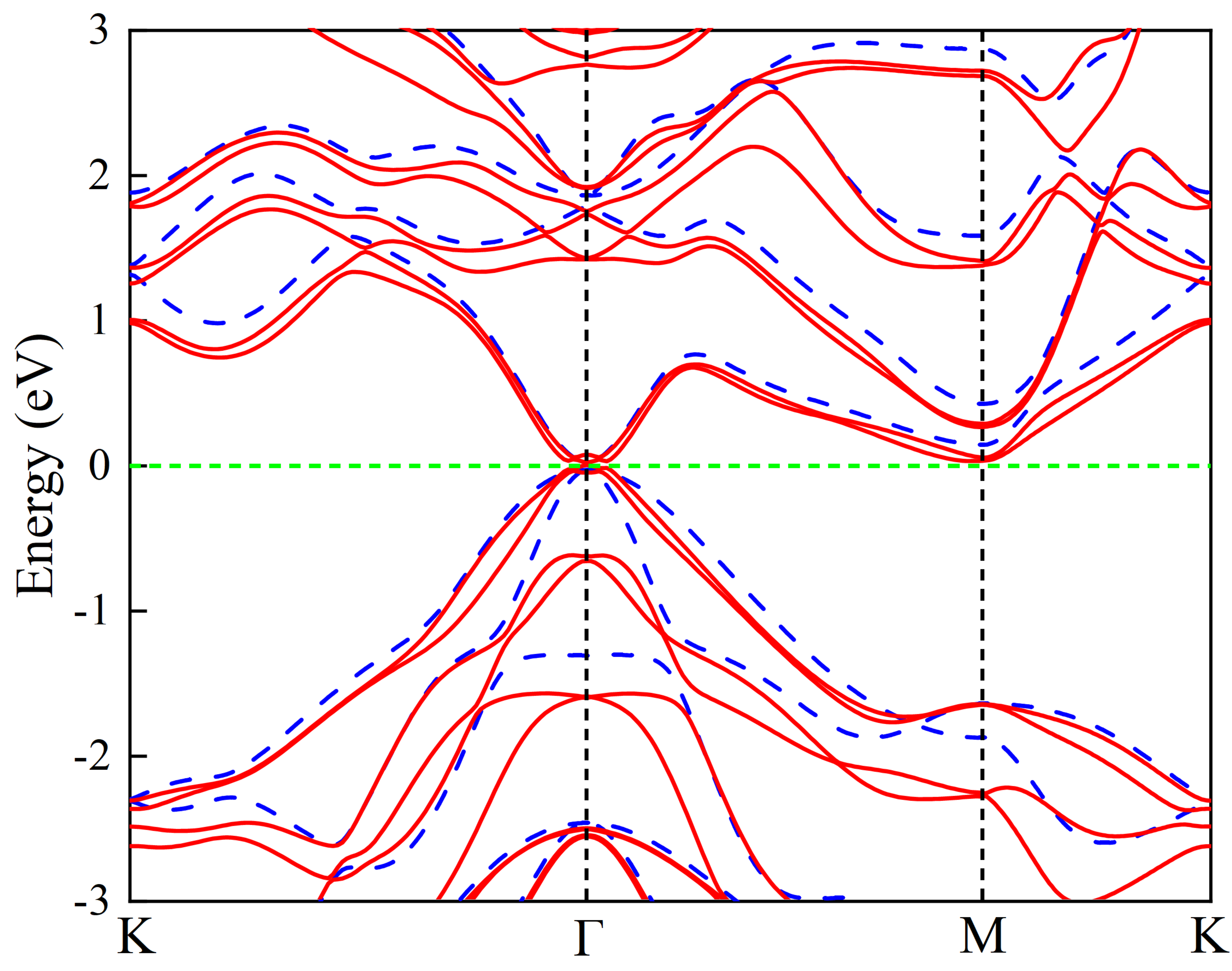}
\caption*{Figure S70. Electronic band structures of α-Si\chemSub{2}PBi (left) and β-Si\chemSub{2}PBi (right). Dashed blue and solid red lines denote PBE and PBE+SOC bands, respectively.}
\end{figure}

\vfill
\begin{figure}[H]
\centering
\includegraphics[width=0.475\linewidth,height=54mm,keepaspectratio]{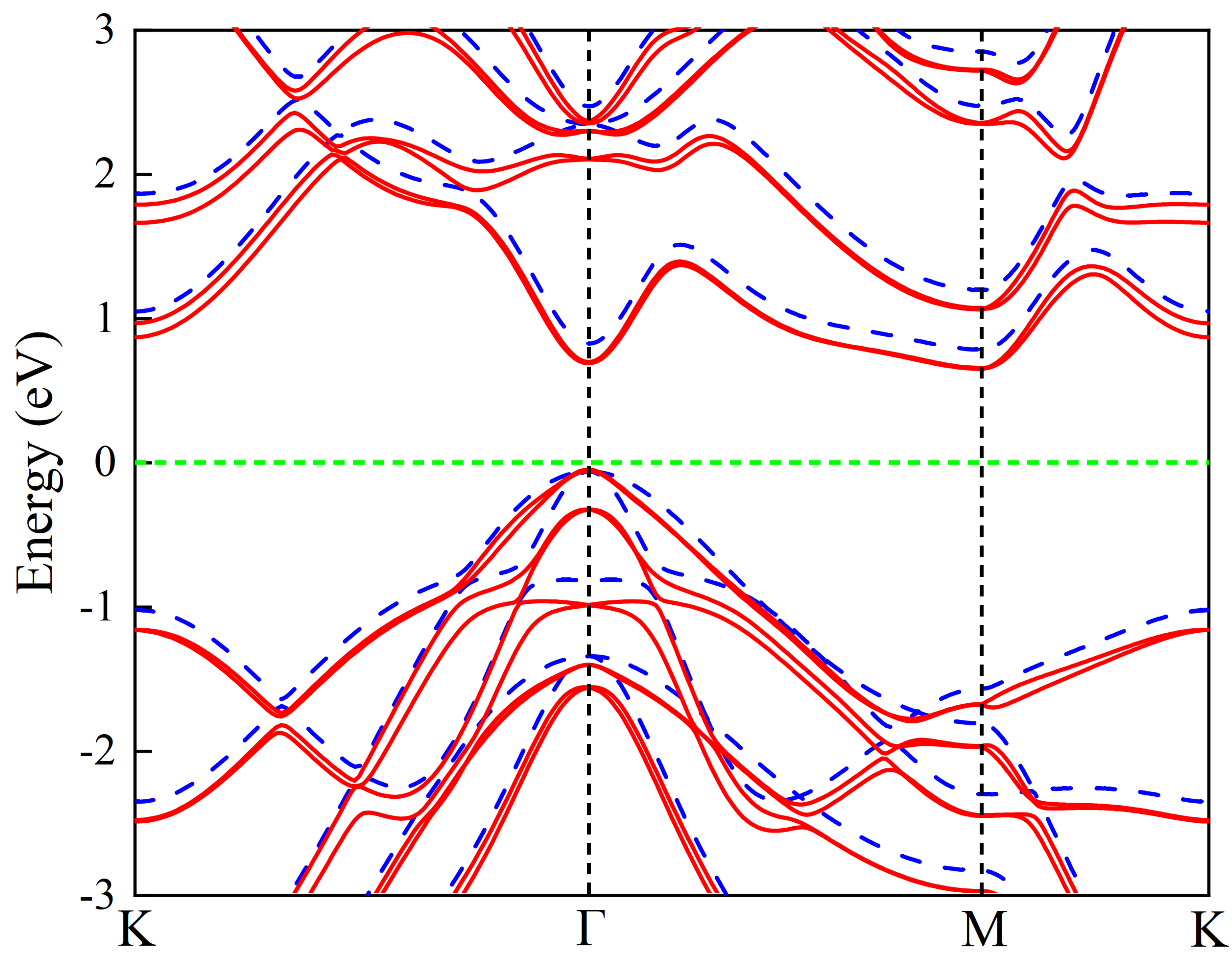}\hspace{0.015\linewidth}\includegraphics[width=0.475\linewidth,height=54mm,keepaspectratio]{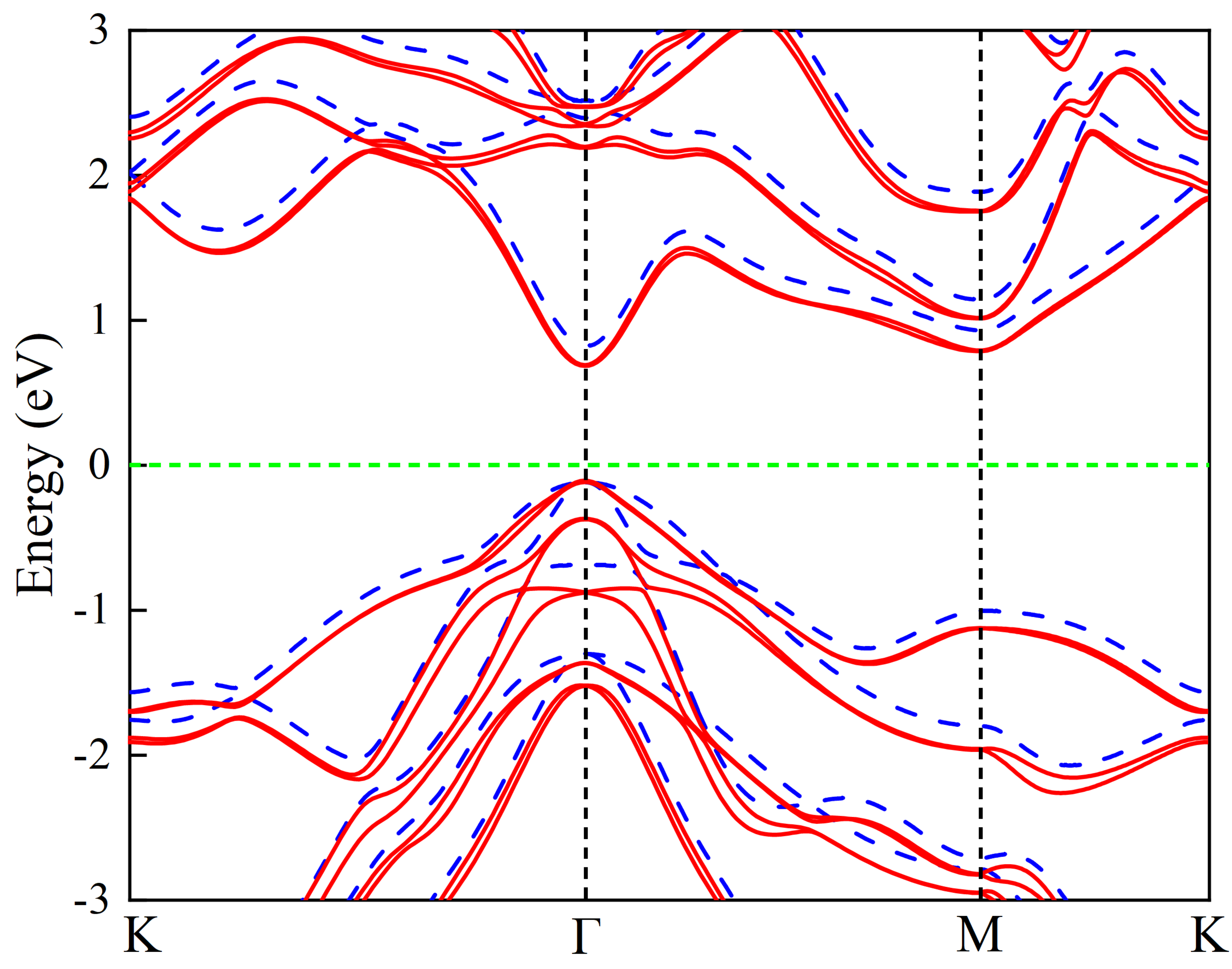}
\caption*{Figure S71. Electronic band structures of α-Si\chemSub{2}AsSb (left) and β-Si\chemSub{2}AsSb (right). Dashed blue and solid red lines denote PBE and PBE+SOC bands, respectively.}
\end{figure}

\clearpage
\begin{figure}[H]
\centering
\includegraphics[width=0.475\linewidth,height=54mm,keepaspectratio]{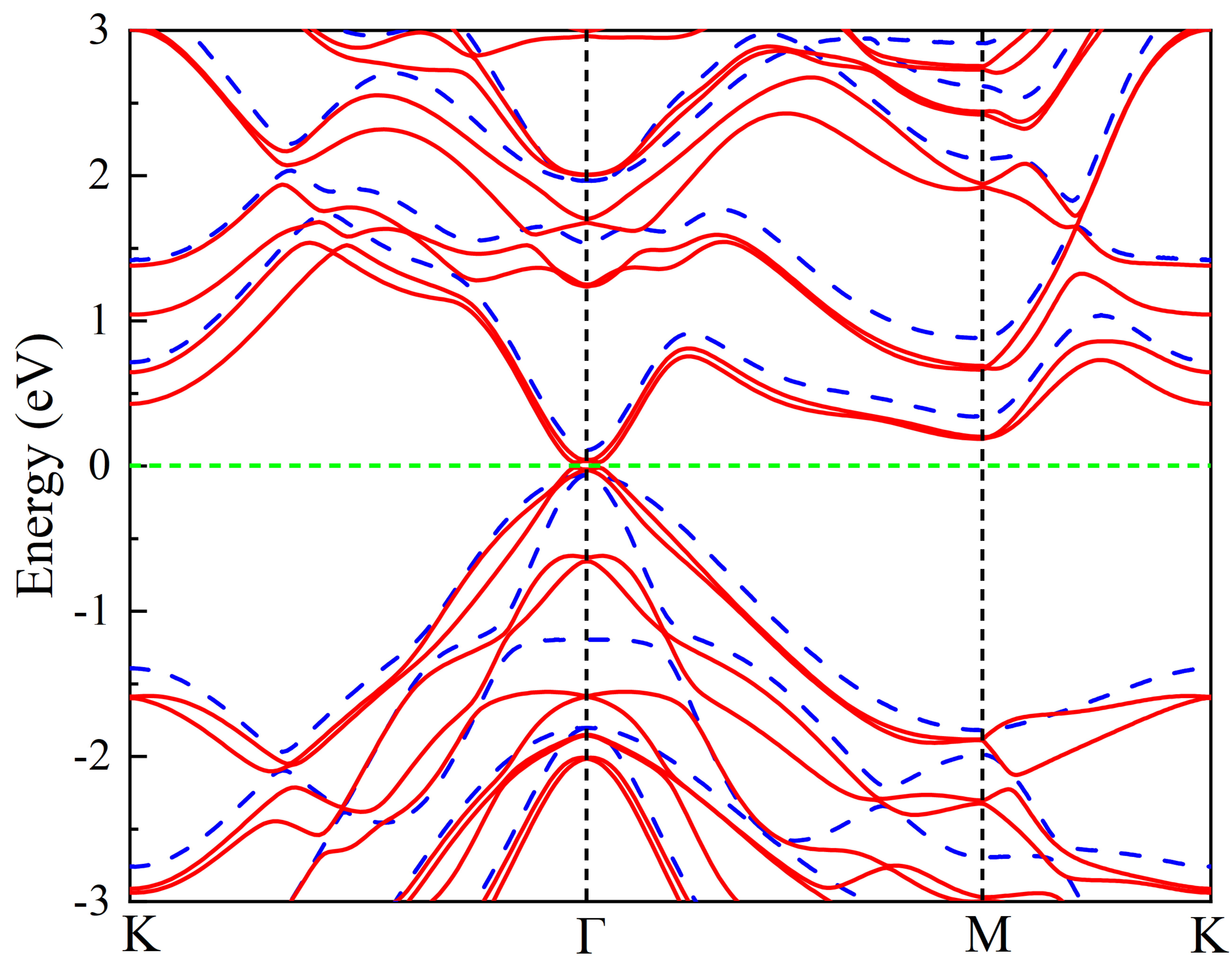}\hspace{0.015\linewidth}\includegraphics[width=0.475\linewidth,height=54mm,keepaspectratio]{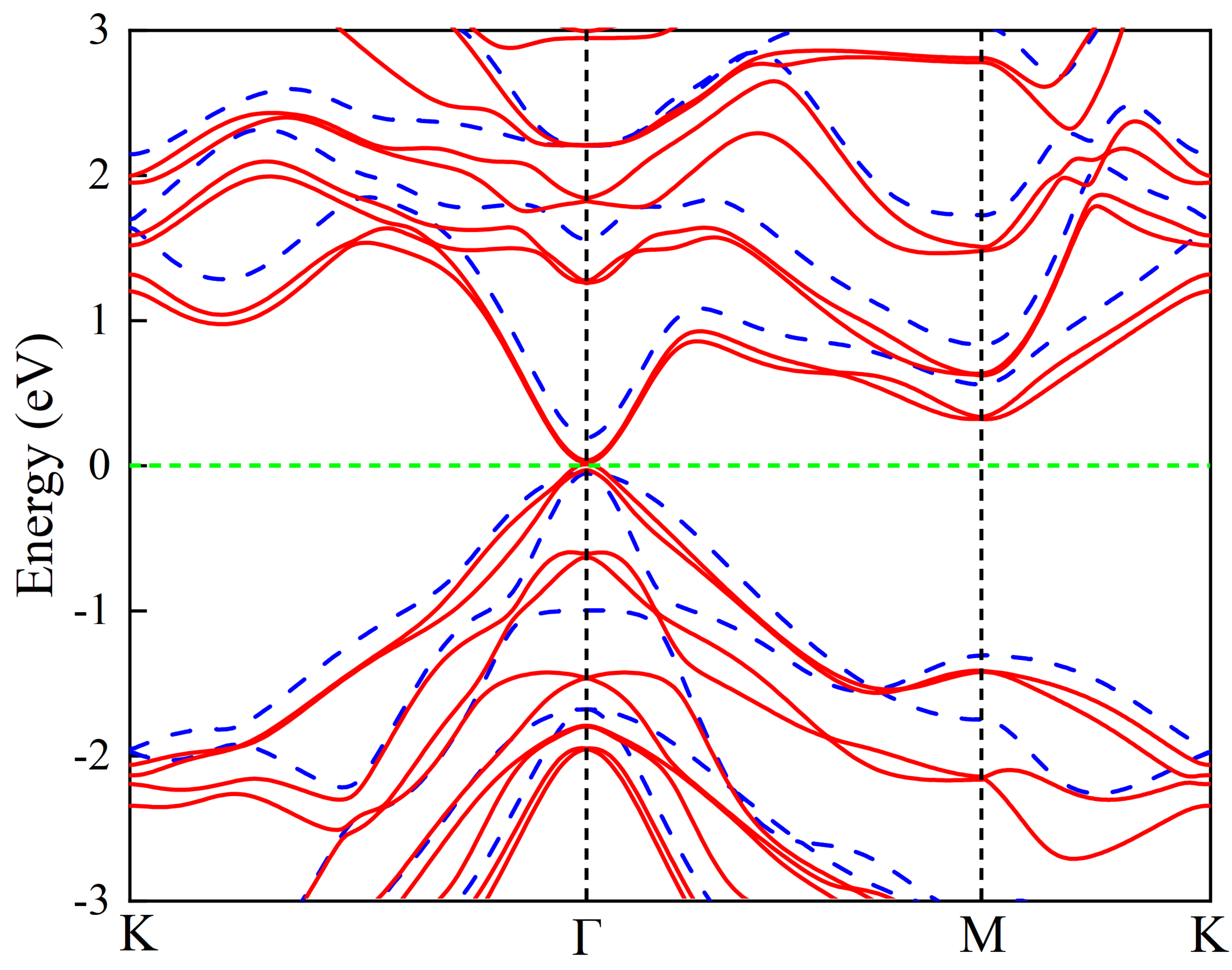}
\caption*{Figure S72. Electronic band structures of α-Si\chemSub{2}AsBi (left) and β-Si\chemSub{2}AsBi (right). Dashed blue and solid red lines denote PBE and PBE+SOC bands, respectively.}
\end{figure}

\vfill
\begin{figure}[H]
\centering
\includegraphics[width=0.475\linewidth,height=54mm,keepaspectratio]{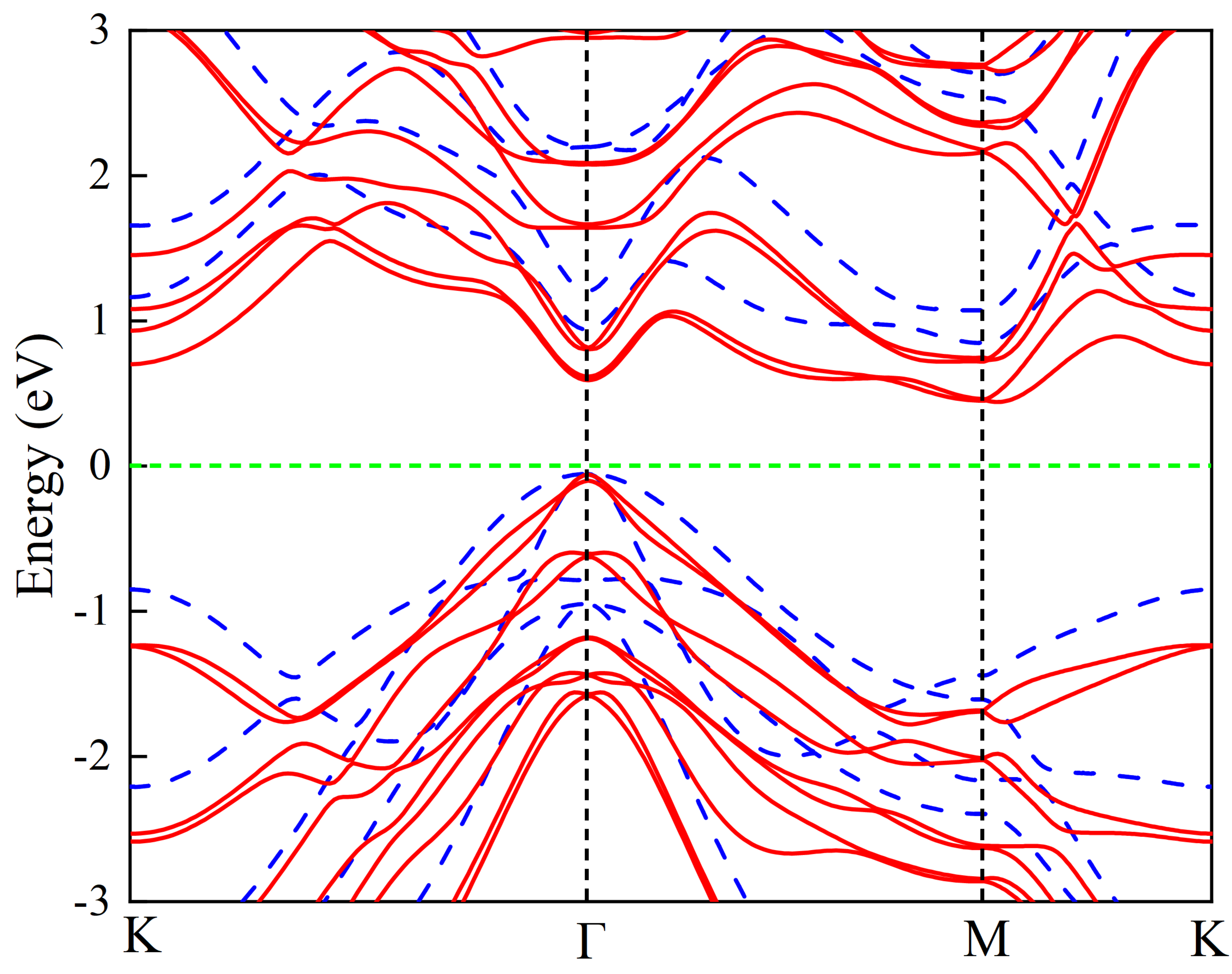}\hspace{0.015\linewidth}\includegraphics[width=0.475\linewidth,height=54mm,keepaspectratio]{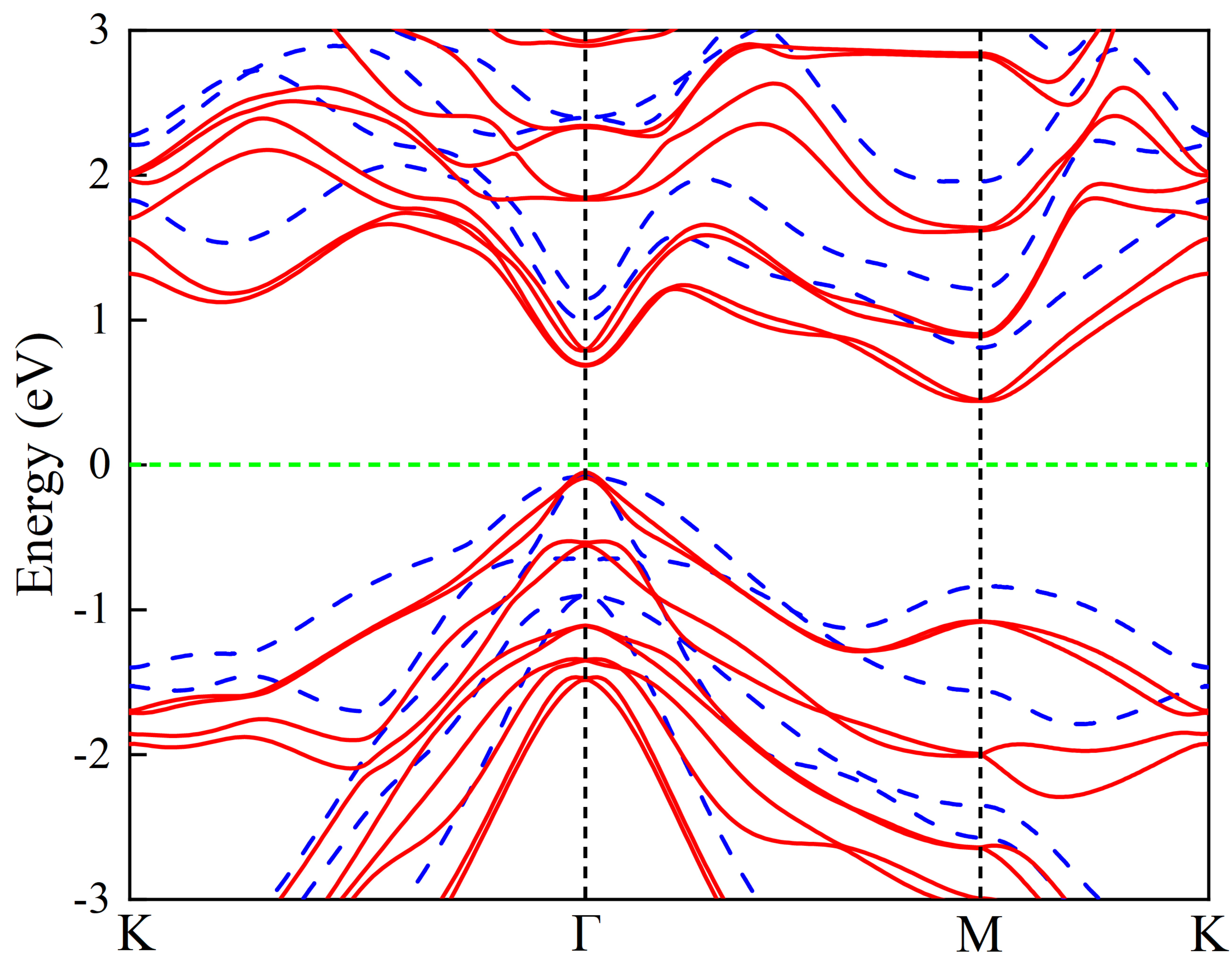}
\caption*{Figure S73. Electronic band structures of α-Si\chemSub{2}SbBi (left) and β-Si\chemSub{2}SbBi (right). Dashed blue and solid red lines denote PBE and PBE+SOC bands, respectively.}
\end{figure}

\vfill
\begin{figure}[H]
\centering
\includegraphics[width=0.475\linewidth,height=54mm,keepaspectratio]{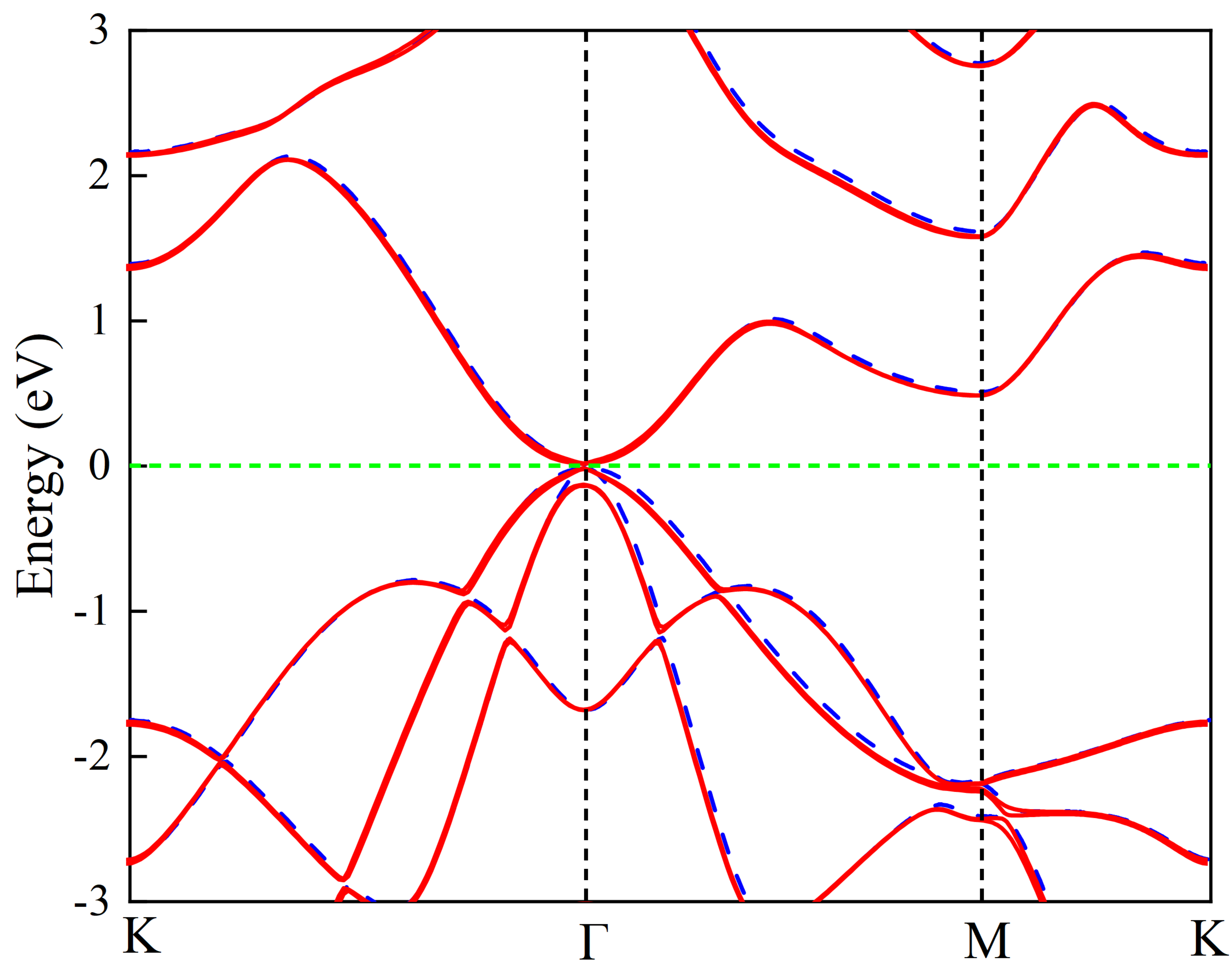}\hspace{0.015\linewidth}\includegraphics[width=0.475\linewidth,height=54mm,keepaspectratio]{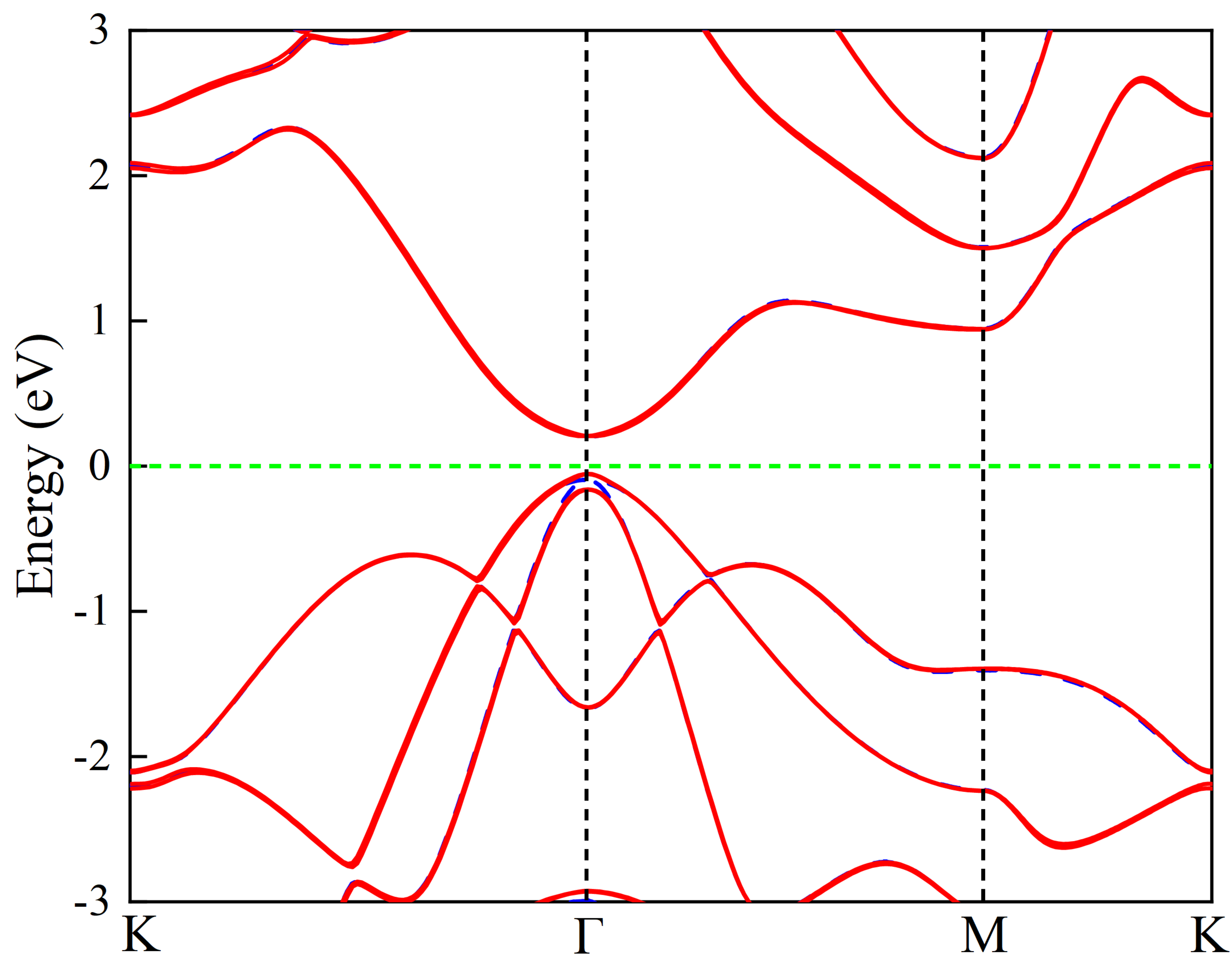}
\caption*{Figure S74. Electronic band structures of α-Ge\chemSub{2}NP (left) and β-Ge\chemSub{2}NP (right). Dashed blue and solid red lines denote PBE and PBE+SOC bands, respectively.}
\end{figure}

\clearpage
\begin{figure}[H]
\centering
\includegraphics[width=0.475\linewidth,height=54mm,keepaspectratio]{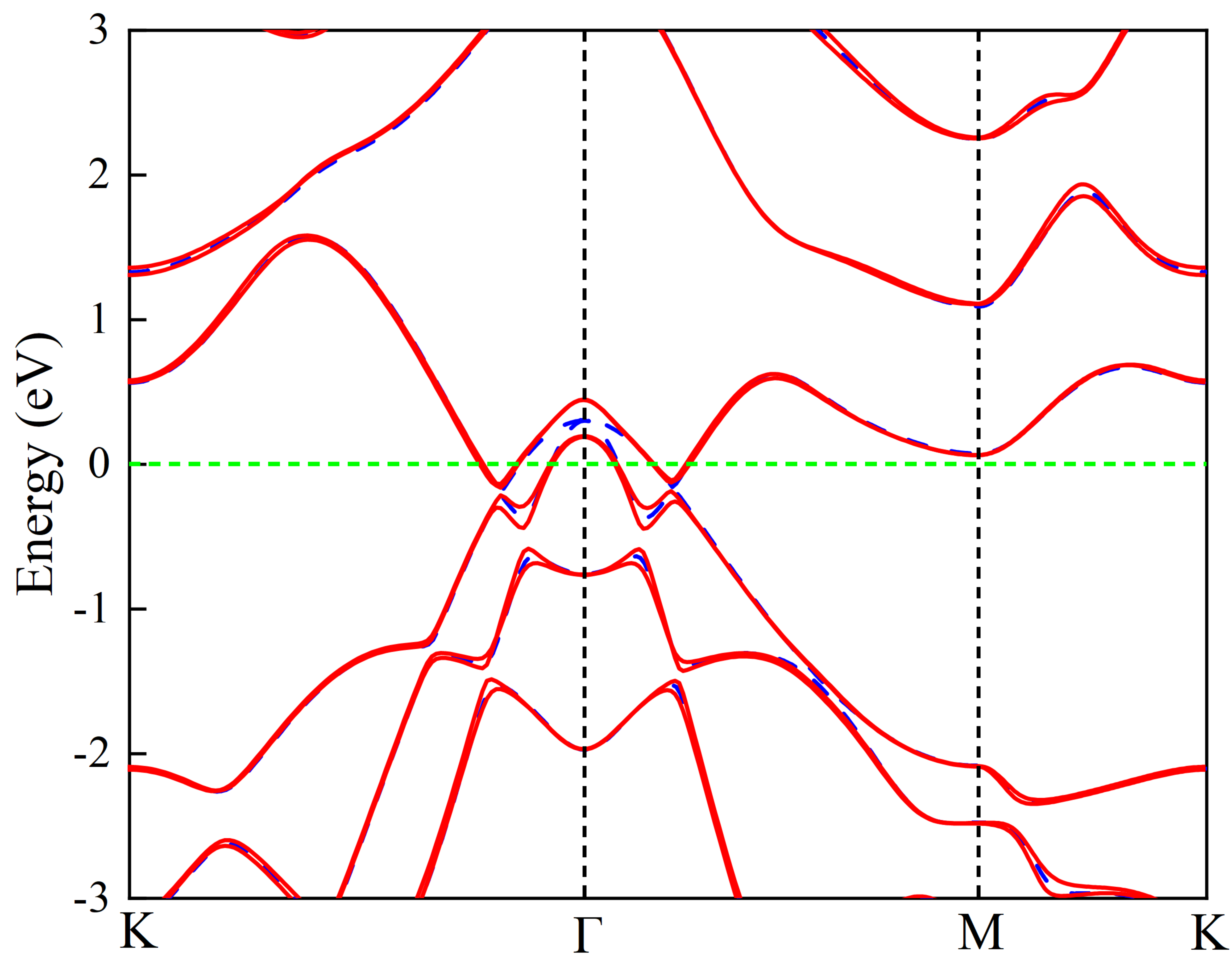}\hspace{0.015\linewidth}\includegraphics[width=0.475\linewidth,height=54mm,keepaspectratio]{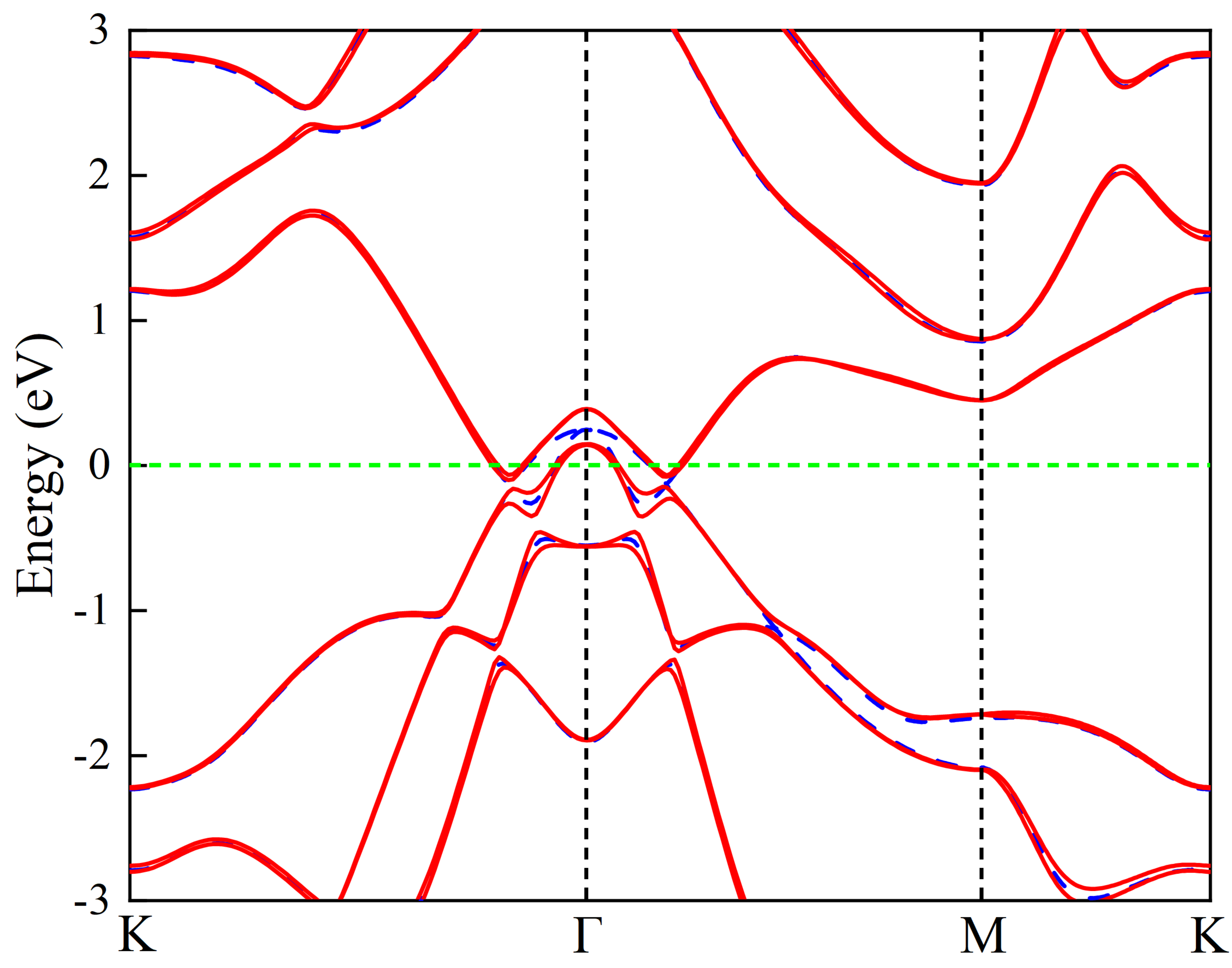}
\caption*{Figure S75. Electronic band structures of α-Ge\chemSub{2}NAs (left) and β-Ge\chemSub{2}NAs (right). Dashed blue and solid red lines denote PBE and PBE+SOC bands, respectively.}
\end{figure}

\vfill
\begin{figure}[H]
\centering
\includegraphics[width=0.475\linewidth,height=54mm,keepaspectratio]{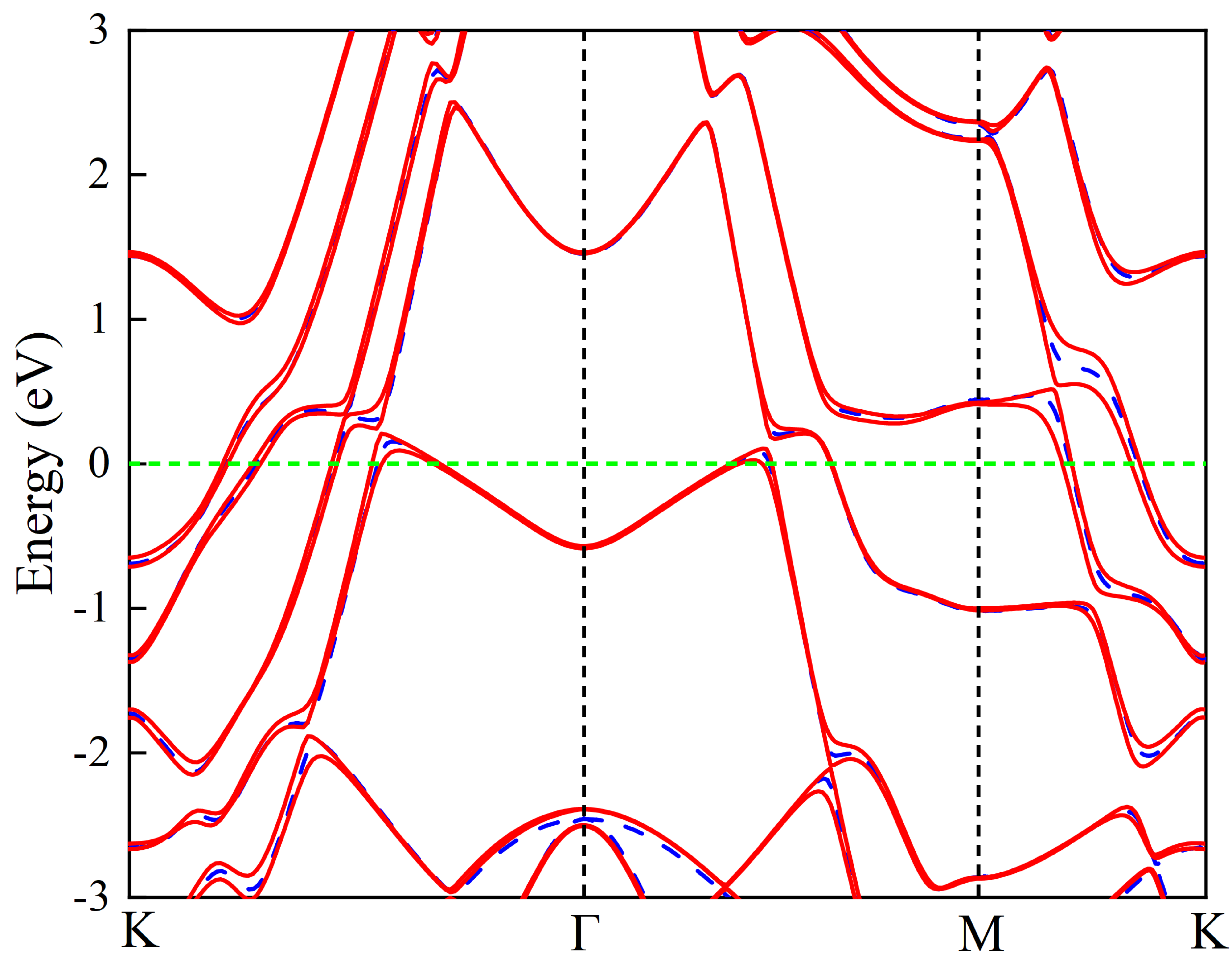}\hspace{0.015\linewidth}\includegraphics[width=0.475\linewidth,height=54mm,keepaspectratio]{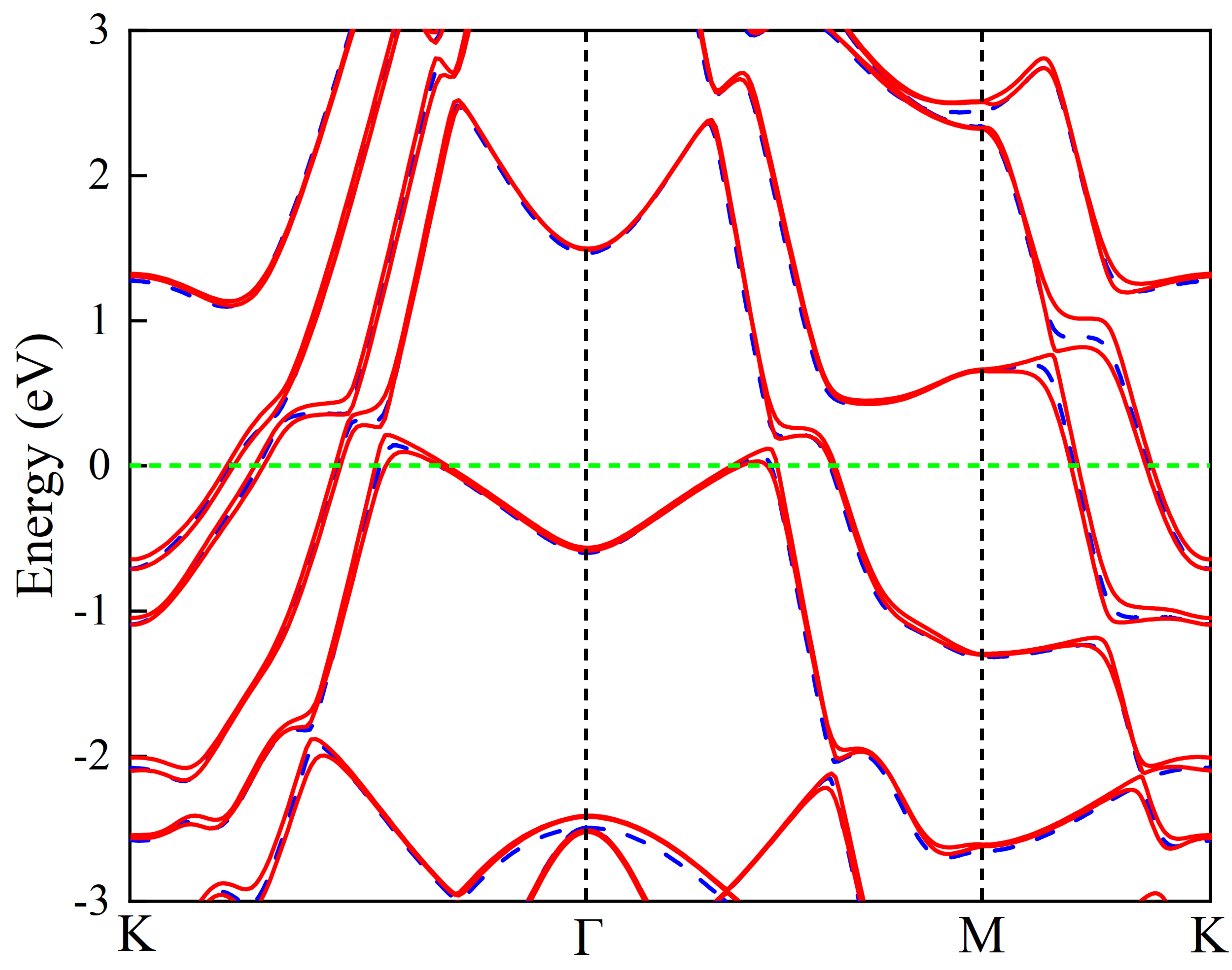}
\caption*{Figure S76. Electronic band structures of α-Ge\chemSub{2}NSb (left) and β-Ge\chemSub{2}NSb (right). Dashed blue and solid red lines denote PBE and PBE+SOC bands, respectively.}
\end{figure}

\vfill
\begin{figure}[H]
\centering
\includegraphics[width=0.475\linewidth,height=54mm,keepaspectratio]{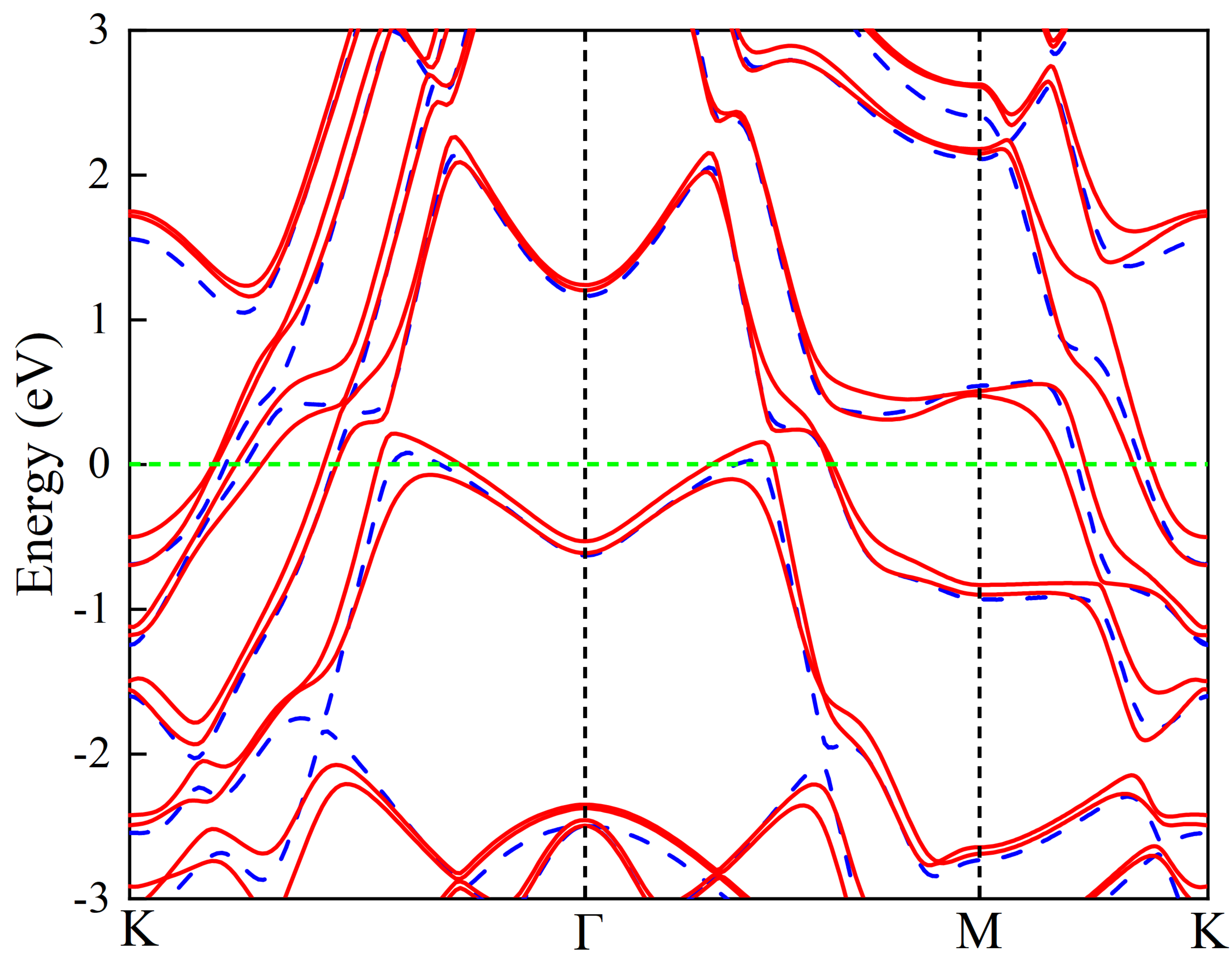}\hspace{0.015\linewidth}\includegraphics[width=0.475\linewidth,height=54mm,keepaspectratio]{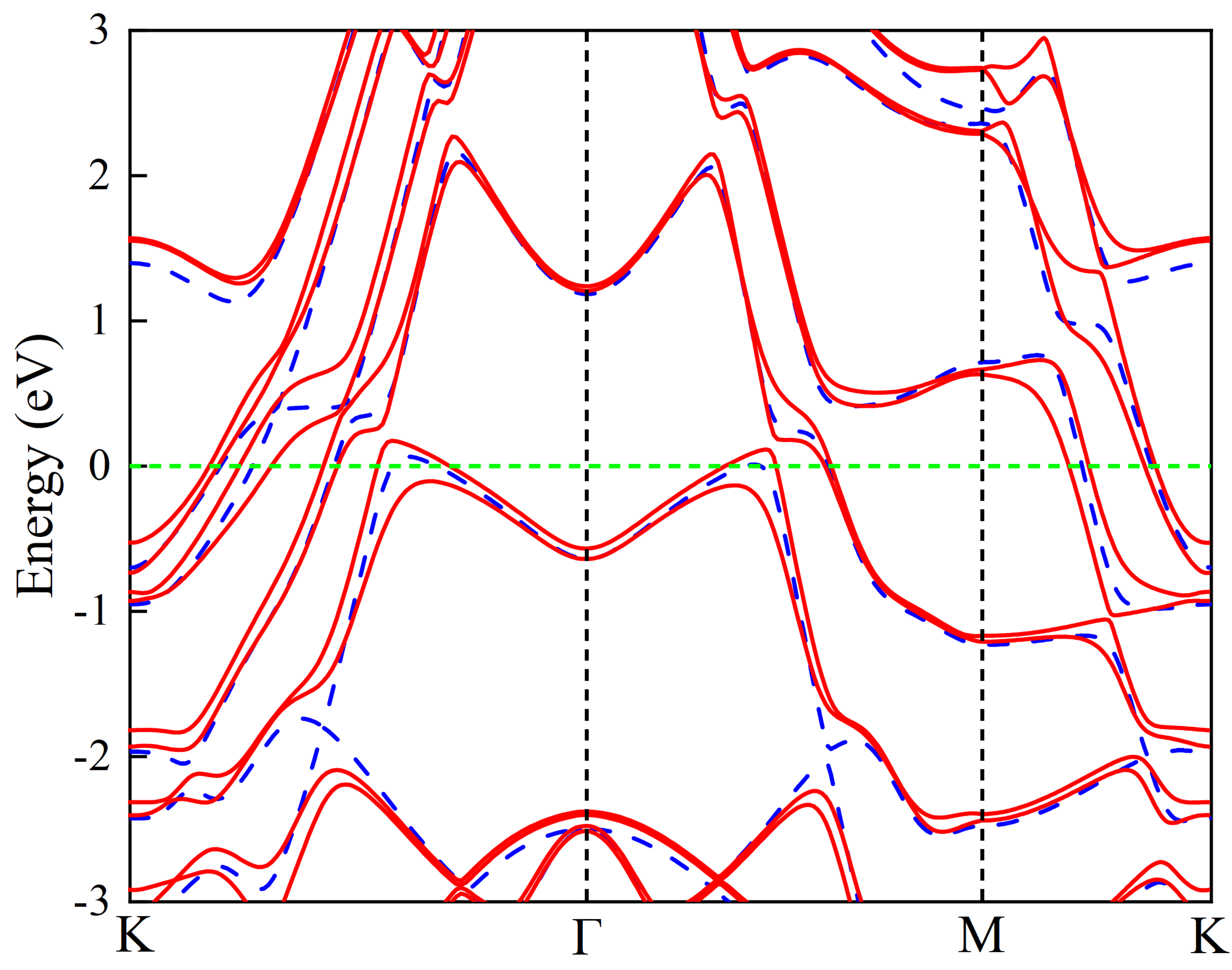}
\caption*{Figure S77. Electronic band structures of α-Ge\chemSub{2}NBi (left) and β-Ge\chemSub{2}NBi (right). Dashed blue and solid red lines denote PBE and PBE+SOC bands, respectively.}
\end{figure}

\clearpage
\begin{figure}[H]
\centering
\includegraphics[width=0.475\linewidth,height=54mm,keepaspectratio]{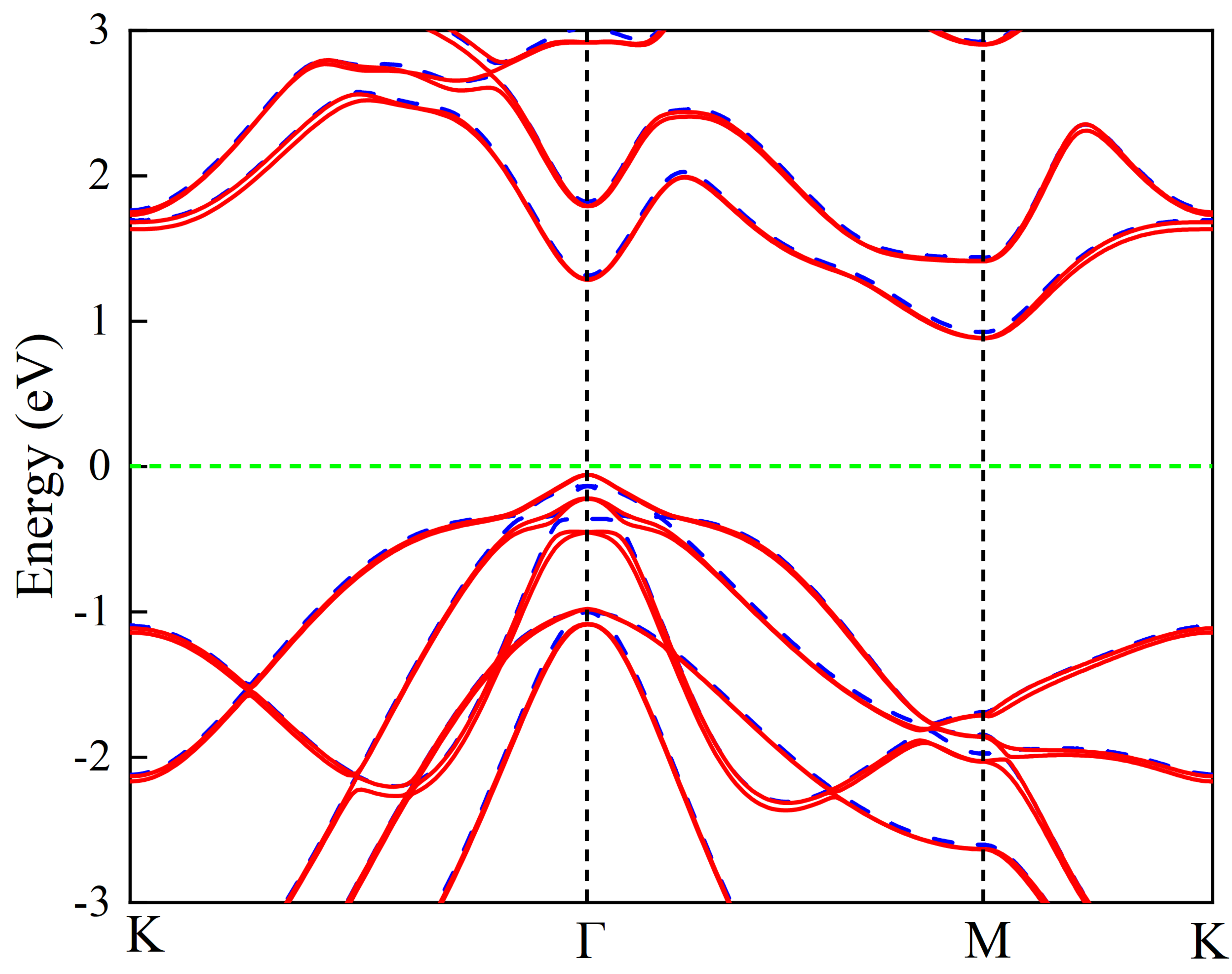}\hspace{0.015\linewidth}\includegraphics[width=0.475\linewidth,height=54mm,keepaspectratio]{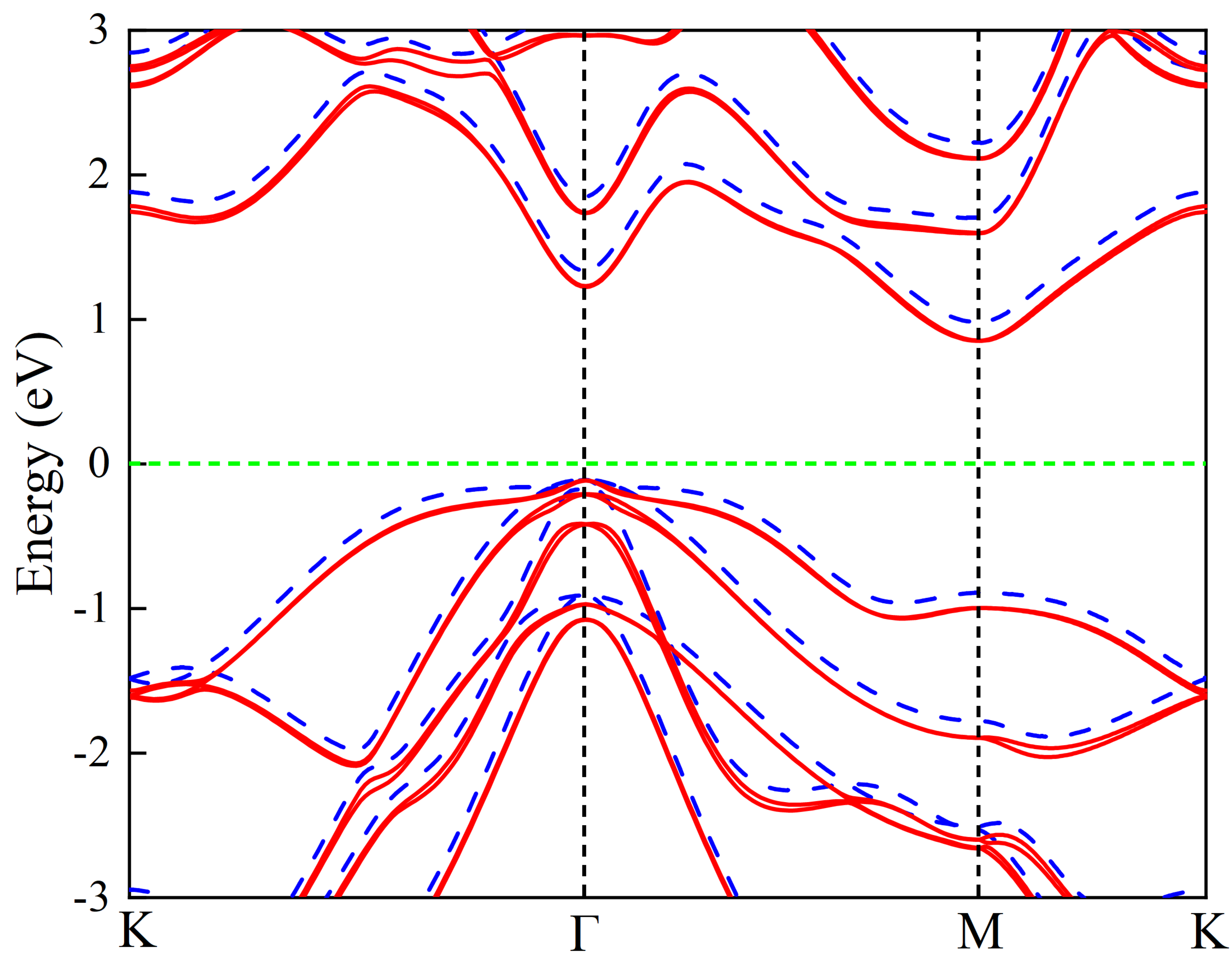}
\caption*{Figure S78. Electronic band structures of α-Ge\chemSub{2}PAs (left) and β-Ge\chemSub{2}PAs (right). Dashed blue and solid red lines denote PBE and PBE+SOC bands, respectively.}
\end{figure}

\vfill
\begin{figure}[H]
\centering
\includegraphics[width=0.475\linewidth,height=54mm,keepaspectratio]{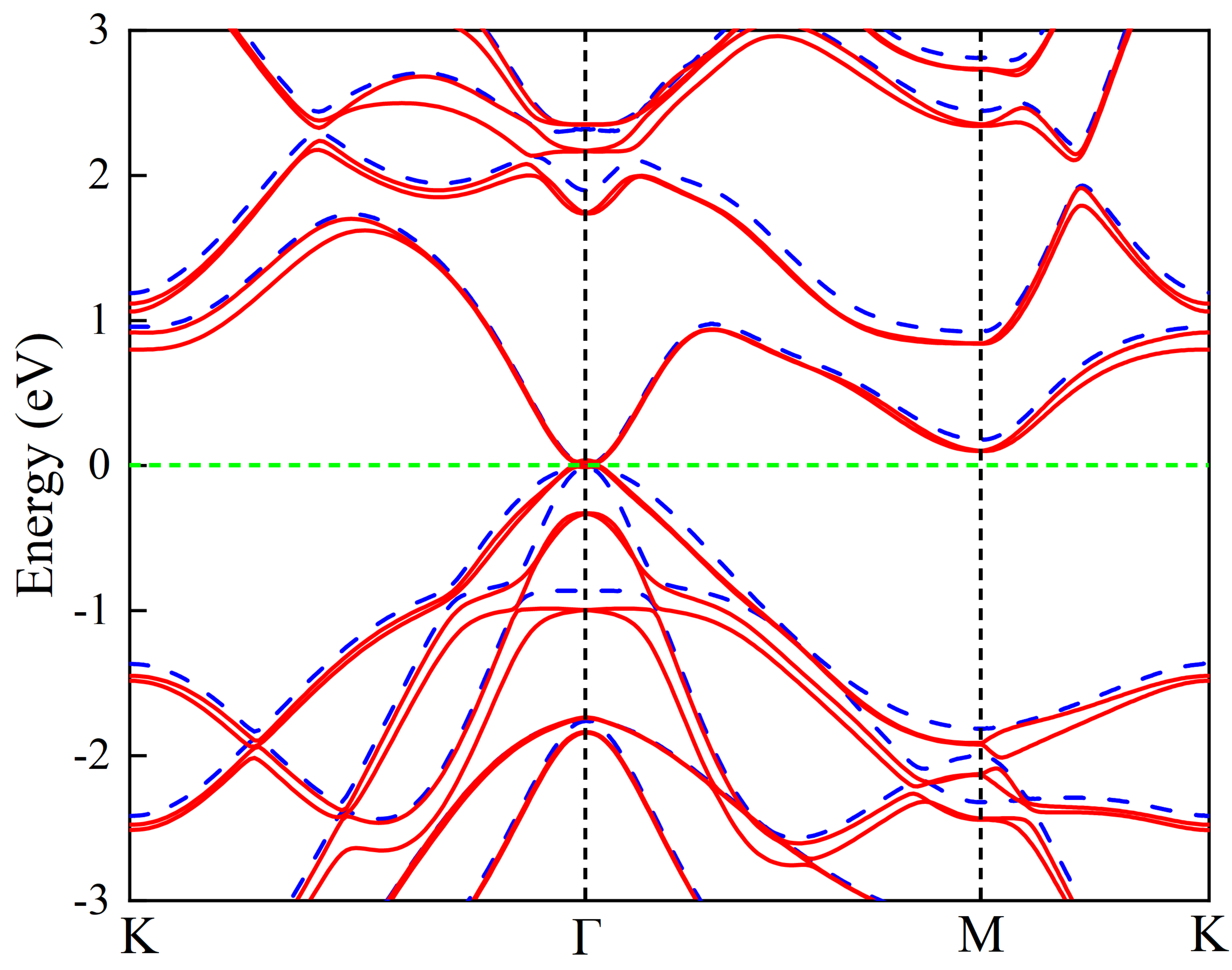}\hspace{0.015\linewidth}\includegraphics[width=0.475\linewidth,height=54mm,keepaspectratio]{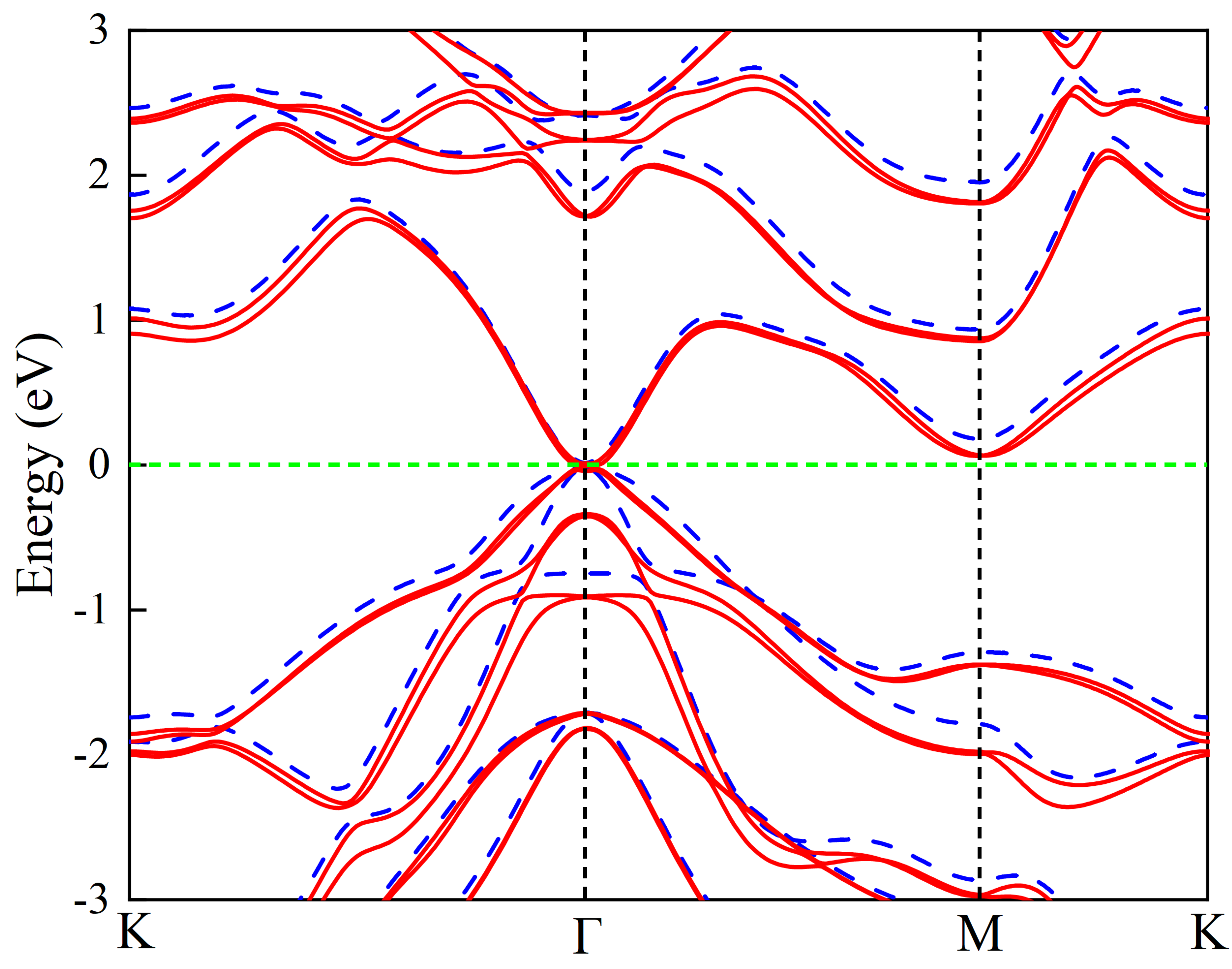}
\caption*{Figure S79. Electronic band structures of α-Ge\chemSub{2}PSb (left) and β-Ge\chemSub{2}PSb (right). Dashed blue and solid red lines denote PBE and PBE+SOC bands, respectively.}
\end{figure}

\vfill
\begin{figure}[H]
\centering
\includegraphics[width=0.475\linewidth,height=54mm,keepaspectratio]{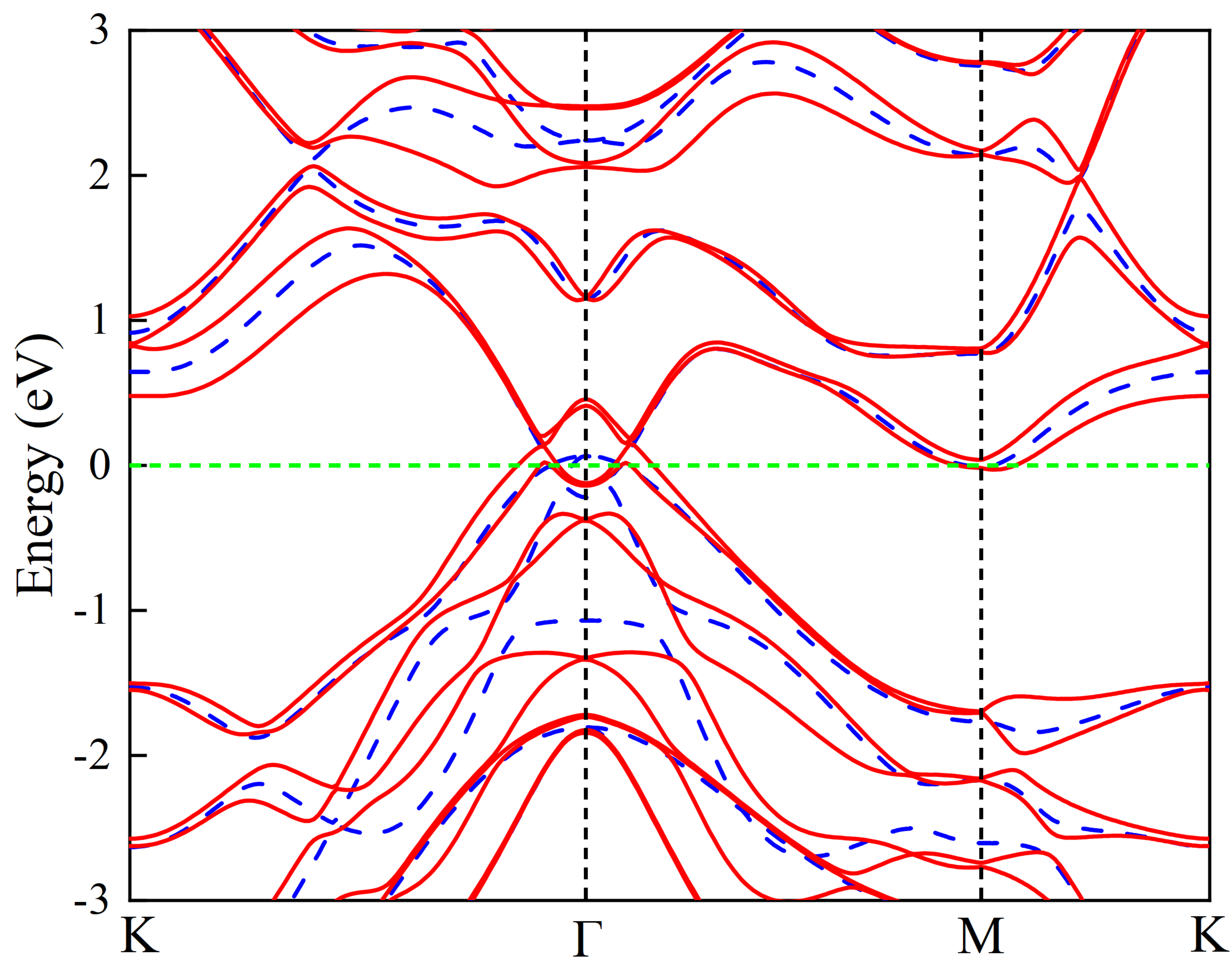}\hspace{0.015\linewidth}\includegraphics[width=0.475\linewidth,height=54mm,keepaspectratio]{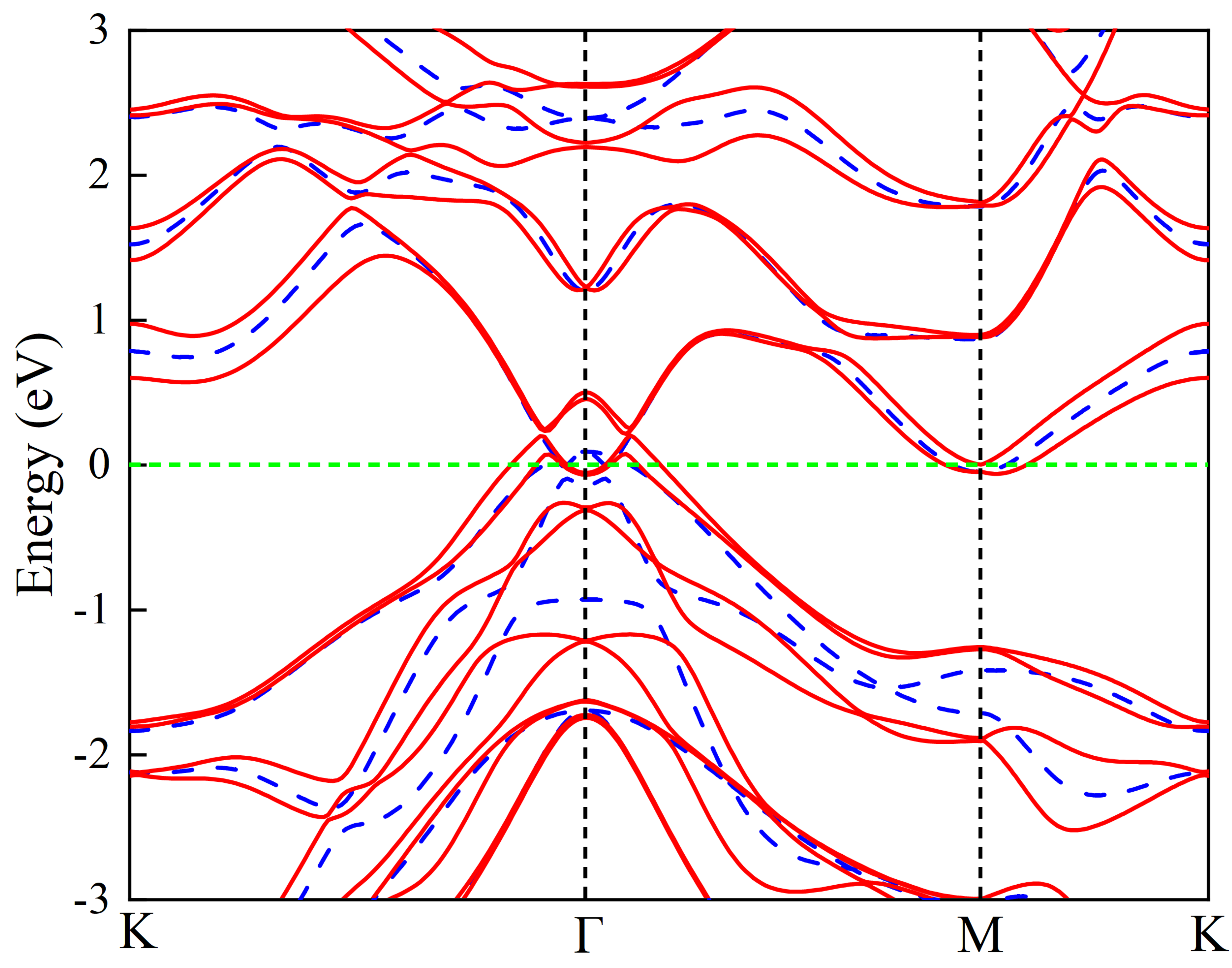}
\caption*{Figure S80. Electronic band structures of α-Ge\chemSub{2}PBi (left) and β-Ge\chemSub{2}PBi (right). Dashed blue and solid red lines denote PBE and PBE+SOC bands, respectively.}
\end{figure}

\clearpage
\begin{figure}[H]
\centering
\includegraphics[width=0.475\linewidth,height=54mm,keepaspectratio]{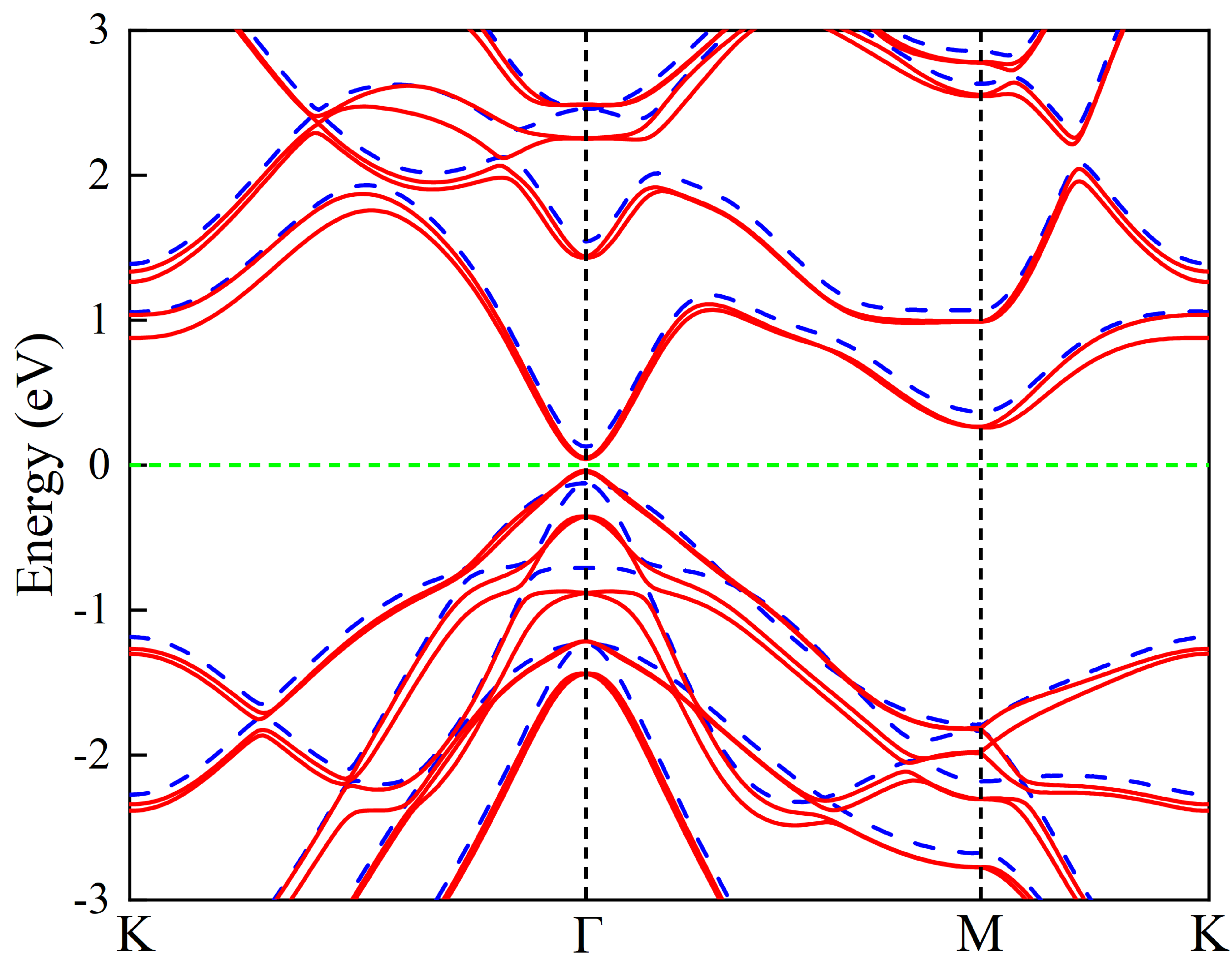}\hspace{0.015\linewidth}\includegraphics[width=0.475\linewidth,height=54mm,keepaspectratio]{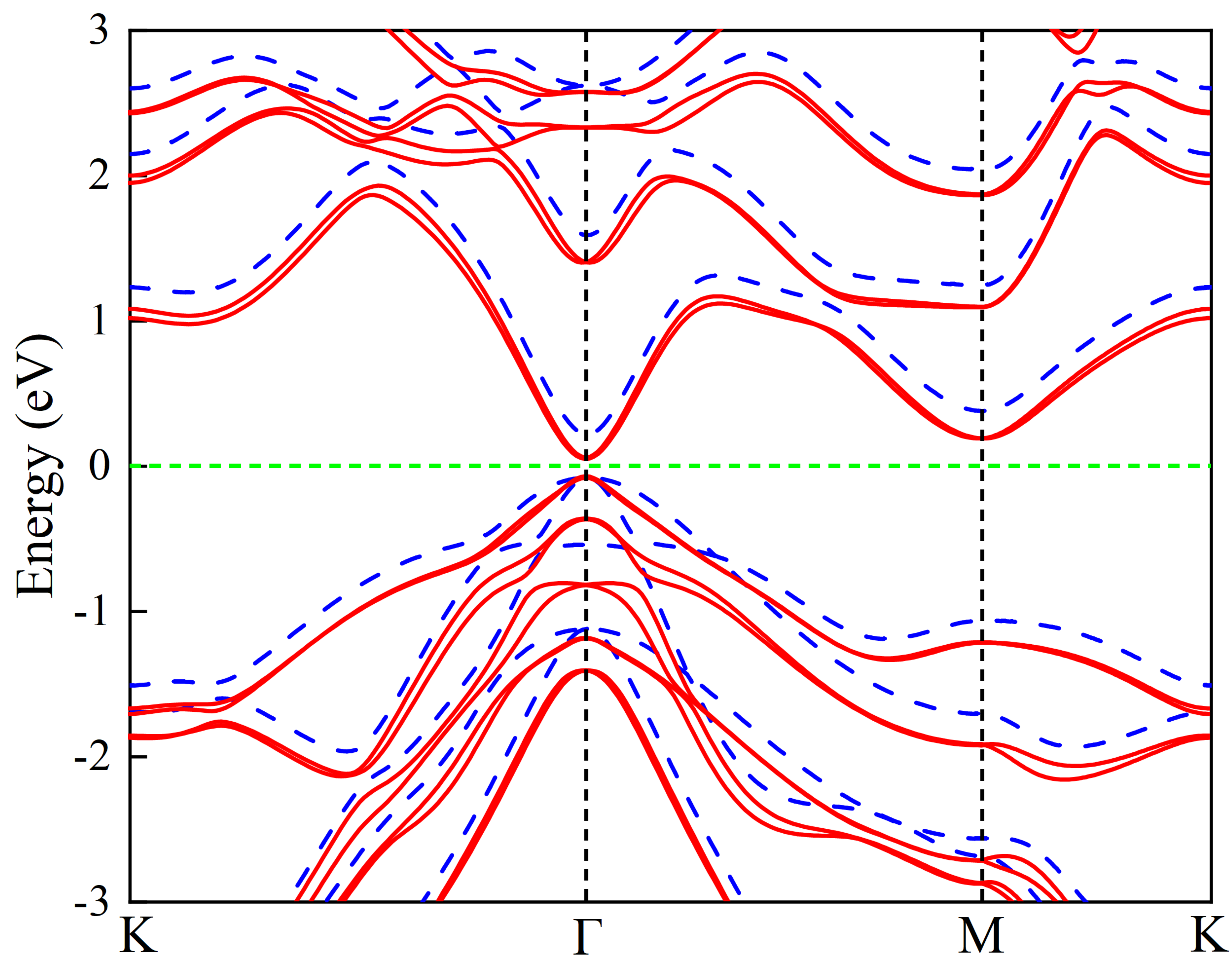}
\caption*{Figure S81. Electronic band structures of α-Ge\chemSub{2}AsSb (left) and β-Ge\chemSub{2}AsSb (right). Dashed blue and solid red lines denote PBE and PBE+SOC bands, respectively.}
\end{figure}

\vfill
\begin{figure}[H]
\centering
\includegraphics[width=0.475\linewidth,height=54mm,keepaspectratio]{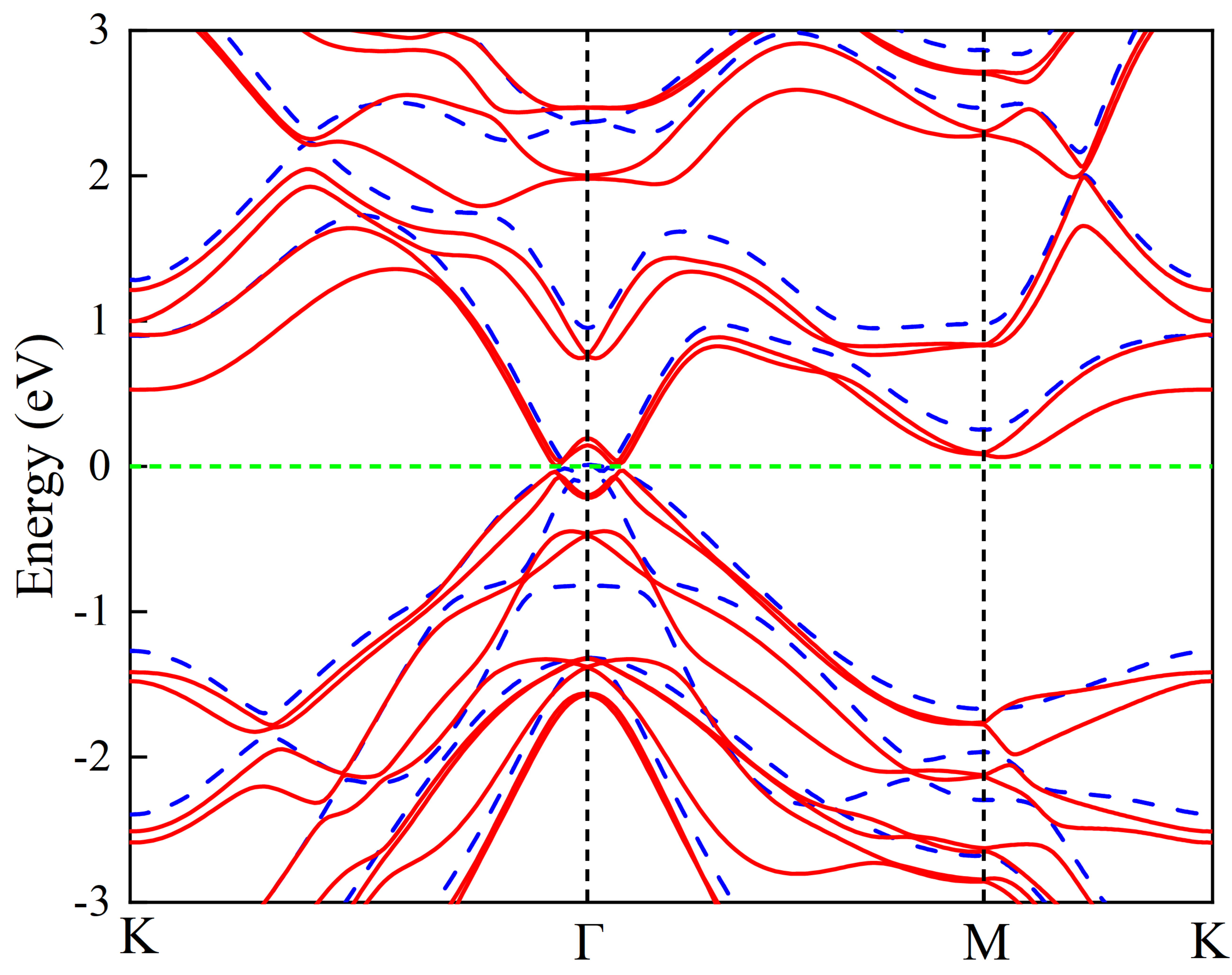}\hspace{0.015\linewidth}\includegraphics[width=0.475\linewidth,height=54mm,keepaspectratio]{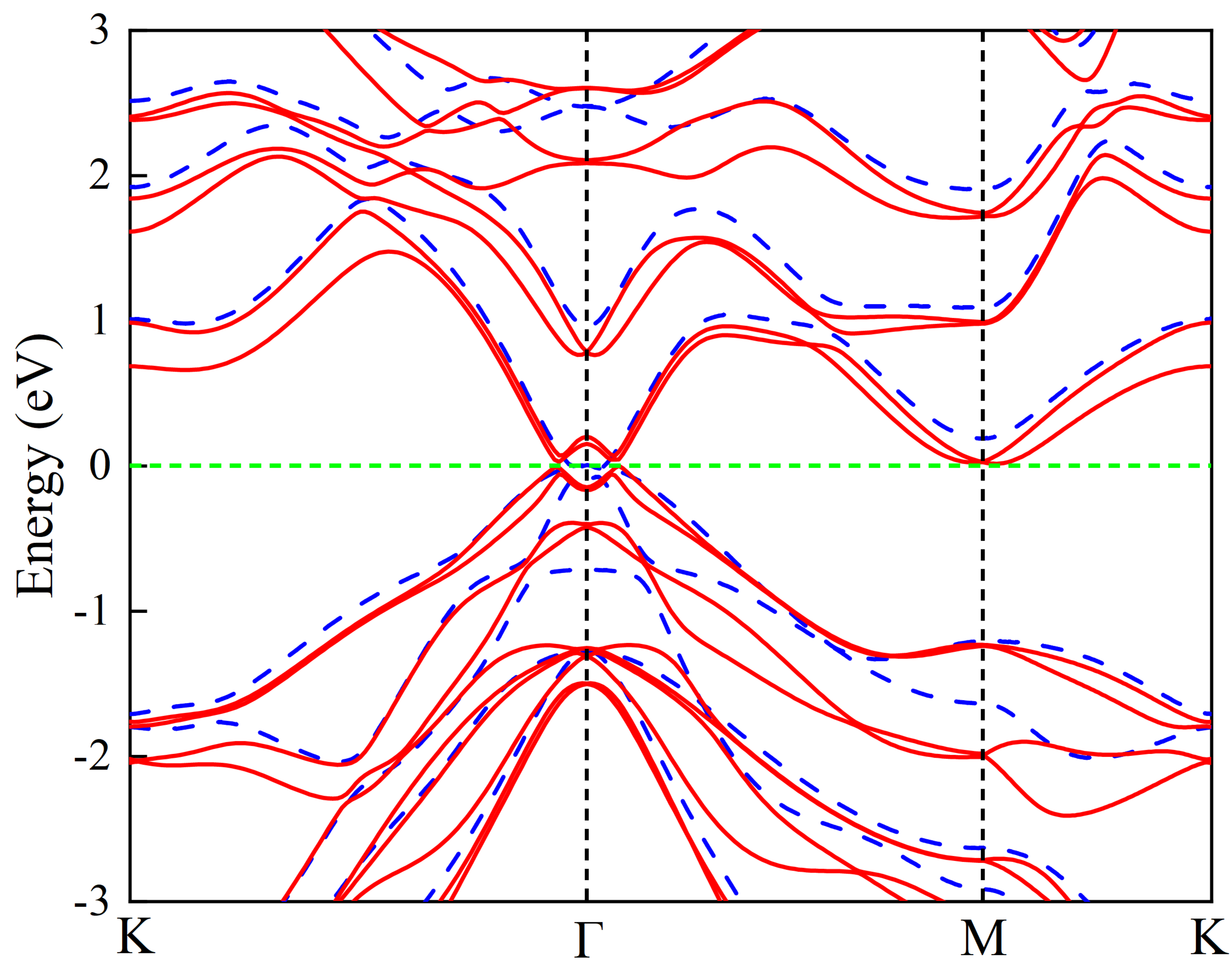}
\caption*{Figure S82. Electronic band structures of α-Ge\chemSub{2}AsBi (left) and β-Ge\chemSub{2}AsBi (right). Dashed blue and solid red lines denote PBE and PBE+SOC bands, respectively.}
\end{figure}

\vfill
\begin{figure}[H]
\centering
\includegraphics[width=0.475\linewidth,height=54mm,keepaspectratio]{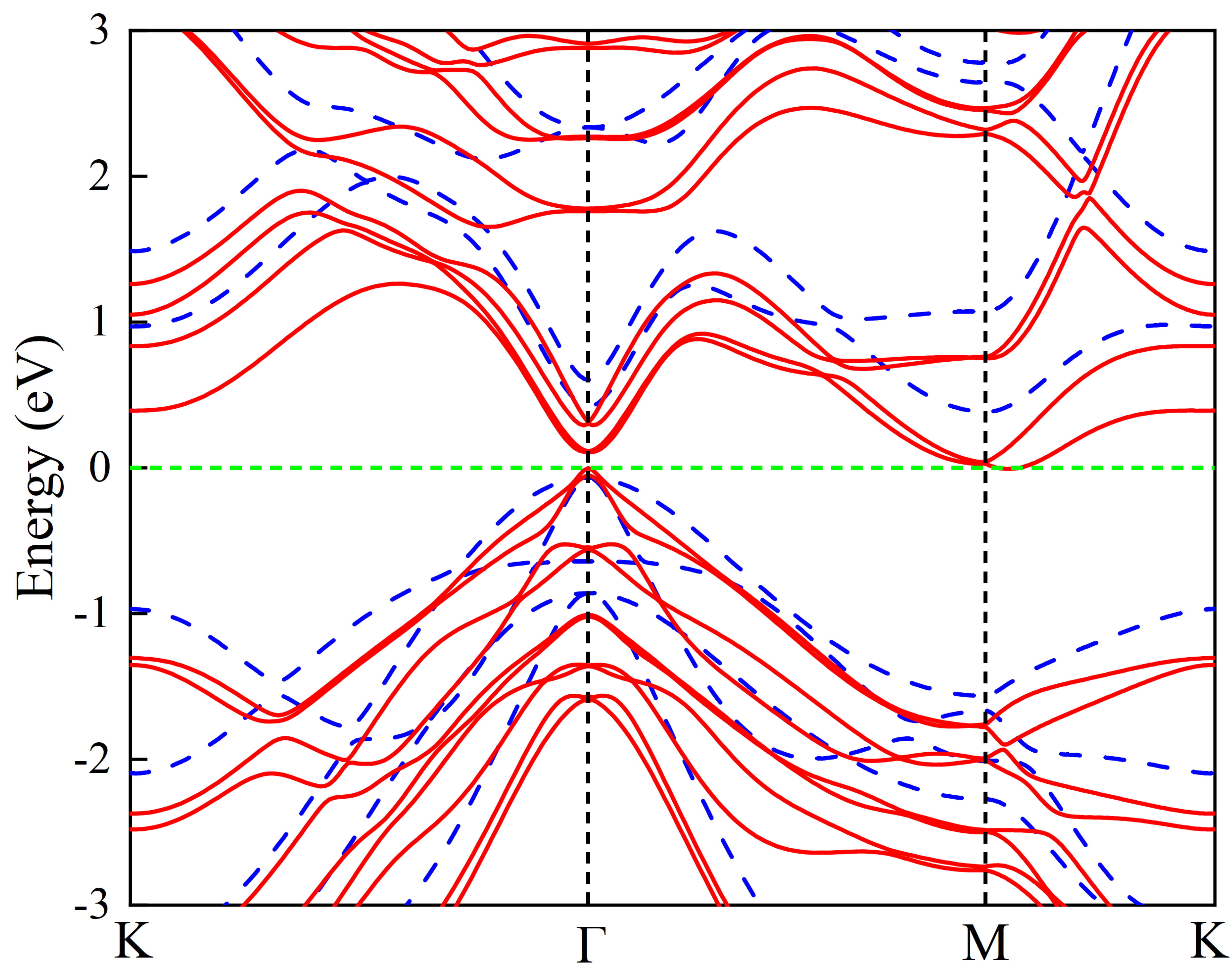}\hspace{0.015\linewidth}\includegraphics[width=0.475\linewidth,height=54mm,keepaspectratio]{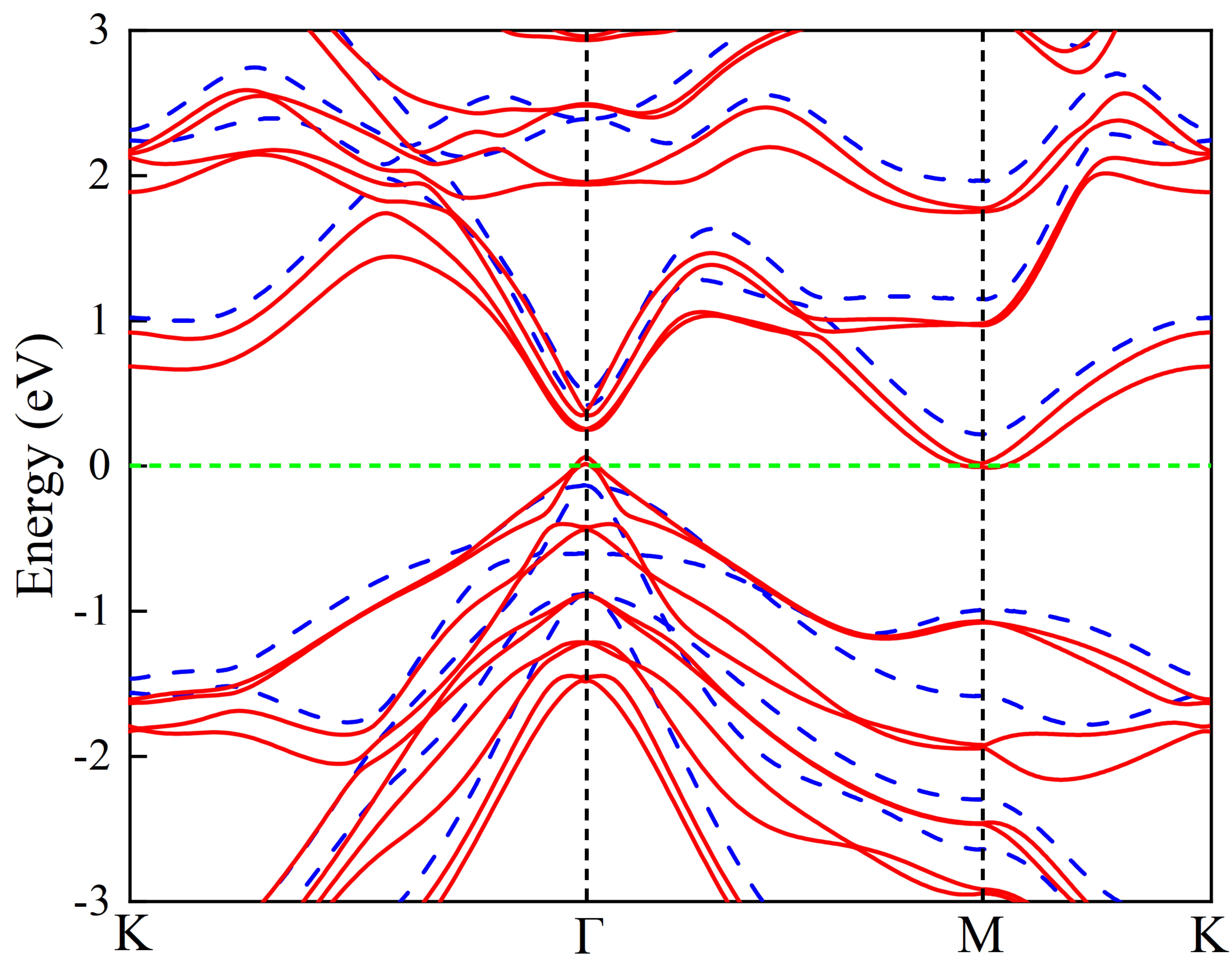}
\caption*{Figure S83. Electronic band structures of α-Ge\chemSub{2}SbBi (left) and β-Ge\chemSub{2}SbBi (right). Dashed blue and solid red lines denote PBE and PBE+SOC bands, respectively.}
\end{figure}

\clearpage
\begin{figure}[H]
\centering
\includegraphics[width=0.475\linewidth,height=54mm,keepaspectratio]{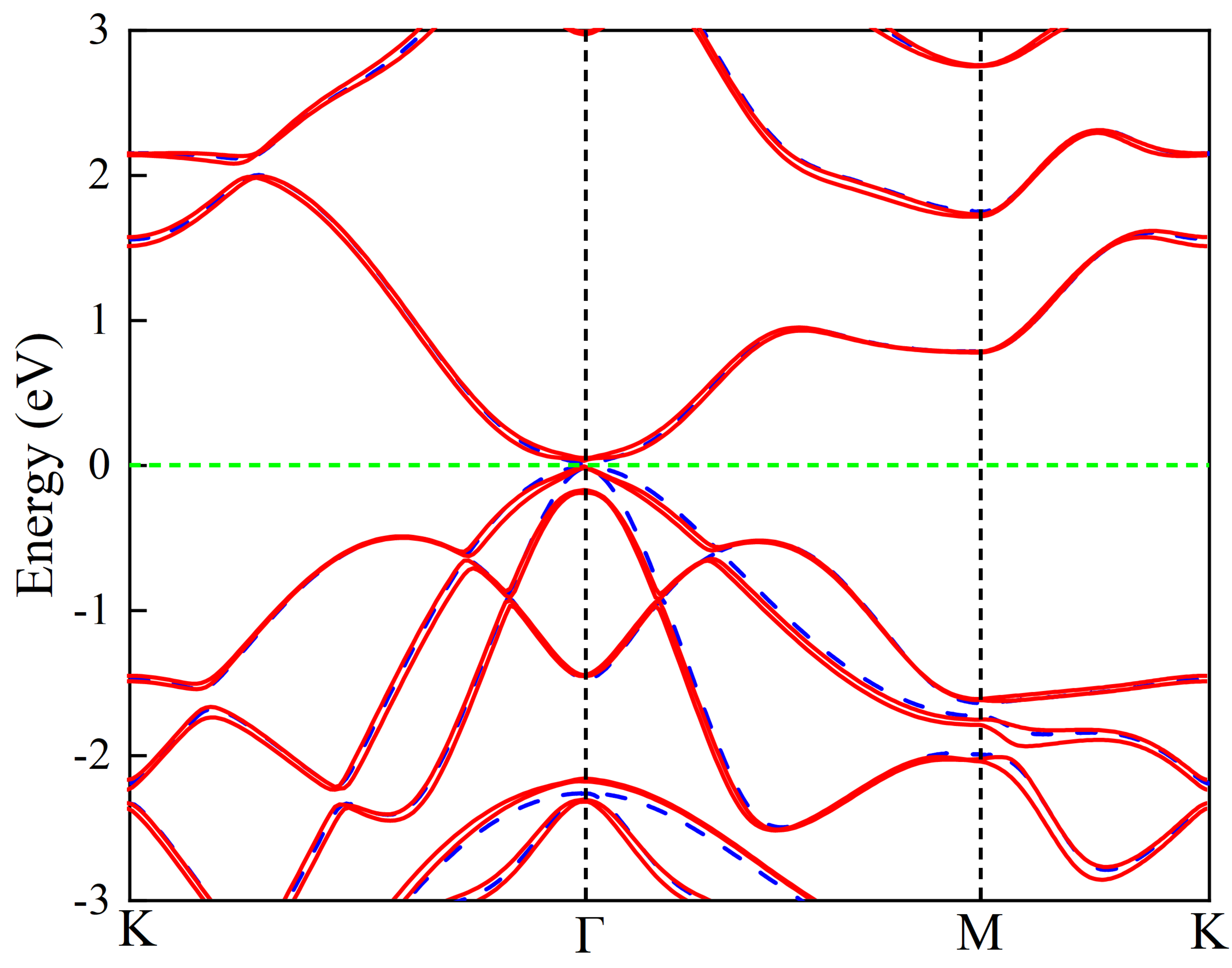}\hspace{0.015\linewidth}\includegraphics[width=0.475\linewidth,height=54mm,keepaspectratio]{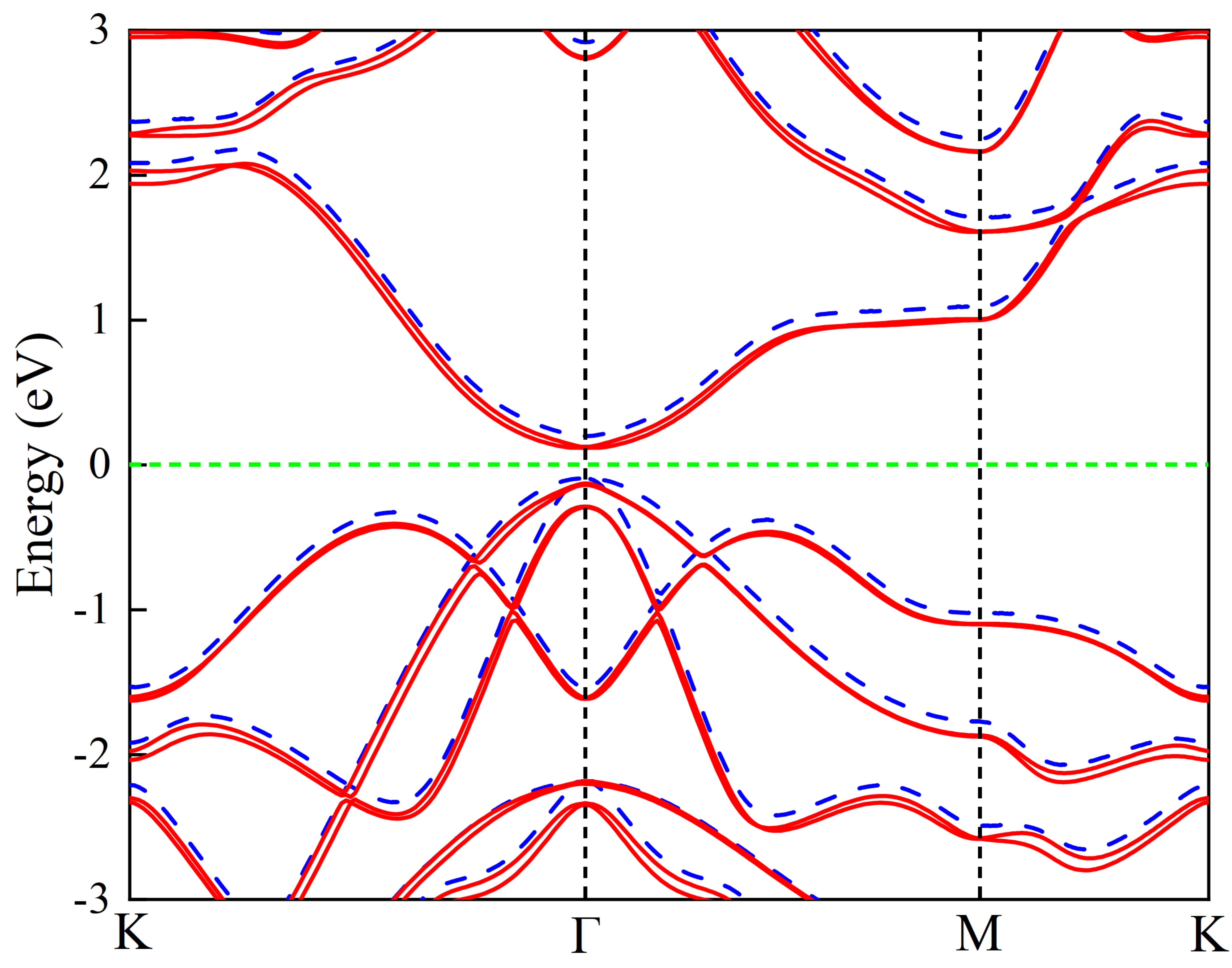}
\caption*{Figure S84. Electronic band structures of α-Sn\chemSub{2}NP (left) and β-Sn\chemSub{2}NP (right). Dashed blue and solid red lines denote PBE and PBE+SOC bands, respectively.}
\end{figure}

\vfill
\begin{figure}[H]
\centering
\includegraphics[width=0.475\linewidth,height=54mm,keepaspectratio]{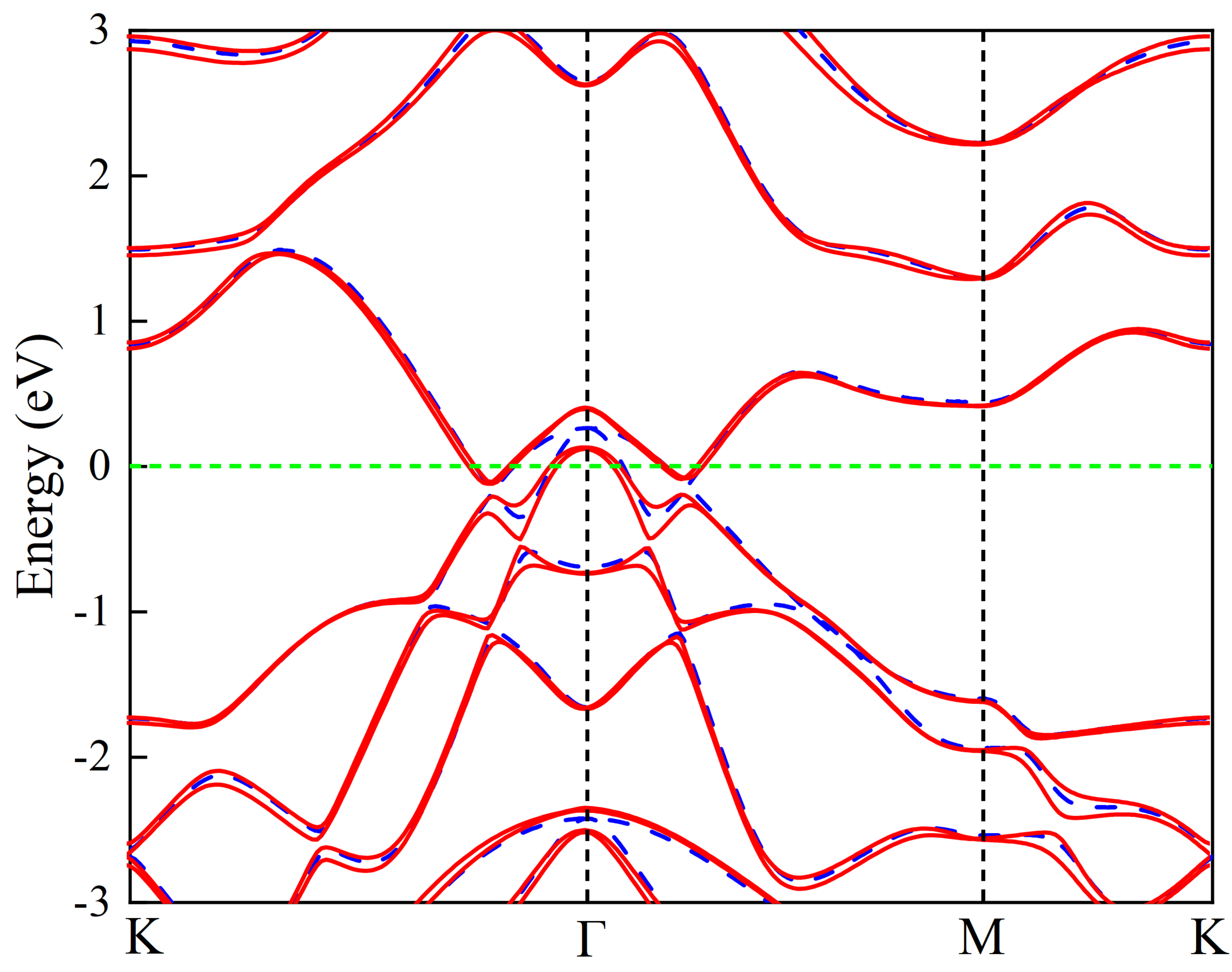}\hspace{0.015\linewidth}\includegraphics[width=0.475\linewidth,height=54mm,keepaspectratio]{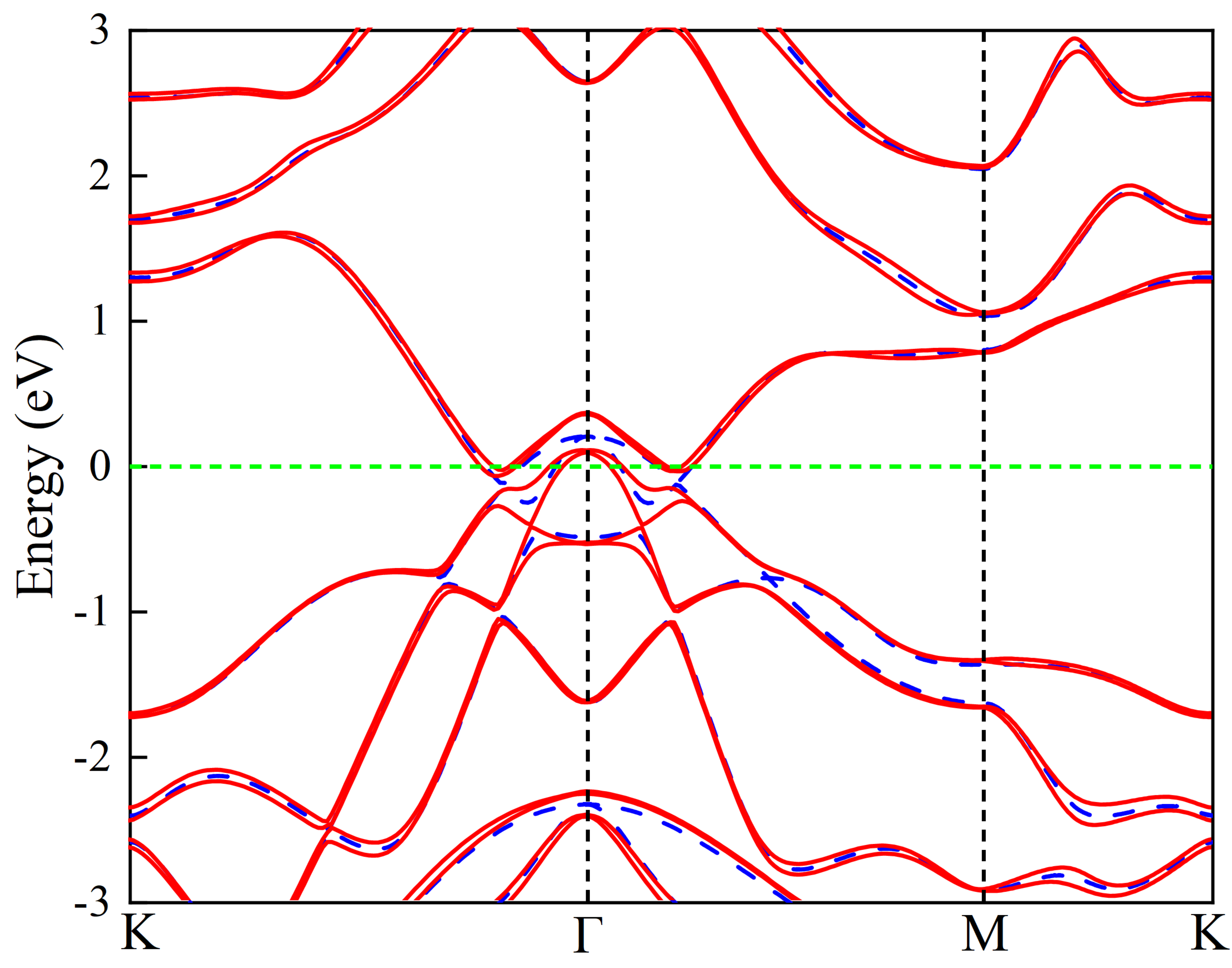}
\caption*{Figure S85. Electronic band structures of α-Sn\chemSub{2}NAs (left) and β-Sn\chemSub{2}NAs (right). Dashed blue and solid red lines denote PBE and PBE+SOC bands, respectively.}
\end{figure}

\vfill
\begin{figure}[H]
\centering
\includegraphics[width=0.475\linewidth,height=54mm,keepaspectratio]{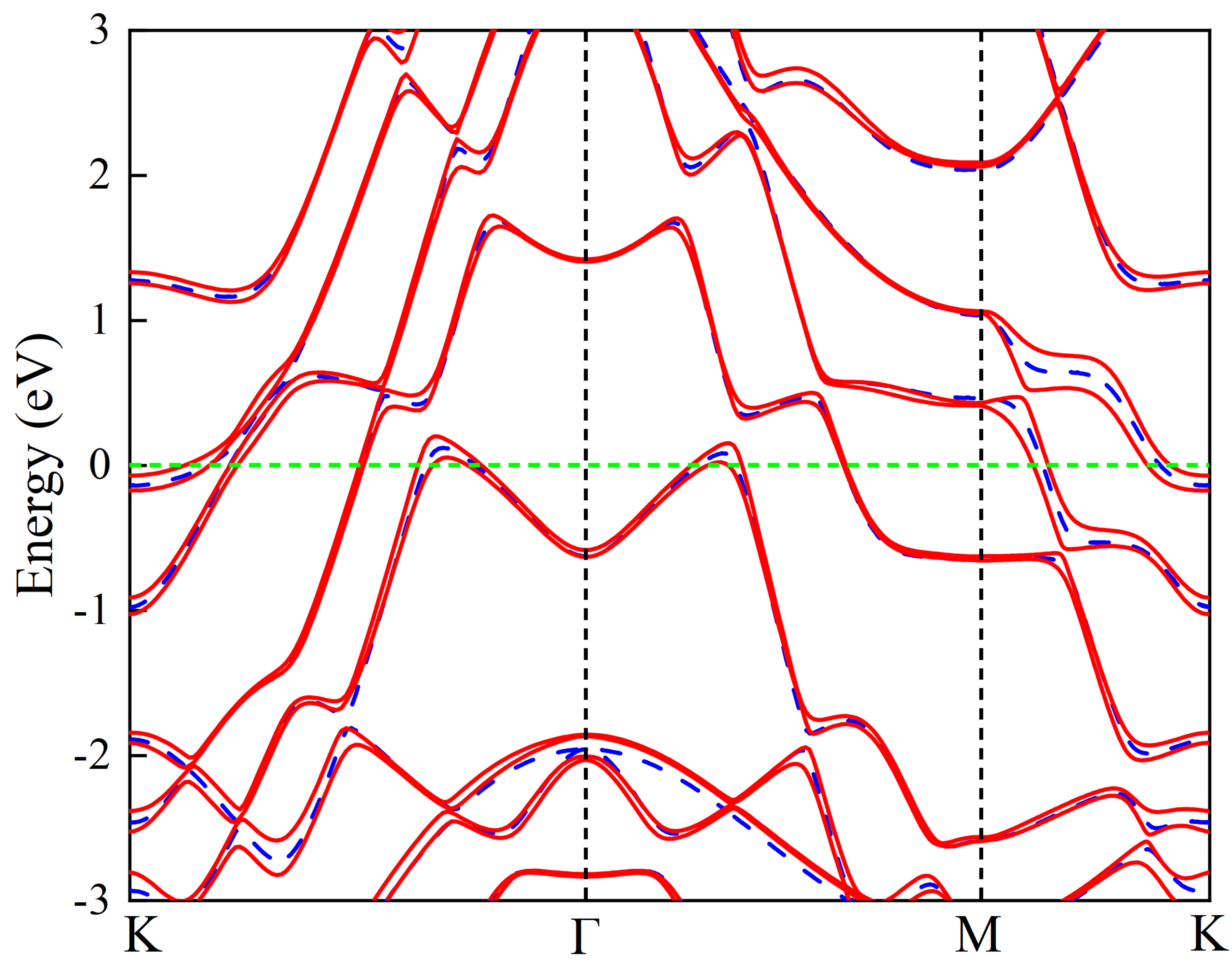}\hspace{0.015\linewidth}\includegraphics[width=0.475\linewidth,height=54mm,keepaspectratio]{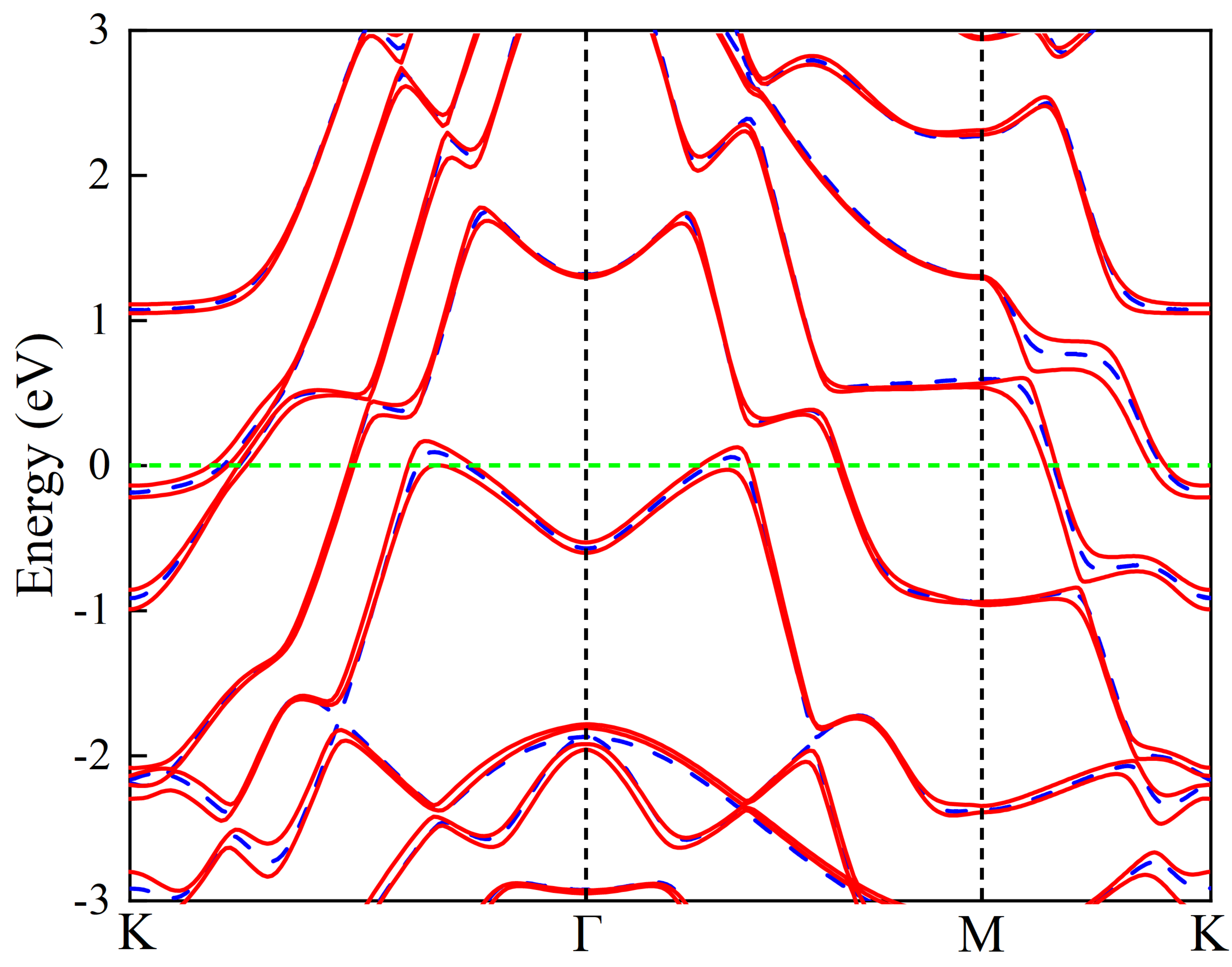}
\caption*{Figure S86. Electronic band structures of α-Sn\chemSub{2}NSb (left) and β-Sn\chemSub{2}NSb (right). Dashed blue and solid red lines denote PBE and PBE+SOC bands, respectively.}
\end{figure}

\clearpage
\begin{figure}[H]
\centering
\includegraphics[width=0.475\linewidth,height=54mm,keepaspectratio]{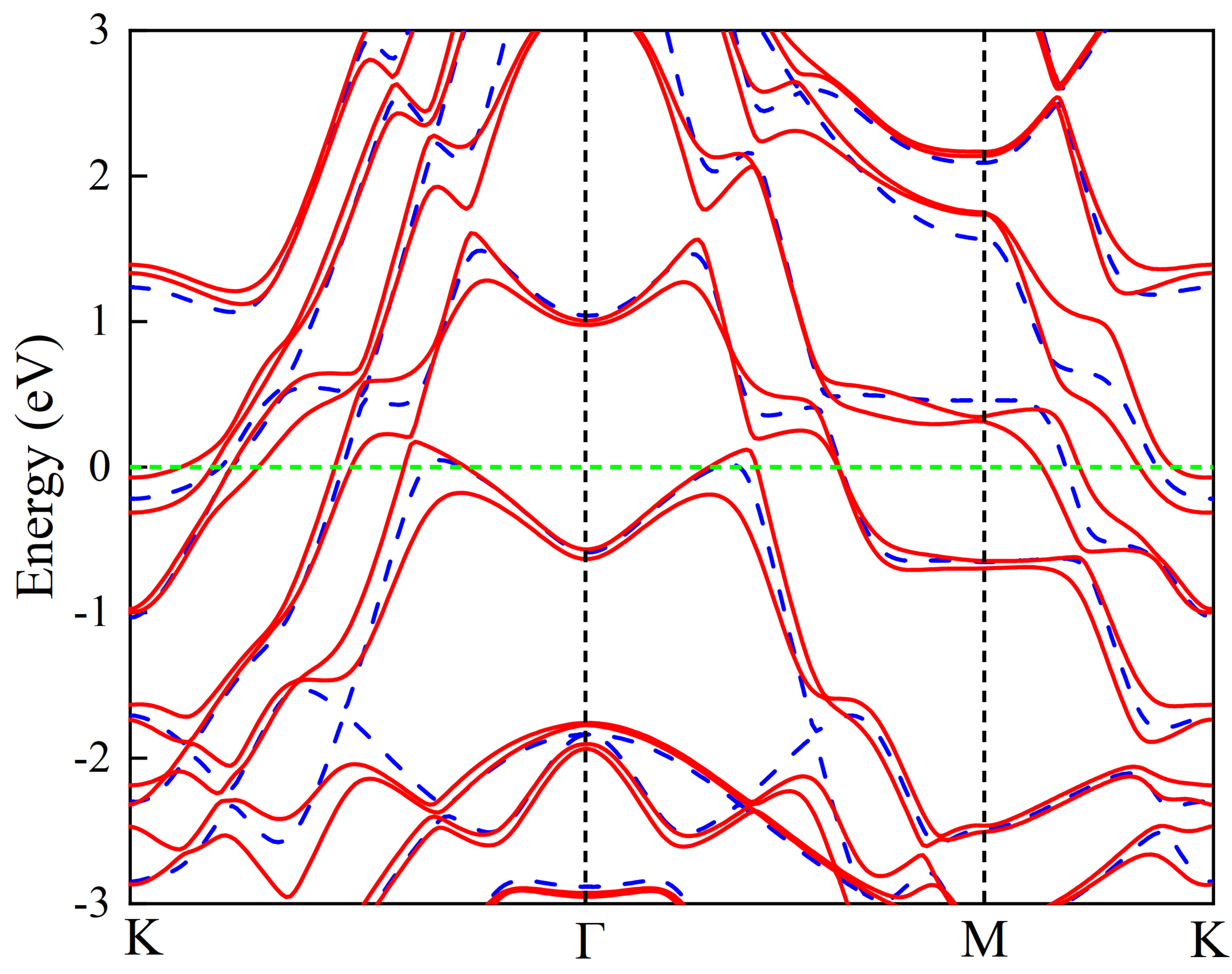}\hspace{0.015\linewidth}\includegraphics[width=0.475\linewidth,height=54mm,keepaspectratio]{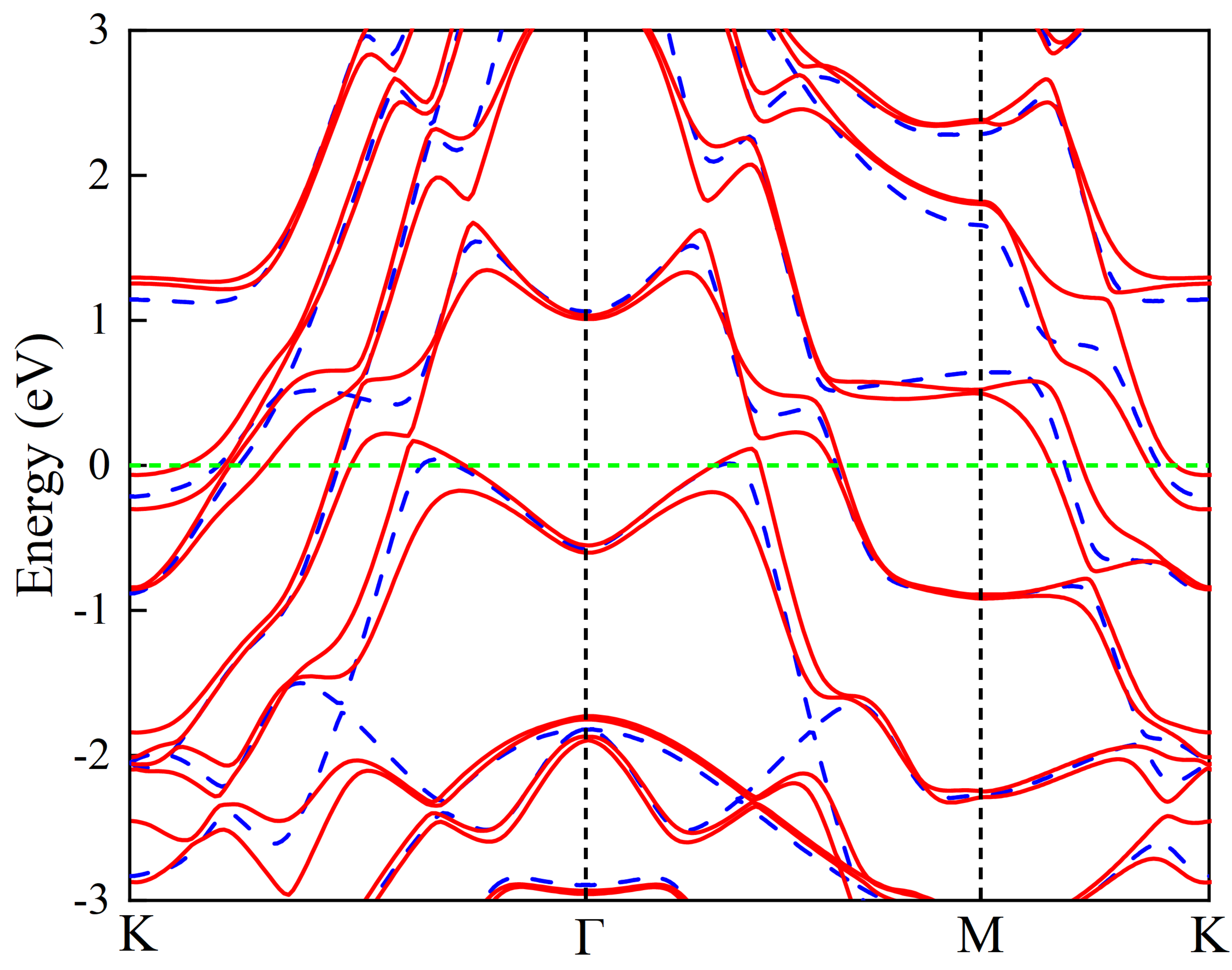}
\caption*{Figure S87. Electronic band structures of α-Sn\chemSub{2}NBi (left) and β-Sn\chemSub{2}NBi (right). Dashed blue and solid red lines denote PBE and PBE+SOC bands, respectively.}
\end{figure}

\vfill
\begin{figure}[H]
\centering
\includegraphics[width=0.475\linewidth,height=54mm,keepaspectratio]{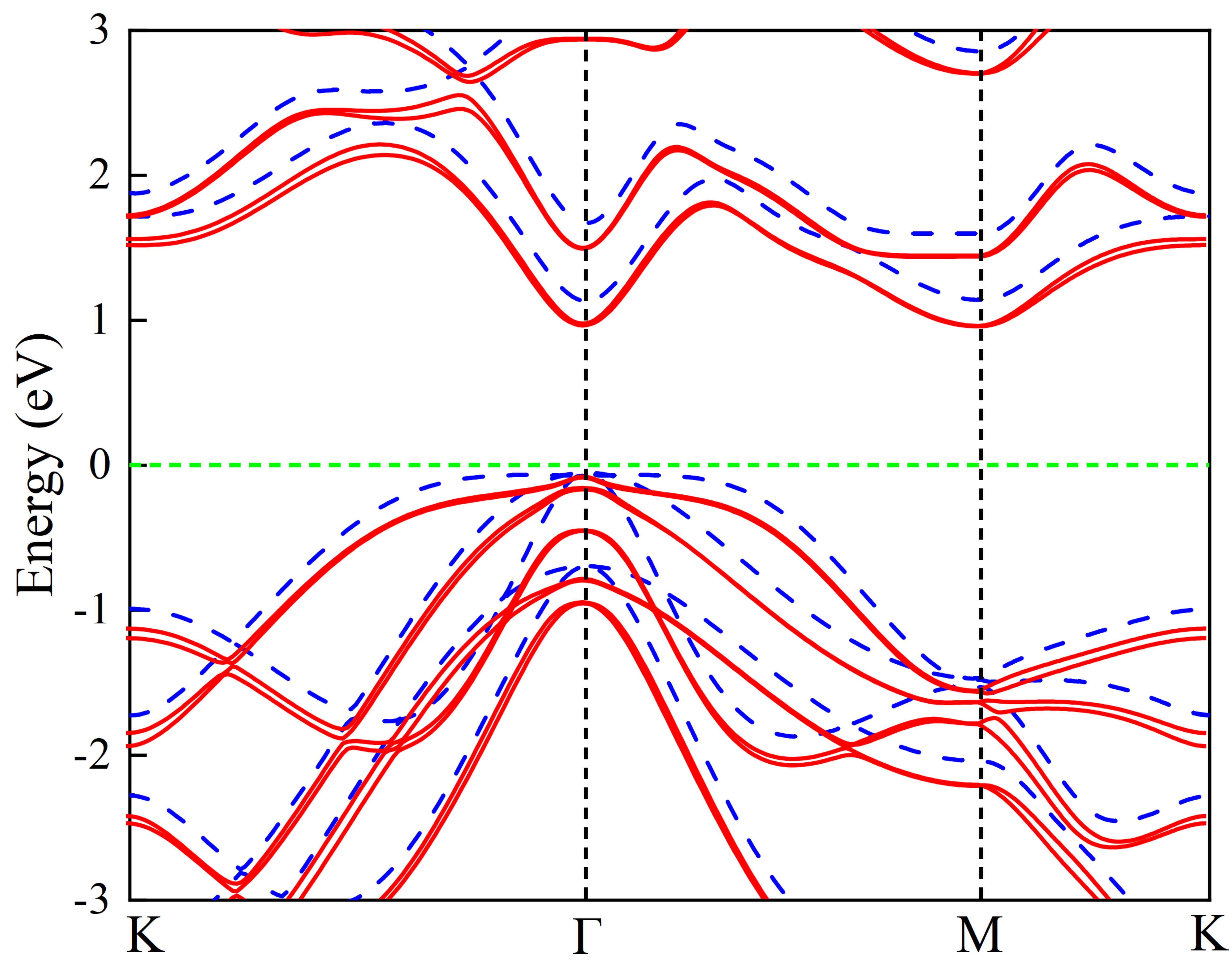}\hspace{0.015\linewidth}\includegraphics[width=0.475\linewidth,height=54mm,keepaspectratio]{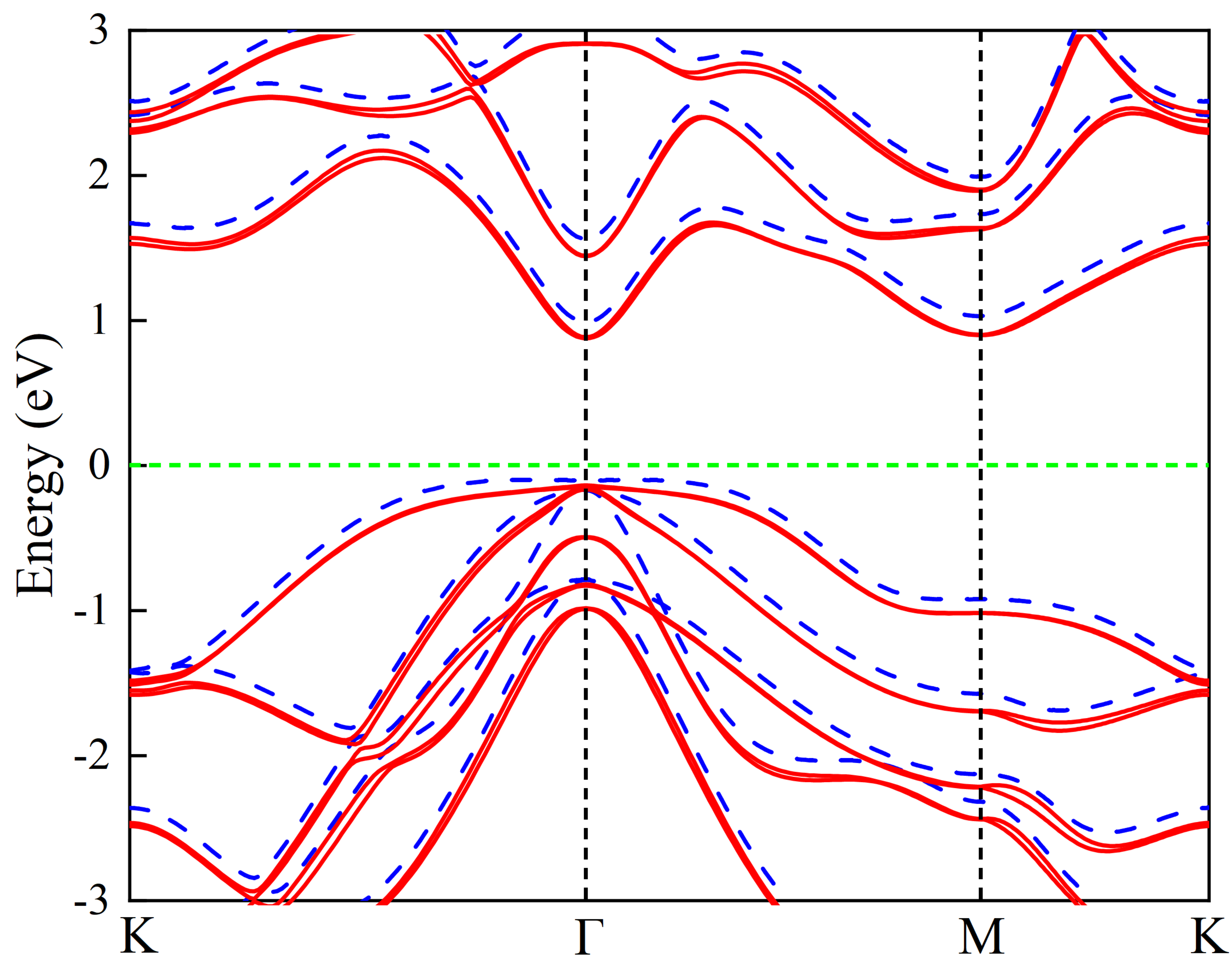}
\caption*{Figure S88. Electronic band structures of α-Sn\chemSub{2}PAs (left) and β-Sn\chemSub{2}PAs (right). Dashed blue and solid red lines denote PBE and PBE+SOC bands, respectively.}
\end{figure}

\vfill
\begin{figure}[H]
\centering
\includegraphics[width=0.475\linewidth,height=54mm,keepaspectratio]{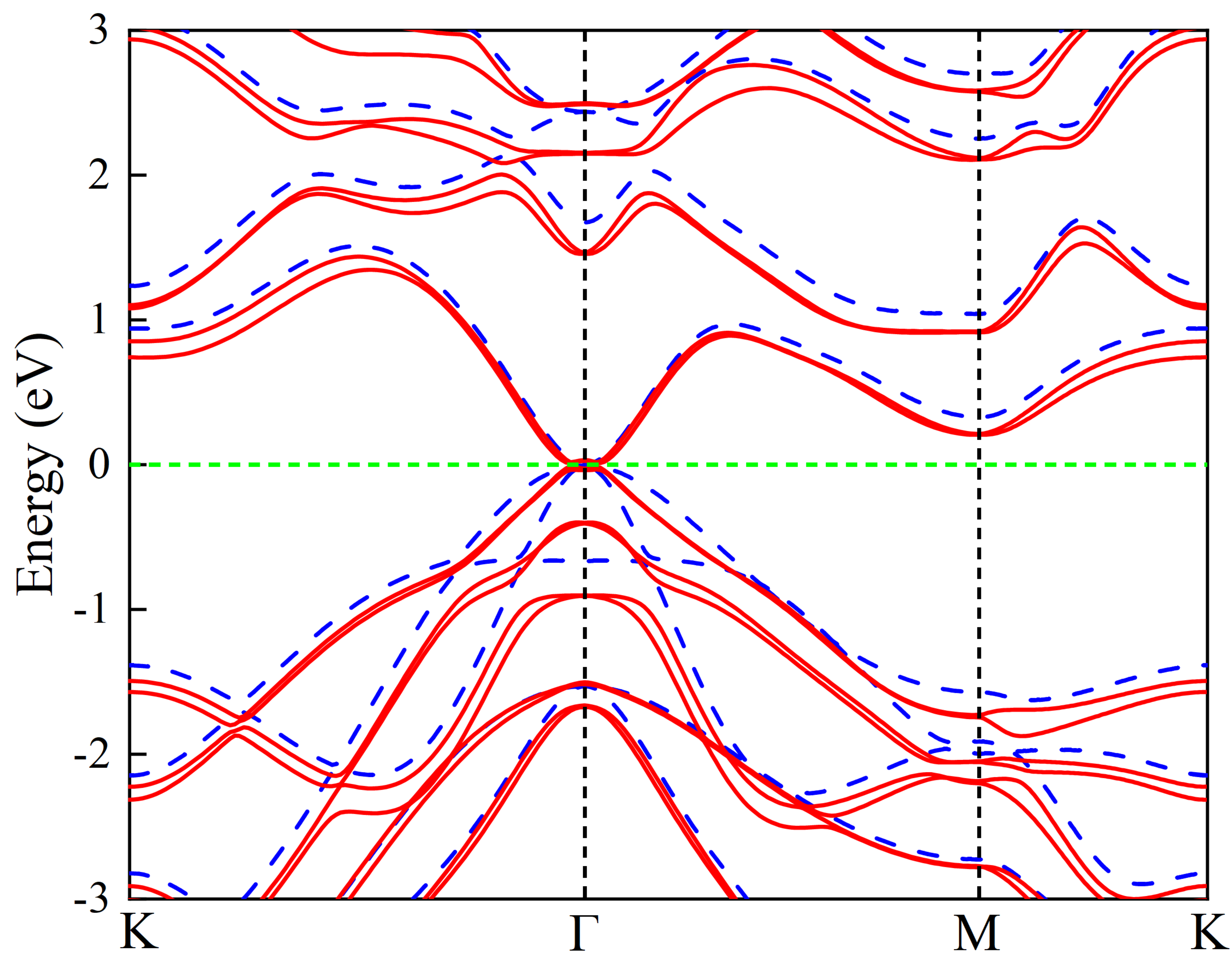}\hspace{0.015\linewidth}\includegraphics[width=0.475\linewidth,height=54mm,keepaspectratio]{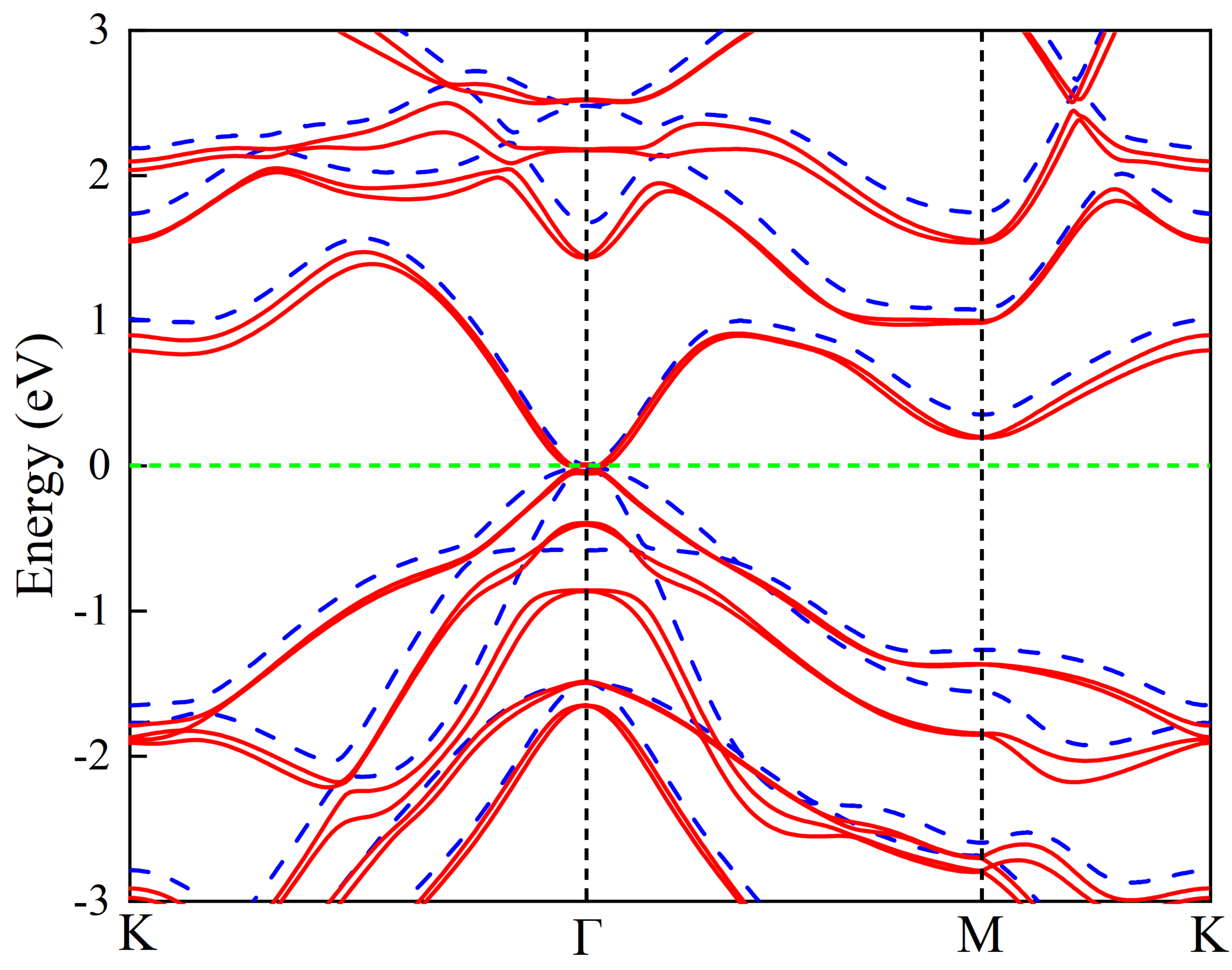}
\caption*{Figure S89. Electronic band structures of α-Sn\chemSub{2}PSb (left) and β-Sn\chemSub{2}PSb (right). Dashed blue and solid red lines denote PBE and PBE+SOC bands, respectively.}
\end{figure}

\clearpage
\begin{figure}[H]
\centering
\includegraphics[width=0.475\linewidth,height=54mm,keepaspectratio]{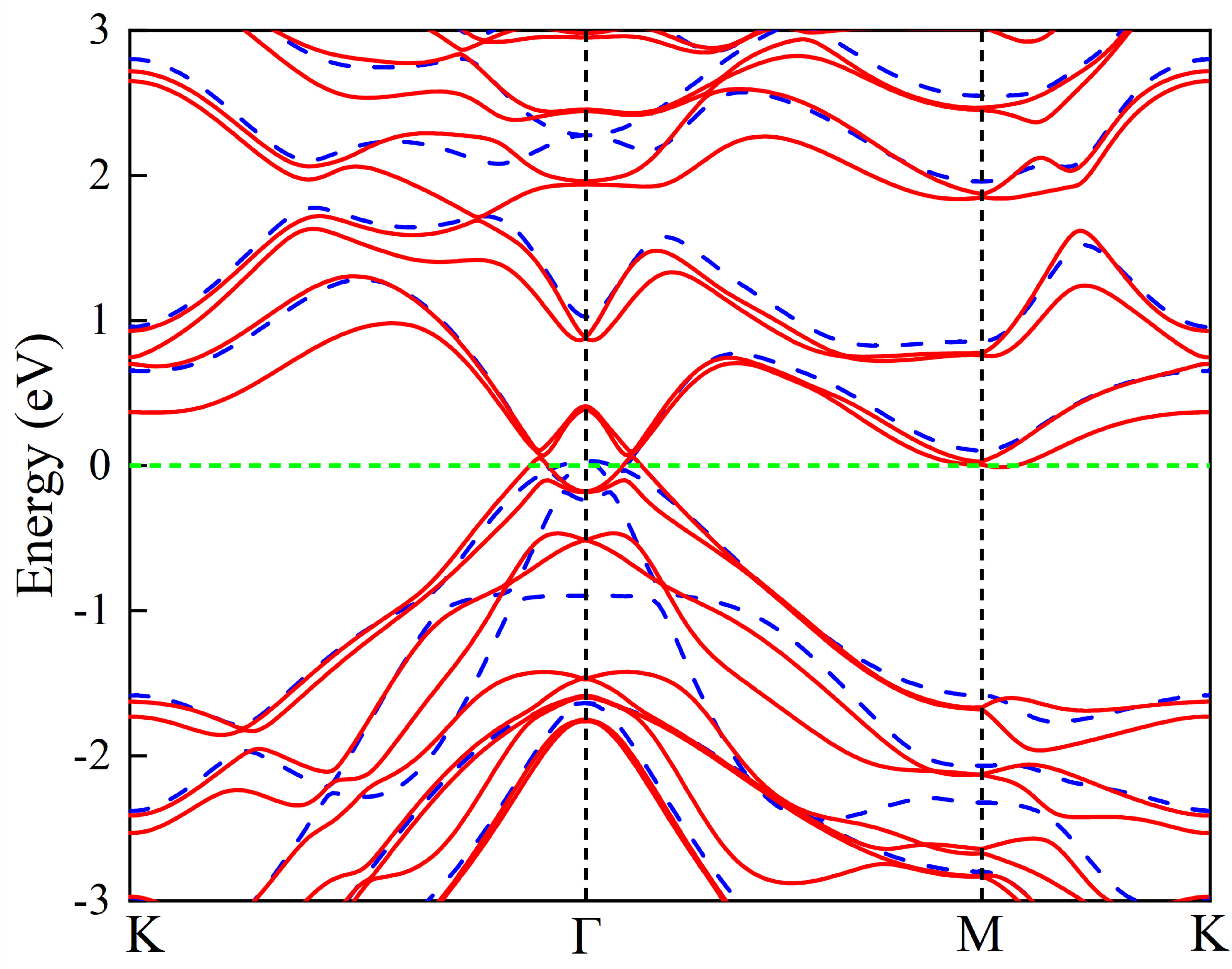}\hspace{0.015\linewidth}\includegraphics[width=0.475\linewidth,height=54mm,keepaspectratio]{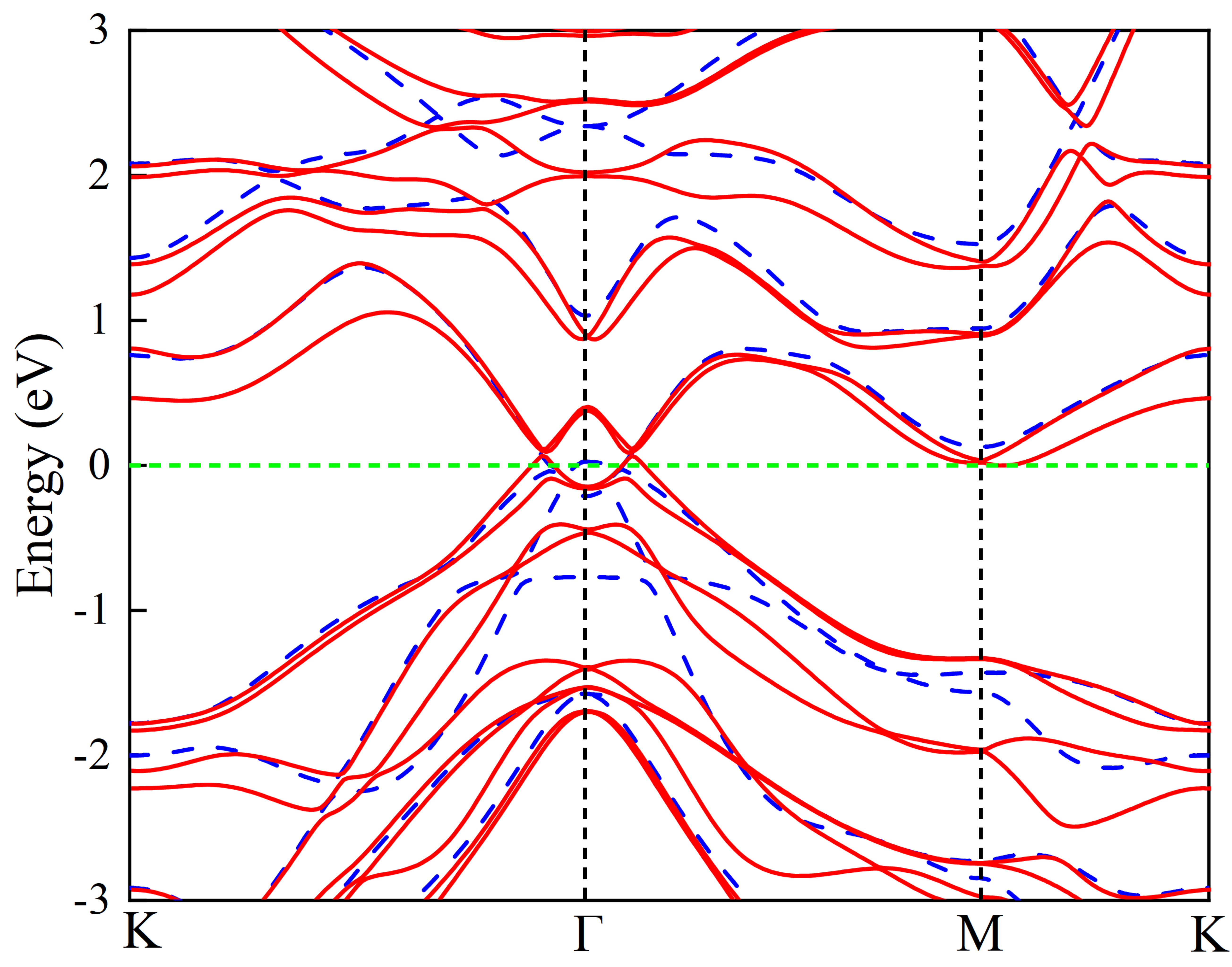}
\caption*{Figure S90. Electronic band structures of α-Sn\chemSub{2}PBi (left) and β-Sn\chemSub{2}PBi (right). Dashed blue and solid red lines denote PBE and PBE+SOC bands, respectively.}
\end{figure}

\vfill
\begin{figure}[H]
\centering
\includegraphics[width=0.475\linewidth,height=54mm,keepaspectratio]{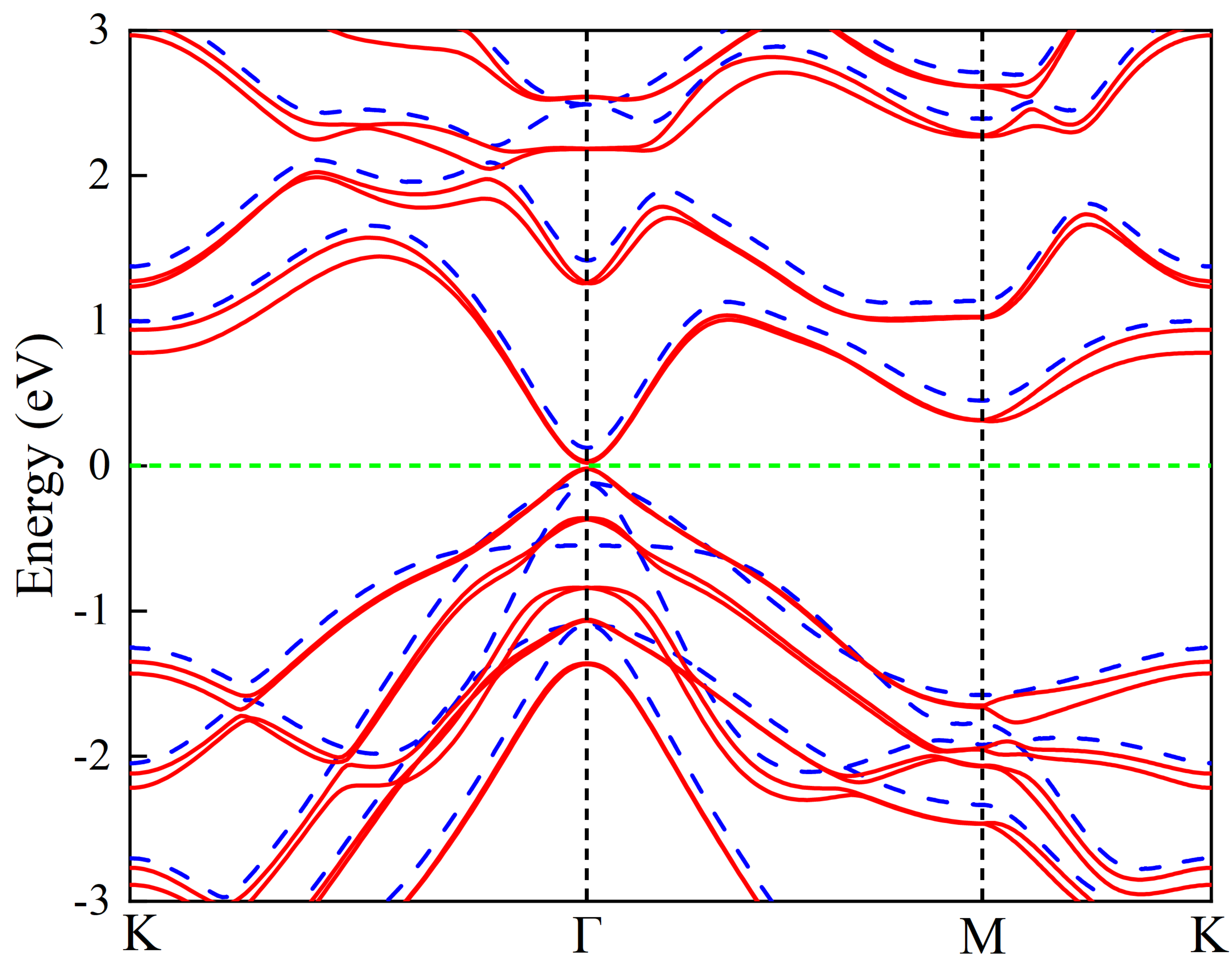}\hspace{0.015\linewidth}\includegraphics[width=0.475\linewidth,height=54mm,keepaspectratio]{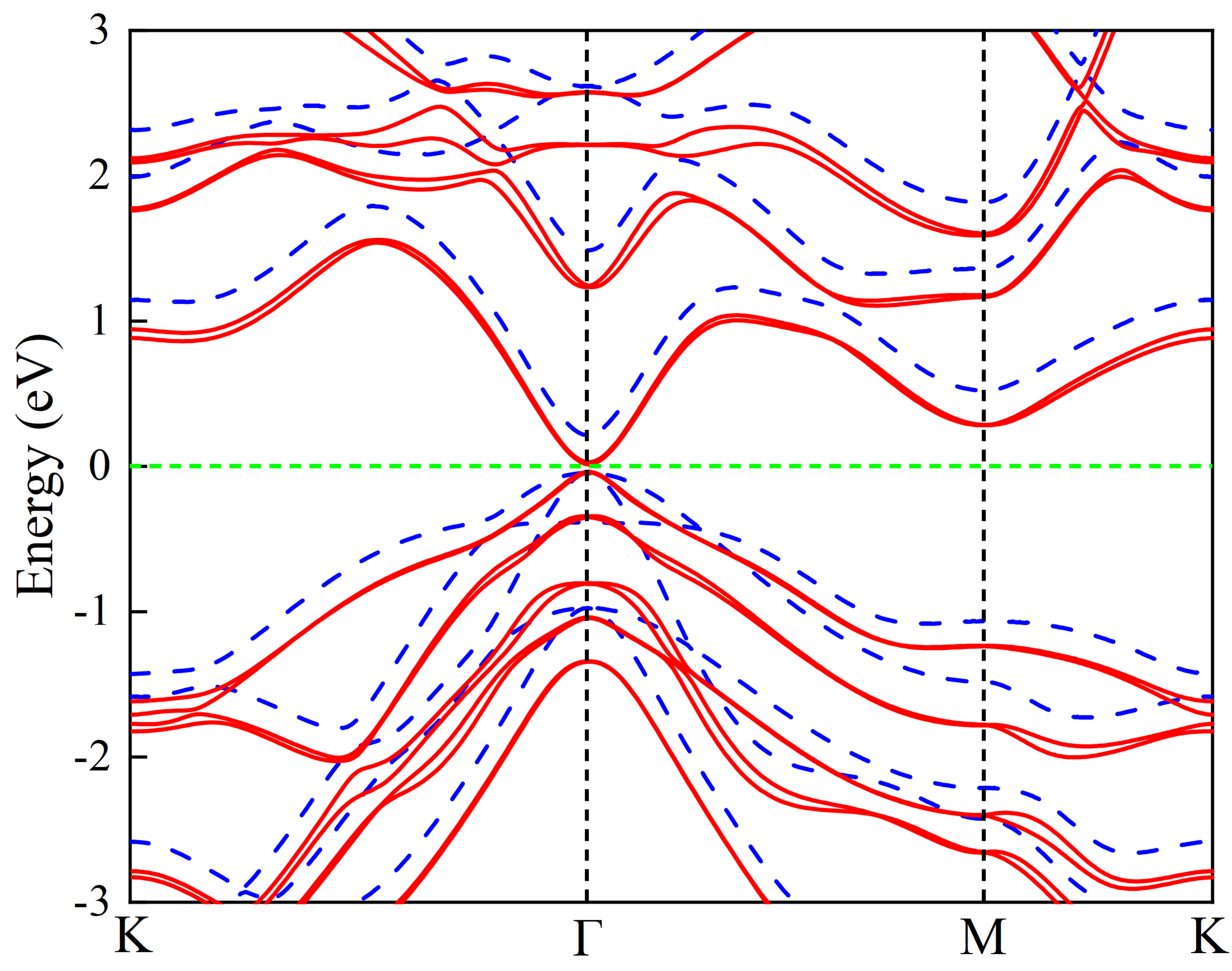}
\caption*{Figure S91. Electronic band structures of α-Sn\chemSub{2}AsSb (left) and β-Sn\chemSub{2}AsSb (right). Dashed blue and solid red lines denote PBE and PBE+SOC bands, respectively.}
\end{figure}

\vfill
\begin{figure}[H]
\centering
\includegraphics[width=0.475\linewidth,height=54mm,keepaspectratio]{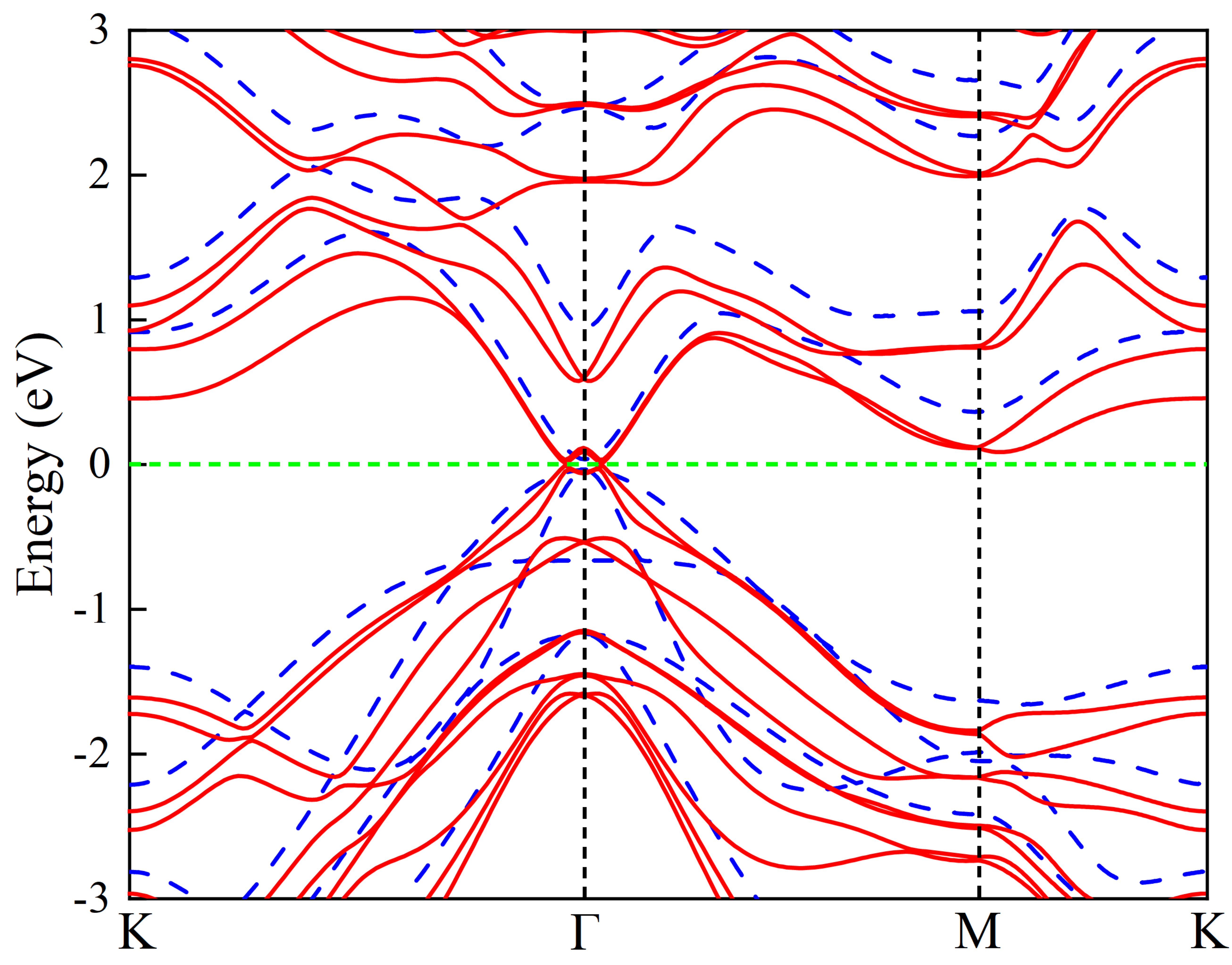}\hspace{0.015\linewidth}\includegraphics[width=0.475\linewidth,height=54mm,keepaspectratio]{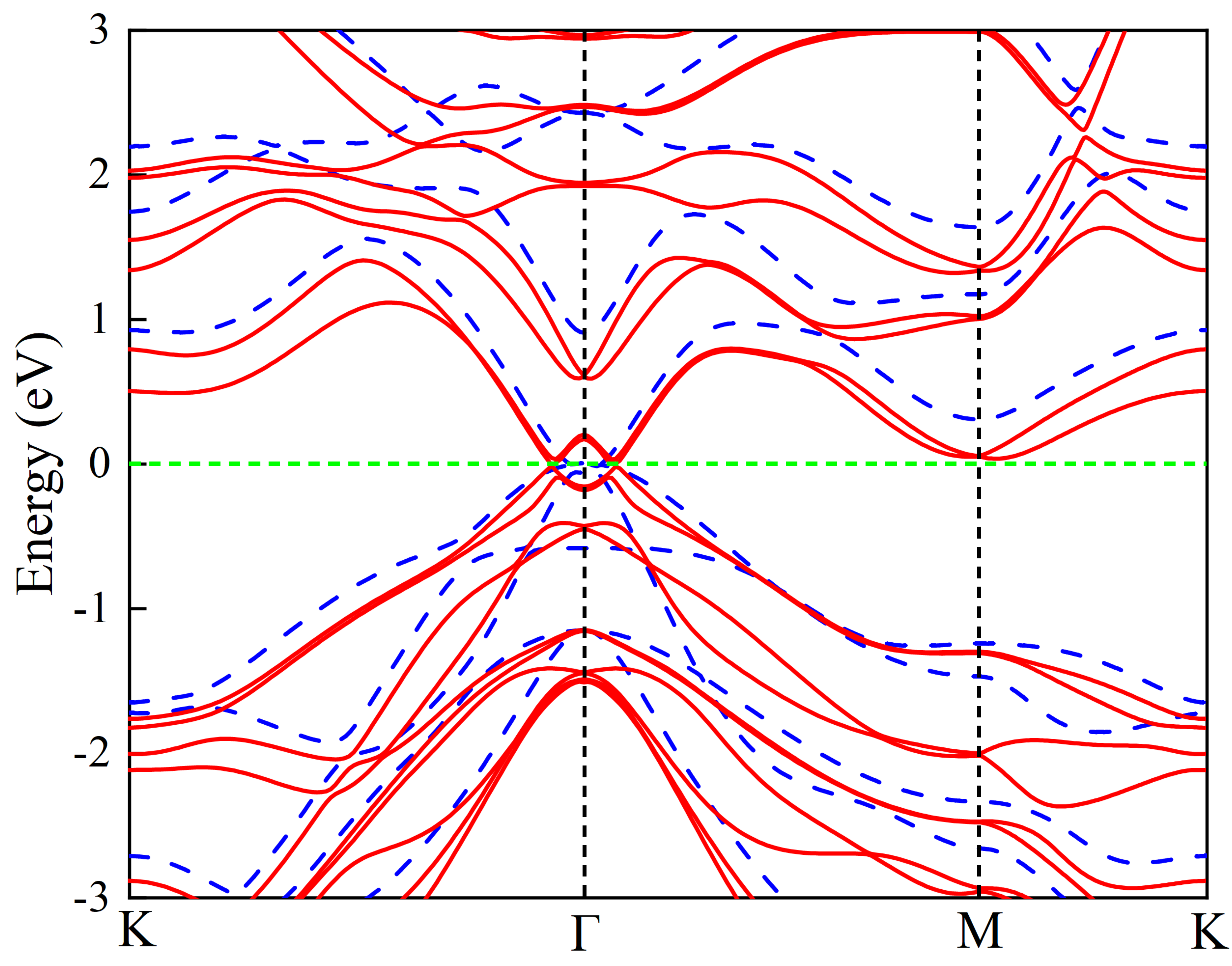}
\caption*{Figure S92. Electronic band structures of α-Sn\chemSub{2}AsBi (left) and β-Sn\chemSub{2}AsBi (right). Dashed blue and solid red lines denote PBE and PBE+SOC bands, respectively.}
\end{figure}

\clearpage
\begin{figure}[H]
\centering
\includegraphics[width=0.475\linewidth,height=54mm,keepaspectratio]{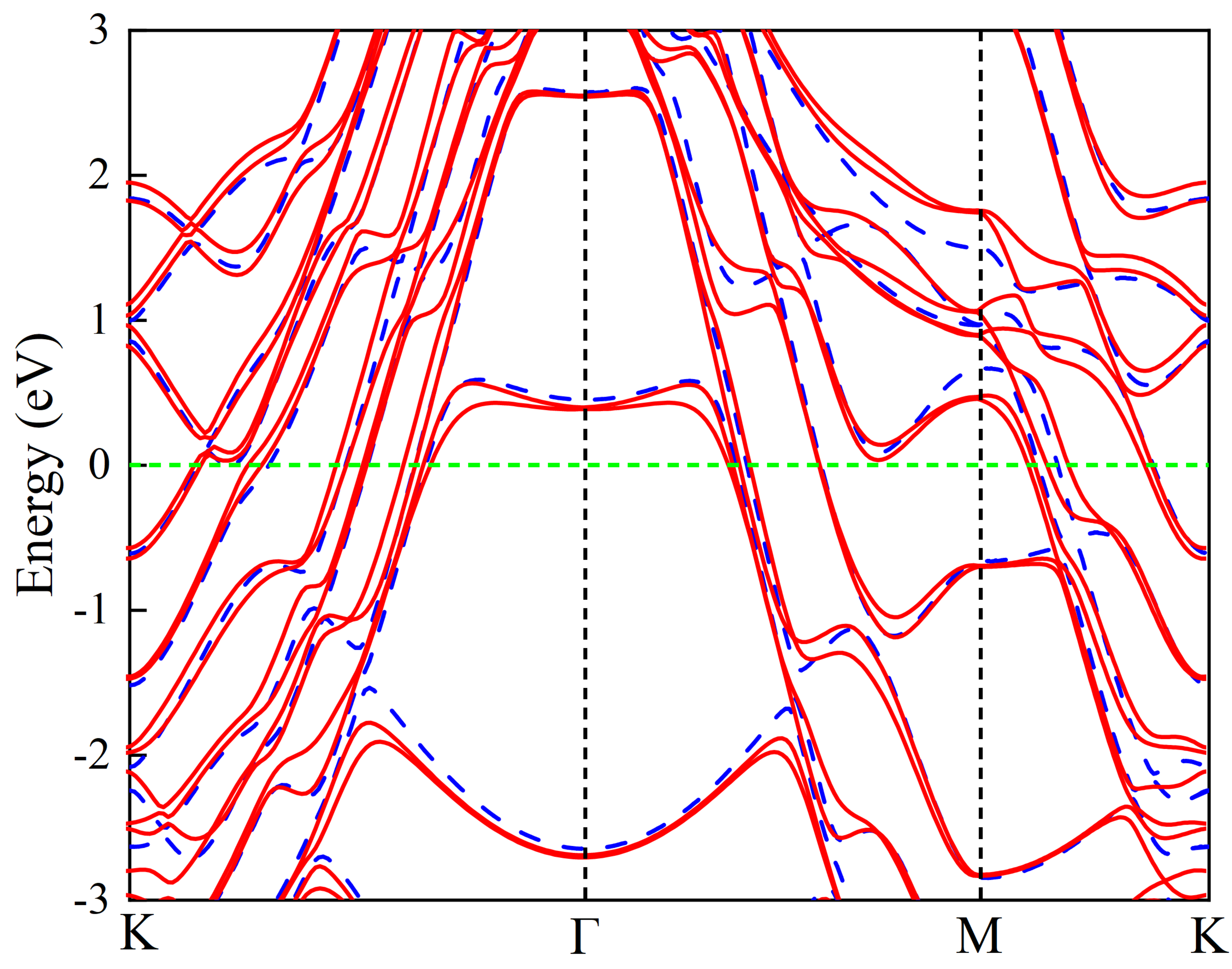}\hspace{0.015\linewidth}\includegraphics[width=0.475\linewidth,height=54mm,keepaspectratio]{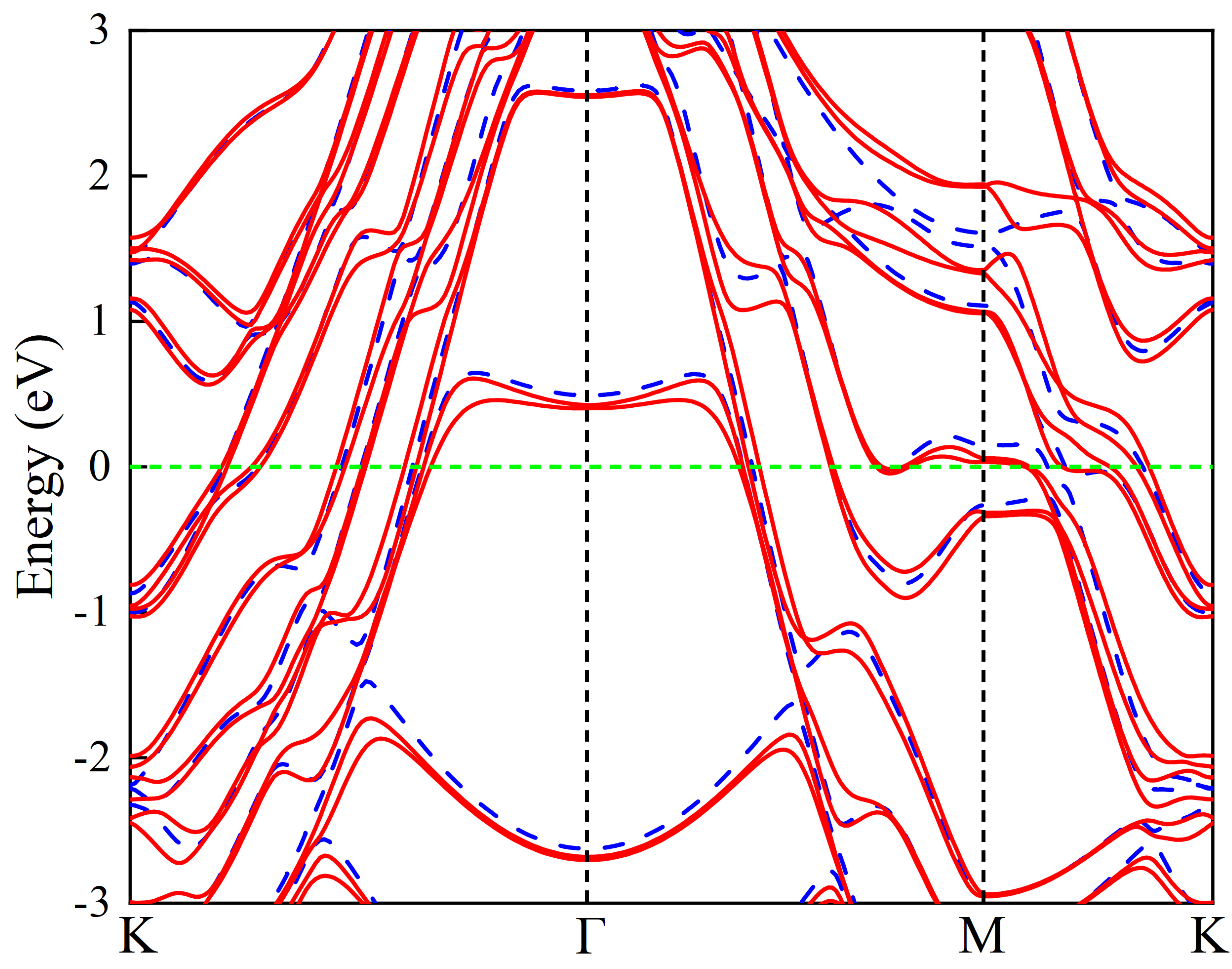}
\caption*{Figure S93. Electronic band structures of α-Sn\chemSub{2}SbBi (left) and β-Sn\chemSub{2}SbBi (right). Dashed blue and solid red lines denote PBE and PBE+SOC bands, respectively.}
\end{figure}

\vfill
\begin{figure}[H]
\centering
\includegraphics[width=0.475\linewidth,height=54mm,keepaspectratio]{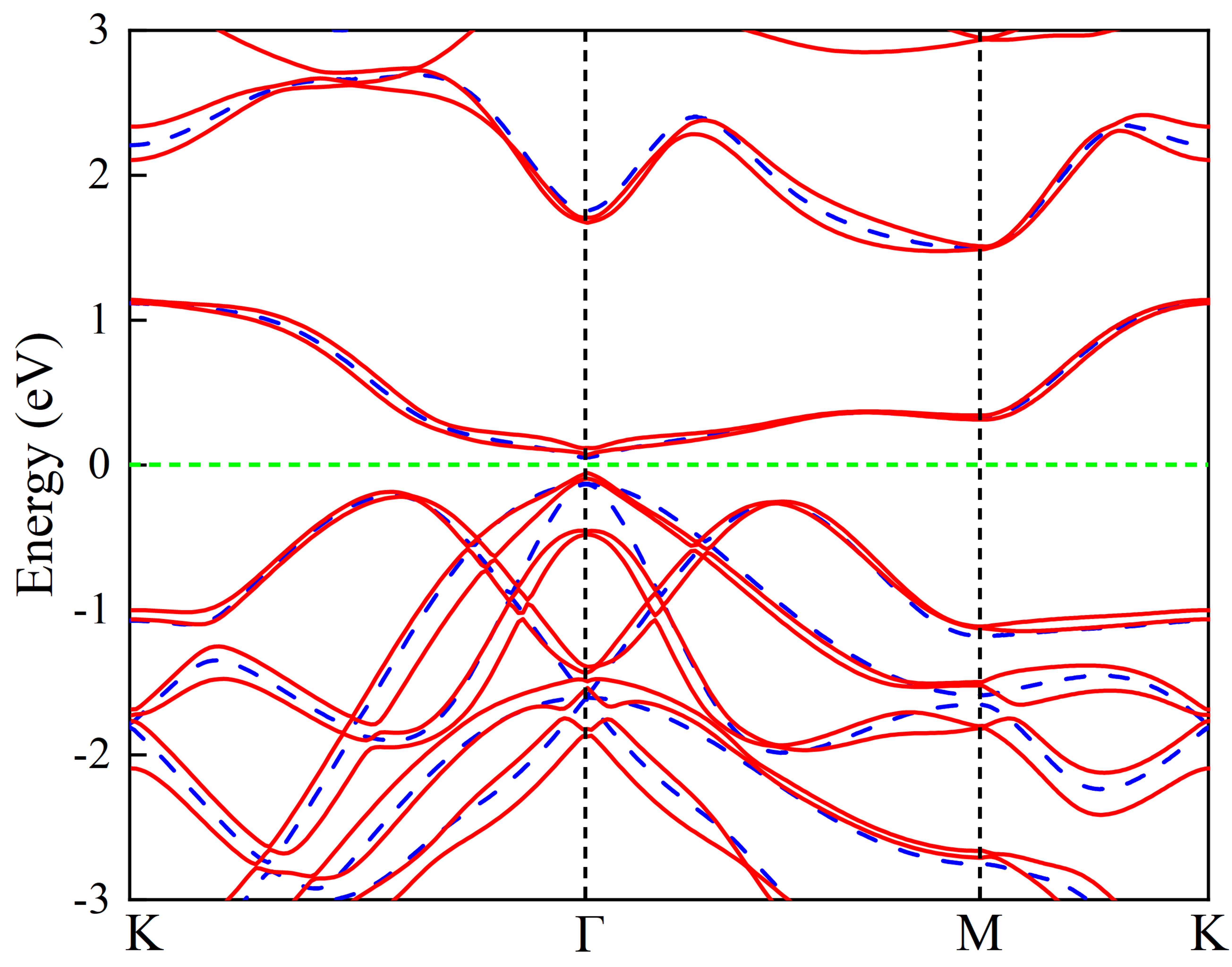}\hspace{0.015\linewidth}\includegraphics[width=0.475\linewidth,height=54mm,keepaspectratio]{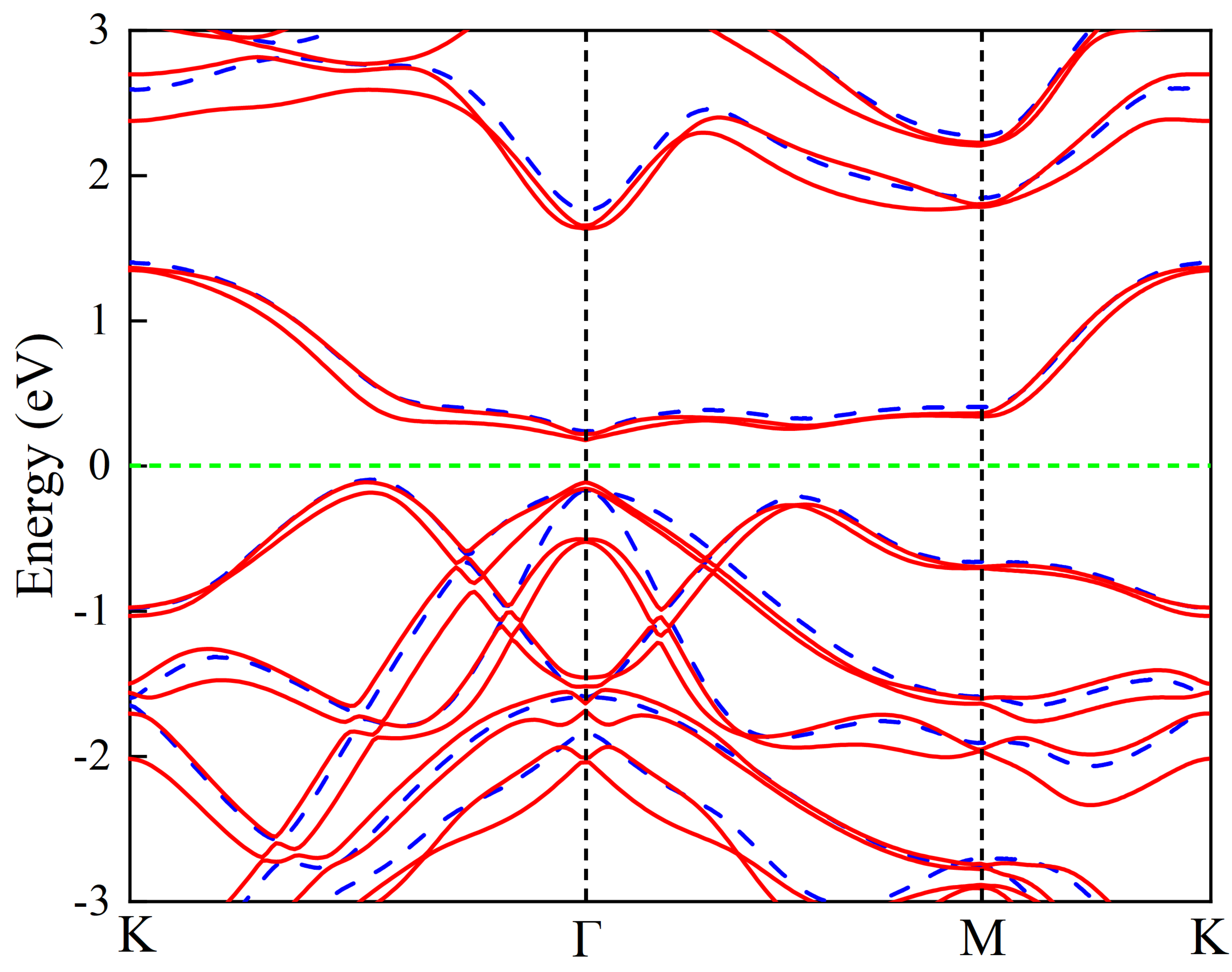}
\caption*{Figure S94. Electronic band structures of α-Pb\chemSub{2}NP (left) and β-Pb\chemSub{2}NP (right). Dashed blue and solid red lines denote PBE and PBE+SOC bands, respectively.}
\end{figure}

\vfill
\begin{figure}[H]
\centering
\includegraphics[width=0.475\linewidth,height=54mm,keepaspectratio]{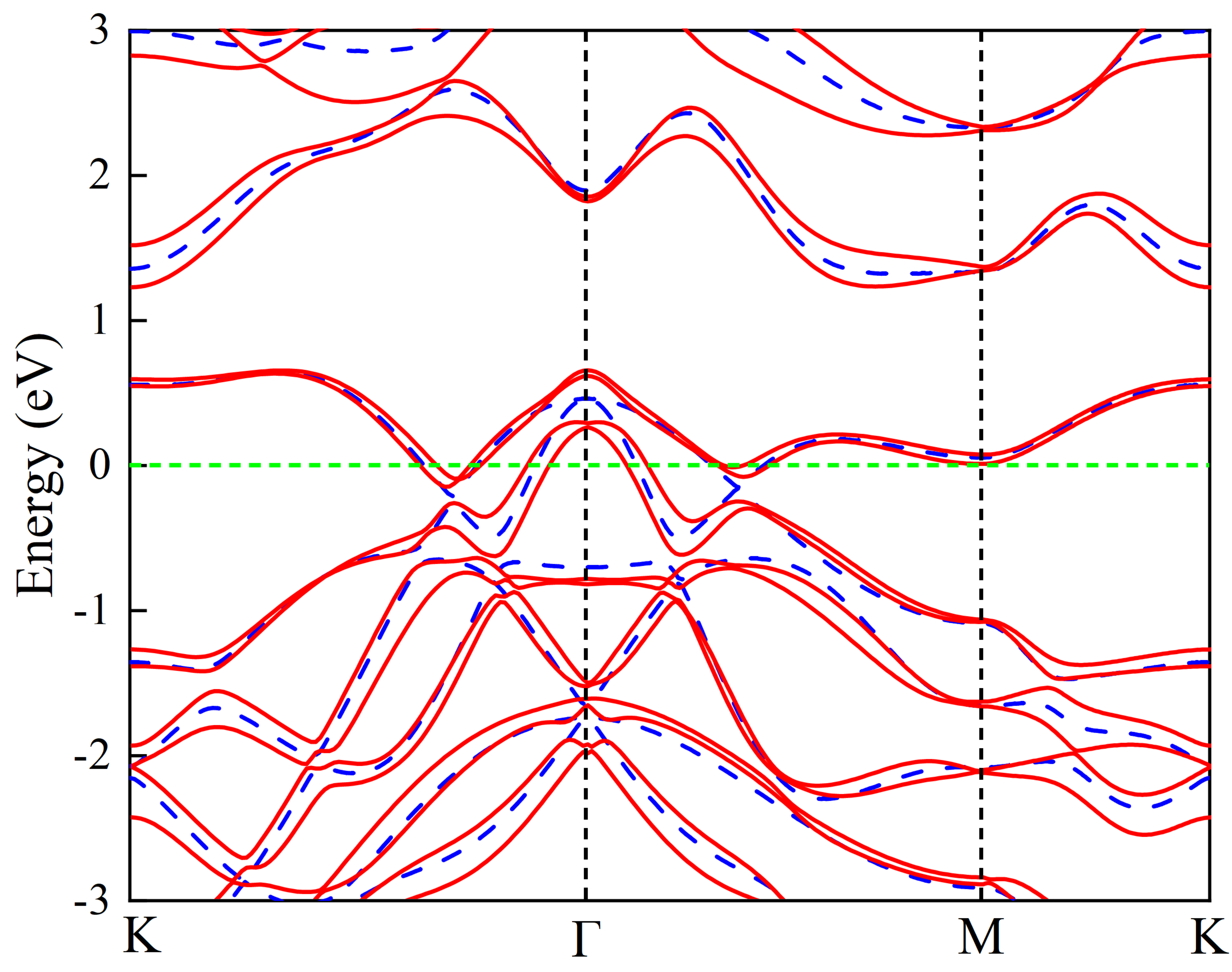}\hspace{0.015\linewidth}\includegraphics[width=0.475\linewidth,height=54mm,keepaspectratio]{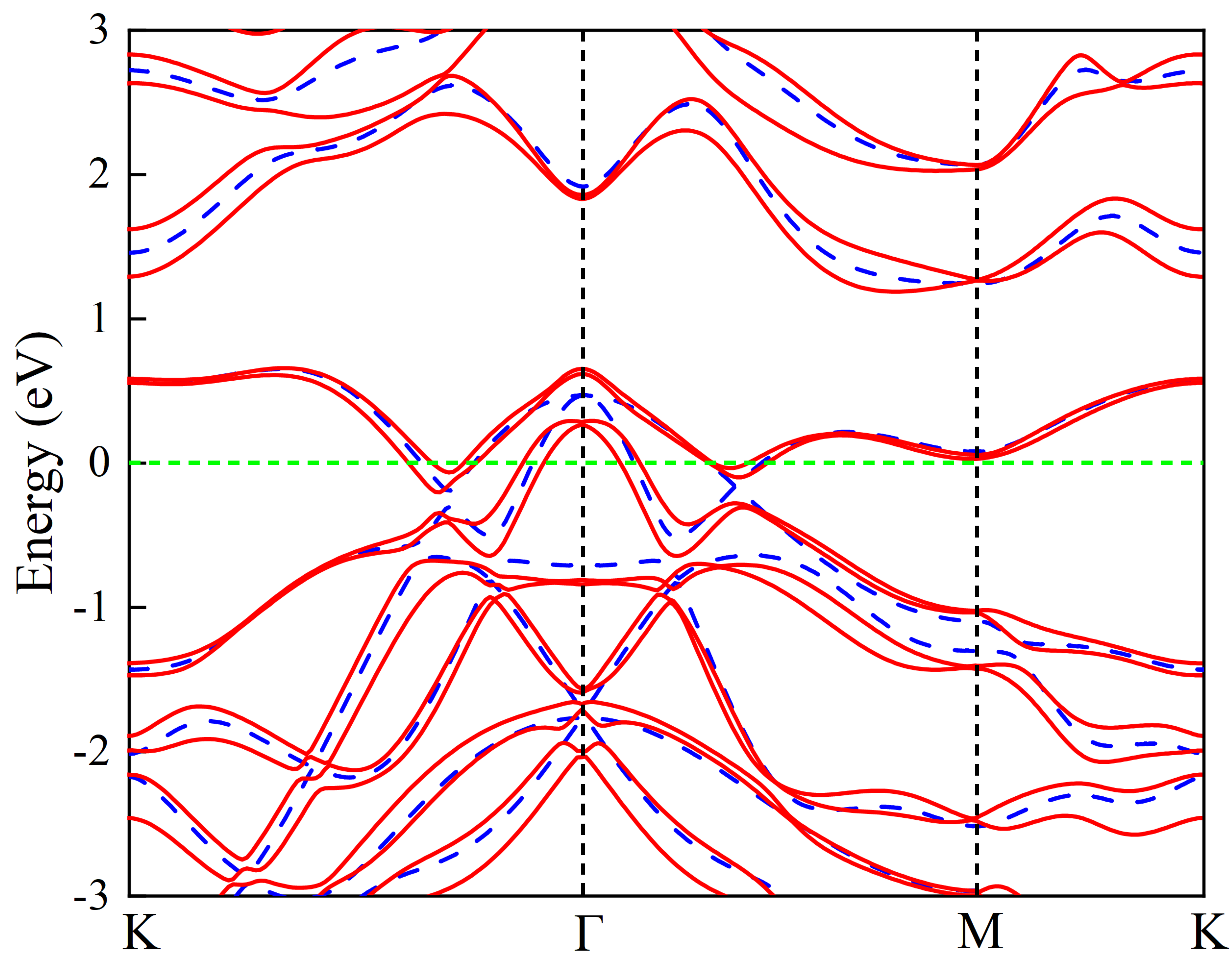}
\caption*{Figure S95. Electronic band structures of α-Pb\chemSub{2}NAs (left) and β-Pb\chemSub{2}NAs (right). Dashed blue and solid red lines denote PBE and PBE+SOC bands, respectively.}
\end{figure}

\clearpage
\begin{figure}[H]
\centering
\includegraphics[width=0.475\linewidth,height=41mm,keepaspectratio]{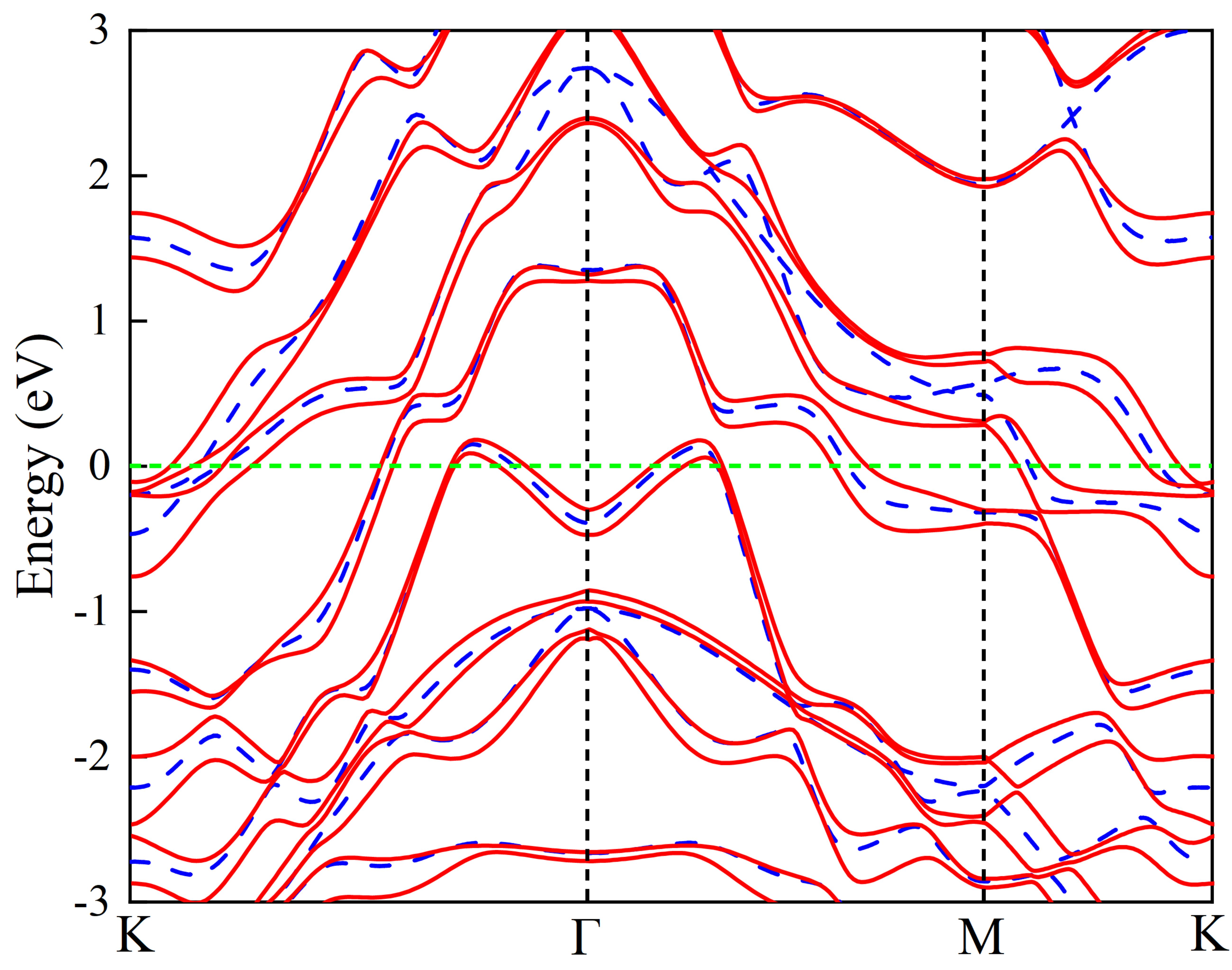}\hspace{0.015\linewidth}\includegraphics[width=0.475\linewidth,height=41mm,keepaspectratio]{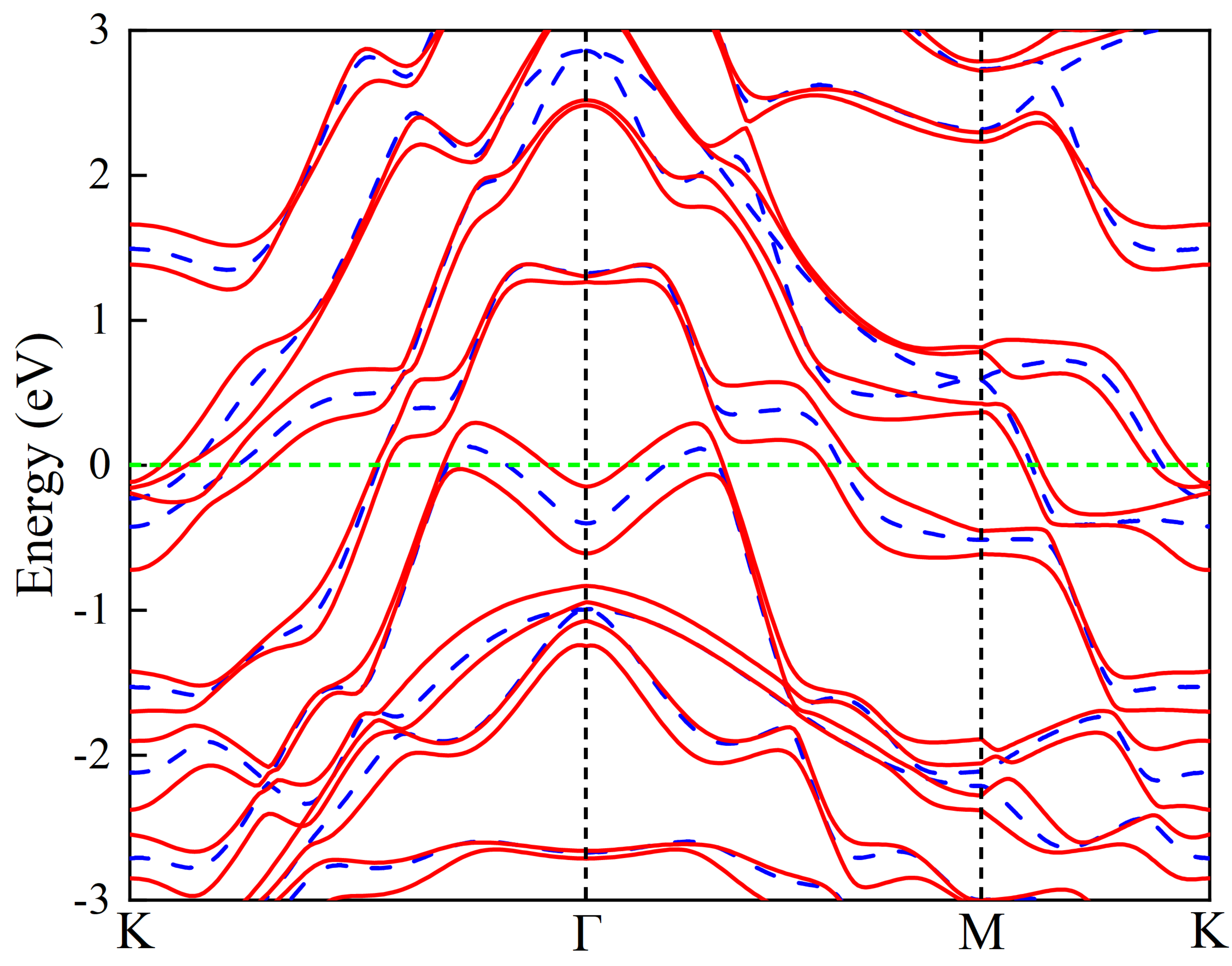}
\caption*{Figure S96. Electronic band structures of α-Pb\chemSub{2}NSb (left) and β-Pb\chemSub{2}NSb (right). Dashed blue and solid red lines denote PBE and PBE+SOC bands, respectively.}
\end{figure}

\vfill
\begin{figure}[H]
\centering
\includegraphics[width=0.475\linewidth,height=41mm,keepaspectratio]{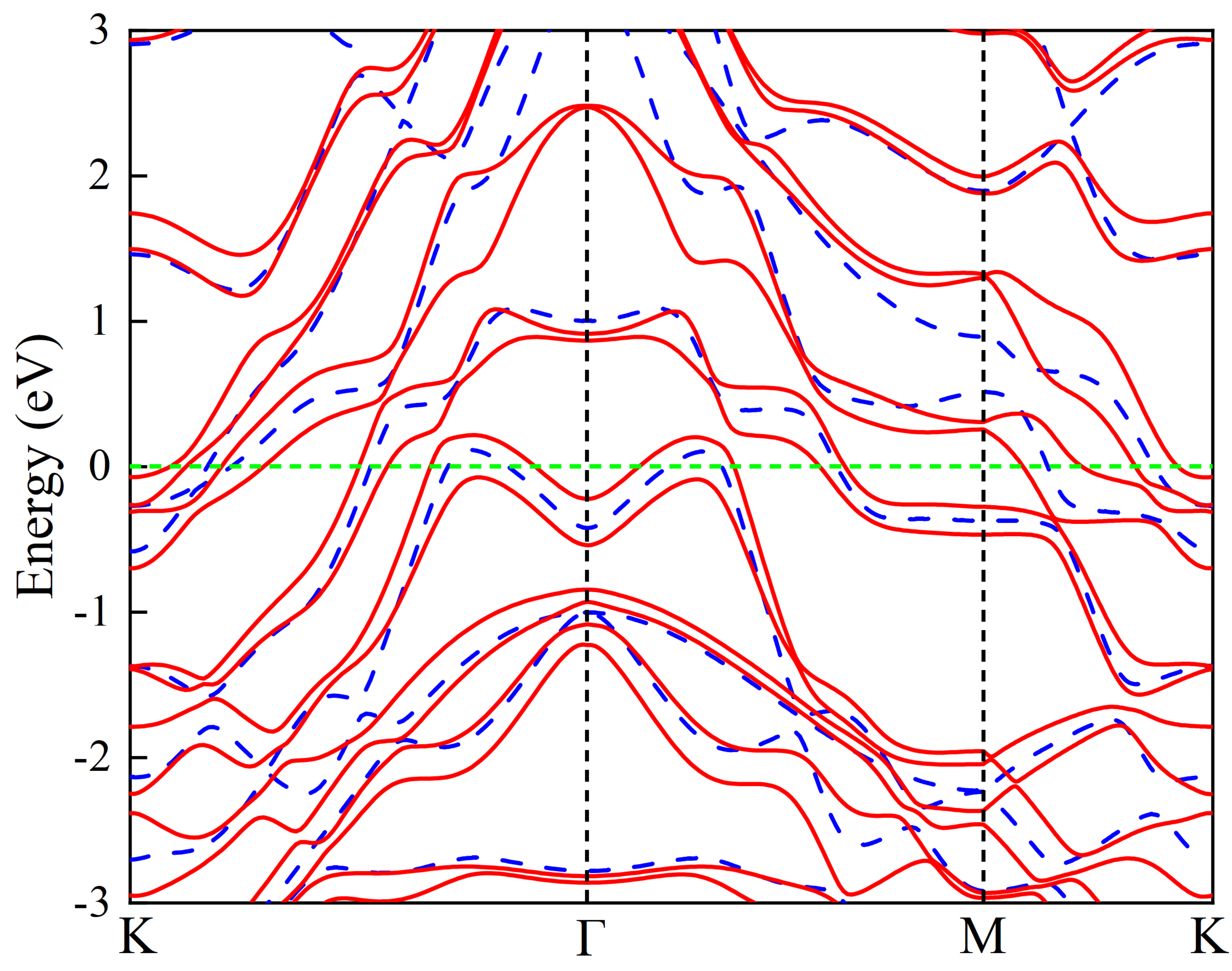}\hspace{0.015\linewidth}\includegraphics[width=0.475\linewidth,height=41mm,keepaspectratio]{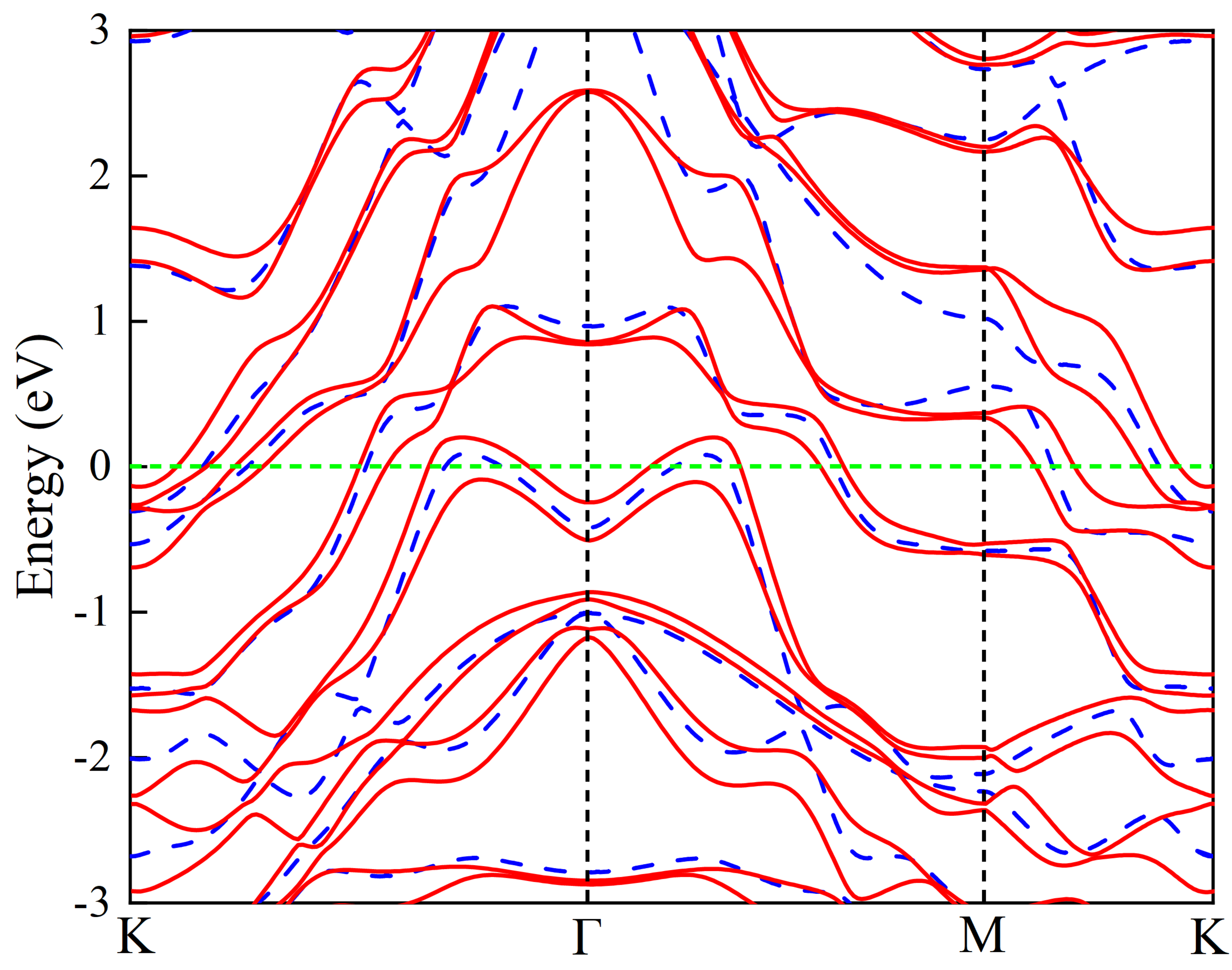}
\caption*{Figure S97. Electronic band structures of α-Pb\chemSub{2}NBi (left) and β-Pb\chemSub{2}NBi (right). Dashed blue and solid red lines denote PBE and PBE+SOC bands, respectively.}
\end{figure}

\vfill
\begin{figure}[H]
\centering
\includegraphics[width=0.475\linewidth,height=41mm,keepaspectratio]{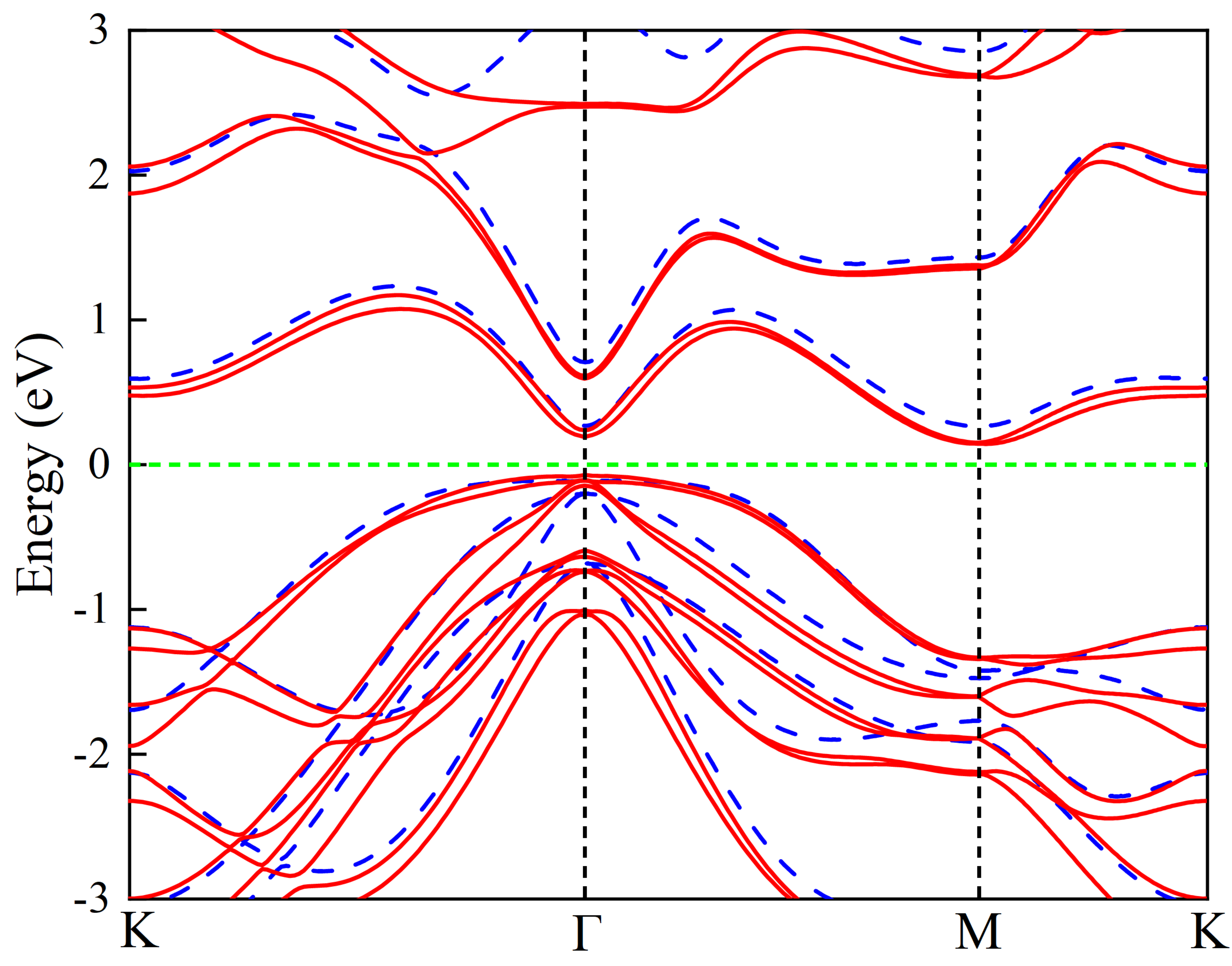}\hspace{0.015\linewidth}\includegraphics[width=0.475\linewidth,height=41mm,keepaspectratio]{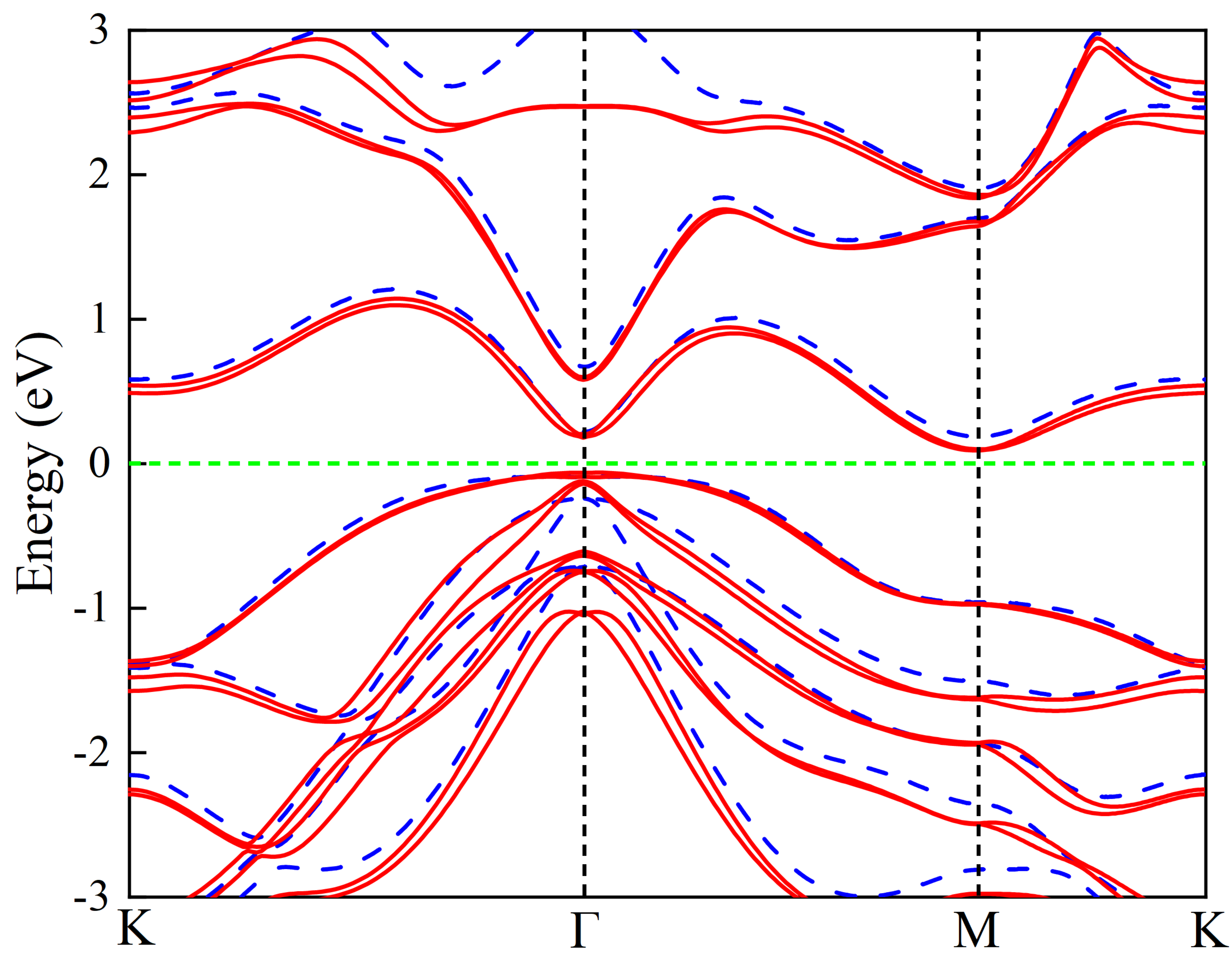}
\caption*{Figure S98. Electronic band structures of α-Pb\chemSub{2}PAs (left) and β-Pb\chemSub{2}PAs (right). Dashed blue and solid red lines denote PBE and PBE+SOC bands, respectively.}
\end{figure}

\vfill
\begin{figure}[H]
\centering
\includegraphics[width=0.475\linewidth,height=41mm,keepaspectratio]{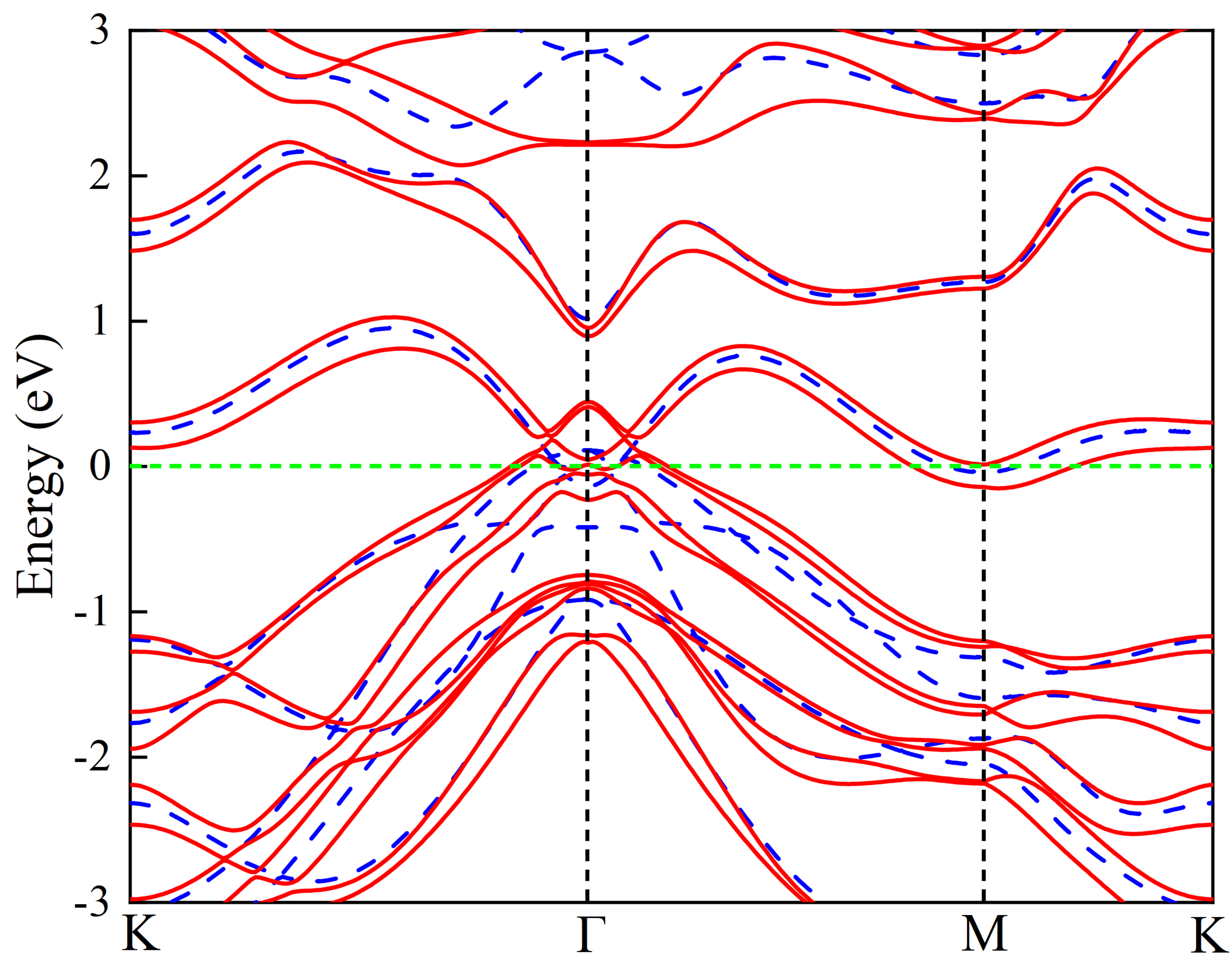}\hspace{0.015\linewidth}\includegraphics[width=0.475\linewidth,height=41mm,keepaspectratio]{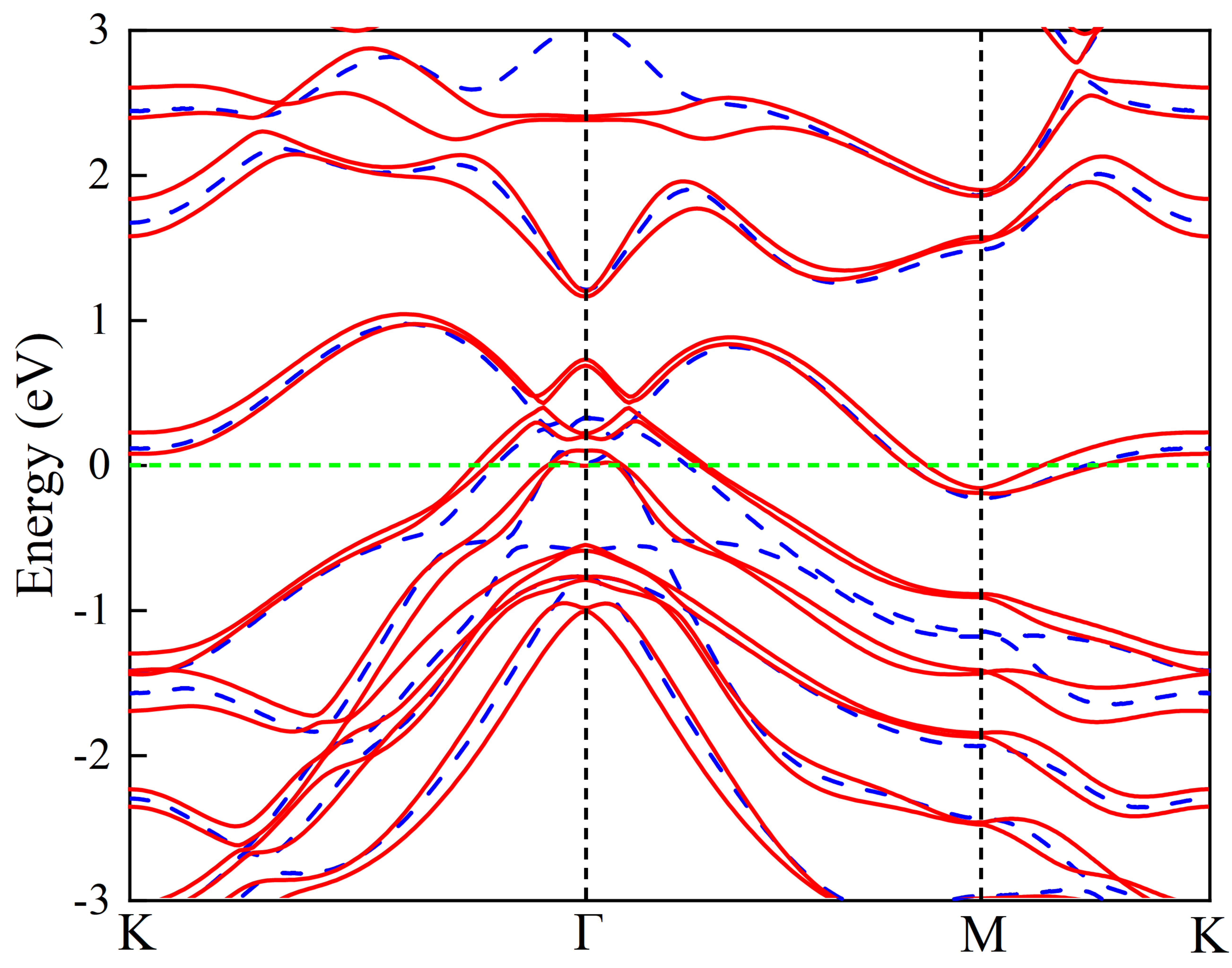}
\caption*{Figure S99. Electronic band structures of α-Pb\chemSub{2}PSb (left) and β-Pb\chemSub{2}PSb (right). Dashed blue and solid red lines denote PBE and PBE+SOC bands, respectively.}
\end{figure}

\clearpage
\begin{figure}[H]
\centering
\includegraphics[width=0.475\linewidth,height=41mm,keepaspectratio]{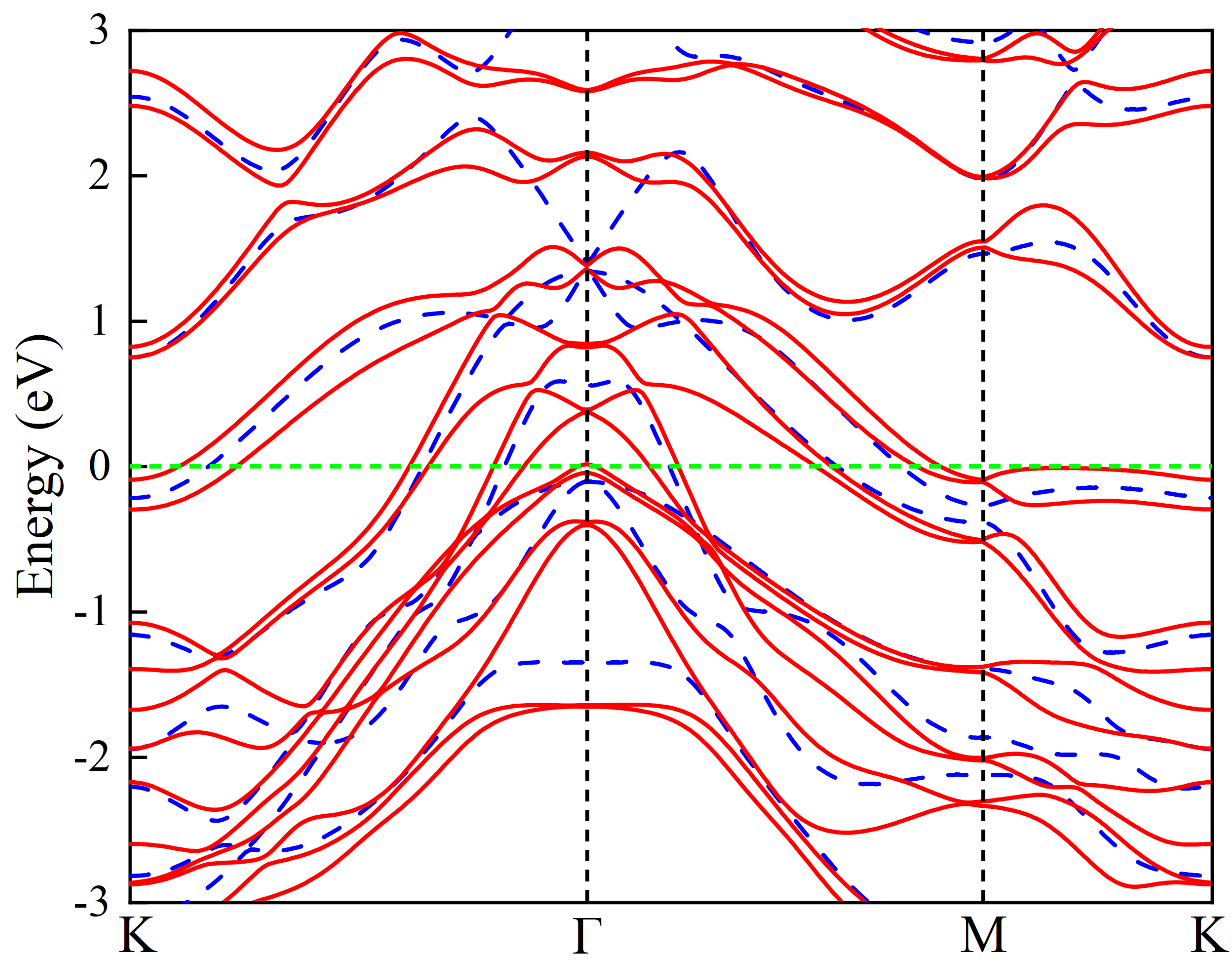}\hspace{0.015\linewidth}\includegraphics[width=0.475\linewidth,height=41mm,keepaspectratio]{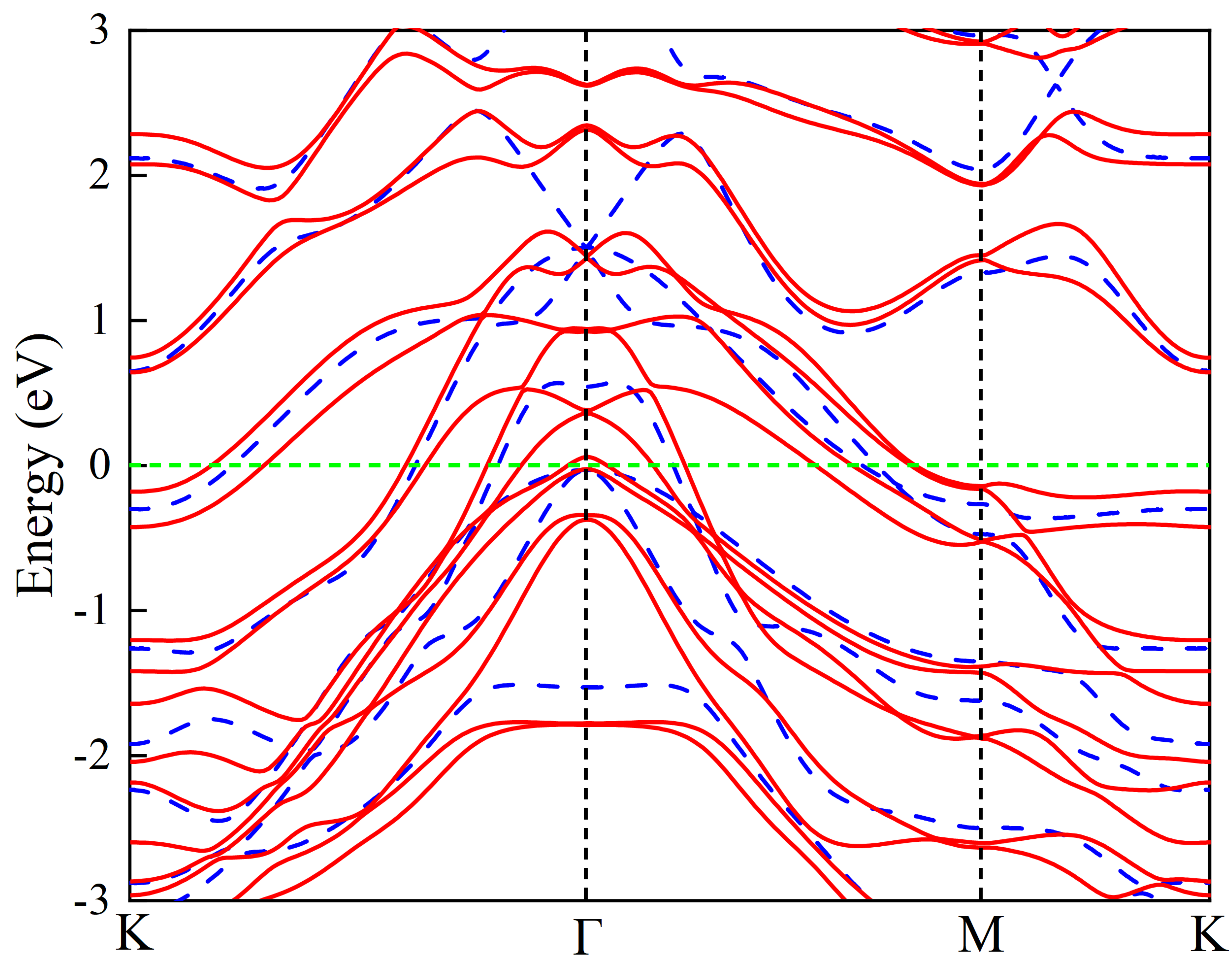}
\caption*{Figure S100. Electronic band structures of α-Pb\chemSub{2}PBi (left) and β-Pb\chemSub{2}PBi (right). Dashed blue and solid red lines denote PBE and PBE+SOC bands, respectively.}
\end{figure}

\vfill
\begin{figure}[H]
\centering
\includegraphics[width=0.475\linewidth,height=41mm,keepaspectratio]{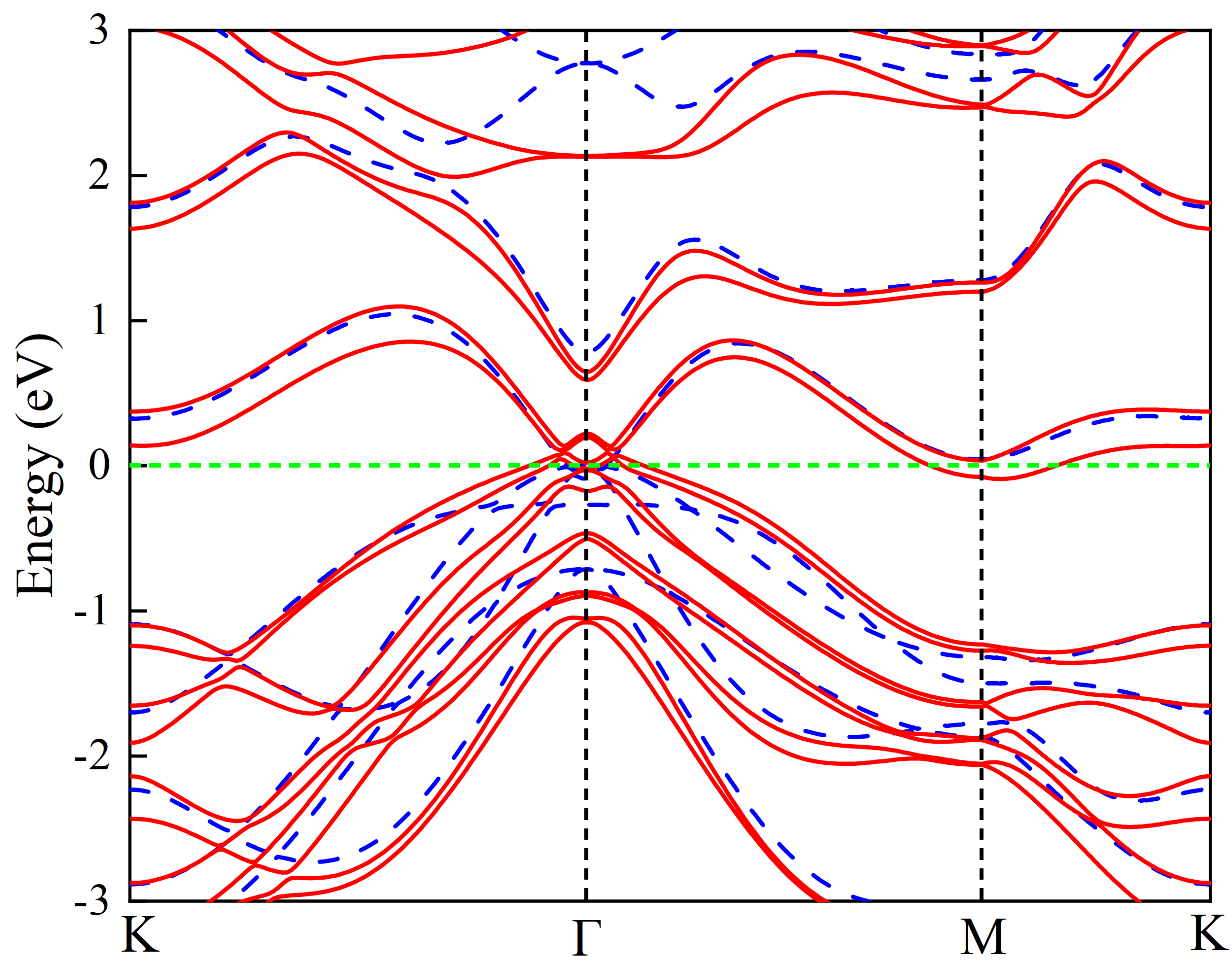}\hspace{0.015\linewidth}\includegraphics[width=0.475\linewidth,height=41mm,keepaspectratio]{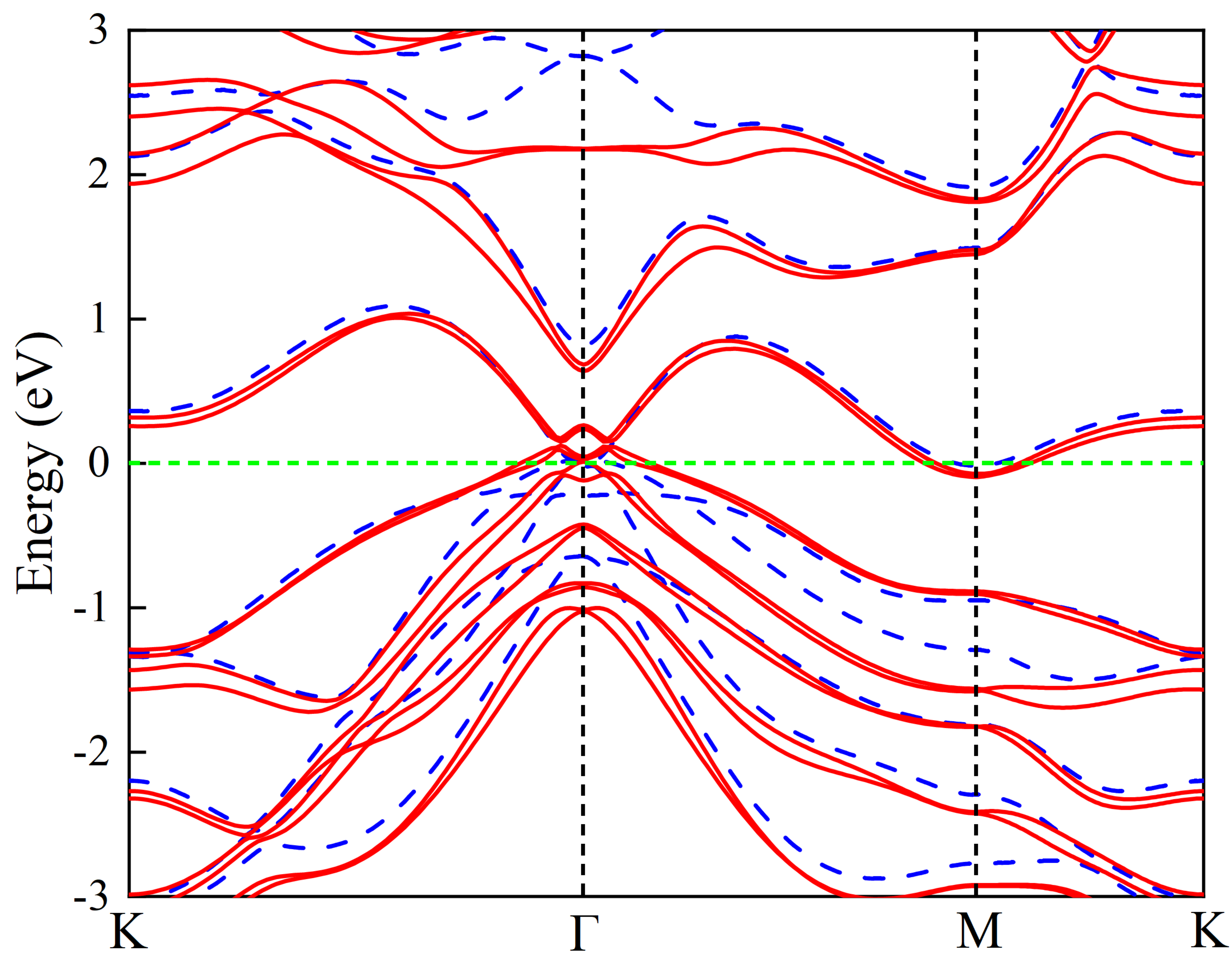}
\caption*{Figure S101. Electronic band structures of α-Pb\chemSub{2}AsSb (left) and β-Pb\chemSub{2}AsSb (right). Dashed blue and solid red lines denote PBE and PBE+SOC bands, respectively.}
\end{figure}

\vfill
\begin{figure}[H]
\centering
\includegraphics[width=0.475\linewidth,height=41mm,keepaspectratio]{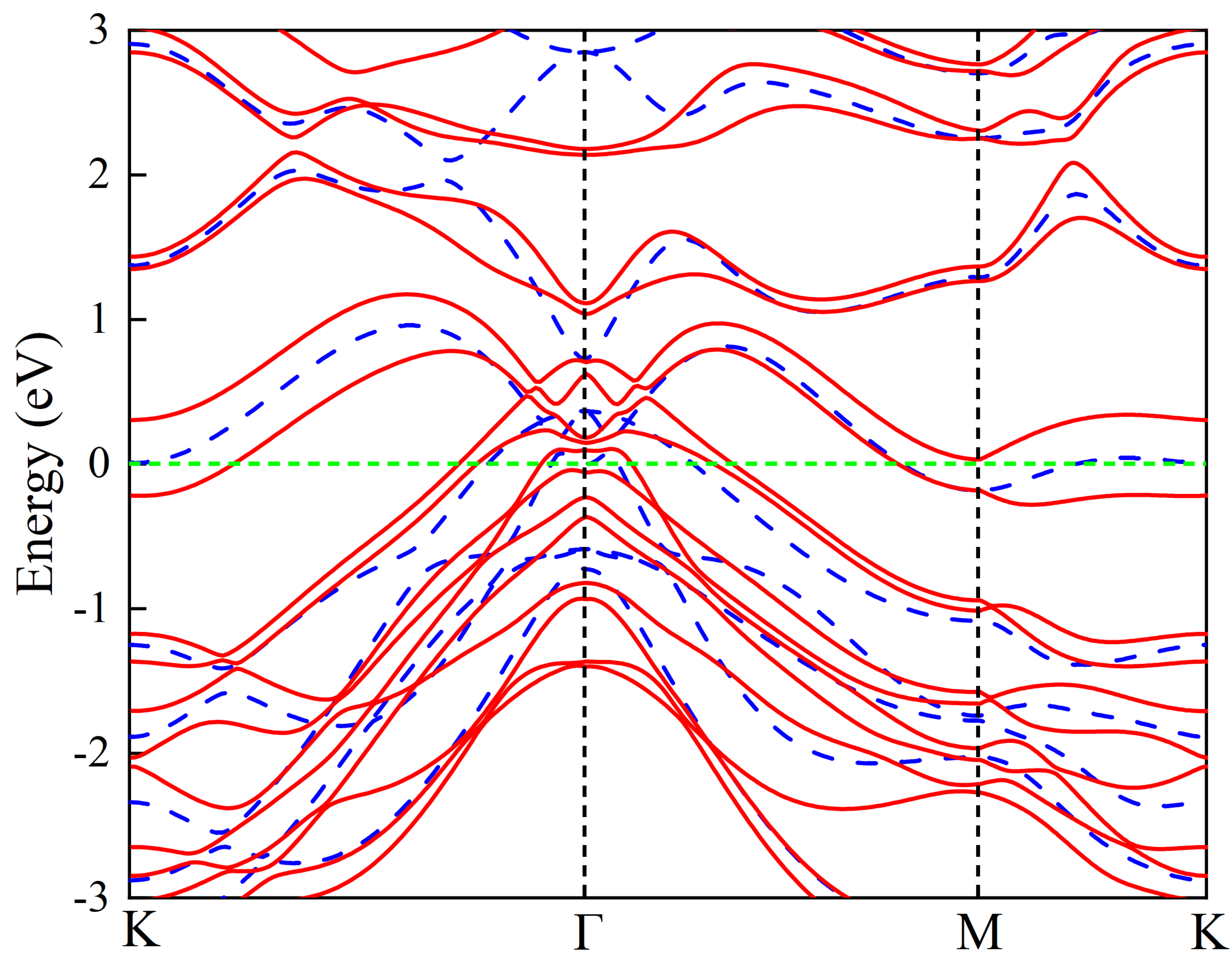}\hspace{0.015\linewidth}\includegraphics[width=0.475\linewidth,height=41mm,keepaspectratio]{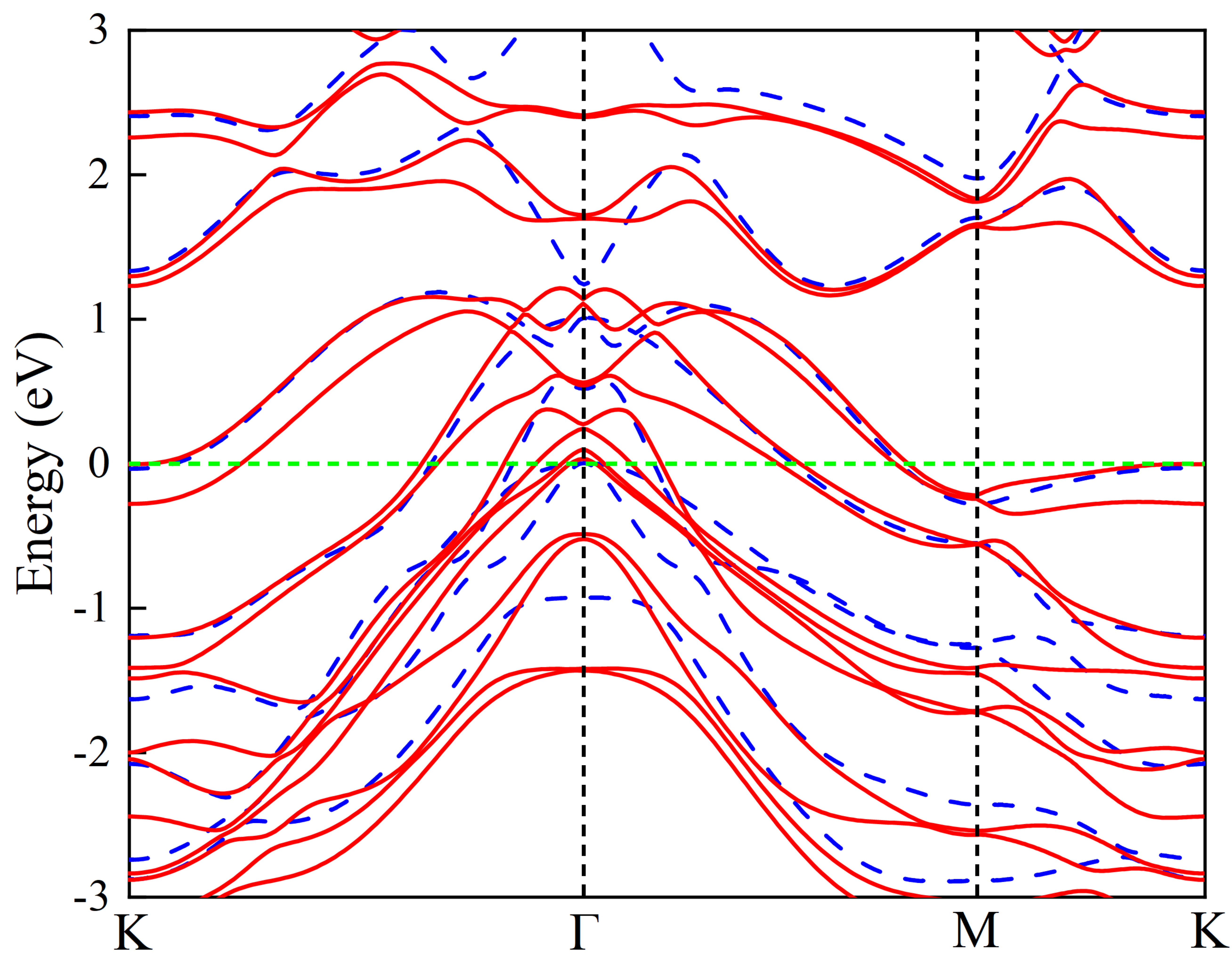}
\caption*{Figure S102. Electronic band structures of α-Pb\chemSub{2}AsBi (left) and β-Pb\chemSub{2}AsBi (right). Dashed blue and solid red lines denote PBE and PBE+SOC bands, respectively.}
\end{figure}

\vfill
\begin{figure}[H]
\centering
\includegraphics[width=0.475\linewidth,height=41mm,keepaspectratio]{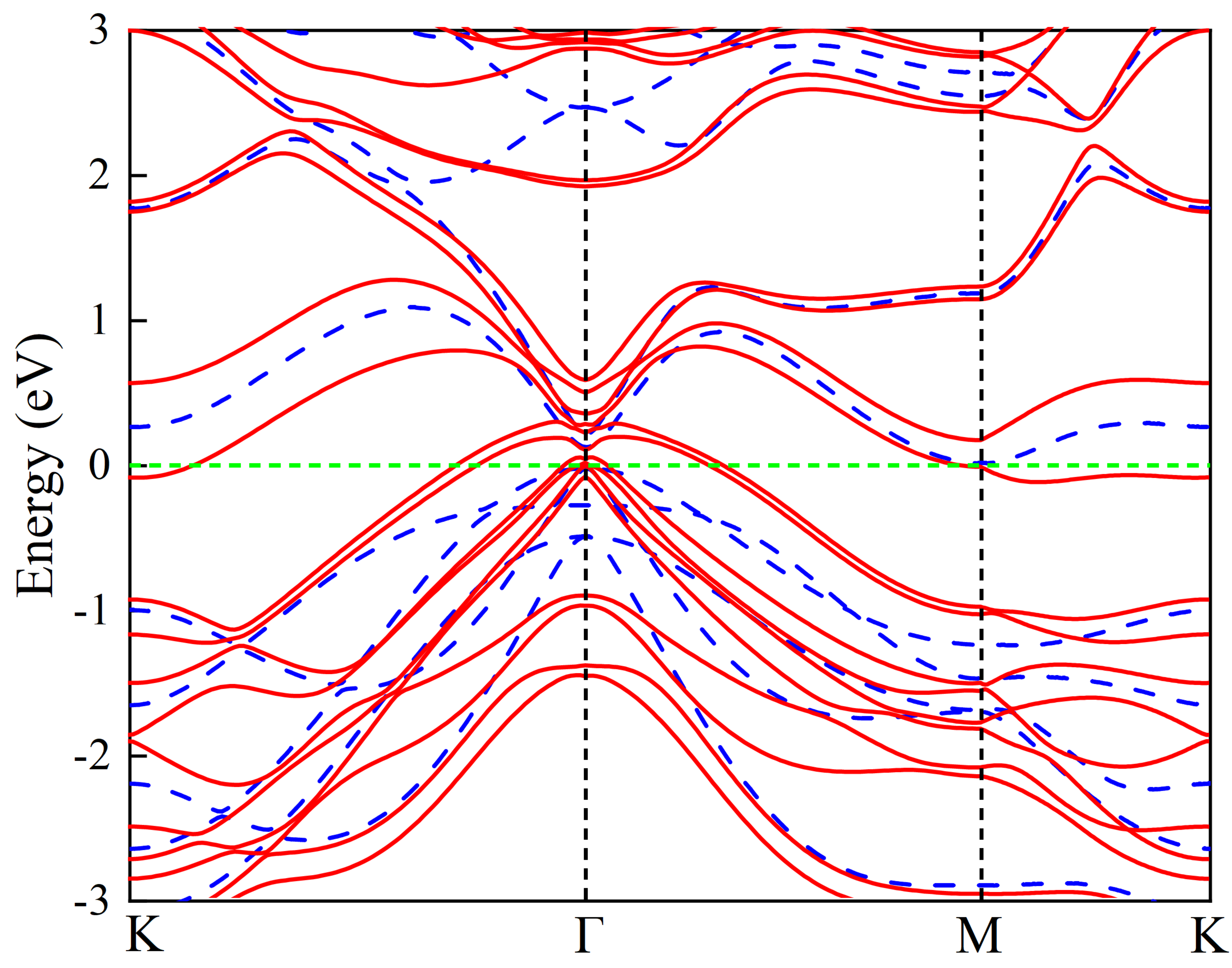}\hspace{0.015\linewidth}\includegraphics[width=0.475\linewidth,height=41mm,keepaspectratio]{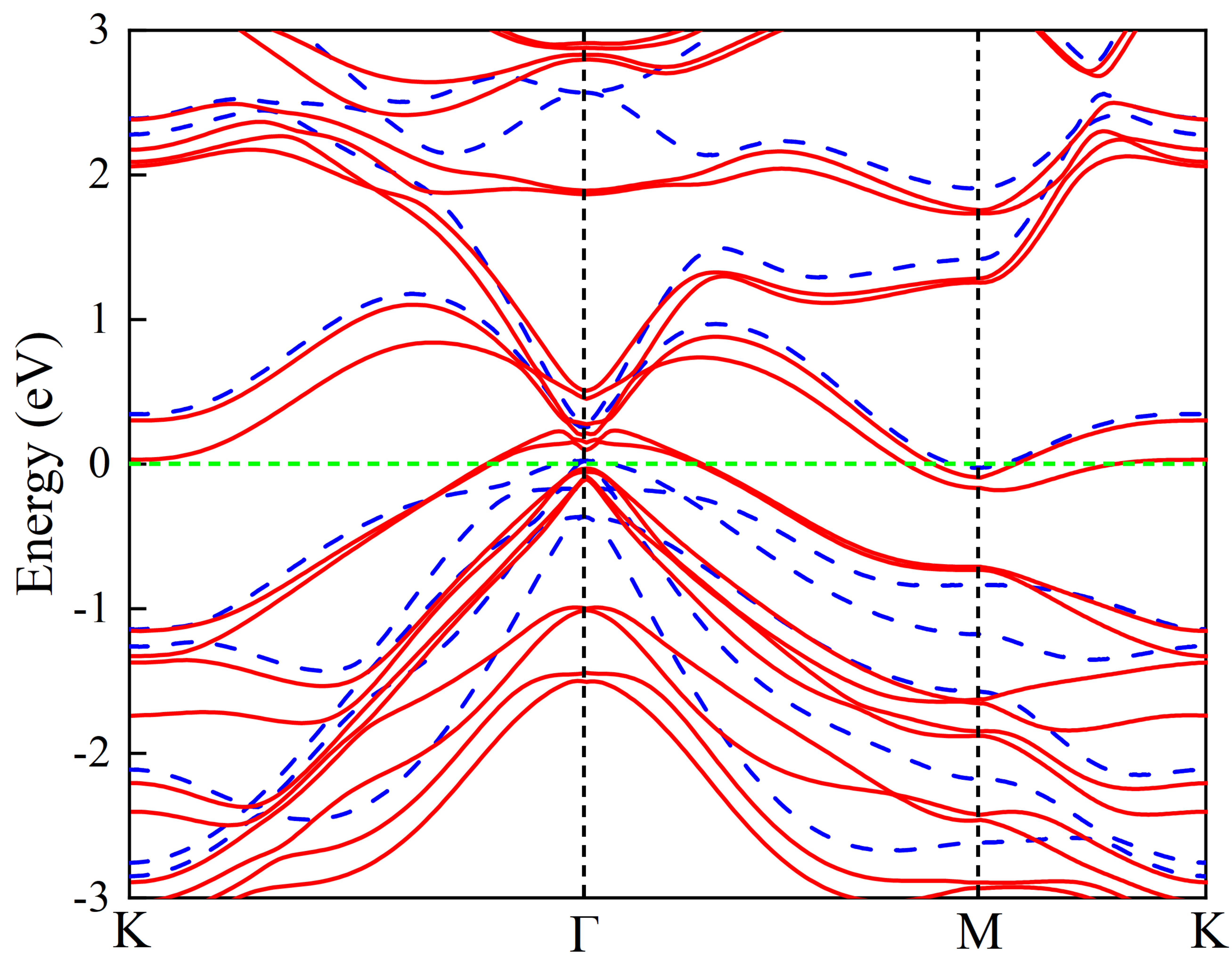}
\caption*{Figure S103. Electronic band structures of α-Pb\chemSub{2}SbBi (left) and β-Pb\chemSub{2}SbBi (right). Dashed blue and solid red lines denote PBE and PBE+SOC bands, respectively.}
\end{figure}

\smsection{VI. Strain-dependent band gaps}

Figures S104–S130 show all 50 structures with positive PBE+SOC gaps at zero strain. Internal coordinates were relaxed at each strain. Negative values indicate band overlap. The gap ordering reverses between 4\% and 5\% strain in C\chemSub{2}PSb (Fig. S108) and between 5\% and 6\% in Si\chemSub{2}PSb (Fig. S114). Both stackings remain gapped at these strains. The first nonpositive gaps occur at 13\% (α) and 19\% (β) in C\chemSub{2}PSb and at 23\% (α) and 16\% (β) in Si\chemSub{2}PSb.

\begin{figure}[H]
\centering
\includegraphics[width=0.68\linewidth,height=51mm,keepaspectratio]{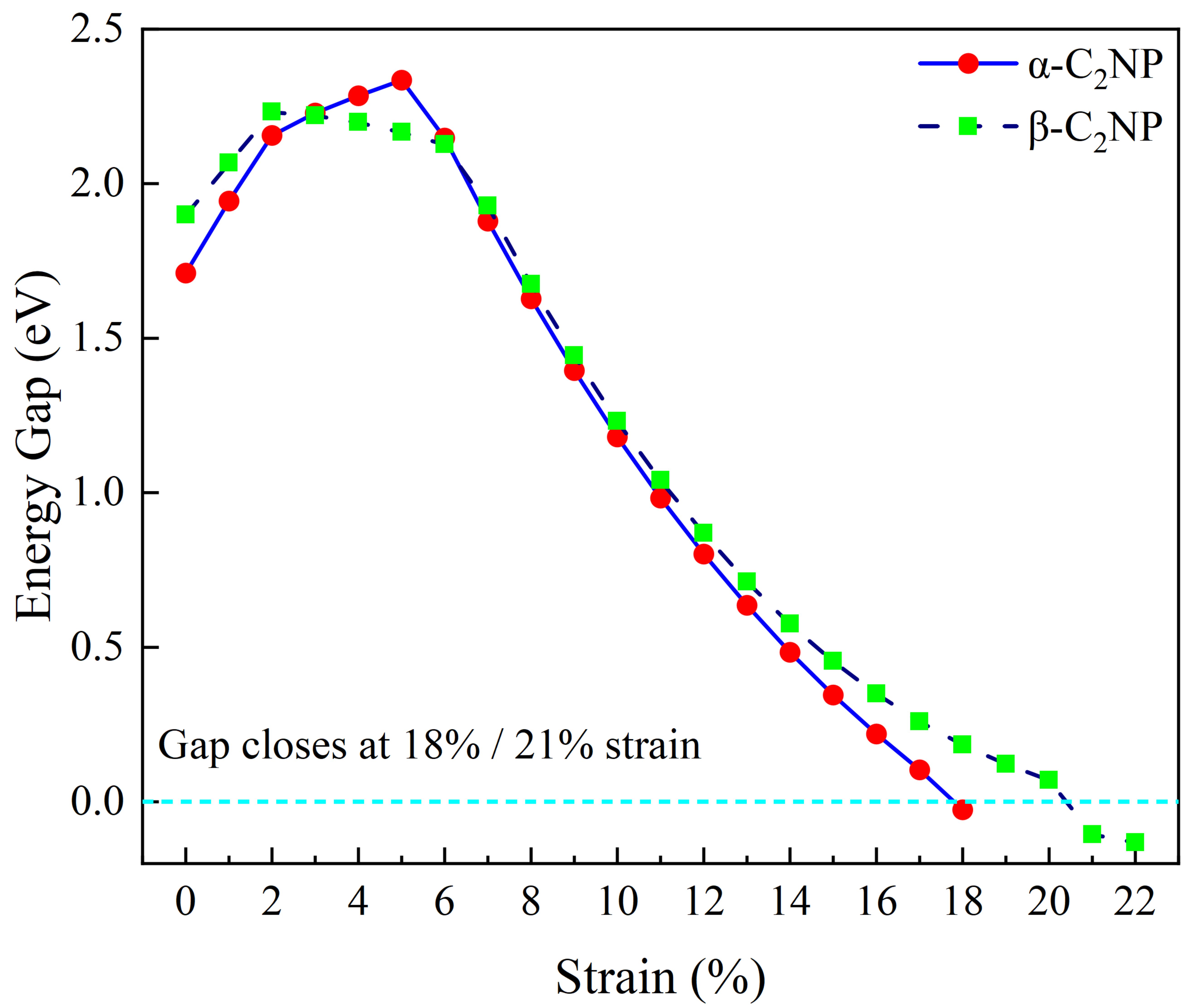}
\caption*{Figure S104. Band gaps under biaxial tension for α-C\chemSub{2}NP and β-C\chemSub{2}NP.}
\end{figure}

\vfill
\begin{figure}[H]
\centering
\includegraphics[width=0.68\linewidth,height=51mm,keepaspectratio]{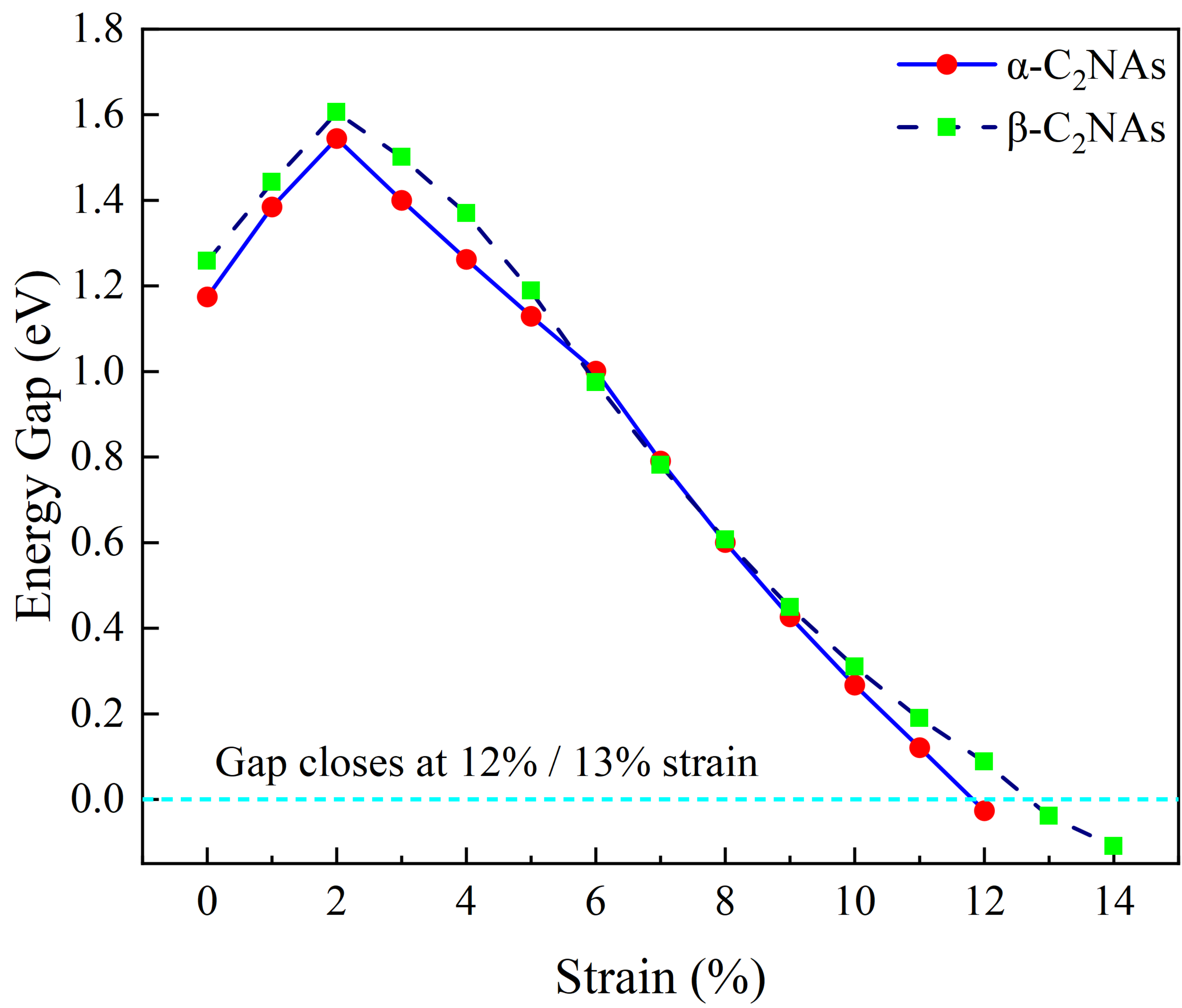}
\caption*{Figure S105. Band gaps under biaxial tension for α-C\chemSub{2}NAs and β-C\chemSub{2}NAs.}
\end{figure}

\vfill
\begin{figure}[H]
\centering
\includegraphics[width=0.68\linewidth,height=51mm,keepaspectratio]{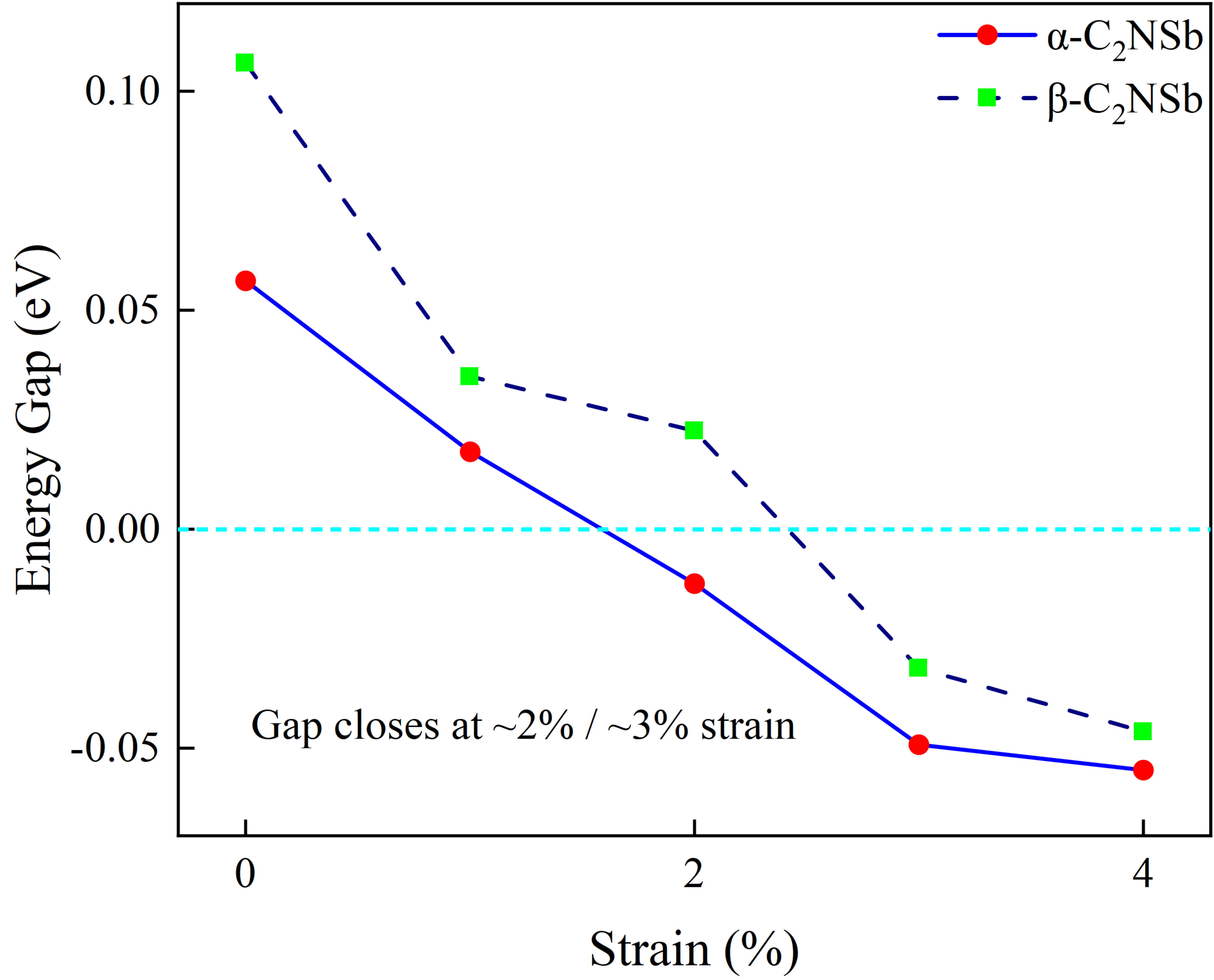}
\caption*{Figure S106. Band gaps under biaxial tension for α-C\chemSub{2}NSb and β-C\chemSub{2}NSb.}
\end{figure}

\clearpage
\begin{figure}[H]
\centering
\includegraphics[width=0.68\linewidth,height=59mm,keepaspectratio]{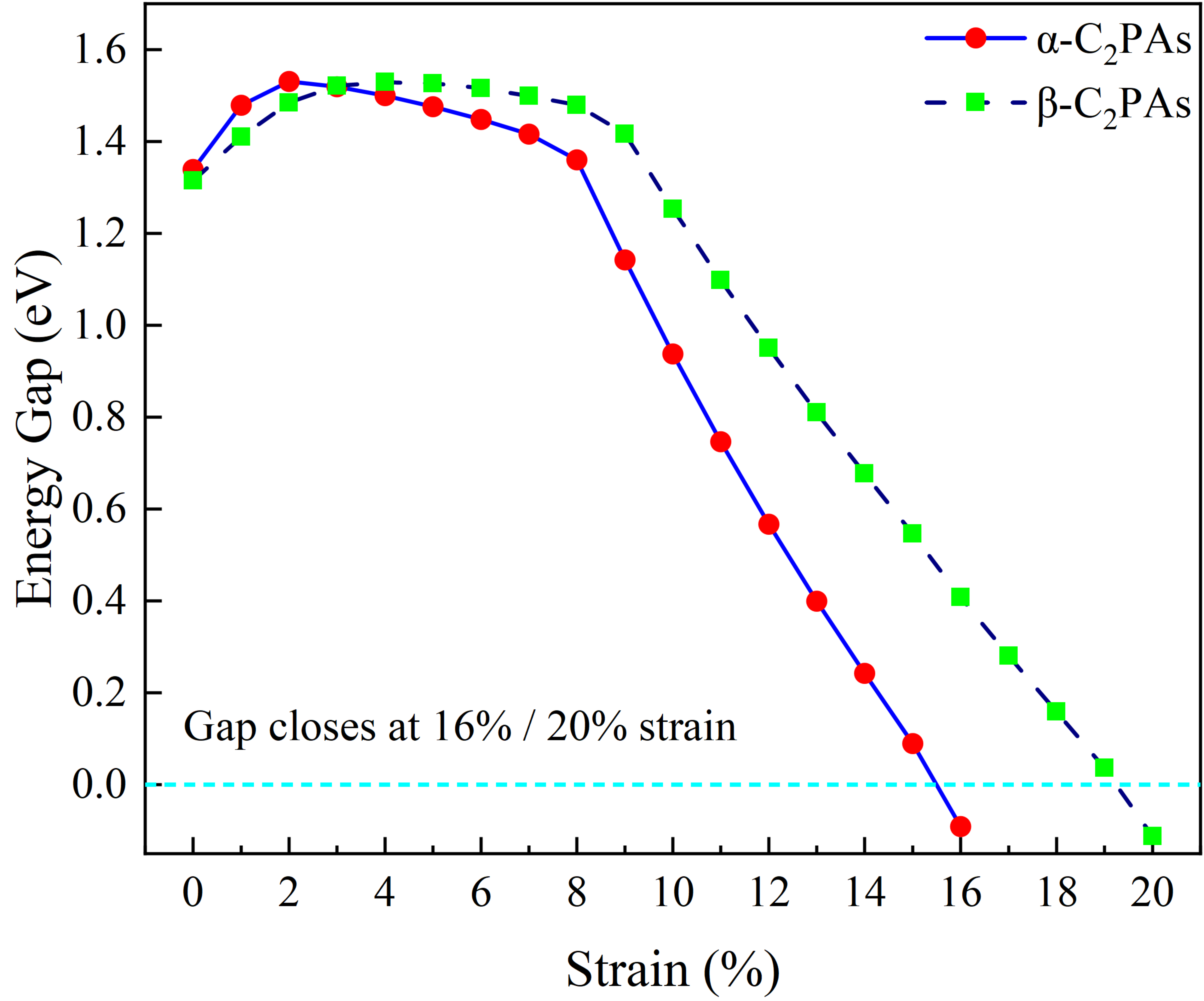}
\caption*{Figure S107. Band gaps under biaxial tension for α-C\chemSub{2}PAs and β-C\chemSub{2}PAs.}
\end{figure}

\vfill
\begin{figure}[H]
\centering
\includegraphics[width=0.68\linewidth,height=59mm,keepaspectratio]{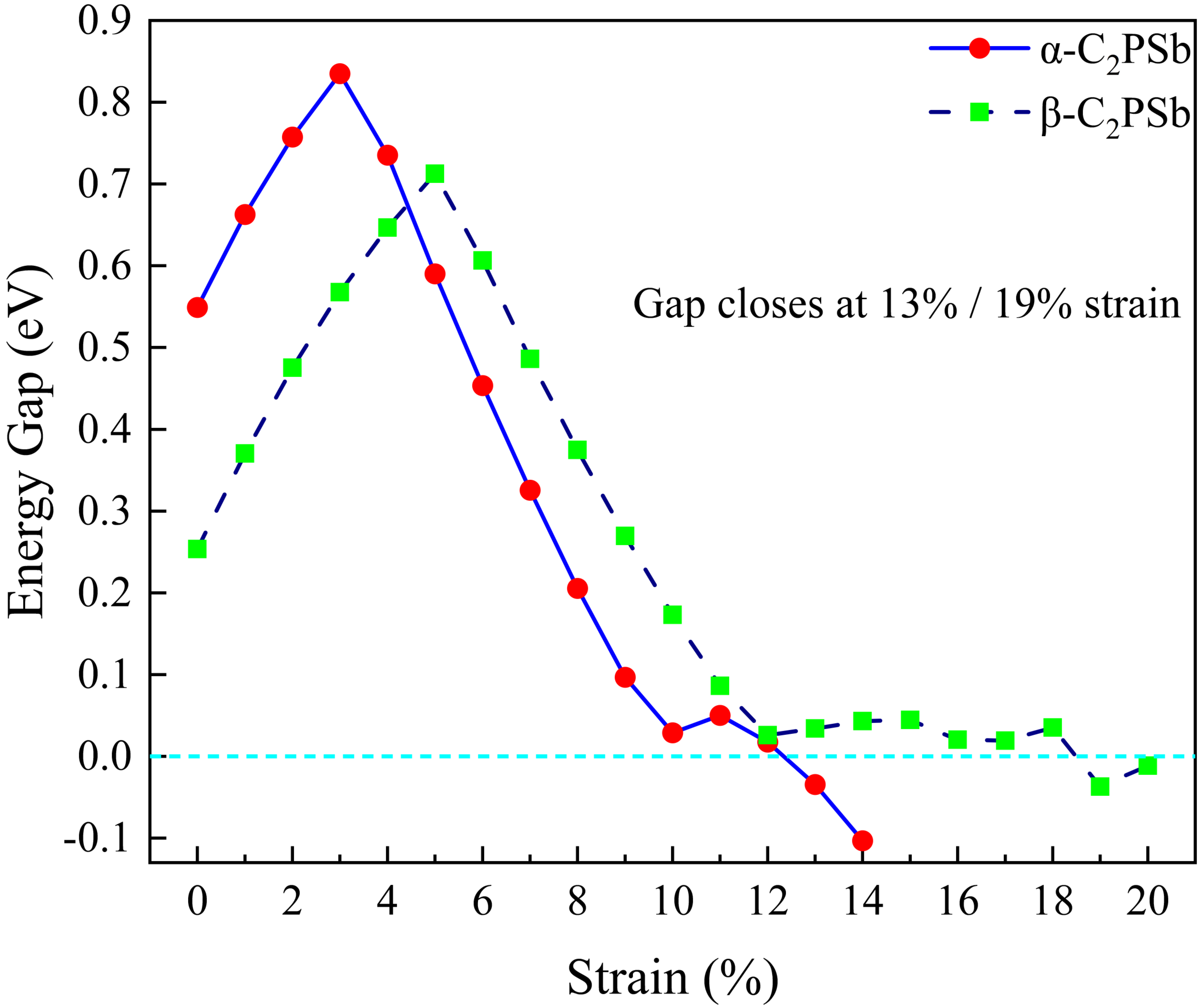}
\caption*{Figure S108. Band gaps of α-C\chemSub{2}PSb and β-C\chemSub{2}PSb under biaxial tension.}
\end{figure}

\vfill
\begin{figure}[H]
\centering
\includegraphics[width=0.68\linewidth,height=59mm,keepaspectratio]{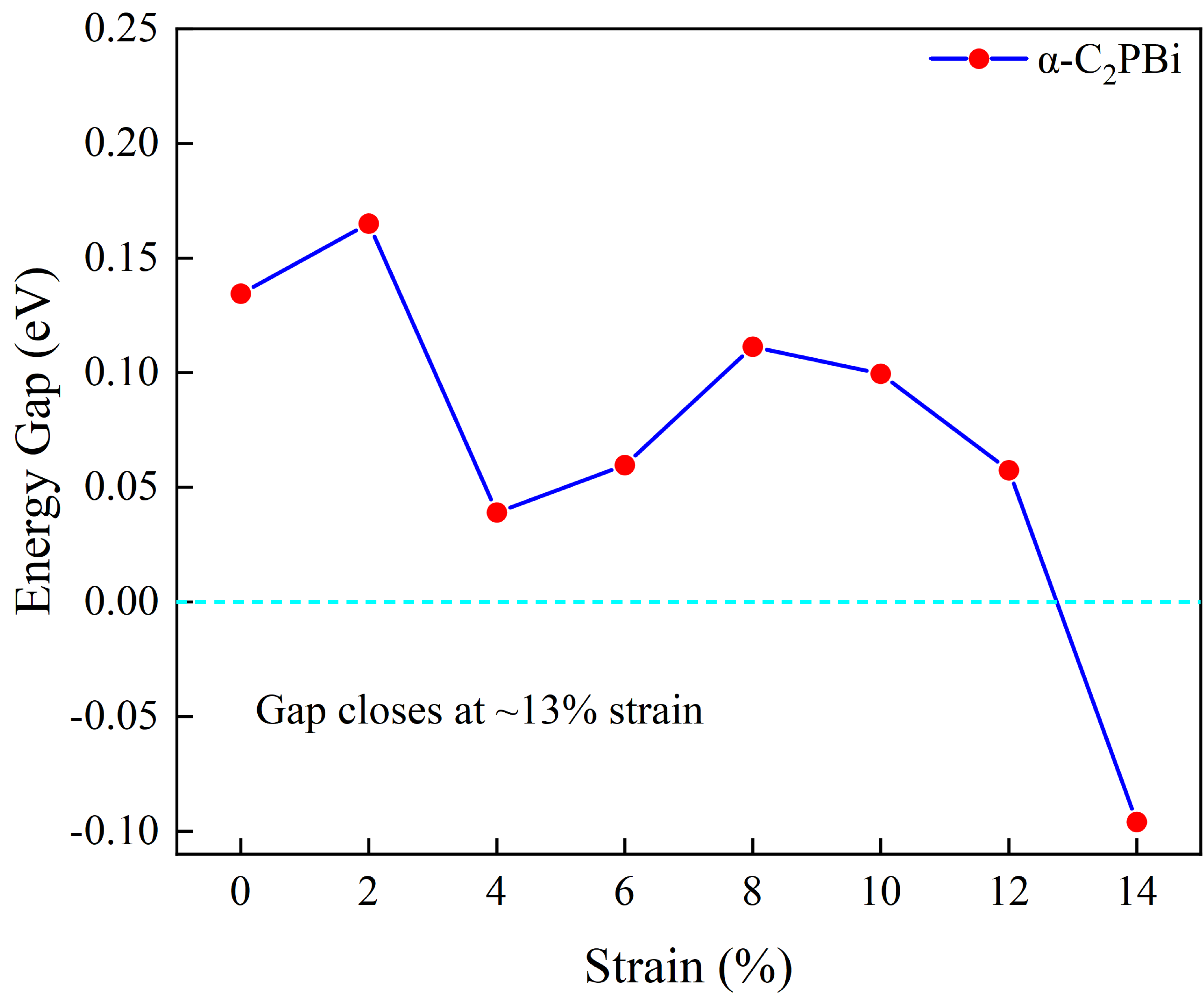}
\caption*{Figure S109. Band gaps under biaxial tension for α-C\chemSub{2}PBi.}
\end{figure}

\clearpage
\begin{figure}[H]
\centering
\includegraphics[width=0.68\linewidth,height=59mm,keepaspectratio]{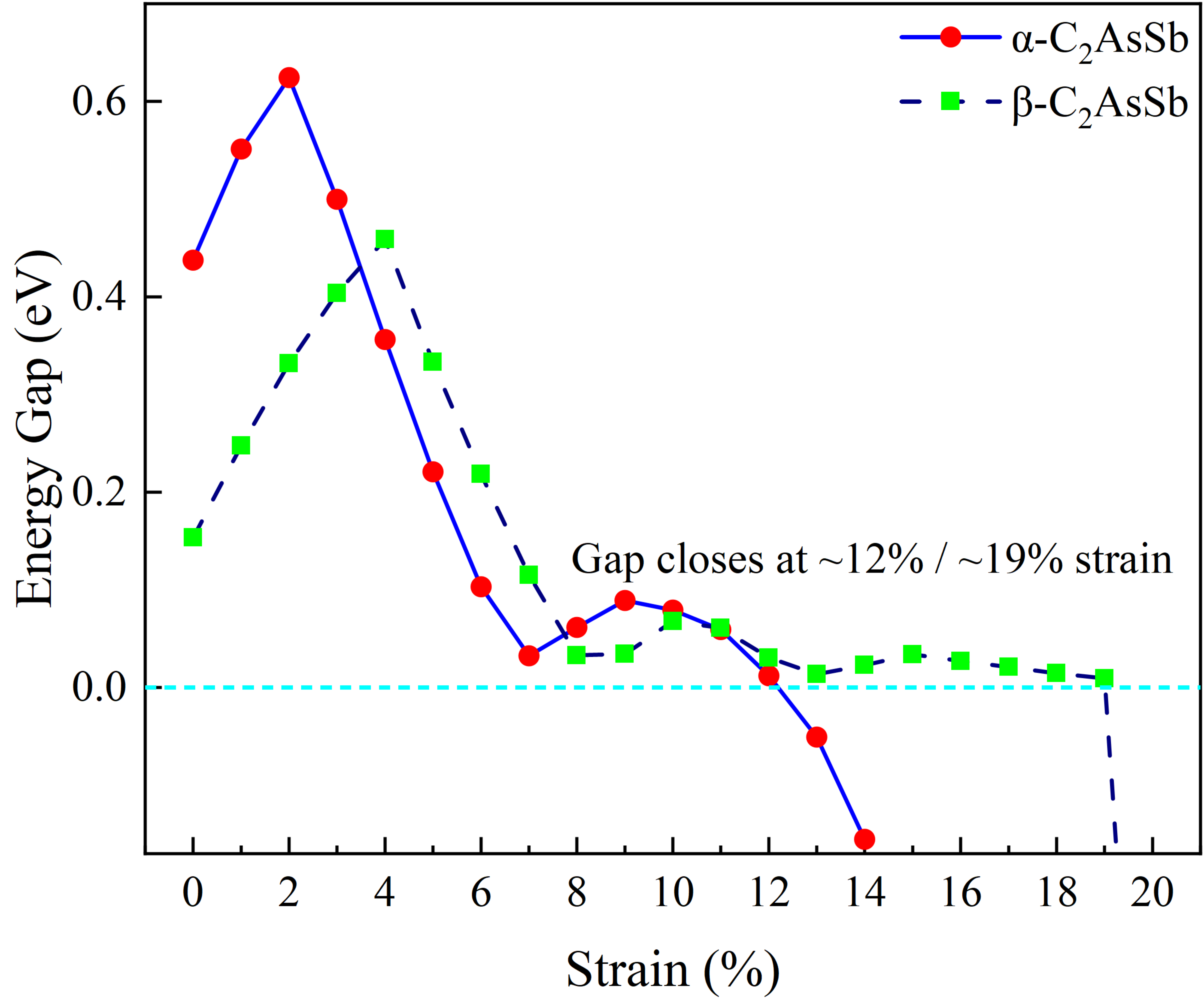}
\caption*{Figure S110. Band gaps under biaxial tension for α-C\chemSub{2}AsSb and β-C\chemSub{2}AsSb.}
\end{figure}

\vfill
\begin{figure}[H]
\centering
\includegraphics[width=0.68\linewidth,height=59mm,keepaspectratio]{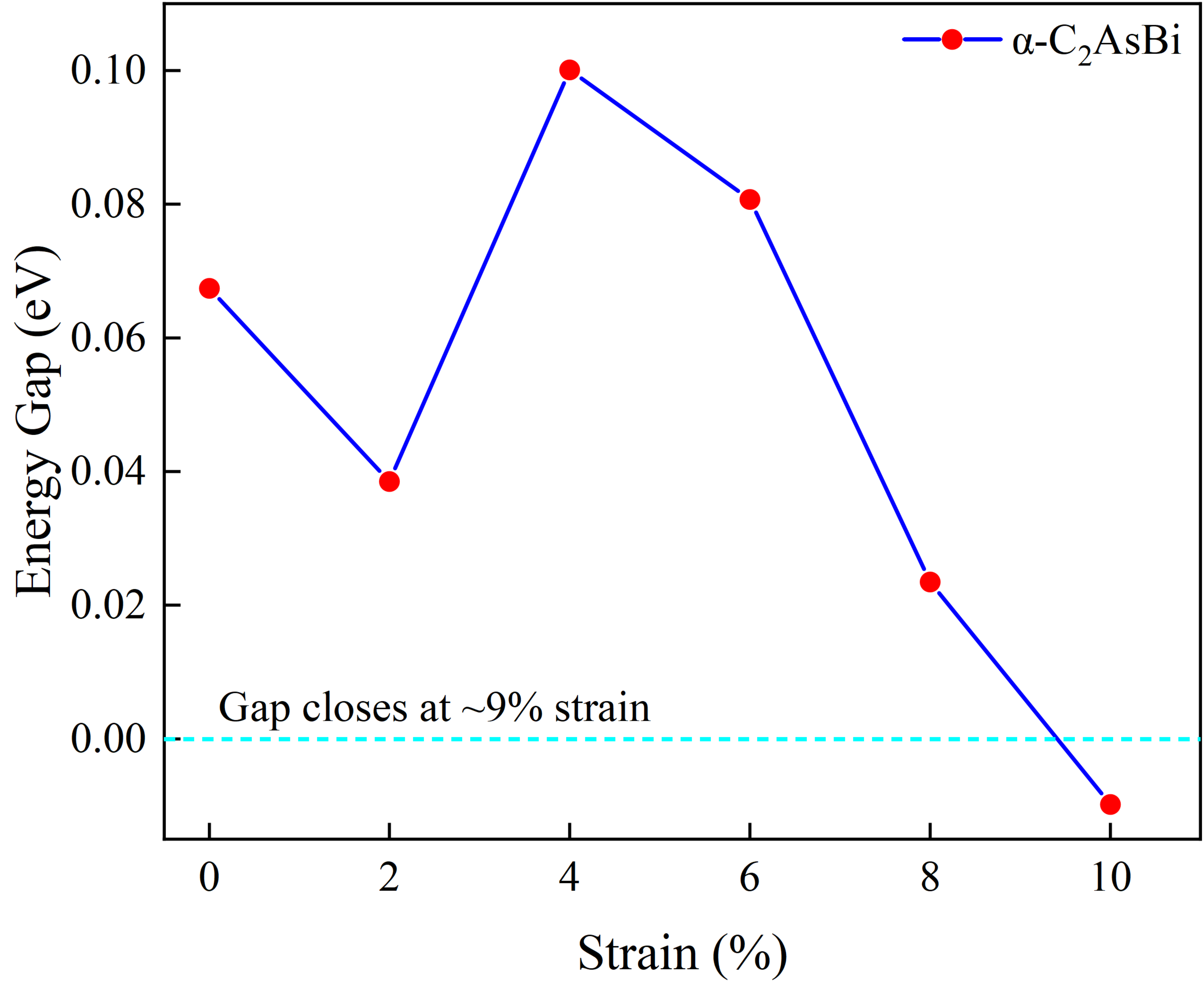}
\caption*{Figure S111. Band gaps under biaxial tension for α-C\chemSub{2}AsBi.}
\end{figure}

\vfill
\begin{figure}[H]
\centering
\includegraphics[width=0.68\linewidth,height=59mm,keepaspectratio]{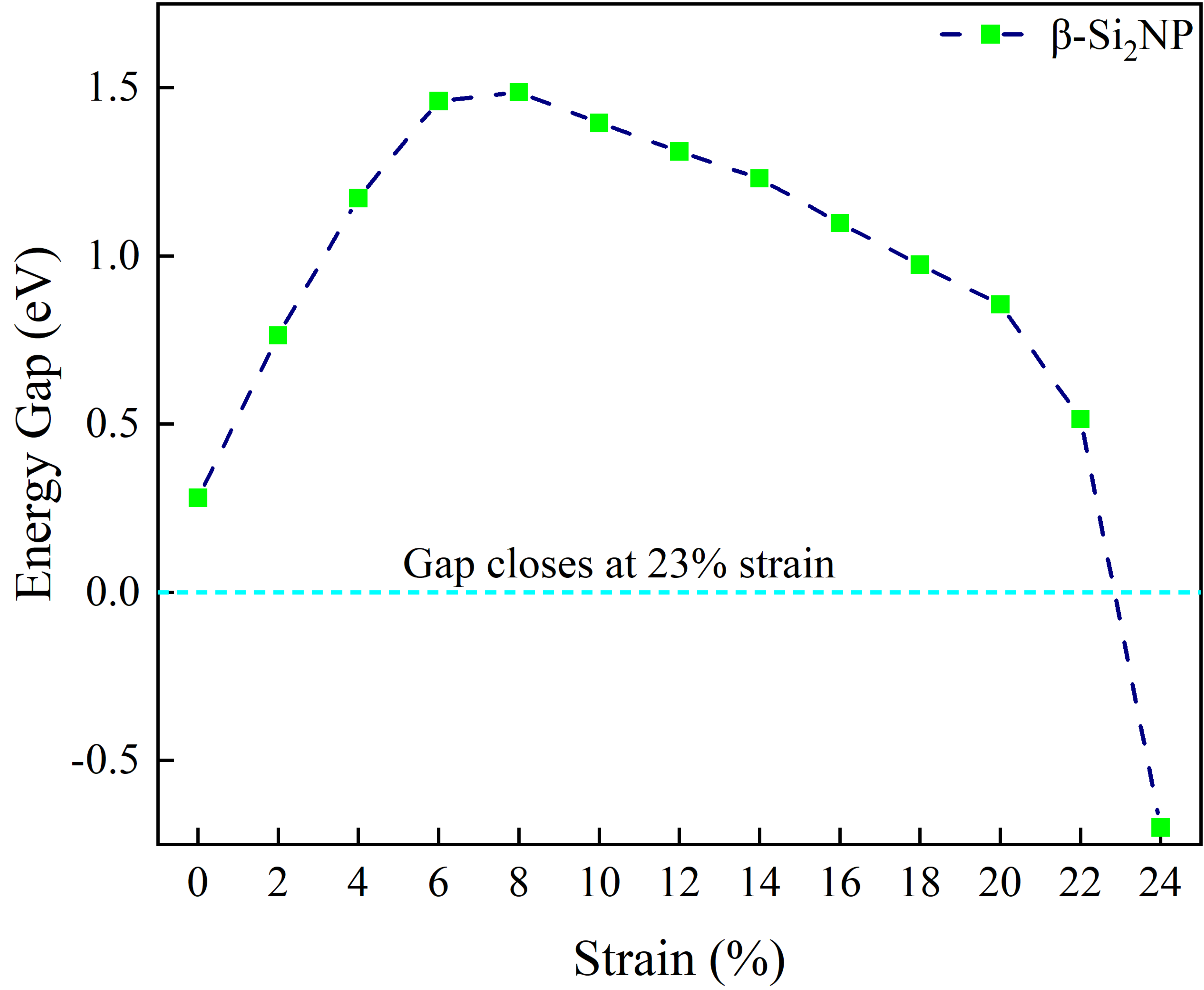}
\caption*{Figure S112. Band gaps under biaxial tension for β-Si\chemSub{2}NP.}
\end{figure}

\clearpage
\begin{figure}[H]
\centering
\includegraphics[width=0.68\linewidth,height=59mm,keepaspectratio]{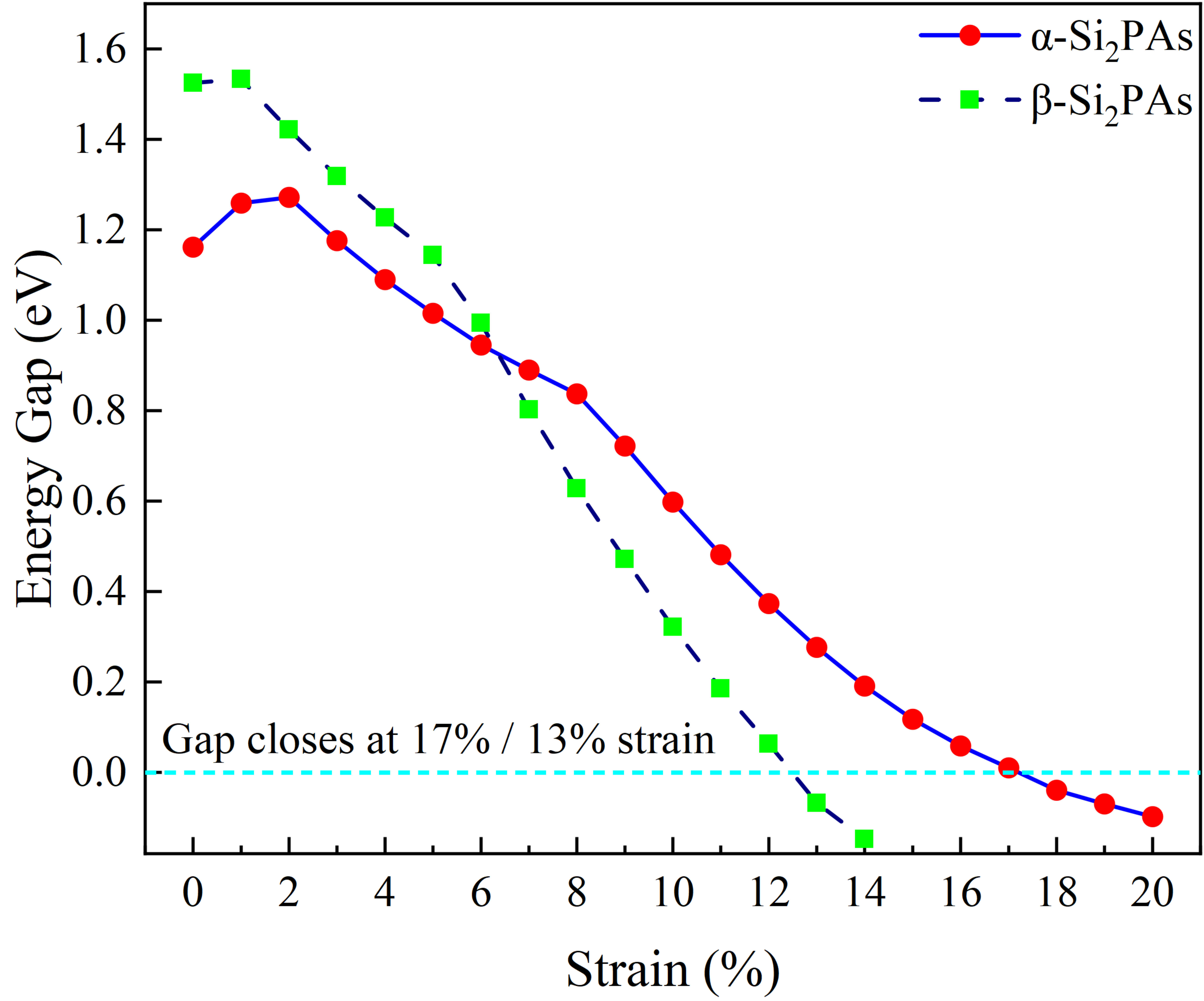}
\caption*{Figure S113. Band gaps under biaxial tension for α-Si\chemSub{2}PAs and β-Si\chemSub{2}PAs.}
\end{figure}

\vfill
\begin{figure}[H]
\centering
\includegraphics[width=0.68\linewidth,height=59mm,keepaspectratio]{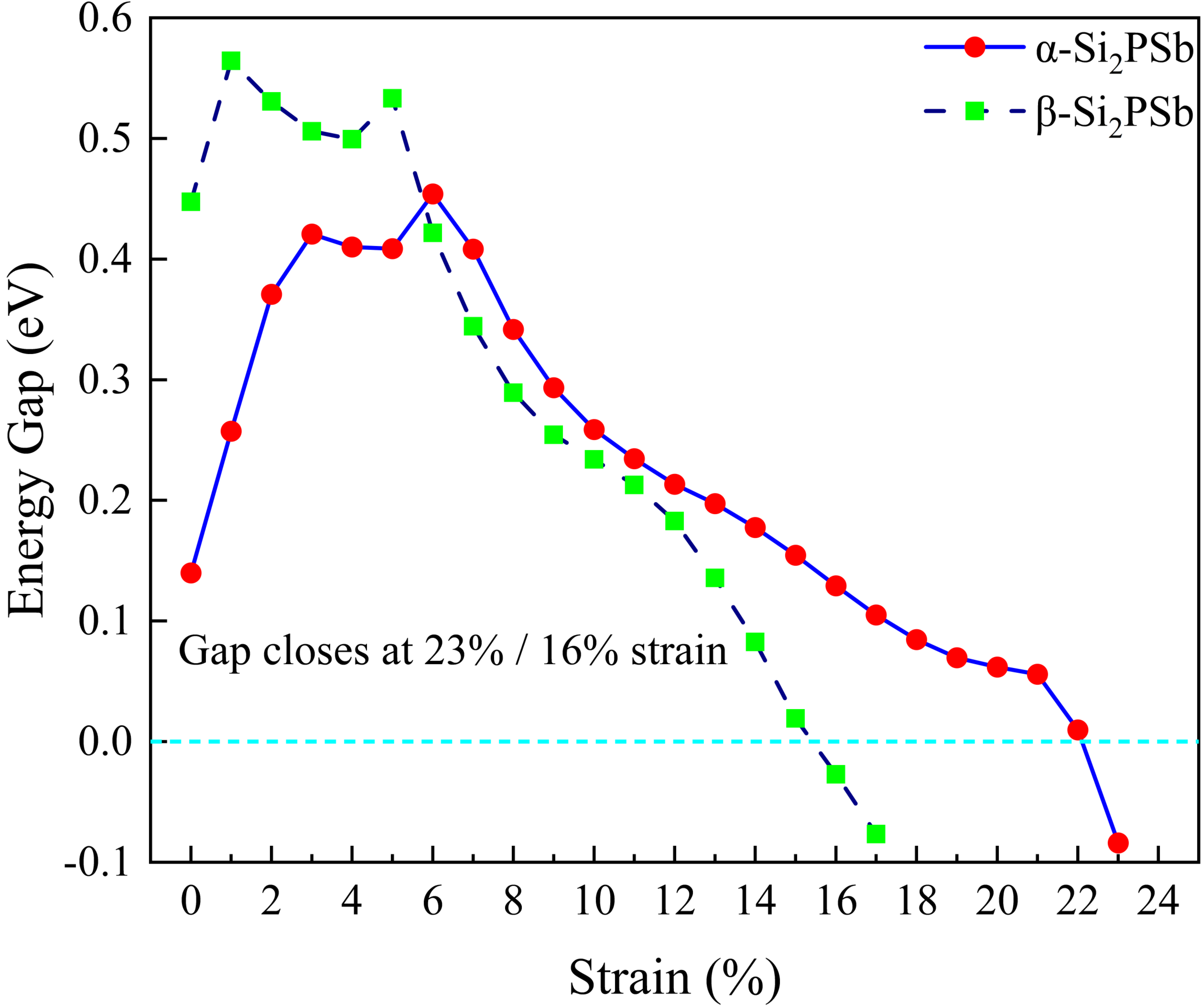}
\caption*{Figure S114. Band gaps of α-Si\chemSub{2}PSb and β-Si\chemSub{2}PSb under biaxial tension.}
\end{figure}

\vfill
\begin{figure}[H]
\centering
\includegraphics[width=0.68\linewidth,height=59mm,keepaspectratio]{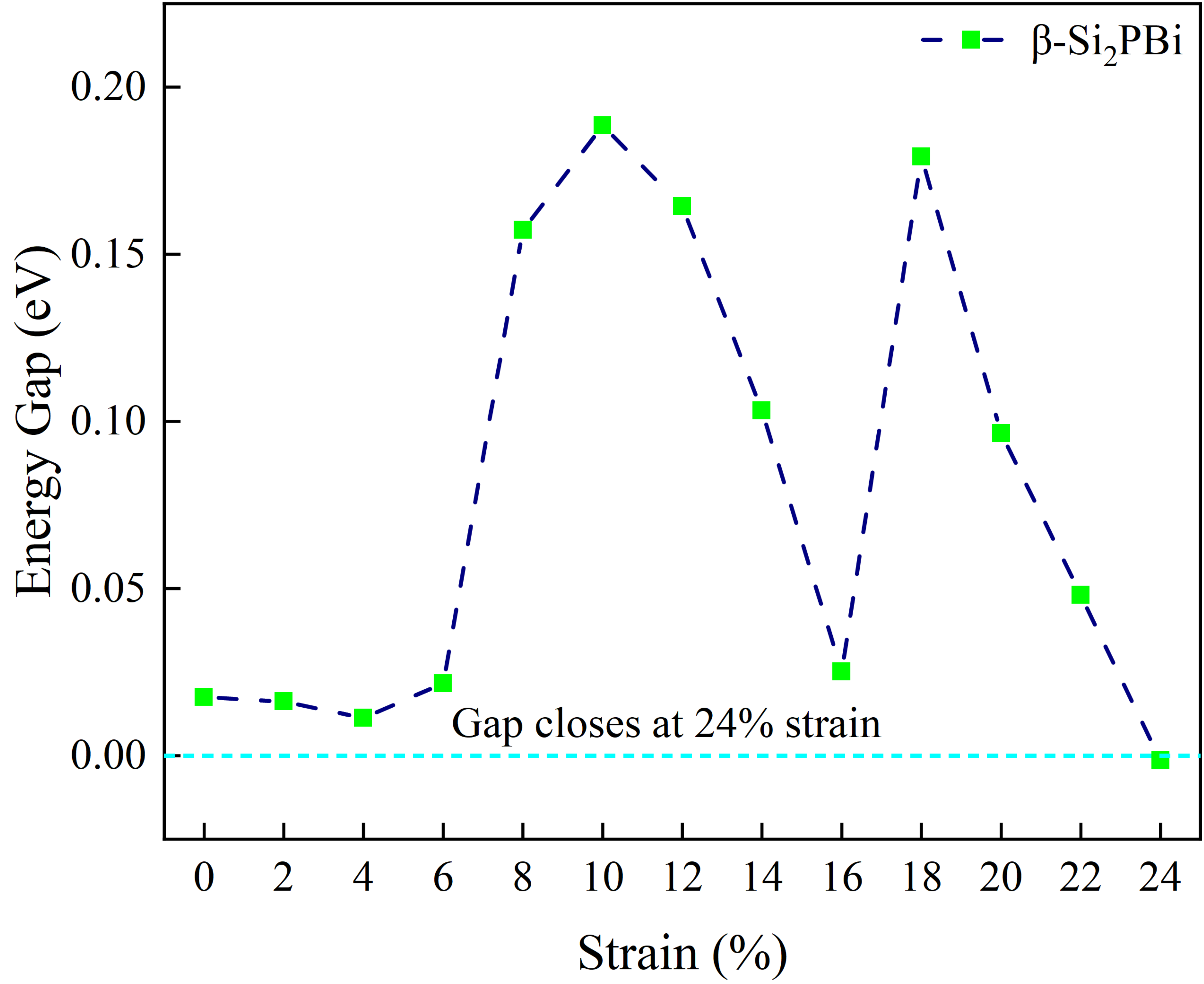}
\caption*{Figure S115. Band gaps under biaxial tension for β-Si\chemSub{2}PBi.}
\end{figure}

\clearpage
\begin{figure}[H]
\centering
\includegraphics[width=0.68\linewidth,height=59mm,keepaspectratio]{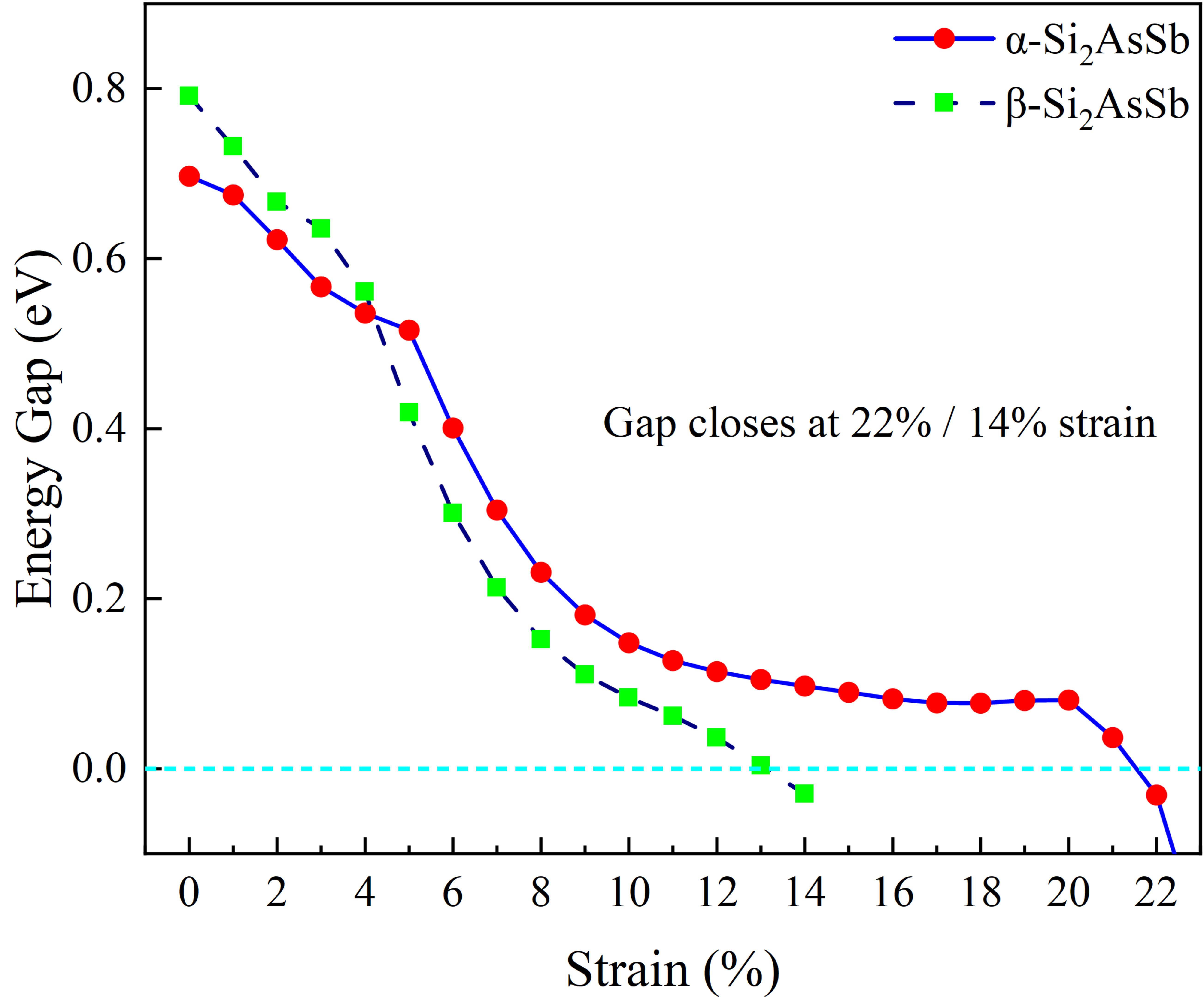}
\caption*{Figure S116. Band gaps under biaxial tension for α-Si\chemSub{2}AsSb and β-Si\chemSub{2}AsSb.}
\end{figure}

\vfill
\begin{figure}[H]
\centering
\includegraphics[width=0.68\linewidth,height=59mm,keepaspectratio]{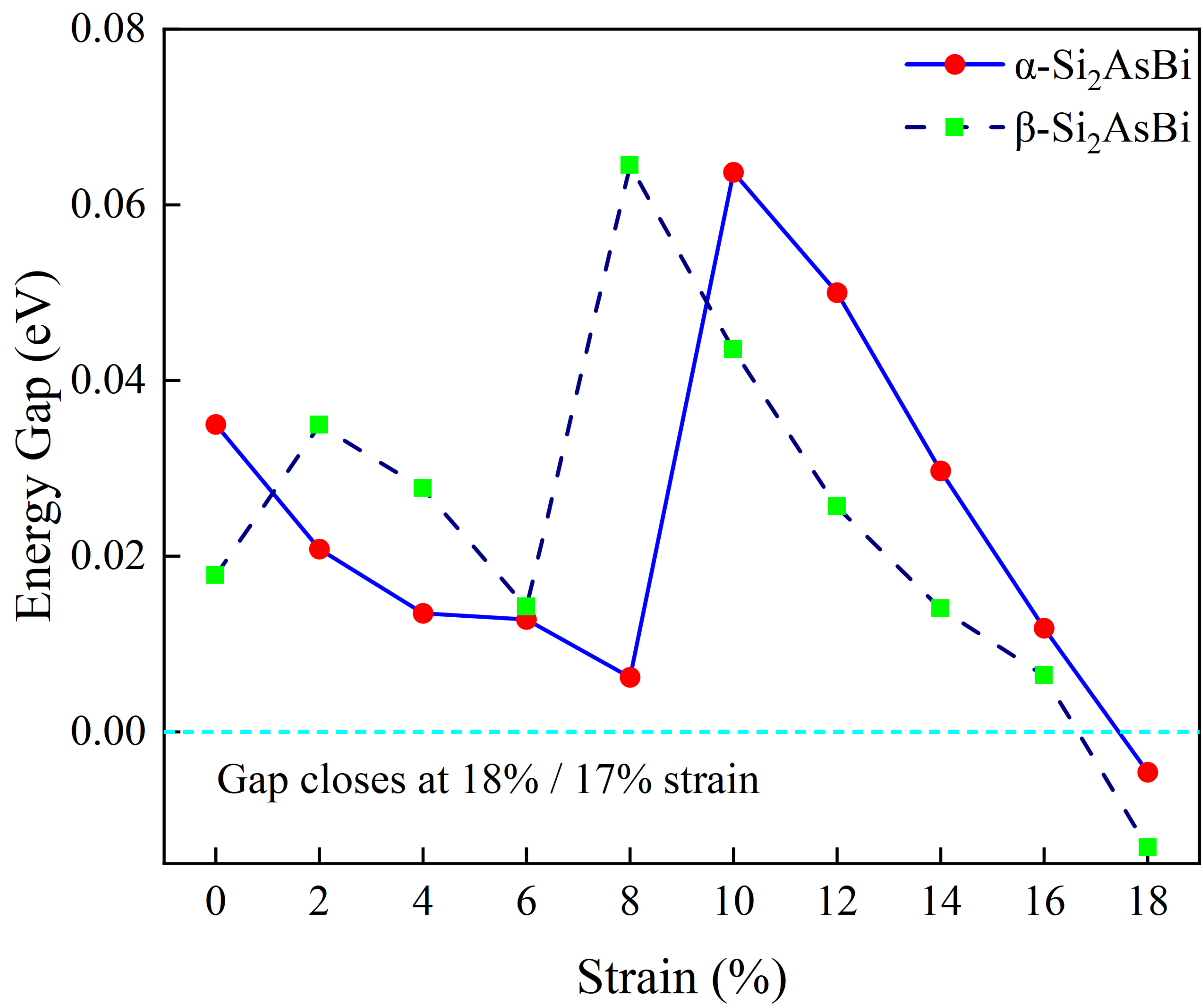}
\caption*{Figure S117. Band gaps under biaxial tension for α-Si\chemSub{2}AsBi and β-Si\chemSub{2}AsBi.}
\end{figure}

\vfill
\begin{figure}[H]
\centering
\includegraphics[width=0.68\linewidth,height=59mm,keepaspectratio]{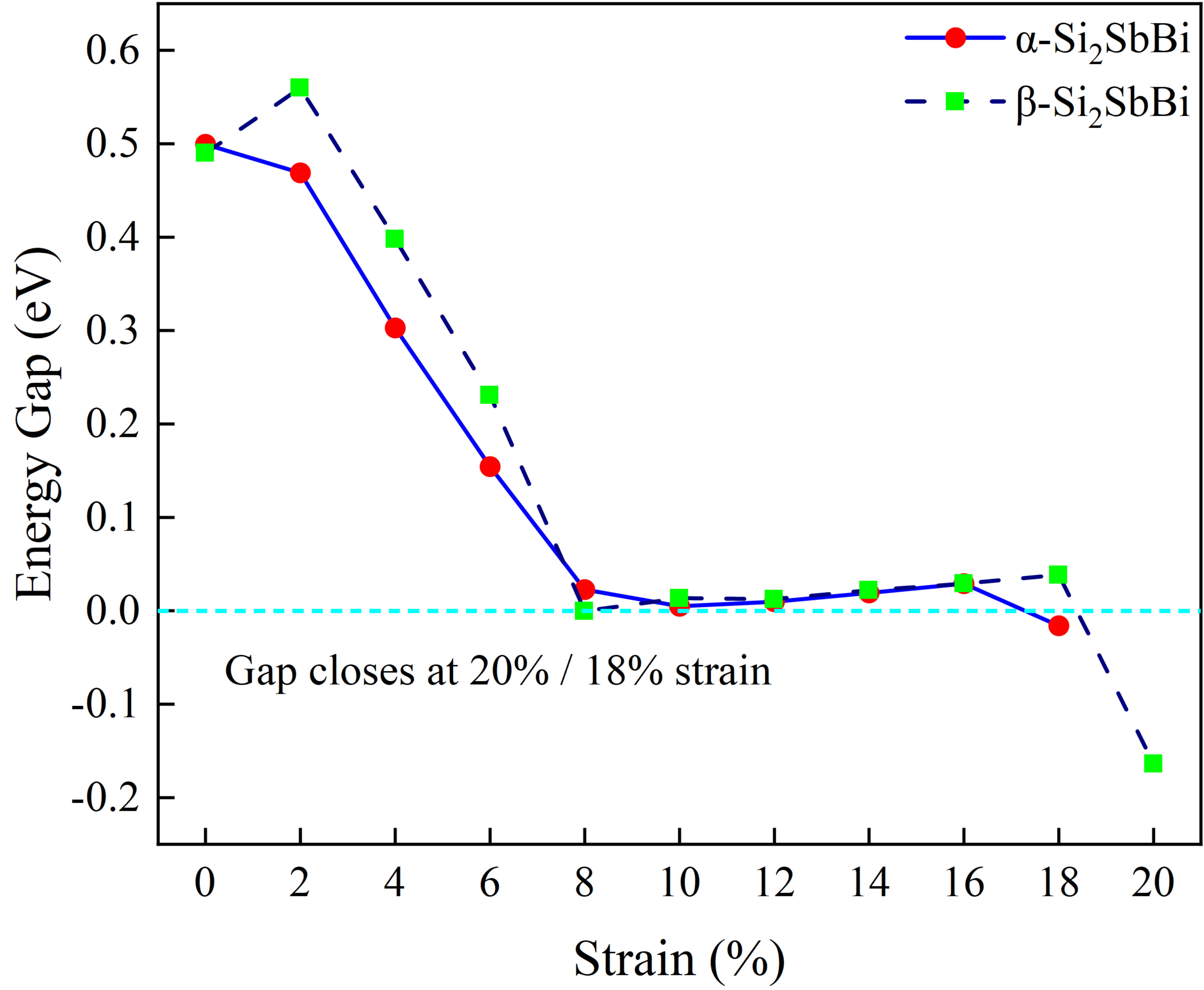}
\caption*{Figure S118. Band gaps of α-~and β-Si\chemSub{2}SbBi under biaxial tension. The negative endpoints at 20\% and 18\% correspond to β and α, respectively. The β curve also approaches zero near 8\%.}
\end{figure}

\clearpage
\begin{figure}[H]
\centering
\includegraphics[width=0.68\linewidth,height=59mm,keepaspectratio]{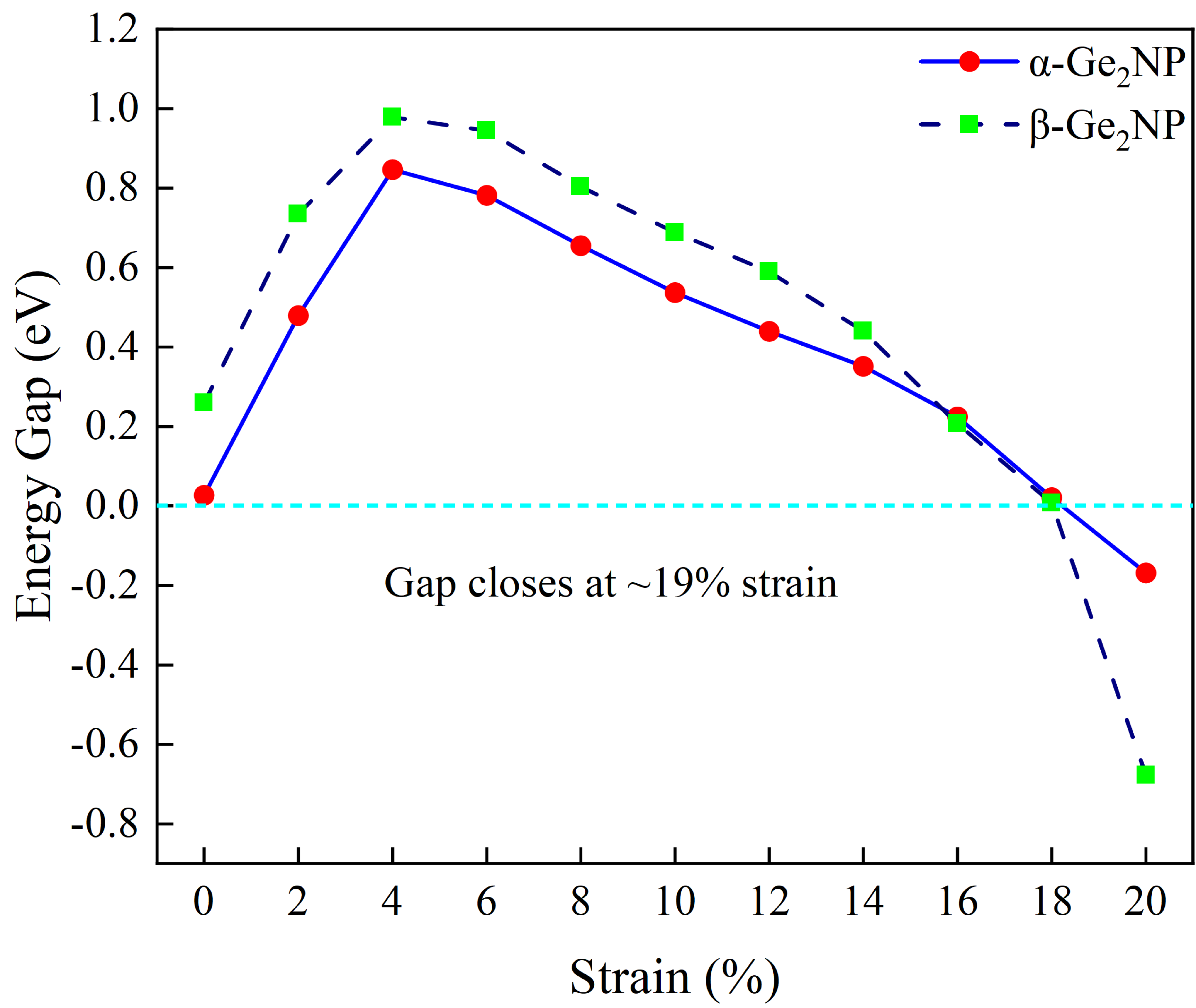}
\caption*{Figure S119. Band gaps under biaxial tension for α-Ge\chemSub{2}NP and β-Ge\chemSub{2}NP.}
\end{figure}

\vfill
\begin{figure}[H]
\centering
\includegraphics[width=0.68\linewidth,height=59mm,keepaspectratio]{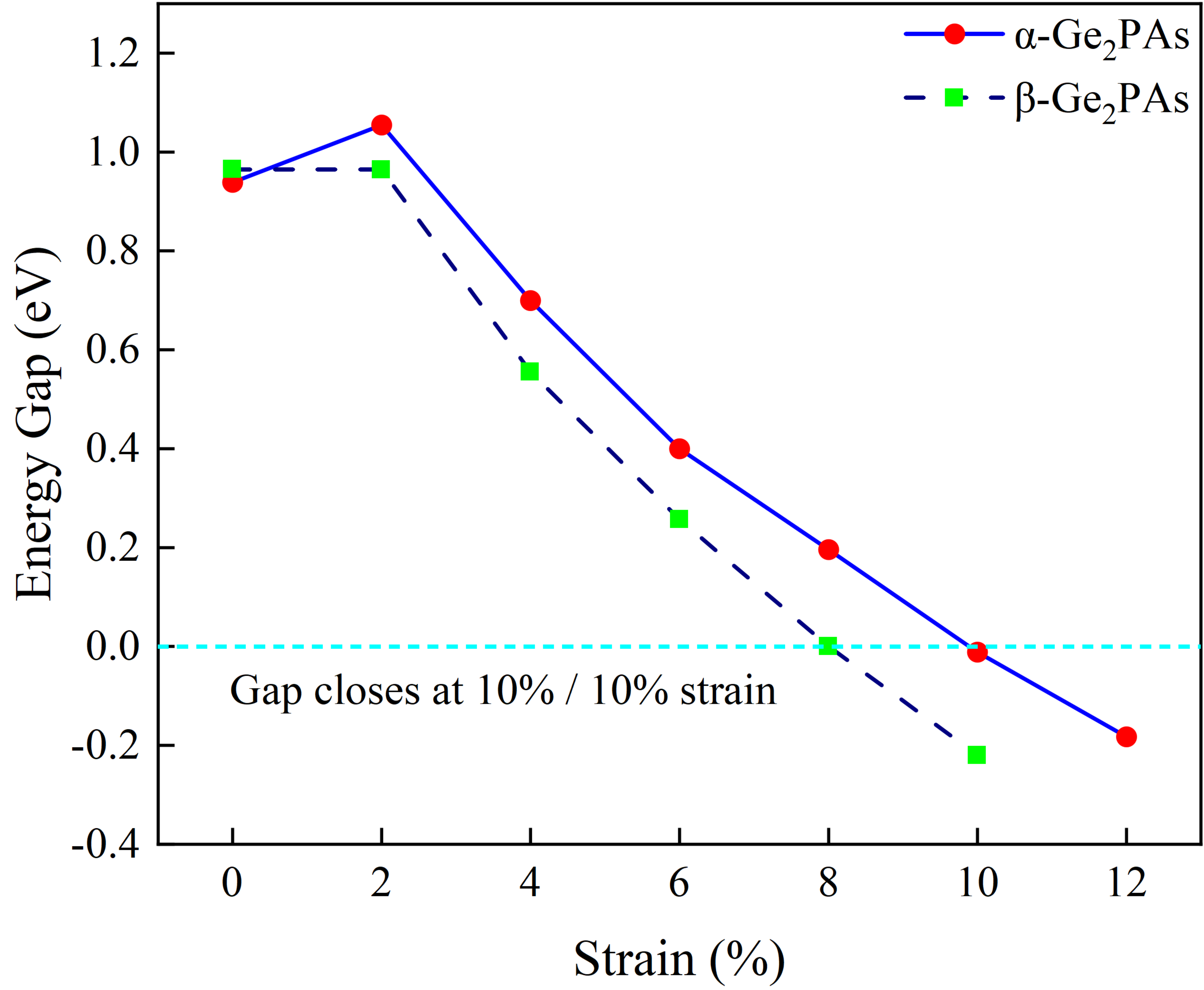}
\caption*{Figure S120. Band gaps under biaxial tension for α-Ge\chemSub{2}PAs and β-Ge\chemSub{2}PAs.}
\end{figure}

\vfill
\begin{figure}[H]
\centering
\includegraphics[width=0.68\linewidth,height=59mm,keepaspectratio]{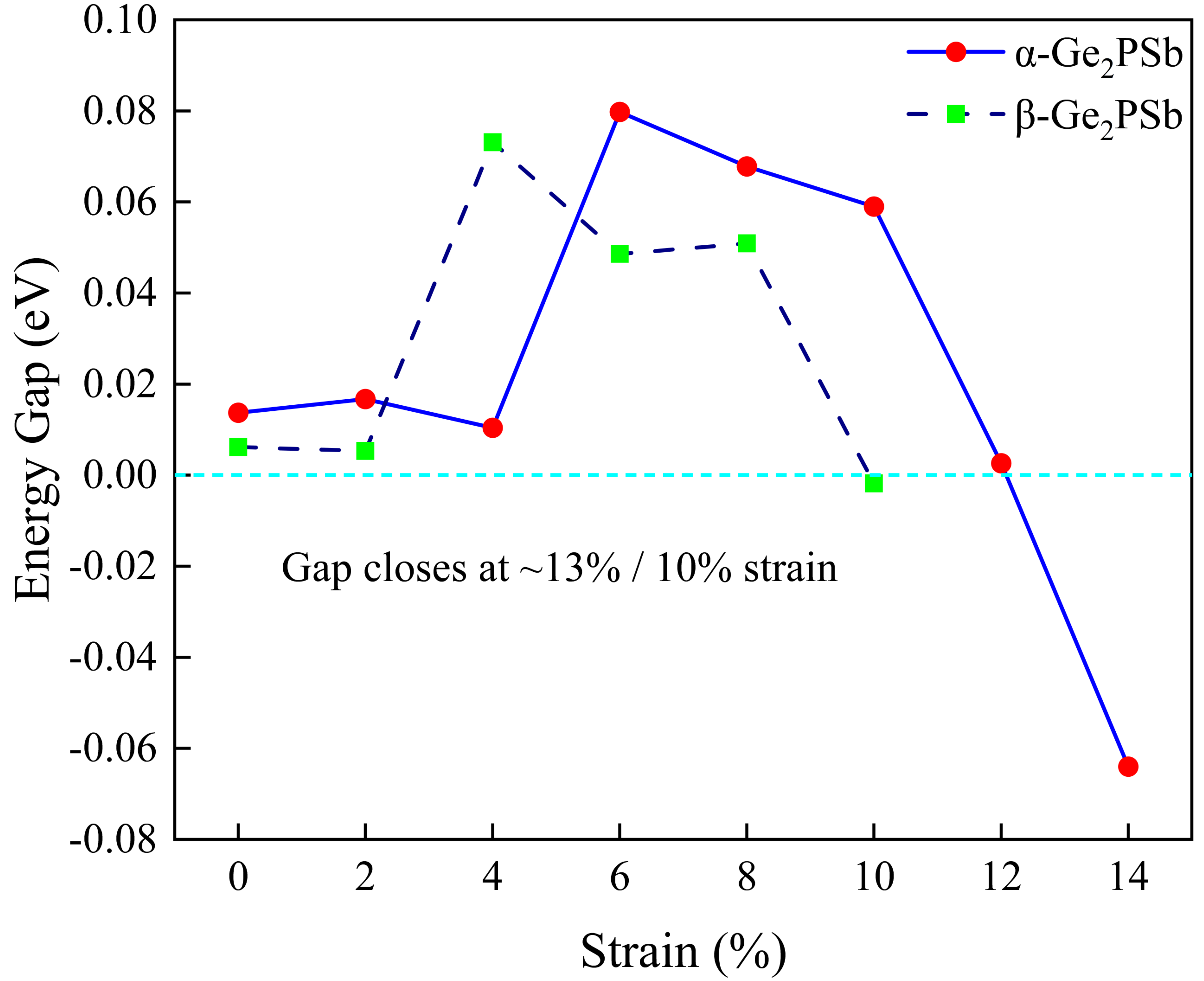}
\caption*{Figure S121. Band gaps under biaxial tension for α-Ge\chemSub{2}PSb and β-Ge\chemSub{2}PSb.}
\end{figure}

\clearpage
\begin{figure}[H]
\centering
\includegraphics[width=0.68\linewidth,height=59mm,keepaspectratio]{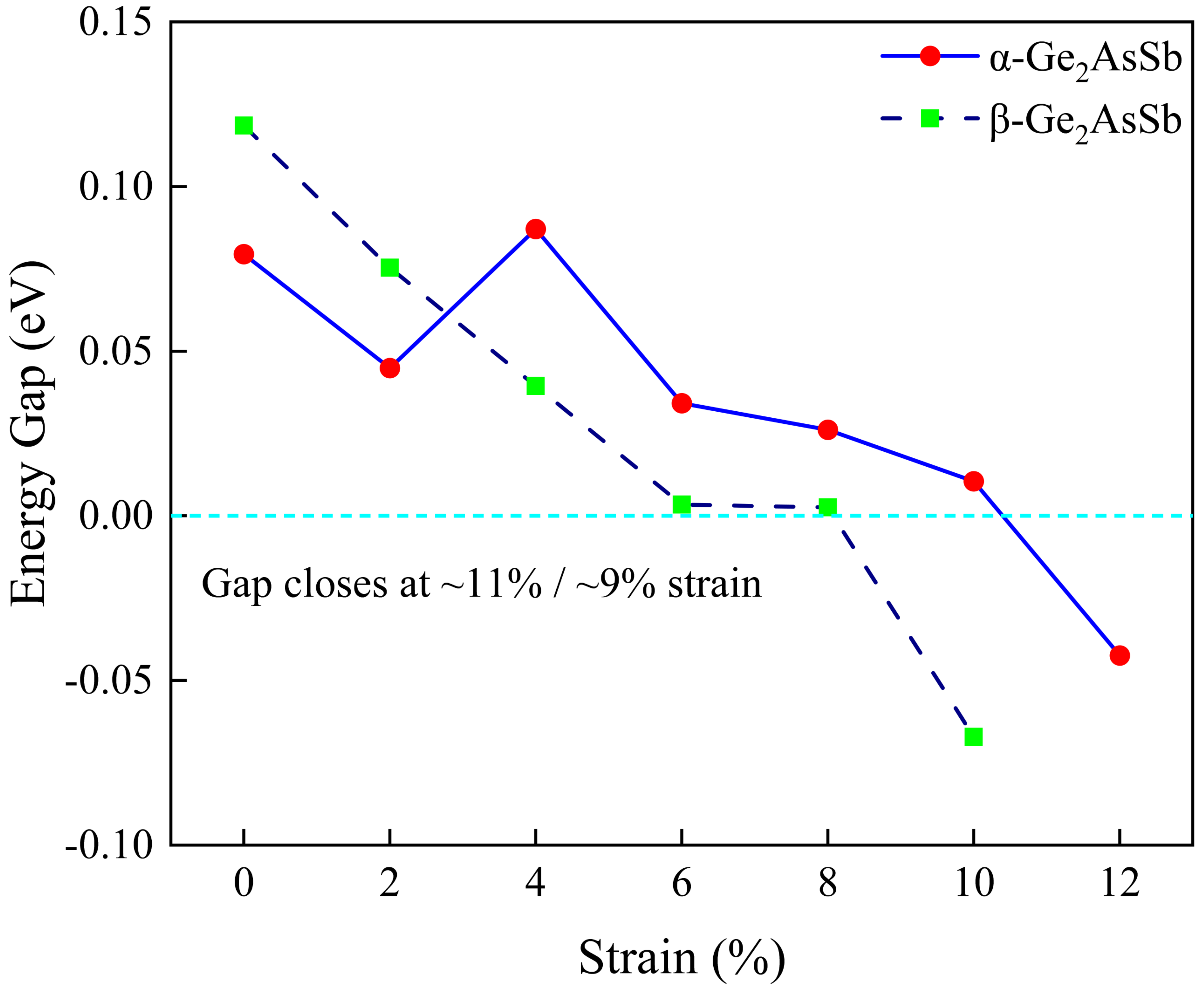}
\caption*{Figure S122. Band gaps under biaxial tension for α-Ge\chemSub{2}AsSb and β-Ge\chemSub{2}AsSb.}
\end{figure}

\vfill
\begin{figure}[H]
\centering
\includegraphics[width=0.68\linewidth,height=59mm,keepaspectratio]{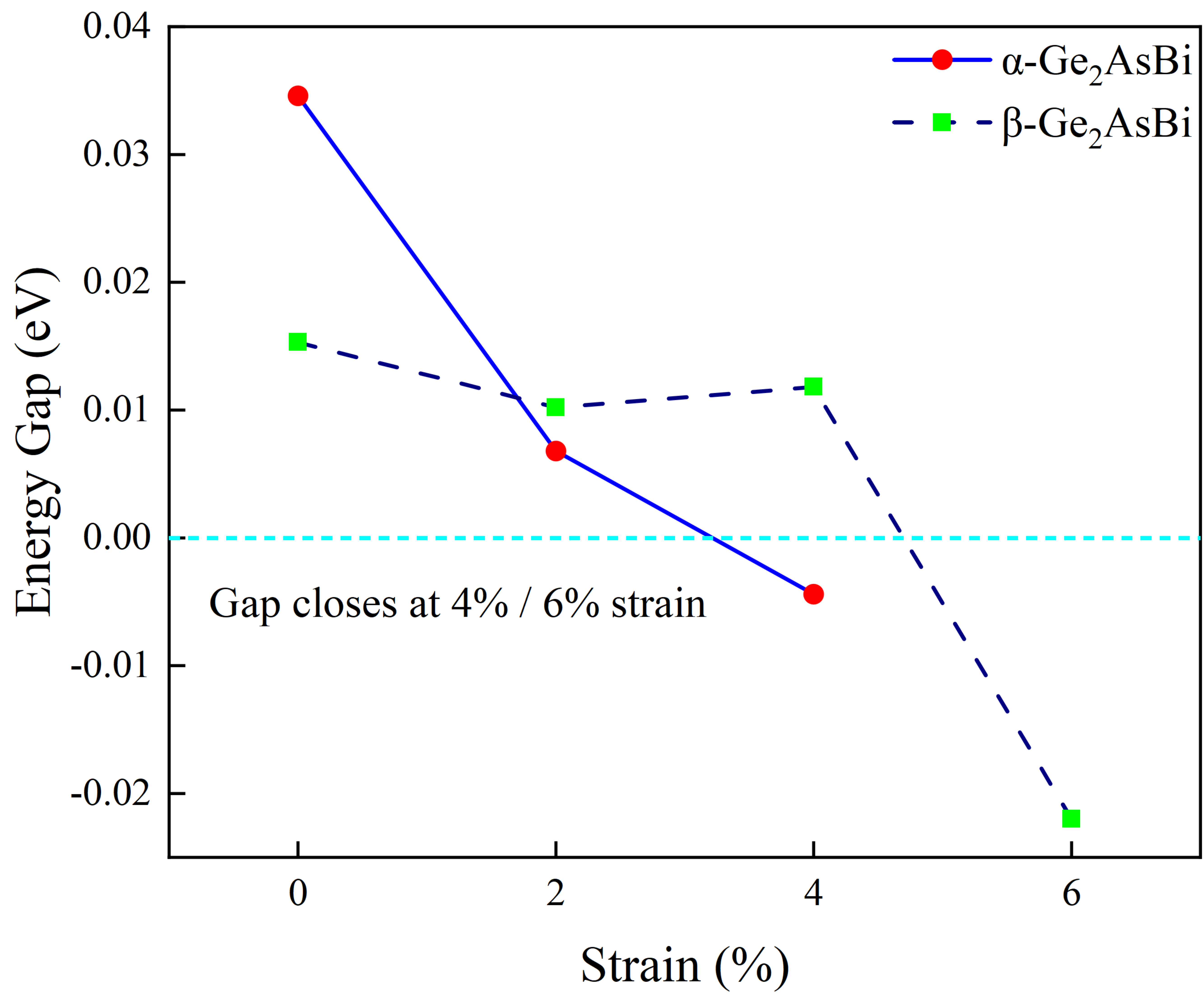}
\caption*{Figure S123. Band gaps under biaxial tension for α-Ge\chemSub{2}AsBi and β-Ge\chemSub{2}AsBi.}
\end{figure}

\vfill
\begin{figure}[H]
\centering
\includegraphics[width=0.68\linewidth,height=59mm,keepaspectratio]{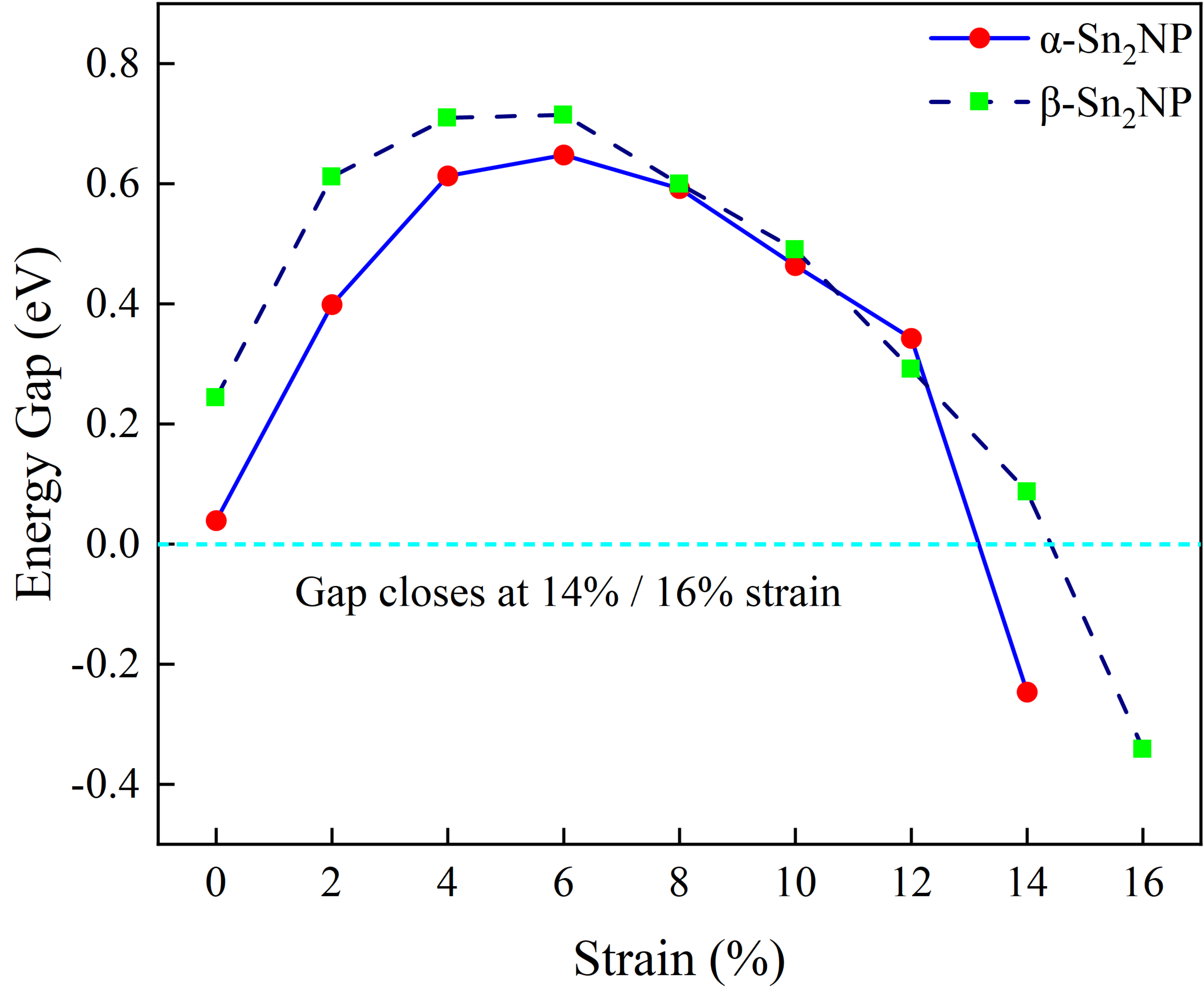}
\caption*{Figure S124. Band gaps under biaxial tension for α-Sn\chemSub{2}NP and β-Sn\chemSub{2}NP.}
\end{figure}

\clearpage
\begin{figure}[H]
\centering
\includegraphics[width=0.68\linewidth,height=59mm,keepaspectratio]{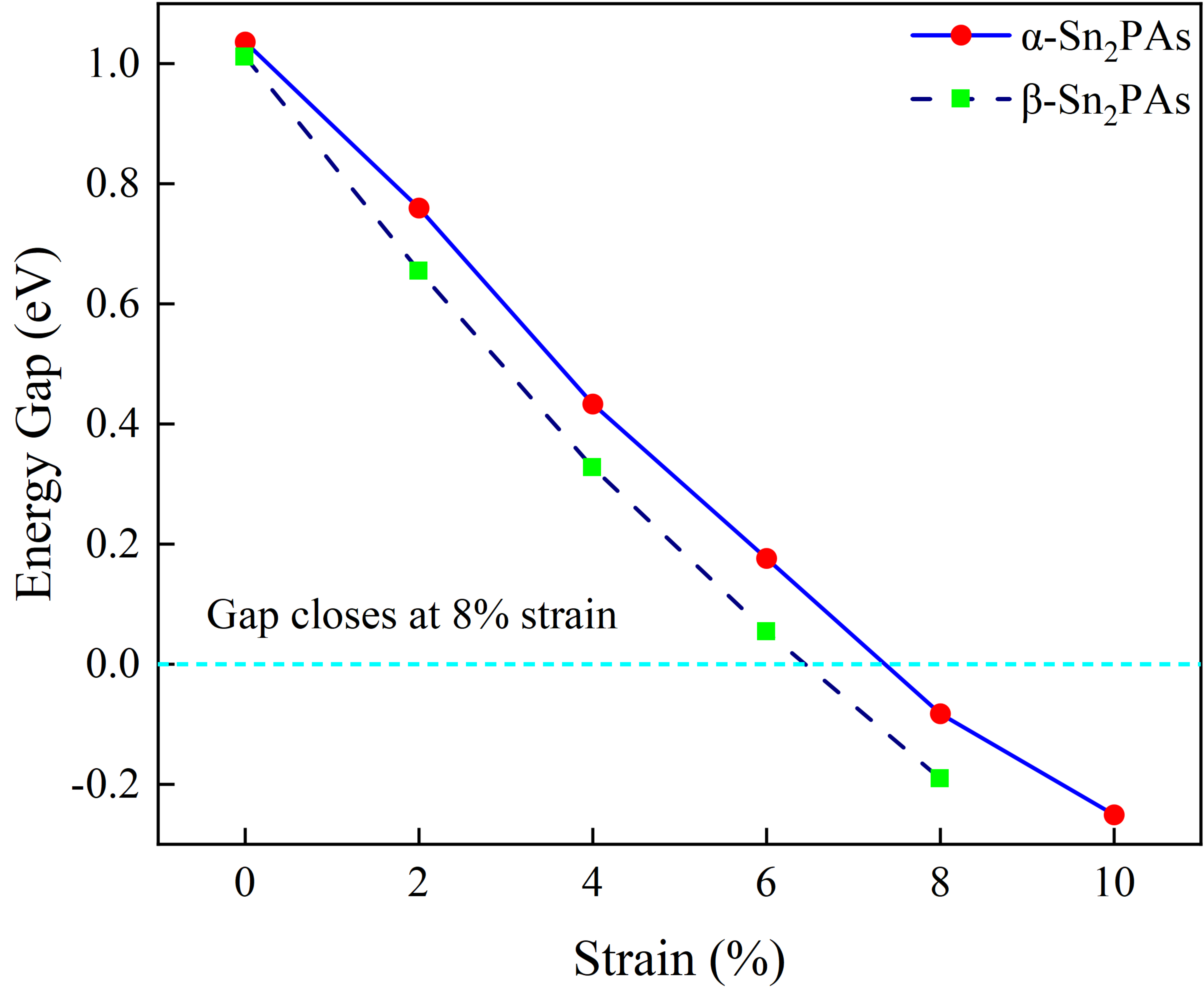}
\caption*{Figure S125. Band gaps under biaxial tension for α-Sn\chemSub{2}PAs and β-Sn\chemSub{2}PAs.}
\end{figure}

\vfill
\begin{figure}[H]
\centering
\includegraphics[width=0.68\linewidth,height=59mm,keepaspectratio]{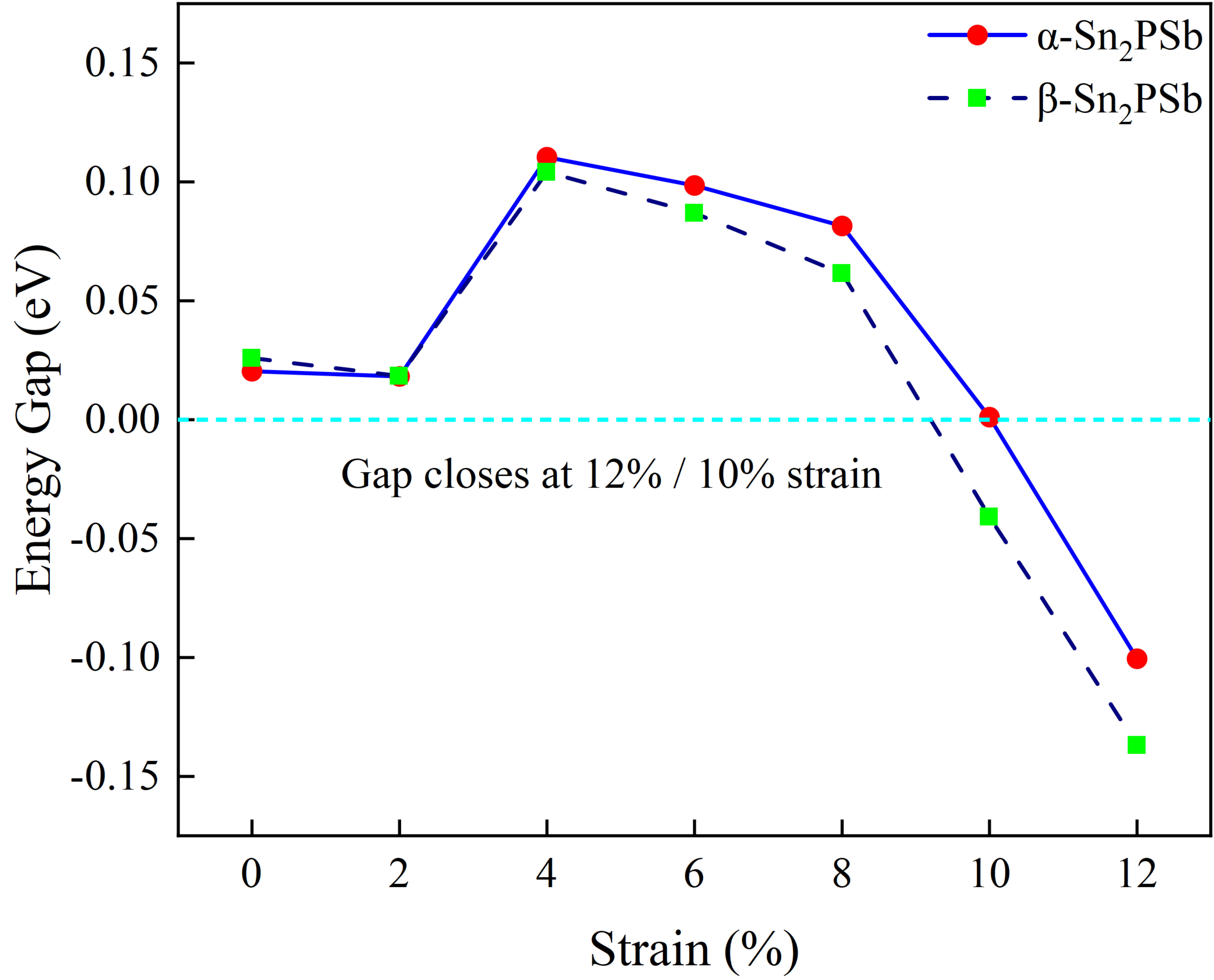}
\caption*{Figure S126. Band gaps under biaxial tension for α-Sn\chemSub{2}PSb and β-Sn\chemSub{2}PSb.}
\end{figure}

\vfill
\begin{figure}[H]
\centering
\includegraphics[width=0.68\linewidth,height=59mm,keepaspectratio]{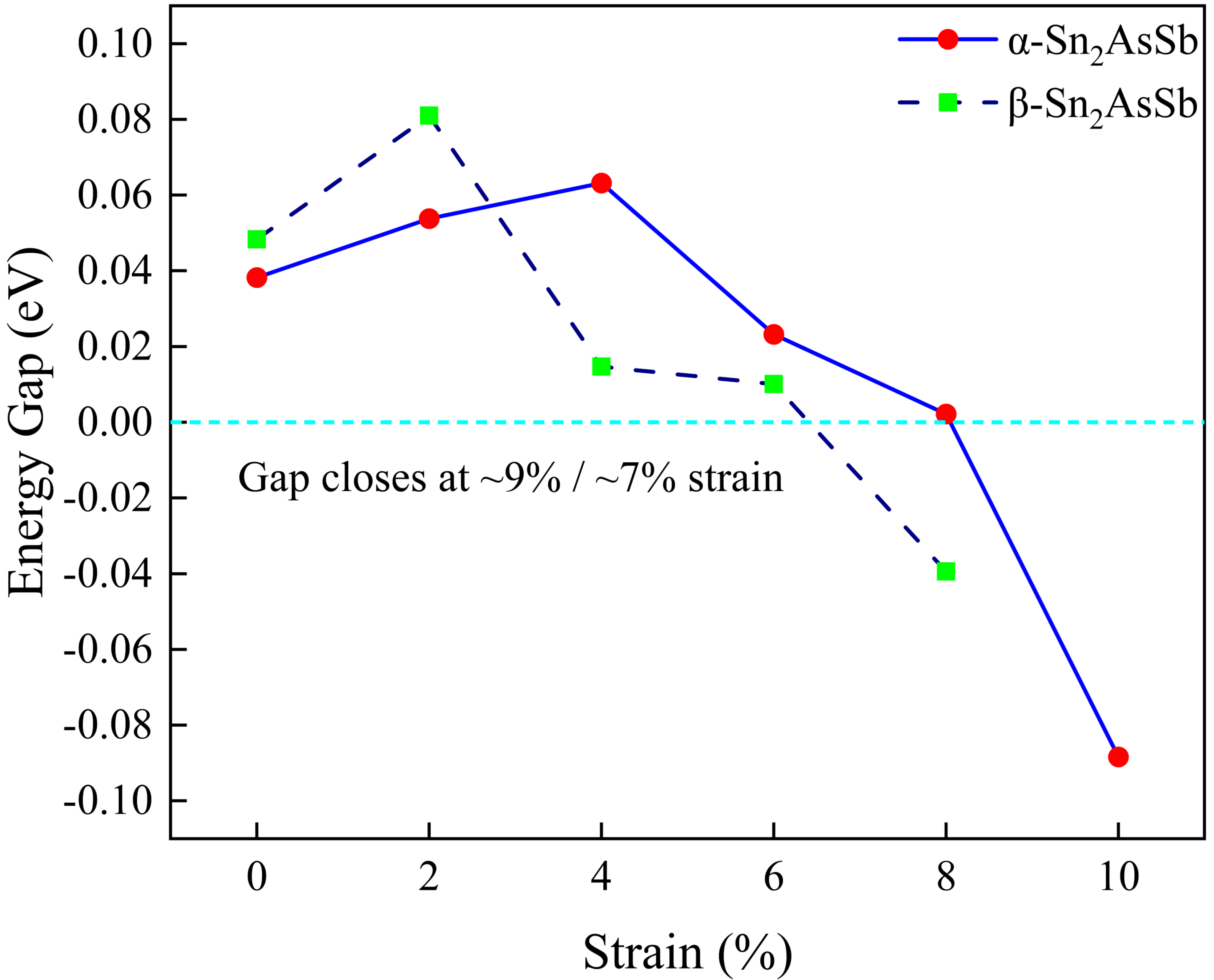}
\caption*{Figure S127. Band gaps under biaxial tension for α-Sn\chemSub{2}AsSb and β-Sn\chemSub{2}AsSb.}
\end{figure}

\clearpage
\begin{figure}[H]
\centering
\includegraphics[width=0.68\linewidth,height=59mm,keepaspectratio]{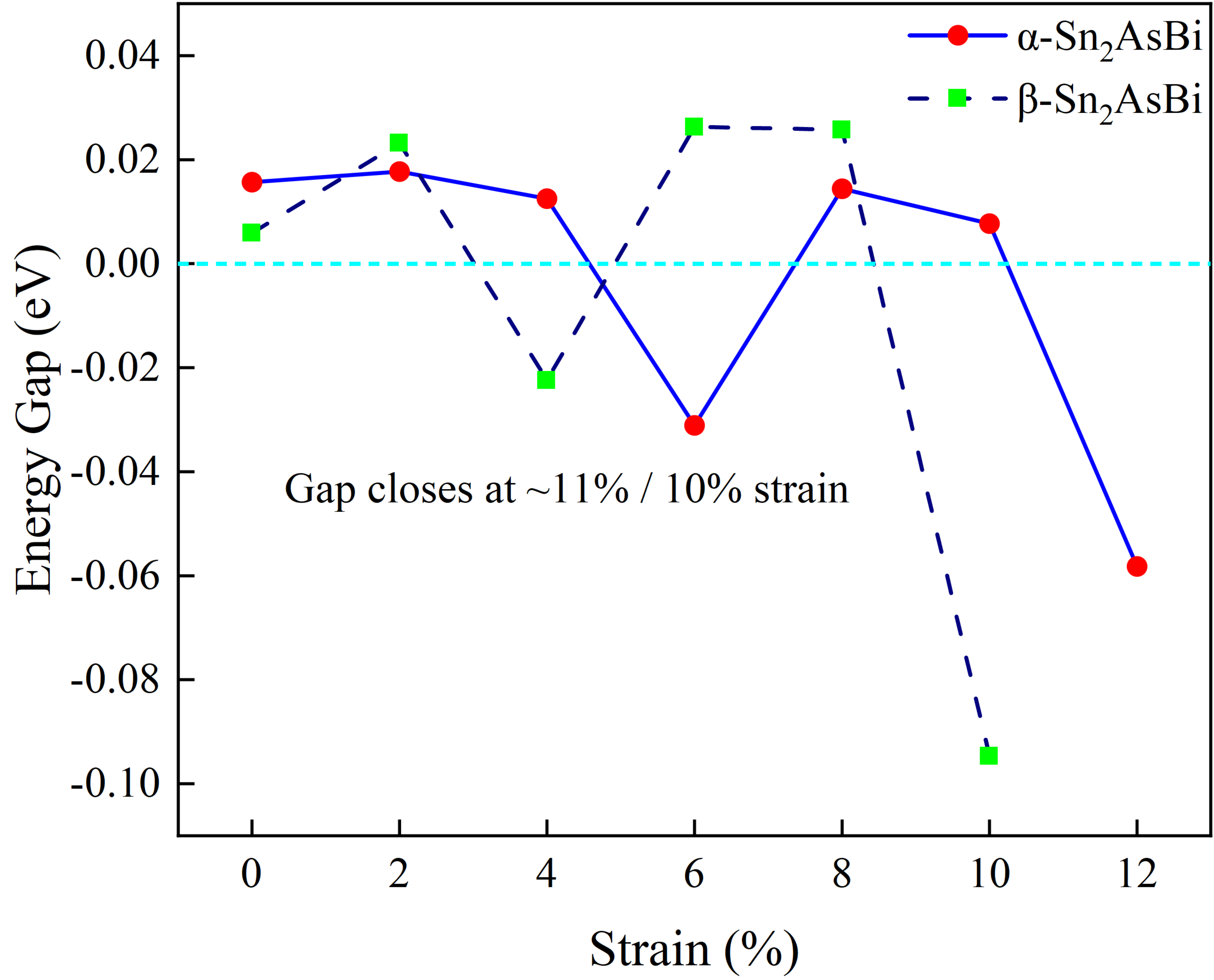}
\caption*{Figure S128. Band gaps of α-~and β-Sn\chemSub{2}AsBi under biaxial tension. Both curves cross zero more than once. The indicated strains refer to the last change from positive to negative on each path.}
\end{figure}

\vfill
\begin{figure}[H]
\centering
\includegraphics[width=0.68\linewidth,height=59mm,keepaspectratio]{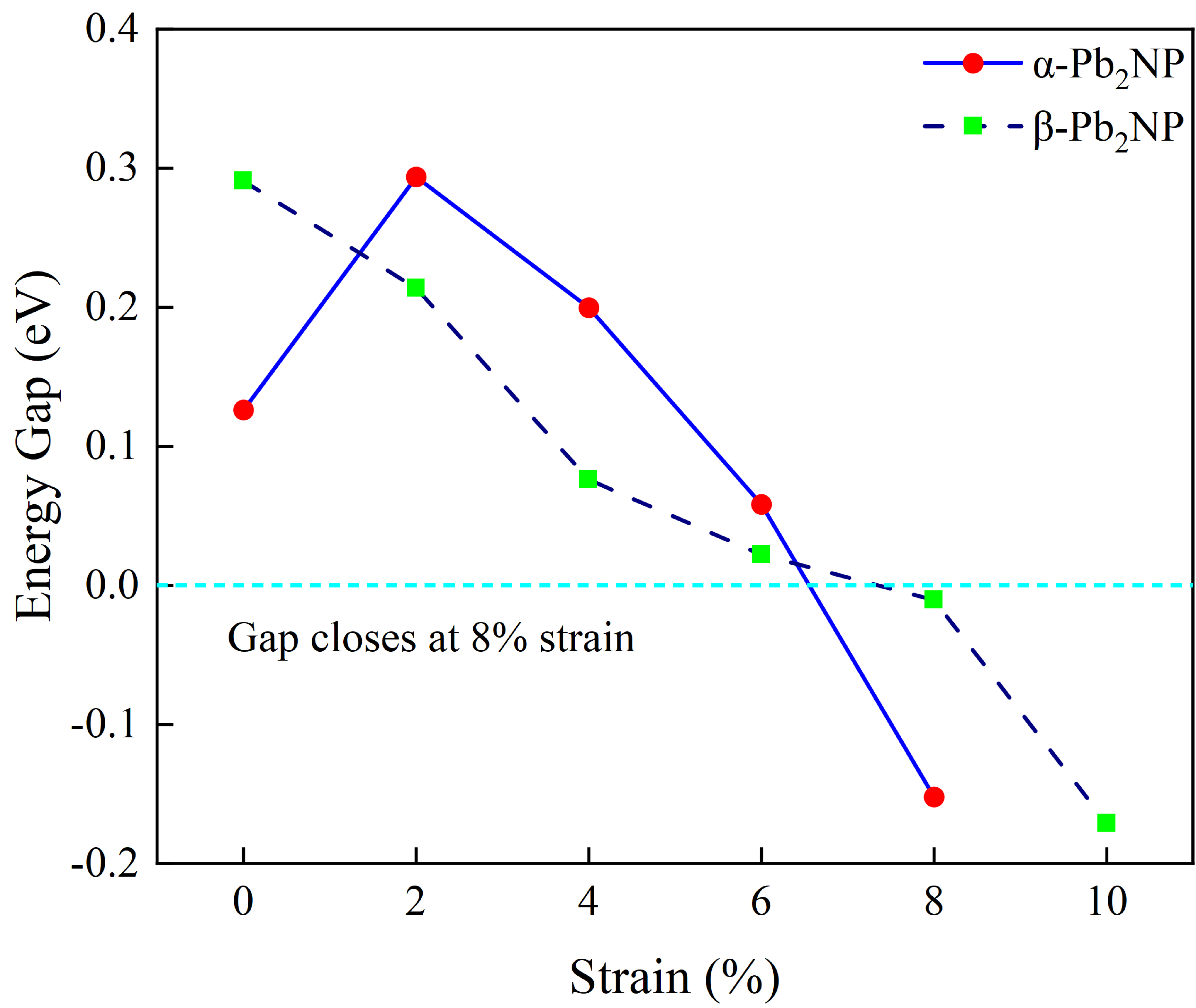}
\caption*{Figure S129. Band gaps under biaxial tension for α-Pb\chemSub{2}NP and β-Pb\chemSub{2}NP.}
\end{figure}

\vfill
\begin{figure}[H]
\centering
\includegraphics[width=0.68\linewidth,height=59mm,keepaspectratio]{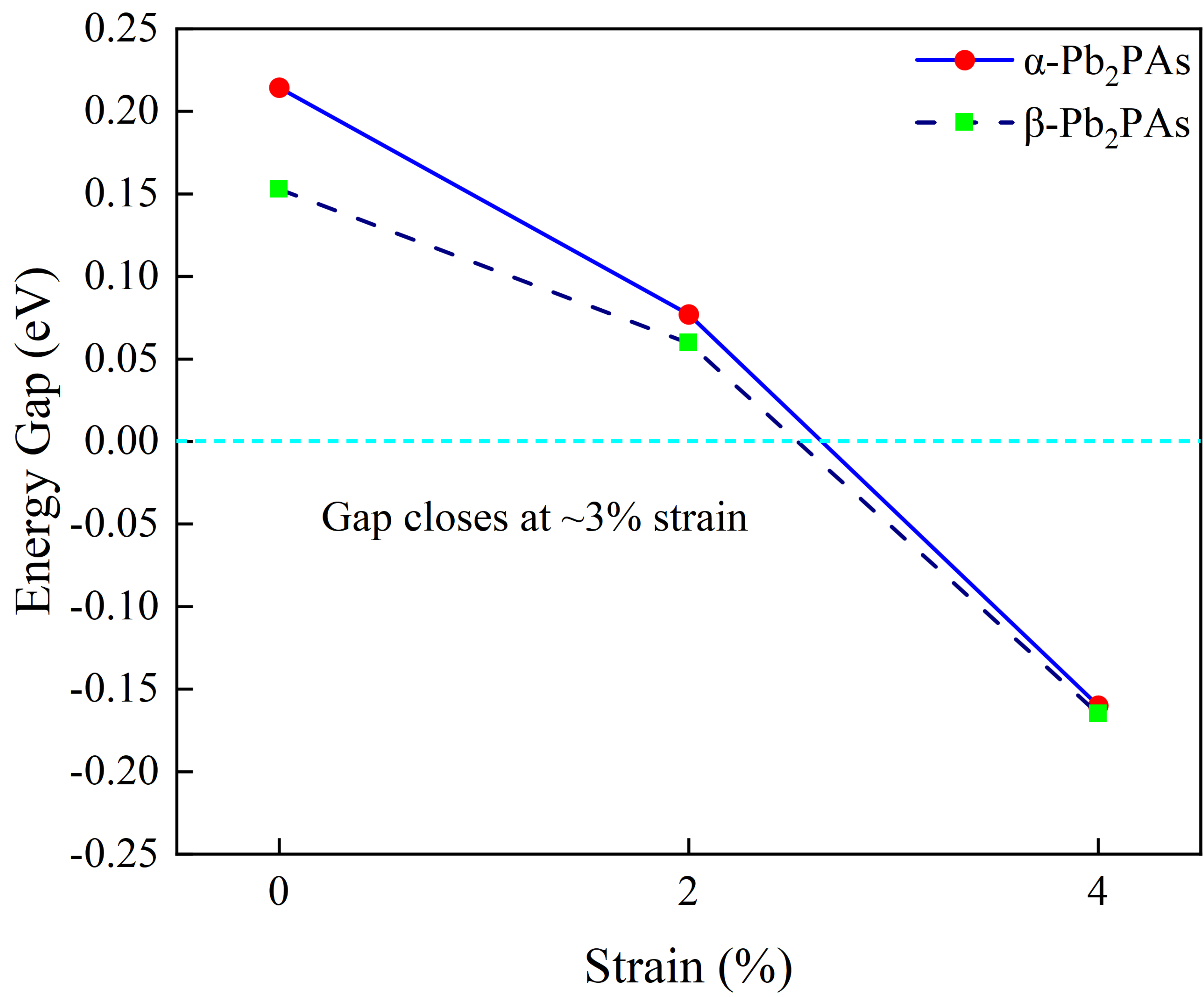}
\caption*{Figure S130. Band gaps under biaxial tension for α-Pb\chemSub{2}PAs and β-Pb\chemSub{2}PAs.}
\end{figure}

\smsection{VII. Optimized structures (POSCAR files)}

\begin{Structure}{POSCAR-α-C\chemSub{2}NP}
1.00000000000000\par
\XYZ{2.2752760020252487}{-1.3136312122491729}{-0.0000000000000000}
\XYZ{2.2752760020245515}{1.3136312122501619}{-0.0000000000000000}
\XYZ{-0.0000000000000000}{-0.0000000000000001}{21.0218081841545867}
\XYZ{C}{N}{P}
\XYZ{2}{1}{1}
Direct\par
\XYZ{0.0000000000000000}{0.0000000000000000}{0.5414316386131115}
\XYZ{-0.0000000000000000}{0.0000000000000000}{0.4680698752653060}
\XYZ{0.3333333333333357}{0.3333333333333357}{0.5664216294036593}
\XYZ{0.3333333333333357}{0.3333333333333357}{0.4240768567180582}
\end{Structure}

\begin{Structure}{POSCAR-β-C\chemSub{2}NP}
1.00000000000000\par
\XYZ{2.2831270782641857}{-1.3181640332291515}{-0.0000000000000001}
\XYZ{2.2831270782634867}{1.3181640332301472}{-0.0000000000000000}
\XYZ{-0.0000000000000003}{0.0000000000000001}{20.8774797768023213}
\XYZ{C}{N}{P}
\XYZ{2}{1}{1}
Direct\par
\XYZ{0.0000000000000000}{0.0000000000000000}{0.5410572303592474}
\XYZ{0.0000000000000000}{-0.0000000000000000}{0.4685540263359304}
\XYZ{0.3333333333333357}{0.3333333333333357}{0.5659014967677172}
\XYZ{0.6666666666666643}{0.6666666666666643}{0.4244872465372398}
\end{Structure}

\begin{Structure}{POSCAR-α-C\chemSub{2}NAs}
1.00000000000000\par
\XYZ{2.3912331895550212}{-1.3805791256841935}{-0.0000000000000001}
\XYZ{2.3912331895545482}{1.3805791256856823}{-0.0000000000000001}
\XYZ{-0.0000000000000001}{-0.0000000000000004}{23.5390022133469010}
\XYZ{C}{N}{As}
\XYZ{2}{1}{1}
Direct\par
\XYZ{0.0000000000000000}{0.0000000000000000}{0.5371343002892550}
\XYZ{-0.0000000000000000}{-0.0000000000000000}{0.4732888917575471}
\XYZ{0.3333333333333357}{0.3333333333333357}{0.5607571923116109}
\XYZ{0.3333333333333357}{0.3333333333333357}{0.4288196156417362}
\end{Structure}

\begin{Structure}{POSCAR-β-C\chemSub{2}NAs}
1.00000000000000\par
\XYZ{2.4010736502637173}{-1.3862605183232966}{-0.0000000000000001}
\XYZ{2.4010736502632062}{1.3862605183247221}{-0.0000000000000000}
\XYZ{0.0000000000000000}{-0.0000000000000008}{23.3464550455407576}
\XYZ{C}{N}{As}
\XYZ{2}{1}{1}
Direct\par
\XYZ{0.0000000000000000}{-0.0000000000000000}{0.5369091887770191}
\XYZ{-0.0000000000000000}{-0.0000000000000000}{0.4736924169616832}
\XYZ{0.3333333333333357}{0.3333333333333357}{0.5602200129464928}
\XYZ{0.6666666666666643}{0.6666666666666643}{0.4291783813149548}
\end{Structure}

\clearpage

\begin{Structure}{POSCAR-α-C\chemSub{2}NSb}
1.00000000000000\par
\XYZ{2.5896080462832272}{-1.4951109080926859}{0.0000000000054972}
\XYZ{2.5896080476627774}{1.4951109088221013}{0.0000000000156706}
\XYZ{-0.0000000000082025}{0.0000000001225593}{37.1985232697389492}
\XYZ{C}{N}{Sb}
\XYZ{2}{1}{1}
Direct\par
\XYZ{0.0000000000000000}{-0.0000000000000000}{0.5236655227553233}
\XYZ{0.0000000000000000}{-0.0000000000000000}{0.4845179627716415}
\XYZ{0.3333333333333357}{0.3333333333333357}{0.5401628162679369}
\XYZ{0.3333333333333357}{0.3333333333333357}{0.4516536980791199}
\end{Structure}

\begin{Structure}{POSCAR-β-C\chemSub{2}NSb}
1.00000000000000\par
\XYZ{2.5995773766301302}{-1.5008666844846805}{0.0000000000055559}
\XYZ{2.5995773744145412}{1.5008666793198520}{-0.0000000000290568}
\XYZ{-0.0000000002551426}{-0.0000000003088560}{36.9137596472166578}
\XYZ{C}{N}{Sb}
\XYZ{2}{1}{1}
Direct\par
\XYZ{-0.0000000000000000}{-0.0000000000000000}{0.5236077508641704}
\XYZ{-0.0000000000000000}{-0.0000000000000000}{0.4847978588430563}
\XYZ{0.3333333333333357}{0.3333333333333357}{0.5397468020617580}
\XYZ{0.6666666666666643}{0.6666666666666643}{0.4518475880502977}
\end{Structure}

\begin{Structure}{POSCAR-α-C\chemSub{2}NBi}
1.00000000000000\par
\XYZ{2.7041921671461280}{-1.5612660756232630}{0.0000000000000438}
\XYZ{2.7041921671422093}{1.5612660756306633}{0.0000000000000370}
\XYZ{-0.0000000000005440}{-0.0000000000000402}{34.1129024060988186}
\XYZ{C}{N}{Bi}
\XYZ{2}{1}{1}
Direct\par
\XYZ{0.0000000000000000}{-0.0000000000000000}{0.5259850390844654}
\XYZ{-0.0000000000000000}{-0.0000000000000000}{0.4841311018765372}
\XYZ{0.3333333333333357}{0.3333333333333357}{0.5446015314429962}
\XYZ{0.3333333333333357}{0.3333333333333357}{0.4452823275876621}
\end{Structure}

\begin{Structure}{POSCAR-β-C\chemSub{2}NBi}
1.00000000000000\par
\XYZ{2.7167865726348541}{-1.5685374386555702}{0.0000000000058170}
\XYZ{2.7167865692020925}{1.5685374313227072}{-0.0000000000346507}
\XYZ{-0.0000000003258056}{-0.0000000004432721}{33.7973567099064667}
\XYZ{C}{N}{Bi}
\XYZ{2}{1}{1}
Direct\par
\XYZ{0.9999999999999503}{0.0000000000000924}{0.5260217749242810}
\XYZ{0.0000000000000213}{0.9999999999999645}{0.4844628042568453}
\XYZ{0.3333333333332789}{0.3333333333334494}{0.5440584311317416}
\XYZ{0.6666666666667496}{0.6666666666664938}{0.4454569895064355}
\end{Structure}

\clearpage

\begin{Structure}{POSCAR-α-C\chemSub{2}PAs}
1.00000000000000\par
\XYZ{2.6020173432388365}{-1.5022754135549574}{0.0000000000000005}
\XYZ{2.6020173432385394}{1.5022754135557992}{0.0000000000000003}
\XYZ{0.0000000000000045}{-0.0000000000000017}{27.4187062664984147}
\XYZ{C}{P}{As}
\XYZ{2}{1}{1}
Direct\par
\XYZ{-0.0000000000000000}{-0.0000000000000000}{0.5291545203885216}
\XYZ{-0.0000000000000000}{-0.0000000000000000}{0.4730381723696432}
\XYZ{0.3333333333333357}{0.3333333333333357}{0.5605458230582451}
\XYZ{0.3333333333333357}{0.3333333333333357}{0.4372614840835854}
\end{Structure}

\begin{Structure}{POSCAR-β-C\chemSub{2}PAs}
1.00000000000000\par
\XYZ{2.6107695524897294}{-1.5073285039220949}{0.0000000000000008}
\XYZ{2.6107695524894177}{1.5073285039228264}{-0.0000000000000023}
\XYZ{0.0000000000000032}{-0.0000000000000297}{27.2351802898404962}
\XYZ{C}{P}{As}
\XYZ{2}{1}{1}
Direct\par
\XYZ{-0.0000000000000000}{0.0000000000000000}{0.5287842575850309}
\XYZ{0.0000000000000000}{0.0000000000000000}{0.4733832326056760}
\XYZ{0.3333333333333357}{0.3333333333333357}{0.5602501794225105}
\XYZ{0.6666666666666643}{0.6666666666666643}{0.4375823302868304}
\end{Structure}

\begin{Structure}{POSCAR-α-C\chemSub{2}PSb}
3.31000000000000\par
\XYZ{0.8308951597642800}{-0.4797175442734908}{0.0000000000001073}
\XYZ{0.8308951597125532}{0.4797175443861907}{-0.0000000000003400}
\XYZ{-0.0000000000018961}{-0.0000000000039140}{9.1888552719340488}
\XYZ{C}{P}{Sb}
\XYZ{2}{1}{1}
Direct\par
\XYZ{0.0000000000000000}{-0.0000000000000000}{0.5273873676577102}
\XYZ{0.0000000000000000}{-0.0000000000000000}{0.4773112080198513}
\XYZ{0.3333333333333357}{0.3333333333333357}{0.5555795668109823}
\XYZ{0.3333333333333357}{0.3333333333333357}{0.4397218573894558}
\end{Structure}

\begin{Structure}{POSCAR-β-C\chemSub{2}PSb}
3.31000000000000\par
\XYZ{0.8337974737879911}{-0.4813931960523978}{0.0000000000001046}
\XYZ{0.8337974737359242}{0.4813931961652114}{-0.0000000000003254}
\XYZ{-0.0000000000018466}{-0.0000000000037932}{9.1249967710843176}
\XYZ{C}{P}{Sb}
\XYZ{2}{1}{1}
Direct\par
\XYZ{-0.0000000000000000}{-0.0000000000000000}{0.5270733961198024}
\XYZ{0.0000000000000000}{0.0000000000000000}{0.4776275297190917}
\XYZ{0.3333333333333357}{0.3333333333333357}{0.5552798592287520}
\XYZ{0.6666666666666643}{0.6666666666666643}{0.4400192148103474}
\end{Structure}

\clearpage

\begin{Structure}{POSCAR-α-C\chemSub{2}PBi}
1.00000000000000\par
\XYZ{2.8352331995819067}{-1.6369226509073462}{0.0000000000000015}
\XYZ{2.8352331995853173}{1.6369226509066841}{0.0000000000000079}
\XYZ{-0.0000000000000367}{0.0000000000000688}{31.0324597981809021}
\XYZ{C}{P}{Bi}
\XYZ{2}{1}{1}
Direct\par
\XYZ{-0.0000000000000000}{-0.0000000000000000}{0.5272477982365896}
\XYZ{0.0000000000000000}{0.0000000000000000}{0.4788611719012708}
\XYZ{0.3333333333333357}{0.3333333333333357}{0.5549954934860457}
\XYZ{0.3333333333333357}{0.3333333333333357}{0.4388955363761751}
\end{Structure}

\begin{Structure}{POSCAR-β-C\chemSub{2}PBi}
1.00000000000000\par
\XYZ{2.8510030613903501}{-1.6460274084098487}{0.0000000000175152}
\XYZ{2.8510030620347986}{1.6460274080230948}{0.0000000000114915}
\XYZ{0.0000000001288941}{-0.0000000000674597}{30.6901067658499116}
\XYZ{C}{P}{Bi}
\XYZ{2}{1}{1}
Direct\par
\XYZ{-0.0000000000000000}{-0.0000000000000000}{0.5269734923300649}
\XYZ{0.0000000000000000}{0.0000000000000000}{0.4791300055286155}
\XYZ{0.3333333333333357}{0.3333333333333357}{0.5548582561491988}
\XYZ{0.6666666666666643}{0.6666666666666643}{0.4390382458333759}
\end{Structure}

\begin{Structure}{POSCAR-α-C\chemSub{2}AsSb}
1.00000000000000\par
\XYZ{2.8303122299199415}{-1.6340815269569307}{0.0000000000000060}
\XYZ{2.8303122299462564}{1.6340815269633311}{0.0000000000000068}
\XYZ{-0.0000000000000228}{-0.0000000000000126}{31.1404638327732037}
\XYZ{C}{As}{Sb}
\XYZ{2}{1}{1}
Direct\par
\XYZ{0.0000000000000000}{0.0000000000000000}{0.5257392092716495}
\XYZ{-0.0000000000000000}{-0.0000000000000000}{0.4769656726276574}
\XYZ{0.3333333333333357}{0.3333333333333357}{0.5562687567058245}
\XYZ{0.3333333333333357}{0.3333333333333357}{0.4410263613957757}
\end{Structure}

\begin{Structure}{POSCAR-β-C\chemSub{2}AsSb}
1.00000000000000\par
\XYZ{2.8438772299275250}{-1.6419132836039994}{0.0000000000001114}
\XYZ{2.8438772299368371}{1.6419132836284065}{0.0000000000001793}
\XYZ{0.0000000000032354}{0.0000000000119454}{30.8440987551372849}
\XYZ{C}{As}{Sb}
\XYZ{2}{1}{1}
Direct\par
\XYZ{0.0000000000000000}{0.0000000000000000}{0.5254632463465596}
\XYZ{0.0000000000000000}{0.0000000000000000}{0.4772659019187744}
\XYZ{0.3333333333333357}{0.3333333333333357}{0.5560229353150785}
\XYZ{0.6666666666666643}{0.6666666666666643}{0.4412479163934475}
\end{Structure}

\clearpage

\begin{Structure}{POSCAR-α-C\chemSub{2}AsBi}
1.00000000000000\par
\XYZ{2.9151540211518103}{-1.6830649589788789}{0.0000000000005961}
\XYZ{2.9151540212759381}{1.6830649590475510}{0.0000000000003138}
\XYZ{0.0000000000060160}{-0.0000000000003340}{29.3542346613398131}
\XYZ{C}{As}{Bi}
\XYZ{2}{1}{1}
Direct\par
\XYZ{-0.0000000000000000}{-0.0000000000000000}{0.5278146043498750}
\XYZ{-0.0000000000000000}{-0.0000000000000000}{0.4767299277489093}
\XYZ{0.3333333333333357}{0.3333333333333357}{0.5600279011762752}
\XYZ{0.3333333333333357}{0.3333333333333357}{0.4354275667011134}
\end{Structure}

\begin{Structure}{POSCAR-β-C\chemSub{2}AsBi}
1.00000000000000\par
\XYZ{2.9319387093986768}{-1.6927556031433153}{-0.0000000000001122}
\XYZ{2.9319387094189620}{1.6927556030738793}{-0.0000000000002233}
\XYZ{0.0000000000007118}{0.0000000000009576}{29.0191039387538758}
\XYZ{C}{As}{Bi}
\XYZ{2}{1}{1}
Direct\par
\XYZ{-0.0000000000000000}{-0.0000000000000000}{0.5274765692836195}
\XYZ{-0.0000000000000000}{-0.0000000000000000}{0.4770871904873829}
\XYZ{0.3333333333333357}{0.3333333333333357}{0.5598781376748256}
\XYZ{0.6666666666666643}{0.6666666666666643}{0.4355581025370543}
\end{Structure}

\begin{Structure}{POSCAR-α-C\chemSub{2}SbBi}
3.31000000000000\par
\XYZ{0.9142161585979294}{-0.5278229452639254}{-0.0000000000000000}
\XYZ{0.9142161585976020}{0.5278229452639016}{-0.0000000000000000}
\XYZ{-0.0000000000000006}{-0.0000000000000005}{7.5902500503193817}
\XYZ{C}{Sb}{Bi}
\XYZ{2}{1}{1}
Direct\par
\XYZ{-0.0000000000000000}{0.0000000000000000}{0.5310318020711733}
\XYZ{-0.0000000000000000}{0.0000000000000000}{0.4709827871602974}
\XYZ{0.3333333333333357}{0.3333333333333357}{0.5739621785353426}
\XYZ{0.3333333333333357}{0.3333333333333357}{0.4240232322332588}
\end{Structure}

\begin{Structure}{POSCAR-β-C\chemSub{2}SbBi}
3.31000000000000\par
\XYZ{0.9187976194999576}{-0.5304680530412006}{-0.0000000000003268}
\XYZ{0.9187976195150436}{0.5304680530219160}{-0.0000000000002361}
\XYZ{-0.0000000000013046}{0.0000000000014567}{8.5047953797567502}
\XYZ{C}{Sb}{Bi}
\XYZ{2}{1}{1}
Direct\par
\XYZ{-0.0000000000000000}{0.0000000000000000}{0.5268785184087679}
\XYZ{-0.0000000000000000}{-0.0000000000000000}{0.4748935704203457}
\XYZ{0.3333333333333357}{0.3333333333333357}{0.5654069281341291}
\XYZ{0.6666666666666643}{0.6666666666666643}{0.4328209830106347}
\end{Structure}

\clearpage

\begin{Structure}{POSCAR-α-Si\chemSub{2}NP}
1.00000000000000\par
\XYZ{2.7268162207797113}{-1.5743280790934759}{0.0000000000000424}
\XYZ{2.7268162207835007}{1.5743280790944734}{0.0000000000000266}
\XYZ{0.0000000000000304}{-0.0000000000000703}{33.0431963966175672}
\XYZ{Si}{N}{P}
\XYZ{2}{1}{1}
Direct\par
\XYZ{0.0000000000000000}{-0.0000000000000000}{0.5417790155967060}
\XYZ{-0.0000000000000000}{0.0000000000000000}{0.4696811870470484}
\XYZ{0.3333333333333357}{0.3333333333333357}{0.5553870437776270}
\XYZ{0.3333333333333357}{0.3333333333333357}{0.4331527535794708}
\end{Structure}

\begin{Structure}{POSCAR-β-Si\chemSub{2}NP}
1.00000000000000\par
\XYZ{2.7597637636216419}{-1.5933503518215442}{0.0000000000000463}
\XYZ{2.7597637636259447}{1.5933503518231191}{0.0000000000000282}
\XYZ{0.0000000000000959}{-0.0000000000001136}{32.2589311291841483}
\XYZ{Si}{N}{P}
\XYZ{2}{1}{1}
Direct\par
\XYZ{0.0000000000000000}{-0.0000000000000000}{0.5420477904769853}
\XYZ{0.0000000000000000}{0.0000000000000000}{0.4690144742966805}
\XYZ{0.3333333333333357}{0.3333333333333357}{0.5556835082077660}
\XYZ{0.6666666666666643}{0.6666666666666643}{0.4332542270192302}
\end{Structure}

\begin{Structure}{POSCAR-α-Si\chemSub{2}NAs}
1.00000000000000\par
\XYZ{2.8084964169632460}{-1.6214861623530279}{0.0000000000000053}
\XYZ{2.8084964169637154}{1.6214861623518546}{-0.0000000000000022}
\XYZ{-0.0000000000000033}{0.0000000000000818}{35.0434672928357500}
\XYZ{Si}{N}{As}
\XYZ{2}{1}{1}
Direct\par
\XYZ{-0.0000000000000000}{0.0000000000000000}{0.5404684446448976}
\XYZ{-0.0000000000000000}{-0.0000000000000000}{0.4727624376596629}
\XYZ{0.3333333333333357}{0.3333333333333357}{0.5520604367065927}
\XYZ{0.3333333333333357}{0.3333333333333357}{0.4347086809888417}
\end{Structure}

\begin{Structure}{POSCAR-β-Si\chemSub{2}NAs}
1.00000000000000\par
\XYZ{2.7737806081190430}{-1.6014429807715298}{0.0000000000000048}
\XYZ{2.7737806081195351}{1.6014429807704240}{-0.0000000000000022}
\XYZ{-0.0000000000000084}{0.0000000000000866}{35.9261437188602741}
\XYZ{Si}{N}{As}
\XYZ{2}{1}{1}
Direct\par
\XYZ{0.0000000000000000}{0.0000000000000000}{0.5394921981207436}
\XYZ{-0.0000000000000000}{-0.0000000000000000}{0.4737569314048643}
\XYZ{0.3333333333333357}{0.3333333333333357}{0.5510107554534120}
\XYZ{0.6666666666666643}{0.6666666666666643}{0.4357401150209668}
\end{Structure}

\clearpage

\begin{Structure}{POSCAR-α-Si\chemSub{2}NSb}
1.00000000000000\par
\XYZ{2.5554668456785881}{-1.4753994712445735}{-0.0000000000000039}
\XYZ{2.5554668457392662}{1.4753994714197158}{-0.0000000000000047}
\XYZ{-0.0000000000000281}{-0.0000000000000095}{42.3266908779921849}
\XYZ{Si}{N}{Sb}
\XYZ{2}{1}{1}
Direct\par
\XYZ{0.0000000000000000}{-0.0000000000000000}{0.5427728244963947}
\XYZ{0.0000000000000000}{-0.0000000000000000}{0.4858231191366369}
\XYZ{0.3333333333333357}{0.3333333333333357}{0.5555080980624214}
\XYZ{0.3333333333333357}{0.3333333333333357}{0.4158959582731410}
\end{Structure}

\begin{Structure}{POSCAR-β-Si\chemSub{2}NSb}
1.00000000000000\par
\XYZ{2.5537439068453329}{-1.4744047320443494}{-0.0000000000000037}
\XYZ{2.5537439068976364}{1.4744047322049643}{-0.0000000000000042}
\XYZ{-0.0000000000000196}{-0.0000000000000091}{42.3838233886164559}
\XYZ{Si}{N}{Sb}
\XYZ{2}{1}{1}
Direct\par
\XYZ{-0.0000000000000000}{-0.0000000000000000}{0.5425308777377366}
\XYZ{-0.0000000000000000}{-0.0000000000000000}{0.4854754194890895}
\XYZ{0.3333333333333357}{0.3333333333333357}{0.5553253892375302}
\XYZ{0.6666666666666643}{0.6666666666666643}{0.4166683135042478}
\end{Structure}

\begin{Structure}{POSCAR-α-Si\chemSub{2}NBi}
1.00000000000000\par
\XYZ{2.6121688403113019}{-1.5081363831339516}{0.0000000000000013}
\XYZ{2.6121688405667789}{1.5081363836483237}{0.0000000000000022}
\XYZ{0.0000000000000593}{-0.0000000000000149}{40.5090752252689157}
\XYZ{Si}{N}{Bi}
\XYZ{2}{1}{1}
Direct\par
\XYZ{0.0000000000000000}{0.0000000000000000}{0.5455161929332123}
\XYZ{0.0000000000000000}{0.0000000000000000}{0.4860954733634335}
\XYZ{0.3333333333333357}{0.3333333333333357}{0.5582368896795626}
\XYZ{0.3333333333333357}{0.3333333333333357}{0.4101514439923620}
\end{Structure}

\begin{Structure}{POSCAR-β-Si\chemSub{2}NBi}
1.00000000000000\par
\XYZ{2.6120105317341502}{-1.5080449836252408}{0.0000000000000002}
\XYZ{2.6120105319191200}{1.5080449840173833}{0.0000000000000002}
\XYZ{0.0000000000000516}{0.0000000000000150}{40.5139857196919877}
\XYZ{Si}{N}{Bi}
\XYZ{2}{1}{1}
Direct\par
\XYZ{-0.0000000000000000}{-0.0000000000000000}{0.5450021136074048}
\XYZ{-0.0000000000000000}{0.0000000000000000}{0.4854625274847261}
\XYZ{0.3333333333333357}{0.3333333333333357}{0.5577920242782055}
\XYZ{0.6666666666666643}{0.6666666666666643}{0.4117433345982189}
\end{Structure}

\clearpage

\begin{Structure}{POSCAR-α-Si\chemSub{2}PAs}
1.00000000000000\par
\XYZ{3.1251302025605034}{-1.8042947637045286}{-0.0000000000000000}
\XYZ{3.1251302025608356}{1.8042947637032902}{-0.0000000000000000}
\XYZ{0.0000000000000003}{-0.0000000000000001}{28.3020951004215675}
\XYZ{Si}{P}{As}
\XYZ{2}{1}{1}
Direct\par
\XYZ{0.0000000000000000}{0.0000000000000000}{0.5431871214254247}
\XYZ{-0.0000000000000000}{-0.0000000000000000}{0.4595237090785957}
\XYZ{0.3333333333333357}{0.3333333333333357}{0.5780947699899379}
\XYZ{0.3333333333333357}{0.3333333333333357}{0.4191943995060469}
\end{Structure}

\begin{Structure}{POSCAR-β-Si\chemSub{2}PAs}
1.00000000000000\par
\XYZ{3.1378661357777204}{-1.8116478581728521}{-0.0000000000000681}
\XYZ{3.1378661357773998}{1.8116478581691113}{-0.0000000000000952}
\XYZ{-0.0000000000007089}{-0.0000000000007590}{28.0728169380752135}
\XYZ{Si}{P}{As}
\XYZ{2}{1}{1}
Direct\par
\XYZ{-0.0000000000000000}{0.0000000000000000}{0.5430370891326713}
\XYZ{-0.0000000000000000}{-0.0000000000000000}{0.4596540396605515}
\XYZ{0.3333333333333357}{0.3333333333333357}{0.5777459375863782}
\XYZ{0.6666666666666643}{0.6666666666666643}{0.4195629336215183}
\end{Structure}

\begin{Structure}{POSCAR-α-Si\chemSub{2}PSb}
1.00000000000000\par
\XYZ{3.2587941853478544}{-1.8814657001441462}{-0.0000000000000001}
\XYZ{3.2587941853478393}{1.8814657001441704}{0.0000000000000001}
\XYZ{-0.0000000000000002}{0.0000000000000006}{30.6172899705644177}
\XYZ{Si}{P}{Sb}
\XYZ{2}{1}{1}
Direct\par
\XYZ{-0.0000000000000000}{-0.0000000000000000}{0.5417114821056924}
\XYZ{0.0000000000000000}{0.0000000000000000}{0.4646758377711065}
\XYZ{0.3333333333333357}{0.3333333333333357}{0.5724597911009269}
\XYZ{0.3333333333333357}{0.3333333333333357}{0.4211528890222979}
\end{Structure}

\begin{Structure}{POSCAR-β-Si\chemSub{2}PSb}
1.00000000000000\par
\XYZ{3.2671741407263268}{-1.8863038696377157}{-0.0000000000000000}
\XYZ{3.2671741407263073}{1.8863038696377386}{0.0000000000000003}
\XYZ{-0.0000000000000010}{-0.0000000000000009}{30.4604311847487672}
\XYZ{Si}{P}{Sb}
\XYZ{2}{1}{1}
Direct\par
\XYZ{0.0000000000000000}{0.0000000000000000}{0.5415337045132730}
\XYZ{0.0000000000000000}{0.0000000000000000}{0.4649461129668683}
\XYZ{0.3333333333333357}{0.3333333333333357}{0.5719913761567312}
\XYZ{0.6666666666666643}{0.6666666666666643}{0.4215288063631478}
\end{Structure}

\clearpage

\begin{Structure}{POSCAR-α-Si\chemSub{2}PBi}
1.00000000000000\par
\XYZ{3.2993754017538159}{-1.9048952763741835}{-0.0000000000000001}
\XYZ{3.2993754017534811}{1.9048952763716576}{0.0000000000000000}
\XYZ{0.0000000000000011}{0.0000000000000001}{25.3916751747092704}
\XYZ{Si}{P}{Bi}
\XYZ{2}{1}{1}
Direct\par
\XYZ{-0.0000000000000000}{-0.0000000000000000}{0.5516643237097113}
\XYZ{0.0000000000000000}{0.0000000000000000}{0.4590248940224876}
\XYZ{0.3333333333333357}{0.3333333333333357}{0.5875399920560134}
\XYZ{0.3333333333333357}{0.3333333333333357}{0.4017707902117960}
\end{Structure}

\begin{Structure}{POSCAR-β-Si\chemSub{2}PBi}
1.00000000000000\par
\XYZ{3.3222527129162804}{-1.9181034981251226}{-0.0000000000000053}
\XYZ{3.3222527129181878}{1.9181034981241614}{-0.0000000000000090}
\XYZ{0.0000000000000051}{0.0000000000000183}{25.0431807861455091}
\XYZ{Si}{P}{Bi}
\XYZ{2}{1}{1}
Direct\par
\XYZ{-0.0000000000000000}{0.0000000000000000}{0.5515158149836628}
\XYZ{0.0000000000000000}{-0.0000000000000000}{0.4586544419212338}
\XYZ{0.3333333333333357}{0.3333333333333357}{0.5878309728214354}
\XYZ{0.6666666666666643}{0.6666666666666643}{0.4019987702730053}
\end{Structure}

\begin{Structure}{POSCAR-α-Si\chemSub{2}AsSb}
1.00000000000000\par
\XYZ{3.3356500197300569}{-1.9258384368304808}{-0.0000000000000010}
\XYZ{3.3356500197294663}{1.9258384368276622}{-0.0000000000000010}
\XYZ{0.0000000000000000}{0.0000000000000016}{24.8424178756879961}
\XYZ{Si}{As}{Sb}
\XYZ{2}{1}{1}
Direct\par
\XYZ{-0.0000000000000000}{-0.0000000000000000}{0.5498292300742855}
\XYZ{-0.0000000000000000}{-0.0000000000000000}{0.4549114824024842}
\XYZ{0.3333333333333357}{0.3333333333333357}{0.5924304194934508}
\XYZ{0.3333333333333357}{0.3333333333333357}{0.4028288680298035}
\end{Structure}

\begin{Structure}{POSCAR-β-Si\chemSub{2}AsSb}
1.00000000000000\par
\XYZ{3.3470358449260718}{-1.9324120460838508}{0.0000000000000025}
\XYZ{3.3470358449239010}{1.9324120460799834}{0.0000000000000043}
\XYZ{0.0000000000000666}{0.0000000000000481}{24.6736892789118087}
\XYZ{Si}{As}{Sb}
\XYZ{2}{1}{1}
Direct\par
\XYZ{0.0000000000000000}{0.0000000000000000}{0.5496599497980096}
\XYZ{-0.0000000000000000}{-0.0000000000000000}{0.4551190764142962}
\XYZ{0.3333333333333357}{0.3333333333333357}{0.5920771058170181}
\XYZ{0.6666666666666643}{0.6666666666666643}{0.4031438679709941}
\end{Structure}

\clearpage

\begin{Structure}{POSCAR-α-Si\chemSub{2}AsBi}
1.00000000000000\par
\XYZ{3.3945197571198267}{-1.9598268955806073}{0.0000000000000006}
\XYZ{3.3945197571178927}{1.9598268955752614}{-0.0000000000000003}
\XYZ{0.0000000000000018}{-0.0000000000000006}{23.9882262686522054}
\XYZ{Si}{As}{Bi}
\XYZ{2}{1}{1}
Direct\par
\XYZ{0.0000000000000000}{-0.0000000000000000}{0.5525896574905392}
\XYZ{0.0000000000000000}{-0.0000000000000000}{0.4546126607451336}
\XYZ{0.3333333333333357}{0.3333333333333357}{0.5959437536259675}
\XYZ{0.3333333333333357}{0.3333333333333357}{0.3968539281383563}
\end{Structure}

\begin{Structure}{POSCAR-β-Si\chemSub{2}AsBi}
1.00000000000000\par
\XYZ{3.4058912557076946}{-1.9663922333755299}{0.0000000000000009}
\XYZ{3.4058912557043595}{1.9663922333679633}{0.0000000000000016}
\XYZ{0.0000000000000141}{0.0000000000000044}{23.8283111789438422}
\XYZ{Si}{As}{Bi}
\XYZ{2}{1}{1}
Direct\par
\XYZ{-0.0000000000000000}{-0.0000000000000000}{0.5524190445561732}
\XYZ{0.0000000000000000}{0.0000000000000000}{0.4548048753274908}
\XYZ{0.3333333333333357}{0.3333333333333357}{0.5956133979860035}
\XYZ{0.6666666666666643}{0.6666666666666643}{0.3971626821303870}
\end{Structure}

\begin{Structure}{POSCAR-α-Si\chemSub{2}SbBi}
1.00000000000000\par
\XYZ{3.5399794809086718}{-2.0438081062284805}{-0.0000000000000000}
\XYZ{3.5399794809085363}{2.0438081062283389}{-0.0000000000000001}
\XYZ{-0.0000000000000012}{0.0000000000000000}{25.9465203451605362}
\XYZ{Si}{Sb}{Bi}
\XYZ{2}{1}{1}
Direct\par
\XYZ{0.0000000000000000}{0.0000000000000000}{0.5464454658673801}
\XYZ{0.0000000000000000}{0.0000000000000000}{0.4557032135966507}
\XYZ{0.3333333333333357}{0.3333333333333357}{0.5927811145084231}
\XYZ{0.3333333333333357}{0.3333333333333357}{0.4050702060275691}
\end{Structure}

\begin{Structure}{POSCAR-β-Si\chemSub{2}SbBi}
1.00000000000000\par
\XYZ{3.5522760708385470}{-2.0509075457346397}{-0.0000000000000004}
\XYZ{3.5522760708383796}{2.0509075457346362}{-0.0000000000000005}
\XYZ{-0.0000000000000038}{0.0000000000000008}{25.7671978517134406}
\XYZ{Si}{Sb}{Bi}
\XYZ{2}{1}{1}
Direct\par
\XYZ{-0.0000000000000000}{0.0000000000000000}{0.5462702247517380}
\XYZ{0.0000000000000000}{0.0000000000000000}{0.4558803676940780}
\XYZ{0.3333333333333357}{0.3333333333333357}{0.5924805322967556}
\XYZ{0.6666666666666643}{0.6666666666666643}{0.4053688752574019}
\end{Structure}

\clearpage

\begin{Structure}{POSCAR-α-Ge\chemSub{2}NP}
1.00000000000000\par
\XYZ{2.9278323895640228}{-1.6903848182594576}{-0.0000000000000004}
\XYZ{2.9278323895639482}{1.6903848182601511}{-0.0000000000000031}
\XYZ{-0.0000000000000316}{-0.0000000000000216}{31.7133594349651879}
\XYZ{Ge}{N}{P}
\XYZ{2}{1}{1}
Direct\par
\XYZ{-0.0000000000000000}{0.0000000000000000}{0.5452262222354733}
\XYZ{-0.0000000000000000}{-0.0000000000000000}{0.4653885044968479}
\XYZ{0.3333333333333357}{0.3333333333333357}{0.5613378487689278}
\XYZ{0.3333333333333357}{0.3333333333333357}{0.4280294445148023}
\end{Structure}

\begin{Structure}{POSCAR-β-Ge\chemSub{2}NP}
1.00000000000000\par
\XYZ{2.9410904128140554}{-1.6980393415523878}{-0.0000000000000082}
\XYZ{2.9410904128141211}{1.6980393415530926}{-0.0000000000000029}
\XYZ{-0.0000000000001508}{0.0000000000000021}{31.4280851193339856}
\XYZ{Ge}{N}{P}
\XYZ{2}{1}{1}
Direct\par
\XYZ{0.0000000000000000}{0.0000000000000000}{0.5454454716062553}
\XYZ{0.0000000000000000}{0.0000000000000000}{0.4656528196784463}
\XYZ{0.3333333333333357}{0.3333333333333357}{0.5603806031283328}
\XYZ{0.6666666666666643}{0.6666666666666643}{0.4285031256025411}
\end{Structure}

\begin{Structure}{POSCAR-α-Ge\chemSub{2}NAs}
1.00000000000000\par
\XYZ{2.9408600649110745}{-1.6979234393808529}{-0.0000000000000014}
\XYZ{2.9408747119069085}{1.6978975409548860}{-0.0000000000000034}
\XYZ{0.0000000000000341}{-0.0000000000000060}{36.4953804953868044}
\XYZ{Ge}{N}{As}
\XYZ{2}{1}{1}
Direct\par
\XYZ{0.0000000000000000}{-0.0000000000000000}{0.5412266233459121}
\XYZ{-0.0000000000000000}{-0.0000000000000000}{0.4711648520550187}
\XYZ{0.3333333333333357}{0.3333333333333357}{0.5546932168745271}
\XYZ{0.3333333333333357}{0.3333333333333357}{0.4329153077244692}
\end{Structure}

\begin{Structure}{POSCAR-β-Ge\chemSub{2}NAs}
1.00000000000000\par
\XYZ{2.9591160550796354}{-1.7084636463029943}{-0.0000000000000318}
\XYZ{2.9591304500607087}{1.7084369931179946}{-0.0000000000000676}
\XYZ{0.0000000000005063}{-0.0000000000014492}{36.0464682384134107}
\XYZ{Ge}{N}{As}
\XYZ{2}{1}{1}
Direct\par
\XYZ{0.0000000000000000}{-0.0000000000000000}{0.5414780579084325}
\XYZ{0.0000000000000000}{-0.0000000000000000}{0.4710777138995572}
\XYZ{0.3333333333333357}{0.3333333333333357}{0.5544194950380420}
\XYZ{0.6666666666666643}{0.6666666666666643}{0.4330247331547834}
\end{Structure}

\clearpage

\begin{Structure}{POSCAR-α-Ge\chemSub{2}NSb}
1.00000000000000\par
\XYZ{2.7080918932956539}{-1.5635175834776669}{0.0000000000000259}
\XYZ{2.7080918932168077}{1.5635175836264736}{0.0000000000000144}
\XYZ{0.0000000000001113}{-0.0000000000003324}{48.6811512953197578}
\XYZ{Ge}{N}{Sb}
\XYZ{2}{1}{1}
Direct\par
\XYZ{-0.0000000000000000}{0.0000000000000000}{0.5376915502660381}
\XYZ{0.0000000000000000}{-0.0000000000000000}{0.4830534046682402}
\XYZ{0.3333333333333357}{0.3333333333333357}{0.5512519790289314}
\XYZ{0.3333333333333357}{0.3333333333333357}{0.4281574458573053}
\end{Structure}

\begin{Structure}{POSCAR-β-Ge\chemSub{2}NSb}
1.00000000000000\par
\XYZ{2.7068973408180352}{-1.5628279083911558}{0.0000000000003011}
\XYZ{2.7068973407424366}{1.5628279084444683}{-0.0000000000004568}
\XYZ{0.0000000000119842}{0.0000000000151855}{37.7234363583560750}
\XYZ{Ge}{N}{Sb}
\XYZ{2}{1}{1}
Direct\par
\XYZ{0.0000000000000000}{0.0000000000000000}{0.5483760409319869}
\XYZ{0.0000000000000000}{0.0000000000000000}{0.4779032121986903}
\XYZ{0.3333333333333357}{0.3333333333333357}{0.5660479655888084}
\XYZ{0.6666666666666643}{0.6666666666666643}{0.4076727812441484}
\end{Structure}

\begin{Structure}{POSCAR-α-Ge\chemSub{2}NBi}
1.00000000000000\par
\XYZ{2.7615703260347062}{-1.5943933705038302}{0.0000000000000037}
\XYZ{2.7615703214031990}{1.5943933625577480}{0.0000000000000210}
\XYZ{0.0000000000000881}{0.0000000000002422}{36.2445410574593154}
\XYZ{Ge}{N}{Bi}
\XYZ{2}{1}{1}
Direct\par
\XYZ{-0.0000000000000000}{0.0000000000000000}{0.5511045634357071}
\XYZ{-0.0000000000000000}{0.0000000000000000}{0.4780528017687964}
\XYZ{0.3333333333333357}{0.3333333333333357}{0.5683868451206632}
\XYZ{0.3333333333333357}{0.3333333333333357}{0.4024557896433603}
\end{Structure}

\begin{Structure}{POSCAR-β-Ge\chemSub{2}NBi}
1.00000000000000\par
\XYZ{2.7570248396900960}{-1.5917690327655392}{0.0000000000001765}
\XYZ{2.7570248352521745}{1.5917690251366530}{0.0000000000001524}
\XYZ{-0.0000000000003035}{0.0000000000000815}{36.3641517820875606}
\XYZ{Ge}{N}{Bi}
\XYZ{2}{1}{1}
Direct\par
\XYZ{0.0000000000000000}{0.0000000000000000}{0.5508241188402972}
\XYZ{0.0000000000000000}{0.0000000000000000}{0.4781000947452118}
\XYZ{0.3333333333333357}{0.3333333333333357}{0.5683442148030849}
\XYZ{0.6666666666666643}{0.6666666666666643}{0.4027315715771901}
\end{Structure}

\clearpage

\begin{Structure}{POSCAR-α-Ge\chemSub{2}PAs}
1.00000000000000\par
\XYZ{3.2356497428492328}{-1.8681032500378003}{0.0000000000000061}
\XYZ{3.2356497428472375}{1.8681032500373929}{0.0000000000000046}
\XYZ{0.0000000000000418}{0.0000000000000106}{25.9663953369730542}
\XYZ{Ge}{P}{As}
\XYZ{2}{1}{1}
Direct\par
\XYZ{-0.0000000000000000}{-0.0000000000000000}{0.5495799893233903}
\XYZ{-0.0000000000000000}{0.0000000000000000}{0.4532306994650461}
\XYZ{0.3333333333333357}{0.3333333333333357}{0.5899972933211104}
\XYZ{0.3333333333333357}{0.3333333333333357}{0.4075715177308319}
\end{Structure}

\begin{Structure}{POSCAR-β-Ge\chemSub{2}PAs}
1.00000000000000\par
\XYZ{3.2472548013691998}{-1.8748034336972488}{0.0000000000000112}
\XYZ{3.2472548013669447}{1.8748034336969024}{0.0000000000000119}
\XYZ{0.0000000000001006}{0.0000000000000107}{25.7811292659530906}
\XYZ{Ge}{P}{As}
\XYZ{2}{1}{1}
Direct\par
\XYZ{0.0000000000000000}{0.0000000000000000}{0.5495864782282640}
\XYZ{-0.0000000000000000}{-0.0000000000000000}{0.4531659396837902}
\XYZ{0.3333333333333357}{0.3333333333333357}{0.5899549662450576}
\XYZ{0.6666666666666643}{0.6666666666666643}{0.4076721156834476}
\end{Structure}

\begin{Structure}{POSCAR-α-Ge\chemSub{2}PSb}
1.00000000000000\par
\XYZ{3.3639306333007681}{-1.9421662554591466}{0.0000000000000005}
\XYZ{3.3639306333757193}{1.9421662559485142}{0.0000000000000015}
\XYZ{0.0000000000000078}{0.0000000000000184}{31.5495792316128991}
\XYZ{Ge}{P}{Sb}
\XYZ{2}{1}{1}
Direct\par
\XYZ{-0.0000000000000000}{0.0000000000000000}{0.5423969790010988}
\XYZ{0.0000000000000000}{0.0000000000000000}{0.4632475794118976}
\XYZ{0.3333333333333357}{0.3333333333333357}{0.5742402584842835}
\XYZ{0.3333333333333357}{0.3333333333333357}{0.4202695629232757}
\end{Structure}

\begin{Structure}{POSCAR-β-Ge\chemSub{2}PSb}
1.00000000000000\par
\XYZ{3.3728981520207140}{-1.9473436547655423}{0.0000000000000008}
\XYZ{3.3728981521021399}{1.9473436552667309}{0.0000000000000019}
\XYZ{0.0000000000000116}{0.0000000000000178}{31.3820406179786211}
\XYZ{Ge}{P}{Sb}
\XYZ{2}{1}{1}
Direct\par
\XYZ{-0.0000000000000000}{0.0000000000000000}{0.5423526612953123}
\XYZ{-0.0000000000000000}{0.0000000000000000}{0.4633136178142011}
\XYZ{0.3333333333333357}{0.3333333333333357}{0.5741265480273575}
\XYZ{0.6666666666666643}{0.6666666666666643}{0.4203615526836921}
\end{Structure}

\clearpage

\begin{Structure}{POSCAR-α-Ge\chemSub{2}PBi}
1.00000000000000\par
\XYZ{3.4071791317559499}{-1.9671357889060046}{-0.0000000000000529}
\XYZ{3.4071791317506519}{1.9671357888996219}{-0.0000000000001218}
\XYZ{-0.0000000000006557}{-0.0000000000002901}{32.0497532969413967}
\XYZ{Ge}{P}{Bi}
\XYZ{2}{1}{1}
Direct\par
\XYZ{0.0000000000000000}{-0.0000000000000000}{0.5429204657275121}
\XYZ{0.0000000000000000}{-0.0000000000000000}{0.4649041885222723}
\XYZ{0.3333333333333357}{0.3333333333333357}{0.5732874546099868}
\XYZ{0.3333333333333357}{0.3333333333333357}{0.4188878911371204}
\end{Structure}

\begin{Structure}{POSCAR-β-Ge\chemSub{2}PBi}
1.00000000000000\par
\XYZ{3.4126585840191965}{-1.9702993521579559}{-0.0000000000001150}
\XYZ{3.4126585840084025}{1.9702993521419092}{-0.0000000000002438}
\XYZ{-0.0000000000015267}{-0.0000000000007828}{31.9469161082556958}
\XYZ{Ge}{P}{Bi}
\XYZ{2}{1}{1}
Direct\par
\XYZ{-0.0000000000000000}{0.0000000000000000}{0.5427996607561647}
\XYZ{0.0000000000000000}{0.0000000000000000}{0.4649408158638494}
\XYZ{0.3333333333333357}{0.3333333333333357}{0.5732969748502833}
\XYZ{0.6666666666666643}{0.6666666666666643}{0.4189625485267857}
\end{Structure}

\begin{Structure}{POSCAR-α-Ge\chemSub{2}AsSb}
1.00000000000000\par
\XYZ{3.4381894654121976}{-1.9850396133806087}{0.0000000000000004}
\XYZ{3.4381894654122052}{1.9850396133808246}{0.0000000000000006}
\XYZ{0.0000000000000006}{0.0000000000000033}{31.4742227788530187}
\XYZ{Ge}{As}{Sb}
\XYZ{2}{1}{1}
Direct\par
\XYZ{0.0000000000000000}{0.0000000000000000}{0.5413512711710704}
\XYZ{-0.0000000000000000}{0.0000000000000000}{0.4620339879634092}
\XYZ{0.3333333333333357}{0.3333333333333357}{0.5764446617725193}
\XYZ{0.3333333333333357}{0.3333333333333357}{0.4201700790929364}
\end{Structure}

\begin{Structure}{POSCAR-β-Ge\chemSub{2}AsSb}
1.00000000000000\par
\XYZ{3.4468557699700946}{-1.9900431066499098}{0.0000000000000006}
\XYZ{3.4468557699701079}{1.9900431066501647}{0.0000000000000008}
\XYZ{0.0000000000000016}{0.0000000000000029}{31.3161527482662621}
\XYZ{Ge}{As}{Sb}
\XYZ{2}{1}{1}
Direct\par
\XYZ{0.0000000000000000}{-0.0000000000000000}{0.5412906234581488}
\XYZ{0.0000000000000000}{-0.0000000000000000}{0.4621094448208949}
\XYZ{0.3333333333333357}{0.3333333333333357}{0.5763506372260858}
\XYZ{0.6666666666666643}{0.6666666666666643}{0.4202492944947802}
\end{Structure}

\clearpage

\begin{Structure}{POSCAR-α-Ge\chemSub{2}AsBi}
1.00000000000000\par
\XYZ{3.4954580021948902}{-2.0181036185080861}{0.0000000000000001}
\XYZ{3.4954580021948471}{2.0181036185082233}{0.0000000000000000}
\XYZ{0.0000000000000023}{0.0000000000000011}{30.4513427925286102}
\XYZ{Ge}{As}{Bi}
\XYZ{2}{1}{1}
Direct\par
\XYZ{-0.0000000000000000}{0.0000000000000000}{0.5435759391953513}
\XYZ{0.0000000000000000}{0.0000000000000000}{0.4617606088822813}
\XYZ{0.3333333333333357}{0.3333333333333357}{0.5789735838081154}
\XYZ{0.3333333333333357}{0.3333333333333357}{0.4156898681142766}
\end{Structure}

\begin{Structure}{POSCAR-β-Ge\chemSub{2}AsBi}
1.00000000000000\par
\XYZ{3.5044255716942958}{-2.0232810471719351}{-0.0000000000000063}
\XYZ{3.5044255716947301}{2.0232810471724676}{-0.0000000000000021}
\XYZ{0.0000000000000016}{0.0000000000000108}{30.2956966597476836}
\XYZ{Ge}{As}{Bi}
\XYZ{2}{1}{1}
Direct\par
\XYZ{0.0000000000000000}{-0.0000000000000000}{0.5434896448004922}
\XYZ{0.0000000000000000}{0.0000000000000000}{0.4617981630380935}
\XYZ{0.3333333333333357}{0.3333333333333357}{0.5789295700568791}
\XYZ{0.6666666666666643}{0.6666666666666643}{0.4157826221049734}
\end{Structure}

\begin{Structure}{POSCAR-α-Ge\chemSub{2}SbBi}
1.00000000000000\par
\XYZ{3.6296474556524925}{-2.0955779436754920}{0.0000000000000003}
\XYZ{3.6296474541956898}{2.0955779415399762}{0.0000000000000050}
\XYZ{0.0000000000000038}{0.0000000000000072}{27.0993419169231906}
\XYZ{Ge}{Sb}{Bi}
\XYZ{2}{1}{1}
Direct\par
\XYZ{0.0000000000000000}{0.0000000000000000}{0.5469517422091837}
\XYZ{0.0000000000000000}{-0.0000000000000000}{0.4549165141214006}
\XYZ{0.3333333333333357}{0.3333333333333357}{0.5924400971954666}
\XYZ{0.3333333333333357}{0.3333333333333357}{0.4058460262945541}
\end{Structure}

\begin{Structure}{POSCAR-β-Ge\chemSub{2}SbBi}
1.00000000000000\par
\XYZ{3.6394689672127964}{-2.1012483964209965}{-0.0000000000000004}
\XYZ{3.6394689656899972}{2.1012483941716407}{0.0000000000000039}
\XYZ{0.0000000000000164}{0.0000000000000137}{26.9532780910966352}
\XYZ{Ge}{Sb}{Bi}
\XYZ{2}{1}{1}
Direct\par
\XYZ{0.0000000000000000}{0.0000000000000000}{0.5468645466677100}
\XYZ{0.0000000000000000}{0.0000000000000000}{0.4549898626659389}
\XYZ{0.3333333333333357}{0.3333333333333357}{0.5923658224121034}
\XYZ{0.6666666666666643}{0.6666666666666643}{0.4059341480748552}
\end{Structure}

\clearpage

\begin{Structure}{POSCAR-α-Sn\chemSub{2}NP}
1.00000000000000\par
\XYZ{3.1804945515522838}{-1.8362593855314309}{-0.0000000000000030}
\XYZ{3.1804945515510989}{1.8362593855279989}{-0.0000000000000042}
\XYZ{-0.0000000000000012}{0.0000000000000197}{27.3253357119114568}
\XYZ{Sn}{N}{P}
\XYZ{2}{1}{1}
Direct\par
\XYZ{-0.0000000000000000}{0.0000000000000000}{0.5606778652350113}
\XYZ{0.0000000000000000}{0.0000000000000000}{0.4534257669363047}
\XYZ{0.3333333333333357}{0.3333333333333357}{0.5799752345799293}
\XYZ{0.3333333333333357}{0.3333333333333357}{0.4059211332488731}
\end{Structure}

\begin{Structure}{POSCAR-β-Sn\chemSub{2}NP}
1.00000000000000\par
\XYZ{3.2043828659141158}{-1.8500513102628733}{0.0000000000000013}
\XYZ{3.2043828659120197}{1.8500513102590370}{-0.0000000000000024}
\XYZ{-0.0000000000000072}{-0.0000000000000269}{26.9194397096498399}
\XYZ{Sn}{N}{P}
\XYZ{2}{1}{1}
Direct\par
\XYZ{0.0000000000000000}{0.0000000000000000}{0.5616133577062771}
\XYZ{0.0000000000000000}{-0.0000000000000000}{0.4533109653709858}
\XYZ{0.3333333333333357}{0.3333333333333357}{0.5790593017481708}
\XYZ{0.6666666666666643}{0.6666666666666643}{0.4060163751745740}
\end{Structure}

\begin{Structure}{POSCAR-α-Sn\chemSub{2}NAs}
1.00000000000000\par
\XYZ{3.1777303521377118}{-1.8346634742577725}{0.0000000000000376}
\XYZ{3.1777303521366402}{1.8346634742540533}{0.0000000000000194}
\XYZ{-0.0000000000001840}{0.0000000000003647}{27.3728951459726204}
\XYZ{Sn}{N}{As}
\XYZ{2}{1}{1}
Direct\par
\XYZ{-0.0000000000000000}{-0.0000000000000000}{0.5632394603224757}
\XYZ{-0.0000000000000000}{-0.0000000000000000}{0.4550168318244471}
\XYZ{0.3333333333333357}{0.3333333333333357}{0.5824067121292055}
\XYZ{0.3333333333333357}{0.3333333333333357}{0.3993369957239992}
\end{Structure}

\begin{Structure}{POSCAR-β-Sn\chemSub{2}NAs}
1.00000000000000\par
\XYZ{3.1973458778024315}{-1.8460070829080875}{0.0000000000000690}
\XYZ{3.1973593401311309}{1.8459746613181360}{-0.0000000000002045}
\XYZ{0.0000000000002545}{-0.0000000000045037}{30.8750767654426959}
\XYZ{Sn}{N}{As}
\XYZ{2}{1}{1}
Direct\par
\XYZ{-0.0000000000000000}{0.0000000000000000}{0.5557028977271855}
\XYZ{-0.0000000000000000}{-0.0000000000000000}{0.4604008082497757}
\XYZ{0.3333333333333286}{0.3333333333333428}{0.5717921084340025}
\XYZ{0.6666666666666714}{0.6666666666666572}{0.4121041855899701}
\end{Structure}

\clearpage

\begin{Structure}{POSCAR-α-Sn\chemSub{2}NSb}
1.00000000000000\par
\XYZ{2.9736822371616447}{-1.7168562401285061}{0.0000000000000216}
\XYZ{2.9736822371613996}{1.7168562401256104}{0.0000000000000068}
\XYZ{-0.0000000000001661}{0.0000000000003549}{31.2583248918520482}
\XYZ{Sn}{N}{Sb}
\XYZ{2}{1}{1}
Direct\par
\XYZ{0.0000000000000000}{0.0000000000000000}{0.5640866972331471}
\XYZ{0.0000000000000000}{0.0000000000000000}{0.4651413690750646}
\XYZ{0.3333333333333357}{0.3333333333333357}{0.5866010415711809}
\XYZ{0.3333333333333357}{0.3333333333333357}{0.3841708921202102}
\end{Structure}

\begin{Structure}{POSCAR-β-Sn\chemSub{2}NSb}
1.00000000000000\par
\XYZ{2.9457577859316295}{-1.7007340506982802}{-0.0000000000000045}
\XYZ{2.9457577859317632}{1.7007340506967286}{0.0000000000000148}
\XYZ{-0.0000000000003402}{0.0000000000005401}{31.8537633809363818}
\XYZ{Sn}{N}{Sb}
\XYZ{2}{1}{1}
Direct\par
\XYZ{-0.0000000000000000}{-0.0000000000000000}{0.5632342096876392}
\XYZ{-0.0000000000000000}{-0.0000000000000000}{0.4662575329203541}
\XYZ{0.3333333333333357}{0.3333333333333357}{0.5863717298872084}
\XYZ{0.6666666666666643}{0.6666666666666643}{0.3841365275030069}
\end{Structure}

\begin{Structure}{POSCAR-α-Sn\chemSub{2}NBi}
1.00000000000000\par
\XYZ{2.9796439677805209}{-1.7202982475748683}{-0.0000000000475084}
\XYZ{2.9796439733151536}{1.7202982572463872}{-0.0000000000586057}
\XYZ{-0.0000000005514997}{-0.0000000000966628}{31.1333653490020517}
\XYZ{Sn}{N}{Bi}
\XYZ{2}{1}{1}
Direct\par
\XYZ{0.0000000000000000}{0.0000000000000000}{0.5657711522362271}
\XYZ{-0.0000000000000000}{-0.0000000000000000}{0.4668918108290837}
\XYZ{0.3333333333333357}{0.3333333333333357}{0.5884677014737653}
\XYZ{0.3333333333333357}{0.3333333333333357}{0.3788693354292062}
\end{Structure}

\begin{Structure}{POSCAR-β-Sn\chemSub{2}NBi}
1.00000000000000\par
\XYZ{2.9688504725647262}{-1.7140666202560770}{-0.0000000000518601}
\XYZ{2.9688504784830934}{1.7140666305917580}{-0.0000000000639516}
\XYZ{-0.0000000005965118}{-0.0000000001046888}{31.3601525619608452}
\XYZ{Sn}{N}{Bi}
\XYZ{2}{1}{1}
Direct\par
\XYZ{0.0000000000000000}{0.0000000000000000}{0.5651224417878704}
\XYZ{0.0000000000000000}{0.0000000000000000}{0.4671989804164590}
\XYZ{0.3333333333333357}{0.3333333333333357}{0.5881671899657056}
\XYZ{0.6666666666666643}{0.6666666666666643}{0.3795113877982458}
\end{Structure}

\clearpage

\begin{Structure}{POSCAR-α-Sn\chemSub{2}PAs}
1.00000000000000\par
\XYZ{3.4798759837292459}{-2.0091073362175242}{0.0000000000000191}
\XYZ{3.4798759837192654}{2.0091073361950027}{0.0000000000000718}
\XYZ{-0.0000000000000014}{0.0000000000007782}{22.8258671112293854}
\XYZ{Sn}{P}{As}
\XYZ{2}{1}{1}
Direct\par
\XYZ{0.0000000000000000}{-0.0000000000000000}{0.5646532905836970}
\XYZ{-0.0000000000000000}{-0.0000000000000000}{0.4383481570238065}
\XYZ{0.3333333333333357}{0.3333333333333357}{0.6144371617790795}
\XYZ{0.3333333333333357}{0.3333333333333357}{0.3825613906131052}
\end{Structure}

\begin{Structure}{POSCAR-β-Sn\chemSub{2}PAs}
1.00000000000000\par
\XYZ{3.4890704517941442}{-2.0144157648452250}{0.0000000000000146}
\XYZ{3.4890704517833511}{2.0144157648212717}{0.0000000000000759}
\XYZ{-0.0000000000000057}{0.0000000000008231}{22.7057232618458151}
\XYZ{Sn}{P}{As}
\XYZ{2}{1}{1}
Direct\par
\XYZ{0.0000000000000000}{0.0000000000000000}{0.5647951051897157}
\XYZ{0.0000000000000000}{0.0000000000000000}{0.4382162820578492}
\XYZ{0.3333333333333357}{0.3333333333333357}{0.6145439416031586}
\XYZ{0.6666666666666643}{0.6666666666666643}{0.3824446711490553}
\end{Structure}

\begin{Structure}{POSCAR-α-Sn\chemSub{2}PSb}
1.00000000000000\par
\XYZ{3.5990398728599016}{-2.0779066398309101}{0.0000000000000031}
\XYZ{3.5990398728449411}{2.0779066397981549}{0.0000000000001340}
\XYZ{0.0000000000001418}{0.0000000000011643}{21.3393654886697242}
\XYZ{Sn}{P}{Sb}
\XYZ{2}{1}{1}
Direct\par
\XYZ{-0.0000000000000000}{-0.0000000000000000}{0.5718777869818986}
\XYZ{-0.0000000000000000}{-0.0000000000000000}{0.4370989493032579}
\XYZ{0.3333333333333357}{0.3333333333333357}{0.6224541975184942}
\XYZ{0.3333333333333357}{0.3333333333333357}{0.3685690661962113}
\end{Structure}

\begin{Structure}{POSCAR-β-Sn\chemSub{2}PSb}
1.00000000000000\par
\XYZ{3.6070675536344905}{-2.0825414234386890}{0.0000000000000091}
\XYZ{3.6070675536215462}{2.0825414234094031}{0.0000000000001164}
\XYZ{0.0000000000001098}{0.0000000000010502}{21.2444878703621036}
\XYZ{Sn}{P}{Sb}
\XYZ{2}{1}{1}
Direct\par
\XYZ{0.0000000000000000}{0.0000000000000000}{0.5719947789880355}
\XYZ{0.0000000000000000}{0.0000000000000000}{0.4370482206903892}
\XYZ{0.3333333333333357}{0.3333333333333357}{0.6224740059940664}
\XYZ{0.6666666666666643}{0.6666666666666643}{0.3684829943273653}
\end{Structure}

\clearpage

\begin{Structure}{POSCAR-α-Sn\chemSub{2}PBi}
1.00000000000000\par
\XYZ{3.6350065349212812}{-2.0986720023850345}{-0.0000000000000399}
\XYZ{3.6350065348829075}{2.0986720023090375}{0.0000000000002150}
\XYZ{0.0000000000003090}{0.0000000000019072}{20.9191688829477833}
\XYZ{Sn}{P}{Bi}
\XYZ{2}{1}{1}
Direct\par
\XYZ{-0.0000000000000000}{-0.0000000000000000}{0.5749331418499966}
\XYZ{-0.0000000000000000}{-0.0000000000000000}{0.4374864692757903}
\XYZ{0.3333333333333357}{0.3333333333333357}{0.6251784967685546}
\XYZ{0.3333333333333357}{0.3333333333333357}{0.3624018921052614}
\end{Structure}

\begin{Structure}{POSCAR-β-Sn\chemSub{2}PBi}
1.00000000000000\par
\XYZ{3.6477264074878466}{-2.1060158242985567}{-0.0000000000000432}
\XYZ{3.6477264074467466}{2.1060158242177711}{0.0000000000002257}
\XYZ{0.0000000000003335}{0.0000000000019936}{20.7735300942092742}
\XYZ{Sn}{P}{Bi}
\XYZ{2}{1}{1}
Direct\par
\XYZ{0.0000000000000000}{0.0000000000000000}{0.5751185581127094}
\XYZ{0.0000000000000000}{-0.0000000000000000}{0.4372069645932081}
\XYZ{0.3333333333333357}{0.3333333333333357}{0.6253699320481783}
\XYZ{0.6666666666666643}{0.6666666666666643}{0.3623045452455224}
\end{Structure}

\begin{Structure}{POSCAR-α-Sn\chemSub{2}AsSb}
1.00000000000000\par
\XYZ{3.6642261138862398}{-2.1155419334640100}{0.0000000000000018}
\XYZ{3.6642261138694190}{2.1155419334353347}{0.0000000000000011}
\XYZ{-0.0000000000000128}{0.0000000000000108}{20.5868683434621076}
\XYZ{Sn}{As}{Sb}
\XYZ{2}{1}{1}
Direct\par
\XYZ{-0.0000000000000000}{0.0000000000000000}{0.5725990910998007}
\XYZ{0.0000000000000000}{0.0000000000000000}{0.4330812974039833}
\XYZ{0.3333333333333357}{0.3333333333333357}{0.6303645387996873}
\XYZ{0.3333333333333357}{0.3333333333333357}{0.3639550726966990}
\end{Structure}

\begin{Structure}{POSCAR-β-Sn\chemSub{2}AsSb}
1.00000000000000\par
\XYZ{3.6738844988581443}{-2.1211182046539094}{0.0000000000000007}
\XYZ{3.6738844988395263}{2.1211182046218151}{0.0000000000000009}
\XYZ{-0.0000000000000099}{0.0000000000000094}{20.4787677553885779}
\XYZ{Sn}{As}{Sb}
\XYZ{2}{1}{1}
Direct\par
\XYZ{0.0000000000000000}{-0.0000000000000000}{0.5727560142336946}
\XYZ{-0.0000000000000000}{0.0000000000000000}{0.4329586212996280}
\XYZ{0.3333333333333357}{0.3333333333333357}{0.6305150444273594}
\XYZ{0.6666666666666643}{0.6666666666666643}{0.3637703200394877}
\end{Structure}

\clearpage

\begin{Structure}{POSCAR-α-Sn\chemSub{2}AsBi}
1.00000000000000\par
\XYZ{3.6642261138862398}{-2.1155419334640100}{0.0000000000000018}
\XYZ{3.6642261138694190}{2.1155419334353347}{0.0000000000000011}
\XYZ{-0.0000000000000128}{0.0000000000000108}{20.5868683434621076}
\XYZ{Sn}{As}{Bi}
\XYZ{2}{1}{1}
Direct\par
\XYZ{-0.0000000000000000}{0.0000000000000000}{0.5725990910998007}
\XYZ{0.0000000000000000}{0.0000000000000000}{0.4330812974039833}
\XYZ{0.3333333333333357}{0.3333333333333357}{0.6303645387996873}
\XYZ{0.3333333333333357}{0.3333333333333357}{0.3639550726966990}
\end{Structure}

\begin{Structure}{POSCAR-β-Sn\chemSub{2}AsBi}
1.00000000000000\par
\XYZ{3.7222750032276060}{-2.1490564737016693}{-0.0000000000000006}
\XYZ{3.7222750033237686}{2.1490564738660005}{-0.0000000000000034}
\XYZ{-0.0000000000000040}{0.0000000000000043}{21.9500470150831184}
\XYZ{Sn}{As}{Bi}
\XYZ{2}{1}{1}
Direct\par
\XYZ{-0.0000000000000000}{-0.0000000000000000}{0.5689537703891352}
\XYZ{-0.0000000000000000}{0.0000000000000000}{0.4388256524240949}
\XYZ{0.3333333333333357}{0.3333333333333357}{0.6216788908239070}
\XYZ{0.6666666666666643}{0.6666666666666643}{0.3705416863623199}
\end{Structure}

\begin{Structure}{POSCAR-α-Sn\chemSub{2}SbBi}
1.00000000000000\par
\XYZ{2.9558684662333694}{-1.7065714546864741}{0.0000000000000001}
\XYZ{2.9558684662328032}{1.7065714546840343}{-0.0000000000000005}
\XYZ{0.0000000000000022}{-0.0000000000000040}{31.6362216292469398}
\XYZ{Sn}{Sb}{Bi}
\XYZ{2}{1}{1}
Direct\par
\XYZ{-0.0000000000000000}{-0.0000000000000000}{0.5525328180963717}
\XYZ{0.0000000000000000}{0.0000000000000000}{0.4506425710726963}
\XYZ{0.3333333333333357}{0.3333333333333357}{0.6319209489753893}
\XYZ{0.3333333333333357}{0.3333333333333357}{0.3649036618555833}
\end{Structure}

\begin{Structure}{POSCAR-β-Sn\chemSub{2}SbBi}
1.00000000000000\par
\XYZ{2.9504813787041577}{-1.7034612182642721}{-0.0000000000000567}
\XYZ{2.9504813787102298}{1.7034612182627893}{-0.0000000000000020}
\XYZ{0.0000000000003247}{-0.0000000000003600}{31.7518520355680920}
\XYZ{Sn}{Sb}{Bi}
\XYZ{2}{1}{1}
Direct\par
\XYZ{-0.0000000000000000}{-0.0000000000000000}{0.5532073759609697}
\XYZ{0.0000000000000000}{-0.0000000000000000}{0.4497970891723453}
\XYZ{0.3333333333333357}{0.3333333333333357}{0.6328741719844666}
\XYZ{0.6666666666666643}{0.6666666666666643}{0.3641213628818089}
\end{Structure}

\clearpage

\begin{Structure}{POSCAR-α-Pb\chemSub{2}NP}
1.00000000000000\par
\XYZ{3.3804739258483654}{-1.9517175310552028}{-0.0000000000000023}
\XYZ{3.3804739258455485}{1.9517175310557915}{-0.0000000000000237}
\XYZ{0.0000000000000336}{-0.0000000000000374}{23.1621445628562874}
\XYZ{Pb}{N}{P}
\XYZ{2}{1}{1}
Direct\par
\XYZ{0.0000000000000000}{0.0000000000000000}{0.5764028579686025}
\XYZ{-0.0000000000000000}{-0.0000000000000000}{0.4406177649757864}
\XYZ{0.3333333333333357}{0.3333333333333357}{0.5985485191840165}
\XYZ{0.3333333333333357}{0.3333333333333357}{0.3844308578708721}
\end{Structure}

\begin{Structure}{POSCAR-β-Pb\chemSub{2}NP}
1.00000000000000\par
\XYZ{3.4113389461248480}{-1.9695374588314565}{0.0000000000000221}
\XYZ{3.4113389461262256}{1.9695374588322325}{0.0000000000000104}
\XYZ{0.0000000000000259}{0.0000000000000367}{22.7449090161434810}
\XYZ{Pb}{N}{P}
\XYZ{2}{1}{1}
Direct\par
\XYZ{0.0000000000000000}{0.0000000000000000}{0.5787061080632643}
\XYZ{-0.0000000000000000}{-0.0000000000000000}{0.4408630809700672}
\XYZ{0.3333333333333357}{0.3333333333333357}{0.5958184356446955}
\XYZ{0.6666666666666643}{0.6666666666666643}{0.3846123753215063}
\end{Structure}

\begin{Structure}{POSCAR-α-Pb\chemSub{2}NAs}
1.00000000000000\par
\XYZ{3.3315328740573675}{-1.9234614016520311}{0.0000000000000744}
\XYZ{3.3315328740579861}{1.9234614016504210}{0.0000000000000228}
\XYZ{-0.0000000000003231}{0.0000000000004293}{33.2914015856474776}
\XYZ{Pb}{N}{As}
\XYZ{2}{1}{1}
Direct\par
\XYZ{0.0000000000000000}{0.0000000000000000}{0.5560395309929448}
\XYZ{0.0000000000000000}{0.0000000000000000}{0.4599442962944763}
\XYZ{0.3333333333333357}{0.3333333333333357}{0.5732982476424310}
\XYZ{0.3333333333333357}{0.3333333333333357}{0.4107179250698076}
\end{Structure}

\begin{Structure}{POSCAR-β-Pb\chemSub{2}NAs}
1.00000000000000\par
\XYZ{3.3222856027991527}{-1.9181224871018601}{0.0000000000000698}
\XYZ{3.3222856027992638}{1.9181224871005216}{0.0000000000000206}
\XYZ{-0.0000000000003470}{0.0000000000004310}{33.4769865113028686}
\XYZ{Pb}{N}{As}
\XYZ{2}{1}{1}
Direct\par
\XYZ{-0.0000000000000000}{-0.0000000000000000}{0.5559034945948149}
\XYZ{-0.0000000000000000}{-0.0000000000000000}{0.4602709874990018}
\XYZ{0.3333333333333357}{0.3333333333333357}{0.5725465742731264}
\XYZ{0.6666666666666643}{0.6666666666666643}{0.4112789436328103}
\end{Structure}

\clearpage

\begin{Structure}{POSCAR-α-Pb\chemSub{2}NSb}
1.00000000000000\par
\XYZ{3.1273683895495168}{-1.8055869816971539}{0.0000000000000106}
\XYZ{3.1273683895388649}{1.8055869816829189}{-0.0000000000000164}
\XYZ{-0.0000000000000606}{-0.0000000000000978}{28.2615992529921733}
\XYZ{Pb}{N}{Sb}
\XYZ{2}{1}{1}
Direct\par
\XYZ{-0.0000000000000000}{-0.0000000000000000}{0.5733186244935637}
\XYZ{0.0000000000000000}{0.0000000000000000}{0.4535481120232472}
\XYZ{0.3333333333333357}{0.3333333333333357}{0.6026514639534838}
\XYZ{0.3333333333333357}{0.3333333333333357}{0.3674817995274873}
\end{Structure}

\begin{Structure}{POSCAR-β-Pb\chemSub{2}NSb}
1.00000000000000\par
\XYZ{3.1170565850375733}{-1.7996334586068030}{0.0000000000000068}
\XYZ{3.1170565850253826}{1.7996334585899496}{-0.0000000000000237}
\XYZ{-0.0000000000001197}{-0.0000000000001453}{28.4488978325899708}
\XYZ{Pb}{N}{Sb}
\XYZ{2}{1}{1}
Direct\par
\XYZ{-0.0000000000000000}{0.0000000000000000}{0.5725191711675356}
\XYZ{-0.0000000000000000}{0.0000000000000000}{0.4543833242905451}
\XYZ{0.3333333333333357}{0.3333333333333357}{0.6021188430237304}
\XYZ{0.6666666666666643}{0.6666666666666643}{0.3679786615159346}
\end{Structure}

\begin{Structure}{POSCAR-α-Pb\chemSub{2}NBi}
1.00000000000000\par
\XYZ{3.1347659182458494}{-1.8098579465768900}{-0.0000000000000665}
\XYZ{3.1347659182528904}{1.8098579465747788}{-0.0000000000000575}
\XYZ{-0.0000000000004332}{-0.0000000000001710}{26.9354177854992223}
\XYZ{Pb}{N}{Bi}
\XYZ{2}{1}{1}
Direct\par
\XYZ{-0.0000000000000000}{-0.0000000000000000}{0.5785399903887214}
\XYZ{-0.0000000000000000}{0.0000000000000000}{0.4544110171568539}
\XYZ{0.3333333333333357}{0.3333333333333357}{0.6088628636615055}
\XYZ{0.3333333333333357}{0.3333333333333357}{0.3581861287955761}
\end{Structure}

\begin{Structure}{POSCAR-β-Pb\chemSub{2}NBi}
1.00000000000000\par
\XYZ{3.1225026299963079}{-1.8027777338014146}{-0.0000000000000763}
\XYZ{3.1225026299990772}{1.8027777337994291}{-0.0000000000000518}
\XYZ{-0.0000000000006482}{-0.0000000000000239}{27.1474050747608260}
\XYZ{Pb}{N}{Bi}
\XYZ{2}{1}{1}
Direct\par
\XYZ{0.0000000000000000}{0.0000000000000000}{0.5777385939767916}
\XYZ{0.0000000000000000}{-0.0000000000000000}{0.4553986710500921}
\XYZ{0.3333333333333357}{0.3333333333333357}{0.6083715233417059}
\XYZ{0.6666666666666643}{0.6666666666666643}{0.3584912116344261}
\end{Structure}

\clearpage

\begin{Structure}{POSCAR-α-Pb\chemSub{2}PAs}
1.00000000000000\par
\XYZ{3.6217857822650275}{-2.0910389963383342}{-0.0000000000000000}
\XYZ{3.6217857822648307}{2.0910389963376312}{-0.0000000000000000}
\XYZ{0.0000000000000008}{0.0000000000000001}{28.1692164316647045}
\XYZ{Pb}{P}{As}
\XYZ{2}{1}{1}
Direct\par
\XYZ{0.0000000000000000}{-0.0000000000000000}{0.5552704808778128}
\XYZ{-0.0000000000000000}{0.0000000000000000}{0.4469208414081355}
\XYZ{0.3333333333333357}{0.3333333333333357}{0.5974504758824909}
\XYZ{0.3333333333333357}{0.3333333333333357}{0.4003582018315620}
\end{Structure}

\begin{Structure}{POSCAR-β-Pb\chemSub{2}PAs}
1.00000000000000\par
\XYZ{3.6284241665764370}{-2.0948716692259057}{-0.0000000000007128}
\XYZ{3.6284241665677297}{2.0948716693222305}{-0.0000000000004982}
\XYZ{-0.0000000000020588}{0.0000000000029110}{28.0662367281963334}
\XYZ{Pb}{P}{As}
\XYZ{2}{1}{1}
Direct\par
\XYZ{-0.0000000000000000}{-0.0000000000000000}{0.5554146230178816}
\XYZ{-0.0000000000000000}{0.0000000000000000}{0.4468115734137462}
\XYZ{0.3333333333333357}{0.3333333333333357}{0.5975361420913341}
\XYZ{0.6666666666666643}{0.6666666666666643}{0.4002376614418765}
\end{Structure}

\begin{Structure}{POSCAR-α-Pb\chemSub{2}PSb}
1.00000000000000\par
\XYZ{3.7087370151147834}{-2.1412403139906400}{0.0000000000000182}
\XYZ{3.7087370151404015}{2.1412403140416303}{0.0000000000000218}
\XYZ{0.0000000000000902}{-0.0000000000001081}{30.9788588238161253}
\XYZ{Pb}{P}{Sb}
\XYZ{2}{1}{1}
Direct\par
\XYZ{0.0000000000000000}{0.0000000000000000}{0.5528671220318438}
\XYZ{-0.0000000000000000}{0.0000000000000000}{0.4538935535467383}
\XYZ{0.3333333333333357}{0.3333333333333357}{0.5895495052490074}
\XYZ{0.3333333333333357}{0.3333333333333357}{0.4036898191749435}
\end{Structure}

\begin{Structure}{POSCAR-β-Pb\chemSub{2}PSb}
1.00000000000000\par
\XYZ{3.6602609770846302}{-2.1132526603617676}{0.0000000000000670}
\XYZ{3.6602609771257097}{2.1132526604479076}{0.0000000000000458}
\XYZ{0.0000000000002565}{-0.0000000000001396}{31.8048527764244362}
\XYZ{Pb}{P}{Sb}
\XYZ{2}{1}{1}
Direct\par
\XYZ{-0.0000000000000000}{-0.0000000000000000}{0.5526800583855364}
\XYZ{0.0000000000000000}{0.0000000000000000}{0.4548103866339643}
\XYZ{0.3333333333333357}{0.3333333333333357}{0.5895109779219632}
\XYZ{0.6666666666666643}{0.6666666666666643}{0.4029985770614045}
\end{Structure}

\clearpage

\begin{Structure}{POSCAR-α-Pb\chemSub{2}PBi}
1.00000000000000\par
\XYZ{3.5334162008497367}{-2.0400187947198716}{0.0000000000000061}
\XYZ{3.5334162008503598}{2.0400187947201016}{0.0000000000000074}
\XYZ{-0.0000000000001766}{0.0000000000002293}{40.1654479538032021}
\XYZ{Pb}{P}{Bi}
\XYZ{2}{1}{1}
Direct\par
\XYZ{-0.0000000000000000}{-0.0000000000000000}{0.5463331873419773}
\XYZ{0.0000000000000000}{0.0000000000000000}{0.4638336669447147}
\XYZ{0.3333333333333357}{0.3333333333333357}{0.5771139123748554}
\XYZ{0.3333333333333357}{0.3333333333333357}{0.4127192333384653}
\end{Structure}

\begin{Structure}{POSCAR-β-Pb\chemSub{2}PBi}
1.00000000000000\par
\XYZ{3.4996645454892596}{-2.0205322674119426}{0.0000000000000399}
\XYZ{3.4996645454848783}{2.0205322674217903}{0.0000000000000047}
\XYZ{-0.0000000000001946}{0.0000000000003033}{40.9439154082699304}
\XYZ{Pb}{P}{Bi}
\XYZ{2}{1}{1}
Direct\par
\XYZ{0.0000000000000000}{0.0000000000000000}{0.5461289887693267}
\XYZ{0.0000000000000000}{0.0000000000000000}{0.4645468854282835}
\XYZ{0.3333333333333357}{0.3333333333333357}{0.5767153803226592}
\XYZ{0.6666666666666643}{0.6666666666666643}{0.4126087454835164}
\end{Structure}

\begin{Structure}{POSCAR-α-Pb\chemSub{2}AsSb}
1.00000000000000\par
\XYZ{3.7880869045176326}{-2.1870529940396959}{-0.0000000000000420}
\XYZ{3.7880869045168266}{2.1870529940383738}{-0.0000000000000582}
\XYZ{-0.0000000000002155}{-0.0000000000002739}{25.7501888225241409}
\XYZ{Pb}{As}{Sb}
\XYZ{2}{1}{1}
Direct\par
\XYZ{-0.0000000000000000}{0.0000000000000000}{0.5614448593845661}
\XYZ{-0.0000000000000000}{0.0000000000000000}{0.4432708884943103}
\XYZ{0.3333333333333357}{0.3333333333333357}{0.6092220541437731}
\XYZ{0.3333333333333357}{0.3333333333333357}{0.3860621979765678}
\end{Structure}

\begin{Structure}{POSCAR-β-Pb\chemSub{2}AsSb}
1.00000000000000\par
\XYZ{3.7874868244075626}{-2.1867065376266051}{-0.0000000000000453}
\XYZ{3.7874868244067486}{2.1867065376253483}{-0.0000000000000563}
\XYZ{-0.0000000000002097}{-0.0000000000002761}{25.7583490622615514}
\XYZ{Pb}{As}{Sb}
\XYZ{2}{1}{1}
Direct\par
\XYZ{-0.0000000000000000}{0.0000000000000000}{0.5615315355659430}
\XYZ{-0.0000000000000000}{0.0000000000000000}{0.4433598694891461}
\XYZ{0.3333333333333357}{0.3333333333333357}{0.6092986497415153}
\XYZ{0.6666666666666643}{0.6666666666666643}{0.3858099452025748}
\end{Structure}

\clearpage

\begin{Structure}{POSCAR-α-Pb\chemSub{2}AsBi}
1.00000000000000\par
\XYZ{3.7516566506954736}{-2.1660199771878026}{-0.0000000000000032}
\XYZ{3.7516566506959297}{2.1660199771858273}{-0.0000000000000147}
\XYZ{-0.0000000000000402}{-0.0000000000001399}{26.2527084388875735}
\XYZ{Pb}{As}{Bi}
\XYZ{2}{1}{1}
Direct\par
\XYZ{0.0000000000000000}{0.0000000000000000}{0.5632390781456909}
\XYZ{0.0000000000000000}{0.0000000000000000}{0.4453584066955650}
\XYZ{0.3333333333333357}{0.3333333333333357}{0.6108196748835906}
\XYZ{0.3333333333333357}{0.3333333333333357}{0.3805828402750455}
\end{Structure}

\begin{Structure}{POSCAR-β-Pb\chemSub{2}AsBi}
1.00000000000000\par
\XYZ{3.6463678024890234}{-2.1052314394693563}{-0.0000000000082666}
\XYZ{3.6463678167204239}{2.1052314643282406}{-0.0000000001847687}
\XYZ{-0.0000000007786392}{-0.0000000011811248}{27.7906903172945334}
\XYZ{Pb}{As}{Bi}
\XYZ{2}{1}{1}
Direct\par
\XYZ{0.0000000000000000}{0.0000000000000000}{0.5634144436101236}
\XYZ{-0.0000000000000000}{0.0000000000000000}{0.4475053977098760}
\XYZ{0.3333333333333357}{0.3333333333333357}{0.6103868751051920}
\XYZ{0.6666666666666643}{0.6666666666666643}{0.3786932836374769}
\end{Structure}

\begin{Structure}{POSCAR-α-Pb\chemSub{2}SbBi}
1.00000000000000\par
\XYZ{3.9591345223020014}{-2.2858073820727638}{0.0000000000000003}
\XYZ{3.9591345224092680}{2.2858073822554026}{0.0000000000000001}
\XYZ{0.0000000000000029}{-0.0000000000000055}{27.1842262699338200}
\XYZ{Pb}{Sb}{Bi}
\XYZ{2}{1}{1}
Direct\par
\XYZ{0.0000000000000000}{-0.0000000000000000}{0.5565602394091186}
\XYZ{-0.0000000000000000}{-0.0000000000000000}{0.4451645893307574}
\XYZ{0.3333333333333357}{0.3333333333333357}{0.6070039589536842}
\XYZ{0.3333333333333357}{0.3333333333333357}{0.3912712123064556}
\end{Structure}

\begin{Structure}{POSCAR-β-Pb\chemSub{2}SbBi}
1.00000000000000\par
\XYZ{3.9599609294533127}{-2.2862845084009642}{-0.0000000000000159}
\XYZ{3.9599609296091387}{2.2862845086680124}{-0.0000000000000099}
\XYZ{-0.0000000000001449}{0.0000000000000165}{27.1728812616935578}
\XYZ{Pb}{Sb}{Bi}
\XYZ{2}{1}{1}
Direct\par
\XYZ{-0.0000000000000000}{-0.0000000000000000}{0.5566802934849798}
\XYZ{0.0000000000000000}{0.0000000000000000}{0.4452073061935856}
\XYZ{0.3333333333333357}{0.3333333333333357}{0.6071524709404101}
\XYZ{0.6666666666666643}{0.6666666666666643}{0.3909599293813311}
\end{Structure}

\end{document}